\documentclass[11pt,a4paper]{article}
\usepackage[margin=2.6cm]{geometry}
\usepackage[T1]{fontenc}
\usepackage{lmodern}
\usepackage{amsmath,amssymb,amsfonts,bm,mathtools}
\usepackage{graphicx,booktabs,enumitem,array,longtable}
\usepackage[dvipsnames]{xcolor}
\usepackage{tikz}
\usepackage{rotating}
\usepackage{slashed}
\usetikzlibrary{arrows.meta,calc,decorations.pathmorphing,decorations.pathreplacing,decorations.markings,fadings,matrix,fit,backgrounds}
\usepackage[most]{tcolorbox}
\usepackage[colorlinks=true,linkcolor=MidnightBlue,citecolor=OliveGreen,urlcolor=MidnightBlue]{hyperref}
\usepackage{cleveref}
\numberwithin{equation}{section}%
\hypersetup{pdftitle={Toward a proof of the mass gap and confinement in quantum-deformed Yang--Mills theory on a fine Z\textthreesuperior\ \texttimes\ Z\_\unichar{"0393}\ lattice},pdfauthor={Mithat \"Unsal}}
\newcommand{\Z}{\mathbb{Z}}
\newcommand{\R}{\mathbb{R}}
\newcommand{\tr}{\operatorname{tr}}
\newcommand{\Qv}{Q^\vee}
\newcommand{\Lw}{\Lambda_w}
\newcommand{\Zpart}[2]{(\Z_N^{[#1]})_{#2\mathrm d}}%
\newcommand{\Zfour}{\Zpart14}%
\newcommand{\Zzero}{\Zpart03}%
\newcommand{\Zone}{\Zpart13}%

\newcommand{\Nbox}{\Xi}%
\newcommand{\vx}{\vec x}
\newcommand{\detM}{{\det}_M}
\newcommand{\detpM}{{\det}'_M}
\newcommand{\adj}{\mathrm{adj}}
\newcommand{\Dsf}{\mathsf{D}}
\newcommand{\Rs}{\mathcal R}
\newcommand{\Tr}{\operatorname{Tr}}
\renewcommand{\t}{\mathfrak t}
\newcommand{\inwords}[1]{{\itshape #1\par}}%
\newcommand{\qedbox}{{\unskip\nobreak\hfil\penalty50\hskip1em\hbox{}\nobreak\hfil$\square$\parfillskip=0pt \finalhyphendemerits=0 \par}}

\newcommand{\tagbox}[2]{\tcbox[on line,boxsep=0.5pt,left=2pt,right=2pt,top=1pt,bottom=1pt,colback=#1!12,colframe=#1!70!black,boxrule=0.4pt,arc=1pt]{\footnotesize\sffamily #2}}
\newcommand{\PROVED}{\tagbox{OliveGreen}{proved here}}
\newcommand{\CITED}{\tagbox{RoyalBlue}{published theorem}}
\newcommand{\OUTLINE}{\tagbox{BurntOrange}{proof outlined, not complete}}
\newcommand{\CONJ}{\tagbox{BrickRed}{conjecture}}
\newcommand{\NUM}{\tagbox{Plum}{numerical}}
\newcommand{\COMP}{\tagbox{TealBlue}{leading-order computation}}
\newcommand{\HYP}{\tagbox{Gray}{hypothesis}}
\newcounter{res}
\newcommand{\boxlines}{9}
\newenvironment{result}[2][Result]{\crefalias{res}{res@#1}\refstepcounter{res}\begin{tcolorbox}[enhanced,breakable,lines before break=\boxlines,colback=gray!3,colframe=gray!45,boxrule=0.4pt,arc=1.5pt,left=5pt,right=5pt,top=3pt,bottom=3pt]\noindent{\raggedright\textbf{#1 \theres}\ \ #2\par}\smallskip}{\end{tcolorbox}}
\crefname{res}{Result}{Results}
\newcounter{applem}[section]
\renewcommand{\theapplem}{\thesection.\arabic{applem}}
\crefname{applem}{Lemma}{Lemmas}
\newenvironment{applemma}[1]{\refstepcounter{applem}\begin{tcolorbox}[enhanced,breakable,lines before break=\boxlines,colback=gray!3,colframe=gray!45,boxrule=0.4pt,arc=1.5pt,left=5pt,right=5pt,top=3pt,bottom=3pt]\noindent{\raggedright\textbf{Lemma \theapplem}\ \ #1\par}\smallskip}{\end{tcolorbox}}
\newenvironment{apptheorem}[1]{\crefalias{applem}{applem@Theorem}\refstepcounter{applem}\begin{tcolorbox}[enhanced,breakable,lines before break=\boxlines,colback=gray!3,colframe=gray!45,boxrule=0.4pt,arc=1.5pt,left=5pt,right=5pt,top=3pt,bottom=3pt]\noindent{\raggedright\textbf{Theorem \theapplem}\ \ #1\par}\smallskip}{\end{tcolorbox}}
\crefname{applem@Theorem}{Theorem}{Theorems}
\newenvironment{appprop}[1]{\crefalias{applem}{applem@Proposition}\refstepcounter{applem}\begin{tcolorbox}[enhanced,breakable,lines before break=\boxlines,colback=gray!3,colframe=gray!45,boxrule=0.4pt,arc=1.5pt,left=5pt,right=5pt,top=3pt,bottom=3pt]\noindent{\raggedright\textbf{Proposition \theapplem}\ \ #1\par}\smallskip}{\end{tcolorbox}}
\crefname{applem@Proposition}{Proposition}{Propositions}
\crefname{res@Theorem}{Theorem}{Theorems}
\crefname{res@Proposition}{Proposition}{Propositions}
\crefname{res@Lemma}{Lemma}{Lemmas}
\crefname{res@Computation}{Computation}{Computations}
\crefname{res@Claim}{Claim}{Claims}
\crefname{res@Conjecture}{Conjecture}{Conjectures}
\crefname{res@Hypothesis}{Hypothesis}{Hypotheses}
\crefname{res@Definition}{Definition}{Definitions}

\title{\textbf{Toward a proof of the mass gap and confinement\\ in quantum-deformed Yang--Mills theory\\ on a fine $\Z^3\times\Z_\Gamma$ lattice}}
\author{Mithat \"Unsal\\[2pt]{\small Department of Physics, North Carolina State University, Raleigh, NC 27695, USA}}
\date{December 2026}

\begin{document}
\maketitle

\begin{abstract}
We ask whether Ba\l aban's constructive approach to lattice Yang--Mills theory, which controls the ultraviolet in a finite volume, can be extended to the mass gap problem in a thermodynamic limit. In the thermal theory on $\R^3\times S^1_L$ it has to stop, because the coupling becomes strong before the gap appears. We therefore add a symmetry-respecting quantum deformation of order $\hbar^0$, a double-trace term in the holonomy, which at one loop keeps the zero-form center symmetry unbroken. It leaves the ultraviolet and the theory on $\R^4$ unchanged, and the lattice measure stays positive. At distances $L\ll|x|$ the theory looks three-dimensional. But at $N=\infty$, with unbroken center, it is four-dimensional in disguise: its loop equations and planar perturbation theory are those of $\R^4$, and so is the running of its coupling, at every order. Microscopically, static adjoint fermions give the same deformation, and QCD with light adjoint fermions needs none. At finite $N$ and on a small circle, Ba\l aban's construction can be joined to semiclassics. The coupling runs as in four dimensions up to distances of order $NL/2\pi$. There it freezes at a small value, and the theory is a dilute gas of monopoles, whose one-loop weights also give $b_0=\frac{11}{3}N$. We conjecture that no phase transition separates the small circle from $\R^4$.

For $SU(2)$ we reduce the mass gap and the area law to four explicit hypotheses, all at weak coupling: Ba\l aban's ultraviolet step on a small circle, the decoupling of the W bosons, the passage to a gas of monopoles, and Debye screening with small neutral corrections. Then the gap and the string tension both stay finite and nonzero in the continuum limit, which a theorem of G\"opfert and Mack forbids in compact QED$_3$. For the monopole gas at leading order we need no hypothesis: for every $N$ we prove the area law and, on a lattice of large cells, the mass gap.
\end{abstract}

\newpage

\tableofcontents
\bigskip
\section{Overview}\label{sec:overview}

\subsection{Set-up and goals}\label{sec:setup}

\paragraph{The question.} The Yang--Mills problem asks for the existence of the theory on $\R^4$ and for its mass gap~\cite{JaffeWitten2006}. Ba\l aban's renormalization group controls the lattice theory at short distances, where the coupling is small~\cite{Balaban1987,Balaban1989b}. On $\R^4$ it cannot be carried to long distances, where the gap lives, because the coupling grows on the way (\cref{fig:constructive}b). Even with a construction in finite volume in hand, Jaffe and Witten write, ``no present ideas point the direction to establish the existence of a mass gap that is uniform in the volume.'' Is there a thermodynamic limit in which the construction can be carried to the gap? This is our question. Our answer is yes. On a small circle with a stable center nothing between the lattice spacing and the mass gap is at strong coupling, and the other three directions are infinite. We merge two lines of work. Up to the scale of the circle we follow Ba\l aban, and from there to the gap we use the semiclassics that the author developed for QCD with adjoint fermions~\cite{Unsal2007,Unsal2009bion} and, with Yaffe, for deformed Yang--Mills theory~\cite{UY2008}. The answer is conditional: for $SU(2)$ the mass gap and the area law follow from four explicit hypotheses, all of them about a weakly coupled theory (\cref{res:su2main}). On $\R^4$ we could not write such a list, because there strong coupling comes before the gap.

\begin{figure}[p]
\centering
\begin{tikzpicture}[x=0.92cm,y=0.92cm,line join=round,
  wf/.style={draw=OliveGreen!75!black,fill=OliveGreen!22,line width=0.8pt},
  wt/.style={draw=OliveGreen!75!black,fill=OliveGreen!11,line width=0.8pt},
  ws/.style={draw=OliveGreen!75!black,fill=OliveGreen!36,line width=0.8pt},
  sf/.style={draw=black!60,fill=black!7,line width=0.8pt},
  st/.style={draw=black!60,fill=black!3,line width=0.8pt},
  ss/.style={draw=black!60,fill=black!14,line width=0.8pt},
  ruler/.style={line width=0.6pt,{Latex[length=4pt,width=4pt]}-{Latex[length=4pt,width=4pt]}},
  depth/.style={line width=0.5pt,{Latex[length=2.6pt,width=2.6pt]}-{Latex[length=2.6pt,width=2.6pt]}},
  row/.style={anchor=west,align=left,text width=8.6cm,inner sep=0pt}]
\newcommand{\relatives}[2]{\hphantom{\textbf{#1\ \ }}(#2)}%
\newcommand{\obox}[8]{%
  \path[#1] (#4,#5+#7)--(#4+0.49*#8,#5+#7+0.344*#8)--(#4+#6+0.49*#8,#5+#7+0.344*#8)--(#4+#6,#5+#7)--cycle;
  \path[#2] (#4+#6,#5)--(#4+#6+0.49*#8,#5+0.344*#8)--(#4+#6+0.49*#8,#5+#7+0.344*#8)--(#4+#6,#5+#7)--cycle;
  \path[#3] (#4,#5) rectangle (#4+#6,#5+#7);}
\def\xo{0}\def\xt{7.5}
\def\rul{3.0}%
\def\S{4.25}%
\def\sm{1.06}%
\def\cl{1.06}%
\def\Lc{0.98}%
\def\ya{16.42}\def\yb{10.21}\def\yc{5.11}\def\yd{0}\def\yr{18.23}
\draw[black!40,line width=0.4pt,dash pattern=on 1.2pt off 1.8pt] (\xo,\yr)--(\xo,0) (\xo+\rul,\yr)--(\xo+\rul,0);
\draw[ruler] (\xo,\yr)--(\xo+\rul,\yr);
\node[anchor=south,inner sep=2.5pt] at (\xo+0.5*\rul,\yr) {$\Lambda^{-1}$};
\obox{wt}{ws}{wf}{\xo}{\ya}{\sm}{\sm}{\sm}
\node[row] at (\xt,\ya+0.55) {\textbf{(a)\ \ Small $T^4$: the femtouniverse}\\[2pt] Weak coupling at every scale:\\ Ba\l aban's condition holds.\\ No long distances, at fixed $N$.};
\obox{st}{ss}{sf}{\xo}{\yb}{\S}{\S}{\S}
\obox{wt}{ws}{wf}{\xo}{\yb}{\sm}{\sm}{\sm}
\node[anchor=west,inner sep=2.5pt] at (\xo+\sm+0.49*\sm,\yb+0.5*\sm) {$\ell_*$};
\node[font=\Huge,black!45] at (\xo+0.5*\S,\yb+0.52*\S) {\textbf{?}};
\node[row] at (\xt,\yb+0.672*\S) {\textbf{(b)\ \ Large $T^4$}\\[2pt] The flow stops at $\ell_*\ll\Lambda^{-1}$. The theory exists.\\ Long distances: open.};
\obox{st}{ss}{sf}{\xo}{\yc}{\S}{\S}{\Lc}
\obox{wt}{ws}{wf}{\xo}{\yc}{\cl}{\cl}{\Lc}
\node[anchor=west,inner sep=2.5pt] at (\xo+\cl+0.49*\Lc,\yc+0.5*\cl) {$L/\lambda$};
\draw[depth] (\xo+\S+0.10,\yc-0.10)--+(0.49*\Lc,0.344*\Lc);
\node[anchor=north west,inner sep=1pt] at (\xo+\S+0.16+0.245*\Lc,\yc-0.07+0.172*\Lc) {$L$};
\node[font=\Huge,black!45] at (\xo+0.5*\S,\yc+0.52*\S) {\textbf{?}};
\node[row] at (\xt,\yc+0.53*\S) {\textbf{(c)\ \ Small $S^1$ $\times$ large $T^3$:\\ \hphantom{(c)\ \ }thermal Yang--Mills theory}\\ \relatives{(c)}{thermal $\mathcal N=1$ SYM and QCD(adj)}\\[2pt] 0-form center $\Zzero$ broken.\\ Weak coupling ends at the length $L/\lambda$.\\ Long distances: three-dimensional,\\ strongly coupled; open.};
\obox{wt}{ws}{wf}{\xo}{\yd}{\S}{\S}{\Lc}
\draw[depth] (\xo+\S+0.10,\yd-0.10)--+(0.49*\Lc,0.344*\Lc);
\node[anchor=north west,inner sep=1pt] at (\xo+\S+0.16+0.245*\Lc,\yd-0.07+0.172*\Lc) {$L$};
\node[row] at (\xt,\yd+0.53*\S) {\textbf{(d)\ \ Small $S^1$ $\times$ large $T^3$:\\ \hphantom{(d)\ \ }quantum-deformed Yang--Mills theory}\\ \relatives{(d)}{$\mathcal N=1$ SYM and QCD(adj) with pbc}\\[2pt] 0-form center $\Zzero$ unbroken.\\ Weak coupling at every scale.\\ Long distances: mass gap and area law,\\ given stated hypotheses.};
\end{tikzpicture}
\caption{Four settings for a renormalization group at weak coupling, against one ruler: $\Lambda^{-1}$, the length at which the coupling on $\R^4$ becomes strong. Green marks weak coupling, and a question mark stands where no weak-coupling expansion reaches. (One direction is not drawn.) (a)~A box much smaller than the ruler~\cite{Bjorken1979,Luscher1983,vanBaal2000} meets the condition of Ba\l aban's theorem~\cite{Balaban1987,Balaban1989b}. (b)~The common limit of thermal and deformed Yang--Mills theory as the circle grows. That the theory exists is the assessment of the Yang--Mills Working Group~\cite{YMWG2026}. (c,\,d)~A small circle, of length $L$, the depth of the box. Where the zero-form center symmetry is broken~\cite{GPY1981,BorgsSeiler1983}, weak coupling ends at the magnetic length~\cite{Linde1980}; $\lambda$ is the 't~Hooft coupling at the scale of the circle. In parentheses, $\mathcal N=1$ super Yang--Mills theory (SYM) and QCD with light adjoint fermions: the thermal boundary condition puts them in (c), and the periodic one (pbc) in (d), without a deformation (\cref{sec:conclusions}). The result in (d) is for the deformed $SU(2)$ theory (\cref{res:su2main}). The takeaway: center stability, and not a small circle alone, carries weak coupling to long distances; (d) has the weak coupling of (a) and the long distances of (b).}
\label{fig:constructive}
\end{figure}

\paragraph{One theory on $\R^4$, two extensions to $\R^3\times S^1$.} Yang--Mills theory on $\R^4$ does not single out one theory on $\R^3\times S^1$. The local action is the same, but a circle admits closed paths that $\R^4$ does not have, and their weights must be specified. We consider two extensions. \emph{Thermal} Yang--Mills theory is Yang--Mills theory itself, on a circle whose length is the inverse temperature. \emph{Quantum-deformed} Yang--Mills theory, the deformed theory for short, gives the paths around the circle an additional weight, by a double-trace term in the holonomy~\cite{UY2008}.\footnote{Even without a deformation there can be two extensions. In QCD with several light adjoint fermions and Hamiltonian $H$, the traces $\Tr e^{-LH}$ and $\Tr(-1)^Fe^{-LH}$ differ only in the boundary condition of the fermions, and on $\R^4$ nothing is left of it. The first is thermal, and on a small circle its center breaks. In the second the center stays unbroken, already at one loop~\cite{Unsal2007,Unsal2009bion,KUY2007}.} On $\R^4$ nothing is left of this weight, and both are Yang--Mills theory (\cref{res:nothingleft}). At finite $L$ they share the ultraviolet, while their correlators differ. What matters is the zero-form center symmetry $\Zzero$, which multiplies the Polyakov loop around the circle by an $N$-th root of unity. On a large circle it is unbroken in both. On a small circle the two are opposite. In thermal Yang--Mills theory it is broken~\cite{GPY1981,BorgsSeiler1983}, and a phase transition separates this phase from that of $\R^4$. In deformed Yang--Mills theory it is unbroken, at one loop (\cref{res:window}, \cref{fig:constructive}c,d). Center stability is what the proof needs, and the deformation is how the theory provides it.

\paragraph{It looks three-dimensional, but it is four-dimensional.} What justifies the deformation? What it does at large $N$, and what it then leaves alone. At distances $L\ll|x|$ a theory on a small circle looks three-dimensional. With the center broken it is, as we shall see in a moment. With the center unbroken and $N$ large it only looks so. The eigenvalues of the holonomy are then spread evenly over the circle, and a gluon that connects two of them carries the angle between them, divided by $L$, as a momentum around the circle. As $N\to\infty$ these momenta fill the line: color supplies the momenta that a small circle lacks. This is the picture of Gross and Kitazawa~\cite{GrossKitazawa1982}. In it the planar perturbation theory of the small circle becomes that of $\R^4$, and with it the running of the coupling, averaged over the photons, at two loops as at one (\cref{sec:larger} and \cref{fig:threecouplings}). The loop equations say the same without perturbation theory. The deformation is a product of two loops that wind around the circle, each of the two vanishes when the center is unbroken, and at $N=\infty$ the term drops out. What remains for the loops that do not wind are the loop equations of $\R^4$~\cite{UY2008}. So the deformation keeps the center stable, and in these diagrams and equations it leaves no other trace.

At finite $N$, and for $SU(2)$ above all, this is our guide and not our argument. The four-dimensional running then ends at distances of order $NL/2\pi$ (and not $L/2\pi$, as in the thermal theory), and we rely on what holds for every $N$. The deformation leaves the ultraviolet and the theory on $\R^4$ unchanged, and the classical theory too, because it is of order $\hbar^0$: a \emph{quantum} deformation. That the small circle is connected to $\R^4$ without a phase transition is a conjecture (\cref{sec:whyYM}).

The same setup can also be built microscopically, from matter, static or dynamical. Static adjoint fermions, which we call defects, sit at points of space and are periodic around the circle, and integrated out they give this term (\cref{app:defects}). They do not move, and the coupling runs as before. Dynamical adjoint fermions, light and periodic, keep the center unbroken too, but they change the running and, when they are massless, the mechanism: the monopoles then have fermion zero modes, and magnetic bions generate the gap~\cite{Unsal2007,Unsal2009bion}. We expect the method of this paper to extend to QCD with adjoint fermions, and leave it to future work (\cref{sec:conclusions}).

We study the theory with the deformation: no fermions, and one explicit potential with one parameter. On $\R^3\times S^1$ it lets us address existence and the mass gap in a single framework.

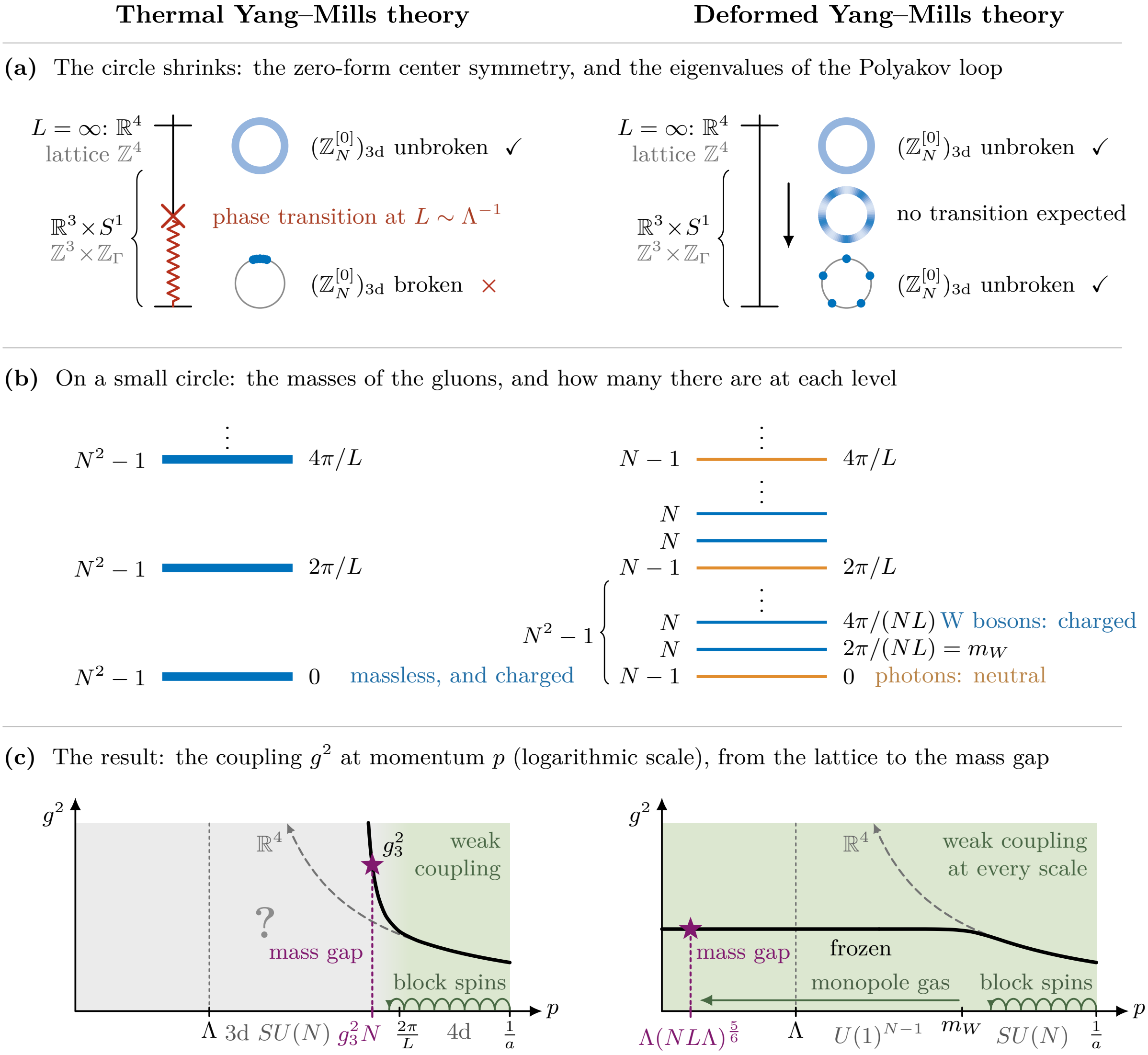
\begin{figure}[!t]
\centering
\begin{tikzpicture}[x=1cm,y=1cm,line join=round,line cap=round,
  lab/.style={font=\footnotesize,inner sep=1pt},
  hd/.style={font=\small\bfseries,anchor=base,inner sep=0pt},
  row/.style={font=\footnotesize,anchor=base west,inner sep=0pt},
  ax/.style={line width=0.7pt,black},
  tip/.style={-{Latex[length=5pt,width=4.5pt]}},
  cur/.style={line width=1.4pt,black},
  rfour/.style={line width=0.8pt,black!55,dash pattern=on 3pt off 2pt,-{Latex[length=4pt,width=3.6pt]}},
  charged/.style={line width=1.2pt,RoyalBlue,line cap=butt},
  many/.style={line width=3.4pt,RoyalBlue,line cap=butt},
  neutral/.style={line width=1.2pt,BurntOrange!90!black,line cap=butt},
  tool/.style={OliveGreen!65!black,line width=0.7pt},
  rule/.style={black!25,line width=0.4pt}]
\definecolor{weakgreen}{RGB}{220,231,208}\definecolor{outgrey}{RGB}{235,235,235}\definecolor{gapcol}{RGB}{128,24,110}
\def\rr{0.34}%
\def\sh{8.1}%
\def\H{2.6}%
\newcommand{\dotat}[3]{\fill[RoyalBlue] ($(#1,#2)+(#3:\rr cm)$) circle[radius=1.7pt];}
\newcommand{\smear}[2]{\draw[RoyalBlue!40,line width=3pt] (#1,#2) circle[radius=\rr cm];}
\newcommand{\settle}[2]{\foreach \i in {0,...,89}{%
  \pgfmathsetmacro{\d}{abs(mod(4*\i+18,72)-36)}%
  \pgfmathtruncatemacro{\c}{12+68*exp(-(36-\d)*(36-\d)/340)}%
  \draw[RoyalBlue!\c,line width=3pt,line cap=butt] ($(#1,#2)+({4*\i-2.6}:\rr cm)$) arc[start angle={4*\i-2.6},end angle={4*\i+2.6},radius=\rr cm];}}
\newcommand{\gapat}[2]{\draw[gapcol,line width=0.8pt,dash pattern=on 1.2pt off 1.6pt] (#1,0)--(#1,#2);
  \draw[gapcol,line width=0.8pt] (#1,0.06)--(#1,-0.08);
  \fill[gapcol] ($(#1,#2)+(90:0.17)$)--($(#1,#2)+(126:0.07)$)--($(#1,#2)+(162:0.17)$)--($(#1,#2)+(198:0.07)$)--($(#1,#2)+(234:0.17)$)--($(#1,#2)+(270:0.07)$)--($(#1,#2)+(306:0.17)$)--($(#1,#2)+(342:0.07)$)--($(#1,#2)+(18:0.17)$)--($(#1,#2)+(54:0.07)$)--cycle;}
\newcommand{\blocks}[1]{\foreach \k in {0,...,#1}{\draw[tool] (7-0.2082*\k,0.02) arc[start angle=0,end angle=180,x radius=0.1041,y radius=0.15];}
  \draw[tool,-{Latex[length=3.6pt,width=3.4pt]}] (7-0.2082*#1-0.1041,0.17) arc[start angle=90,end angle=178,x radius=0.1041,y radius=0.15];}
\node[hd] at (4.0,0.76) {Thermal Yang--Mills theory};
\node[hd] at (\sh+4.0,0.76) {Deformed Yang--Mills theory};
\draw[rule] (0,0.48)--(\sh+7.35,0.48);
\node[row] at (0,0.04) {\textbf{(a)}\ \ The circle shrinks: the zero-form center symmetry, and the eigenvalues of the Polyakov loop};
\foreach \X in {0,\sh}{
  \begin{scope}[shift={(\X,-0.66)}]
  \draw[ax] (2.1,0)--(2.6,0) (2.1,-2.5)--(2.6,-2.5);
  \node[lab,anchor=east] at (1.98,0) {$L=\infty$:\ $\R^4$};
  \node[lab,anchor=east,black!55] at (1.98,-0.36) {lattice $\Z^4$};
  \draw[decorate,decoration={brace,mirror,amplitude=4pt},line width=0.5pt] (1.92,-0.62)--(1.92,-2.5);
  \node[lab,anchor=east] at (1.73,-1.39) {$\R^3\!\times\!S^1$};
  \node[lab,anchor=east,black!55] at (1.73,-1.75) {$\Z^3\!\times\!\Z_\Gamma$};
  \smear{3.55}{-0.28}
  \node[lab,anchor=west] at (4.2,-0.28) {$\Zzero$ unbroken\ \ $\checkmark$};
  \draw[black!45,line width=0.6pt] (3.55,-2.18) circle[radius=\rr cm];
  \end{scope}}
\begin{scope}[shift={(0,-0.66)}]
\draw[ax] (2.35,0.14)--(2.35,-1.25);
\draw[line width=0.9pt,BrickRed,decorate,decoration={zigzag,segment length=4.2pt,amplitude=2.2pt}] (2.35,-1.32)--(2.35,-2.5);
\draw[line width=1.1pt,BrickRed] (2.20,-1.10)--(2.50,-1.40) (2.20,-1.40)--(2.50,-1.10);
\node[lab,anchor=west,BrickRed!90!black] at (2.85,-1.25) {phase transition at $L\sim\Lambda^{-1}$};
\foreach \a in {74,82,90,98,106}{\dotat{3.55}{-2.18}{\a}}
\node[lab,anchor=west] at (4.2,-2.18) {$\Zzero$ broken\ \ \textcolor{BrickRed}{\boldmath$\times$}};
\end{scope}
\begin{scope}[shift={(\sh,-0.66)}]
\draw[ax] (2.35,0.14)--(2.35,-2.5);
\draw[tip,line width=0.8pt] (2.75,-0.80)--(2.75,-1.70);
\settle{3.55}{-1.23}
\node[lab,anchor=west] at (4.2,-1.23) {no transition expected};
\foreach \a in {18,90,162,234,306}{\dotat{3.55}{-2.18}{\a}}
\node[lab,anchor=west] at (4.2,-2.18) {$\Zzero$ unbroken\ \ $\checkmark$};
\end{scope}
\draw[rule] (0,-3.73)--(\sh+7.35,-3.73);
\node[row] at (0,-4.25) {\textbf{(b)}\ \ On a small circle: the masses of the gluons, and how many there are at each level};
\def\u{1.5}%
\begin{scope}[shift={(0,-8.27)}]
\foreach \k/\m in {0/{$0$},1/{$2\pi/L$},2/{$4\pi/L$}}{\draw[many] (2.2,\k*\u)--(4.0,\k*\u);
  \node[lab,anchor=east] at (2.02,\k*\u) {$N^2-1$}; \node[lab,anchor=west] at (4.18,\k*\u) {\m};}
\node[lab] at (3.1,2*\u+0.40) {$\vdots$};
\node[lab,anchor=west,RoyalBlue!80!black] at (4.75,0) {massless, and charged};
\end{scope}
\begin{scope}[shift={(\sh-0.72,-8.27)}]
\foreach \k/\m in {0/{$0$},1/{$2\pi/L$},2/{$4\pi/L$}}{\draw[neutral] (2.2,\k*\u)--(4.0,\k*\u);
  \node[lab,anchor=east] at (2.02,\k*\u) {$N-1$}; \node[lab,anchor=west] at (4.18,\k*\u) {\m};}
\foreach \k in {0,1}{\foreach \j in {0.25,0.5}{\draw[charged] (2.2,{(\k+\j)*\u})--(4.0,{(\k+\j)*\u}); \node[lab,anchor=east] at (2.02,{(\k+\j)*\u}) {$N$};}
  \node[lab] at (3.1,{(\k+0.77)*\u}) {$\vdots$};}
\node[lab] at (3.1,2*\u+0.40) {$\vdots$};
\node[lab,anchor=west] at (4.18,0.25*\u) {$2\pi/(NL)=m_W$};
\node[lab,anchor=west] at (4.18,0.5*\u) {$4\pi/(NL)$};
\draw[decorate,decoration={brace,amplitude=3pt},line width=0.5pt] (0.98,-0.10)--(0.98,0.88*\u);
\node[lab,anchor=east] at (0.83,0.39*\u) {$N^2-1$};
\node[lab,anchor=west,BurntOrange!70!black] at (4.62,0) {photons: neutral};
\node[lab,anchor=west,RoyalBlue!80!black] at (5.52,0.5*\u) {W bosons: charged};
\end{scope}
\draw[rule] (0,-8.96)--(\sh+7.35,-8.96);
\node[row] at (0,-9.48) {\textbf{(c)}\ \ The result: the coupling $g^2$ at momentum $p$ (logarithmic scale), from the lattice to the mass gap};
\begin{scope}[shift={(0,-12.89)}]
\fill[outgrey] (1.0,0) rectangle (5.11,\H);
\shade[left color=outgrey,right color=weakgreen] (5.10,0) rectangle (5.61,\H);
\fill[weakgreen] (5.60,0) rectangle (7.0,\H);
\node[font=\LARGE,black!45] at (3.62,1.22) {\textbf{?}};
\node[lab,anchor=north east,align=right,OliveGreen!60!black] at (6.92,\H-0.08) {weak\\ coupling};
\end{scope}
\begin{scope}[shift={(\sh,-12.89)}]
\fill[weakgreen] (1.0,0) rectangle (7.0,\H);
\node[lab,anchor=north east,align=right,OliveGreen!60!black] at (6.92,\H-0.08) {weak coupling\\ at every scale};
\end{scope}
\foreach \X in {0,\sh}{
  \begin{scope}[shift={(\X,-12.89)}]
  \draw[black!55,line width=0.6pt,dash pattern=on 1pt off 1.6pt] (2.85,0)--(2.85,\H);
  \draw[rfour] plot[smooth] coordinates {(7.000,0.671) (6.748,0.715) (6.498,0.764) (6.248,0.820) (6.001,0.884) (5.757,0.958) (5.516,1.045) (5.282,1.145) (5.055,1.263) (4.840,1.400) (4.638,1.557) (4.455,1.735) (4.292,1.932) (4.149,2.143) (4.027,2.367) (3.921,2.600)};
  \draw[ax,tip] (1.0,0)--(1.0,\H+0.35);
  \draw[ax,tip] (1.0,0)--(7.45,0);
  \draw[ax] (2.85,0.05)--(2.85,-0.07) (7.0,0.05)--(7.0,-0.07);
  \node[lab,anchor=east] at (0.90,\H+0.12) {$g^2$};
  \node[lab,anchor=west] at (7.47,0) {$p$};
  \node[lab,anchor=north] at (2.85,-0.10) {$\Lambda$};
  \node[lab,anchor=north] at (7.0,-0.10) {$\frac1a$};
  \node[lab,anchor=east,black!60] at (3.92,2.34) {$\R^4$};
  \node[lab,OliveGreen!50!black] at (6.17,0.38) {block spins};
  \end{scope}}
\begin{scope}[shift={(0,-12.89)}]
\draw[ax] (5.477,0.05)--(5.477,-0.07);
\blocks{7}
\draw[cur] plot[smooth] coordinates {(5.047,2.600) (5.067,2.334) (5.094,2.070) (5.133,1.806) (5.194,1.547) (5.296,1.302) (5.472,1.104) (5.707,0.981) (5.960,0.897) (6.217,0.827) (6.476,0.768) (6.738,0.716) (7.000,0.671)};
\node[lab,anchor=west] at (5.20,2.30) {$g_3^2$};
\gapat{5.101}{2.018}
\node[lab,anchor=east,gapcol] at (5.02,0.76) {mass gap};
\node[lab,anchor=north west] at (5.36,-0.10) {$\frac{2\pi}{L}$};
\node[lab,anchor=north east,gapcol] at (5.27,-0.10) {$g_3^2N$};
\node[lab,anchor=north,black!65] at (3.80,-0.12) {$3$d $SU(N)$};
\node[lab,anchor=north,black!65] at (6.3,-0.12) {$4$d};
\end{scope}
\begin{scope}[shift={(\sh,-12.89)}]
\draw[ax] (5.147,0.05)--(5.147,-0.07);
\blocks{6}
\draw[tool,tip] (5.10,0.15)--(1.52,0.15);
\node[lab,OliveGreen!50!black] at (4.02,0.38) {monopole gas};
\draw[cur] (1.0,1.133)--(4.0,1.133);
\draw[cur] plot[smooth] coordinates {(4.000,1.133) (4.255,1.133) (4.509,1.133) (4.764,1.132) (5.018,1.125) (5.271,1.097) (5.518,1.034) (5.760,0.956) (6.004,0.883) (6.251,0.819) (6.499,0.763) (6.749,0.714) (7.000,0.671)};
\node[lab,anchor=north] at (3.75,1.03) {frozen};
\gapat{1.396}{1.133}
\node[lab,anchor=west,gapcol] at (1.43,0.76) {mass gap};
\node[lab,anchor=north] at (5.147,-0.10) {$m_W$};
\node[lab,anchor=north,gapcol] at (1.396,-0.10) {$\Lambda(NL\Lambda)^{\frac56}$};
\node[lab,anchor=north,black!65] at (4.00,-0.12) {$U(1)^{N-1}$};
\node[lab,anchor=north,black!65] at (6.12,-0.12) {$SU(N)\vphantom{U(1)^{N-1}}$};
\end{scope}
\end{tikzpicture}
\vspace{-3mm}
\caption{Why weak coupling reaches the mass gap in one theory and not in the other. (a)~The eigenvalues of the Polyakov loop on a small circle (a sketch): at one point where the zero-form center is broken, equally spaced where it is unbroken. On a large circle they fluctuate over the whole ring. The lattices are in gray. (b)~So the gluons have different masses (charged levels in blue, neutral ones in orange; the numbers count color components). On the left charged gluons stay massless. On the right the W bosons start at $m_W=2\pi/(NL)$, and below them there are only neutral photons. (c)~So the coupling runs differently (one loop, $SU(3)$, $L\Lambda=a/L=10^{-3}$; dashed, on $\R^4$). The steps are Ba\l aban's block spins. On the left they end at strong coupling, before the gap. On the right they end at the W bosons, and a monopole gas covers the rest, down to the gap. The takeaway: only charged fields make a coupling run.}
\label{fig:twocircles}
\end{figure}

\paragraph{Why weak coupling reaches the mass gap.} \Cref{fig:constructive} shows how far weak coupling goes, and \cref{fig:twocircles} shows why. What makes a coupling run? Charged fields that are lighter than the momentum at which one looks, and in Yang--Mills theory these are the gluons themselves. So the question is which gluons stay light on a small circle, and the center decides it. With $\Zzero$ broken the eigenvalues of the Polyakov loop lie at one point, and $N^2-1$ gluons stay massless. The theory beyond the circle is three-dimensional Yang--Mills theory. Its coupling $g_3^2=g^2/L$ has the dimension of a mass, so its effect grows in proportion to the distance. It is strong at the magnetic length $1/(g_3^2N)=L/\lambda$, with $\lambda=g^2N$ the 't~Hooft coupling at the scale of the circle~\cite{Linde1980}, and this is where a mass gap is expected to form. With $\Zzero$ unbroken the eigenvalues are equally spaced, and a gluon that connects two of them has a mass, the angle between them divided by $L$. These gluons are the W bosons, and the lightest have the mass $m_W=2\pi/(NL)$. Only the $N-1$ photons are massless, and they are neutral. So below $m_W$ nothing is left that could make the coupling run, and it stops while it is still small (\cref{fig:twocircles}c, \cref{res:running}).\footnote{Both halves of this picture are well known, each in its own community. In thermal field theory the coupling becomes strong at the magnetic scale~\cite{Linde1980}, and in supersymmetric gauge theory a Higgs field stops the running~\cite{SW1994,Argyres2000}, as the holonomy does on a small circle~\cite[Fig.~1]{Unsal2009bion}. They already stand side by side in the slides of a talk by Argyres~\cite{ArgyresTalk2012}.} The gap forms much farther down, at $p\sim\Lambda\,(NL\Lambda)^{5/6}$. (This is $m_W\,e^{-S_0/2}$, where $S_0=8\pi^2/(g^2N)$ is the action of a monopole; slower factors are left out. The exponent is $\frac56=\frac12\cdot\frac{11}3-1$, and the $\frac{11}3$ in it is that of four dimensions.) On the way the momentum passes $\Lambda$, where the coupling on $\R^4$ is strong. Here nothing happens at $\Lambda$, and at the gap the coupling is as small as at $m_W$.

\paragraph{One correlator, three regimes.} The same can be seen in one correlator. Take $\tr F^2=\tr F_{\mu\nu}F_{\mu\nu}$, normalized so that the action is $\frac1{2g^2}\int\tr F^2$, at two points at a distance $r$ along a long direction. On $\R^4$ perturbation theory gives the correlator at short distances, and only simulations give it at long ones. On a small circle with unbroken center we can write it down at every distance, to leading order. For fixed $N$, and up to numbers that are in \cref{sec:matching},
\begin{align}
\big\langle\tr F^2(r)\,\tr F^2(0)\big\rangle_c\sim\left\{
\begin{aligned}
&\frac{g^4(r)}{r^8}, &\;& a\ll r\ll L, &\;\;& \text{gluons, four dimensions},\\[1mm]
&\frac{g^4}{L^2r^6}, && NL\ll r\ll m_1^{-1}, && \text{photons, three dimensions},\\[1mm]
&\frac{m_1^4}{L^2r^2}\,e^{-2m_1r}, && r\gg m_1^{-1}, && \text{a gas of monopoles}.
\end{aligned}\right.
\tag{$\star$}\label{eq:regimes}
\end{align}
Here $g(r)$ is the running coupling at the distance $r$, $g$ is the frozen one, and $m_1$ is the gap, the mass of the lightest dual photon. The first two lines are perturbation theory. The third is the leading semiclassical answer. The distance $\Lambda^{-1}$ lies in the middle of the second line, and nothing marks it.

No finite number of monopoles gives the third line. An expansion in their number goes in powers of $(m_1r)^2$, because $m_1^2$ is proportional to their density. So one monopole is a tiny correction to the second line, but it grows with the distance, and at $r\sim m_1^{-1}$ every number of them counts. Only the sum over all of them is an exponential. Its rate is $2m_1$ because the operator creates dual photons in pairs. For $SU(2)$, exponential decay is the content of our conditional theorem (\cref{res:su2main}), there for the observables of a block field and with bounds on the rate.

\paragraph{Why it can be solved.} A coupling that is small at every scale is the one condition of Ba\l aban's main theorem. So in the deformed theory the program can be pushed to the distances at which the gap forms, and in a thermodynamic limit. Ba\l aban's theorem is about a torus with four equal sides. Here three directions become infinite, and the fourth stays a circle of fixed size, so a gap that is uniform in the volume is a real question. From the lattice spacing to the scale of the circle the analysis is Ba\l aban's. Its steps are local, and they feel the circle only when the blocks reach its size. (That they can be carried out on a torus with one short side is a hypothesis here, $\mathrm H_{\rm UV}$ of \cref{sec:hypotheses}.) Beyond this scale the theory is a dilute gas of monopoles, as in Polyakov's model~\cite{Polyakov1975,Polyakov1977}, treated by the methods of Brydges and Federbush~\cite{Brydges1978,BrydgesFederbush1980} and of G\"opfert and Mack~\cite{GM1982}. The frozen coupling does not make the gap. The monopoles do, and the small coupling makes them rare, so that their effect can be computed.

\paragraph{What is proved, and what is not.} At leading order the theory beyond the scale of the circle is a gas of monopoles, and four dimensions decide everything about it: its charges, its fugacity and the stiffness of its dual photon. For the gas with these data the area law and the gap are theorems in infinite volume, for every $N$ and with the leading constants, the gap on cells that hold many monopoles (\cref{res:arealaw,res:decay}). They do not cover what comes beyond leading order: small further terms in the action, and monopole cores whose weights we know only between two bounds. For the four-dimensional theory itself, on a small circle and with gauge group $SU(2)$, we reduce the gap and the area law to four hypotheses, all at weak coupling (\cref{res:su2main}). One of them is the ultraviolet step, from the lattice spacing to a fraction of the circle. We take it over from Ba\l aban's program, and it stays a hypothesis because we need it on a torus with one short side, and with a bound on large fields that keeps their classical action (\cref{res:HUV}). The other three say that the W bosons can be integrated out, how often a magnetic charge occurs, and that the charges screen, as in Debye's plasma. Bounds and continuum limits in a finite box do carry over from Yang--Mills theory to the deformed theory, by an elementary argument (\cref{res:existence}). Our theory is not on $\R^4$, and nothing here is a claim on the problem as posed. Confinement is not part of that problem; Jaffe and Witten list it among the natural extensions. Here one mechanism gives both, and we treat the gap and the area law together.

\paragraph{And $\R^4$?} That no phase transition intervenes as the circle grows is our \cref{res:continuity}, and nothing that we prove rests on it. If it holds, the small circle is ``another path to YM$_4$'', as Douglas puts it in a recent review of the Yang--Mills problem~\cite{Douglas2026}. The passage refers to QCD with adjoint fermions~\cite{KUY2007,Unsal2007,Unsal2009bion}, and deformed Yang--Mills theory belongs to the same program.

\paragraph{The two parts of the center symmetry.} Confinement is a well-defined question because of the four-dimensional one-form center symmetry $\Zfour$, which goes back to 't~Hooft~\cite{tHooft1978} (for a review see~\cite{Greensite2003}). In today's language it is a higher-form symmetry~\cite{GKSW2015,GKKS2017}. It acts on Wilson loops: an area law signals that it is unbroken. On $\R^3\times S^1_L$ it splits,
\begin{equation}
\Zfour\;\longrightarrow\;\Zzero\times\Zone,
\label{eq:center-split}
\end{equation}
into the zero-form symmetry of the Polyakov loop, which we have just met, and a one-form symmetry, which acts on the Wilson loops in $\R^3$. (The subscript is the dimension of the space in which the symmetry acts.) The two do different work, and we keep them apart. The zero-form part $\Zzero$ belongs to the circle. It decides which holonomy the vacuum chooses, it is what volume independence at large $N$ needs, and it permutes the $N$ monopoles. The one-form part $\Zone$ belongs to the three long directions. It is the symmetry of confinement in $\R^3$: the area law says that it is unbroken. Both are exact on the lattice, at every lattice spacing and with the deformation included (\cref{res:measure}). Whether they are unbroken is a question about the vacuum, and it has to be answered for each of them.

Both must stay unbroken if the small circle is to be continuously connected to $\R^4$. On the small circle of thermal Yang--Mills theory only $\Zone$ is expected to do so. The Wilson loops in $\R^3$ then have the area law of a three-dimensional theory, and yet the phase is not that of $\R^4$ (\cref{sec:constructive}). When we say that the center is stable, broken or unbroken, that a holonomy is center-symmetric, or that an operator carries center charge, we mean the zero-form part.

\paragraph{The lattice, and our goals.} We put the theory on a lattice fine enough that the circle is many lattice spacings long,
\begin{equation}
\R^3\times S^1_L\;\longleftarrow\;\Z^3_{\Gamma\Nbox}\times\Z_\Gamma,\qquad L=\Gamma a\ \text{fixed},\quad\Gamma\to\infty,\quad\text{then }\Nbox\to\infty,
\label{eq:lattice-setup}
\end{equation}
so that the lattice spacing $a$ is separated from the circle size $L$.\footnote{On the infinite lattice $\Z^3\times\Z_\Gamma$ of the title the volume is taken to infinity first, $\Nbox\to\infty$ at fixed $\Gamma$, that is at finite lattice spacing, and the continuum limit afterwards. We take the limits in the order of \eqref{eq:lattice-setup}. Limit points exist in either order (\cref{res:existence}), and the ultraviolet hypothesis is uniform in $\Gamma$ and $\Nbox$ (\cref{res:HUV}).} The bare coupling is not a free parameter. It is tuned to zero with the lattice spacing, as asymptotic freedom demands~\cite{GrossWilczek1973,Politzer1973}:
\begin{align}
g^2(a)=\frac{8\pi^2}{\frac{11N}{3}\log\frac{1}{a\Lambda}+\frac{17N}{11}\log\log\frac{1}{(a\Lambda)^2}+o(1)}\ \longrightarrow\ 0\qquad\text{as }a\to0,
\tag{\ref*{eq:lattice-setup}$'$}\label{eq:bare}
\end{align}
with the strong scale $\Lambda$ held fixed. (Both terms are universal. Another lattice action, or another definition of the coupling, only changes the value of $\Lambda$, by a constant factor.) So we take the continuum limit at weak bare coupling, $\beta=2N/g^2(a)\to\infty$ in the language of simulations. At leading order \eqref{eq:bare} says that $\frac{1}{g^2(a)}=\frac{1}{g^2(L)}+\frac{11N}{24\pi^2}\log\Gamma$, where the coupling at the scale of the circle, $g^2(L)\ll1$, stays fixed as $\Gamma\to\infty$. This is the opposite of Wilson's strong-coupling lattice, where the bare coupling is large. Confinement and a mass gap are theorems there~\cite{Wilson1974,OS1978}, but the correlation length is of the order of the lattice spacing, and there is no continuum limit.

In this setting we pursue three goals. The first is to say precisely in what sense the deformed theory is Yang--Mills theory: through the loop equations at $N=\infty$ and fixed $L$, through the ultraviolet at every $N$, where the beta function has the same $b_0=\frac{11}{3}N$, and through adiabatic continuity in the plane of the deformation parameter and the circle size. The second is to show that a mass gap and a string tension can both be finite and nonzero. In three-dimensional compact QED, G\"opfert and Mack proved that they cannot: no continuum limit keeps both~\cite{GM1982}. In our theory this obstruction does not arise, because the gas of monopoles starts at the scale of the circle and not at the lattice spacing. At leading order both are finite and nonzero, and both carry the monopole exponent. The four-dimensional theory gives the monopoles their fugacity, and we compute that it is proportional to $\Lambda^{b_0/N}$ (\cref{sec:fugacity}). The third is to find what has to be proved in order to carry Ba\l aban's renormalization group to long distances. We state it as explicit hypotheses, and we prove the parts that carry over from $\R^4$, together with a sharp lower bound on the action of a magnetic charge (\cref{sec:status}). Every theorem names its hypotheses, and every open input is stated with what would close it.

\subsection{A quantum deformation: order \texorpdfstring{$\hbar^0$}{\unichar{"0127}\textzerosuperior}, classical theory unchanged}\label{sec:qdef}

The deformation does not change the classical theory. The Yang--Mills action is of order $1/g^2$, and $g^2$ plays the role of $\hbar$; the deformation carries no such factor. It is of order $\hbar^0$, a \emph{quantum} deformation. The classical theory, its vacua and its finite-action solutions are those of Yang--Mills theory, and the deformation enters at the order of a one-loop effect, which is exactly where the potential that it has to undo is generated. Deformations of this kind are familiar from quantum mechanics~\cite{BDSSU2015}. The full form of our deformation, a potential for the holonomy around the circle with one parameter $\kappa$, is given in \cref{sec:lattice}. It is $-\kappa$ times the one-loop potential of the gluons. At $\kappa=1$ it removes the one-loop potential, and what is left begins at two loops, at order $g^2$. At $\kappa=2$ it turns the one-loop potential upside down, and at weak coupling the higher loops are a small correction (\cref{sec:oneloop}). It is also local, in the sense that matters here. In four dimensions it is a deformation by line operators, the Polyakov loops. But every statement of this paper refers to the three long directions, and seen from there it is a local potential for an adjoint scalar field, the holonomy, as local as the Higgs potential of the Georgi--Glashow model in three dimensions. The theory is a relative of that model, with a Higgs field that takes values in the group and not in the algebra (\cref{sec:lattice}). It is completed in the ultraviolet by four-dimensional Yang--Mills theory, and its tower of W bosons reproduces the running of the four-dimensional coupling (\cref{app:running}).

The deformation respects every symmetry of Yang--Mills theory on the circle, at every $\theta$. So the 't~Hooft anomalies are the same too, also the one at $\theta=\pi$, between time reversal and the center symmetry~\cite{GKKS2017}. In the language of Seiberg the two theories belong to one deformation class~\cite{Seiberg2019,WangWanYou2022}. Inside a class there can be phase transitions, and at small $L$ there is one, near $\kappa=1$ (\cref{res:window}). That none separates the deformed theory at small $L$ from Yang--Mills theory on $\R^4$ is a stronger statement, and it is our \cref{res:continuity}. The theory of~\cite{UY2008} is known as center-stabilized, or deformed, Yang--Mills theory; we add the word quantum to say at which order the deformation acts.\footnote{The name has no relation to the $q$-deformed Yang--Mills theory in two dimensions.} What it buys is equally explicit. Both symmetries of \eqref{eq:center-split} are realized as on $\R^4$ (\cref{sec:remains} says how much of this is proved), the coupling never becomes strong, and the measure stays positive at every lattice spacing, for $\theta=0$.

\subsection{Why this is Yang--Mills theory: loop equations, beta function, adiabatic continuity}\label{sec:whyYM}

A deformed theory invites the question of what it has to do with the undeformed one. On $\R^4$ the answer is short: as the circle grows nothing of the deformation is left, for every $N$ (\cref{res:nothingleft}). About the circle we give three answers (\cref{sec:why}). In 't~Hooft's limit, $N\to\infty$ at fixed $L$, the Wilson loops of the deformed theory on $\Z^3\times\Z_\Gamma$ satisfy the loop equations of Yang--Mills theory on $\Z^4$, provided the zero-form center symmetry $\Zzero$ is unbroken and expectation values factorize. This is large-$N$ volume independence~\cite{EguchiKawai1982}, the purpose for which the deformation was introduced. We write the argument of~\cite{UY2008}, which uses the Makeenko--Migdal equations~\cite{MakeenkoMigdal1979}, as a theorem on the fine lattice (\cref{res:loopeq}). It is a statement about equations: they fix their solution when the bare coupling is strong, and elsewhere, also in our continuum limit, they have to be supplemented by inequalities (\cref{sec:loopeq}). Such equations have recently come back into use, in the bootstrap~\cite{AndersonKruczenski2017,KazakovZheng2022} and in probability~\cite{Chatterjee2019,ShenSmithZhu2022,CaoParkSheffield2023}. The rest of the paper is about finite $N$, and the large-$N$ limit of its abelian regime is a different one (\cref{sec:larger}). In the ultraviolet the deformed theory is Yang--Mills theory at every $N$, with the same beta function, because the deformation is soft. And at finite $N$ the phase diagram in the $(\kappa,L)$ plane is computable at small $L$. There, at one loop, the zero-form center symmetry is broken for $\kappa<1$ and unbroken for $\kappa>1$, for every $N$ and uniformly as $a\to0$ (\cref{res:window}). At large $L$ the deformation is a bounded perturbation that switches itself off as $L^{-4}$. At $\kappa>1$ there is no known gauge-invariant order parameter that distinguishes small $L$ from large $L$; that there is none, and that for $\kappa$ large enough nothing happens in between, is \cref{res:continuity}. This is the adiabatic continuity of~\cite{UY2008}, and lattice simulations support it~\cite{BonatiCardinaliDElia2018,BonatiCDM2019,AthenodorouCardinaliDElia2021}.

\subsection{Rigorizing Polyakov in lattice QED\texorpdfstring{$_3$}{\textthreeinferior}, and the G\"opfert--Mack puzzle}\label{sec:GMpuzzle}

Let us recall the mechanism. Polyakov showed in 1975--77 that three-dimensional gauge theories with a compact $U(1)$ confine because their magnetic monopoles are instantons~\cite{Polyakov1975,Polyakov1977}. These papers treat two models: compact QED$_3$, and the Georgi--Glashow model, $SU(2)$ broken to $U(1)$ by a Higgs field in the adjoint representation. A dilute plasma of monopoles screens the magnetic Coulomb interaction, the dual photon acquires a mass, and Wilson loops obey an area law. For compact QED$_3$, in the Villain form, G\"opfert and Mack turned this into a theorem at all couplings~\cite{GM1982}, building on the exact duality with a Coulomb gas~\cite{BMK1977} and on the work of Brydges and Federbush on Debye screening~\cite{Brydges1978,BrydgesFederbush1980}, and their work is rightly read as the rigorous form of Polyakov's mechanism. The word confinement has two senses here (\cref{sec:effective}). In three dimensions the Coulomb potential is a logarithm, so the energy of two static charges grows with their distance even without monopoles. This is confinement in the symmetry sense: the electric one-form symmetry is unbroken, but there is no string tension and no gap. The content of Polyakov's mechanism, and of the theorem of G\"opfert and Mack, is confinement in the string sense, an area law: the monopoles turn the logarithm into a linear potential and open a gap.

The paper of G\"opfert and Mack also contains a remark that should give a physicist pause: in the continuum limit in which the mass gap $m_D$ is held fixed, the string tension in units of $m_D^2$ goes to infinity; and if instead the string tension is held fixed, the mass gap goes to zero. There is no limit of compact QED$_3$ in which both stay finite and nonzero, unlike in Yang--Mills theory, where both are expected to be set by the single scale $\Lambda$.

Two formulas show why. Consider lattice QED$_3$ in the Villain form, on a cubic lattice of spacing $a$ with electric coupling $g_3^2$, of dimension of mass. The Debye mass and the string tension are~\cite{GM1982}
\begin{equation}\label{eq:mDGM}
a^2m_D^2=\frac{8\pi^2}{g_3^2a}\,\exp\Big(-\frac{2\pi^2\,v(0)}{g_3^2a}\Big),\qquad\qquad T\simeq\frac2{\pi^2}\,g_3^2\,m_D .
\end{equation}
Here $v(0)=0.2527\ldots$ is the lattice Coulomb potential at the origin, and the exponent is the Coulomb self-energy of a point monopole. The tension is written in the classical approximation, as the action per unit area of a kink of the dual photon. (What is proved, and in which conventions, we say in \cref{sec:matching}.) To keep $m_D$ fixed as $a\to0$, $1/(g_3^2a)$ may grow only logarithmically. So $g_3^2$ goes to infinity in units of $m_D$, and $T/m_D^2\simeq\frac2{\pi^2}\,g_3^2/m_D$ goes with it. The reason is structural. It is the lattice spacing that makes a monopole cost something, and sending it to zero at fixed gap forces the coupling to blow up. In the theory of this paper the action of a monopole comes from four dimensions and not from the lattice spacing, and the gap and the tension both stay finite.

\begin{figure}[t]
\centering
\begin{tikzpicture}[x=1cm,y=1cm]
\node[font=\small\bfseries,anchor=west,inner sep=0pt] at (0,1.45) {(a)};
\draw[-{Latex},thick] (0,0) -- (14.2,0) node[below right] {\small length};
\foreach \x/\l in {0/$0$, 4.2/$L$, 13.0/$m_k^{-1}$}{
  \draw[thick] (\x,-0.12)--(\x,0.12);
  \node[below] at (\x,-0.15) {\small \l};}
\draw[black!60,line width=1.2pt] (1.2,-0.14)--(1.2,0.14);
\node[below] at (1.2,-0.15) {\small $a$};
\draw[BrickRed!85!black,line width=1.6pt] (7.0,-0.14)--(7.0,0.14);
\node[below] at (7.0,-0.15) {\small $\tfrac{NL}{2\pi}$};
\node[above,font=\footnotesize] at (7.0,0.15) {matching scale};
\draw[decorate,decoration={brace,amplitude=5pt}] (1.2,0.75)--(7.0,0.75) node[midway,above=5pt,font=\footnotesize] {$SU(N)$, asymptotically free};
\draw[decorate,decoration={brace,amplitude=5pt}] (7.0,0.75)--(13.0,0.75) node[midway,above=5pt,font=\footnotesize] {$U(1)^{N-1}$ and affine monopoles};
\draw[-{Latex},black!60,thick] (1.2,-0.78) -- (0.15,-0.78);
\node[black!70,font=\footnotesize] at (1.0,-1.13) {$a\to0$, $g^2(a)\to0$};
\node[font=\small\bfseries,anchor=west,inner sep=0pt] at (0,-2.2) {(b)};
\begin{scope}[shift={(1.6,-7.0)}]
\def\f{0.153}\def\c{1.224}\def\W{4.896}
\draw[gray!45,line width=0.25pt,step=\f] (0,0) grid (\W+0.002,\W+0.002);
\fill[MidnightBlue,opacity=0.28] (1*\c,2*\c) rectangle (2*\c,3*\c);
\fill[BrickRed,opacity=0.28] (3*\c,3*\c) rectangle (4*\c,4*\c);
\fill[MidnightBlue,opacity=0.28] (2*\c,0) rectangle (3*\c,1*\c);
\fill[OliveGreen,opacity=0.30] (3*\c,0) rectangle (4*\c,1*\c);
\draw[BrickRed!85!black,line width=1.6pt,step=\c] (0,0) grid (\W+0.002,\W+0.002);
\draw[BrickRed!85!black,line width=1.6pt] (0,0) rectangle (\W,\W);
\node[font=\small,MidnightBlue!80!black] at (1.5*\c,2.5*\c) {$\alpha_1$};
\node[font=\small,BrickRed!80!black] at (3.5*\c,3.5*\c) {$\alpha_N$};
\node[font=\small,MidnightBlue!80!black] at (2.5*\c,0.5*\c) {$\alpha_1$};
\node[font=\small,OliveGreen!60!black] at (3.5*\c,0.5*\c) {$\alpha_2$};
\draw[decorate,decoration={brace,amplitude=4pt,mirror},thick] (2*\c+0.05,-0.12)--(4*\c-0.05,-0.12) node[midway,below=4pt,font=\footnotesize] {$e_1-e_3$};
\draw[{Latex}-{Latex},thick,BrickRed!85!black] (\W+0.28,3*\c) -- (\W+0.28,4*\c) node[midway,right,black] {\small $\sim NL$};
\draw[black!60,line width=1.2pt] (\W+0.22,2.601)--(\W+0.34,2.601) (\W+0.22,2.754)--(\W+0.34,2.754);
\node[anchor=west] at (\W+0.34,2.68) {\small $a$};
\node[align=left,font=\footnotesize,text width=7.0cm,anchor=north west] at (\W+1.7,\W+0.08) {%
\textcolor{black!60}{thin grid}: the lattice, spacing $a$; $SU(N)$, weakly coupled.\\[3pt]
\textcolor{BrickRed!85!black}{thick grid}: the matching scale $\sim NL$ set by the holonomy. Beyond it, a $U(1)^{N-1}$ theory.\\[3pt]
\textcolor{MidnightBlue}{blue} and \textcolor{OliveGreen!70!black}{green cells}: monopole-instantons $\alpha_1$, $\alpha_2$; each core sits in one coarse cell.\\[3pt]
\textcolor{BrickRed}{red cell}: the Kaluza--Klein monopole $\alpha_N$, same size, and same weight by the zero-form center symmetry.\\[3pt]
bracketed pair: the charge $e_1-e_3=\alpha_1+\alpha_2$ is two affine monopoles, not one object.};
\end{scope}
\end{tikzpicture}
\caption{The scales of the problem. (a) Between $a$ and the matching scale $NL/2\pi$ the theory is a weakly coupled $SU(N)$ gauge theory; there the holonomy breaks $SU(N)\to U(1)^{N-1}$ and the coupling stops running. (b) The same two scales as lattices, after Fig.~1 of the author's earlier notes on center-stabilized lattice gauge theory~\cite{UnsalLatticeNotes}; one direction is suppressed. The fine lattice (spacing $a$) is where the theory is defined; the coarse lattice (spacing $\sim NL$) is where it abelianizes. Monopole-instantons are objects of the coarse lattice: each core sits in a coarse cell, the Kaluza--Klein one (red) exactly like the others (\cref{res:affine}), and a non-affine charge is a composite of affine ones. The continuum limit moves only $a$, toward $0$, so only the thin grid gets finer: the abelian theory starts at a fixed scale, and none of its quantities is sent to a limit, unlike in the compact QED$_3$ of G\"opfert and Mack, whose abelian theory starts at the lattice spacing itself.}
\label{fig:scales}
\end{figure}
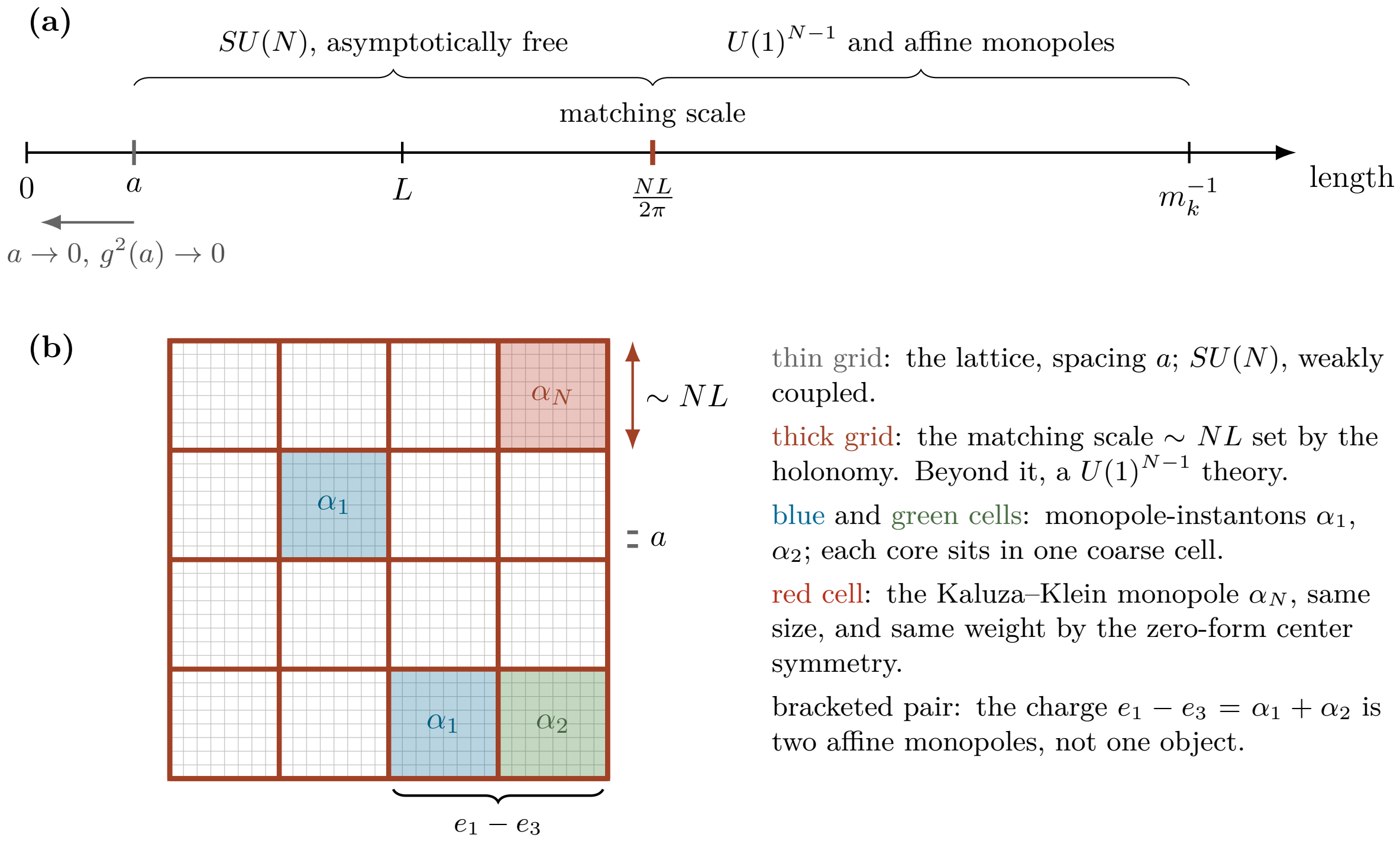

\subsection{Why the puzzle does not arise on \texorpdfstring{$\Z^3\times\Z_\Gamma$}{Z\textthreesuperior\ \texttimes\ Z\_\unichar{"0393}}}\label{sec:nopuzzle}

Four-dimensional deformed Yang--Mills theory on $\R^3\times S^1_L$, or on $\Z^3\times\Z_\Gamma$, with an unbroken center is a different story, as has been understood since 2007~\cite{UY2008,KUY2007,Unsal2007}. Its long-distance physics shares Polyakov's mechanism, but with two additions that change its character, an exact zero-form center symmetry $\Zzero$ and an affine root system of monopoles, neither of which has a counterpart in compact QED$_3$. If $\Zzero$ is unbroken on a small circle, as it is at one loop with the double-trace deformation~\cite{UY2008} or with periodic adjoint fermions~\cite{KUY2007,Unsal2007}, the holonomy breaks $SU(N)\to U(1)^{N-1}$ at the scale $m_W=2\pi/(NL)$, and the infrared is a dilute gas of $N$ types of monopole-instantons whose magnetic charges are the affine simple roots, the $N$-th being the Kaluza--Klein monopole~\cite{LeeYi1998,KvB1998}. In the deformed theory the dual photons get masses $m_k\propto e^{-S_0/2}\sin(\pi k/N)$, with $S_0=8\pi^2/(g^2N)$.

And confinement? In this theory it is a statement about an exact symmetry. The abelianized Cartan theory has an emergent $\big[U(1)^{N-1}\big]^{[1]}$ electric one-form symmetry, and in three dimensions its being unbroken is automatic, since a continuous one-form symmetry cannot break there~\cite{GKSW2015}. The W bosons carry electric charges in the root lattice and break it explicitly to the exact $\Zone$. A discrete one-form symmetry can break in three dimensions, as it does in the deconfined phase of $\Z_N$ lattice gauge theory, so whether $\Zone$ is unbroken is a real question. The area law for Wilson loops of nonzero $N$-ality is the statement that it is unbroken, and this is what the monopoles do. For the gas that they form at leading order we prove the area law for every $N$ (\cref{res:arealaw}), and for the four-dimensional $SU(2)$ theory we prove it given the inputs of \cref{res:su2main}.

\begin{figure}[t]
\centering
\includegraphics[width=0.9\textwidth]{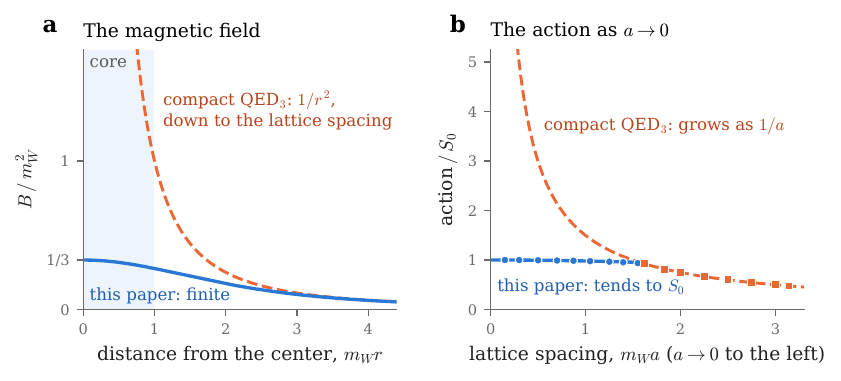}
\caption{Two monopoles of the same magnetic charge: that of compact QED$_3$, the model of G\"opfert and Mack (dashed), and ours (solid). (a)~The magnetic field. The first is the Coulomb field, $1/r^2$, down to the lattice spacing. In the core of the second (shaded) the W bosons take over, and the field, $1/r^2-m_W^2/\sinh^2(m_Wr)$, is finite at the center. (b)~The action at the same coupling, as $a\to0$ at fixed $L$: a Coulomb self-energy that grows as $1/a$, and an action that tends to $S_0=8\pi^2/(g^2N)$. The points are minima of the lattice action (\cref{res:Slat}); only on very coarse lattices, $m_Wa>1.62$, is the point monopole the cheaper one. The takeaway: the monopole of compact QED$_3$ is made of a few large fields, and ours of many small ones that add up to a finite action.}
\label{fig:monopole}
\end{figure}

For the puzzle the crucial difference is where the ultraviolet of the abelian theory lies (\cref{fig:scales}). In compact QED$_3$ it is the lattice spacing, and a continuum limit sends it to zero. Here it is the matching scale $NL$, below which the theory is four-dimensional and non-abelian, just as the abelian theory on the Coulomb branch of Seiberg--Witten theory\footnote{Seiberg and Witten found the exact low-energy solution of $\mathcal N=2$ supersymmetric Yang--Mills theory, for $SU(2)$, from holomorphy and electric-magnetic duality~\cite{SW1994}. Nekrasov derived it from the sum over instantons~\cite{Nekrasov2003}, and proofs were given in~\cite{NakajimaYoshioka2005,NekrasovOkounkov2006}.} is the low-energy limit of a non-abelian one.\footnote{Polyakov's second model, the Georgi--Glashow model, shares this feature: its abelian theory starts at the W-boson mass set by the Higgs field, and the puzzle does not arise there either. The two theories are compared in \cref{sec:lattice}: there the Higgs field takes values in the Lie algebra, and here, as the holonomy, in the group.} A monopole-instanton has a core of size $m_W^{-1}=NL/2\pi$, set by the holonomy, not by the lattice (\cref{fig:scales}b). Its action is $S_0=8\pi^2/(g^2N)$ with $g=g(m_W)$, independent of $a$ once $a\ll L$ (\cref{sec:monopoles}). The three-dimensional electric coupling is $g_3^2=g^2/L$, also fixed. Below the matching scale the coupling no longer runs, so when we send the four-dimensional lattice spacing to zero, \emph{the matching scale of the abelian theory stays put}: nothing in the abelian theory is taken to a limit at all, and nothing forces any ratio to diverge. Its couplings are computed from the four-dimensional theory, and the gap and the string tension come out as finite, nonzero functions of $L$. Up to factors that vary more slowly than any power of $\Lambda L$,
\begin{equation}
m\ \propto\ \Lambda\,(\Lambda L)^{5/6},\qquad T\ \propto\ \Lambda^2\,(\Lambda L)^{-1/6}
\end{equation}
(\cref{sec:matching}). The ratio $T/m^2$ is large when the circle is small, and it is finite. In the language of G\"opfert and Mack, the four-dimensional theory supplies the abelian theory with a physical, finite ultraviolet completion. The four-dimensional cutoff $a$ disappears by dimensional transmutation into the strong scale $\Lambda$; the circle size $L$ remains as a physical parameter.

\Cref{fig:monopole} shows the difference on a single monopole. From far away the two kinds look the same, since equal charges have equal Coulomb fields. The self-energy of a Coulomb field is set by the distance at which the field is cut off. In compact QED$_3$ there is only the photon, and this distance is the lattice spacing. About two thirds of the action then sit on the six faces of one lattice cube, each turned by the angle $2\pi/6$, however small $a$ is. In our theory the W bosons take over at the distance $m_W^{-1}$, and the field stays finite. On a fine lattice a plaquette in the core turns by an angle of order $(am_W)^2$ only, and costs of order $(am_W)^4/g^2$. But the core holds of order $(am_W)^{-4}/N$ of them, so $a$ drops out of the sum, which is of order $1/(g^2N)$, like $S_0$. Each plaquette sees only a small field, and the monopole is what many of them add up to. At fixed coupling the weight $e^{-S}$ of the first monopole vanishes as $a\to0$, and the gap with it. The weight of the second is fixed at the scale $m_W^{-1}$ and stays finite.

This is what lets a renormalization group handle our monopole. One expands around it block by block, without ever meeting a large plaquette. Around the monopole of compact QED$_3$ one meets one on every lattice. And what makes so many small fields more than a fluctuation is topology: the flux through a distant sphere is fixed, and no change of the field inside can remove it. We come back to this in \cref{sec:hypotheses}.

\subsection{A Coulomb gas for probabilists}\label{sec:probabilists}

\begin{figure}[!ht]
\centering
\scalebox{0.85}{\begin{tikzpicture}[x=1cm,y=1cm]
\fill[OliveGreen!12] (6.50,1.80) circle (1.60);
\draw[thick] (0,0) rectangle (13.00,3.60);
\fill[BrickRed] (7.00,2.50) circle (0.075);
\fill[BrickRed] (7.64,2.57) circle (0.075);
\fill[OliveGreen] (7.55,2.05) circle (0.075);
\draw[MidnightBlue,line width=0.7pt,fill=white] (5.79,1.56) circle (0.07);
\draw[BrickRed,line width=0.7pt,fill=white] (6.59,2.33) circle (0.07);
\draw[MidnightBlue,line width=0.7pt,fill=white] (6.18,1.61) circle (0.07);
\fill[OliveGreen] (6.71,1.55) circle (0.075);
\draw[BrickRed,line width=0.7pt,fill=white] (5.49,1.32) circle (0.07);
\draw[BrickRed,line width=0.7pt,fill=white] (5.66,2.67) circle (0.07);
\draw[OliveGreen,line width=0.7pt,fill=white] (5.66,1.02) circle (0.07);
\draw[BrickRed,line width=0.7pt,fill=white] (6.11,2.71) circle (0.07);
\draw[MidnightBlue,line width=0.7pt,fill=white] (6.51,2.71) circle (0.07);
\fill[BrickRed] (7.28,1.02) circle (0.075);
\fill[OliveGreen] (7.31,1.44) circle (0.075);
\draw[BrickRed,line width=0.7pt,fill=white] (6.61,0.56) circle (0.07);
\draw[OliveGreen,line width=0.7pt,fill=white] (5.76,2.96) circle (0.07);
\draw[MidnightBlue,line width=0.7pt,fill=white] (5.39,2.11) circle (0.07);
\draw[MidnightBlue,line width=0.7pt,fill=white] (5.96,0.90) circle (0.07);
\fill[OliveGreen] (6.44,0.99) circle (0.075);
\fill[BrickRed] (7.10,0.50) circle (0.075);
\fill[MidnightBlue] (7.88,1.42) circle (0.075);
\fill[MidnightBlue] (6.18,1.30) circle (0.075);
\draw[OliveGreen,line width=0.7pt,fill=white] (6.42,1.85) circle (0.07);
\fill[BrickRed] (5.87,0.46) circle (0.075);
\fill[MidnightBlue] (6.17,2.32) circle (0.075);
\draw[MidnightBlue,line width=0.7pt,fill=white] (5.38,0.83) circle (0.07);
\draw[OliveGreen,line width=0.7pt,fill=white] (7.21,2.76) circle (0.07);
\fill[OliveGreen] (5.99,1.84) circle (0.075);
\fill[BrickRed] (6.80,2.85) circle (0.075);
\fill[BrickRed] (7.58,1.15) circle (0.075);
\draw[OliveGreen,line width=0.7pt,fill=white] (8.32,0.45) circle (0.07);
\draw[MidnightBlue,line width=0.7pt,fill=white] (11.68,1.32) circle (0.07);
\draw[MidnightBlue,line width=0.7pt,fill=white] (10.04,1.24) circle (0.07);
\draw[MidnightBlue,line width=0.7pt,fill=white] (10.16,2.65) circle (0.07);
\fill[MidnightBlue] (10.54,2.59) circle (0.075);
\fill[OliveGreen] (12.72,2.76) circle (0.075);
\draw[OliveGreen,line width=0.7pt,fill=white] (8.95,3.31) circle (0.07);
\fill[OliveGreen] (9.33,1.30) circle (0.075);
\fill[OliveGreen] (1.45,1.70) circle (0.075);
\fill[MidnightBlue] (8.08,3.12) circle (0.075);
\draw[MidnightBlue,line width=0.7pt,fill=white] (8.44,2.79) circle (0.07);
\draw[BrickRed,line width=0.7pt,fill=white] (1.67,1.43) circle (0.07);
\fill[OliveGreen] (10.32,3.36) circle (0.075);
\fill[MidnightBlue] (9.59,0.43) circle (0.075);
\draw[OliveGreen,line width=0.7pt,fill=white] (1.76,0.65) circle (0.07);
\draw[OliveGreen,line width=0.7pt,fill=white] (2.01,2.88) circle (0.07);
\fill[MidnightBlue] (4.60,1.96) circle (0.075);
\fill[MidnightBlue] (1.46,2.62) circle (0.075);
\fill[MidnightBlue] (11.22,2.88) circle (0.075);
\fill[BrickRed] (2.85,1.80) circle (0.075);
\draw[OliveGreen,line width=0.7pt,fill=white] (0.92,2.59) circle (0.07);
\fill[BrickRed] (10.50,1.86) circle (0.075);
\draw[OliveGreen,line width=0.7pt,fill=white] (2.08,1.83) circle (0.07);
\fill[MidnightBlue] (8.01,0.55) circle (0.075);
\fill[BrickRed] (10.11,0.50) circle (0.075);
\draw[MidnightBlue,line width=0.7pt,fill=white] (2.58,0.29) circle (0.07);
\draw[BrickRed,line width=0.7pt,fill=white] (12.12,1.01) circle (0.07);
\fill[OliveGreen] (4.16,2.36) circle (0.075);
\draw[BrickRed,line width=0.7pt,fill=white] (11.54,0.66) circle (0.07);
\draw[MidnightBlue,line width=0.7pt,fill=white] (4.80,0.99) circle (0.07);
\draw[OliveGreen,line width=0.7pt,fill=white] (2.94,3.29) circle (0.07);
\fill[MidnightBlue] (2.22,2.35) circle (0.075);
\fill[OliveGreen] (4.46,0.80) circle (0.075);
\draw[MidnightBlue,line width=0.7pt,fill=white] (3.90,3.32) circle (0.07);
\draw[MidnightBlue,line width=0.7pt,fill=white] (1.48,1.03) circle (0.07);
\draw[OliveGreen,line width=0.7pt,fill=white] (2.46,2.64) circle (0.07);
\fill[BrickRed] (4.30,1.07) circle (0.075);
\draw[MidnightBlue,line width=0.7pt,fill=white] (11.52,1.04) circle (0.07);
\fill[MidnightBlue] (11.02,0.37) circle (0.075);
\fill[MidnightBlue] (3.18,0.51) circle (0.075);
\fill[BrickRed] (2.45,3.23) circle (0.075);
\fill[OliveGreen] (4.56,0.21) circle (0.075);
\draw[MidnightBlue,line width=0.7pt,fill=white] (0.38,1.82) circle (0.07);
\draw[BrickRed,line width=0.7pt,fill=white] (3.27,1.63) circle (0.07);
\fill[BrickRed] (10.75,1.45) circle (0.075);
\draw[MidnightBlue,line width=0.7pt,fill=white] (2.88,0.91) circle (0.07);
\draw[OliveGreen,line width=0.7pt,fill=white] (9.13,2.25) circle (0.07);
\fill[OliveGreen] (0.33,2.21) circle (0.075);
\fill[BrickRed] (12.48,2.13) circle (0.075);
\fill[BrickRed] (12.36,3.36) circle (0.075);
\fill[MidnightBlue] (0.59,3.06) circle (0.075);
\fill[OliveGreen] (0.16,1.41) circle (0.075);
\fill[MidnightBlue] (8.48,0.97) circle (0.075);
\fill[BrickRed] (10.53,0.62) circle (0.075);
\fill[MidnightBlue] (0.44,1.15) circle (0.075);
\draw[MidnightBlue,line width=0.7pt,fill=white] (12.31,2.97) circle (0.07);
\draw[OliveGreen,line width=0.7pt,fill=white] (9.24,3.05) circle (0.07);
\draw[OliveGreen,line width=0.7pt,fill=white] (9.30,1.78) circle (0.07);
\fill[BrickRed] (10.76,3.09) circle (0.075);
\draw[BrickRed,line width=0.7pt,fill=white] (11.71,2.63) circle (0.07);
\draw[OliveGreen!60!black,-{Latex[length=1.5mm]},thick] (6.50,1.80)--(8.10,1.80) node[pos=0.36,above=-1pt,font=\footnotesize] {$m_1^{-1}$};
\node[font=\footnotesize,anchor=west] at (13.20,2.9) {\textcolor{MidnightBlue}{$\bullet$}\,$\alpha_1$ \ \textcolor{OliveGreen}{$\bullet$}\,$\alpha_2$};
\node[font=\footnotesize,anchor=west] at (13.20,2.2) {\textcolor{BrickRed}{$\bullet$}\,$\alpha_3$ (KK)};
\node[font=\footnotesize,anchor=west] at (13.20,1.5) {filled: $+$, open: $-$};
\end{tikzpicture}}
\caption{The monopole plasma, drawn for $N=3$: two of the three long directions, at a scale much larger than the cells of \cref{fig:scales}b. Each core is now a point, and the monopoles form a dilute, weakly coupled plasma of the $N$ affine charges, with many of them inside a Debye sphere of radius $m_1^{-1}\propto e^{S_0/2}$ (shaded; not to scale: in reality it is exponentially larger than a core). Colors mark the charge type, as in \cref{fig:scales}b, and filled and open circles the two signs. The takeaway: this is the plasma of the abelian theory, and as $a\to0$ nothing in it moves; the cores, the distances between them and the Debye length are all fixed in units of $L$.}
\label{fig:plasma}
\end{figure}
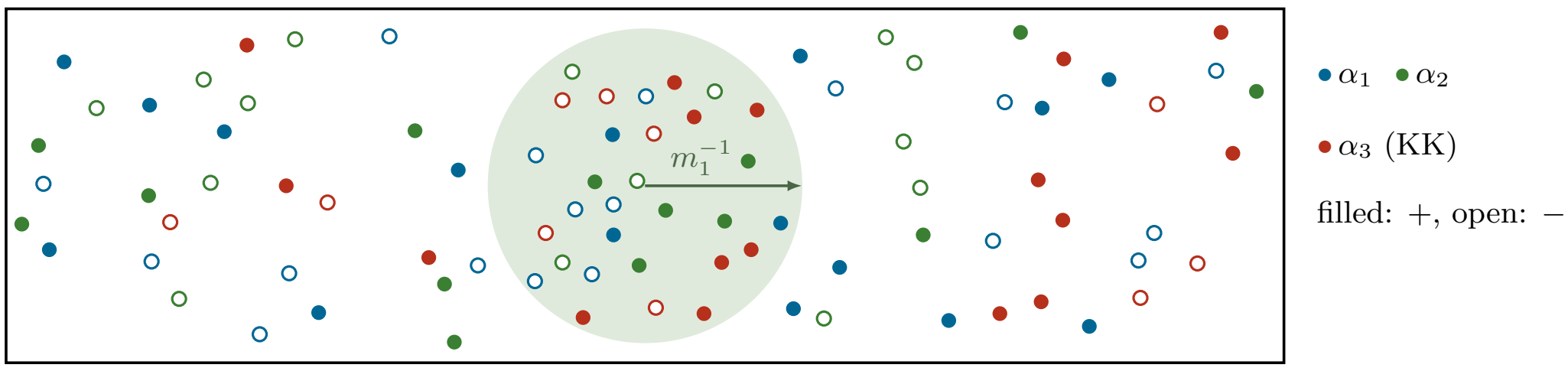

In four dimensions and without supersymmetry, weak-coupling confinement that one can follow step by step is known in two places: on the small circle, where the mechanism is monopole-instantons or magnetic bions~\cite{UY2008,KUY2007,Unsal2007,Unsal2009bion,ShifmanUnsal2008}, and on $\R^2\times T^2$ with 't~Hooft flux, where it is center vortices~\cite{YamazakiYonekura2017,TanizakiUnsal2022,HayashiTanizaki2024}. The first is the one treated here, and it is the place where the abelian part of the problem, the part G\"opfert and Mack solved, appears in its most favorable form. We will see that beyond the matching scale the monopole gas is not only dilute but weakly interacting: at their typical distance the Coulomb energy of two monopoles is small, while the number of monopoles in a Debye sphere is large. This is the Debye--H\"uckel regime in which Brydges and Federbush proved screening (\cref{fig:plasma}).

Past the matching scale, the method is probability. The lattice measure is positive, with no sign problem (\cref{res:measure}). The effective theory is exactly a positive Coulomb gas of the $N$ affine charges, and in dual variables exactly a lattice affine Toda theory (\cref{res:dual,res:fugacity}). The mass gap is Debye screening in the sense of Brydges and Federbush~\cite{Brydges1978,BrydgesFederbush1980}, and the string tension is the surface tension of the wall that a Wilson loop forces on the dual field, as in G\"opfert and Mack~\cite{GM1982}; the multiscale analysis of lattice Coulomb gases goes back to Fr\"ohlich and Spencer~\cite{FrohlichSpencer1981}. Probabilists have also taken up lattice Yang--Mills theory itself; an introduction in their language is~\cite{Chatterjee2018review}. They work with loop equations and sums over surfaces~\cite{Chatterjee2019,ShenSmithZhu2022,CaoParkSheffield2023} and with stochastic quantization~\cite{Chevyrev2022,CCHS2024}, and one of their theorems ties confinement to the mass gap~\cite{Chatterjee2021}. We come to it in \cref{sec:debye}.

This gas is what the four-dimensional theory gives at leading order, and all its data come from there: the charges are those of the $N$ affine monopoles, the fugacity carries the factor $e^{-S_0}$, and the stiffness of the dual photon is set by the coupling at the scale of the circle. For the gas with these data confinement is a theorem, and it holds for every $N$ (\cref{res:arealaw}). In the window of parameters that our theory provides, the string tension is the classical tension of the wall, up to a factor that tends to one. No expansion is needed. The tool is an inequality, which says that more monopoles can only mean more confinement (\cref{res:monotone}). How fast correlations decay is a question for an expansion, and the answer is a theorem too, again for every $N$: the gap of the gas is the Debye mass, up to a factor that tends to one (\cref{res:decay}). There we use that the cells of the auxiliary lattice are ours to choose, small against the Debye length and yet full of monopoles. Neither theorem covers what the reduction from four dimensions leaves beyond leading order: small neutral terms, such as the $F^4$ of a loop of W bosons, and monopole cores whose weights we know only between two bounds. And the second does not cover the small cells on which the gas arrives. There the decay of correlations is a published theorem for $N=2$~\cite{Brydges1978}, and for $N\ge3$ it is open. For the four-dimensional theory the screening is a hypothesis (\cref{res:HD}).

\begin{figure}[t]
\centering
\includegraphics[width=0.88\textwidth]{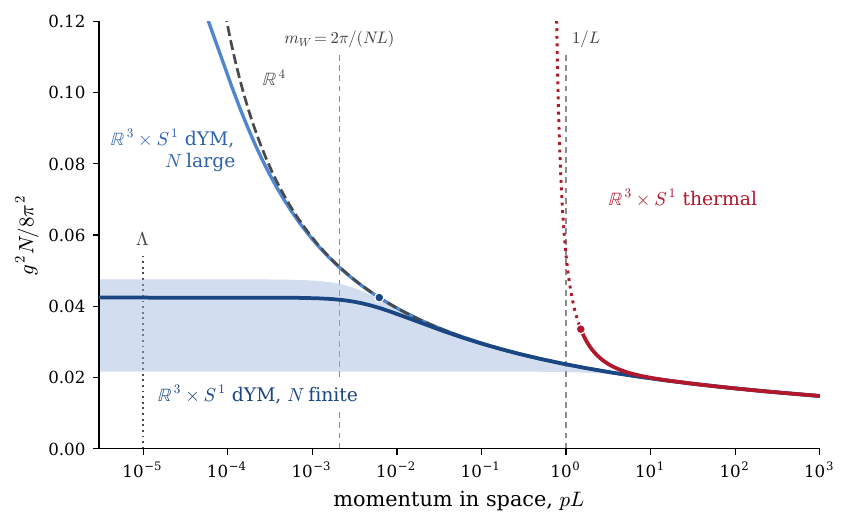}
\caption{Yang--Mills theory on $\R^4$ (dashed) and its two extensions to $\R^3\times S^1$, thermal and deformed (dYM), with one $\Lambda$: the one-loop coupling against the momentum $p$, for $L\Lambda=10^{-5}$ (\cref{res:running}). Nothing is matched by hand. Above $1/L$ the circle is invisible, and all curves are one. Red: in the thermal theory massless gluons are left below $1/L$, and weak coupling ends near $p=g_3^2N$, with $g_3^2=g^2/L$ (dot, and dotted from there on)~\cite{Linde1980}. Dark blue, $N=3000$: in the deformed theory the coupling runs on as on $\R^4$, and it freezes below the lightest W boson, at the value that the coupling on $\R^4$ has at $2.95\,m_W$ (dot). The line is the average over the photons, the coupling of $\tr F^2$, and the band holds the single photons. (The photon $\ell=1$, its lower edge, stops first, near $3/L$ for every $N$.) Light blue, $N=3\cdot10^5$ at the same $L$: the larger $N$, the longer the average follows $\R^4$, and at $N=\infty$ it never leaves it. The takeaway: a small circle alone does not keep the coupling small. With a stable center it stays small as long as $NL\Lambda\ll1$, and at large $N$ it runs as in four dimensions down to the scale of a circle $N$ times as long.}
\label{fig:threecouplings}
\end{figure}

Besides the ultraviolet step, the W bosons and the number of magnetic charges (\cref{res:HUV,res:HW,res:HG}), the main open item is this screening. What it takes is a cluster expansion\footnote{Two terms sound alike and should be kept apart. \emph{Clustering} is a property of a state: the correlation of two distant observables factorizes, and if it does so exponentially, the rate is the mass gap. A \emph{cluster expansion} is a method, the one by which statistical mechanics treats dilute gases. Where it converges, exponential clustering follows. The converse is not true.} for monopoles whose weights are known only between two bounds and, for $N\ge3$, for a dual photon with $N-1$ components. Two other steps are theorems: a light holonomy with a short-range action does not fluctuate away from the center-symmetric point (\cref{res:HC}), and smooth and small neutral corrections stay small up to the Debye length (\cref{res:neutral}). We hand over a well-posed Coulomb-gas problem, all of whose parameters are computed from the four-dimensional theory; this is what we mean by a bridge between the two communities.

\subsection{The four-dimensional beta function from three dimensions}\label{sec:beta3}

At long distances the theory looks three-dimensional, but it remembers where it comes from: the four-dimensional beta function can be read off from it in three independent ways (\cref{sec:uv}). The first is through the three-dimensional window. Each W boson of the Kaluza--Klein tower shifts the coupling of the photons by a finite amount, a power of its mass, and the sum over the tower is the four-dimensional logarithm, with every threshold computed (\cref{app:running}). At large $N$ the tower is dense, and also below the scale $1/L$ the coupling, averaged over the photons, runs with the four-dimensional beta function (\cref{fig:threecouplings}, in blue, and \cref{fig:avgrunning}), as was noticed in the supersymmetric theory~\cite{AnberPoppitzTeeple2014}. The mechanism is that of Gross and \mbox{Kitazawa}~\cite{GrossKitazawa1982}: the eigenvalues of the holonomy act as momenta. In the twisted Eguchi--Kawai model~\cite{GAO1983,GAO2010} the twist does the same. As $N\to\infty$ at fixed $L$ the averaged coupling becomes that of $\R^4$, and the small circle disappears from it (in light blue): volume independence, at one loop. At $N=\infty$, with the center unbroken, the same holds at every order of planar perturbation theory (\cref{sec:larger}). In thermal Yang--Mills theory there is no such window: the coupling becomes strong near the scale of the circle (in red). The photons themselves run separately, each according to its own couplings to the W bosons (\cref{fig:running}b): the Weyl group $S_N$ is Higgsed by the holonomy to the cyclic $\Z_N$, which survives in combination with the zero-form center symmetry $\Zzero$. This $\Z_N$ labels the photons: $\ell$ is their charge under it. In Seiberg--Witten theory the adjoint scalar does the same at the $\Z_N$-symmetric points of the moduli space, where the cyclic group combines with the discrete R-symmetry~\cite{ArgyresFaraggi1995}.

What happens when the circle shrinks? Start on a large one, where the two extensions are nearly the same theory. The thermal theory deconfines at $L\Lambda\sim1$. The deformed theory feels a circle of size $NL$, and at $NL\Lambda\sim1$ it passes, smoothly as far as simulations for $N\le4$ can tell (\cref{sec:plane,sec:conclusions}), into a weakly coupled regime that still confines: a semiclassical cartoon of the large-$N$ theory.

The second way to the beta function is through the monopole fugacity. Each affine monopole-instanton, the Kaluza--Klein one included, is self-dual with topological charge exactly $\frac1N$, and by locality its regulator dependence is fixed by the same heat-kernel coefficient as an instanton's, weighted by its topological charge; at the center-symmetric holonomy the spectral-asymmetry term of the index theorem vanishes on each of them, so nothing else contributes. So each carries exactly $\frac1N$ of the regulator dependence of an instanton and is proportional to $\Lambda^{b_0/N}$, with $b_0=\frac{11N}{3}$, split as $4-\frac13$ between zero modes and nonzero modes. The third is the instanton, which at this holonomy is the composite of the $N$ monopoles and inherits $4N-\frac N3$, the counting of 't~Hooft~\cite{tHooft1976}. That the three agree is no accident. They stand in different columns of the resurgence prism, the semiclassical expansion sorted by magnetic and topological charge (\cref{fig:prism}): perturbation theory, the monopoles, the instanton. The cutoff has to drop out of every column, and there is only one bare coupling to absorb it, so at one loop all three must give the same number. In~\cite{UY2008} the second step was taken by assuming 't~Hooft's relation between the vector and scalar determinants; on $\R^3\times S^1$ that relation is not automatic, and here it is proved (\cref{sec:fugacity}). Our monopoles have one more virtue on a lattice. Their core has a fixed size, $NL/2\pi$, set by the holonomy: unlike small instantons, they do not fall through the lattice! This can be proved. However rough the lattice field is inside a region, the magnetic charge of the region costs at least as much as in the continuum, up to corrections that vanish as $a\to0$ and as the smooth layer around the region becomes wide (\cref{res:latbound}).

\subsection{What the constructive proof achieves, and what we achieve}\label{sec:constructive}

\paragraph{Two meanings of ``non-perturbative''.} A word of caution, since this paper is written for mathematicians and physicists alike: ``non-perturbative'' has two meanings. To a constructive field theorist it means that the theory exists as a measure: the Schwinger functions are defined and satisfy the Osterwalder--Schrader axioms, so that a Hilbert space and a Hamiltonian exist, with no appeal to the asymptotic series in the coupling. To a physicist the word means effects that are invisible to every order of perturbation theory in the coupling, such as $e^{-S_0}$, which carry the gap, confinement and the vacuum structure. It does not necessarily mean strong coupling. In four-dimensional gauge theories without supersymmetry, non-perturbative and strongly coupled were long taken to be the same, and it is the small-circle program since 2007~\cite{UY2008,KUY2007,Unsal2007} that separated them. There every such non-perturbative effect occurs at weak coupling, and that is what makes it computable. The recent progress on four-dimensional Yang--Mills theory concerns the first meaning. This paper is about merging the two, in a regime where the second can be controlled. From the first we borrow as much as has been established.

\paragraph{Bounding an integral and summing a series.} How can one construct a theory whose perturbation series diverges? By bounding the integral, and never summing the series. The simplest example is an ordinary integral, for $g\ge0$:
\begin{equation}\label{eq:toy}
Z(g)=\int_{-\infty}^{\infty}dx\;e^{-x^2-gx^4}\,.
\end{equation}
Let us do it in two ways, and obtain the same answer.

The first way works with the integral itself. The integrand is positive and never larger than $e^{-x^2}$, so the integral is finite. To know its size, compute the first terms and bound the rest. For every $y\ge0$ one has $0\le e^{-y}-1+y\le\frac12y^2$. Take $y=gx^4$ and integrate against $e^{-x^2}$:
\begin{equation}\label{eq:toybound}
Z(g)=\sqrt\pi\;\Big(1-\tfrac34\,g+R(g)\Big),\qquad 0\le R(g)\le\tfrac{105}{32}\,g^2\,.
\end{equation}
At $g=0.01$, for example, $Z/\sqrt\pi$ lies between $0.9925$ and $0.9929$. (It is $0.99280\ldots$) The bound covers everything that is left out, all higher orders and whatever lies beyond them, and one need not know what $R$ is made of. This is the method of constructive field theory. No exact formula is at hand there, and none is needed: at each step of a rigorous renormalization group the first terms are computed, and the rest is bounded~\cite{Balaban1985UV3,Balaban1989b}. (The one-loop term of the running has to be computed, because it adds up over the steps, and its sign is asymptotic freedom.)

The second way is perturbation theory. Expand in powers of $g$ and integrate term by term. This gives $\sqrt\pi\,(1-\frac34\,g+\frac{105}{32}\,g^2-\cdots)$, and the bound in \eqref{eq:toybound} is the third term: the error is never larger than the first term that is left out. But the coefficients grow like $4^n\,(n-1)!$, so the series diverges for every $g>0$, however small. Borel's remedy is to divide the $n$-th term by a factorial, to sum, and to put the factorial back as an integral, $\Gamma(n+\frac12)=\int_0^\infty\frac{dt}{\sqrt t}\,e^{-t}\,t^n$. After the division the series converges for small $g$, and its sum $B(g)$ is regular for all $g>0$. With the factorial back one has
\begin{equation}\label{eq:toyborel}
\int_0^\infty\frac{dt}{\sqrt t}\;e^{-t}\,B(gt)\,,\qquad B(s)=\sqrt{\frac{1+\sqrt{1+4s}}{2\,(1+4s)}}\ .
\end{equation}
This is the integral \eqref{eq:toy} itself, with the action as the new variable, $t=x^2+gx^4$. So the Borel sum is the same answer~\cite{tHooft1979,SeroneSpadaVilladoro2017}, and here perturbation theory determines all of it.

The first way says that the answer exists, and how large it is. The second says what it is made of: $B(s)$ is singular at $s=-\frac14$, that is, at $t=-1/4g$, and this is the action of the two other saddle points, $x=\pm i/\sqrt{2g}$. So the series around one saddle knows about the others. Constructive field theory has always kept these two questions apart: whether the measure exists, and whether perturbation theory determines it. For the anharmonic oscillator~\cite{GraffiGrecchiSimon1970}, and for $\phi^4$ theory in two and three dimensions, at weak coupling and with one vacuum, the answer to the second is yes, by Borel summability~\cite{EckmannMagnenSeneor1975,MagnenSeneor1977}; in gauge theory one expects that perturbation theory alone is not enough, and that the whole transseries (a series around every saddle) takes its place~\cite{Ecalle1981,DunneUnsal2012,ArgyresUnsal2012,DunneUnsal2015}.

There is an ordinary integral like this too~\cite{CDU2015,DunneUnsal2015}. It is real and finite, and its series is not Borel summable:
\begin{equation}\label{eq:toytwo}
\tilde Z(g)=\int_0^\pi dx\;e^{-\frac1g\sin^2x}\ =\ \sqrt{\pi g}\;\big(1+\tilde R(g)\big)\,,\qquad |\tilde R(g)|\le\tfrac52\,g\,.
\end{equation}
The first way does not notice the difference. The weight is positive, and the rest is bounded. (Compare the integrand with $e^{-x^2/g}$: one has $x^2-\frac13x^4\le\sin^2x\le x^2$, and \mbox{$\sin x\ge\frac2\pi x$} up to $x=\frac\pi2$.) The second way does notice it. Now there are two real saddles, $x=0$ and $x=\frac\pi2$. The terms of the series around $x=0$ all have the same sign, and its $B(s)=1/\sqrt{1-s}$ is singular on the path of integration, at $t=1/g$, the action of the other saddle. The integral itself never goes beyond this point: with the action $t=\frac1g\sin^2x$ as the variable, it runs from $0$ to $1/g$ and back. The Borel sum runs on to infinity. Beyond $1/g$ it picks up an imaginary part, whose sign depends on the side on which one passes the singularity, and the other saddle takes it away:
\begin{equation}\label{eq:toytrans}
\tilde Z(g)=\sqrt{\pi g}\;\Big[\,\mathcal S_\pm\big(1+\tfrac14\,g+\tfrac9{32}\,g^2+\cdots\big)\ \mp\ i\,e^{-1/g}\;\mathcal S\big(1-\tfrac14\,g+\tfrac9{32}\,g^2-\cdots\big)\Big]\,.
\end{equation}
Here $\mathcal S$ is the Borel sum, and $\mathcal S_\pm$ the one that passes the singularity above or below. The result is real, and the same for both signs. The ambiguity belongs to the expansion, and not to the integral. In gauge theory the neutral bions are expected to play the part of the other saddle.

Neither way can do without the saddles. This is the nature of the integral, however one does it. To find its size one has to know which fields dominate. So both ways begin by dividing it into sectors, by the wells that a path connects or by the charge of a field, and in each sector they expand around the cheapest field: an instanton for a path that tunnels, a monopole for a magnetic charge. Only the second way has to go further, and to decompose a sector into complex cycles, the Lefschetz thimbles, which tell perturbation theory and the neutral bions apart (\cref{sec:sectors}). This paper goes the first way, with the decomposition as its guide. Its proofs are upper and lower bounds, they rest on a positive measure (\cref{res:measure}), and no divergent series is summed in them. At $\theta\neq0$ the weight is complex, and there one may need the cycles even to begin.

\paragraph{Constructive field theory and semiclassics: what each side lacks.} Ba\l aban's renormalization-group program controls the ultraviolet of lattice gauge theory, first in three and then in four dimensions, with a main theorem conditional on the effective couplings staying small at every scale of the flow~\cite{Balaban1987,Balaban1989b,Balaban1985UV3,Balaban1988,Balaban1988b,Balaban1989a}; an accessible entry is the account of the method for a scalar model in~\cite{Dimock2013a,Dimock2013b,Dimock2014}. A construction in the continuum, with a fixed infrared cutoff, is described in~\cite{MRS1993}. The setting of Ba\l aban's theorem is a lattice torus, and the condition is on the couplings, not on the size of the torus. There are two ways to meet it (\cref{fig:constructive}a,b). The first is a small box. If every side of the torus is small compared with $\Lambda^{-1}$, then by asymptotic freedom the coupling is small at every scale up to the size of the box. This is the femtouniverse: the idea of studying the theory in a space so small that the coupling stays weak goes back to~\cite{Bjorken1979}, and it was developed in~\cite{Luscher1983,vanBaal2000}. Ba\l aban's aim is a different one, to construct the theory, and the femtouniverse happens to meet the condition all the way: the smallness of space keeps the effective action under control, and no strongly coupled field theory is left over. This paper is in the spirit of the femtouniverse. But at a fixed number of colors a small box has no long distances. With one direction made long and taken as time (a small $T^3\times\R$), its low-lying spectrum is that of the constant modes of the gauge field, with energies of order $g^{2/3}/\ell$ for a box of side $\ell$, set by the box and not by $\Lambda$~\cite{Luscher1983,vanBaal2000}. At long times this quantum mechanics is itself strongly coupled, but one can calculate, because it has finitely many degrees of freedom. It is not the physics of the strong scale.

The second way is to stop early. One runs the flow from the lattice spacing $a$ to a fixed length scale $\ell_*$ with $\Lambda\ell_*\ll1$, stops there, and takes the box as large as one likes. What is left is a lattice gauge theory of spacing $\ell_*$ at weak coupling, in a box of any size, whose effective action is known where the fields are small, with bounds where they are not. A construction of this kind was announced by OpenAI in October 2026, as a formal proof written in Lean~\cite{OpenAIYM2026}. The Yang--Mills Working Group, to which it was submitted, posted an assessment in November 2026: in the group's opinion the submission proves that a relativistic quantum field theory satisfying the Wightman axioms can be constructed as a scaling limit of four-dimensional Wilson lattice gauge theory for any simple compact gauge group, and it does not prove that the infinite-volume limit is unique or that there is a mass gap~\cite{YMWG2026}. As a public overview of the proof describes it~\cite{YMOverview2026}, infinite volume is reached from bounds that are uniform in the volume, by reflection positivity, chessboard estimates and compactness, along a subsequence. A construction for $SU(2)$, made with Claude and also built on Ba\l aban's renormalization group, is posted in~\cite{AlpogeSussman2026}; we have not studied it in the same detail.

So after the ultraviolet step the problem on $\R^4$ is the one Wilson posed in 1974~\cite{Wilson1974}: a lattice gauge theory at weak coupling in infinite volume, whose physics lies at the distance $\Lambda^{-1}$, exponentially many lattice spacings away, where no expansion reaches.\footnote{For spins in two dimensions the same question has been taken up this year. The $O(n)$ models with $n\ge3$ are asymptotically free too, and in the paper printed just before~\cite{Polyakov1975} Polyakov predicted that their correlations decay exponentially at every temperature~\cite{Polyakov1975b}. Proofs were posted in October and November 2026~\cite{OpenAIOn2026,DingHuangYang2026}. We have not studied them.} The one-loop coupling, continued to that distance, changes sign there. Existence does not require an answer to what takes its place; the physics does. Where an answer is known, in the $\mathcal N=2$ supersymmetric theory of Seiberg and Witten~\cite{SW1994,Nekrasov2003}, it is a change of variables, to the monopoles and the dual photon (\cref{sec:conclusions}). On $\R^3\times S^1_L$ with a small circle the problem left by the same step is a different one (\cref{fig:constructive}d). We keep the small box, with one small side in place of four, and we take deformed Yang--Mills theory, in which the zero-form center symmetry of that side is unbroken. The three large directions keep the long distances, and what is left there is Polyakov's Coulomb gas, the part handled by Brydges--Federbush and G\"opfert--Mack.

\paragraph{A small circle alone is not enough.} Smallness alone does not do this (\cref{fig:twocircles}, on the left). On the small circle of thermal Yang--Mills theory weak coupling ends at the magnetic length $L/\lambda$, far short of $\Lambda^{-1}$. For the circle of the figure, a thousand times smaller than $\Lambda^{-1}$, it ends at the scale of the circle itself. The condition of Ba\l aban's theorem fails there, and what lies beyond is a strongly coupled problem of its own. Nor would its solution be the answer for $\R^4$. Three-dimensional Yang--Mills theory is expected to confine, with a string tension of order $(g_3^2N)^2$, $g_3^2=g^2/L$: in simulations of $SU(2)$ at high temperature the tension of the spatial Wilson loops scales as $(g_3^2)^2$~\cite{Bali1993}, and on the lattice an area law for such loops at sufficiently high temperature is a theorem~\cite{Borgs1985}. The one-form part $\Zone$ of \eqref{eq:center-split} is then unbroken, the zero-form part $\Zzero$ is broken, and a phase transition separates this phase from that of $\R^4$.

\paragraph{A thermodynamic limit at every $N$.} The three large directions do more than supply long distances. A symmetry is broken or unbroken, and a phase is a phase, only in a thermodynamic limit. A small box at a fixed number of colors has none: on the lattice it is a system of finitely many degrees of freedom, and no symmetry breaks in it. (At $N=\infty$ a box of fixed size is a thermodynamic limit of its own, \cref{sec:loopeq}; in this paper $N$ is finite.) $\R^3\times S^1_L$ is a thermodynamic limit at every $N$, for $SU(2)$ as much as for large $N$, and how the two parts of the center symmetry are realized there is a sharp question. For the lattice theory without the deformation part of the answer is a theorem: besides the confining phase at strong bare coupling~\cite{Wilson1974,OS1978} it has, for every number $\Gamma$ of sites around the circle and every $N$, a phase at weak bare coupling in which $\Zzero$ is broken~\cite{BorgsSeiler1983} (\cref{sec:oneloop}). With the deformation, and for $NL\Lambda\ll1$, the theory has both things at once: a thermodynamic limit at every $N$, and weak coupling at every distance.

\paragraph{Two complementary sides, and what one can borrow from the other.} The constructive side has existence and the ultraviolet, and lacks the infrared: uniqueness of the limit and the mass gap. The semiclassical side has the infrared, at weak coupling, and lacks the ultraviolet as a theorem (\cref{fig:constructive}b,d). What can the second borrow from the first? It sorts into three tiers (\cref{sec:status}). The first is existence. The deformation is a bounded function of a block field, so the bounds of pure Yang--Mills theory in a finite box carry over to the deformed theory by an elementary argument, and so do the chessboard bounds that lead to infinite volume (\cref{res:existence}). The second is the form of the measure at the scale where the flow stops: the effective action of small fields and the rarity of large ones. These are statements about pure Yang--Mills theory, part (a) and the first half of part (b) of the hypothesis $\mathrm H_{\rm UV}$ (\cref{res:HUV}); we need them on a torus with one short side, which the constructions do not treat as far as we can tell.

The third is the monopoles. A smooth monopole is covered by the second tier, because on a fine lattice it is a small field (\cref{fig:monopole}). What is missing is a statement about large fields that carry magnetic charge. The constructive bound on a large-field region is, in effect, its classical action at the small-field threshold. That is far smaller than the action $S_0$ of a monopole-instanton, so this bound is far weaker than the weight of a monopole. For existence this does not matter, and for the presence of a gap it should not either: we expect more charges to screen more. For the size of the gap it does, from above: the gap is as small as $e^{-S_0/2}$ only if a region that hides a magnetic charge costs as much as a monopole does. Half of this is classical field theory, and that half we prove: in the continuum, and on the lattice for every field inside a smooth collar, a magnetic charge costs at least as much as the monopoles of which it is made (\cref{res:magbound,res:latbound}). The other half is that the weight of a large-field region follows its classical action. This is the second half of part (b) of $\mathrm H_{\rm UV}$. (That neither the fluctuations nor the many shapes of a region change the exponent is part of $\mathrm H_{\rm G}$, \cref{res:HG}.) In three dimensions Ba\l aban's bounds have the form of (b)~\cite{Balaban1985UV3}. In four dimensions we have not found it stated, but the bounds of that program come close: the classical action of a large-field region stays in their exponent until it is traded for a small factor, and stability needs only a small part of it~\cite{Balaban1989b}.

\paragraph{Why do powers of $g^2$ not hide a gap of order $e^{-S_0/2}$?} The renormalization group orders its terms like a transseries, in powers of $a/L$, of the coupling $g^2$, and of $e^{-S_0}$. (Only like one: a rigorous flow gives functions with bounds, not a series.) First we take $a\to0$, with bounds that are uniform in $a$ along the whole flow. This is ultraviolet stability, the first concern of constructive field theory~\cite{Balaban1985UV3,Balaban1989b}, and here a part of $\mathrm H_{\rm UV}$. The powers of $a$ are then gone, but we still have perturbation theory, renormalized, in the coupling at the scale of the circle. And now we seem to be in trouble: the square of the gap is of order $e^{-S_0}$, and every power of $g^2$ is much larger. But the two are never compared. They differ in magnetic charge, and only a term with magnetic charge can give the dual photon a mass.

The simplest example is the symmetric double well of quantum mechanics. The splitting of its two lowest levels is of order $e^{-S_{\rm I}/\hbar}$, with $S_{\rm I}$ the action of the instanton, smaller than every term of the perturbation series. Yet nobody computes the two energies to exponential accuracy in order to find it. The reflection symmetry gives the two wells the same energy to every order, so the instanton is the leading term of the splitting, and this is known rigorously, with the exponent~\cite{Harrell1980,Simon1984,HelfferSjostrand1984}. Here the observable is the mass of the dual photon, and the symmetry is its topological shift symmetry. Its current is the magnetic field, whose divergence is the density of magnetic charge, so the symmetry is exact wherever there is no magnetic charge. A neutral term of the effective action, perturbative or not, from small fields or from large ones, is invariant under the shift (\cref{res:debyesteps}(b)). It need only be local, smooth, and small against $1/S_0$ (\cref{res:neutral}).

What does this cost? The symmetry has to be exact: a tilt of the double well that is larger than the splitting localizes each state in one well, and tunneling no longer decides anything. Here a tilt would be a term with magnetic charge that weighs more than a monopole. So every term must have a definite magnetic charge, and it has one, since the charge of a region is read off on its boundary, where the theory is abelian (\cref{sec:sectors}). And the charged terms, and only they, need a bound at the scale of $e^{-S_0}$, lattice artifacts included: a monopole with a core of size $a$ is no cheaper than a smooth one (\cref{res:latbound}).

Sorting by charge is not new by itself. For Coulomb gases in two dimensions Fr\"ohlich and Spencer tell neutral from charged clusters~\cite{FrohlichSpencer1981}, and renormalization group proofs bound the two kinds separately~\cite{DimockHurd2000,Falco2012}. There the gas is given from the start, and our question does not come up. In semiclassics this sorting is the resurgence triangle of Dunne and the author~\cite{DunneUnsal2012}, whose columns are labeled by the topological charge, and only sectors of one column can mix. What is new here is to sort a flow that starts from a four-dimensional gauge theory, error bounds and large-field regions included, by the magnetic charge, with perturbation theory as the neutral column. With both charges as labels the triangle becomes a solid, the resurgence prism, for $SU(2)$ a pyramid with the perturbative vacuum at its tip (\cref{sec:sectors} and \cref{fig:prism}). We see it as a conceptual contribution of this paper to constructive field theory: it tells the renormalization group where it has to be precise, around smooth monopoles in the charged columns, and where it may be crude, around zero field in the neutral one. Existence and the mass gap are separate questions (see also \cref{sec:conclusions}); the second is the subject of this paper, and it takes from the first what the first can give.

\subsection{What remains to be proved}\label{sec:remains}

For $SU(2)$ we reduce the mass gap on the small circle to four explicit inputs, all at weak coupling (\cref{res:su2main}). \emph{What precisely stands between this reduction and a theorem about the four-dimensional lattice theory on the small circle, with the other three directions infinite?} The four inputs, and we state them as precisely as we can (\cref{sec:debye,sec:hypotheses}). The first is the ultraviolet step. Most of it is the short-distance step of Ba\l aban's program, needed on a torus with one short side and around the center-symmetric holonomy. To it belongs a bound on large fields that keeps their classical action, which is close to what that program proves. The second is the integration over the W bosons, which should leave a light holonomy and small neutral terms. The third is the number of magnetic charges, which should be as frequent as their most probable field allows. The fourth is their screening.

The core is the controlled passage from the non-abelian theory at the scale $a$ to the abelian theory at the scale $L$, in a fluctuating background, which no existing renormalization-group theorem covers. One step of it is now a theorem for every $N$: with an action of the form that the W bosons should leave behind, the light holonomy stays near the center-symmetric point beyond one loop (\cref{res:HC}). From the Coulomb gas onward less is missing. For the gas without corrections the area law is proved for every $N$, and so is the decay of correlations, on cells that hold many monopoles (\cref{res:arealaw,res:decay}). The corrections that the reduction leaves are of two kinds. Some are magnetically neutral, and a theorem carries them to the Debye length (\cref{res:neutral}). The others concern the monopoles themselves, and here we need one stated hypothesis: that the monopoles screen by Debye's formula, up to constants, and that what is left of the neutral corrections does not spoil it (\cref{res:HD}). To prove it, one has to carry the expansion of Brydges and Federbush to monopoles whose weights are known only between two bounds and, for $N\ge3$, to a dual photon with $N-1$ components. About the gap in the regime where all four directions are large we prove nothing. What we offer there is a conjecture, that no phase transition separates the small circle from the large one, with the evidence for it; a theorem of this kind is beyond any technique that exists today. What we can do is prove the statements that frame the small-circle problem, compute the rest at leading order, and isolate what is missing.

\section{Yang--Mills theory with a quantum deformation}\label{sec:lattice}

We call a deformation of Yang--Mills theory \emph{quantum} if it is of order $\hbar^0$, where the classical action is of order $1/\hbar$. The center-stabilized, or deformed, Yang--Mills theory of~\cite{UY2008} is of this kind, and this is how we read it. A double-trace term in the Polyakov loop is added to the action on $\R^3\times S^1_L$. It is of order $N^2$, like the classical action, but it carries no factor of $1/g^2$: in the counting of $\hbar$ it is suppressed by one power. Hence quantum. With this term the zero-form center symmetry $\Zzero$ is unbroken on a small circle too, at one loop (see also~\cite{ShifmanUnsal2008}). Terms of this kind were proposed independently in~\cite{MyersOgilvie2008}, to study on the lattice the phases that they produce. At $N=\infty$ the deformation drops out of the loop equations, and on a small circle the abelianization at the scale $NL$, the mass gap and confinement by monopole-instantons follow~\cite{UY2008}. What is new here is the use of this theory for proofs, on a lattice much finer than the circle, with one parameter $\kappa$ that has the same one-loop threshold for every $N$.

We work on the asymmetric lattice torus
\begin{equation}
\Z^3_{\Gamma\Nbox}\times\Z_\Gamma,\qquad \Z_n=\Z/n\Z,\qquad L=\Gamma a,
\end{equation}
a box of side $\Nbox L$ in the three long directions and $L$ around the circle, which may have any size. The limits are taken in this order: first $\Gamma\to\infty$ at fixed $L$ and fixed $\Nbox$, with the bare coupling \eqref{eq:bare}, the continuum limit in a finite box, which is the setting in which Ba\l aban's renormalization group and the constructions built on it are formulated (\cref{sec:status}); then $\Nbox\to\infty$. This ordering is also where a stable center becomes indispensable. It keeps the four-dimensional coupling weak at the scale $L$, and at weak coupling the one-loop potential of the gluons is minimized at the center-broken holonomies, $\Omega\in\Z_N$~\cite{GPY1981}: without the deformation this is the phase that at high temperature is called deconfined (\cref{fig:constructive}c). So on a small circle the choice between thermal and deformed Yang--Mills theory is not a matter of convenience. Only in the second can a weakly coupled theory, under the control that Ba\l aban's methods provide, be in the phase that is expected on $\R^4$, with both parts of the center symmetry unbroken. The spatial box is only an infrared regulator.

\paragraph{The action.} Link variables are $U_\mu(x)\in SU(N)$, periodic in all four directions, and the Polyakov loop through the spatial site $\vx$ is $\Omega(\vx)=\prod_{x_4}U_4(\vx,x_4)$. In lattice units, with the bare coupling $g$ and the normalizations collected in \cref{app:conventions}, the action is
\begin{equation}\label{eq:action}
S=S_W+S_{\rm def},\qquad S_W=\frac{2}{g^2}\sum_p{\rm Re}\tr(1-U_p),\qquad S_{\rm def}=\frac{\kappa}{\Gamma^3}\sum_{\vx}P\big[\Omega_L(\vx)\big],
\end{equation}
with
\begin{equation}\label{eq:P}
P[\Omega]=\frac{2}{\pi^2}\sum_{n=1}^{\infty}\frac{1}{n^4}\,\big|\tr\Omega^n\big|^2=-\frac{2\pi^2}{3}\sum_{j,j'=1}^{N}B_4\Big(\frac{\theta_j-\theta_{j'}}{2\pi}\Big),\qquad B_4(x)=x^2(1-x)^2-\frac1{30}\,.
\end{equation}
The second form is the well-known closed form of the sum, a Bernoulli polynomial of the eigenvalues $e^{i\theta_j}$ of $\Omega$, with the phase differences taken in $[0,2\pi]$. The one parameter of the deformation is $\kappa\ge0$, and $\Omega_L(\vx)$ is the holonomy around the circle measured at the scale $L$. On a coarse lattice it is the Polyakov loop $\Omega(\vx)$ itself; its definition on a fine lattice is given below (\cref{res:holonomy}). Both terms of the action are of order $N^2$, and they differ by one power of the 't~Hooft coupling $g^2N$, which plays the role of $\hbar$:
\begin{equation}
S_W\sim N^2\;O\Big(\frac{1}{g^2N}\Big),\qquad S_{\rm def}\sim N^2\;O\big((g^2N)^0\big).
\end{equation}
The first is the classical action, of order $1/\hbar$. The second is of order $\hbar^0$: a quantum deformation. In the continuum it reads
\begin{equation}\label{eq:Sdef-cont}
\Delta S=\kappa\int_{\R^3}\frac{d^3x}{L^3}\;P\big[\Omega(\vx)\big],
\end{equation}
since $a^3/L^3=\Gamma^{-3}$. The gauge action may equally be the heat-kernel action, which is the natural non-abelian Villain action~\cite{MenottiOnofri1981} and which makes the monopole charges explicit (\cref{sec:monopoles}). The partition function is
\begin{equation}\label{eq:Z}
Z=\int\prod dU\;e^{-S_W[U]-S_{\rm def}[U]} .
\end{equation}
The zero-form center symmetry $\Zzero$, $U_4(\vx,x_4^\ast)\to e^{2\pi i/N}U_4(\vx,x_4^\ast)$ on one fixed slice $x_4=x_4^\ast$, leaves every plaquette invariant and maps $\Omega\to e^{2\pi i/N}\Omega$; the deformation is built from $|\tr\Omega_L^n|^2$ and is invariant.

Why this function? In the same units, in the continuum limit and in a large box, the one-loop potential of the gluons is $-P[\Omega]$ (\cref{res:continuum}). The deformation is the same function with the opposite sign, so $\kappa$ measures it against what it has to undo, and together the two are $(\kappa-1)\,P[\Omega]$. At $\kappa=1$ nothing is left at one loop. At $\kappa=2$ the deformation is minus two times the one-loop potential, and what is left is the same potential turned upside down. This is the choice of coefficients in~\cite{UY2008}, and the natural one, but we keep $\kappa$ general. The function $P$ is not quite smooth, and it need not be. It is a polynomial of degree four in the phases, and only its third derivative jumps where two eigenvalues meet, as for the gluons themselves; nothing below uses more than two derivatives there.

\paragraph{Finite $N$: a few traces are enough.} The sum can be cut off without losing the vacuum. If $\tr\Omega^n=0$ for $1\le n\le N/2$, the same follows up to $n=N-1$, because $\Omega$ is unitary with determinant one, and the eigenvalues are equally spaced (\cref{app:oneloop}). So the short form
\begin{equation}
P_{\rm tr}[\Omega]=\frac{2}{\pi^2}\sum_{n=1}^{\lfloor N/2\rfloor}\frac{1}{n^4}\,\big|\tr\Omega^n\big|^2 ,
\end{equation}
with one trace for $SU(2)$ and $SU(3)$ and two for $SU(4)$ and $SU(5)$, vanishes at the center-symmetric holonomy and nowhere else. This is the form of~\cite{UY2008}, where each winding may have its own coefficient. It is also the convenient one for simulations, the published ones~\cite{BonatiCardinaliDElia2018,BonatiCDM2019,AthenodorouCardinaliDElia2021} and ours (\cref{fig:holonomy}), because a code has to add only a few terms. With a large enough $\kappa$ the vacuum is the same. What changes is the threshold: it now depends on $N$, and it is $1.015$ for $SU(2)$ and $1.50$ for $SU(3)$ (\cref{sec:oneloop}). For proofs the full sum is simpler. Its threshold is $\kappa=1$ for every $N$, and by the second form of \eqref{eq:P} it too is a finite sum, over the pairs of eigenvalues.

\paragraph{A deformation of order $\hbar^0$.} In the weak-coupling expansion each loop costs a factor of $g^2$, so a term of order $g^0$ is of the order of a one-loop effect. Two consequences follow at once. First, the classical theory is that of Yang--Mills: the classical equations of motion, the classical vacua, which are the flat connections with arbitrary commuting holonomies, and the finite-action solutions, the monopole-instantons with action $S_0=8\pi^2/(g^2N)$ of \cref{sec:monopoles}, are untouched at leading order. Second, the deformation enters exactly where it is needed. Around a background $\bar A$ of holonomy $\bar\Omega$ the fluctuations of $A$ are of order $g$, and the effective potential at order $g^0$ is
\begin{equation}\label{eq:order-g0}
\kappa\,\Gamma^{-3}P[\bar\Omega]\;+\;\tfrac12\log\det S_W''[\bar A]\,\Big|_{\rm per\ site},
\end{equation}
the deformation evaluated on the background plus the one-loop determinant of pure Yang--Mills theory, with corrections of relative order $g^2$. The deformation competes with the one-loop potential on equal terms, and for $\kappa>1$ it wins (\cref{sec:oneloop}). With a coefficient of order $1/g^2$ the center would be unbroken too, but the classical theory would be a different one, with different classical solutions. We therefore keep
\begin{equation}\label{eq:kappa-window}
1<\kappa\ll\frac{1}{g^2N}.
\end{equation}
The lower limit is the one-loop threshold of \cref{res:window}. A fermion determinant is always a deformation of this kind: in quantum mechanics~\cite{BDSSU2015}, and in gauge theory, where adjoint fermions with periodic boundary conditions leave behind a double-trace potential for the holonomy with the sign opposite to that of the gluons~\cite{KUY2007}. The deformation \eqref{eq:P} is the one-loop potential of $\kappa$ massless Majorana flavors, with no fermions in the ultraviolet (\cref{sec:uv}).

\paragraph{Where it comes from: static adjoint defects.} What produces such a term? Matter that does not move. Put complex fermions in the adjoint representation at points of space, so that they can only wind the circle, periodic around it, and let their rest energies have the density of the modes of a massless field, $\kappa\,M^2dM/\pi^2$. Integrated out, they leave the deformation \eqref{eq:Sdef-cont}, for every gauge field and with the same $\kappa$ on every circle (\cref{res:defects-deform}). The gluons have this density with $\kappa=1$, so $\kappa$ is the ratio of two densities of states. On $\Z^4$ nothing is left of the defects (\cref{res:defects-decouple}), and since they do not move, the coupling runs as in Yang--Mills theory at every $L$.\footnote{Light adjoint fermions that move, periodic around the circle, generate a potential of the same kind~\cite{KUY2007}. With two flavors or more this is an equally good way to keep the center unbroken. But they change the ultraviolet: with $n_f$ Majorana flavors $b_0=(11-2n_f)N/3$.} So the deformation can be read as matter: the modes of a massless adjoint fermion, frozen in place. The details are in \cref{app:defects}. Below we work with the deformation itself, \eqref{eq:P}.

\paragraph{Local in three dimensions.} The Polyakov loop is not a local operator in four dimensions, and this is the objection most often raised against the deformation. We stress that it is not the right way to count. On $\R^3\times S^1_L$ at fixed $L$, every statement of this paper, clustering, the mass gap, the area law, reflection positivity, refers to the three long directions. Seen from there the theory can be written in three dimensions: on the lattice, a system on $\Z^3$ whose variable at the site $\vx$ is the whole fiber $\{U_\mu(\vx,x_4)\}_{\mu,x_4}\in SU(N)^{4\Gamma}$, with the Wilson action as a nearest-neighbor interaction and the deformation as a potential at each site; in the continuum, a three-dimensional gauge theory with a compact adjoint scalar, the holonomy, and a Kaluza--Klein tower. In a gauge where $A_4$ does not depend on $x_4$, $\Omega(\vx)=e^{iLA_4(\vx)}$, and $P[\Omega(\vx)]$ is a potential for the scalar field $A_4(\vx)$, as local as a Higgs potential. The four-dimensional ultraviolet behavior can be seen through the same three-dimensional window: summing the tower of W bosons reproduces the running of the four-dimensional coupling (\cref{sec:uv,app:running}).

\paragraph{Comparison with the Georgi--Glashow model.} In this language the theory is a close relative of Polyakov's second model~\cite{Polyakov1977}, the Georgi--Glashow model in three dimensions, in which an adjoint Higgs field breaks $SU(2)$ to $U(1)$ and the monopole-instantons of the broken theory give the photon a mass and confine. Here the Higgs field is the holonomy, its potential is the sum of what the gluons generate and of the deformation, and the theory is completed in the ultraviolet by four-dimensional Yang--Mills theory. One difference matters throughout. The Higgs field $\phi$ of the Georgi--Glashow model takes values in the Lie algebra; the holonomy $\Omega$ takes values in the group. When an algebra-valued field breaks $SU(N)$ to $U(1)^{N-1}$, the fundamental monopoles are those of the $N-1$ simple roots, $\alpha_1,\dots,\alpha_{N-1}$. The charge of the affine root, $\alpha_N=-(\alpha_1+\dots+\alpha_{N-1})$, is then carried only by their antimonopoles together, with action $(N-1)S_0$ in the BPS limit, when the eigenvalues are equally spaced and each monopole has action $S_0$. For $SU(2)$ there is no extra monopole at all: $\alpha_2=-\alpha_1$ is the charge of the antimonopole. For a group-valued field the eigenvalues live on a circle, and the affine root has a monopole of its own, the Kaluza--Klein monopole of Lee and Yi, and of Kraan and van Baal~\cite{LeeYi1998,KvB1998}, with the same action $S_0$ at the center-symmetric holonomy. For $SU(2)$ it is a second solution, which has the magnetic charge of the antimonopole and, being self-dual, the topological charge of the monopole. The gas therefore has $N$ kinds of monopole-instantons where the Georgi--Glashow model has $N-1$, and $\Zzero$ permutes them (\cref{sec:monopoles,fig:circle}).

\paragraph{Which holonomy.} On a lattice with a fixed number $\Gamma$ of sites around the circle the deformation can be built from the Polyakov loop $\Omega(\vx)$ as it stands, and this is what numerical simulations do~\cite{BonatiCardinaliDElia2018,BonatiCDM2019,AthenodorouCardinaliDElia2021}. On a fine lattice it cannot. The Polyakov loop is the world line of a static source, and it has the linear self-energy divergence of one~\cite{Polyakov1980,DotsenkoVergeles1980}: the fluctuations at the scale of the lattice spacing multiply each character of the loop by a factor,
\begin{equation}\label{eq:linear-div}
\chi_R(\Omega)\;\longrightarrow\;e^{-c\,C_R\,g^2(a)\,\Gamma}\;\chi_R(\Omega),
\end{equation}
with $C_R$ the Casimir of the representation and $c$ a positive number, and $g^2(a)\,\Gamma\to\infty$ as $a\to0$ at fixed $L$. A potential built from the bare loop at fixed $\kappa$ would be erased in the continuum limit. What the long-distance theory needs is not the bare loop but the holonomy of the gauge field at the scale of the circle, with the fluctuations at shorter scales removed.

\begin{result}[Definition]{(Holonomy at the scale $L$)}\label{res:holonomy}
A holonomy at the scale $L$, with smoothing fraction $0<\varrho\le1$, is a map $U\mapsto\Omega_L(\vx)\in SU(N)$. It is defined at every spatial site, for all lattice gauge fields outside a closed set of Haar measure zero that the symmetries below preserve. (If it is built on blocks, it has one value for each spatial block. This value belongs to the base point of the block, also in (H1), and it counts for all the sites of the block.) It is
\begin{enumerate}[label=(H\arabic*),leftmargin=3.2em,itemsep=1pt,topsep=2pt]
\item covariant: $\Omega_L(\vx)\to h(\vx,0)\,\Omega_L(\vx)\,h(\vx,0)^{-1}$ under a gauge transformation $h$; it commutes with the translations, rotations and reflections of the lattice in the three long directions (for a holonomy built on blocks, with those that map blocks to blocks), and with charge conjugation, $\Omega_L[U^*]=\Omega_L[U]^*$;
\item center covariant: $\Omega_L\to z\,\Omega_L$ under the center transformation by $z\in\Z_N$ around the circle, and invariant under the center transformations of the three long directions;
\item local in three dimensions: $\Omega_L(\vx)$ depends on the links within spatial distance $\varrho L$ of $\vx$, up to tails that decay faster than any exponential;
\item the Polyakov loop on smooth fields: near smooth fields $\Omega_L$ is defined, wherever it is defined it is a smooth function of the links, and $\Omega_L(\vx)=\Omega(\vx)$, up to the tails in (H3), when the links within distance $\varrho L$ of $\vx$ are constant and commute;
\item soft: it depends on the gauge field only through its average over the scale $\varrho L$. In a renormalization group that integrates the fluctuations scale by scale, $\Omega_L$ is a function of the block field at the scale $\varrho L$, and its correlation functions have a continuum limit without renormalization.
\end{enumerate}
\end{result}

\noindent Properties (H1)--(H4) are algebraic, and they are what the statements proved in this paper use. Property (H5) is what the continuum limit needs; it enters only through the ultraviolet input $\mathrm H_{\rm UV}$ of \cref{sec:status}. There are two natural constructions. The first is the block average. The gauge-covariant averaging maps of the renormalization group~\cite{Balaban1987,Balaban1985UV3}, iterated from the scale $a$ to the scale $\varrho L$, produce a gauge field $V$ on the lattice of spacing $\varrho L$, and $\Omega_L$ is its Polyakov loop, a product of $1/\varrho$ links. (We take averages in which, at every step, a new link depends only on the old links in the two blocks that it joins. The blocks are nested, so a link of $V$ then depends only on the links of $U$ in the two blocks that it joins. And we take averages that commute with the symmetries of the lattice that map blocks to blocks. For this a block needs an odd number of sites in each long direction, with its base point in the middle. If the number were even, the reflection through the middle of a block would move its base point, and (H1) would force $\Omega_L$ into the center $\Z_N$. An average with all these properties is written down in \cref{app:measure}.) With this choice (H3) holds strictly, and there is an exact identity: since the deformation depends on $U$ only through the block field,
\begin{equation}\label{eq:wilsonian}
Z=\int\prod dV\;\exp\Big(-S^{\rm YM}_{\rm eff}[V]-\frac{\kappa}{\Gamma^3}\sum_{\vx}P\big[\Omega(V)(\vx)\big]\Big),
\end{equation}
where $S^{\rm YM}_{\rm eff}$ is the effective action of \emph{pure} Yang--Mills theory at the scale $\varrho L$, obtained by integrating over $U$ at fixed block field. The deformed theory is pure Yang--Mills theory down to the scale of the circle, and the deformation is added there. The second construction is the gradient flow~\cite{Luscher2010}: the links are evolved by the flow of the Wilson action for a flow time $t$ with $\sqrt{8t}=\varrho L$, and $\Omega_L$ is the Polyakov loop of the flowed links. The flow is defined for every field, it is gauge covariant and commutes with the center transformations, so (H1) and (H2) hold exactly. (H3) holds with Gaussian tails, and so does (H4), since the flow notices a little of the field outside a patch. On a field that is constant and commuting everywhere (H4) is exact, and this is all that \cref{res:closed} uses. Correlation functions of flowed fields are finite without renormalization to all orders of perturbation theory~\cite{LuscherWeisz2011}, and flowed Polyakov loops serve as renormalized loops in lattice thermodynamics~\cite{PetreczkySchadler2015}; smoothed loops play the same role at large $N$~\cite{NarayananNeuberger2006}. In either construction the fluctuations of $\Omega_L$ around a background are controlled by $g^2(L)/\varrho$ instead of $g^2(a)\,\Gamma$, so all that is needed is $g^2(L)/\varrho\ll1$, and at leading order nothing below depends on the value of $\varrho$. It may be a fixed number or decrease slowly with the coupling; \cref{app:stop} says how small it should be for a monopole to be a smooth configuration of the block field. One price of the block average should be stated. The blocks sit at fixed positions, so the deformed theory has the translations and rotations of the block lattice, of spacing $\varrho L$, and not those of the fine lattice, also in the limit $a\to0$. On fields that vary slowly on that scale, which is all that the long-distance theory sees, this is a lattice artifact of the block lattice, and it disappears as $\varrho\to0$. The gradient flow keeps every symmetry of the fine lattice.

\emph{Why not for every field?} An average of group elements has to be projected back to the group, and this is impossible where they cancel. Such fields are rough, and all of them together have measure zero (\cref{app:measure}). Nothing in this paper notices them, and we set $P[\Omega_L]=0$ there.

\begin{result}[Proposition]{(The measure) \PROVED}\label{res:measure}
Let $\Omega_L$ satisfy (H1) and (H2), and let $\kappa\ge0$. Then:
\begin{enumerate}[label=(\roman*),leftmargin=2.2em,itemsep=1pt,topsep=2pt]
\item $e^{-S}$ is a positive, bounded, gauge-invariant function of the links, and \eqref{eq:Z} defines a probability measure. There is no sign problem. Moreover $0\le P[\Omega]\le\frac{\pi^2}{45}N^2$, so $0\le S_{\rm def}\le\kappa\,\frac{\pi^2N^2}{45}\,\Nbox^3$, at most $\kappa\,\frac{\pi^2N^2}{45}L^{-4}$ per unit four-volume.
\item The measure is invariant under the zero-form center symmetry $\Zzero$ of the circle, under the center transformations of the three long directions, and under charge conjugation.
\item If $\Omega_L(\vx)$ is a function of the links in the fibers over a spatial block containing $\vx$, as it is for the Polyakov loop itself, where the block is one site, and for a block average whose links around the circle are averages over one spatial block, the measure is reflection positive for the reflections in planes orthogonal to a long direction that lie between blocks. (On a torus such a reflection has two planes, opposite to each other, and both have to lie between blocks. So the number of blocks in this direction has to be even.) In infinite volume the translation by one block in a long direction is then represented by a self-adjoint contraction $\mathcal T$ on the Hilbert space of the reconstruction~\cite{OS1978} (\cref{res:existence}(iv)), and the mass gap is the rate of exponential clustering that the spectrum of $\mathcal T$ determines. For the Polyakov loop itself $\mathcal T$ is the transfer matrix, and it is positive~\cite{Luscher1977}.
\end{enumerate}
\end{result}

\noindent The proof is in \cref{app:measure}. Positivity is what allows probabilistic methods at all, and here it costs nothing: it holds for every lattice spacing, every $N$ and every $\kappa$. The bound in (i) is the Stefan--Boltzmann density of the gluons at temperature $1/L$. It says that the deformation is a bounded perturbation whose density falls as $L^{-4}$, and we come back to it in \cref{sec:plane}. Part (ii) says that the center symmetry is exact, all of it. In a periodic box it has the form $(\Z_N^{[0]})^4$, with one $\Z_N$ for each direction: the one of the circle is $\Zzero$, and the other three are what $\Zone$ becomes in a box. For (iii) the point is that the deformation is a sum over blocks, each of which lies on one side of the reflection plane, so that $e^{-S_{\rm def}}$ is a product of a function on one side and its reflection. Only planes between blocks qualify. Two such planes differ by a whole number of blocks, so what is positive is the translation by two blocks, $\mathcal T^2$, and this is enough to define the gap.

For the gradient flow this argument is not available. The flow smooths in all four directions, and the deformation of a site near a plane depends on the links on both sides of it. What does this imply? For the measure, nothing: it is positive, it has the symmetries of (ii), and clustering, the area law and every bound on expectation values keep their meaning. What is lost, on the lattice, is the Hilbert space, and with it the tools that rest on reflection positivity, chessboard bounds among them. The mass gap is then the rate of exponential clustering, a correlation length of the measure. At distances beyond the smoothing length $\varrho L$ we expect the Hamiltonian picture described below to hold all the same, but we do not prove it. So the existence of the limit, the ultraviolet hypothesis and the theorem for $SU(2)$ are stated with the block average (\cref{res:existence,res:HUV,res:su2main}), and the flow is the practical choice for simulations and for perturbation theory. The semiclassical analysis in between uses only (H1)--(H4), and at leading order it is the same for both.

There is a Hamiltonian way to say the same thing. With one of the long directions taken as Euclidean time, the circle is a direction of space, and the theory is the quantum mechanics of gauge fields on a space with one compact direction, $\R^2\times S^1$. The Polyakov loop is then a spatial Wilson loop around the compact direction, a function of the gauge field at a fixed time, and the deformation is a term in the Hamiltonian,
\begin{equation}
H=H^0_{\R^2\times S^1}+\frac{\kappa}{L^3}\int d^2x\;P\big[\Omega(x)\big],
\end{equation}
where $H^0_{\R^2\times S^1}$ is the Hamiltonian of Yang--Mills theory on $\R^2\times S^1$. In a box of finite area the new term is a bounded, gauge-invariant multiplication operator in the Schr\"odinger representation: a potential energy. On the lattice, when the holonomy is a function of the links of one time slice, as the Polyakov loop itself is, the transfer matrix of the deformed theory is $e^{-D/2}\,\mathcal T_W\,e^{-D/2}$, with $\mathcal T_W$ the transfer matrix of Wilson's theory and $D$ the multiplication operator by the deformation of one time slice. For the block average the translation $\mathcal T$ by one block takes its place (\cref{res:measure}). In both cases the deformed theory has a positive Hilbert space and a self-adjoint Hamiltonian, bounded below, for every $\kappa$. (For the block average it is $-\frac1{2\varrho L}\log\mathcal T^2$, on the states that $\mathcal T$ does not send to zero.) The circle is a direction of space throughout. Read with the circle as Euclidean time, the same measure would not be the thermal ensemble of Yang--Mills theory at temperature $1/L$, since the deformation is then not a term in a Hamiltonian; we never use that reading (\cref{app:existence}).

\section{Why this is Yang--Mills theory}\label{sec:why}

\paragraph{The same on $\R^4$, different on a circle.} In what sense is the deformed theory Yang--Mills theory? On $\R^4$ the answer is short. All that the deformation adds to the action is made of loops that wind the circle, and without a circle nothing of it is left. On the lattice this is exact, for every $N$ and every $\kappa$ (\cref{res:nothingleft}): as the lattice grows in all four directions, the expectation values and the correlators of gauge-invariant local observables, averaged over the translations of the lattice, tend to those of Wilson's theory on $\Z^4$, at every lattice spacing at which Wilson's theory itself has a single phase. (The average matters only if the construction of the holonomy marks some of the sites, as blocks do.) In this sense the definition of Yang--Mills theory on $\R^4$ is not unique, although the theory is.

What the definitions differ in is the circle. For the gauge groups $SU(N)$ and $SU(N)/\Z_N$ the difference is purely global~\cite{AST2013}. The correlators of local operators agree, on $\R^4$ and, vacuum by vacuum, on $\R^3\times S^1$, because a flat twist by the center can be moved out of every bounded region. Only the lines differ, and with them the number of vacua. Thermal and deformed Yang--Mills theory differ in more than that. At finite $L$ they share the ultraviolet: the local action, the running of the coupling down to the scale of the circle, and, up to powers of the distance over $L$, the correlators at short distances. Local expectation values are not the same: on a small circle the free energy densities differ by an amount of order $N^2/L^4$. As $L$ grows the differences go away (\cref{res:nothingleft,res:defects-decouple}). So $\kappa$ can be read as the choice of a circle, and we take one on which the long distances stay weakly coupled.

And in what sense is it Yang--Mills theory on the circle? We give three answers, each a precise statement. In 't~Hooft's large-$N$ limit the Wilson loops of the deformed theory on $\Z^3\times\Z_\Gamma$ obey the loop equations of Yang--Mills theory on $\Z^4$~\cite{UY2008}. In the ultraviolet, at every $N$, the deformed theory \emph{is} Yang--Mills theory: the same asymptotic freedom, with $b_0=\frac{11}{3}N$, which the small circle lets us see in three ways. At finite $N$, with $\kappa$ large enough, no phase transition is expected between small $L$ and large $L$, where thermal Yang--Mills theory has one, and the deformation switches itself off as $L$ grows. The first is a theorem, given factorization and an unbroken zero-form center symmetry, the second a computation, the third a conjecture (\cref{sec:plane}).

\subsection{Large \texorpdfstring{$N$}{N}: the loop equations}\label{sec:loopeq}

Eguchi and Kawai observed that at $N=\infty$ the loop equations of lattice Yang--Mills theory do not depend on the volume, provided the zero-form center symmetry of every compact direction is unbroken~\cite{EguchiKawai1982}. In the undeformed theory the proviso fails at weak coupling~\cite{BHN1982}, which is where the continuum limit is taken. Quenching~\cite{BHN1982,GrossKitazawa1982} and twisting~\cite{GAO1983} were the early remedies. Quenching, in the form that was tested, does not work: weak-coupling arguments and simulations give strong evidence that the equivalence breaks down in the quenched model, through correlations that develop between the different components of the gauge field~\cite{BringoltzSharpe2008} (a formulation meant to avoid this was given in~\cite{Neuberger2020}). Twisting works in a newer version: with the original, symmetric twist the center symmetry was found to break at large $N$ in simulations~\cite{TeperVairinhos2007,AHHI2008}, and with the modified twist of~\cite{GAO2010} no sign of breaking is seen. Periodic adjoint fermions are a later remedy~\cite{KUY2007}, and the double-trace deformation was introduced for exactly this purpose~\cite{UY2008}. The argument is given there with the Schwinger--Dyson equations for Wilson loops on the lattice, the Makeenko--Migdal equations~\cite{MakeenkoMigdal1979}. The double-trace term adds to them products of two loops that wind around the circle in opposite senses, and at $N=\infty$, with the center symmetry unbroken, these products vanish. We go through this argument here, because in this form one sees exactly what the deformation does and what it does not do, and we write it as a theorem. For this we keep the equation of each single link, for $SU(N)$ and with all its coefficients, and we state the symmetry assumption for the mean square of the loops that wind, so that factorization is assumed for contractible loops only. We write and draw the equations as in~\cite{KUY2003}, where the lattice loop equations of a theory and of its orbifold projections were compared to prove large-$N$ equivalences at strong coupling.

\begin{figure}[t]
\centering
\begin{tikzpicture}[x=0.34cm,y=0.34cm,
  lp/.style={line width=0.8pt,MidnightBlue,line join=round,line cap=round},
  ins/.style={line width=0.8pt,BrickRed,line join=round,line cap=round},
  vl/.style={line width=1.6pt,BrickRed,line cap=round},
  bk/.style={line width=0.5pt,black}]
\newcommand{\sites}[4]{\foreach \i in {#1,...,#2}{\foreach \j in {#3,...,#4}{\fill[gray!50] (\i,\j) circle (0.5pt);}}}
\newcommand{\tipat}[5][lp]{\draw[#1,-{Latex[length=3.4pt,width=3.4pt]}] (#2,#3) -- ($(#2,#3)!0.64!(#4,#5)$);}
\newcommand{\angL}[3]{\draw[bk] (#1,#2+#3) -- (#1-0.5,#2) -- (#1,#2-#3);}
\newcommand{\angR}[3]{\draw[bk] (#1,#2+#3) -- (#1+0.5,#2) -- (#1,#2-#3);}
\newcommand{\loopC}{\draw[lp] (0,0)--(3,0)--(3,2)--(0,2)--cycle;
  \tipat{0}{0}{3}{0}\tipat{3}{0}{3}{2}\tipat{1}{2}{0}{2}\tipat{0}{2}{0}{0}}
\node[font=\small] at (-2.2,1.25) {(a)};
\begin{scope}[shift={(1,0)}]
\sites{0}{3}{0}{3}\loopC
\draw[vl] (2,2)--(1,2);\tipat[vl]{2}{2}{1}{2}
\node[BrickRed,font=\footnotesize] at (1.5,2.85) {$\ell$};
\node[font=\footnotesize] at (1.5,-1.1) {$C$};
\end{scope}
\angL{0.4}{1.25}{2.0}\angR{4.6}{1.25}{2.0}
\node at (7.5,1.25) {$=\ \dfrac1\lambda\,\Big\{$};
\begin{scope}[shift={(10.6,0)}]
\sites{0}{3}{0}{3}
\draw[lp] (2,2)--(3,2)--(3,0)--(0,0)--(0,2)--(1,2);
\draw[ins] (2,2)--(2,3)--(1,3)--(1,2);
\tipat{0}{0}{3}{0}\tipat{3}{0}{3}{2}\tipat{0}{2}{0}{0}\tipat[ins]{2}{3}{1}{3}
\node[font=\footnotesize] at (1.5,-1.1) {$C\,p^{-1}$};
\end{scope}
\angL{10.0}{1.25}{2.0}\angR{14.2}{1.25}{2.0}
\node at (15.6,1.25) {$-$};
\begin{scope}[shift={(17.6,0)}]
\sites{0}{3}{0}{3}
\draw[lp] (1,2)--(0,2)--(0,0)--(3,0)--(3,2)--(2.4,2)--(2.4,2.36)--(1,2.36);
\draw[ins] (1,2.36)--(1,3)--(2,3)--(2,2)--(1,2);
\tipat{0}{0}{3}{0}\tipat{3}{0}{3}{2}\tipat{1}{2}{0}{2}\tipat{0}{2}{0}{0}
\tipat{2.4}{2.36}{0.95}{2.36}\tipat[ins]{1}{3}{2.1}{3}
\node[font=\footnotesize] at (1.5,-1.1) {$C\,p$};
\end{scope}
\angL{17.0}{1.25}{2.0}\angR{21.2}{1.25}{2.0}
\node at (22.6,1.25) {$+$};
\begin{scope}[shift={(24.6,0)}]
\sites{0}{3}{0}{3}
\draw[lp] (2,2)--(3,2)--(3,0)--(0,0)--(0,2)--(1,2);
\draw[ins] (2,2)--(2,1)--(1,1)--(1,2);
\tipat{0}{0}{3}{0}\tipat{3}{0}{3}{2}\tipat{0}{2}{0}{0}\tipat[ins]{2}{1}{1}{1}
\node[font=\footnotesize] at (1.5,-1.1) {$C\,p'^{\,-1}$};
\end{scope}
\angL{24.0}{1.25}{2.0}\angR{28.2}{1.25}{2.0}
\node at (29.6,1.25) {$-$};
\begin{scope}[shift={(31.6,0)}]
\sites{0}{3}{0}{3}
\draw[lp] (1,2)--(0,2)--(0,0)--(3,0)--(3,2)--(2.4,2)--(2.4,1.64)--(1,1.64);
\draw[ins] (1,1.64)--(1,1)--(2,1)--(2,2)--(1,2);
\tipat{0}{0}{3}{0}\tipat{3}{0}{3}{2}\tipat{1}{2}{0}{2}\tipat{0}{2}{0}{0}
\tipat{2.4}{1.64}{0.95}{1.64}\tipat[ins]{1}{1}{2.1}{1}
\node[font=\footnotesize] at (1.5,-1.1) {$C\,p'$};
\end{scope}
\angL{31.0}{1.25}{2.0}\angR{35.2}{1.25}{2.0}
\node at (38.4,1.25) {$+\ \cdots\ \Big\}$};
\node[font=\small] at (-2.2,-8) {(b)};
\node[font=\footnotesize,anchor=west] at (0,-5.3) {$\ell$ passed twice, in opposite directions:};
\node[font=\footnotesize,anchor=west] at (20,-5.3) {$\ell$ passed twice, in the same direction:};
\begin{scope}[shift={(1,-9)}]
\sites{0}{5}{0}{2}
\draw[lp] (2,0.83)--(2,0)--(0,0)--(0,2)--(2,2)--(2,1.17);
\draw[lp] (3,1.17)--(3,2)--(5,2)--(5,0)--(3,0)--(3,0.83);
\draw[ins] (2,0.83)--(3,0.83) (3,1.17)--(2,1.17);
\tipat{0}{2}{0}{0}\tipat{5}{0}{5}{2}\tipat{0}{0}{2}{0}\tipat{5}{2}{3}{2}
\node[BrickRed,font=\footnotesize] at (2.5,1.85) {$\ell$};
\node[font=\footnotesize] at (2.5,-1.1) {$C$};
\end{scope}
\angL{0.4}{-8}{1.7}\angR{6.6}{-8}{1.7}
\node at (7.95,-8) {$-$};
\begin{scope}[shift={(9.9,-9)}]
\sites{0}{5}{0}{2}
\draw[lp] (0,0) rectangle (2,2);\draw[lp] (3,0) rectangle (5,2);
\tipat{0}{2}{0}{0}\tipat{0}{0}{2}{0}\tipat{5}{0}{5}{2}\tipat{5}{2}{3}{2}
\node[font=\footnotesize] at (1,-1.1) {$C_2$};
\node[font=\footnotesize] at (4,-1.1) {$C_1$};
\end{scope}
\angL{9.3}{-8}{1.7}\angR{15.5}{-8}{1.7}
\begin{scope}[shift={(21,-9)}]
\sites{0}{3}{0}{2}
\draw[lp] (1,1.17)--(0,1.17)--(0,2)--(2,2)--(2,0.83);
\draw[lp] (2,1.17)--(3,1.17)--(3,0)--(1,0)--(1,0.83);
\draw[ins] (1,1.17)--(2,1.17) (1,0.83)--(2,0.83);
\tipat{2}{2}{0}{2}\tipat{3}{0}{1}{0}
\tipat[ins]{1}{1.17}{2}{1.17}\tipat[ins]{1}{0.83}{2}{0.83}
\node[BrickRed,font=\footnotesize] at (2.55,1.66) {$\ell$};
\node[font=\footnotesize] at (1.5,-1.1) {$C$};
\end{scope}
\angL{20.4}{-8}{1.7}\angR{24.6}{-8}{1.7}
\node at (25.95,-8) {$+$};
\begin{scope}[shift={(27.9,-9)}]
\sites{0}{5}{0}{2}
\draw[lp] (1,1)--(0,1)--(0,2)--(2,2)--(2,1);
\draw[lp] (4,1)--(5,1)--(5,0)--(3,0)--(3,1);
\draw[ins] (1,1)--(2,1) (3,1)--(4,1);
\tipat{2}{2}{0}{2}\tipat{5}{0}{3}{0}
\tipat[ins]{1}{1}{2}{1}\tipat[ins]{3}{1}{4}{1}
\node[font=\footnotesize] at (1,-1.1) {$C_1$};
\node[font=\footnotesize] at (4,-1.1) {$C_2$};
\end{scope}
\angL{27.3}{-8}{1.7}\angR{33.5}{-8}{1.7}
\end{tikzpicture}
\caption{The loop equations \eqref{eq:MM} and \eqref{eq:SD} in pictures, drawn in the manner of~\cite{KUY2003}. Angular brackets are expectation values, each closed path is one trace, and a link that is passed twice is drawn as two lines. (a)~A path $C$ that passes once through $\ell$. In $Cp^{-1}$ the link $\ell$ is replaced by the other three sides of the plaquette, and in $Cp$ the path goes around the plaquette as well and passes $\ell$ twice. Shown are the two plaquettes $p$, $p'$ in the plane of the drawing; the dots stand for the four that leave it. (b)~When $C$ itself passes twice through $\ell$, the left side also contains the product of the two paths into which $C$ splits there, with a minus sign for opposite directions and a plus sign for the same direction. The takeaway: the equations are geometric. The coupling enters only as $1/\lambda$, and the size of the lattice only through which paths close and which links coincide.}
\label{fig:loopeq}
\end{figure}
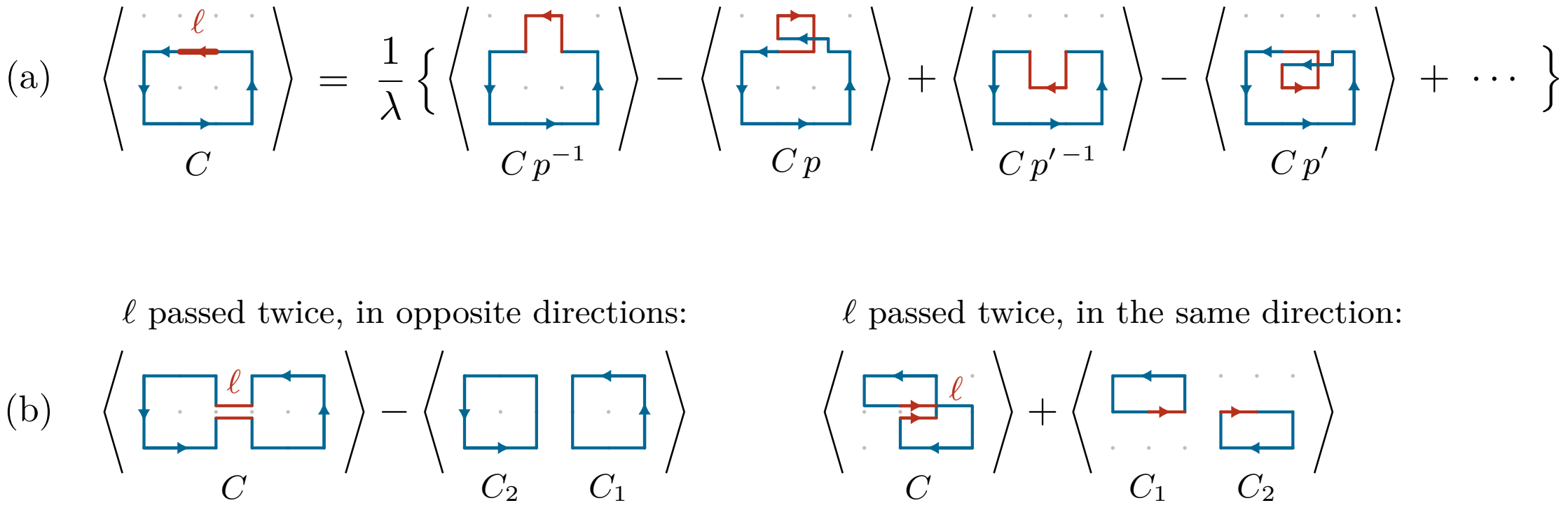

Let $\lambda=g^2N$, and let $W(C)=\frac1N\tr U_C$ for a closed lattice path $C=\ell_1\ell_2\cdots\ell_n$, with $U_C=U_{\ell_1}\cdots U_{\ell_n}$ and $\ell=\ell_1$ its first link. The invariance of the Haar measure under $U_\ell\to e^{i\epsilon T^a}U_\ell$ gives one identity for each closed path and each of its links.

\paragraph{On $\Z^4$.} Take Wilson's theory in infinite volume, and suppose that at $N=\infty$ the expectation of a product of Wilson loops is the product of the expectations. The identity is then a closed set of equations for the limits $w(C)=\lim_{N\to\infty}\langle W(C)\rangle$,
\begin{equation}\label{eq:MM}
w(C)+\sum_{k\ne1:\,\ell_k=\ell}w(C_1)\,w(C_2)-\sum_{k:\,\ell_k=\ell^{-1}}w(C_1)\,w(C_2)=\frac1\lambda\sum_{p\ni\ell}\Big[w(Cp^{-1})-w(Cp)\Big].
\end{equation}
On the left, the sums run over the other passages of $C$ through the link $\ell$, in either direction, and $C_1$, $C_2$ are the two closed paths into which $C$ splits there (\cref{fig:loopeq}b). On the right, $p$ runs over the six plaquettes that start with $\ell$, and $Cp$ is $C$ followed by $p$. In $Cp^{-1}$ the link $\ell$ meets its inverse and cancels, so that $\ell$ is replaced by the other three sides of the plaquette, while $Cp$ passes through $\ell$ twice (\cref{fig:loopeq}a). This is the lattice form of the equations that Makeenko and Migdal derived for multicolor QCD in the continuum~\cite{MakeenkoMigdal1979}. The complete lattice equations at $N=\infty$, with string rearrangement as well as string splitting, are those of~\cite{Wadia1981}. That they differ from the continuum equations is traced there to the regularization of the path where it intersects itself. Summed over the links of $C$, \eqref{eq:MM} is the loop equation in the form of~\cite{KUY2003}.

\paragraph{On $\Z^3\times\Z_\Gamma$.} For the deformed theory \eqref{eq:action} the same step gives an identity that is exact at every $N$, with no assumption about factorization or about the center symmetry (\cref{app:loopeq}):
\begin{multline}\label{eq:SD}
\big\langle W(C)\big\rangle+\sum_{k\ne1:\,\ell_k=\ell}\big\langle W(C_1)W(C_2)\big\rangle-\sum_{k:\,\ell_k=\ell^{-1}}\big\langle W(C_1)W(C_2)\big\rangle\\
=\frac1\lambda\sum_{p\ni\ell}\big\langle W(Cp^{-1})-W(Cp)\big\rangle+\mathcal D_\ell(C)+r_\ell(C).
\end{multline}
Apart from the remainder $r_\ell(C)$, it differs from \eqref{eq:MM} in three ways. The products $\langle W(C_1)W(C_2)\rangle$ are kept as they stand, because for paths that wind around the circle factorization is exactly what is in question. There are more of them: a path can pass twice through one link of $\Z^3\times\Z_\Gamma$ where its lift to $\Z^4$ passes through two different links, one or more turns of the circle apart, and it then splits into two paths that wind around the circle in opposite senses. And there is an extra term, $\mathcal D_\ell(C)$, the contribution of the deformation.

The remainder $r_\ell(C)$, given in \eqref{eq:SDexact}, distinguishes $SU(N)$ from $U(N)$. Two of its three terms carry a factor $1/N^2$. The third is the connected correlator $-\frac2\lambda\sum_{p\ni\ell}\langle{\rm Im}\,W(C)\,{\rm Im}\,W(p)\rangle$, of order $1/N^2$ by 't~Hooft's counting, $N\to\infty$ at fixed $\lambda$ and $\Gamma$. We need only that it vanishes in this limit.

For the Polyakov loop itself, $\Omega_L=\Omega$, the extra term is zero on the links in the long directions, and on a link around the circle it is
\begin{equation}\label{eq:Dterm}
\mathcal D_\ell(C)=\frac{2\kappa}{\pi^2\Gamma^3}\sum_{n=1}^{\infty}\frac{1}{n^3}\,\Big\langle W\big(C\,\Omega_\ell^{\,n}\big)\,\overline{W(\Omega^n)}-W\big(C\,\Omega_\ell^{-n}\big)\,W(\Omega^n)\Big\rangle,
\end{equation}
where $\Omega_\ell$ is the Polyakov loop that starts with $\ell$, and $W(\Omega^n)=\frac1N\tr\Omega_\ell^{\,n}$ winds in the same sense as $\ell$.

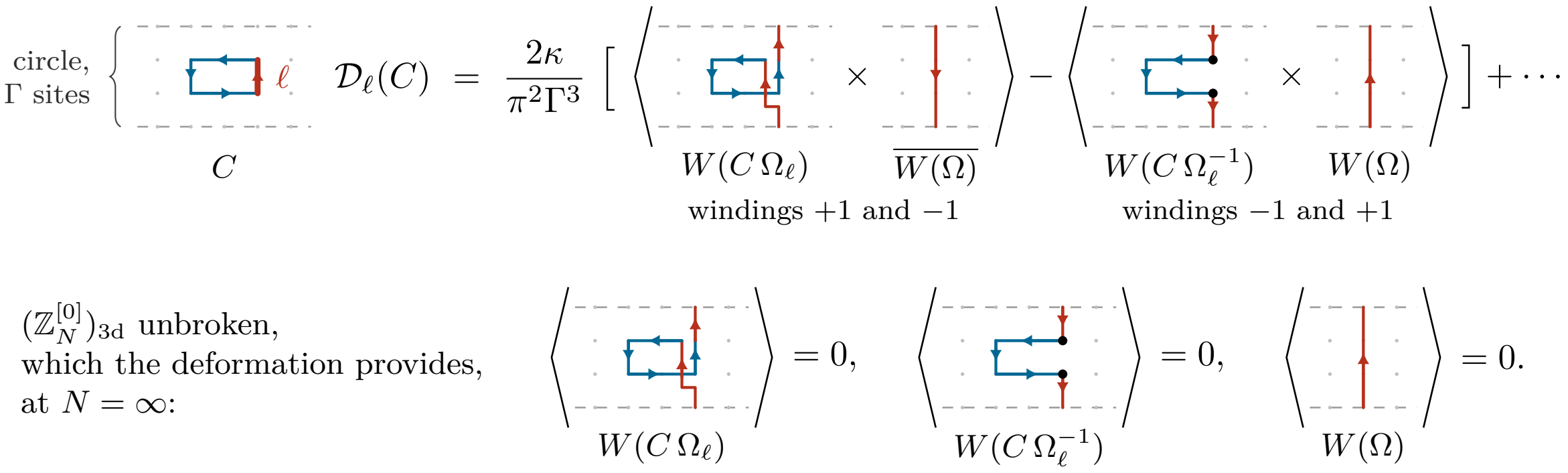
\begin{figure}[t]
\centering
\begin{tikzpicture}[x=0.33cm,y=0.33cm,
  lp/.style={line width=0.8pt,MidnightBlue,line join=round,line cap=round},
  ins/.style={line width=0.8pt,BrickRed,line join=round,line cap=round},
  vl/.style={line width=1.6pt,BrickRed,line cap=round},
  bk/.style={line width=0.5pt,black},
  idline/.style={gray!75,dashed,line width=0.5pt}]
\newcommand{\sites}[4]{\foreach \i in {#1,...,#2}{\foreach \j in {#3,...,#4}{\fill[gray!50] (\i,\j) circle (0.5pt);}}}
\newcommand{\tipat}[5][lp]{\draw[#1,-{Latex[length=3.4pt,width=3.4pt]}] (#2,#3) -- ($(#2,#3)!0.64!(#4,#5)$);}
\newcommand{\angL}[3]{\draw[bk] (#1,#2+#3) -- (#1-0.5,#2) -- (#1,#2-#3);}
\newcommand{\angR}[3]{\draw[bk] (#1,#2+#3) -- (#1+0.5,#2) -- (#1,#2-#3);}
\newcommand{\strip}[1]{\draw[idline] (-0.6,0)--(#1+0.6,0);\draw[idline] (-0.6,3)--(#1+0.6,3);\sites{0}{#1}{0}{3}}
\newcommand{\pathopen}{\draw[lp] (3,2)--(1,2)--(1,1)--(3,1);
  \tipat{3}{2}{1}{2}\tipat{1}{2}{1}{1}\tipat{1}{1}{3}{1}
  \draw[ins] (3,3)--(3,2);\draw[ins] (3,1)--(3,0);
  \tipat[ins]{3}{3}{3}{2.05}\tipat[ins]{3}{1}{3}{0.05}
  \fill[black] (3,2) circle (1.3pt);\fill[black] (3,1) circle (1.3pt);}
\newcommand{\pathtwice}{\draw[lp] (2.6,2)--(1,2)--(1,1)--(3,1)--(3,2);
  \draw[ins] (3,2)--(3,3);
  \draw[ins] (3,0)--(3,0.6)--(2.6,0.6)--(2.6,2);
  \tipat{1}{1}{2.5}{1}\tipat{2.6}{2}{1}{2}\tipat{1}{2}{1}{1}\tipat{3}{1}{3}{2.25}
  \tipat[ins]{3}{2}{3}{3.1}\tipat[ins]{2.6}{0.9}{2.6}{1.85}}
\newcommand{\polup}{\draw[ins] (1,0)--(1,3);\tipat[ins]{1}{0}{1}{2.6}}
\newcommand{\poldown}{\draw[ins] (1,3)--(1,0);\tipat[ins]{1}{3}{1}{0.4}}
\begin{scope}[shift={(4.8,0)}]
\strip{4}
\draw[lp] (1,1)--(3,1)--(3,2)--(1,2)--cycle;
\tipat{1}{1}{3}{1}\tipat{3}{2}{1}{2}\tipat{1}{2}{1}{1}
\draw[vl] (3,1)--(3,2);\tipat[vl]{3}{1}{3}{2.15}
\node[BrickRed,font=\footnotesize] at (3.75,1.5) {$\ell$};
\node[font=\footnotesize] at (2,-1.2) {$C$};
\draw[decorate,decoration={brace,amplitude=3pt},gray!50!black,line width=0.4pt] (-1.1,0)--(-1.1,3);
\node[font=\scriptsize,gray!35!black,align=right,anchor=east] at (-1.6,1.5) {circle,\\$\Gamma$ sites};
\end{scope}
\node[font=\small] at (14.3,1.5) {$\mathcal D_\ell(C)\ =\ \dfrac{2\kappa}{\pi^2\Gamma^3}\ \Big[$};
\begin{scope}[shift={(20.4,0)}]
\strip{4}\pathtwice
\node[font=\footnotesize] at (2,-1.2) {$W(C\,\Omega_\ell)$};
\end{scope}
\node[font=\small] at (25.75,1.5) {$\times$};
\begin{scope}[shift={(27.1,0)}]
\strip{2}\poldown
\node[font=\footnotesize] at (1,-1.2) {$\overline{W(\Omega)}$};
\end{scope}
\angL{19.6}{1.5}{2.1}\angR{29.9}{1.5}{2.1}
\node[font=\scriptsize] at (24.75,-2.55) {windings $+1$ and $-1$};
\node[font=\small] at (31.25,1.5) {$-$};
\begin{scope}[shift={(33.4,0)}]
\strip{4}\pathopen
\node[font=\footnotesize] at (2,-1.2) {$W(C\,\Omega_\ell^{-1})$};
\end{scope}
\node[font=\small] at (38.75,1.5) {$\times$};
\begin{scope}[shift={(40.1,0)}]
\strip{2}\polup
\node[font=\footnotesize] at (1,-1.2) {$W(\Omega)$};
\end{scope}
\angL{32.6}{1.5}{2.1}\angR{42.9}{1.5}{2.1}
\node[font=\scriptsize] at (37.75,-2.55) {windings $-1$ and $+1$};
\node[font=\small,anchor=west,inner sep=1pt] at (43.7,1.5) {$\Big]+\cdots$};
\node[font=\footnotesize,align=left,anchor=west] at (0.3,-6.9) {$\Zzero$ unbroken,\\which the deformation provides,\\at $N=\infty$:};
\begin{scope}[shift={(17.9,-8.4)}]
\strip{4}\pathtwice
\node[font=\footnotesize] at (2,-1.2) {$W(C\,\Omega_\ell)$};
\end{scope}
\angL{17.1}{-6.9}{2.1}\angR{22.7}{-6.9}{2.1}
\node[font=\small,anchor=west] at (23.4,-6.9) {$=0,$};
\begin{scope}[shift={(28.9,-8.4)}]
\strip{4}\pathopen
\node[font=\footnotesize] at (2,-1.2) {$W(C\,\Omega_\ell^{-1})$};
\end{scope}
\angL{28.1}{-6.9}{2.1}\angR{33.7}{-6.9}{2.1}
\node[font=\small,anchor=west] at (34.4,-6.9) {$=0,$};
\begin{scope}[shift={(39.9,-8.4)}]
\strip{2}\polup
\node[font=\footnotesize] at (1,-1.2) {$W(\Omega)$};
\end{scope}
\angL{39.1}{-6.9}{2.1}\angR{42.7}{-6.9}{2.1}
\node[font=\small,anchor=west] at (43.4,-6.9) {$=0.$};
\end{tikzpicture}
\caption{Why a term of order $N^2$ in the action drops out of the planar equations: the argument of~\cite{UY2008}, drawn. The circle is vertical, and the two dashed lines are identified. Above: the term $\mathcal D_\ell(C)$ of \eqref{eq:Dterm}, which the deformation adds to the loop equation of a contractible path $C$; shown is its part of winding one. Each bracket holds a product of two traces, separated by $\times$: the path $C$ with a turn around the circle inserted at $\ell$, in one sense or in the other, and a Polyakov loop that winds the opposite way. (In the second bracket the link $\ell$ cancels.) The product is neutral under the zero-form center symmetry $\Zzero$, but each factor carries charge. Below: when $\Zzero$ is unbroken, which is what the deformation provides, the loops that wind vanish at $N=\infty$, and with them every such product. When $\Zzero$ is broken, the products are of order one and stay: this is how volume independence fails in the undeformed theory at weak coupling. The takeaway: the deformation enters the loop equations only through loops that wind, and it is the deformation that makes them vanish. With the center unbroken it drops out, and neither $\kappa$ nor $\Gamma$ is left in \eqref{eq:MM}.}
\label{fig:dtdrop}
\end{figure}

The deformation can be counted in two ways, and they pull in opposite directions. In the counting of $\hbar$, whose role is played by the 't~Hooft coupling, it is a quantum effect: the Wilson action is of order $1/\lambda$ and the deformation of order $\lambda^0$, which is why $\mathcal D$ enters \eqref{eq:SD} without the factor $1/\lambda$ of the plaquette terms. In the counting of $N$ it is not a correction at all. It is of order $N^2$, like the Wilson action, as it must be to compete with the potential of the $N^2$ gluons, and accordingly $\mathcal D$ is of order one: the deformation belongs to the leading order of 't~Hooft's expansion, in which it is $1/N^2$ that takes the place of $\hbar$~\cite{Yaffe1982}. How, then, can a term of order $N^2$ in the action leave the string tension and the mass gap unchanged at leading order in $N$? The question was put to the author by E.~Witten, during a seminar, and the answer given there was a drawing of the argument in~\cite{UY2008}, \cref{fig:dtdrop}. Every term of $\mathcal D$ is a product of two traces that wind around the circle in opposite senses. The product is neutral under $\Zzero$, but each factor carries center charge, and it vanishes at $N=\infty$ if the symmetry is unbroken.

\begin{result}[Proposition]{(Loop equations at $N=\infty$, after~\cite{UY2008}) \PROVED}\label{res:loopeq}
Fix $\lambda$, $\kappa$ and $\Gamma$, as in 't~Hooft's limit, and let $\langle\,\cdot\,\rangle_N$ be the expectation in the deformed theory \eqref{eq:action}, with $\Omega_L=\Omega$, on the torus $\Z^3_{\Gamma\Nbox}\times\Z_\Gamma$, or, for $\Nbox=\infty$, in a limit of these tori. Assume that, as $N\to\infty$, for all fixed closed paths:
\begin{enumerate}[label=(A\arabic*),leftmargin=3.2em,itemsep=1pt,topsep=2pt]
\item (factorization) $\langle W(C_1)W(C_2)\rangle_N-\langle W(C_1)\rangle_N\langle W(C_2)\rangle_N\to0$ for contractible $C_1$, $C_2$;
\item (unbroken zero-form center symmetry) $\langle|W(C)|^2\rangle_N\to0$ for every $C$ with nonzero winding number around the circle or, if $\Nbox<\infty$, around a long direction.
\end{enumerate}
Let $w(C)$ be a limit point of $\langle W(C)\rangle_N$ on the contractible paths, and lift it to the closed paths $\tilde C$ of $\Z^4$ by the covering map $\pi:\Z^4\to\Z^3_{\Gamma\Nbox}\times\Z_\Gamma$, $\tilde w(\tilde C)=w(\pi\tilde C)$. Then $\tilde w$ satisfies \eqref{eq:MM}, the loop equations of Wilson's lattice gauge theory on $\Z^4$ at the same $\lambda$, for every closed path of $\Z^4$ and each of its links. Neither $\Gamma$ nor $\kappa$ appears.
\end{result}

\noindent With the deformation the center is stable, and once it is, the deformation is gone from the planar equations.\footnote{``In a sense, the deformation, after doing the good deed, sequesters itself''~\cite{Unsal2010}. The words come from a conversation, see \cref{sec:personal}.} The proof is short (\cref{app:loopeq}). Since $|W|\le1$, the Cauchy--Schwarz inequality and (A2) remove every term of \eqref{eq:SD} that contains a path with nonzero winding. This is all of $\mathcal D_\ell(C)$, uniformly in $N$ because $\sum_nn^{-3}$ converges, and it is those splittings of a contractible $C$ in which $C_1$ and $C_2$ wind in opposite senses. The splittings that remain are precisely the self-intersections of the lift of $C$ to $\Z^4$, and by (A1) they factorize. The same assumption, with charge conjugation, removes the connected correlator in the remainder. For a holonomy at the scale $L$ the term $\mathcal D$ is a different function of the links, but it is again a sum of products of a function of center charge $n$ with one of charge $-n$, and the same conclusion holds when the traces of the powers of $\Omega_L$ are continuously differentiable functions of the links, with derivatives that are bounded uniformly in $N$ (\cref{app:loopeq}).

Notice that (A2) is a statement about the limit $N\to\infty$, and that it is not automatic. At finite $N$ and on a finite torus $\langle W(C)\rangle=0$ for every path whose winding number is not a multiple of $N$, whatever the dynamics, because a symmetry does not break in a system with finitely many degrees of freedom. The limit $N\to\infty$ is a thermodynamic limit, and in it the center symmetry of a periodic direction can break at a fixed volume, as it does in the undeformed theory at weak coupling~\cite{BHN1982,KNN2003}. What tells the two cases apart is the mean square $\langle|W(C)|^2\rangle$: as $N\to\infty$ it tends to zero when the symmetry is unbroken, and it stays of order one when it is broken, the vanishing expectation being then an average over the broken states. This is why (A2) is stated for the mean square.

In~\cite{UY2008} this argument is given for the statement that in 't~Hooft's limit the deformed theory, at any fixed $L$, is equivalent to the undeformed theory in infinite volume. What does \cref{res:loopeq} say, and what does it not say? The exact identity \eqref{eq:SDexact} is an integration by parts on the group, valid for every $N$; for Wilson's action such finite-$N$ master loop equations are theorems~\cite{Chatterjee2019,ShenSmithZhu2022,Jafarov2016}. Factorization, and the uniqueness of the solution of \eqref{eq:MM}, are proved at strong bare coupling~\cite{Chatterjee2019,Jafarov2016}. At weak coupling both are open, on $\Z^4$ as much as here, and so is the size of the connected correlators in \eqref{eq:SDexact} when $N$ is large but finite. 't~Hooft's counting suggests $1/N^2$ for fixed loops at fixed $L$. In the abelian regime, which reaches large $N$ in a different way, it must not be assumed: there the error is of order $1/N$ (\cref{sec:larger}). \Cref{res:loopeq} is therefore a statement about equations and not yet about their solutions: where the solution is unique, the planar Wilson loops of the deformed theory on $\Z^3\times\Z_\Gamma$, for every $\Gamma\ge1$, are those of Yang--Mills theory on $\Z^4$. The deformation has left the planar equations, and in exchange it offers a regime, the small circle, in which the loops can be computed at weak coupling.

\paragraph{Where the equations suffice.} The drawing answers half of the question: the \emph{equations} do not change. Whether the \emph{vacuum} changes is a question about their solutions. At strong bare coupling, where the solution is unique, the equations suffice. Elsewhere they do not. They are conditions of stationarity, and they do not tell a minimum from a saddle: on a small circle without the deformation there is still a center-symmetric stationary point, and it solves the same equations; but it sits on top of the potential of~\cite{GPY1981} and is not the vacuum. Away from strong coupling the equations have to be supplemented by inequalities. The bootstrap adds to them the positivity of certain matrices of Wilson loops, and obtains bounds on their solutions~\cite{AndersonKruczenski2017,KazakovZheng2022}. In probability the equations have returned through derivations and surface expansions~\cite{Chatterjee2019,ShenSmithZhu2022,CaoParkSheffield2023}, first for $SO(N)$. (That $O(N)$, $U(N)$ and $Sp(N)$ have the same planar equations, up to a rescaling of the coupling, was found by Lovelace in 1982~\cite{Lovelace1982}.\footnote{This holds on every lattice, also on one with a circle, and it has a consequence for the center. The center of $O(N)$ and $Sp(N)$ knows the winding number $n$ of a loop only modulo two. But in the planar equation of a loop that winds, every term contains a loop that winds. So at strong coupling, where the equations fix the loops, all of these vanish at $N=\infty$, for every $n\neq0$, as they do for $U(N)$: the larger center symmetry is emergent, as in the orientifold theories of~\cite{ASU2008}. In~\cite{Lovelace1982} the equivalence was taken as an argument against monopoles, which were counted by the center. The monopoles of \cref{sec:monopoles} are counted by the affine simple roots, and a simple group of rank $r$ has $r+1$ of them, whatever its center is~\cite{ArgyresUnsal2012}.}) An inequality of a second kind is that the vacuum minimizes the energy, and the language for it is Yaffe's formulation of the large-$N$ limit as a classical mechanics of coherent states~\cite{Yaffe1982}. Large-$N$ equivalences were put in that form in~\cite{KUY2004}, volume independence among them~\cite{KUY2007}, and~\cite{UY2008} points to it for the deformed theory, because the loop equations may have more than one solution. So we do not say that the two theories are the same at $N=\infty$. We say that, with $\Zzero$ unbroken, they have the same loop equations, and the same planar loops where these equations fix them.

Assumption (A2) is the only place where the deformation matters, and it is exactly where the undeformed theory fails. At strong coupling (A2) holds with or without the deformation. At weak coupling, $\lambda(L)\ll1$, the loops of low winding are decided by the one-loop potential of \cref{sec:oneloop}. For $\kappa<1$ the eigenvalues of $\Omega$ collapse to a point and $\langle|W(\Omega)|^2\rangle$ stays of order one. For $\kappa>1$ the only minimum of the one-loop potential is the center-symmetric holonomy (\cref{res:window}), so that at this order the Polyakov loops of fixed winding vanish as $N\to\infty$.

At finite $N$ the one-loop potential decides the holonomy once $NL\Lambda\ll1$. At $N=\infty$ and fixed $L$ there is no such regime. The term of winding $n$ in the potential of the gluons comes from gluons that travel $n$ times around the circle, its scale is $nL$, and one loop decides only the windings with $nL\Lambda\ll1$. For the others (A2) is an assumption, the continuity question of \cref{res:continuity} at $N=\infty$. (For larger $N$ the coefficients of the high windings may have to be taken larger, as the deformation of~\cite{UY2008} allows.)

\paragraph{Vacuum and spectrum.} If Wilson loops factorize at $N=\infty$, is the theory given by their expectation values alone? It is not. The connected correlators vanish only because of the normalization $W=\frac1N\tr U$. The right objects are the rescaled ones~\cite{KUY2003,KUY2004},
\begin{equation}
G_n(C_1,\dots,C_n)=N^{2(n-1)}\,\big\langle W(C_1)\cdots W(C_n)\big\rangle_{\rm conn},
\end{equation}
which by 't~Hooft's counting have finite limits at $N=\infty$ (for $G_2$ at strong coupling this is a theorem~\cite{Jafarov2016}). To drop them is to drop the physics. The expectation values contain the energy density of the vacuum and the string tension. The glueball masses are in the decay of $G_2$, and the glueball couplings are in $G_3$ and higher. In the classical mechanics of coherent states the expectation values are the position of the minimum, the masses are the frequencies of the small oscillations about it, and the couplings are the anharmonic terms~\cite{Yaffe1982,KUY2004}.

The loop equations go on, one level at a time. The equation for $G_2$ is linear. Its coefficients and its source are made of the expectation values $w$, and the source is there only where the two loops share a link~\cite{KUY2003}. With $\Zzero$ unbroken the loops that wind drop out of it too, and with them the deformation~\cite{UY2008}. Volume independence takes the form of a sum over images~\cite{KUY2007}: $G_2$ on $\Z^3\times\Z_\Gamma$ is the sum of $G_2$ on $\Z^4$ over the translates of one of the two loops by multiples of $\Gamma$ around the circle. This is how the propagator of a free particle on a circle is made from the one on a line, and at $N=\infty$ the glueballs are free. The circle quantizes their momentum in units of $2\pi/L$ and leaves their masses as they are, and one reads the masses off in the three long directions. \Cref{res:loopeq} is the first level of this. For $G_2$ we quote the result.

\subsection{The ultraviolet: the same beta function}\label{sec:uv}

The second answer does not need large $N$. The deformation is soft: it is built from the holonomy at the scale $L$, and it carries no power of $1/g^2$. The fluctuations at scales shorter than $L$ do not see it; with the block-average construction this is the exact identity \eqref{eq:wilsonian}. The ultraviolet divergences, the counterterms, and the renormalization group between the lattice spacing and the circle are therefore those of pure Yang--Mills theory, at every $N$:
\begin{equation}\label{eq:beta}
\mu\frac{dg}{d\mu}=-\frac{b_0}{16\pi^2}\,g^3-\frac{b_1}{(16\pi^2)^2}\,g^5+\dots,\qquad b_0=\frac{11}{3}N,\qquad b_1=\frac{34}{3}N^2 .
\end{equation}
Integrated up to $\mu=1/a$, this is the bare coupling \eqref{eq:bare}, with $\frac{17N}{11}=\frac{b_1}{2b_0}$. There is nothing in the ultraviolet but gluons. What the small circle adds is that the coefficient $b_0$ can be \emph{seen} in the long-distance theory, and in three independent ways.

\begin{figure}[!t]
\centering
\includegraphics[width=0.88\textwidth]{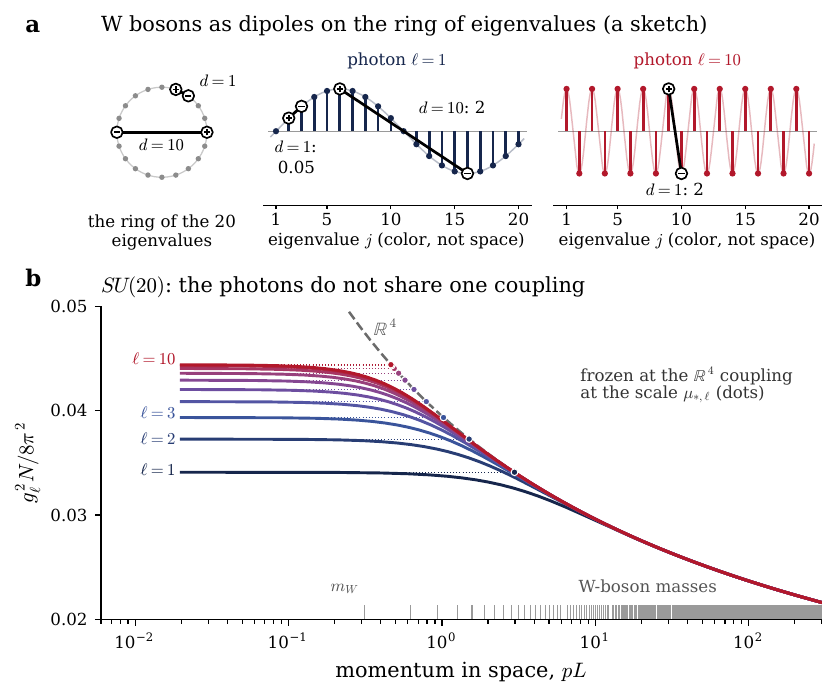}
\caption{The photons do not share one coupling. (a)~Why, for $SU(20)$; a sketch. The waves are in color and not in space: a photon is a diagonal matrix, and the stems are its entries along the ring of the eigenvalues, cut open. A W boson is a dipole between two eigenvalues, $d$ steps apart, and the numbers are its couplings $2\sin^2(\pi\ell d/N)$ to the photon. The lightest W boson, $d=1$, hardly feels the photon $\ell=1$, and it feels the photon $\ell=10$ with full strength. (b)~The one-loop couplings against the momentum $p$ in space, for $L\Lambda=10^{-3}$ (\cref{res:running}). Above $pL\approx10$ there is one curve, the coupling on $\R^4$ (dashed). Below, there are ten, one for each $\ell=1,\dots,10$ (the mode $N-\ell$ has the coupling of the mode $\ell$). Each freezes at the value of the $\R^4$ coupling at the scale $\mu_{*,\ell}=1.48\,m_W/\sin(\pi\ell/N)$ (dots). The takeaway: every photon freezes at the $\R^4$ coupling at a scale of $1.48\,m_W$ or more, so for $NL\Lambda\ll1$ the whole flow from the cutoff down stays at weak coupling.}
\label{fig:running}
\end{figure}

\emph{Through the three-dimensional window.} In the center-symmetric background the off-diagonal gluons are massive vector fields in three dimensions, a tower of W bosons with masses $\frac{2\pi}{L}|k+\frac dN|$, $k\in\Z$, $d=1,\dots,N-1$. Each of them is a field of a super-renormalizable three-dimensional theory, and its contribution to the coupling of the Cartan photons is finite: a power of its mass, not a logarithm. The logarithm of four dimensions is the sum over the tower. \Cref{app:running} carries this out with every threshold kept, and for $SU(3)$ the result is the curve on the right of \cref{fig:twocircles}c. Above the scale $2\pi/L$ the photon coupling runs with $b_0=\frac{11}{3}N$, up to corrections of order $1/(pL)^2$. Between $2\pi/L$ and $m_W=2\pi/(NL)$ the W bosons drop out one after another. Below $m_W$ the coupling is frozen, at the value of the four-dimensional coupling at a scale $\mu_*$ that comes out in closed form: $\mu_*=e^{32/33-\gamma}\,m_W/\sin(\pi\ell/N)$ for the photon of $\Z_N$ momentum $\ell$, with $\gamma$ Euler's constant, between $1.5$ and $2.5$ times $m_W$ for $N\le5$. The freezing can also be seen in the loops that wind around the circle. The loop that does not wind gives the logarithm of four dimensions at every momentum. Below $m_W$ all the others together give the same logarithm with the opposite sign, and the two cancel. With adjoint fermions the one-loop couplings are in the literature~\cite{AnberPoppitzTeeple2014,AnberSulejmanpasic2015,Lai2023}; without the fermions the formula of~\cite{Lai2023} is ours (\cref{app:running}). The three-dimensional description knows the four-dimensional beta function.

For $N=2$ and $N=3$ all photons have the same coupling. For larger $N$ they do not (\cref{fig:running}b). All of them are massless in perturbation theory, yet they run differently, because the holonomy Higgses the Weyl group $S_N$ to $\Z_N$, the cyclic permutations of the eigenvalues. Combined with the transformations of $\Zzero$ these are an exact symmetry (\cref{res:affine}). It keeps the couplings diagonal in the $\Z_N$ Fourier modes $\ell$ at every scale (as matrices in \cref{app:running}), and since the mode $N-\ell$ is the complex conjugate of $\ell$, there are $\lfloor N/2\rfloor$ distinct couplings $g_\ell^2(p)$. Each photon runs according to its couplings to the W bosons, $2\sin^2(\pi\ell d/N)$ for tower $d$. 

This is the coupling of a dipole to a wave (\cref{fig:running}a). The wave is in color and not in space: along the ring of the $N$ eigenvalues the photon $\ell$ has a wavelength of $N/\ell$ steps. So $\ell$ is not a momentum in the usual sense. It is the charge of the photon under $\Zzero$, and around the circle all $N-1$ photons have momentum zero. A W boson carries opposite charges at two eigenvalues that are $d$ steps apart, and it feels only the difference of the wave at its two ends. The same picture can be drawn on the affine Dynkin diagram, which is the dual of the ring. Its nodes are the $N$ kinds of monopoles, one for each pair of neighboring eigenvalues (\cref{fig:circle}), and its links are the eigenvalues. A W boson is a chain of neighboring nodes there, $e_j-e_{j+d}=\alpha_j+\dots+\alpha_{j+d-1}$, and its mass is their number, in units of $m_W$.

The couplings add up to $N$ for every $\ell$, and this is why all photons have the same beta function, with $b_0=\frac{11}{3}N$, above $2\pi/L$. Below, they separate, because the lightest W bosons are the shortest dipoles. The photon $\ell=1$ is the longest wave and hardly sees them. It couples most strongly to dipoles that reach across the ring, $d\approx N/2$. These are heavy, so on the way down it is the first photon whose coupling stops. The structure is very reminiscent of the Coulomb branch of Seiberg--Witten theory~\cite{SW1994,DouglasShenker1995}: there the adjoint scalar Higgses $S_N$, and each W boson adds the logarithm of its mass to the couplings of the photons under which it is charged. At the $\Z_N$-symmetric points of that Coulomb branch the cyclic $\Z_N$ is left, as here, and the weights are the same $2\sin^2(\pi\ell d/N)$ (\cref{app:running}). There one loop is exact in perturbation theory~\cite{SW1994}, so the couplings freeze at every order. Here one loop is not exact, and they freeze all the same (\cref{res:freeze}). At large $N$, what runs as in four dimensions all the way down to $m_W$ is the average of $1/g_\ell^2$ over the photons, the coefficient of the single-trace operator $\tr F^2$; we come back to it in \cref{sec:larger}.

Without center stability the same window shows the opposite (\cref{fig:twocircles}c, on the left). At the trivial holonomy the towers contain massless fields, the gluons of the three-dimensional theory. The ultraviolet is unchanged, with the same $\frac{11}{3}N$; below $1/L$ there is a power of the momentum in place of a plateau, $1/g_3^2(p)=1/g_3^2-\frac{7N}{16p}$ with $g_3^2=g^2/L$, and the one-loop coupling is strong at $p\simeq\frac{7}{16}\,g_3^2N$ (\cref{app:running}).

\emph{In the monopole background.} The one-loop fluctuation determinant around a single monopole-instanton renormalizes its action $S_0=8\pi^2/(g^2N)$, and the coefficient is $4-\frac13=\frac{11}{3}$ per monopole: $4$ from the zero modes and $-\frac13$ from the nonzero modes (\cref{sec:fugacity}). This is 't~Hooft's computation~\cite{tHooft1976} with the instanton replaced by one of its $N$ constituents, and for Yang--Mills theory it is new. (With supersymmetry, the one-loop weight of a single monopole-instanton was computed for $SU(2)$ in~\cite{PSU2012}.) In Yang--Mills theory at finite temperature the weight of a single constituent is not defined, for an infrared reason that the deformation removes, and what has been computed there is the weight of the whole caloron~\cite{DGPS2004,Slizovskiy2007}; we come back to this in \cref{sec:fugacity}.

\emph{In the instanton background.} At the center-symmetric holonomy the instanton is the composite of the $N$ monopole-instantons~\cite{LeeYi1998,KvB1998}, with action $NS_0=8\pi^2/g^2$, and it inherits $N\,(4-\frac13)=\frac{11}{3}N$: $4N$ from its zero modes and $-\frac N3$ from the rest, which is the counting of 't~Hooft~\cite{tHooft1976} (see also~\cite{NSVZ1983}). For the caloron with non-trivial holonomy the same power, $\Lambda^{22/3}$ for $SU(2)$ and $\Lambda^{11N/3}$ for $SU(N)$, appears in the one-loop weights computed in~\cite{DGPS2004,Slizovskiy2007}.

The monopoles have one more thing in their favor. On $\R^4$ the instanton has a size modulus, the integral over sizes is dominated by large instantons, where the semiclassical approximation fails, and on a lattice an instanton smaller than the lattice spacing falls through the lattice. A monopole-instanton has no size modulus. Its core has the fixed size $m_W^{-1}=NL/2\pi$, set by the holonomy, which is $N\Gamma/2\pi$ lattice spacings. Unlike small instantons, monopoles do not fall through the lattice. A small instanton appears in this theory only as $N$ monopoles brought to one point, a rare event in a dilute gas.

\subsection{Larger size or larger \texorpdfstring{$N$}{N}}\label{sec:larger}

The first two answers live in different corners of the theory, and it is worth saying how they fit together. The scale that matters is not $L$ but $NL$. The abelian, semiclassical regime, in which the rest of this paper works, is
\begin{equation}
NL\Lambda\ll1 :
\end{equation}
the lightest W bosons, of mass $2\pi/(NL)$, must be heavier than the strong scale. Volume independence is the limit $N\to\infty$ at fixed $L$, that is with $L\Lambda$ of order $N^0$, in which $NL\Lambda\to\infty$ however small $L$ is. The W bosons become light, the abelian description is lost, and at long distances the theory is non-abelian and strongly coupled, as on $\R^4$~\cite{UY2008}. One can therefore leave the semiclassical regime in two ways, by a larger size or by a larger $N$. No symmetry distinguishes what one finds from where one started. On both sides the zero-form part $\Zzero$ of the center symmetry is unbroken, by the deformation, and so is the one-form part $\Zone$, by confinement.

\paragraph{Two large-$N$ limits.} Two different limits go by the name of large $N$, and what is known of the first must not be assumed of the second. In 't~Hooft's limit $L$ and $\Lambda$ are fixed, so that $NL\Lambda\to\infty$: connected correlators of Wilson loops are expected to be of order $1/N^2$, and volume independence holds. The abelian regime reaches large $N$ only if the circle shrinks along with it, $L\propto1/N$ at a fixed small value of $NL\Lambda$~\cite{UY2008,PoppitzUnsal2011}. That the usual expectations can fail in such a limit was found by Douglas and Shenker in Seiberg--Witten theory~\cite{DouglasShenker1995}. In the deformed theory the gap closes, $m_1\propto\sin(\pi/N)$, and the spectrum becomes dense, as if the $N$ colors were the sites of a new direction of space~\cite{ChermanPoppitz2016}. The string tensions stay finite, at least up to exponentially large $N$, but the strings do not become free: $T_2/T_1$ approaches $1.347$ and not $2$~\cite{PoppitzShalchian2018}. And factorization is weaker. Below $m_W$ only $N-1$ photons are left of the $N^2$ gluons, and a Wilson loop in the long directions that is large compared with $NL$ is an average of $N$ phases that fluctuate almost independently. For a fixed loop it still factorizes as $N\to\infty$, but the relative error is of order $1/N$ and not $1/N^2$, and since $T_2<2T_1$ the error overtakes the leading term for loops of large area~\cite{PoppitzShalchian2018}. The statements of this paper on the abelian regime are therefore made at fixed $N$.

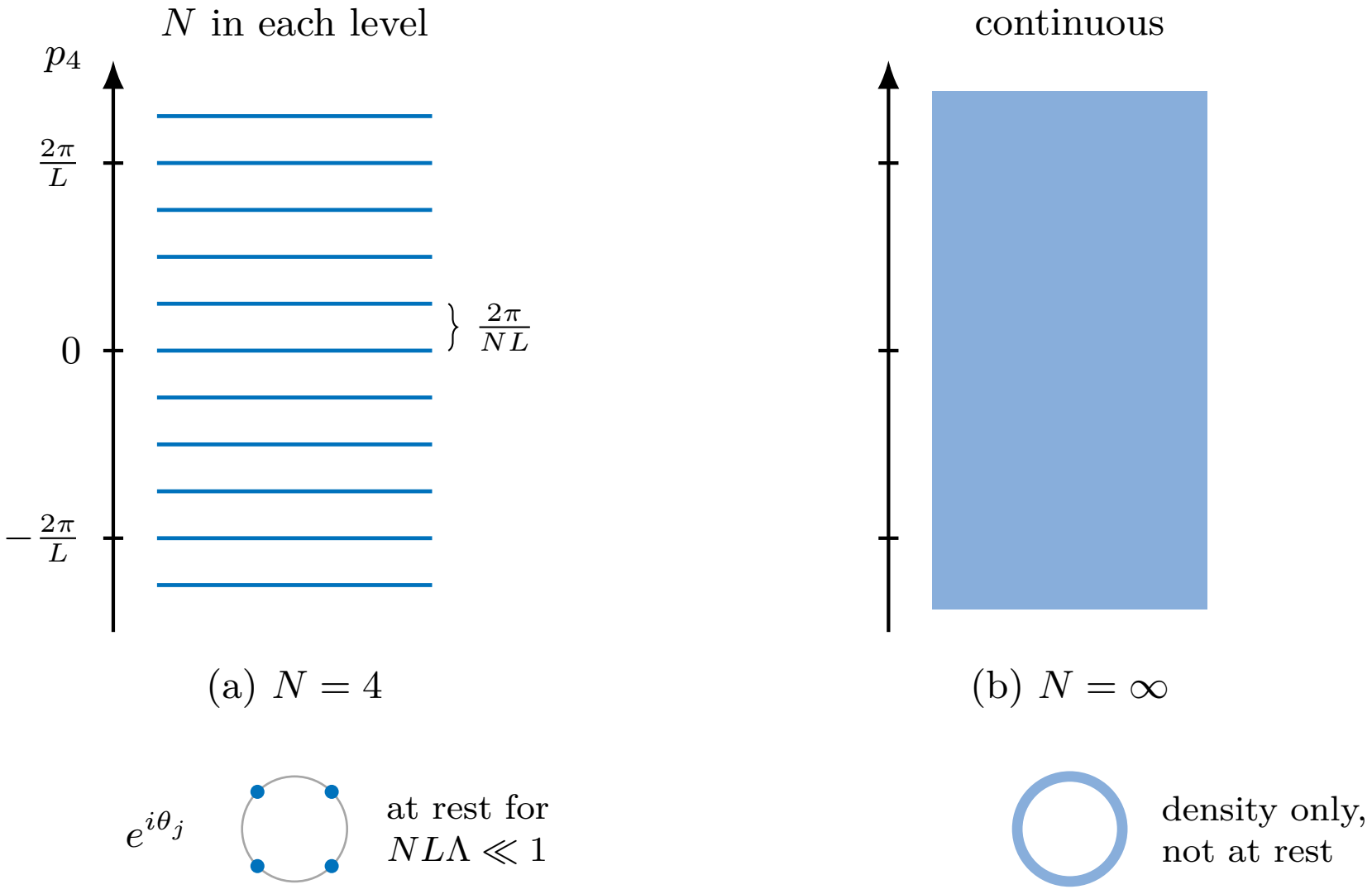
\begin{figure}[t]
\centering
\begin{tikzpicture}[x=1cm,y=1.5cm]
\foreach \X/\lab/\deg in {0/{(a) $N=4$}/{$N$ in each level}, 6.2/{(b) $N=\infty$}/{continuous}}{
  \draw[-{Latex},thick] (\X,-1.5) -- (\X,1.55);
  \foreach \y in {-1,0,1}{\draw[thick] (\X-0.08,\y)--(\X+0.08,\y);}
  \node[font=\footnotesize] at (\X+1.45,1.75) {\deg};
  \node[font=\footnotesize] at (\X+1.45,-1.8) {\lab};}
\node[left,font=\footnotesize] at (-0.1,1.55) {$p_4$};
\foreach \y/\l in {-1/{$-\frac{2\pi}{L}$}, 0/{$0$}, 1/{$\frac{2\pi}{L}$}}{\node[left,font=\footnotesize] at (-0.12,\y) {\l};}
\foreach \k in {-5,...,5}{\draw[line width=0.9pt,RoyalBlue] (0.35,\k/4)--(2.55,\k/4);}
\draw[decorate,decoration={brace,amplitude=2pt,mirror}] (2.68,0)--(2.68,0.25);
\node[right,font=\footnotesize] at (2.75,0.125) {$\frac{2\pi}{NL}$};
\fill[RoyalBlue!45] (6.55,-1.38) rectangle (8.75,1.38);
\foreach \X in {0,6.2}{\draw[gray!70,line width=0.5pt] (\X+1.45,-2.55) circle[radius=0.42cm];}
\foreach \a in {45,135,225,315}{\fill[RoyalBlue] ($(1.45,-2.55)+(\a:0.42cm)$) circle[radius=1.6pt];}
\draw[RoyalBlue!45,line width=2.4pt] (7.65,-2.55) circle[radius=0.42cm];
\node[left,font=\footnotesize] at (0.75,-2.55) {$e^{i\theta_j}$};
\node[right,font=\scriptsize,align=left] at (2.05,-2.55) {at rest for\\$NL\Lambda\ll1$};
\node[right,font=\scriptsize,align=left] at (8.25,-2.55) {density only,\\not at rest};
\end{tikzpicture}
\caption{The momenta around the circle of an adjoint field, $p_4=(2\pi n+\theta_j-\theta_{j'})/L$ for the color component $(j,j')$, where $e^{i\theta_j}$ are the eigenvalues of the holonomy, here the center-symmetric one; after Fig.~1 of~\cite{UY2010}. (a) For $N=4$ the levels are $2\pi/(NL)$ apart, with $N$ components in each ($N-1$ at the multiples of $2\pi/L$), as on a circle of size $NL$. At the trivial holonomy they are $2\pi/L$ apart (\cref{fig:twocircles}b). (b) $N\to\infty$ at fixed $L$: the levels fill the line. Below each panel are the eigenvalues of the holonomy on the unit circle. In (b) only their density is uniform; the eigenvalues themselves are not expected to be at rest. The takeaway: with the zero-form center symmetry unbroken, a small circle has the momenta of a large one, and its size enters only through $NL$.}
\label{fig:kk}
\end{figure}

Perturbation theory already shows how a circle of size $L$ can stand in for a larger one (\cref{fig:kk}). In the center-symmetric background color and momentum are locked together: around the circle the gluon of color $(j,j')$ has the momenta $\frac{2\pi}L\big(n+\frac{j'-j}N\big)$, which are spaced by $2\pi/(NL)$ and not by $2\pi/L$, as on a circle of size $NL$. As $N$ grows at fixed $L$ they fill the line, the thresholds merge, and the coupling averaged over the photons runs four-dimensionally at all momenta $p\gg1/(NL)$ (\cref{fig:threecouplings,fig:avgrunning}). In the formula this is a cancellation. In the average over colors only the loops that wind the circle a multiple of $N$ times survive, exactly as on a circle of size $NL$, and the rest is of order $1/N$ (\cref{app:running}). For $NL\Lambda\ll1$ the running stops at $m_W$, at weak coupling. For $NL\Lambda\gg1$ it does not stop: the one-loop coupling becomes strong at $p\sim\Lambda$, where the tower is still dense.

One loop is not special in this. In the same background a planar diagram has one free color for each of its loops. The color and the Kaluza--Klein integer of the loop make one integer, so that every loop momentum runs exactly once over the multiples of $2\pi/(NL)$, as on a circle of size $NL$. As $N\to\infty$ at fixed $L$ and fixed external momenta the sums become integrals, and at every order the planar diagrams become those of $\R^4$~\cite{GrossKitazawa1982}. The deformation does not show in them. Each of its two traces carries center charge, so it contributes to the correlators of neutral operators only at relative order $1/N^2$.

So at $N=\infty$, with a stable center, the circle leaves no trace in the dynamics at leading order in $1/N$: the gluon momenta become continuous, and the four-dimensional rotation symmetry emerges at fixed $L$ (on the lattice, the symmetry of $\Z^4$). Only the color singlets still carry momenta quantized in units of $2\pi/L$; for the glueballs this is the sum over images of \cref{sec:loopeq}. This is the perturbative face of volume independence. In the abelian regime, where $m_W=2\pi/(NL)$ is fixed, the momenta of the gluons stay discrete.

What volume independence needs of the holonomy is less than \cref{fig:kk} may suggest. In the average over colors a loop that winds $n$ times comes with $|\frac1N\tr\Omega^n|^2$, and beyond $n\sim1/(pL)$ it falls off as $1/(npL)^2$ (\cref{app:running}). So what is needed at momentum $p$ is a uniform density of eigenvalues at the resolution $pL$, not eigenvalues at rest at equally spaced points. Carried over to $N=\infty$ at fixed $L$, where the long-distance theory is strongly coupled, the picture of eigenvalues at rest is naive: there we expect a random distribution with a uniform density. This is a physical picture, which we do not derive.

The picture of \cref{fig:kk} follows~\cite{UY2010}; the fact itself is older. It is the content of the quenched momentum prescription~\cite{GrossKitazawa1982} (see also~\cite{BHN1982}), and in the reduced models of~\cite{GAO1983,GAO1983a} a twist achieves the same. There are two more setups in which the zero-form center symmetry of a small compact space is unbroken: the deformation~\cite{UY2008,UY2010}, and an 't~Hooft flux, with which it is unbroken already at the classical level~\cite{TanizakiUnsal2022}. In each of these setups its stability needs care of its own~\cite{BringoltzSharpe2008,GAO2010,GHLL2002}. The moral is common to all of them, and it is volume independence: when the zero-form center symmetry of the compact directions is unbroken, their size enters only together with $N$. Where the planar loop equations fix their solution, \cref{res:loopeq} says more: the planar loops are invariant under all rotations of $\Z^4$, also those that exchange the circle with a long direction, and the whole planar beta function, and not only its expansion, is that of Yang--Mills theory on $\R^4$.

Volume independence is a statement about the neutral sector, and the photons show where it ends. The photon of $\Z_N$ momentum $\ell$ is created by $\tr(\Omega^\ell F_{\mu\nu})$, which carries center charge $\ell$. Loops of winding $\pm\ell$ contribute to its coupling at every $N$, and for $\ell\ll N$ its coupling stops running at $p\approx3/(\ell L)$ however large $N$ is, because the W bosons lighter than that are nearly neutral under it (the lowest curves of \cref{fig:running}b). What runs four-dimensionally down to $1/(NL)$ is the average over $\ell$, which is the coefficient of the single-trace operator $\tr F^2$. The dependence on $\ell$ sits in double-trace terms $|\tr(\Omega^\ell F)|^2$.

This leaves finite $N$ and finite $L$, between the two corners, where neither the loop equations nor the semiclassical expansion decides. What can be said there rests on two facts that we establish next: the phase diagram at small $L$ is computable, and the deformation is bounded, with a density that falls as $L^{-4}$.

\section{One loop: how the holonomy potential is undone}\label{sec:oneloop}

Classically, at order $1/g^2$, every constant commuting holonomy with flat spatial links has zero Wilson action: the classical theory has the exact symmetry $\Zzero$, but it does not decide how it is realized. At order $g^0$, the one-loop level, the holonomy feels two things: the potential induced by the gluons, which favors $\Omega\in\Z_N$, and the deformation, which favors equally spaced eigenvalues. On the lattice the first can be computed in closed form at every lattice spacing, and in the continuum limit the second is $-\kappa$ times the first. In this section we show that the second wins as soon as $\kappa>1$. It is here that thermal and deformed Yang--Mills theory part ways: on a small circle, at one loop, the center is broken at $\kappa=0$ and unbroken for $\kappa>1$.

Let $\hat p^2=\sum_i4\sin^2(p_i/2)$, and define $\mu(p)\ge0$ by
\begin{equation}\label{eq:munu}
\cosh\mu=1+\tfrac12\hat p^2 .
\end{equation}
This is the energy, in lattice units, of a gluon of spatial momentum $p$, as seen by the transfer matrix in the short direction.

\begin{result}[Lemma]{(Closed form) \PROVED}\label{res:closed}
At order $g^0$ and in infinite spatial volume, the effective action per spatial site of a constant holonomy $\Omega$ is, up to an additive constant,
\begin{equation}\label{eq:Vlat}
\begin{gathered}
V_{\Gamma,\kappa}(\Omega)=2\sum_{r\ge1}F_r\,|\tr\Omega^r|^2+\frac{\kappa}{\Gamma^3}\,P[\Omega],\\
F_r=-\frac1r\int_{[-\pi,\pi]^3}\!\frac{d^3p}{(2\pi)^3}\,e^{-r\Gamma\mu(p)}\;<\;0 .
\end{gathered}
\end{equation}
On the finite torus the integral is replaced by the average over $p\in(2\pi/\Gamma\Nbox)\,\Z^3_{\Gamma\Nbox}$. (There the constant mode, $p=0$, has to be set aside, see below.)
\end{result}

\noindent So $-rF_r$ is literally the weight of the gluon worldlines that wind the circle $r$ times. The proof (\cref{app:oneloop}) uses the factorization $\hat p^2+2-2\cos\omega=e^\mu|1-e^{-\mu+i\omega}|^2$, whose logarithm has Fourier coefficients $-e^{-|n|\mu}/|n|$. The deformation enters at this order through its value on the background, by (H4) and \eqref{eq:order-g0}.

\begin{result}[Proposition]{(Without the deformation the one-loop potential is lowest at the center elements, at every lattice spacing and in every box) \PROVED}\label{res:positivity}
Let $\kappa=0$. Then $F_r<0$ for every $r\ge1$, every $\Gamma\ge1$ and every $\Nbox\le\infty$. In infinite volume, and in a finite box with at least two sites in each long direction once the constant mode $p=0$ is set aside, the global minima of $V_{\Gamma,0}$ are exactly the $N$ center elements, $\Omega=e^{2\pi ik/N}\,\mathbf 1$.
\end{result}

\noindent Indeed $|\tr\Omega^r|\le N$, with equality for all $r$ only if $\Omega$ is in the center, and every coefficient is negative. This is the lattice form of the one-loop result of Gross, Pisarski and Yaffe~\cite{GPY1981}: on a small circle at weak coupling the potential of the holonomy is lowest at the center elements. It holds momentum by momentum, hence for the finite sums as well as for the integral, and at every lattice spacing. (On a finite box the constant mode $p=0$ makes the one-loop potential logarithmically singular where two eigenvalues of $\Omega$ meet. The singularity is not extensive, of relative weight $(\Gamma\Nbox)^{-3}$, and signals only that the constant mode of a finite box must be integrated exactly rather than in Gaussian approximation. At one loop its weight is the inverse square of the Haar density of the holonomy. The exact weight is bounded.)

\Cref{res:positivity} is a statement about the minima of the one-loop potential, and not yet about the symmetry. The $N$ minima are related by $\Zzero$, and in a finite box the theory tunnels between them: the Polyakov loop visits all the values $\tr\Omega=N\,e^{2\pi ik/N}$, its expectation vanishes, and the symmetry is unbroken, as in every system with finitely many degrees of freedom. The symmetry can break only in the thermodynamic limit of the three long directions, where the tunneling stops. That it does break there is a theorem~\cite{BorgsSeiler1983}, for Wilson's action on $\Z^3\times\Z_\Gamma$ in infinite volume, which is our lattice at $\kappa=0$. The correlation of two Polyakov loops, $\langle\overline{\tr\Omega(\vx)}\,\tr\Omega(\vec y)\rangle$, has long-range order for every $N$ when
\begin{equation}\label{eq:BorgsSeiler}
\lambda\;\le\;\Big(1+\frac{1}{3I_3}\Big)^{1/\Gamma}-1,\qquad I_3=\int_{[-\pi,\pi]^3}\!\frac{d^3p}{(2\pi)^3}\,\frac{1}{\sum_{i=1}^3(1-\cos p_i)}=0.5055,
\end{equation}
with $\lambda=g^2N$ the bare 't~Hooft coupling.\footnote{We quote the bound from the preprint version, MPI-PAE/PTh 16/83, for the isotropic lattice; we have not compared it with the published text.} The method is an infrared bound in the sense of Fr\"ohlich, Simon and Spencer~\cite{FSS1976}, adapted to lattice gauge theory, with a positive transfer matrix in one of the long directions. Two things should be noticed. The range of $\lambda$ does not depend on $N$; but the bound is for the trace without the factor $1/N$, and at $N=\infty$ it does not by itself give a Polyakov loop $\frac1N\tr\Omega$ of order one. And the range is not uniform toward the continuum, as the authors remark: it shrinks as $0.51/\Gamma$, while on a line of constant physics the bare coupling decreases only as $1/\log\Gamma$. With the confining phase of strong coupling~\cite{Wilson1974,OS1978}, the lattice theory without the deformation therefore has at least two phases on $\Z^3\times\Z_\Gamma$, for every $\Gamma$ and every $N$. The realization of $\Zzero$ is a sharp question there at every $N$; in a finite box it becomes one only at $N=\infty$ (\cref{sec:loopeq}).

\begin{result}[Proposition]{(Continuum limit of the one-loop potential) \PROVED}\label{res:continuum}
In infinite spatial volume, as $\Gamma\to\infty$, $\Gamma^3F_r\to-1/(\pi^2r^4)$, and $|\Gamma^3F_r|\le C/r^4$ uniformly in $\Gamma$. Hence $\Gamma^3V_{\Gamma,\kappa}\to\frac{2}{\pi^2}\,v_\kappa$, up to a constant, uniformly on the maximal torus and together with its first and second derivatives, where
\begin{equation}\label{eq:Vcont}
v_\kappa(\Omega)=(\kappa-1)\,\hat P(\Omega),\qquad\hat P(\Omega)=\sum_{n\ge1}\frac{1}{n^4}\,|\tr\Omega^n|^2=\frac{\pi^2}{2}\,P[\Omega].
\end{equation}
In physical units the potential, as an action per unit four-volume, is $\mathcal V_\kappa(\Omega)=\frac{2}{\pi^2L^4}\,v_\kappa(\Omega)$.
\end{result}

\noindent At $\kappa=0$ this is the one-loop potential of~\cite{GPY1981}, and the deformation multiplies it by $1-\kappa$. What \cref{res:continuum} adds is that the lattice potential converges to it, with the bound $C/r^4$ that makes the convergence uniform for the function and its derivatives. The proof rescales $p=q/(r\Gamma)$ and uses dominated convergence (\cref{app:oneloop}). The lattice coefficient is the continuum one times $\gamma(r\Gamma)$, where $\gamma(n)=\pi^2n^3\!\int\!\frac{d^3p}{(2\pi)^3}e^{-n\mu(p)}=1+4/n^2+O(n^{-4})$; for instance $\gamma(4)=1.40$, $\gamma(8)=1.07$ and $\gamma(16)=1.016$. On a lattice with $\Gamma$ sites around the circle the threshold found below is therefore shifted by an amount of order $1/\Gamma^2$. How few sites are enough? If the three long directions are continuous and only the circle is a lattice, the integral is elementary, and the factor is $n^4/\big((n^2-\frac94)(n^2-\frac14)\big)$~\cite[Eq.~(2.13)]{PoppitzUnsal2010}. So already with two sites every winding enters with a finite coefficient, which has the same sign as in the continuum: the center is broken without the deformation, and unbroken above a threshold, which on so coarse a circle is higher. Only the circle with a single site is special: there the term with $|\tr\Omega|^2$ depends on the cutoff, already at one loop.

What does a box change? If its side is $\Nbox L$, the momenta are discrete. With the constant mode set aside, the continuum limit is then
\begin{align}
\lim_{\Gamma\to\infty}\Gamma^3F_r=-\frac{1}{\pi^2r^4}\,\gamma_{\rm box}\Big(\frac r\Nbox\Big),\qquad\gamma_{\rm box}(s)=\pi^2s^3\!\!\sum_{0\ne m\in\Z^3}\!e^{-2\pi s|m|}=1-\pi^2s^3+O(s^4),
\tag{\ref*{eq:Vcont}$'$}\label{eq:Vbox}\end{align}
and $0<\gamma_{\rm box}<1$ (\cref{app:oneloop}). So in a box the gluons push less, winding by winding, while the deformation is the same. The difference disappears as the box grows: for the first winding $\gamma_{\rm box}$ is $0.60$ when the box is twice as long as the circle, and $0.91$ when it is four times as long. We take $\Nbox\to\infty$ in the end, and there \eqref{eq:Vcont} is the potential.

\begin{figure}[!htb]
\centering
\includegraphics[width=\textwidth]{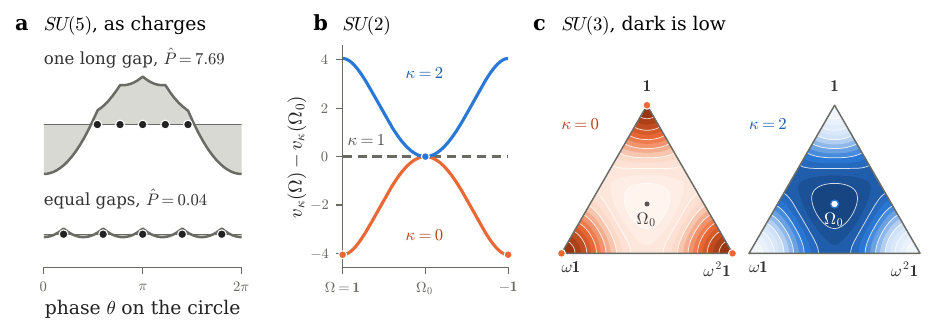}
\caption{How the one-loop result is undone. (a)~The eigenvalues of $\Omega$ (dots) as equal charges on the circle, here for $N=5$, and their electrostatic potential $\psi$. The function $\hat P$ is $\pi$ times the integral of $\psi^2$. One long gap makes it large, and equal spacing makes it as small as it can be. (b)~$SU(2)$: the potential along the maximal torus, measured from its value at the center-symmetric $\Omega_0$. At $\kappa=0$ it is the one-loop potential of the gluons~\cite{GPY1981}, with its minima at the center elements. At $\kappa=1$ nothing is left at one loop, and at $\kappa=2$ it is turned upside down. (c)~The same for $SU(3)$, on the triangle of the three gaps between the eigenvalues, which add up to $2\pi$; dark is low. The corners are the center elements, and the middle is $\Omega_0$. The takeaway: the deformation is $\kappa$ times the one-loop potential of the gluons with the opposite sign, and for $\kappa>1$ it wins, for every $N$.}
\label{fig:potential}
\end{figure}

One question is left: where is $\hat P$ lowest? There is a picture for it (\cref{fig:potential}a). Put the eigenvalues on the circle as $N$ equal charges in a neutralizing background, and let $\psi$ be their electrostatic potential in one dimension, with mean zero. Then
\begin{equation}\label{eq:v0P}
-\psi''(\theta)=\sum_{j=1}^N\delta(\theta-\theta_j)-\frac{N}{2\pi}\qquad\text{and}\qquad\hat P(\Omega)=\pi\int_0^{2\pi}\!\psi(\theta)^2\,d\theta ,
\end{equation}
because $\psi$ has the Fourier coefficients $\overline{\tr\Omega^n}/(2\pi n^2)$, $n\ne0$. Between two neighboring eigenvalues $\psi$ is a parabola. The background fixes how strongly it bends, so what can change is the length $\delta_j$ of the gap, and in a long gap $\psi$ has to become large: the integral of $\psi^2$ over the gap is at least $\big(\frac{N}{4\pi}\big)^2\frac{\delta_j^5}{180}$, its value for the symmetric parabola of mean zero. With the $N$ gaps $\delta_1,\dots,\delta_N$, which add up to $2\pi$,
\begin{equation}\label{eq:vdiff}
\hat P(\Omega)\;\ge\;\frac{N^2}{2880\,\pi}\sum_{j=1}^N\delta_j^5\;\ge\;\frac{\zeta(4)}{N^2}=\hat P(\Omega_0).
\end{equation}
The second step is the convexity of the fifth power, and it is an equality only if all gaps are equal. So $\hat P$ is lowest at the center-symmetric holonomy $\Omega_0$ and, up to conjugation, nowhere else. (This is also a case of a theorem on points that repel each other on a sphere~\cite{CohnKumar2007}.) It is highest at the center elements, where $|\tr\Omega^n|=N$ for every $n$.

Higher loops cannot move $\Omega_0$. The transformation of $\Zzero$, combined with a cyclic permutation of the colors, maps $\Omega_0$ to itself and leaves no traceless Cartan direction fixed. So $\Omega_0$ is a critical point of every potential with this symmetry, at every order and at every lattice spacing.

\begin{result}[Proposition]{(Center stability above $\kappa=1$, for every $N$) \PROVED}\label{res:window}
Let $v_\kappa$ be the continuum potential \eqref{eq:Vcont}, and $N\ge2$.
\begin{enumerate}[label=(\roman*),leftmargin=2.2em,itemsep=2pt,topsep=2pt]
\item (Global stability.) For $\kappa>1$ the global minimum of $v_\kappa$ is $\Omega_0$ and, up to conjugation, only this. With the gaps $\delta_j$ of \eqref{eq:vdiff},
\begin{equation}
v_\kappa(\Omega)-v_\kappa(\Omega_0)\;\ge\;(\kappa-1)\,\frac{\pi^2}{90\,N}\sum_{j=1}^N\Big(\delta_j-\frac{2\pi}{N}\Big)^2 .
\end{equation}
For $\kappa<1$ the global minima are the center elements and only these. At $\kappa=1$ the one-loop potential vanishes.
\item (Small fluctuations.) In the discrete Fourier modes $\tilde\phi_k=\sum_je^{2\pi ijk/N}\phi_j$ of the eigenvalue fluctuations around $\Omega_0$,
\begin{equation}\label{eq:hessian}
v_\kappa=v_\kappa(\Omega_0)+(\kappa-1)\,\frac{\pi^2}{2N^2}\sum_{k=1}^{N-1}\Big(\frac{1}{\sin^2(\pi k/N)}-\frac13\Big)\,|\tilde\phi_k|^2+O(\phi^3).
\end{equation}
\item ($SU(2)$.) For $\Omega={\rm diag}(e^{i\vartheta},e^{-i\vartheta})$ and $u=\pi-2\vartheta\in[-\pi,\pi]$, $v_\kappa(\Omega)-v_\kappa(\Omega_0)=\frac{\kappa-1}{24}\,u^2(2\pi^2-u^2)$.
\item (Uniformity in the lattice spacing.) In infinite spatial volume there is a number $C_N$ such that for every $\Gamma\ge1$ and every $\kappa>1+C_N/\Gamma^2$ the lattice potential $V_{\Gamma,\kappa}$ has $\Omega_0$ as its unique global minimum up to conjugation. For given $\kappa>1$ this holds for all $\Gamma$ large enough, and $\Gamma^3$ times the Hessian at $\Omega_0$ is then bounded below by a positive constant independent of $\Gamma$. (In a box, with the constant mode set aside, the continuum limit \eqref{eq:Vbox} has $\Omega_0$ as its only minimum as soon as $\Nbox$ is large enough.)
\end{enumerate}
\end{result}

\noindent The bound \eqref{eq:vdiff} is the heart of the proof, and the rest is in \cref{app:oneloop}. What do two loops change? For the gluons alone this is known~\cite{KorthalsAltes1994}, and the answer is remarkably simple: the two-loop potential is $-\frac{5g^2N}{16\pi^2}$ times the one-loop potential, for every holonomy~\cite{DumitruGuoKorthalsAltes2014,Guo2014}. So the potential keeps its shape and becomes a little weaker. The deformation has corrections of the same order, because the holonomy in it fluctuates, and these we have not computed. At weak coupling both matter only near $\kappa=1$, where one loop leaves nothing. How far one loop can be trusted at $N=\infty$ is a separate question, left open at the end of \cref{sec:loopeq}.

\paragraph{The short form.} With $P_{\rm tr}$ of \cref{sec:lattice} in the place of $P$ the one-loop potential is
\begin{equation}\label{eq:Ptr}
\frac{\pi^2}{2}\,\big(\kappa\,P_{\rm tr}-P\big)=\sum_{n\le N/2}\frac{\kappa-1}{n^4}\,|\tr\Omega^n|^2\;-\sum_{n>N/2}\frac{1}{n^4}\,|\tr\Omega^n|^2 .
\end{equation}
Nothing works against the windings $n>N/2$ of the gluons, and the threshold moves from $1$ to a number $\kappa_c(N)$ that depends on $N$: $\kappa_c(2)=\pi^4/96=1.015$, and numerically $\kappa_c(3)=1.50$, $\kappa_c(4)=1.19$ and at most $1.79$ up to $N=12$ (\cref{app:oneloop}). Above it the vacuum is $\Omega_0$, as for the full sum. For $N\ge3$ and $\kappa$ just below it most eigenvalues are only paired, and the center is still broken; phases of this kind were found in~\cite{MyersOgilvie2008}.

\paragraph{The holonomy is light.} The deformation is of order $\hbar^0$, one power of $g^2$ below the classical action, and the mass that it gives to the holonomy is correspondingly small, $m_\phi^2\propto g^2$. The Cartan components of the holonomy, $\Omega=\Omega_0\,e^{i\,{\rm diag}(\phi_1,\dots,\phi_N)}$ with $\sum_j\phi_j=0$, have no classical potential. With the kinetic term $\frac{1}{g^2L}\int d^3x\sum_j(\nabla\phi_j)^2$ and the potential $\frac{2}{\pi^2L^3}\int d^3x\,v_\kappa$, the quadratic form \eqref{eq:hessian} gives the masses
\begin{equation}\label{eq:mphi}
m_{\phi,k}^2=\frac{g^2}{NL^2}\,(\kappa-1)\,\Big(\frac{1}{\sin^2(\pi k/N)}-\frac13\Big),\qquad k=1,\dots,N-1 ;
\end{equation}
for $SU(2)$ and for $SU(3)$, $m_\phi^2=\frac{g^2(\kappa-1)}{3L^2}$. They are of order $g/L$, parametrically below $m_W=2\pi/(NL)$. At weak coupling there is therefore a window of scales, $m_W^{-1}\ll r\ll m_\phi^{-1}$, in which both the photons and the holonomy fluctuations are light. This does not change the leading-order physics, since $m_{\phi,k}\,NLS_0\ge\frac{8\pi^2}{g\sqrt N}\sqrt{\frac23(\kappa-1)}\gg1$, which is what is needed for the holonomy scalars to drop out of the monopole gas at the scale of a cell of the effective theory (\cref{sec:effective}). But it has two consequences. The first is for the monopole. The monopole-instanton is a BPS solution of the classical action, and its Higgs field, the holonomy, has a $1/r$ tail. With the mass \eqref{eq:mphi} that tail is screened at long distances, and this adds to the exponent of the monopole amplitude a term of order $1/g$, small compared with $S_0\sim1/g^2$ but large compared with one (\cref{sec:fugacity}). The second is for the proof: center stability beyond one loop is a statement about a light, weakly coupled scalar, not about a field pinned at order $1/g^2$ (\cref{sec:status}). The one-loop computation gives the potential; what a proof must add is that the fluctuations of this light, compact field do not take the measure away from the minimum. We do this in \cref{app:center}. It is the same kind of step that G\"opfert and Mack had to add to Polyakov's semiclassical picture.

\paragraph{How small is small.} A heuristic scaling estimate, Gaussian and valid only while the W bosons are heavy, gives the condition $NL\Lambda\lesssim1$ a meaning in terms of an observable. In the angle variables $\phi_j$ the kinetic term is of order $(1/g^2L)(\nabla\phi)^2$, and the Cartan description holds only below $m_W=2\pi/(NL)$. Each eigenvalue of the holonomy therefore fluctuates with $\langle\delta\phi_j^2\rangle\sim g^2L\,m_W\sim g^2/N$, a width of order $g/\sqrt N$, while neighboring eigenvalues of $\Omega_0$ are $2\pi/N$ apart. (This is the holonomy as a W boson sees it, averaged over a distance of order $m_W^{-1}$. The holonomy $\Omega_L$ at the scale $L$ also has the modes between $m_W$ and $1/\varrho L$, which give its eigenvalues a width of order $g$. For the W boson these short waves are a part of its own renormalization, and not a background.) The ratio of width to spacing is of order $\sqrt\lambda/2\pi$, with $\lambda=g^2N$ the 't~Hooft coupling at the scale $NL$, where the W bosons decouple. Abelianization holds while this is small. When $\lambda$ reaches order one, adjacent eigenvalues begin to mix, and the W bosons of neighboring eigenvalues, $j-j'=\pm1$, are the first to become light, the others following in turn.

\subsection{The \texorpdfstring{$(\kappa,L)$}{(\unichar{"03BA}, L)} plane, and continuity}\label{sec:plane}

\begin{figure}[t]
\centering
\begin{tikzpicture}[x=4.52cm,y=1.5cm,>=Stealth,font=\small]
\def\ytop{3.75}%
\fill[gray!25] (0,0) -- (0,1.9) .. controls (0.5,1.82) and (0.96,1.25) .. (1,0) -- cycle;
\fill[MidnightBlue!10] (1,0) rectangle (2.5,0.62);
\draw[densely dotted] (0,0.62) -- (2.5,0.62);
\draw[->] (0,0) -- (2.6,0) node[right] {$\kappa$};
\draw (0,0) -- (0,3.2);
\draw[densely dotted] (0,3.2) -- (0,\ytop);
\draw[very thick,MidnightBlue] (0,\ytop) -- (2.5,\ytop);
\node[left] at (-0.03,\ytop) {$L\Lambda=\infty$};
\node[above] at (1.45,\ytop) {Yang--Mills theory, the same for every $\kappa$};
\node[left] at (-0.43,\ytop) {$\R^4$};
\draw[decorate,decoration={brace,amplitude=5pt}] (-0.36,0.03) -- (-0.36,3.2);
\node[left] at (-0.43,1.62) {$\R^3\times S^1_L$};
\draw[very thick] (0,1.9) .. controls (0.5,1.82) and (0.96,1.25) .. (1,0);
\draw (1.0,0.05) -- (1.0,-0.05) node[below] {$1$};
\draw (2.0,0.05) -- (2.0,-0.05) node[below] {$2$};
\node[below] at (0,-0.05) {$0$};
\draw (0.03,1.9) -- (-0.03,1.9) node[left] {$L_c\Lambda$};
\node[left] at (-0.03,0.62) {$\sim1/N$};
\node[align=center,font=\footnotesize] at (0.32,1.12) {center broken\\[1pt]$\Zzero$ broken,\\[1pt]$\Zone$ unbroken};
\node[align=center,font=\footnotesize] at (1.62,0.31) {abelian confinement\\$NL\Lambda\ll1$: this paper};
\node[align=center] at (1.49,2.3) {center symmetric,\\confined (non-abelian)};
\draw[->,dashed,thick,BrickRed] (2.0,0.7) -- (2.0,\ytop-0.05);
\node[BrickRed,align=left,anchor=west] at (2.03,1.75) {continuity\\(conjecture):\\the deformation\\switches off};
\fill[BrickRed] (1.14,0.36) circle[radius=1.6pt];
\draw[->,very thick,BrickRed,postaction={decorate,decoration={markings,mark=at position 0.3 with {\arrow{Stealth}}}}] (1.14,0.36) .. controls (1.2,1.6) and (0.75,2.9) .. (0.1,\ytop-0.05);
\end{tikzpicture}
\caption{The $(\kappa,L)$ plane of the deformed theory, schematically. The vertical axis is cut: its finite part is the theory on $\R^3\times S^1_L$, and the line at the top is $L=\infty$, Yang--Mills theory on $\R^4$ for every $\kappa$. The zero-form center symmetry $\Zzero$ is broken to the left of the thick line and unbroken to its right. The one-form part $\Zone$ is expected to be unbroken on both sides. The thick line is known only near its two ends: at small $L$ it is at $\kappa=1$ (\cref{res:window}), and at $\kappa=0$ it is the deconfinement transition of thermal Yang--Mills theory, $L_c=1/T_c$. That it is a single line, as drawn, is the simplest possibility and not a result. This paper works in the lower strip, the abelian regime $NL\Lambda\ll1$. \Cref{res:continuity} says that nothing happens along the dashed arrow, at fixed $\kappa$; along the solid path the deformation is switched off on the way. The takeaway: the abelian regime, where the gap and the string tension are computed, and Yang--Mills theory on $\R^4$ are conjectured to be one phase.}
\label{fig:plane}
\end{figure}
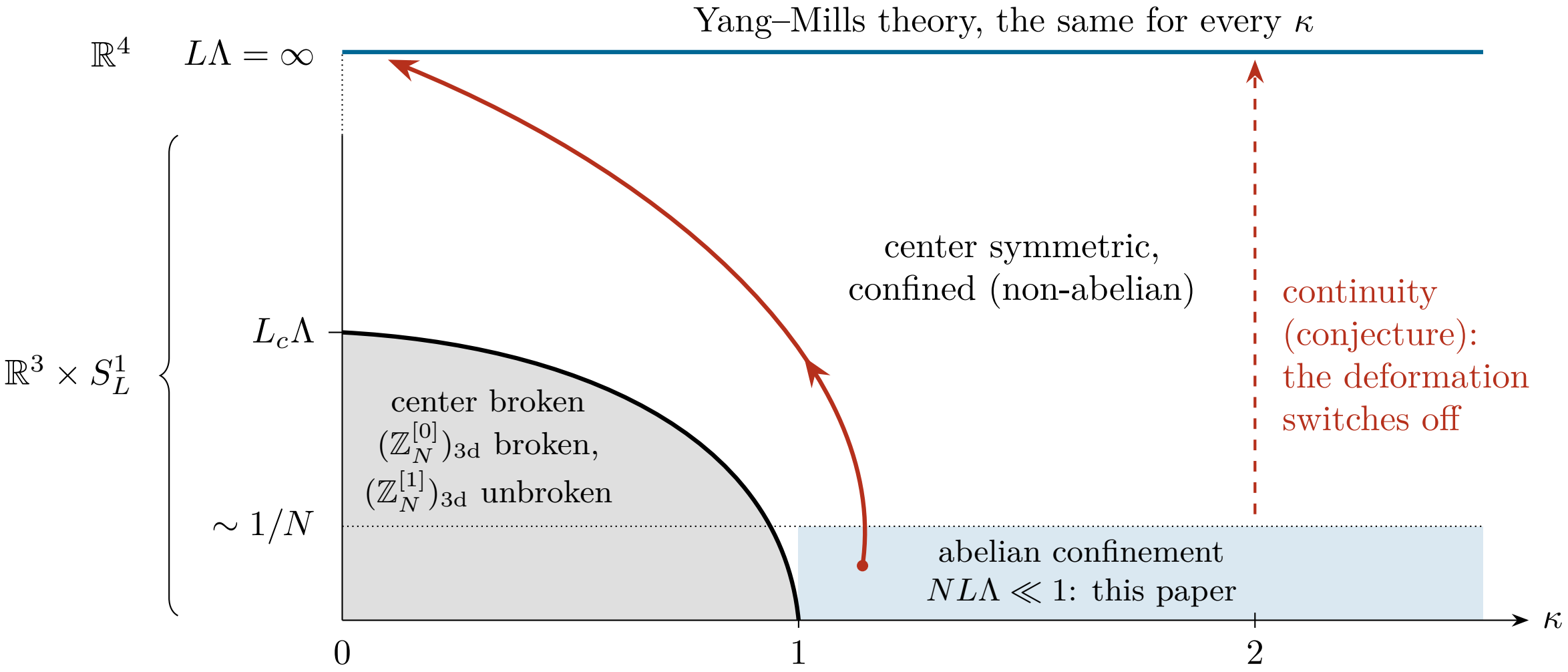

We can now put the pieces on one picture, \cref{fig:plane}. At small $L$ the coupling at the scale of the circle is weak and the phase is decided by the one-loop potential: the phase boundary is the vertical line $\kappa=1$ of \cref{res:window}, up to corrections of order $g^2(L)$. To the left of it the center is broken. To the right it is unbroken, the theory abelianizes, and the rest of this paper applies. On the line itself the one-loop potential vanishes, and one loop does not tell of what order the transition is. At $\kappa=0$ the theory is thermal Yang--Mills theory, the Euclidean theory at temperature $1/L$, and its zero-form center symmetry breaks at $L_c=1/T_c$, the deconfinement transition, with $L_c\Lambda$ of order one. In the broken phase the one-form part $\Zone$ is expected to stay unbroken: the Wilson loops there keep an area law, with what the thermal reading calls the spatial string tension~\cite{Bali1993,Borgs1985}. A positive $\kappa$ disfavors the broken phase. In one form this is exact: on a finite lattice, at every $N$ and every coupling, the weighted mean square of the Polyakov loops, $\langle\sum_{\vx}P[\Omega_L(\vx)]\rangle$, does not increase with $\kappa$, because its derivative with respect to $\kappa$ is minus a variance. We therefore expect the boundary that starts at $(0,L_c)$ to move to smaller $L$ as $\kappa$ grows, and the simplest possibility is that it joins the one-loop boundary at small $L$. Above it, at large $L$, the deformation does nothing. By \cref{res:measure}(i) it is a bounded perturbation, with density at most $\kappa\,\frac{\pi^2N^2}{45}L^{-4}$, to be compared with $N^2\Lambda^4$; its effect is of relative order $\kappa/(L\Lambda)^4$. The deformation switches itself off, and for every $\kappa$ the limit $L\to\infty$ is Yang--Mills theory on $\R^4$; at fixed lattice spacing this is \cref{res:nothingleft}.

The center-symmetric region of \cref{fig:plane} is therefore connected, from the abelian strip at the bottom to $\R^4$ at the top. Along a path at fixed $\kappa>1$ no symmetry changes its realization. The zero-form part $\Zzero$ is unbroken at both ends, by the deformation at small $L$ and by confinement at large $L$, and so is the one-form part $\Zone$, since both ends confine. For the zero-form part the knob is in our hands: a larger $\kappa$ pushes the Polyakov loops toward zero, and for $\kappa$ large enough we expect $\Zzero$ to be unbroken all along the path. We know of no other gauge-invariant order parameter that asks for a transition on the way.

\begin{result}[Conjecture]{(Continuity) \CONJ}\label{res:continuity}
For every $N$ there is $\kappa_*(N)<\infty$ such that for $\kappa>\kappa_*(N)$ the deformed theory on $\R^3\times S^1_L$ has no phase transition as a function of $L\in(0,\infty)$: the zero-form center symmetry $\Zzero$ is unbroken, the Wilson loops in the long directions obey the area law, so that $\Zone$ is unbroken too, the mass gap is positive, and the free energy density and the expectation values of gauge-invariant observables are smooth functions of $L$. As $L\to\infty$ they converge to those of Yang--Mills theory on $\R^4$.
\end{result}

\noindent This is the adiabatic continuity of~\cite{UY2008}, stated for the one-parameter deformation; for gauge theories with one flavor of fermions it was conjectured in~\cite{ShifmanUnsal2008}. The mechanism of confinement is not what is continued. At small $L$ it is abelian, a dilute gas of monopole-instantons, and at large $L$ it is not; what is continued is the phase. At large $N$ the center-symmetric phase was taken to a small circle before, by analytic continuation past the deconfinement transition: in~\cite{Polchinski1992} pure Yang--Mills theory is expanded around the center-symmetric holonomy, where at $\kappa=0$ the masses squared \eqref{eq:mphi} of the holonomy modes are negative. That analysis is of the holonomy, and so of the zero-form part $\Zzero$; there are no monopoles in it. On a small circle at finite $N$ the long-distance theory around that holonomy is abelian, and it is the plasma of monopole-instantons that gives the Wilson loops of the long directions, on which $\Zone$ acts, an area law; without the plasma there is only the logarithmic Coulomb potential (\cref{sec:effective}). For $\kappa>1$ the deformation makes those masses squared positive and the center-symmetric holonomy the minimum of the one-loop potential (\cref{res:window}), at every $N$, and the continuation becomes a question about the phases of one theory.

The evidence is of four kinds, and it is not a proof. At small $L$ there is everything in this paper. At large $L$ the deformation is bounded and switches off. In between, at $L\Lambda$ of order one, neither end is under analytic control. There we have lattice simulations of the deformed theory, for $N=3$ and $4$, on circles down to a little more than half the deconfinement length. Where the deformation keeps $\Zzero$ unbroken, the dependence on the $\theta$ angle~\cite{BonatiCardinaliDElia2018,BonatiCDM2019} and the glueball spectrum~\cite{AthenodorouCardinaliDElia2021} agree with those of the undeformed theory in its confined phase. These are neutral quantities; the charged sector, to which the wound string belongs, does change with $L$ (\cref{sec:conclusions}). There we also follow the eigenvalues of the holonomy for $SU(3)$, in a small simulation, from one end to the other: they change smoothly, and the passage does not sharpen when the spatial volume grows eightfold (\cref{fig:holonomy}). The topological susceptibility stays at its value on $\R^4$, while on a thermal circle it collapses (\cref{fig:topology}). And at $N=\infty$ there is \cref{res:loopeq}: with $\Zzero$ unbroken, the planar loop equations do not depend on $L$ at all. If their solution is unique, a transition with a latent heat of order $N^2$, like deconfinement, would have to move to $L=0$ as $N$ grows; and for $NL\Lambda\ll1$ semiclassics shows none. What would falsify the conjecture is a transition without a change of symmetry, at $L\Lambda\sim1$ or, at large $N$, down to $NL\Lambda\sim1$. Whether $\kappa_*(N)=1$ we do not know.

The conjecture is stated at fixed $\kappa$, along the dashed arrow of \cref{fig:plane}, and yet its end point is Yang--Mills theory with nothing added. At $L\Lambda\gg1$ the deformation is a perturbation of relative order $\kappa/(L\Lambda)^4$, so that $\kappa$ can be lowered to zero there; and at $\kappa=0$, for $L>L_c$, the theory is pure Yang--Mills theory in its confined phase. The solid path of \cref{fig:plane} is of this kind: it leaves the abelian regime at $\kappa>1$ and ends at $\kappa=0$, with the deformation switched off on the way. For the two ends to be one phase a single path is enough, and it may go around obstacles: a line of first-order transitions between phases with the same symmetry can end at a critical point, as for liquid and gas. Only a line that runs to $\kappa=\infty$ would block every path, and this is what $\kappa_*(N)<\infty$ excludes.

\section{Abelianization and the affine monopoles}\label{sec:monopoles}

Which fields are light at the center-symmetric holonomy, and which monopoles come with them? On every lattice there are $N-1$ photons and $N$ kinds of monopoles of equal weight.

\subsection{What is light, and what is heavy}

\begin{result}[Lemma]{(Gaussian spectrum) \PROVED}\label{res:gaussian}
Expand the action around the center-symmetric vacuum, $U_4=\Omega_0^{1/\Gamma}$ on every temporal link and $U_i=1$. At quadratic order the component $A^{jj'}$ of the spatial gauge field with temporal Fourier index $k=0,\dots,\Gamma-1$ has the lattice mass
\begin{equation}\label{eq:Wspectrum}
M_{jj',k}=\Big|2\sin\frac{\pi(j-j'+Nk)}{N\Gamma}\Big|,\qquad \frac{M_{jj',k}}{a}\ \xrightarrow[\Gamma\to\infty]{}\ \frac{2\pi}{L}\Big|k+\frac{j-j'}{N}\Big|\quad(k\ \text{fixed}).
\end{equation}
Exactly $N-1$ modes ($j=j'$, $k=0$: the Cartan photons) are massless; all others have $M\ge 2\sin(\pi/N\Gamma)$, which tends to $m_Wa$ with $m_W=2\pi/(NL)$ as $\Gamma\to\infty$. The $N-1$ Cartan components of the holonomy are massless at tree level and get the masses $m_{\phi,k}$ of \eqref{eq:mphi} at order $g^0$.
\end{result}

\noindent\emph{Proof.} A component $A^{jj'}$ of the gauge field with temporal Fourier index $k$ feels, up to its sign, the twisted momentum $(\theta_{j'}-\theta_j+2\pi k)/\Gamma$, where $e^{i\theta_j}$ are the eigenvalues of $\Omega_0$, $\theta_{j'}-\theta_j=2\pi(j-j')/N$ up to $2\pi$, and the lattice mass is twice the sine of half of it. It vanishes only for $j=j'$, $k=0$; otherwise $|j-j'+Nk|\ge1$.\qedbox

\noindent This is the abelianization scale $NL$. It is \emph{dynamical}: it stays fixed in physical units as $a\to0$. The tower of W bosons is fractional, with masses $2\pi|k+(j-j')/N|/L$, so between $L$ and $NL$ the theory is neither four- nor three-dimensional. There the coupling still runs as in $\R^4$, and at $NL$ it stops.

\noindent Why sines on the lattice? The holonomy is unitary, its eigenvalues lie on a circle, and the mass of a W boson is the length of a chord. With one site around the circle, $\Gamma=1$, the theory is three-dimensional Yang--Mills theory with a unitary adjoint field, and the chords, $2|\sin\frac{\pi(j-j')}N|$ in lattice units, are the whole spectrum. With $\Gamma$ sites every angle, with all its images, is divided by $\Gamma$, and this gives the tower~\cite[Eq.~(2.6)]{PoppitzUnsal2010}. For $\Gamma\to\infty$ at fixed $L$ the chords become arcs.

\subsection{The zero-form center symmetry is the affine \texorpdfstring{$\Z_N$}{Z\_N}}

On a circle the last eigenvalue and the first are neighbors too (\cref{fig:circle}). So next to the $N-1$ monopoles of the three-dimensional Georgi--Glashow model there is one more, the Kaluza--Klein monopole~\cite{LeeYi1998,KvB1998}, which exists only because the holonomy lives on a compact group. The $N$ monopoles together are one instanton, and the $4N$ moduli of the instanton are their $3N$ positions and $N$ phases. One sees this in the construction of all instantons by Atiyah, Drinfeld, Hitchin and Manin~\cite{ADHM1978}, once it is brought into the form that Nahm gave it on a circle~\cite{Nahm1984,KvB1998b}. Is the Kaluza--Klein monopole on the same footing as the others? The zero-form center symmetry says that it is, non-perturbatively and at every lattice spacing.

\begin{result}[Proposition]{(The Kaluza--Klein monopole is as good as the others) \PROVED}\label{res:affine}
Let $P$ be the cyclic shift matrix, $P\Omega_0P^{-1}=e^{2\pi i/N}\Omega_0$. The transformation of $\Zzero$ composed with the global gauge rotation by $P$ is an exact symmetry of \eqref{eq:Z} that fixes $\Omega_0$ and acts on the Cartan subalgebra by the cyclic permutation of eigenvalues, hence on the affine simple coroots $\alpha_j=e_j-e_{j+1}$ (indices mod $N$) by $\alpha_j\to\alpha_{j+1}$. Consequently, in any construction of the effective abelian theory that respects the symmetries, the fugacities of the monopole-instantons with charges $\alpha_1,\dots,\alpha_N$ are equal. At $\theta=0$ the reflection of a long direction is a symmetry too. It keeps the holonomy and reverses the magnetic flux, so the fugacities of the charges $-\alpha_1,\dots,-\alpha_N$ have the same value.
\end{result}

\noindent The proof is one line (\cref{app:affine}): the plaquettes do not see the center, and the deformation is built from $|\tr\Omega_L^n|^2$, which is invariant under the center and under conjugation. So all $N$ monopoles have the same weight, as long as $\Zzero$ is unbroken. Only this zero-form part enters. The one-form part $\Zone$ acts on Wilson loops and leaves the monopoles alone. (In the Georgi--Glashow model itself there is no such symmetry and no $N$-th monopole: the charge $\alpha_N$ is carried by the $N-1$ antimonopoles together, and for $SU(2)$ by the antimonopole itself; see \cref{sec:lattice}.)

\begin{figure}[t]
\centering
\begin{tikzpicture}[scale=1.25]
\draw[gray] (0,0) circle (1.4);
\foreach \k in {0,...,4}{
  \pgfmathsetmacro{\ang}{90-72*\k}
  \fill[MidnightBlue] (\ang:1.4) circle (2.2pt);
  \pgfmathtruncatemacro{\kk}{\k+1}
  \node[MidnightBlue] at (\ang:1.78) {\small $e^{i\theta_{\kk}}$};
}
\foreach \k in {0,...,3}{
  \pgfmathsetmacro{\a}{90-72*\k-36}
  \pgfmathtruncatemacro{\kk}{\k+1}
  \draw[OliveGreen,thick,-{Latex}] (90-72*\k-64:1.12) arc (90-72*\k-64:90-72*\k-8:1.12);
  \node[OliveGreen] at (\a:0.78) {\small $\alpha_{\kk}$};
}
\draw[BrickRed,thick,-{Latex}] (90-288-64:1.12) arc (90-288-64:90-288-8:1.12);
\node[BrickRed] at (90-288-36:0.72) {\small $\alpha_5$};
\begin{scope}[xshift=5.2cm]
\node[align=left,font=\small,text width=6.4cm] at (0,0) {The eigenvalues of the center-symmetric holonomy $\Omega_0$ sit at the $N$-th roots of unity, up to a common phase, and we number them so that $\theta_j$ decreases. The W boson that connects \emph{neighbors} on the circle is the lightest, $m_W=2\pi/(NL)$, and the monopole-instanton of charge $\alpha_j=e_j-e_{j+1}$ has the smallest action, $S_0=8\pi^2/(g^2N)$. The pair $(N,1)$ is adjacent \emph{only because the eigenvalues live on a circle}: $\alpha_N=-\sum_{j<N}\alpha_j$ is the Kaluza--Klein monopole. The zero-form center symmetry $\Zzero$ rotates the circle by $2\pi/N$ and maps $\alpha_j\to\alpha_{j+1}$.};
\end{scope}
\end{tikzpicture}
\caption{The affine root system as nearest neighbors on the holonomy circle, for $N=5$. For an adjoint Higgs field valued in the Lie algebra, as in the three-dimensional Georgi--Glashow model, the eigenvalues lie on a line: only the $N-1$ simple roots connect neighbors, and the remaining charge, $\alpha_N$, is carried only by a composite, with an action of order the sum of the other $N-1$. For a \emph{group-valued} adjoint field, which is what the Polyakov loop is, the circle closes and there are $N$ neighbors. The takeaway: the affine monopole is a consequence of the compactness of $\Omega$, and the zero-form center symmetry makes it indistinguishable from the others (\cref{res:affine}).}
\label{fig:circle}
\end{figure}

\subsection{Why the Cartan frame is available here}

Everything that follows uses the Cartan torus: magnetic charges in $\Qv$, plaquette fluxes, a dual photon. In ordinary Yang--Mills on $T^4$ or $\R^4$ such a frame is not useful, and it is worth saying precisely why it is useful here. Any gauge-invariant plaquette weight, Wilson or heat kernel, is a class function, so evaluating it on the diagonal representative of each $U_p$ is exact, plaquette by plaquette, on any lattice. What fails in ordinary Yang--Mills is consistency between plaquettes: the eigenframe of $U_p$ changes from plaquette to plaquette, and the ordering of eigenvalues is defined only up to the Weyl group, so the integer fluxes do not assemble into a $\Qv$-valued two-form. Imposing a common frame by hand is 't~Hooft's abelian projection, a gauge choice whose monopoles depend on the gauge, with the off-diagonal gluons still massless.

With the zero-form center symmetry unbroken, the theory supplies the frame dynamically. The holonomy $\Omega_L(\vx)$ is a group-valued adjoint Higgs field which sits near the clock matrix, with non-degenerate, evenly spaced eigenvalues. Where its eigenvalues are within $\pi/N$ of those of $\Omega_0$, labeling each eigenvalue by the clock eigenvalue it is closest to is canonical, with no Weyl ambiguity, and the eigenvector matrix $h(\vx)$ is unique up to the maximal torus. In the rotated links $h(\vx)^\dagger U_i(\vx)h(\vx+\hat\imath)$ the off-diagonal components are the W bosons, massive by \cref{res:Wgap}, and the residual gauge group is the torus. This is dynamical abelianization, not a gauge choice: the frame is fixed by a physical field, and it fails only inside monopole cores, where two eigenvalues of the holonomy meet. On a fine lattice the field that does this is the holonomy at the scale $L$ and not the bare Polyakov loop, whose eigenvalues are scrambled by the fluctuations at the scale of the lattice spacing (\cref{sec:lattice}). For the block field at the scale $\varrho L$ the two are the same thing, and it is to that field, with its links, that the frame is applied (\cref{app:Wregion}).

In this frame the Wilson action gives ${\rm Re}\tr e^{i\theta_p}=\sum_{i=1}^N\cos(\nu_i\cdot\theta_p)$, with $\nu_i$ the weights of the fundamental representation, a sum of exactly periodic $U(1)$ Wilson terms. The heat-kernel action is closer to Villain: on the maximal torus it is a Gaussian sum over coroot fluxes~\cite{MenottiOnofri1981},
\begin{equation}\label{eq:poisson}
K_t(e^{iH})=C_g\sum_{n\in\Qv}\ \prod_{\alpha>0}\frac{\alpha(H+2\pi n)/2}{\sin\big(\alpha(H)/2\big)}\ \exp\Big[-\frac1{g^2}\big\|H+2\pi n\big\|^2\Big],
\end{equation}
in which the label $n_p\in\Qv$ of a plaquette $p$ is its flux, and the prefactor, the ratio of the flat to the Haar measure, is the remnant of the W bosons. Individual terms of \eqref{eq:poisson} are not positive far from the identity (only the sum is), so for the effective theory we use the modified Villain form of \cref{sec:effective}, in which fluxes and monopole fugacities are independent variables and all weights are positive by construction. For the four-dimensional theory either action will do.

\subsection{Where the monopoles live on the lattice}\label{sec:monopoles-lattice}

Monopole-instantons are not microscopic objects of pure $SU(N)$ gauge theory. They are created by the Higgsing. Once the holonomy fixes a Cartan frame, the heat-kernel action gives every plaquette a flux, the label $n_p\in\Qv$ in \eqref{eq:poisson}. The magnetic current $m=dn$ on $3$-cubes is then conserved, and its winding around the circle, inside a spatial region through whose boundary no current flows, is a three-dimensional magnetic charge in $\Qv$ (\cref{app:affine}). On smooth fields the same charge can be read off with no gauge fixing at all: where the holonomy has distinct eigenvalues, its eigenframe is a point of the flag manifold $SU(N)/U(1)^{N-1}$, and $\pi_2\big(SU(N)/U(1)^{N-1}\big)\cong\Qv$. The degree of the eigenframe on the boundary of a coarse cell is the magnetic charge inside, the 't~Hooft--Polyakov charge with the holonomy as the adjoint Higgs field.

On a fine lattice the monopole-instanton is a smooth object. Its core has size $m_W^{-1}=NL/2\pi$, that is $N\Gamma/2\pi$ lattice spacings, and its plaquettes are of order $(2\pi/N\Gamma)^2$.

\begin{result}[Computation]{(Lattice monopole action) \PROVED\ for the discretized BPS solution, \NUM\ for the minimizer}\label{res:Slat}
Let $x=2\pi/(N\Gamma)=m_Wa$. For static configurations in the $(j,j+1)$ block with the center-symmetric holonomy at infinity, the minimal Wilson action is $S_{\rm lat}=S_0F(x)$, the same function for all $N$, $j$ and $\Gamma$, with
\begin{equation}
F(x)=1-c_2x^2+O(x^4),\qquad c_2=\frac{\pi^2}{90}+\frac{2\zeta(3)}{\pi^2}-\frac13=0.0199166\ldots
\end{equation}
For $x<x_c=1.6164(5)$, i.e.\ $N\Gamma>3.89$, the minimizer is the smooth monopole; for coarser lattices it is an abelian point monopole of action $0.2379\,N\Gamma\,S_0$ (\cref{fig:monopole}b).
\end{result}

\noindent The coefficient $c_2$ comes from the $O(a^2)$ term of the Wilson action on smooth fields, $-\frac{a^2}{12g^2}\int\sum_{\mu\nu}\tr(D_\mu F_{\mu\nu})^2$, evaluated on the BPS monopole, as for the instanton in~\cite{GGSvB1994}. Notice the sign: as for lattice instantons, the Wilson action makes the monopole slightly \emph{cheaper} than in the continuum. Unlike an instanton, however, the monopole cannot shrink to lower its action further, because its size is fixed by the holonomy. This is the first place where the fine lattice is simpler than the coarse one: at $a\ll L$ there is a single kind of monopole, smooth, and its action converges. No other field of this charge, smooth or rough, can do better in the limit; this is \cref{res:latbound}. The coarse branch of \cref{fig:monopole}b is the other kind, and it is the monopole of the G\"opfert--Mack problem. When the core is smaller than a lattice spacing, what is left is a Dirac monopole inside one lattice cube, the object of Polyakov's analysis of compact QED$_3$~\cite{Polyakov1977} and of the theorem of G\"opfert and Mack~\cite{GM1982}. Its action is a Coulomb self-energy cut off at the lattice spacing, as in \eqref{eq:mDGM} (where the Villain action has $0.2527$ in place of $0.2379$), and it grows linearly with the number of sites around the circle. This paper works on the fine side, $N\Gamma>4$. There the point monopole is heavier than the smooth one, by a factor that grows with $N\Gamma$, and it drops out as $a\to0$; its counterpart on the block lattice is the simplest example of a magnetic charge hidden in a large-field region, the subject of \cref{app:rod}. The numerical part of \cref{res:Slat}, the minimizer and the coarse-lattice branch, comes from a minimization of the static lattice action in cubes of increasing size, surrounded by the field of the continuum monopole (script and table in the ancillary files). The minimization also confirms the analytic coefficient: the deficit $(1-S_{\rm lat}/S_0)/x^2$ of the numerical minimum tends to $c_2$ as $x\to0$.

\paragraph{The monopole of the deformed theory.} Two things distinguish the monopole-instanton of this theory. First, it has no fermion zero modes. There are only the four bosonic ones, three positions and one angle, and nothing stands between a single monopole and the mass of the dual photon. At one loop and at $\theta=0$ its amplitude is positive (\cref{res:fugacity}), and the gas is a positive Coulomb gas. (In QCD with massless adjoint fermions the zero modes forbid a single monopole from contributing, and the job passes to magnetic bions~\cite{Unsal2007}.) Second, its weight is not that of a BPS monopole, although the solution is one. BPS is a property of the classical action. The deformation is of order $\hbar^0$ and does not enter the classical equations, so the saddle is the self-dual monopole-instanton, with action $S_0$ exactly, with the holonomy in the role of a massless Higgs field and a $1/r$ tail. The potential of the holonomy belongs to the integrand. But it cannot be left there as a factor of order one: evaluated on the BPS solution, its integral over space diverges linearly, because of the $1/r$ tail. The holonomy is massive, by \eqref{eq:mphi}, and it screens its own tail at the distance $m_\phi^{-1}\sim L/g$, far outside the core. The result is a finite term $\delta S$ of order $1/g$ in the exponent, small compared with $S_0\sim1/g^2$ and large compared with one: it lies between the classical action and the one-loop determinant. Anber and Poppitz found the same effect in the theory with adjoint fermions, where it is the one-loop potential that gives the holonomy its mass~\cite{AnberPoppitz2011}. We compute it in \cref{sec:fugacity}; it does not touch the leading exponent.

\paragraph{Why the W bosons cannot simply be dropped.} If one deletes the W bosons and keeps only the Cartan components of the plaquettes, the resulting $U(1)^{N-1}$ model has an accidental symmetry under the whole Weyl group $S_N$, under which all $N^2-N$ roots are equivalent. With $S_N$ gauged it is the semi-Abelian theory of~\cite{NTU2021}, in which all $N-1$ photons are degenerate and string tensions depend on more than $N$-ality. Deformed Yang--Mills theory is a different theory: the holonomy breaks $S_N$ to the cyclic $\Z_N$ of \cref{res:affine}, which together with charge conjugation makes the dihedral group $D_N$. The W bosons give each $D_N$ orbit of roots its own core and its own fugacity, and the affine orbit dominates. The effective theory must therefore be built with the affine monopoles put in explicitly, which is what we do next.
\section{The monopole fugacity at one loop: where \texorpdfstring{$\frac{11N}{3}$}{11N/3} sits}\label{sec:fugacity}

Besides the charges and the coupling at the scale of the circle, the effective theory of the next section needs one number from the four-dimensional theory: the weight $y$ of one affine monopole-instanton per unit volume. In~\cite{UY2008} it was obtained by dimensional transmutation: the four bosonic zero modes give four powers of the Pauli--Villars mass $M$, the nonzero modes were taken to give $M^{-1/3}$ by 't~Hooft's relation between the vector and scalar determinants on self-dual backgrounds, and $e^{-S_0}M^{11/3}=\Lambda^{11/3}$. On $\R^4$ that relation is 't~Hooft's theorem~\cite{tHooft1976}. On $\R^3\times S^1$ it is not automatic, because the index and the index density of a monopole-instanton can differ; whether the nonzero modes really supply exactly $-\frac13$, on \emph{every} affine monopole including the Kaluza--Klein one, is a statement that has to be checked. We now derive it. The answer is that each affine monopole carries exactly $\frac1N$ of 't~Hooft's instanton in its regulator dependence. The deformation does not enter this count. It enters the amplitude in another way, through the mass that it gives to the holonomy, and we come to that at the end of the section.

\subsection{The amplitude}

The background holonomy is center-symmetric, and monopole $j$ lives in the $SU(2)$ subgroup acting on the components $(j,j+1)$ (on $(N,1)$ for the Kaluza--Klein monopole), with Cartan generator $H_j$, the diagonal matrix with entries $\frac12$ and $-\frac12$ in these two places. The monopole is self-dual, with topological charge $Q=\frac1N$ and action $S_0=8\pi^2/(g^2N)$. Every field is regularized by Pauli--Villars fields of a common mass $M$, and every determinant is normalized to the vacuum with the same holonomy, $\detM X=\prod_\lambda\lambda/(\lambda+M^2)$; $\detpM$ omits zero modes. With $\Lambda^{b_0}=M^{b_0}e^{-8\pi^2/g^2(M)}$,
\begin{equation}\label{eq:SM}
e^{-S_0(M)}=\Big(\frac\Lambda M\Big)^{b_0/N}.
\end{equation}
In background Feynman gauge the gauge fluctuations are governed by $\Delta_{\rm vec}=-D^2\delta_{\mu\nu}+2i\,{\rm ad}F_{\mu\nu}$ and the ghosts by $-D^2$, both in the adjoint. The amplitude of monopole $j$ is
\begin{equation}\label{eq:Zj}
\frac{Z_j}{Z_0}=e^{-S_0(M)}\int\prod_{i=1}^4\frac{M\,d\xi_i}{\sqrt{2\pi}\,g}\ \big[\detpM\Delta_{\rm vec}\big]^{-1/2}\detM(-D^2_\adj)\ e^{-\Delta S_{\rm def}},
\end{equation}
where $\Delta S_{\rm def}$ is the deformation evaluated on the background, relative to the vacuum: being of order $g^0$, the deformation enters at one loop only in this way, and it does not depend on $M$. (Space is a ball of large radius here. On the BPS solution $\Delta S_{\rm def}$ and the determinants grow with this radius, because of the $1/r$ tail of the holonomy. What grows does not depend on $M$, as \cref{app:fugacity} shows, so we can count the powers of $M$ first. At the end of the section the mass of the holonomy stops the growth.) The four bosonic zero modes, three translations and the rotation by $H_j$, give (\cref{app:fugacity})
\begin{equation}\label{eq:bosmeasure}
\prod_{i=1}^4\frac{M\,d\xi_i}{\sqrt{2\pi}\,g}\ \longrightarrow\ \frac{NL\,M^4S_0^2}{4\pi^2}\,d^3z .
\end{equation}

\subsection{Locality fixes the power of \texorpdfstring{$M$}{M}}

For a Laplace-type operator $\Delta=-D^2+E$ on $\R^3\times S^1$, where $E$ contains no derivatives and is a traceless matrix in the spin and color indices of the field, the determinant normalized to the vacuum obeys, by the short-time expansion of the heat kernel~\cite{Vassilevich2003},
\begin{equation}\label{eq:logM}
\begin{gathered}
\log\detpM\Delta=-\big(a_2(\Delta)-n_0(\Delta)\big)\log M^2+O(M^0),\\
a_2(\Delta)=\frac1{16\pi^2}\int d^4x\,\tr\Big(\frac12E^2-\frac1{12}F_{\mu\nu}F_{\mu\nu}\Big),
\end{gathered}
\end{equation}
with $n_0$ the number of zero modes and $F_{\mu\nu}=i[D_\mu,D_\nu]$ the field strength in the representation of the field. For the ghosts $E=0$. For the gauge fluctuations $E$ is the spin term of $\Delta_{\rm vec}$, $E_{\mu\nu}=2i\,{\rm ad}F_{\mu\nu}$, the coupling of the magnetic moment of the gluon to the background field. The coefficient $a_2$ is a local integral: the regulator probes distances $1/M\ll L$, and the holonomy enters the heat kernel only through winding terms of order $e^{-k^2L^2/4t}$ (\cref{app:fugacity}). Its integrand falls off like $1/r^4$, so for a large ball the size of the ball does not matter. The zero modes enter \eqref{eq:logM} with the sign that cancels their measure. Summing the local coefficients over all fields gives, pointwise in the background,
\begin{equation}\label{eq:p}
\frac{Z_j}{Z_0}\ \propto\ M^{\,b_0\frac{g^2S_{\rm cl}}{8\pi^2}}\,e^{-S_0(M)},
\end{equation}
with $b_0=\frac{11}{3}N$ from the gauge field and ghosts (\cref{app:fugacity}); at one loop nothing else in \eqref{eq:Zj} depends on $M$. The two terms of $a_2$ contribute to $b_0$ with opposite signs. In units of $\frac1{32\pi^2}\int F^aF^a$ the spin term $\frac12E^2$ gives $4N$, and the orbital terms $-\frac1{12}F_{\mu\nu}F_{\mu\nu}$ of the gauge field and of the ghosts together give $-\frac13N$: asymptotic freedom is the paramagnetism of the gluon spin outweighing the diamagnetism of its orbital motion~\cite{Nielsen1981}. For a self-dual monopole $g^2S_{\rm cl}/8\pi^2=Q=\frac1N$, so each amplitude is separately renormalization-group invariant:
\begin{equation}\label{eq:locality}
\frac{Z_j}{Z_0}\ \propto\ \Big(\frac\Lambda M\Big)^{b_0/N}M^{b_0/N}=\Lambda^{b_0/N}\times(\text{$M$-independent}).
\end{equation}
The power of $M$ is fixed by the classical action. It cannot know where the zero modes are or how many sit on a given monopole.

\subsection{Spin and orbital parts, and the 't~Hooft relation}

The general rule does not yet show how the zero modes are compensated. For that, one opens up the determinants. With $\Dsf=s_\mu D_\mu$, $s_\mu=(-i\vec\sigma,1)$, self-duality gives $\Delta_-\equiv\Dsf^\dagger\Dsf=-D^2-2\sigma\cdot B$ and $\Delta_+\equiv\Dsf\Dsf^\dagger=-D^2\otimes1_2$~\cite{tHooft1976}; the vector operator is $\Delta_{\rm vec}\cong\Delta_-\otimes1_2$ in the adjoint. Every determinant is then a combination of the orbital part $\detM(-D^2)$ and the spin part, or asymmetry factor,
\begin{equation}\label{eq:Rdef}
\Rs(M)=\frac{\detpM\Delta_-}{\detM\Delta_+},\qquad \Rs\ \propto\ M^{2(n_0-2T(R)Q)} .
\end{equation}
The power of $M$ in $\Rs$ is the difference between the index $n_0$ and the index density $2T(R)Q$, the $\eta$-invariant term of the index theorem on $\R^3\times S^1$~\cite{NyeSinger2000,PU2009}. On $\R^4$ it vanishes and $\Rs\equiv1$, which is 't~Hooft's relation. For the gauge field and ghosts
\begin{equation}\label{eq:spinorbital}
\big[\detpM\Delta_{\rm vec}\big]^{-1/2}\detM(-D^2_\adj)=\Rs_\adj^{-1}\,\detM(-D^2_\adj)^{-1}.
\end{equation}
There are no fermions in the theory: the Weyl operator $\Dsf$ appears only as the square root of the vector fluctuation operator.

\begin{result}[Proposition]{(The adjoint asymmetry vanishes on every affine monopole) \PROVED}\label{res:telescoping}
At the center-symmetric holonomy, for every $j=1,\dots,N$ and every $M$, $\Rs_\adj\equiv1$: the regulated index of the adjoint Weyl operator equals its index, $I_\adj(z)\equiv2$, for all $z$.
\end{result}

\noindent\emph{Proof.} Over all of space neither of the two traces behind $\Rs$ exists, because of the tail of the holonomy. But their difference does, as a limit over balls, and one can calculate it at every proper time $t$ (\cref{app:fugacity}):
\begin{align}
\lim_{\rho\to\infty}\int_{|\vx|\le\rho}\!d^4x\,\tr\big(e^{-t\Delta_-}-e^{-t\Delta_+}\big)(x,x)=\sum_wk_w\varphi_w+\sum_{p\ge1}\frac{e^{-p^2L^2/4t}}{\pi p}\,\mathcal F_p.
\tag{\ref*{eq:spinorbital}$'$}\label{eq:reltrace}\end{align}
Here $k_w=2w(H_j)$ is the magnetic charge seen by the weight $w$, $e^{2\pi i\varphi_w}$ is its phase around the circle, and $\mathcal F_p=\sum_wk_w\sin(2\pi p\varphi_w)$. The first term is the index density. The others come from paths far away from the monopole that wind $p$ times around the circle. (The weights of a multiplet of the monopole's $SU(2)$ belong to one level on the circle, and their $k_w$ add up to zero. So a shift of their $\varphi_w$ by a common integer changes nothing.) Take $j=1$. The triplet $\pm\alpha_1$ has $k=\pm2$, $\varphi=\pm\frac1N$ and contributes $4\sin\frac{2\pi p}N$. The doublets $\pm(e_1-e_{j'})$ ($k=\pm1$, $\varphi=\pm\frac{j'-1}N$) and $\pm(e_2-e_{j'})$ ($k=\mp1$, $\varphi=\pm\frac{j'-2}N$), $j'=3,\dots,N$, contribute the telescoping sum $2\sum_{j'=3}^N[\sin\frac{2\pi p(j'-1)}N-\sin\frac{2\pi p(j'-2)}N]=-4\sin\frac{2\pi p}N$. So $\mathcal F_p=0$ for every $p$, and \eqref{eq:reltrace} is $\sum_wk_w\varphi_w=2T(\adj)Q=2$ at every $t$. This is also the number $n_0$ of zero modes: the four bosonic ones are the only normalizable zero modes of $\Delta_{\rm vec}\cong\Delta_-\otimes1_2$, on every affine monopole~\cite[Thm.~7.1]{FoscoloRoss2023}. So in the proper-time form of $\log\Rs_\adj$ (\cref{app:fugacity}) the integrand vanishes, and $\Rs_\adj\equiv1$. (The limit of large balls is taken at each $t$, before the integral over $t$. This is what $\Rs$ means on all of space.) The regulated index $I_\adj(z)$ is $z$ times the Laplace transform of \eqref{eq:reltrace}, and this is $2$ for all $z$. The cyclic symmetry of \cref{res:affine} carries $j=1$ to every $j$, the Kaluza--Klein monopole included.\qedbox

\medskip
\noindent So at the center-symmetric holonomy the whole spectral pairing of the continuum is divided equally among the $N$ affine monopoles: 't~Hooft's relation holds on each of them, exactly, including the finite parts. (At a generic holonomy it fails. The index of monopole $j$ is still $2$, but its topological charge $Q_j$ is the gap between its two eigenphases divided by $2\pi$, so by \eqref{eq:Rdef} its $\Rs_\adj$ carries the power $M^{4(1-NQ_j)}$. Only the product over all $N$ monopoles is one: their charges $Q_j$ add up to one, and their $\mathcal F_p$ to zero, because $\sum_jH_j=0$.) For $SU(2)$ the cancellation is known from the supersymmetric theory. There the nonzero modes of all fields combine into a power of $\Rs_\adj$. In~\cite{PSU2012} it was computed at any holonomy, from the same index theorem, and found to be trivial at the center-symmetric point. \Cref{res:telescoping} is that cancellation on every affine monopole of $SU(N)$, and without supersymmetry it leaves the orbital determinant, which is where the $-\frac13$ comes from. The physical reason is visible in the proof: the W bosons of the neighboring roots, which see the monopole as half a charge, cancel the asymmetry of the monopole's own triplet.

\subsection{The count: \texorpdfstring{$4-\frac13$}{4 \textminus\ 1/3}}

For the gauge field and ghosts, and with the factor of the deformation set aside, by \eqref{eq:bosmeasure}, \cref{res:telescoping} and \eqref{eq:logM} with $E=0$, $T(\adj)Q=1$,
\begin{equation}
\frac{Z_j}{Z_0}=e^{-S_0(M)}\,\frac{NL\,M^4S_0^2}{4\pi^2}\,d^3z\times\underbrace{\Rs_\adj^{-1}}_{=1}\times\underbrace{\big[\detM(-D_\adj^2)\big]^{-1}}_{\propto M^{-1/3}} .
\end{equation}
The zero modes give $M^4$, the orbital part $M^{-1/3}$, the spin part nothing, and the total is
\begin{equation}
4-\frac13=\frac{11}{3}=\frac{b_0}{N},\qquad b_0=\frac{11N}3 .
\end{equation}
The split is 't~Hooft's, per unit of topological charge: the paramagnetic $4$, the spin term of \eqref{eq:logM}, is carried entirely by the zero modes, and the nonzero modes are purely diamagnetic.

So a single monopole-instanton sees the beta function of the four-dimensional theory, one $N$-th of it, and the regulator drops out of its weight. From far away it looks like a point charge in three dimensions, but it is an object of the four-dimensional continuum theory. This is the difference from the monopole of compact QED$_3$, the one of Polyakov and of G\"opfert and Mack. In that theory there is only the photon, and the lattice spacing sets the weight of a monopole, through the Coulomb self-energy of a point~\cite{Polyakov1977,GM1982}.

\subsection{The fugacity of the deformed theory}

So far the deformation has played no role, and that is the point: the power of $\Lambda$ is that of Yang--Mills theory. It enters the amplitude in two other ways.

\emph{It makes the amplitude finite.} Let $\theta\in\R^N$ be the eigenphases of the holonomy. The gap between the two that monopole $j$ connects is $\alpha_j\cdot\theta$ for $j<N$ and $\alpha_N\cdot\theta+2\pi$ for the Kaluza--Klein monopole, and at $\Omega_0$ it is $2\pi/N$ for all of them. Outside its core a BPS monopole displaces the eigenphases by a Coulomb tail, $\theta(r)=\theta_\infty-\frac{L}{2r}\,\alpha_j$. At distances $r\gg m_W^{-1}$, where the holonomy varies slowly, the effective action of this tail at order $g^0$, the deformation on the background together with the infrared part of the determinants, is $\frac{2}{\pi^2L^3}\int d^3x\,[v_\kappa(\theta(x))-v_\kappa(\theta_\infty)]$. At large $r$ the integrand is the Hessian of $v_\kappa$ at $\Omega_0$ evaluated on the tail, of order $1/r^2$, and the integral grows linearly with the size of space. In pure Yang--Mills theory, $\kappa=0$, the Hessian is negative, and the weight of a single monopole grows exponentially with the size of space: this is the instability of \cref{res:positivity}, seen from the monopole. The problem is known from Yang--Mills theory at finite temperature. There, in the words of~\cite{DGPS2004}, the single-monopole measure is ``too badly divergent in the infrared region'' to be defined. What is finite is the weight of the neutral caloron, which is computed there exactly for $SU(2)$, and which is known for $SU(N)$ with well-separated constituents~\cite{Slizovskiy2007}. At large separation the $SU(2)$ weight contains an interaction between the two constituents. It is linear in their separation and proportional to the second derivative of the perturbative potential of the holonomy. (At a holonomy in the center of $SU(2)$ nothing is abelian, and the static BPS solution is an instanton, with an integer charge; for unit charge it is the periodic instanton at infinite size. Its determinant was calculated in~\cite{Zarembo1996}. The power of the cutoff is $-\frac23$ for each unit of charge, hence $-\frac13$ for a charge of $\frac12$, in agreement with our count.) For $\kappa>1$ the Hessian is positive (\cref{res:window}), and the linear growth has a different meaning. It says that the BPS solution is not the saddle point of the effective action. The holonomy is massive, its tail is screened beyond $m_\phi^{-1}$, and the growth stops there.

\emph{It adds a term of order $1/g$ to the exponent.} The cost of the screening is of order $\frac{L}{g^2}\,m_\phi\sim1/g$, and since $m_\phi\ll m_W$ it can be computed by matching. Let $\mathcal M_\phi$ be the positive matrix on $\t$ whose eigenvalues on the Fourier modes are the masses $m_{\phi,k}$ of \eqref{eq:mphi}. Outside the core the Cartan components of the holonomy are free massive fields, with the action $\frac{1}{g^2L}\int d^3x\,\big[|\nabla\theta|^2+(\theta-\theta_\infty)^T\mathcal M_\phi^2\,(\theta-\theta_\infty)\big]$, and the solution sourced by the core is
\begin{equation}\label{eq:tail}
\theta(r)=\theta_\infty-\frac{L}{2r}\,e^{-\mathcal M_\phi r}\,\alpha_j\ \simeq\ \theta_\infty+\frac L2\,\mathcal M_\phi\,\alpha_j-\frac{L}{2r}\,\alpha_j\qquad\big(m_W^{-1}\ll r\ll m_\phi^{-1}\big).
\end{equation}
In this window the core sees an unscreened BPS tail, but around a holonomy displaced from $\Omega_0$ by $\frac L2\mathcal M_\phi\alpha_j$, in which the two eigenvalues that the monopole connects are further apart. The action of a BPS monopole is $\frac{4\pi}{g^2}$ times that gap, which is $S_0$ at $\Omega_0$, so the displacement raises it by $\frac{2\pi L}{g^2}\,\alpha_j^T\mathcal M_\phi\,\alpha_j$. The screened tail, for its part, costs less than the Coulomb tail that it replaces, by half of this amount (\cref{app:fugacity}). The magnetic field is not screened, and its energy does not change. The net effect is the $\delta S$ of \eqref{eq:yfug}.

\begin{result}[Computation]{(The fugacity of the deformed theory) \PROVED\ at one loop for (i) and, given (iv), for (ii); \COMP\ for (iii), \OUTLINE\ for (iv)}\label{res:fugacity}
Let $\kappa>1$, and let $g$ be the coupling at the scale of the circle, with $g^2N$ small enough that $m_\phi\ll m_W$. At the center-symmetric holonomy every affine monopole-instanton $j=1,\dots,N$ has the same amplitude $y\,d^3z\,e^{i\alpha_j\cdot\sigma}$, with
\begin{equation}\label{eq:yfug}
y=\mathcal K_N\,\frac{S_0^2}{L^3}\,(\Lambda L)^{11/3}\,e^{-\delta S},\qquad
\delta S=\frac{\pi L}{g^2}\;\alpha_j^T\mathcal M_\phi\,\alpha_j=\frac{S_0}{N}\sum_{k=1}^{N-1}\sin^2\frac{\pi k}{N}\;\frac{m_{\phi,k}}{m_W},
\end{equation}
where:
\begin{enumerate}[label=(\roman*),leftmargin=2.2em,itemsep=1pt,topsep=2pt]
\item the power of $\Lambda$ is $b_0/N=\frac{11}{3}$, that of pure Yang--Mills theory, and neither $\mathcal K_N$ nor $\delta S$ depends on $M$;
\item on the BPS solution every factor of the amplitude is positive, so $y>0$ if the screening does no harm: if $\mathcal K_N$ is finite and there is no negative mode, as in (iv);
\item $\delta S$ is the leading term that the mass of the holonomy adds to the exponent; the classical action is $S_0$. By \eqref{eq:mphi},
\begin{equation}\label{eq:deltaS}\begin{aligned}
\delta S&=\frac{4}{g\sqrt N}\,\Sigma_N(\kappa)=\frac{\sqrt{2S_0}}{\pi}\,\Sigma_N(\kappa),\\
\Sigma_N(\kappa)&=\frac{\pi\sqrt{\kappa-1}}{N}\,\sum_{k=1}^{N-1}\sin\frac{\pi k}{N}\,\sqrt{1-\tfrac13\sin^2\tfrac{\pi k}{N}}\;,
\end{aligned}\end{equation}
which for $SU(2)$ is $\delta S=\frac{2\pi}{g}\sqrt{(\kappa-1)/3}=S_0\,m_\phi/(2m_W)$;
\item the screening brings no negative mode, and $\mathcal K_N$ is finite. It depends on $g$ at most through powers and logarithms: $\log\mathcal K_N=O(\log(1/g))$.
\end{enumerate}
\end{result}

\noindent\emph{Proof of (i) and (ii), derivation of (iii), and sketch of (iv).} (i) The second variation of the deformation is of order $g^2$ relative to that of the Wilson action, which has $1/g^2$ in front. At one loop the deformation therefore enters \eqref{eq:Zj} only through its value on the background and through the change of the background that it induces, and neither depends on $M$. The power of $M$ is that of \eqref{eq:locality} with $b_0=\frac{11}{3}N$, and the equality of the $N$ amplitudes is \cref{res:affine}. (On the changed background the Yang--Mills action is $S_0+\frac12\delta S$, so by \eqref{eq:p} the power of $M$ grows by the small amount $\frac{b_0g^2}{16\pi^2}\,\delta S$. This is what it should do: it replaces $g(M)$ in $\delta S$ by the coupling at the scale of the circle. In the factor $S_0^2$ the same happens at two loops.) (ii) On the BPS solution the determinants are those of non-negative operators with their zero modes removed, the collective-coordinate measure \eqref{eq:bosmeasure} is positive, and the deformation is real. (iii) is the matching just described. For the second form of $\delta S$, the affine root $\alpha_j$ has weight $\frac4N\sin^2\frac{\pi k}{N}$ in the $k$-th Fourier mode, and $\frac{4\pi L}{g^2N}=\frac{S_0}{Nm_W}$. The corrections are of relative order $m_\phi/m_W$, up to a logarithm, and since $S_0\,(m_\phi/m_W)^2$ is of order one they belong to $\mathcal K_N$. (iv) With the tail screened, the integral of $v_\kappa(\theta(x))-v_\kappa(\theta_\infty)$ over space converges, and so do the infrared constants of the orbital determinants. What is left in $\mathcal K_N$ is a number of order one from the determinants, together with the next term of the classical expansion, which for the 't~Hooft--Polyakov monopole is of the form $S_0\,(m_\phi/m_W)^2\log(m_W/m_\phi)$~\cite{Gardner1983,ForgacsObadiaReuillon2005}: a power of $g$ in $y$. Two things we do not prove: that the integral over the proper time converges on the screened background, and that the screening, which changes the fluctuation operators a little, brings no negative mode. (It brings none if the screened monopole is the minimum of the effective action among the fields of its charge, as we expect.)

\medskip
\noindent The main point is the form of the exponent,
\begin{equation}\label{eq:ymain}
y\ \sim\ \exp\Big[-\frac{8\pi^2}{g^2N}+O\Big(\frac1g\Big)\Big],
\end{equation}
where the term of order $1/g$ is $-\delta S$. It sits between the classical action, of order $1/g^2$, and the one-loop determinants, of order one: the exponent of the monopole amplitude is a series in $g$ and not in $g^2$, and since $\delta S/S_0=O(g)$ the leading asymptotics are unchanged. For $SU(2)$ it is the first term of the expansion of the mass of the 't~Hooft--Polyakov monopole in the ratio $\beta=m_H/m_W$ of the Higgs mass to the W mass, $M=M_{\rm BPS}\,(1+\frac12\beta+\dots)$, derived in~\cite{KirkmanZachos1981} (see also~\cite{Gardner1983,MantonSutcliffe2004}, and~\cite{DunneShinn2026} for non-BPS monopoles as resurgent trans-series). On the small circle the Higgs field is the holonomy, whose potential is of order $\hbar^0$, so $\beta$ is of order $g$; Anber and Poppitz noticed this in $SU(2)$ gauge theory with adjoint fermions~\cite{AnberPoppitz2011}. What is added here is the derivation by matching (\cref{app:fugacity}), the matrix form that $SU(N)$ needs, and the dependence on $\kappa$. What remains uncomputed is $\mathcal K_N$, which enters the gap and the string tension only as a prefactor.

The instanton is consistent with this count. At the center-symmetric holonomy it is the composite of one monopole-instanton of each of the $N$ types~\cite{LeeYi1998,KvB1998}, and the product of the $N$ amplitudes carries $M^{4N-\frac N3}\,e^{-8\pi^2/g^2(M)}=\Lambda^{b_0}$, the power in 't~Hooft's instanton measure~\cite{tHooft1976}; this is the third way of \cref{sec:uv}.

\section{The effective theory at the matching scale}\label{sec:effective}

\subsection{Maxwell theory, with the monopoles of the parent theory put back}

We now write down the long-distance theory, following the two-step construction of~\cite[App.~C]{NSU2024}. It lives on an auxiliary cubic lattice, with $G=L/b$. The spacing $b$ is ours to choose, much larger than a core; this is not the coarse lattice of \cref{fig:scales}b, whose spacing $\sim NL$ is a physical scale. The variables are link angles $\theta_\ell\in\t/2\pi\Qv$, plaquette integers $n_p\in\Qv$ and a multiplier $\sigma_c$ on each cube, with values in $\t^*/2\pi\Lw$, $\Lw$ the weight lattice. Here $\t$ is the Cartan subalgebra, identified with the traceless vectors of $\R^N$, and $\Qv$ is the root lattice of $SU(N)$. First, a Lagrange multiplier removes every monopole,
\begin{equation}\label{eq:maxwell}
Z_{\rm Max}=\int\prod_\ell d\theta_\ell\sum_{\{n_p\in\Qv\}}\int\prod_cd\sigma_c\;\exp\Big[-\frac{G}{g^2}\sum_p\|(d\theta+2\pi n)_p\|^2-i\sum_c\sigma_c\cdot(dn)_c\Big],
\end{equation}
which is pure $U(1)^{N-1}$ Maxwell theory with an exactly massless dual photon and the magnetic shift symmetry $\sigma\to\sigma+{\rm const}$. Static charges in it feel only the logarithmic Coulomb potential: confinement in the symmetry sense, with no string tension. Second, the $N$ affine monopole-instantons are put back by multiplying the integrand by $\prod_c\widehat W(\sigma_c)$,
\begin{equation}\label{eq:cubegen}
\widehat W(\sigma)=\exp\Big[\zeta\sum_{j=1}^N\Big(e^{i\alpha_j\cdot\sigma}+e^{-i\alpha_j\cdot\sigma}\Big)\Big],
\end{equation}
with one common fugacity $\zeta>0$. It is common by \cref{res:affine}, and at one loop and at $\theta=0$ it is positive by \cref{res:fugacity}. Nothing else is inserted: every other magnetic charge is a composite of affine ones. In the effective theory the monopole is simply the monopole of the continuum theory, seen from far away, and $\zeta\simeq y\,b^3$ is its weight in one cell, with $y$ the density \eqref{eq:yfug}. On the auxiliary lattice it is again a point, like the first monopole of \cref{fig:monopole}, but its weight is that of the second; this is the difference from compact QED$_3$.\footnote{In compact QED$_3$ the action of the monopole is the Coulomb self-energy of the point. Here the action is already in $y$, and the self-energy $S_{\rm self}=v(0)\frac{NL}{b}S_0$ that the Gaussian part of \eqref{eq:maxwell} gives to a point charge is compensated: exactly, $\zeta=\zeta_*e^{S_{\rm self}}$ with $\zeta_*=y\,b^3$. In the window \eqref{eq:window}, $S_{\rm self}\ll1$.} We take
\begin{equation}\label{eq:window}
v(0)\,NL\,S_0\ \ll\ b\ \ll\ m_k^{-1}.
\end{equation}
Here $v(0)=0.2527\ldots$ is the lattice Coulomb potential at the origin, and the window is exponentially wide, since $m_k\propto e^{-S_0/2}$. The left inequality makes the Coulomb energy of two monopoles in neighboring cells small, and the right one makes a Debye length many cells; inside the window the leading physics does not depend on $b$. The holonomy scalars have a range much shorter than a cell, $m_\phi\,v(0)\,NLS_0\gg1$ (\cref{sec:oneloop}): their Yukawa forces between monopoles are local, and all that they leave in the effective theory is the factor $e^{-\delta S}$ in $y$.

\begin{result}[Theorem]{(The effective model is a positive Coulomb gas and an affine Toda theory) \PROVED}\label{res:dual}
Consider the model \eqref{eq:maxwell} with the monopole weights \eqref{eq:cubegen}, $\zeta>0$, in a finite box of cells, with all links of the box integrated over. (i) Integrating out $\sigma_c$ gives the cube weight $W\big((dn)_c\big)$ with
\begin{equation}
W(q)=\sum_{\substack{n\in\Z^N\\ \sum_jn_j\alpha_j=q}}\ \prod_{j=1}^NI_{n_j}(2\zeta)\ \ge0,
\end{equation}
$I_n$ the modified Bessel functions. So the model is exactly a lattice Coulomb gas of charges $q\in\Qv$ with non-negative activities, and at fixed $q$, $W(q)\simeq c_q\,\zeta^{n(q)}$ as $\zeta\to0$, with a number $c_q>0$ and $n(q)$ the least number of affine monopoles and antimonopoles that make $q$. (ii) Summing over $n$ and integrating the link angles gives exactly
\begin{equation}\label{eq:toda}
Z\propto\int\prod_cd\sigma_c\;\exp\Big[-\frac{g^2}{16\pi^2G}\sum_{\langle cc'\rangle}\|\sigma_c-\sigma_{c'}\|^2+2\zeta\sum_c\sum_{j=1}^N\cos(\alpha_j\cdot\sigma_c)\Big],
\end{equation}
a lattice affine Toda theory, with $\sigma_c\in\t^*$ non-compact, and with $\sigma=0$ outside the box. (iii) For $\nu\in\Lw$ and a closed loop $C$ spanned by a surface $\Sigma$, the Wilson loop $W_\nu(C)=\exp\big(i\nu\cdot\sum_{\ell\in C}\theta_\ell\big)$ is the ratio $Z[\nu,\Sigma]/Z$, where $Z[\nu,\Sigma]$ is \eqref{eq:toda} with $\sigma_c-\sigma_{c'}$ replaced by $\sigma_c-\sigma_{c'}-2\pi\nu$ on every dual link that crosses $\Sigma$. The result depends on $C$ only, not on $\Sigma$.
\end{result}

\noindent The proofs are in \cref{app:dual}. (i) is the generating function of the Bessel functions applied to each species, (ii) is the modified Villain duality~\cite{SG2019} together with the integer Poincar\'e lemma, and (iii) is the Dirac sheet: since $\nu\cdot q\in\Z$ for every $q\in\Qv$, the loop can be written as a flux of $d\theta+2\pi n$ through $\Sigma$, and the sheet is invisible to the monopoles but not to the dual photon. This is the form in which G\"opfert and Mack state the Wilson loop for $U(1)$~\cite[eq.~(1.5)]{GM1982}, here with vector charges. The surface independence is the statement that $e^{2\pi i\nu\cdot q}=1$, Dirac quantization. (On a torus there is also a sum over the electric flux that winds around it, an element of $\Lw^3$, and one of the $\sigma_c$ runs over one period only. For a given loop the sectors with flux disappear as the torus grows, see \cref{app:dual}.)

Throughout we work at $\theta=0$, where all fugacities are positive. A $\theta$ angle would enter the effective theory only as a phase of the fugacities, $e^{i\theta/N}$ for each affine monopole and $e^{-i\theta/N}$ for each antimonopole, since each carries topological charge $\pm\frac1N$~\cite{Unsal2012}, and the activities of the gas in \cref{res:dual} would no longer be positive.

\subsection{Debye masses and the regime of the gas}

The minima of the potential in \eqref{eq:toda} are at $\sigma\in2\pi\Lw$. Expanding around $\sigma=0$ after normal ordering with respect to the massless Gaussian, $\zeta\,e^{i\alpha_j\cdot\sigma}=\zeta_*{:}e^{i\alpha_j\cdot\sigma}{:}$ with $\zeta_*=y\,b^3$, the mass matrix is proportional to $\sum_j\alpha_j\alpha_j^T$. This is a circulant on $\t$ with eigenvalues $4\sin^2(\pi k/N)$, $k=1,\dots,N-1$. In physical units ($m_k\ll b^{-1}$),
\begin{equation}\label{eq:debye}
m_k^2=\frac{64\pi^2L\,y}{g^2}\,\sin^2\frac{\pi k}{N},\qquad k=1,\dots,N-1 .
\end{equation}
This is the spectrum of~\cite{UY2008}. The spacing $b$ has dropped out of it. At distances much larger than $b$ the sums in \eqref{eq:toda} are integrals: the gradient term is $\frac{g^2}{16\pi^2L}\int d^3x\,|\nabla\sigma|^2$, and after the normal ordering the cosine term is $2y\int d^3x\sum_j{:}\cos(\alpha_j\cdot\sigma){:}$. Neither contains $b$, so the auxiliary lattice is only a way of organizing the calculation: at leading order every $b$ in the window \eqref{eq:window} gives the same long-distance theory. What the spectrum does depend on is the size of a core, $NL/2\pi$, the physical scale at which the abelian theory starts. It enters through $g=g(m_W)$ and through $y$. At one loop the W bosons make the photon stiffness depend on the $\Z_N$ Fourier mode. The stiffness and the mass matrix are diagonal in the same basis, so the only change is $g^2\to g_k^2(0)$ in the $k$-th mode of \eqref{eq:debye}, with $g_k^2(0)$ the frozen coupling of \cref{res:running}. (With adjoint fermions the same correction to the masses is in~\cite{Lai2023}.)

The masses \eqref{eq:debye} come from expanding the cosine to second order. This is the Debye--H\"uckel approximation, and it is worth saying why it is allowed here, because the same fact decides which rigorous methods apply. The gradient term gives two monopoles of charges $\alpha_i$ and $\alpha_j$ at a distance $r$ the Coulomb action $\alpha_i\cdot\alpha_j\,r_*/(2r)$, where
\begin{equation}
r_*=\frac{4\pi L}{g^2}=\frac{S_0}{m_W}
\end{equation}
is the distance at which the Coulomb action of a monopole and its antimonopole is one in magnitude, the Bjerrum length of this plasma. In terms of it \eqref{eq:debye} is the Debye--H\"uckel formula $m_k^2=16\pi\,r_*\,y\,\sin^2(\pi k/N)$. With the size $m_W^{-1}$ of a core and the mean distance $y^{-1/3}$ between monopoles there are four lengths, and
\begin{equation}
m_W^{-1}\ \ll\ r_*\ \ll\ y^{-1/3}\ \ll\ m_k^{-1}.
\end{equation}
The first inequality is $S_0\gg1$. The other two are one condition, $r_*\,y^{1/3}\ll1$, since $m_k^2\,y^{-2/3}=16\pi\sin^2(\pi k/N)\,r_*y^{1/3}$, and it holds because $y\propto e^{-S_0}$: at their typical distance the monopoles interact weakly. Two things follow. A Debye volume $m_k^{-3}$ holds $y\,m_k^{-3}=[16\pi\sin^2(\pi k/N)\,r_*m_k]^{-1}\gg1$ monopoles of each of the $2N$ kinds, so each of them moves in the mean field of many others. And what the normal ordering leaves of the mean square of $\alpha_j\cdot\sigma$ is of order $r_*m_k$, so the terms of the cosine beyond the second are corrections of this relative order, $r_*m_k\propto e^{-S_0/2}$.

For the auxiliary lattice this means the following. The left end of the window \eqref{eq:window} is $v(0)\,NL\,S_0=2\pi v(0)\,r_*\simeq1.6\,r_*$, and for $b$ below the mean distance a cell rarely holds a monopole, $\zeta_*=y\,b^3\ll1$, while the Coulomb action of two monopoles in neighboring cells is of order $r_*/b\ll1$: the gas is dilute and weakly coupled already at the scale of a cell. This is the regime in which Brydges~\cite{Brydges1978} and Brydges and Federbush~\cite{BrydgesFederbush1980} proved Debye screening for classical Coulomb systems. Compact QED$_3$ at weak coupling reaches it too, at long distances: the mass \eqref{eq:mDGM} of G\"opfert and Mack is the Debye--H\"uckel one. But it does not start there. On its own lattice a monopole has weight one, and its whole action is a Coulomb self-energy, cut off at a lattice spacing far below the corresponding length, $\pi/g_3^2$ in the units of \cref{sec:GMpuzzle}: at the scale of the lattice the gas is strongly coupled. This is why G\"opfert and Mack first integrate out the short-distance part of the field, by a rigorous block-spin calculation, before the Brydges--Federbush analysis can be used~\cite[Sects.~1 and~2]{GM1982}. In our setting the four-dimensional theory has done that work: the action $S_0$ is that of the core, the abelian theory starts at a cell larger than $r_*$, and there it is already a dilute, weakly coupled plasma (\cref{fig:plasma}).

\subsection{String tensions}

The word confinement is used in two senses, and it is worth saying which is which. In three-dimensional lattice gauge theories with a central $U(1)$ the static potential grows at least logarithmically with distance, at every coupling. This goes back to Glimm and Jaffe~\cite{GlimmJaffe1977} and to a comparison inequality of Fr\"ohlich~\cite{Frohlich1979}, and a short proof is in~\cite{Chatterjee2026}, where such a growth is called confinement. Logarithmic growth is the behavior of free Maxwell theory in three dimensions, the Coulomb phase. There a rectangular Wilson loop of a unit charge behaves as $\langle W(R\times t)\rangle\sim\exp[-\frac{e^2}{2\pi}\,t\log R]$, for the action $\frac1{4e^2}\int F_{\mu\nu}F_{\mu\nu}$, and tends to zero, so the electric $U(1)$ one-form symmetry is unbroken: this is confinement in the symmetry sense. It is not confinement in the string sense: there is no area law, no string tension, no flux tube and no mass gap. In three dimensions the first kind comes for free, since a continuous one-form symmetry cannot break there, by the higher-form version of the Coleman--Mermin--Wagner argument~\cite{GKSW2015}. The second kind is the work of the monopoles. (An area law for compact QED$_3$ at every coupling, with Wilson's action in place of Villain's, is the subject of~\cite{Tomar2026}, whose proof we have not studied.)

In the dual theory a Wilson loop forces $\sigma$ to jump by $2\pi\nu$ across a sheet spanning the loop. For a large planar loop the transverse problem is one-dimensional: the configuration is a kink of $\sigma$, along the normal to the sheet, from $0$ to $2\pi\nu$ (\cref{fig:film}c), which is another minimum of the potential because $\alpha_j\cdot\nu\in\Z$. The string tension is the kink's action per unit area: Polyakov's result, read as tunneling~\cite{Polyakov1977}. Write the continuum dual action as $\int d^3x\,[K|\nabla\sigma|^2+U(\sigma)]$ with
\begin{equation}
K=\frac{g^2}{16\pi^2L},\qquad U(\sigma)=2y\sum_{j=1}^N\big(1-\cos\alpha_j\cdot\sigma\big),
\end{equation}
so that $m_k^2=4\sin^2(\pi k/N)\,y/K$, which is \eqref{eq:debye}. By the Bogomolny trick, the kink tension is the length of the shortest path from $0$ to $2\pi\nu$ in the metric $4KU\,|d\sigma|^2$:
\begin{equation}\label{eq:tension}
T_\nu=2\sqrt{2Ky}\;\ell_\nu,\qquad \ell_\nu=\min_{\gamma:0\to2\pi\nu}\int_\gamma\Big[\sum_j\big(1-\cos\alpha_j\cdot\sigma\big)\Big]^{1/2}|d\sigma| .
\end{equation}
The length $\ell_\nu$ is a pure number, positive and finite for every $\nu\neq0$: the integrand is bounded, and it vanishes only at the minima $2\pi\Lw$, which are isolated. (For this the roots must span $\t$. With fewer than $N-1$ independent ones there would be flat directions, a kink along them would cost nothing, and some charges would not be confined.) So at this order the string tension is finite and nonzero. For $N=2$, $\ell=4\sqrt2$ and $T=16\sqrt{Ky}=8Km$. For general $N$ the confining string is a kink of the affine Toda potential, and its tension has been studied before: for a fundamental charge and $N=2$ or $3$ the minimum is attained on the straight path~\cite{MeisingerOgilvie2010}, and the minimal paths are known numerically for $N\le10$~\cite{PoppitzShalchian2018}. How far can one trust this formula? First, \eqref{eq:tension} is a leading-order (mean-field) computation, the analogue of the ``classical approximation'' of G\"opfert and Mack, the second formula of \eqref{eq:mDGM}. They proved a bound of this form from below; for the other side, they write, the estimates are lacking~\cite{GM1982}. In our model, as long as nothing is added to \eqref{eq:toda}, the formula is right from both sides, for every $N$ and every $\nu\ne0$: in the window \eqref{eq:window} the string tension is $2\sqrt{2Ky}\;\ell_\nu\,(1+o(1))$. Here $o(1)$ goes to zero when the size $b$ of the cells is far from both ends of the window, which is possible as $S_0\to\infty$. From above this is elementary. The weight in \eqref{eq:toda} is positive and the kink is a trial field, so the bound is Jensen's inequality (\cref{app:dual}). From below it is a theorem (\cref{res:arealaw}). Second, in the effective model without electric charges, every weight has its own tension, beyond $N$-ality~\cite{NTU2021}. The W bosons are dynamical charges in the root lattice, and a sheet of weight $\nu$ can end on a W loop: beyond the string-breaking scale only the $N$-ality of $\nu$ matters, and loops of zero $N$-ality obey a perimeter law. The $N$-ality is the charge of the Wilson loop under the one-form center symmetry $\Zone$, and that every nonzero $N$-ality has a tension is the statement that $\Zone$ is unbroken. For the mass gap the W bosons can be integrated into local corrections; for strings they cannot.

What we need from \eqref{eq:tension} is the ratio of the tension to the square of the gap, $T_\nu/m_1^2=\sqrt2\,\ell_\nu\,K/(m_1\sin(\pi/N))$, which for $N=2$ is $8K/m=2/(\pi\,r_*m)$. It is the inverse of the small parameter of the plasma: the string is heavy in units of the gap for the same reason that the Debye--H\"uckel approximation is good. It is as thick as a Debye length, and yet it hardly moves: a piece of its world sheet of this size costs an action of order $T_\nu/m_1^2$. (Its motion gives the L\"uscher term, \cref{app:vector}.) In the classical approximation compact QED$_3$ has the same ratio, with $g_3^2/4\pi^2$ in the place of $K$. But there the continuum limit at fixed $m_D$ sends $g_3^2/m_D$ to infinity, and the ratio with it (\cref{sec:GMpuzzle}). Here $K$ and $m_1$ are both fixed by $L$ and $\Lambda$, and the lattice spacing enters neither: the ratio is large, of order $e^{S_0/2}$, and finite (\cref{sec:matching}).

\section{Debye screening with affine charges}\label{sec:debye}

What can be proved about the effective model of \cref{res:dual}? We take confinement first, and we begin with the exact gas. This is the model \eqref{eq:maxwell}--\eqref{eq:cubegen}, with the charges, the fugacity and the stiffness that four dimensions give it, and with nothing added. For it the area law holds for every $N$, and in the window \eqref{eq:window} we know the constant:
\begin{equation}\label{eq:exactarea}
\langle W_\nu(C)\rangle\ \le\ e^{-T_\nu\,{\rm Area}(C)+c\,|C|},\qquad T_\nu=2\sqrt{2Ky}\;\ell_\nu\,\big(1+o(1)\big)\qquad\text{for every }\nu\ne0 .
\end{equation}
This is \cref{res:arealaw}, with the bound on $T_\nu$ from above in \cref{app:dual}. The proof uses no expansion, and its idea is simple. The loop forces a wall, across which the dual photon goes from one minimum of its potential to another. Cut space into blocks that are small compared with the Debye length. In such a block the field hardly varies, and yet the block holds of order $e^{S_0/2}$ monopoles. If the field in it is not at a minimum, the block pays in proportion to this number. What the wall gains by wandering and branching is, for each block, only of the order of its logarithm. So the wall is as good as classical, and the string tension is that of the kink. What makes the proof short is an inequality that lets us throw away whatever we do not want to estimate: more monopoles can only mean more confinement (\cref{res:monotone}). The same inequality gives the limit of infinite volume.

The theorem has its limits, and past them one needs an expansion. How fast do correlations decay? For the exact gas the answer is \cref{res:decay}, again for every $N$: at the rate $m_1\,(1+o(1))$ of the lightest dual photon. At the scale of the Debye length the dual photons are $N-1$ free fields with the masses \eqref{eq:debye}. The proof takes cells that are small against the Debye length and still hold many monopoles, and the window \eqref{eq:window} has room for them. And what about the gas beyond leading order, with the neutral corrections that the reduction from four dimensions leaves, and with weights that we do not know exactly? For it there are two theorems to lean on.

\begin{result}[Theorem]{(G\"opfert--Mack, Brydges--Federbush) \CITED}\label{res:GM}
(a)~\cite{GM1982} For the $3$d $U(1)$ Villain model, the string tension $T$ ($\alpha$ in their notation) satisfies $T\ge c\,g_3^2m_D$ for $g_3^2a$ small enough, with $m_D$ as in \eqref{eq:mDGM}; it is positive for all couplings. In a continuum limit with $m_D$ fixed, gauge-invariant correlations converge to those of a free scalar of mass $m_D$. The infinite-volume limit is taken in heat-bath boundary conditions, and its existence is assumed there. (b)~\cite{Brydges1978,BrydgesFederbush1980} Consider a classical Coulomb gas in three dimensions with any finite number of species, integer charges, short-range forces that make it stable, and activities for which it is neutral on average; charge symmetry is not needed. In the Debye--H\"uckel regime (small reduced fugacity, many particles in a Debye sphere), and with walls that are, in essence, grounded, the infinite-volume limit exists, and truncated correlations decay exponentially, on a length close to the Debye length. The proof is a cluster expansion around mean field. See~\cite[Thm.~II.1]{BrydgesMartin1999} for the statement, and~\cite{Imbrie1983} for charges in arbitrary ratio.
\end{result}

\noindent The method of~\cite{GM1982} has two steps. The first is a block-spin integration of the short-distance part of the field, which produces a sine-Gordon effective action with a Pauli--Villars cutoff of order $m_D$. The second is the Brydges--Federbush expansion around mean field: the domain walls between minima of the cosine are treated by a Peierls expansion on blocks of size $\sim m_D^{-1}$, and the spin waves by a cluster expansion. The large parameter of the Peierls expansion is the barrier height per block, of order $g_3^2/m_D$, which is exponentially large. The estimates that make the second step converge are those of~\cite{BrydgesFederbush1980}: G\"opfert and Mack prove what is different on their lattice, and refer to that paper for the rest.

The statement we need is the vector version. We formulate it for the model of \cref{res:dual} with local corrections, because this is the form in which we expect it from the four-dimensional theory.

\begin{result}[Claim]{(Affine Debye screening) \OUTLINE}\label{res:affineDebye}
Consider the model \eqref{eq:maxwell}--\eqref{eq:cubegen} with $N$ fixed, in the window \eqref{eq:window}, multiplied by $\exp\big(\sum_XR(X)\big)$ where the sum runs over connected sets $X$ of cells and $R(X)$ is a local, gauge-invariant and magnetically neutral function, invariant under the cyclic $\Z_N$ and under $\sigma\to-\sigma$, with $|R(X)|\le\eta^{|X|}$. For $\eta$ small enough: (i) the infinite-volume limit exists; (ii) truncated correlations of local gauge-invariant observables decay at rate $m_1(1+o(1))$, with $m_1$ from \eqref{eq:debye}; (iii) for every $\nu\in\Lw$ with nonzero $N$-ality and every planar rectangle $C$, $|\langle W_\nu(C)\rangle|\le e^{-T_\nu\,{\rm Area}(C)+c\,|C|}$, with $T_\nu\ge c'\,K\,m_1$ and with a number $c$ that does not depend on $C$.
\end{result}

\noindent For $R=0$ all three statements are proved, for every $N$: (i) and (iii) in \cref{app:vector}, for every $\nu\ne0$ and on all cells of the window, and (ii) in \cref{app:decay}, on cells at its upper end, which hold a great many monopoles. As long as the gas is the exact one, the cells are ours to choose. But the reduction delivers it on small cells, and with $R\ne0$. On small cells (ii) is known for $N=2$ and $R=0$, as we will see, and for $N\ge3$ it is open. We sketch why we expect the proof of~\cite{BrydgesFederbush1980,GM1982} to go through there, and where the vector structure enters.
\begin{enumerate}[leftmargin=*,itemsep=2pt]
\item \emph{Gaussian part.} In an orthonormal basis of $\t$ the Gaussian measure of \eqref{eq:toda} factorizes into $N-1$ independent copies of the scalar case. Nothing changes here.
\item \emph{Charges.} The activities $W(q)$ of \cref{res:dual}(i) are non-negative, as the Brydges--Federbush expansion needs, and the charges are generated by the $N$ affine roots, which span $\t$. This is what makes \emph{every} component screened: the mean-field mass matrix $\propto\sum_j\alpha_j\alpha_j^T$ is positive definite, with smallest eigenvalue $4\sin^2(\pi/N)$, a fixed number for fixed $N$.
\item \emph{Minima and walls.} The minima of the potential form the lattice $2\pi\Lw$ rather than $2\pi\Z$. A domain wall between neighboring minima costs, per block of size $m_1^{-1}$, an amount of order $K/m_1\propto e^{S_0/2}$, the analogue of the $g_3^2/m_D$ of~\cite{GM1982}. The Peierls expansion has one label per wall (an element of $\Lw$) instead of an integer, which changes the combinatorics by a factor depending only on $N$. The lower bound on the cost of a wall is proved in \cref{app:vector}.
\item \emph{Short distances.} The gas is already dilute and weakly coupled at the scale of a cell (\cref{sec:effective}). So the first, block-spin step of~\cite{GM1982} is replaced by a Mayer expansion of the Brydges--Federbush type with two small parameters. One is the reduced fugacity $\zeta_*=y\,b^3$, and the other is the Coulomb action of two monopoles in neighboring cells, at most $2v(1)\,NLS_0/b\simeq1.08\,r_*/b$, with $v(1)=v(0)-\frac16$ the lattice Coulomb potential at distance one. On cells that hold many monopoles, as in \cref{app:decay}, this step is not needed.
\item \emph{Corrections.} The local terms $R(X)$ are neutral, so they preserve the shift symmetry $\sigma\to\sigma+{\rm const}$ that only monopoles break. This is what keeps perturbative corrections, which are powers of $g^2$ and hence enormous compared with $e^{-S_0}$, out of the photon mass: they can renormalize the stiffness $K$ and the fugacity, but they cannot give the photon a mass by themselves. In \cref{app:neutral} we follow them from the cell to the Debye length.
\item \emph{Area law.} Without corrections this is \cref{res:arealaw}. With them, statement (iii) follows the argument of~\cite{GM1982} for the surface tension of the wall forced by the Dirac sheet, with the jump $2\pi\nu$ replacing $2\pi$. The second term in the exponent is the self-energy of the loop. In their bound it grows like $|C|\log|C|$, as the Coulomb energy of a loop does, and for a long and thin rectangle this can be more than the area term. Screening cuts the logarithm off at the Debye length. So we ask for a constant times $|C|$, as in \eqref{eq:exactarea} for the exact gas. Nonzero $N$-ality is not needed in the model without W bosons, where every $\nu\neq0$ is confined; it becomes necessary once the electric W loops are added (\cref{sec:effective}).
\end{enumerate}
Several of these steps can be made into proofs, and we do so now and, for the vector charges, in \cref{app:vector,app:decay}. What is left we state as one hypothesis, about the four-dimensional theory itself.

\begin{result}[Lemma]{(Steps 1, 2 and 5, and the case $N=2$) \PROVED}\label{res:debyesteps}
(a) The mass matrix $M=\sum_{j=1}^N\alpha_j\alpha_j^T$, restricted to $\t$, has eigenvalues $4\sin^2(\pi k/N)$, $k=1,\dots,N-1$, with the discrete Fourier modes of $\Z_N$ as eigenvectors. In particular $M\ge4\sin^2(\pi/N)\,\mathbf 1$ on $\t$. (b) Let $R(X)$ be magnetically neutral, so that in the dual variables it depends on $\sigma$ only through differences $\sigma_c-\sigma_{c'}$. Then the effective potential of the dual model on constant fields, $\sigma_c\equiv\sigma$, is exactly $-2\zeta\sum_j\cos\alpha_j\cdot\sigma$ per cell: the corrections renormalize the stiffness and the fugacity but contribute nothing to the curvature of the potential on the zero mode. (c) For $N=2$, $\alpha_2=-\alpha_1$, and the cube weight of \cref{res:dual}(i) is
\begin{equation}
W(q\,\alpha_1)=I_q(4\zeta),\qquad q\in\Z .
\end{equation}
So the affine model for $N=2$ is exactly the scalar lattice Coulomb gas of the Villain model, with Bessel activities, but with a fugacity $\zeta$ that is independent of the coupling. (d) Let $Q(\sigma)=\frac12\int_{B}\frac{d^3p}{(2\pi)^3}\,\overline{\tilde\sigma(p)}\cdot\tilde Q(p)\,\tilde\sigma(p)$ be a quadratic form in the dual field, $B$ the Brillouin zone and $\tilde Q(p)$ real symmetric on $\t$, which is magnetically neutral and invariant under the cyclic $\Z_N$. Assume $\|\tilde Q(p)\|\le\eta\,K_b\,\hat p^2$ with $\eta<1$, where $K_b=g^2/(8\pi^2G)$, twice the product of $K$ and $b$, is the stiffness in cell units and $\hat p^2=\sum_i4\sin^2(p_i/2)$, and $\tilde Q(p)=K_b\,\hat p^2\,q_0+o(\hat p^2)$ as $p\to0$. Then multiplying the integrand of \eqref{eq:toda} by $e^{-Q}$ replaces the Gaussian covariance by $C_Q$ with $\tilde C_Q(p)^{-1}=K_b\hat p^2+\tilde Q(p)\ge(1-\eta)K_b\hat p^2$: it stays positive and massless, the potential on the zero mode is unchanged, $q_0$ is diagonal in the $\Z_N$ Fourier basis of (a) with eigenvalues $q_{0,k}$, and the mean-field masses, read off at second order in $p$, become $m_k^2/(1+q_{0,k})$.
\end{result}

\noindent\emph{Proof.} (a) In the basis $e_j$ of $\R^N$, $M=2\cdot\mathbf 1-P-P^{T}$ with $P$ the cyclic shift, whose eigenvalues are $e^{2\pi ik/N}$; so $M$ has eigenvalues $2-2\cos(2\pi k/N)=4\sin^2(\pi k/N)$, and $k=0$ is the direction $(1,\dots,1)$ orthogonal to $\t$. (b) A neutral $R$ is invariant under the global shift $\sigma\to\sigma+c$, so on constant configurations it is a constant, independent of $\sigma$. (c) Since $e^{i\alpha_2\cdot\sigma}=e^{-i\alpha_1\cdot\sigma}$, \eqref{eq:cubegen} becomes $\exp(4\zeta\cos\alpha_1\cdot\sigma)=\sum_qI_q(4\zeta)e^{iq\alpha_1\cdot\sigma}$. Equivalently, by the addition theorem $\sum_nI_n(x)I_{q-n}(y)=I_q(x+y)$. (d) The product of two Gaussian weights is Gaussian, with the inverse covariances added; the lower bound is the assumption on $\tilde Q$, so $C_Q$ is positive, and since $\tilde C_Q(p)^{-1}\to0$ as $p\to0$ no mass is generated. Neutrality gives $Q(\sigma+c)=Q(\sigma)$, so $Q$ vanishes on constant fields, which is the statement about the zero mode, as in (b). Invariance under the cyclic $\Z_N$ means that $\tilde Q(p)$ commutes with the cyclic shift $P$ of (a), hence is diagonal in its eigenbasis, and so is $q_0$. The mean-field masses are read off from $\tilde C_Q(p)^{-1}+2\zeta_*M$, which in the $k$-th mode is $K_b(1+q_{0,k})\hat p^2+8\zeta_*\sin^2(\pi k/N)+o(\hat p^2)$. (Up to a factor that tends to one they are its zeros at imaginary $p$, if $\tilde Q$ is analytic in a strip that is wide compared with these masses. This is so for terms that fall off exponentially over a distance far below the Debye length.)\qedbox

\medskip
\noindent The physical content of (c) is worth a sentence. For $SU(2)$ the Kaluza--Klein monopole has the opposite magnetic charge to the ordinary one (and the same topological charge), so the magnetic gas has a single species of charge $\pm1$, and the problem \emph{is} the one of G\"opfert and Mack, at an independent fugacity and already in the Debye--H\"uckel regime. For $N=2$ and $R=0$ the decay of correlations is therefore in the literature too. Brydges~\cite{Brydges1978} treats a lattice gas of this very kind, charges $\pm1$ with a Coulomb potential that is constant on cubes, and proves that the infinite-volume limit exists and that correlations decay exponentially, in boxes with walls that are, in essence, grounded. Our whole window, with its small and its large cells, lies inside the region of parameters of that theorem, which does not identify the rate. That the rate is close to the inverse Debye length is \cref{res:GM}(b) for a gas in the continuum and, on cells that hold many monopoles, \cref{res:decay}. The theorem of~\cite{GM1982} belongs to another corner of the same family of models: there the gas is dilute because a point monopole has a large self-energy, and here because its fugacity is small.

So for the exact gas, on cells of our choice, the statements of \cref{res:affineDebye} are theorems. What is open is the gas that the four-dimensional theory delivers. It comes on small cells, where for $N\ge3$ the decay of correlations is open even for the exact gas. Its charges are extended cores, and we know their weights only between two bounds. And the W bosons and the light holonomy leave neutral terms between them. This problem has two halves. The neutral half is what the neutral terms do between the scale of a cell and the Debye length. If they are smooth, and small against $1/S_0$, this half is a theorem: we describe it at the end of this section and prove it in \cref{app:neutral}. The monopole half is the screening itself.

What do we have to assume? Not how this gas is put together. To describe the whole gas would ask for far more than we need, and every detail of the description would have to be right. \Cref{sec:su2} uses four inequalities, two from each side, and they are about the observables of the four-dimensional theory itself. Together they say that its magnetic charges screen as Debye taught us.

\begin{result}[Hypothesis]{($\mathrm H_{\rm D}$: the charges screen) \HYP}\label{res:HD}
Let $N\ge2$, $\kappa>1$ and $\Lambda L$ small enough, and let $\mathrm H_{\rm UV}$ and $\mathrm H_{\rm W}$ of \cref{sec:status} hold. Count the magnetic charges of the block field in cells of side $b$, as in \cref{res:HG}, and consider two bounds for their number, with $0<\zeta_\pm\le1$: for every cell $c$ and every $j$, uniformly in $\Gamma$ and in all boxes that are large enough (how large may depend on $\Lambda L$),
\begin{equation}\label{eq:twobounds}
\begin{aligned}
{\rm Prob}\big[\,c\text{ holds a single charge }\alpha_j\,\big]\ &\ge\ \zeta_-\,,\\
\sum_{q\ne0}|q|^2\;{\rm Prob}\big[\text{a region of charge }q\text{ meets }c\,\big]\ &\le\ \zeta_+\,.
\end{aligned}
\end{equation}
Let $M_\mp=2\sin\frac\pi N\,\big(\zeta_\mp/Kb^3\big)^{1/2}$ be the masses that \eqref{eq:debye} gives to the lightest photon for these numbers. Then there are positive constants $c_1$, $c_2$, $c_3$ and $C_1$, which depend on $N$ and $\kappa$ only, such that the following holds in every limit point of the law of the block field, for $\Gamma\to\infty$ and then $\Nbox\to\infty$.

\smallskip\noindent\emph{From below.} If the first bound holds, correlations decay, and there is an area law. For any two bounded local functions $A$ and $B$ of the block field, with $B_x$ the translate of $B$ by $x$ in the long directions, and for every flat rectangle $C$ of block links in these directions,
\begin{equation}\label{eq:HDbelow}
\big|\langle A\,B_x\rangle-\langle A\rangle\langle B\rangle\big|\ \le\ C_{A,B}\;e^{-c_1M_-|x|}\,,\qquad\quad|\langle W(C)\rangle|\ \le\ e^{-c_1KM_-{\rm Area}(C)\,+\,C_g|C|}\,.
\end{equation}
\emph{From above.} If the second bound holds, they decay no faster than that number of charges allows. There is a length $R$, an even number of blocks with $\frac12c_3\le RM_+\le c_3$, such that
\begin{equation}\label{eq:HDabove}
\langle\mathfrak B\,\mathfrak B_{3R}\rangle\ \ge\ c_2\,\langle\mathfrak B\,\mathfrak B_{2R}\rangle\ >\ 0\,,\qquad\text{and}\qquad\langle W(C)\rangle\ \ge\ e^{-C_1KM_+{\rm Area}(C)\,-\,C_g|C|}
\end{equation}
for every flat rectangle $C$ whose sides are at least $R$. Here $\mathfrak B$ is the magnetic field of the photon in a cube of side $R$: the average of $\tr\big[(\Omega-\Omega^\dagger)(V_{12}-V_{12}^\dagger)\big]$ over the points of the block lattice in this cube, circle included, minus its mean. And $\mathfrak B_t$ is the same a distance $t$ away in the third direction. $W(C)$ is the Wilson loop in the fundamental representation, made of the links of $V$. (For other representations of nonzero $N$-ality the two bounds have the same form, with constants that depend on the representation.) $C_{A,B}$ does not depend on $x$, and $C_g$ does not depend on the rectangle.
\end{result}

\noindent In words: the more charges there are, the faster correlations decay and the heavier the string is, and the number of charges sets both scales, up to constants. (Any such bounds will do. The better they are, the more the hypothesis says.) The two halves stand by themselves. A gap needs enough charges. That there are not many more is needed only for the bounds from above. One can read this as a comparison with two exact gases, of the densities $\zeta_\mp/b^3$. Up to constants $M_\mp$ are their Debye masses, and the four-dimensional theory screens at least like the first and at most like the second. For the exact gas all four inequalities are theorems, for every $N$ and with its own magnetic field in the place of $\mathfrak B$, if one looks at it on cells that hold many charges: from below \cref{res:decay,res:arealaw}, from above \cref{res:slow} and the remark after it. The cells of \eqref{eq:twobounds} are far smaller, and most of them are empty. There we have numbers instead. In simulations of the exact gas for $N=2$, $3$ and $4$, Debye's formulas with the charges that one counts give the mass to about one part in a thousand and the tension to about one part in a hundred (\cref{fig:gas}).

Let us say openly what this assumes. The first inequality in \eqref{eq:HDbelow} is the screening itself, the infrared half of the problem of the mass gap. This is a strong input, and for the four-dimensional theory we do not prove it. The first line of \eqref{eq:twobounds} counts charges that stand alone, so others have to be rare around them. It does not see whether they are bound to each other, and the hypothesis has to say that they are free. And it has to say that nothing else does harm. Other charges should help, because more charges screen more. For a loop in the exact gas this is a theorem (\cref{res:monotone}), but for the decay of correlations we know of none. The wide domains in which two eigenvalues of the holonomy stay close have to be rare (\cref{sec:hypotheses}). The second inequality, the area law, is closely related. For Wilson's action it is a theorem that correlations which decay exponentially, uniformly in the boundary condition, imply an unbroken center symmetry and an area law~\cite{Chatterjee2021}. Here we need the size of the tension too, $KM_-$. How many charges there are, and what they cost, is the subject of \cref{sec:status,sec:su2}.

\emph{Why do we expect it?} Between the charges the theory is a Maxwell field with small neutral terms, and for such a gas the expansion of~\cite{Brydges1978,BrydgesFederbush1980} asks for little. The weights of the charges have to be non-negative (\cref{res:dual}(i)), local, and small against one, large total charges have to be rare, opposite charges need the same weight, and there have to be free charges everywhere. (A gas of tight dipoles alone has non-negative, local and small weights too, and it does not screen. Next to free charges, dipoles do no harm: they are a dielectric.) By the first bound in \eqref{eq:twobounds} there are charges everywhere that are alone in their cell. Why should they be free? Because on these cells the Coulomb force is weak, and no other force reaches from one cell to the next. What the W bosons and the light holonomy carry has a range of order $L/g$ at most, far less than $b$. The expansion works on the single scale of the Debye length, when what is quadratic in the field among the neutral terms is put into the covariance of the reference Gaussian, as is done in~\cite[Sect.~6]{GM1982} for the corrections left by the block-spin step. For the area law it is needed also with the Dirac sheet of a Wilson loop. For $N\ge3$ the hypothesis asks for more than for $N=2$. For charges that are numbers the exact gas on small cells is covered by~\cite{Brydges1978}, and for vectors it is not. We expect the vectors to make no difference, for a structural reason. To leading order they enter the expansion only through the potential $\sum_j(1-\cos\alpha_j\cdot\sigma)$, and what one has to know about it is \cref{res:vector}. And by the symmetry of the charges the mass and the covariance are diagonal in the modes of \cref{res:debyesteps}(a). In each mode one meets the scalar kernels of~\cite{BrydgesFederbush1980}, as long as the cubes of the expansion are small against the shortest of the $N-1$ screening lengths. On large cells they indeed make none (\cref{app:decay}).

\emph{When do magnetic charges not screen?} Of all our inputs the screening is the one that a physicist defends most easily. An electric field does not penetrate into a conductor, and a magnetic field does not penetrate into a gas of free magnetic charges. This is almost physics of the nineteenth century, and it is how Polyakov explained confinement~\cite{Polyakov1977}. The exceptions show what it rests on. In the language of the dual photon a magnetic charge $q$ is the operator $e^{iq\cdot\sigma}$, and the photon gets its mass from the potential that such operators make. So the question is which of them may stand in the potential by themselves, without fermions attached.

In QCD with massless adjoint fermions a single monopole is a transition amplitude with fermion zero modes, and not a term of the potential. But the chiral symmetry acts on $\sigma$ by discrete shifts only, and they allow a potential one order later, from magnetic bions~\cite{Unsal2009bion}. A symmetry that shifts $\sigma$ continuously forbids it at every order. The classic example is due to Affleck, Harvey and Witten: in three dimensions, with a complex fermion in the adjoint representation, the dual photon is the Goldstone boson of fermion number, and it stays massless although there are monopoles~\cite{AHW1982}. Another is QCD with $N$ massless flavors, an unbroken center and a boundary condition that is twisted in flavor~\cite{CSU2016}. Each of the $N$ monopoles has two zero modes, of a flavor of its own, and the chiral symmetry acts on $\sigma$ by continuous shifts, as many as there are photons. So the $N-1$ dual photons stay massless, and they are the $N-1$ pions. The monopoles are at work all the same: the chiral condensate comes from them, and with a small quark mass they enter the potential and give the pions their mass. But at zero quark mass they do not confine. At long distances the theory is free Maxwell theory in three dimensions. Two test charges feel its Coulomb potential, a logarithm and not a linear potential, up to the distance at which the quarks screen them.

Phases can delay it too. In two-dimensional quantum antiferromagnets the Berry phases of the spins can cancel $\cos\sigma$ and leave only $\cos p\sigma$ at a higher order, with $p=2$ or $4$~\cite{ReadSachdev1990}. For $SU(2)$ at $\theta=\pi$ the deformed theory is like the case $p=2$: the monopoles $M_1$ and $\bar M_2$ have the same magnetic charge and opposite phases, they cancel, and magnetic bions do the screening~\cite{Unsal2012}.

And charges can be bound. Let a force other than the Coulomb force tie every charge to an opposite one a few cells away. Then the gas consists of dipoles, the potential contains only the differences $\sigma_x-\sigma_y$, and nothing screens. Yet there may be as many charges as before, each of them alone in its cell, so that both bounds in \eqref{eq:twobounds} hold. To count the charges is not enough. One has to know that they are free.

In the deformed theory at $\theta=0$ nothing stands in the way. There are no fermions, all weights are non-negative, the operators $e^{i\alpha_j\cdot\sigma}$ enter the potential at leading order, and beyond a cell only the Coulomb force is left. What has to be proved is above all that this picture holds for the full theory, and that the small neutral terms do not spoil it.

\emph{And the bounds from above?} Without neutral terms they need no screening, and for every dilute gas, whatever the weights of its charges, they are \cref{res:slow}. With neutral terms they are an assumption of their own. For the gap it takes a little more than that the neutral terms are small in each cell. Our observable is the magnetic field averaged over a cube almost as large as the Debye length. Cells that are far apart fluctuate almost independently, so for a cube of $n^3$ cells the average is small, by a factor of about $n^{-3/2}$. The neutral terms have to average out in the same way, so that they change the correlation of two such averages only by a small fraction of itself. We expect this of small local functions of such a field, and the expansion behind \cref{res:neutral} is the tool for it, but the theorem does not say it. For the tension smallness is not the point at all. The expectation of a loop is tiny, of order $e^{-cK_b}$ for each cell along it, and neutral terms of the same tiny size can compete with it. For instance, couple a $\Z_2$ gauge field to the photon through the phase of a fundamental charge, and sum over it at strong coupling.\footnote{For $N=2$, split off from the field strength in \eqref{eq:maxwell} a part $dX$, with independent Gaussian variables $X_\ell$ on the links. (Their variance has to be less than $\frac1{12}f_0^2$, so that the rest keeps a positive covariance.) A fundamental loop then contains the phase $\prod_{\ell\in C}e^{i\nu X_\ell}$, where $\nu$ is the charge. Let $r$ and $v$ be the mean and the variance of $\cos\nu X_\ell$, with $r$ of order $e^{-cK_b}$. Put signs $\tau_\ell=\pm1$ on the links, multiply the weight by $\prod_\ell\big[1+(\tau_\ell-1)(r/v)(\cos\nu X_\ell-r)\big]\,\prod_p\big[1+t\prod_{\ell\in\partial p}\tau_\ell\big]$ with $t=r$, say, and sum over the signs. For every choice of the signs each factor of the first product has the mean one, so the charges are as frequent as before. But a link of the loop now gives $r\,\tau_\ell$ where it gave $r$, and the sum over the signs multiplies the expectation of the loop by about $t$ for each plaquette that it encloses. (At $t=0$ even the phases that a fundamental charge picks up around two distant plaquettes are uncorrelated, and $\mathfrak B$ is made of such phases. So the first inequality in \eqref{eq:HDabove}, too, asks for more than small neutral terms.)} This leaves neutral terms that are local, even in the field and of size $e^{-cK_b}$. The charges do not notice them, and yet they confine the fundamental loop all by themselves, with a tension of order $K_b$ in units of a cell. We know of no such terms in Yang--Mills theory. But that they are not there is an assumption, and it is part of the second inequality in \eqref{eq:HDabove}.

Into the screening itself the neutral terms enter only through the little that is left of them at the Debye length. They cannot give the photon a mass (\cref{res:debyesteps}(b)). What is quadratic in the field is absorbed into the Gaussian exactly (\cref{res:debyesteps}(d)). The rest is the subject of the next paragraph. We come back to this hypothesis after \cref{res:su2main}. Uniformity in $N$ is not claimed.

\paragraph{Why neutral corrections do not endanger the gap.} The neutral corrections are powers of $g^2$, while the monopoles that make the gap are of order $e^{-S_0}$. How can so small an effect survive so large a correction? In the language of a plasma, the neutral terms are a dielectric. They change the strength of the Coulomb force, but only free charges can screen it. Half of the argument is symmetry: a neutral term depends on $\sigma$ only through its gradient, so it cannot give the dual photon a mass (\cref{res:debyesteps}(b)). The other half is power counting in three dimensions. There the fluctuations of $\sigma$ at a point are bounded, so the correlator of $e^{i\alpha_j\cdot\sigma}$ with its conjugate tends to a constant at long distance. The monopole operator has scaling dimension zero, and its strength in a block of side $\ell$ grows as $\ell^3$, whatever the stiffness. (In two dimensions its dimension depends on the stiffness, and this is the origin of the Kosterlitz--Thouless transition~\cite{FrohlichSpencer1981}.) The neutral terms go the other way. Charge conjugation combined with the reflection of the circle takes $\sigma$ to $-\sigma$, so only even powers occur. (The reflection of the circle is not in (H1), but the Polyakov loop, the block average of \cref{app:measure} and the loop of the gradient flow all respect it.) The lowest term, $(\partial\sigma)^2$, has dimension three and is marginal: it is the kinetic term itself, and \cref{res:debyesteps}(d) absorbs it into the stiffness. All the others are irrelevant in the sense of the renormalization group. The next two, $(\partial^2\sigma)^2$ and $(\partial\sigma)^4$, have dimensions five and six, so their strength relative to the kinetic term falls as $(b/\ell)^2$ and $(b/\ell)^3$. At the Debye length, where the monopole term catches up with the kinetic term and the mass appears, they are down to $(m_1b)^2$ and $(m_1b)^3$, which is exponentially small. What they leave behind is a change of the stiffness and of the fugacity, made at the scale of the cell, and so a factor $1+O(\eta)$ in $m_1$.

This irrelevance can be turned into a bound, with the monopoles present. The range that has to be crossed is long, and this is the difficulty. The correlations of the field strength fall in it only as $r^{-3}$, which is just not summable in three dimensions, so an expansion pays for every insertion of a neutral term a factor $\log\frac1{m_1b}$, of order $S_0$. \Cref{res:neutral} says that this is the whole price. Neutral terms that are smooth on the scale of a typical fluctuation of the field, and small against $1/S_0$ at the scale of the cell, are carried to the Debye length in a single step, for every configuration of the monopoles, and what they leave there is again small, local and neutral. The logarithm costs one power of $\lambda$, and the neutral terms beyond the stiffness start at two. The monopoles do not get in the way, because in the original variables their Coulomb field is a real background for the neutral terms.

For each ingredient alone there are theorems. For the exact gas the area law is \cref{res:arealaw}, and the screening, on cells that hold many monopoles, is \cref{res:decay}. Without monopoles, weak perturbations of the massless lattice field that depend only on its gradient have a Gaussian scaling limit, in which nothing is left of them but a change of the stiffness~\cite{GawedzkiKupiainen1984}; for the dipole gas, renormalization group proofs follow them scale by scale~\cite{BrydgesYau1990,Dimock2009}. What \cref{res:neutral} does not contain is the screening of monopoles by monopoles. That is the monopole half, the heart of the hypothesis $\mathrm H_{\rm D}$.

\paragraph{One rate, or $N-1$ of them?} Statement (ii) of \cref{res:affineDebye} names one rate, that of the lightest dual photon. At leading order each of the $N-1$ dual photons has its own, $m_k\propto\sin(\pi k/N)$, and we expect this to survive the corrections, because none of them can decay. The $k$-th dual photon carries charge $k$ under the zero-form center symmetry $\Zzero$, the cyclic $\Z_N$, and $|\sin(x+y)|<|\sin x|+|\sin y|$ unless one of the two sines vanishes. So it is lighter than any set of two or more dual photons with the same total charge. At the scale of the Debye length this is a theorem for the exact gas, on cells that hold many monopoles: there the dual photons are $N-1$ free fields with these masses (\cref{res:decay}(c)). To follow each of them far away, one has to isolate one particle in each charge sector, with the methods of~\cite{GJS1974}. This goes beyond the estimates that $\mathrm H_{\rm D}$ is about, and the theorems below do not need it.

\section{The gap and the string tension as functions of \texorpdfstring{$L$}{L}}\label{sec:matching}

We can now put the pieces together. In compact QED$_3$ no continuum limit keeps both the gap and the string tension finite and nonzero~\cite{GM1982}. Here the abelian theory starts at the scale of the circle, and at leading order both come out finite and nonzero, as functions of $L$ and of the strong scale.

What enters from the four-dimensional theory, besides the charges, is the monopole density $y$, together with the coupling $g=g(\mu)$ at the matching scale $\mu\sim1/L$. By \cref{res:fugacity},
\begin{equation}\label{eq:y}
y=\mathcal K\,\frac{S_0^2}{L^3}\,(\Lambda L)^{11/3}\,e^{-\delta S},\qquad S_0=\frac{8\pi^2}{g^2N},\qquad \delta S=\frac{\sqrt{2S_0}}{\pi}\,\Sigma_N(\kappa),
\end{equation}
with $\mathcal K=\mathcal K_N>0$ and $\Sigma_N(\kappa)$ as in \eqref{eq:deltaS}, the same on all $N$ affine monopoles. Inserting \eqref{eq:y} into \eqref{eq:debye} and \eqref{eq:tension} gives the following.

\begin{result}[Computation]{(Gap and string tension at fixed $L$) \COMP}\label{res:matching}
Let $\kappa>1$ and $NL\Lambda$ small, and take the monopole density $y$ of \eqref{eq:y} and the coupling at the matching scale from four dimensions. At leading order in the monopole fugacity, and up to factors that vary more slowly than any power of $\Lambda L$,
\begin{align}
m_k&\ \propto\ \Lambda\,(\Lambda L)^{5/6}\,\sin\frac{\pi k}{N},\qquad k=1,\dots,N-1,\label{eq:mL}\\
T_\nu&\ \propto\ \Lambda^2\,(\Lambda L)^{-1/6}\;\ell_\nu,\label{eq:TL}\\
\frac{T_\nu}{m_1^2}&\ \propto\ (\Lambda L)^{-11/6}\;\frac{\ell_\nu}{\sin^2(\pi/N)}.\label{eq:ratio}
\end{align}
All three are finite at fixed $L$ and independent of the lattice spacing $a$. In units of the circle the gap and the tension carry the same power, $e^{-S_0/2}=(\Lambda L)^{11/6}$, the signature of the monopole mechanism with the beta function of Yang--Mills theory. In units of $\Lambda$ it becomes $\frac{11}{6}-1=\frac56$ for the gap and $\frac{11}{6}-2=-\frac16$ for the tension. The factors left out, the same for every $k$ and $\nu$, are numbers, powers of $g$, and the factor $e^{-\delta S/2}$ of the deformation; the full formulas are in \cref{app:dual}.
\end{result}

\noindent Compare this with three-dimensional compact QED, formula against formula. G\"opfert and Mack work with the inverse coupling $\beta=4\pi^2/g_3^2$, of dimension of length. Their Debye mass is $a^2m_D^2=\frac{2\beta}a\,e^{-\beta v_{\rm Cb}(0)/2}$, with $v_{\rm Cb}(0)=v(0)/a$~\cite[eq.~(1.8a)]{GM1982}. This is \eqref{eq:mDGM}, and the exponent, the Coulomb self-energy of a point monopole, is of order $1/(g_3^2a)$. In the classical approximation their string tension is $8m_D/\beta$. What they prove is a bound of this form from below, a constant times $g_3^2m_D$. So the ratio corresponding to \eqref{eq:ratio} is at least of order $g_3^2/m_D$. In the continuum limit at fixed $m_D$ the coupling $g_3^2$ diverges in units of $m_D$ (\cref{sec:GMpuzzle}). G\"opfert and Mack themselves pass to the electric coupling for this physical statement~\cite[eq.~(1.10)]{GM1982}. So the two ratios part ways as $a\to0$ (ours at leading order in the monopole fugacity):
\begin{equation}\begin{aligned}
\text{compact QED}_3\text{ on }\Z^3:\qquad&\frac{T}{m_D^2}\ \ge\ c\,\frac{g_3^2}{m_D}\ \xrightarrow[\ a\to0\ ]{\ m_D\text{ fixed}\ }\ \infty\,;\\[4pt]
\text{deformed Yang--Mills theory on }\Z^3\times\Z_\Gamma:\qquad&\frac{T_\nu}{m_1^2}\ \xrightarrow[\ a\to0\ ]{\ L=\Gamma a\text{ fixed}\ }\ \frac{\sqrt2\,\ell_\nu}{\sin(\pi/N)}\,\frac{K}{m_1}\ <\ \infty\,.
\end{aligned}\end{equation}
In the words of G\"opfert and Mack, the limit of compact QED$_3$ is a free massive scalar with infinite string tension. In our theory the monopole action is $S_0$, that of a core of size $NL/2\pi$, and the lattice spacing does not enter it. Both $K=g^2/(16\pi^2L)$ and $m_1$ are set by the matching scale. (Beyond leading order, for $SU(2)$, the ratio stays finite by \cref{res:su2main}, given its inputs.) The ratio is exponentially large at small $\Lambda L$, as it must be in a weakly coupled confining theory: the string is much heavier than the lightest particle, the dual photon, and it is a domain wall of that field, as thick as a Debye length. But the ratio is a finite number, determined by $\Lambda L$.

Two features of \eqref{eq:mL}--\eqref{eq:TL} are worth noticing. First, the ratios $m_k/m_1=\sin(\pi k/N)/\sin(\pi/N)$ and $T_\nu/T_{\nu'}=\ell_\nu/\ell_{\nu'}$, with the lengths of \eqref{eq:tension}, are pure numbers at this order, independent of $L$, $\Lambda$, $\kappa$ and $\mathcal K$. They are the sharp predictions; the absolute normalization waits for $\mathcal K$. Second, the dependence on the lattice spacing has disappeared entirely into $\Lambda$: $L$ plays the role of a matching scale, at which the non-abelian theory hands over to the abelian one, and the four-dimensional renormalization group carries the dependence on the cutoff into $g(NL)$ and hence into $\Lambda$ (\cref{fig:twocircles}c). On the lattice this is the statement that, at fixed $L$, the bare coupling is tuned by asymptotic freedom, \eqref{eq:bare}, so that $g(L)$ is fixed, and the monopole action $S_0F(m_Wa)$ of \cref{res:Slat} converges.

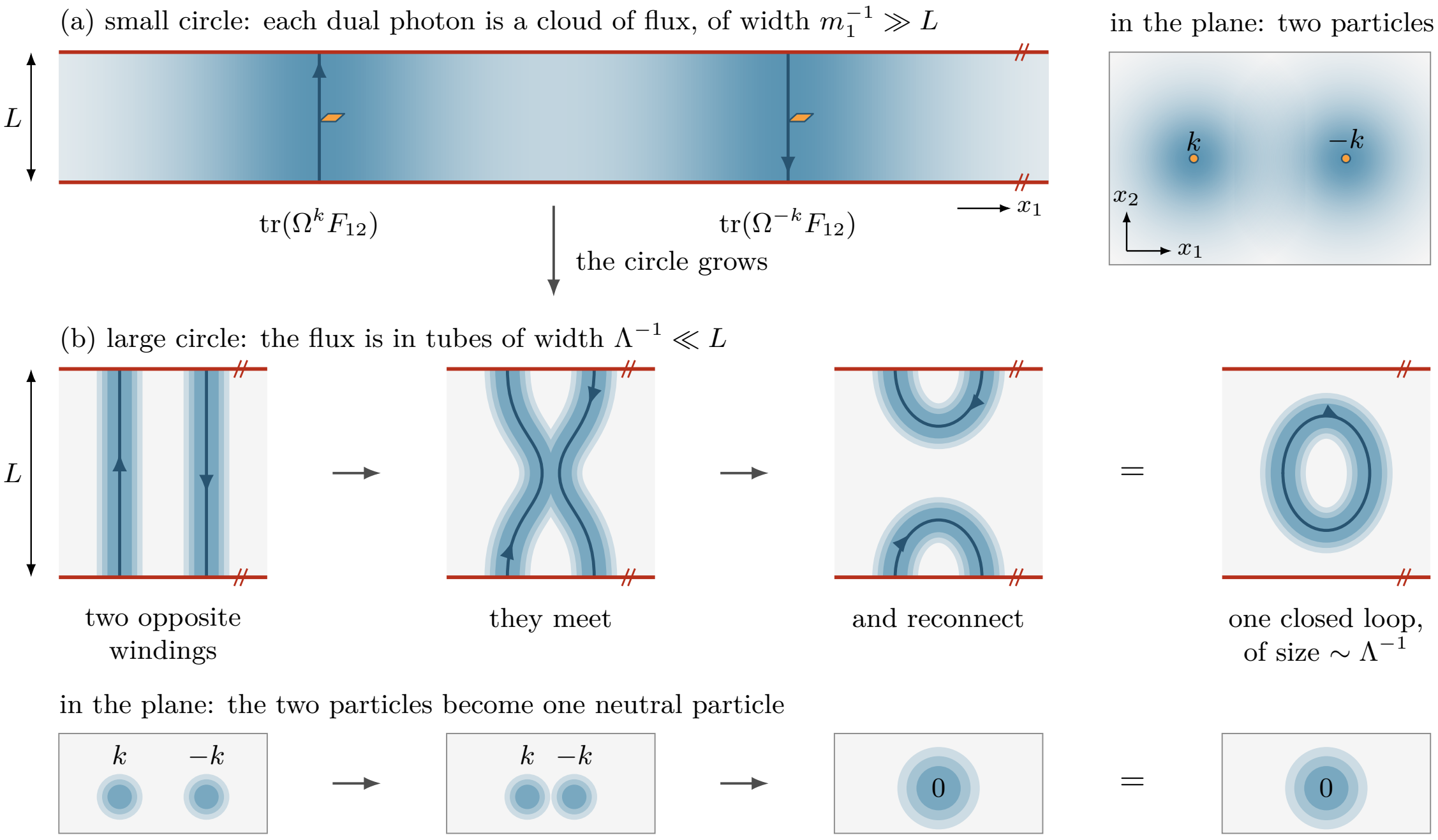
\begin{figure}[!ht]
\centering
\scalebox{0.9}{\def\WT{15.8}\def\WS{11.4}\def\cone{3.0}\def\ctwo{8.4}\def\wc{1.10}%
\definecolor{stripbg}{RGB}{245,245,245}
\definecolor{flux}{RGB}{7,96,143}%
\definecolor{fluxline}{RGB}{40,84,113}
\pgfmathsetmacro{\pitch}{(\WT-2.4)/3}
\pgfdeclareradialshading{cloudprofile}{\pgfpointorigin}{%
  gray(0.00bp)=(0.6400);%
  gray(1.25bp)=(0.6298);%
  gray(2.50bp)=(0.6007);%
  gray(3.75bp)=(0.5568);%
  gray(5.00bp)=(0.5037);%
  gray(6.25bp)=(0.4465);%
  gray(7.50bp)=(0.3895);%
  gray(8.75bp)=(0.3354);%
  gray(10.00bp)=(0.2860);%
  gray(11.25bp)=(0.2417);%
  gray(12.50bp)=(0.2027);%
  gray(13.75bp)=(0.1686);%
  gray(15.00bp)=(0.1389);%
  gray(16.25bp)=(0.1130);%
  gray(17.50bp)=(0.0903);%
  gray(18.75bp)=(0.0704);%
  gray(20.00bp)=(0.0529);%
  gray(21.25bp)=(0.0373);%
  gray(22.50bp)=(0.0235);%
  gray(23.75bp)=(0.0111);%
  gray(25.00bp)=(0.0000);%
  gray(50bp)=(0)}
\begin{tikzfadingfrompicture}[name=cloudfading]
  \shade[shading=cloudprofile] (-1,-1) rectangle (1,1);
\end{tikzfadingfrompicture}
\begin{tikzpicture}[x=1cm,y=1cm,
  str/.style={fluxline,line width=1.0pt,line cap=round},
  arr/.style={postaction={decorate},decoration={markings,mark=at position #1 with {\arrow{Latex[length=2.2mm,width=1.7mm]}}}},
  edge/.style={BrickRed,line width=1.2pt},
  lab/.style={font=\footnotesize,anchor=north,align=center},
  head/.style={font=\footnotesize,anchor=south west,inner sep=0pt}]
\def\H{2.4}%
\def\h{1.5}%
\begin{scope}
  \clip foreach \k in {0,1,2,3} { (\pitch*\k,0) rectangle +(2.4,\H) };
  \foreach \k in {0,1,2,3} { \fill[stripbg] (\pitch*\k,0) rectangle +(2.4,\H); }
  \foreach \w/\c in {15/17,11.5/33,8/52} {
    \draw[flux!\c!stripbg,line width=\w pt] (0.70,0)--(0.70,\H);
    \draw[flux!\c!stripbg,line width=\w pt] (1.70,0)--(1.70,\H);
    \begin{scope}[shift={(\pitch,0)}]
      \draw[flux!\c!stripbg,line width=\w pt] (0.70,0) .. controls (0.70,0.70) and (1.10,0.80) .. (1.10,1.20) .. controls (1.10,1.60) and (0.70,1.70) .. (0.70,\H);
      \draw[flux!\c!stripbg,line width=\w pt] (1.70,\H) .. controls (1.70,1.70) and (1.30,1.60) .. (1.30,1.20) .. controls (1.30,0.80) and (1.70,0.70) .. (1.70,0);
    \end{scope}
    \begin{scope}[shift={(2*\pitch,0)}]
      \draw[flux!\c!stripbg,line width=\w pt] (0.70,0) arc[start angle=180,end angle=0,x radius=0.50,y radius=0.66];
      \draw[flux!\c!stripbg,line width=\w pt] (1.70,\H) arc[start angle=0,end angle=-180,x radius=0.50,y radius=0.66];
    \end{scope}
    \begin{scope}[shift={(3*\pitch,0)}]
      \draw[flux!\c!stripbg,line width=\w pt] (1.20,1.20) ellipse[x radius=0.50,y radius=0.66];
    \end{scope}
  }
\end{scope}
\draw[str,arr=0.60] (0.70,0)--(0.70,\H);
\draw[str,arr=0.60] (1.70,\H)--(1.70,0);
\begin{scope}[shift={(\pitch,0)}]
  \draw[str,arr=0.17] (0.70,0) .. controls (0.70,0.70) and (1.10,0.80) .. (1.10,1.20) .. controls (1.10,1.60) and (0.70,1.70) .. (0.70,\H);
  \draw[str,arr=0.17] (1.70,\H) .. controls (1.70,1.70) and (1.30,1.60) .. (1.30,1.20) .. controls (1.30,0.80) and (1.70,0.70) .. (1.70,0);
\end{scope}
\begin{scope}[shift={(2*\pitch,0)}]
  \draw[str,arr=0.30] (0.70,0) arc[start angle=180,end angle=0,x radius=0.50,y radius=0.66];
  \draw[str,arr=0.30] (1.70,\H) arc[start angle=0,end angle=-180,x radius=0.50,y radius=0.66];
\end{scope}
\begin{scope}[shift={(3*\pitch,0)}]
  \draw[str,arr=0.30] (0.70,1.20) arc[start angle=180,end angle=-180,x radius=0.50,y radius=0.66];
\end{scope}
\foreach \k in {0,1,2,3} {
  \begin{scope}[shift={(\pitch*\k,0)}]
    \draw[edge] (0,0)--(2.4,0);
    \draw[edge] (0,\H)--(2.4,\H);
    \draw[BrickRed,line width=0.6pt] (2.02,-0.10)--(2.10,0.10) (2.09,-0.10)--(2.17,0.10);
    \draw[BrickRed,line width=0.6pt] (2.02,\H-0.10)--(2.10,\H+0.10) (2.09,\H-0.10)--(2.17,\H+0.10);
  \end{scope}
}
\draw[{Latex[length=1.5mm]}-{Latex[length=1.5mm]},line width=0.5pt] (-0.32,0)--(-0.32,\H) node[midway,left=-1pt,font=\footnotesize] {$L$};
\node[lab] at (1.2,-0.22) {two opposite\\ windings};
\node[lab] at (\pitch+1.2,-0.22) {they meet};
\node[lab] at (2*\pitch+1.2,-0.22) {and reconnect};
\node[lab] at (3*\pitch+1.2,-0.22) {one closed loop,\\ of size $\sim\Lambda^{-1}$};
\foreach \k in {0,1} {
  \draw[-{Latex[length=2mm]},line width=0.8pt,black!70] (\pitch*\k+\pitch/2+1.2-0.28,1.2)--+(0.56,0);
}
\node at (\pitch*2+\pitch/2+1.2,1.2) {$=$};
\node[head] at (0,\H+0.17) {(b) large circle: the flux is in tubes of width $\Lambda^{-1}\ll L$};
\def\PB{1.15}%
\begin{scope}[shift={(0,-2.95)}]
  \foreach \k in {0,1,2,3} { \fill[stripbg] (\pitch*\k,0) rectangle +(2.4,\PB); }
  \foreach \w/\c in {15/17,11.5/33,8/52} {
    \foreach \x in {0.70,1.70,\pitch+0.93,\pitch+1.47} { \fill[flux!\c!stripbg] (\x,0.42) circle[radius=0.5*\w pt]; }
  }
  \foreach \w/\c in {27/17,21/33,14.5/52} {
    \foreach \k in {2,3} { \fill[flux!\c!stripbg] (\pitch*\k+1.2,0.52) circle[radius=0.5*\w pt]; }
  }
  \foreach \k in {0,1,2,3} { \draw[black!45,line width=0.4pt] (\pitch*\k,0) rectangle +(2.4,\PB); }
  \foreach \x/\t in {0.70/k,1.70/-k,\pitch+0.93/k,\pitch+1.47/-k} { \node[font=\footnotesize,anchor=base,inner sep=0pt] at (\x,0.80) {$\t$}; }
  \foreach \k in {2,3} { \node[font=\footnotesize] at (\pitch*\k+1.2,0.52) {$0$}; }
  \foreach \k in {0,1} { \draw[-{Latex[length=2mm]},line width=0.8pt,black!70] (\pitch*\k+\pitch/2+1.2-0.28,\PB/2)--+(0.56,0); }
  \node at (\pitch*2+\pitch/2+1.2,\PB/2) {$=$};
  \node[head] at (0,\PB+0.17) {in the plane: the two particles become one neutral particle};
\end{scope}
\begin{scope}[shift={(0,4.55)}]
  \begin{scope}
    \clip (0,0) rectangle (\WS,\h);
    \fill[stripbg] (0,0) rectangle (\WS,\h);
    \pgfmathsetmacro{\step}{\WS/360}
    \foreach \i in {0,...,359} {
      \pgfmathsetmacro{\x}{\step*(\i+0.5)}
      \pgfmathsetmacro{\p}{64*(1/cosh((\x-\cone)/\wc)+1/cosh((\x-\ctwo)/\wc))}
      \fill[flux!\p!stripbg] (\step*\i,0) rectangle +(\step+0.006,\h);
    }
  \end{scope}
  \foreach \c in {\cone,\ctwo} {
    \filldraw[fill=BurntOrange!85,draw=fluxline,line width=0.5pt,line join=round] (\c,0.70)--++(0.19,0)--++(0.10,0.09)--++(-0.19,0)--cycle;
  }
  \draw[str,arr=0.95] (\cone,0)--(\cone,\h);
  \draw[str,arr=0.95] (\ctwo,\h)--(\ctwo,0);
  \draw[edge] (0,0)--(\WS,0);
  \draw[edge] (0,\h)--(\WS,\h);
  \draw[BrickRed,line width=0.6pt] (\WS-0.38,-0.10)--+(0.08,0.20) (\WS-0.31,-0.10)--+(0.08,0.20);
  \draw[BrickRed,line width=0.6pt] (\WS-0.38,\h-0.10)--+(0.08,0.20) (\WS-0.31,\h-0.10)--+(0.08,0.20);
  \draw[{Latex[length=1.5mm]}-{Latex[length=1.5mm]},line width=0.5pt] (-0.32,0)--(-0.32,\h) node[midway,left=-1pt,font=\footnotesize] {$L$};
  \node[lab] at (\cone,-0.16) {$\tr(\Omega^{k}F_{12})$};
  \node[lab] at (\ctwo,-0.16) {$\tr(\Omega^{-k}F_{12})$};
  \draw[-{Latex[length=1.3mm]},line width=0.5pt] (\WS-1.05,-0.30)--+(0.62,0) node[right=-2pt,font=\scriptsize] {$x_1$};
  \node[head] at (0,\h+0.17) {(a) small circle: each dual photon is a cloud of flux, of width $m_1^{-1}\gg L$};
    \begin{scope}[shift={(\WS+0.7,-0.95)}]
      \def\PW{3.7}\def\PH{2.45}
      \pgfmathsetmacro{\q}{\PW/\WS}
      \pgfmathsetmacro{\R}{3.6*\wc*\q}
      \begin{scope}
        \clip (0,0) rectangle (\PW,\PH);
        \fill[stripbg] (0,0) rectangle (\PW,\PH);
        \foreach \c in {\cone,\ctwo} {
          \fill[flux,path fading=cloudfading,fit fading=true] (\q*\c-\R,\PH/2-\R) rectangle +(2*\R,2*\R);
        }
      \end{scope}
      \draw[black!45,line width=0.4pt] (0,0) rectangle (\PW,\PH);
      \foreach \c in {\cone,\ctwo} {
        \filldraw[fill=BurntOrange!85,draw=fluxline,line width=0.5pt] (\q*\c,\PH/2) circle[radius=0.05];
      }
      \node[font=\footnotesize,anchor=south,inner sep=2.5pt] at (\q*\cone,\PH/2) {$k$};
      \node[font=\footnotesize,anchor=south,inner sep=2.5pt] at (\q*\ctwo,\PH/2) {$-k$};
      \draw[-{Latex[length=1.3mm]},line width=0.5pt] (0.20,0.16)--(0.72,0.16) node[right=-2pt,font=\scriptsize] {$x_1$};
      \draw[-{Latex[length=1.3mm]},line width=0.5pt] (0.20,0.16)--(0.20,0.62) node[above=-2pt,font=\scriptsize] {$x_2$};
      \node[head] at (0,\PH+0.17) {in the plane: two particles};
    \end{scope}
\end{scope}
\pgfmathsetmacro{\xg}{(\cone+\ctwo)/2}
\draw[-{Latex[length=2mm]},line width=0.8pt,black!70] (\xg,4.28)--(\xg,3.23);
\node[font=\footnotesize,anchor=west] at (\xg+0.12,3.62) {the circle grows};
\end{tikzpicture}}
\caption{How a neutral pair of dual photons can become a glueball: a picture, and not a computation. The compact direction is vertical, the two red edges are identified, and the widths are not to scale. (a)~On the small circle a dual photon is a cloud of flux, far wider than the circle is long. A Polyakov loop with a plaquette stitched in (drawn enlarged) creates it, and in the plane it is a particle (on the right). (b)~On a large circle the flux is in tubes. Two tubes that wind in opposite directions meet and reconnect. Across the identified edges the two arcs are one closed loop that no longer winds, a snake eating its own tail. In the plane (lower row) the particles $k$ and $-k$ have become one neutral particle. The takeaway: its center charge keeps a single wound string long, so its energy grows with $L$; nothing keeps the neutral pair long, and what it becomes is a glueball.}
\label{fig:glueball}
\end{figure}

\paragraph{Dual photons and glueballs.} The gap of \eqref{eq:mL} is the mass of a dual photon, and a dual photon is not a glueball. How can the lightest neutral state be a pair of dual photons on the small circle, and a glueball on $\R^4$? \Cref{fig:glueball} shows the picture that we have in mind.

\emph{The small circle} (\cref{fig:glueball}a). The dual photon of $\Z_N$ momentum $k$ carries charge $k$ under the zero-form center symmetry $\Zzero$. The operator that creates it is a Polyakov loop with a plaquette stitched in, $\tr(\Omega^kF_{ij})$ in the continuum (\cref{sec:larger}), and its correlations decay at the rate $m_k$. The flux that the photon carries around the circle is not a string. The only size of the photon is the Debye length, and by \eqref{eq:mL} its ratio to the length of the circle, $1/(m_1L)\propto(\Lambda L)^{-11/6}$, is large: the flux is a cloud. In the three long directions the operator is local, and what it creates is a particle in the plane.

An operator that is local in four dimensions is neutral, and it creates such particles in pairs of opposite charge. Take the operator that creates the glueball on $\R^4$. With $\Omega$ at its center-symmetric value, and diagonal, it is exactly
\begin{equation}\label{eq:pairs}
\tr F_{\mu\nu}F_{\mu\nu}=\underbrace{\frac1N\sum_{k=1}^{N-1}\tr\big(\Omega^kF_{\mu\nu}\big)\,\tr\big(\Omega^{-k}F_{\mu\nu}\big)}_{\text{Cartan part: pairs of dual photons}}\ +\ \underbrace{\sum_{j\ne j'}F^{jj'}_{\mu\nu}F^{j'j}_{\mu\nu}}_{\text{pairs of W bosons}}\,.
\end{equation}
The first sum is Parseval's identity for the powers of $\Omega$ (\cref{app:running}): a loop with one $F_{\mu\nu}$ stitched in sees only the diagonal entries of $F_{\mu\nu}$. The second creates pairs of W bosons, of mass about $2m_W$, far above $2m_1$. So the lightest neutral states are pairs of dual photons. The two particles of a pair attract, and in the plane every attraction binds. So the lightest of them is a bound pair, of mass just below $2m_1$. It was found in~\cite{ACPY2017}, with a binding energy that is doubly exponentially small. The mass gap in this paper is the smaller of the two, $m_1$.

\emph{One correlator, at every distance.} So the correlator of \eqref{eq:regimes} can be written down with its numbers. At $a\ll r\ll L$ it is that of $\R^4$, $\frac{12(N^2-1)}{\pi^4}\,\frac{g^4(r)}{r^8}$. Far beyond the circle only dual photons are left, and they are created in two ways. The operator is the derivative of the action with respect to the coupling, $\int\tr F^2=2\,\partial S/\partial(1/g^2)$, and we can take the same derivative in the effective theory of \cref{sec:effective}. (Let the coupling vary slowly in space, and this holds point by point.) It gives the energy of the photon field, and the density of monopoles times the action of each. To second order in $\sigma$ both create a pair, and the two photons propagate freely, with the masses \eqref{eq:mL} and the frozen coupling:
\begin{align}
\big\langle\tr F^2(r)\,\tr F^2(0)\big\rangle_c=\frac{g^4}{8\pi^2L^2r^6}\sum_{k=1}^{N-1}e^{-2x_k}\Big[&(2+2x_k+x_k^2)^2+2(1+x_k)^2\nonumber\\
&+2S_0\,x_k^2(1+x_k)^2+S_0^2\,x_k^4\Big],\qquad x_k=m_kr .\label{eq:onecorr}
\end{align}
At $r\ll m_1^{-1}$ this is $\frac{3(N-1)}{4\pi^2}\,\frac{g^4}{L^2r^6}$, free photons. The first correction, of relative size $\frac13S_0\,(m_kr)^2$ for each $k$, is proportional to the density of monopoles. At $r\gg m_1^{-1}$ the correlator is $\frac{8\pi^2\nu}{N^2}\,\frac{m_1^4}{L^2r^2}\,e^{-2m_1r}$, where $\nu$ is the number of photons of mass $m_1$: one for $N=2$, and two for $N\ge3$. (Corrections of relative size $1/S_0$ are left out here, and \eqref{eq:onecorr} does not have all of them.) No $g^4$ stands in front. At these distances the operator counts the monopoles themselves, each with $\int\tr F^2=2g^2S_0=16\pi^2/N$, and what is left is the correlation of their density in Debye's plasma. Because $S_0$ is large, the monopoles overtake the photons already at $r\sim m_1^{-1}/\sqrt{S_0}$. So for a while the correlator lies above that of free photons, and then the exponential brings it below.

Three things are left out of \eqref{eq:onecorr}. Up to $r\sim1/m_\phi$ the light holonomy adds as much again as the photons, with the same power. At large $N$ there is one more regime, $L\ll r\ll NL$, in which many W bosons still look massless. There the correlator is $\frac{15}{4\pi^3}\,\frac{N^2g^4(r)}{L\,r^7}$, that of $\R^4$ averaged over the circle, as volume independence asks. And at enormous distances the bound pair takes over, a particle of mass $M$ just below $2m_1$, and the correlator falls like $e^{-Mr}/r$.

\emph{The large circle} (\cref{fig:glueball}b). Here we have a picture and not a computation, and it assumes the continuity of \cref{res:continuity}. As $L$ grows the clouds narrow, and at $L\Lambda\sim1$ they become tubes of width $\Lambda^{-1}$. A tube that winds has an energy of about $TL$, and its center charge does not let it unwind, so the charged states become heavy. Nothing protects the neutral pair in this way. Two tubes that wind in opposite directions can reconnect into a closed loop that does not wind, just as the two traces of \eqref{eq:pairs} become one. The size and the mass of such a loop are set by $\Lambda$ and not by $L$, and in the plane it is one neutral particle, the glueball. So the mass of the lightest neutral state rises as $2m_1\propto\Lambda\,(\Lambda L)^{5/6}$ while the circle is small, and levels off at the mass of a glueball at some $L\Lambda$ of order one. How sharply it does so depends on $N$. For $N\to\infty$ at fixed $L$, which is 't~Hooft's limit, reconnection is suppressed by $1/N$, the pair and the glueball do not mix, and the neutral sector does not depend on $L$ at all~\cite{KUY2007}. This counting does not extend to the dual photons of the abelian regime, for which $N\to\infty$ is a different limit (\cref{sec:larger}).

Lattice simulations have seen both sides of the neutral channel~\cite{AthenodorouCardinaliDElia2021}. In the deformed theory for $N=3$ and $4$, on circles below the deconfinement length, the scalar glueball has the mass it has on $\R^4$, with no dependence on $L$ within the errors. In thermal Yang--Mills theory for $N=3$, just above the critical length, the lightest state of the scalar channel is lighter than the glueball, and it is read there, tentatively, as an interacting pair of oppositely wound flux tubes. The regime in which a pair of dual photons is the lightest neutral state has not been reached in these simulations.

\section{From the fine lattice to the effective model: what remains}\label{sec:status}

\begin{figure}[!ht]
\centering
\begin{tikzpicture}[font=\footnotesize,
  boxed/.style={line width=0.6pt,rounded corners=1.5pt,anchor=north,inner sep=0pt,minimum width=3.72cm},
  prov/.style={boxed,draw=OliveGreen,fill=OliveGreen!7,minimum height=2.50cm},
  hyp/.style={boxed,draw=black!45,fill=black!6,minimum height=2.14cm},
  text in/.style={anchor=north west,inner sep=0pt,text width=3.44cm,align=left},
  head/.style={font=\small\bfseries,anchor=base},
  tick/.style={line width=0.8pt},
  fine/.style={black!45,line width=0.25pt},
  coarse/.style={black!55,line width=0.5pt},
]
\newcommand{\kA}{1.94}\newcommand{\kB}{5.86}\newcommand{\kC}{9.78}\newcommand{\kD}{13.70}
\newcommand{\provtext}[2]{\node[prov] at (#1,-2.62) {}; \node[text in] at ({#1-1.74},-2.74) {\raggedright\hyphenpenalty=10000\textcolor{OliveGreen!75!black}{\textbf{Proved.}} #2\par};}
\newcommand{\hyptext}[2]{\node[hyp] at (#1,-5.26) {}; \node[text in] at ({#1-1.74},-5.38) {\raggedright\hyphenpenalty=10000\textbf{Assumed.} #2\par};}
\draw[tick,-{Latex[length=2.2mm]}] (0.04,0)--(15.66,0);
\foreach \x/\l in {0.09/{$a$},3.90/{$\ell_*=\varrho L$},7.82/{$NL/2\pi$},11.74/{$b$},15.18/{$m_1^{-1}$}}
  {\draw[tick] (\x,-0.11)--(\x,0.11); \node[anchor=base,inner sep=0pt] at (\x,0.25) {\l};}
\draw[line width=0.5pt] (9.78,-0.07)--(9.78,0.07); \node[anchor=base,black!60] at (9.78,0.25) {$m_\phi^{-1}\sim L/g$};
\draw[line width=0.5pt] (13.46,-0.07)--(13.46,0.07); \node[anchor=base,black!60] at (13.46,0.25) {$\Lambda^{-1}$};
\node[head] at (\kA,-0.62) {the ultraviolet step};
\node[head] at (\kB,-0.62) {W bosons and cores};
\node[head] at (\kC,-0.62) {the light holonomy};
\node[head] at (\kD,-0.62) {the monopole gas};
\begin{scope}[shift={(\kA,-1.70)}]
  \begin{scope}[shift={(-1.55,-0.60)}]
    \foreach \i in {0,...,12} {\draw[fine] (0.1*\i,0)--(0.1*\i,1.2); \draw[fine] (0,0.1*\i)--(1.2,0.1*\i);}
  \end{scope}
  \draw[-{Latex[length=1.8mm]},line width=0.7pt] (-0.22,0)--(0.22,0);
  \begin{scope}[shift={(0.35,-0.60)}]
    \foreach \i in {0,...,3} {\draw[coarse] (0.4*\i,0)--(0.4*\i,1.2); \draw[coarse] (0,0.4*\i)--(1.2,0.4*\i);}
  \end{scope}
\end{scope}
\begin{scope}[shift={(\kB,-1.70)}]
  \draw[coarse,black!25] (-1.4,-0.70) grid[step=0.35] (1.4,0.70);
  \fill[MidnightBlue!45] (0,0) circle[radius=0.27];
  \foreach \t in {0,45,...,315} \draw[MidnightBlue,line width=0.6pt,-{Latex[length=1.3mm]}] (\t:0.31)--(\t:0.66);
\end{scope}
\begin{scope}[shift={(\kC,-1.70)}]
  \draw[line width=0.6pt] (0,0) circle[radius=0.50];
  \foreach \t in {90,210,330} {
    \draw[BurntOrange!90!black,line width=0.7pt,{Latex[length=1.2mm]}-{Latex[length=1.2mm]}] (\t-24:0.66) arc[start angle=\t-24,end angle=\t+24,radius=0.66];
    \fill (\t:0.50) circle[radius=0.065];}
\end{scope}
\begin{scope}[shift={(\kD,-1.70)}]
  \fill[OliveGreen!14] (0.05,0.02) circle[radius=0.56];
  \foreach \x/\y in {-1.35/0.42,-0.62/-0.52,0.05/0.02,1.18/0.50} \fill[MidnightBlue] (\x,\y) circle[radius=0.055];
  \foreach \x/\y in {-0.92/0.10,0.33/0.24,-0.14/-0.27,1.38/-0.38} \draw[MidnightBlue,fill=white,line width=0.6pt] (\x,\y) circle[radius=0.05];
  \foreach \x/\y in {-0.40/0.58,0.86/-0.10} \fill[BrickRed] (\x,\y) circle[radius=0.055];
  \foreach \x/\y in {-1.28/-0.36,0.66/-0.60} \draw[BrickRed,fill=white,line width=0.6pt] (\x,\y) circle[radius=0.05];
\end{scope}
\provtext{\kA}{Bounds and limits of Wilson's theory carry over (\cref{res:existence}).}
\provtext{\kB}{W bosons are heavy (\cref{res:Wgap}). A magnetic charge costs at least its monopoles (\cref{res:magbound,res:latbound}).}
\provtext{\kC}{The center is stable at one loop, uniformly in the lattice spacing, and beyond (\cref{res:window,res:HC}).}
\provtext{\kD}{The exact gas confines and, on large cells, screens (Theorems~\ref{res:arealaw},~\ref{res:decay}). Neutral terms stay small (\cref{res:neutral}).}
\hyptext{\kA}{$\mathrm H_{\rm UV}$: the flow ends with Wilson's action, and with rare large fields that pay their classical action.}
\hyptext{\kB}{$\mathrm H_{\rm W}$: the W bosons leave a Maxwell field, the light holonomy and small neutral terms.}
\hyptext{\kC}{$\mathrm H_{\rm G}$: a magnetic charge is as frequent as its most probable field allows.}
\hyptext{\kD}{$\mathrm H_{\rm D}$: the charges screen, by Debye's formula up to constants, from below and from above.}
\end{tikzpicture}
\caption{The way from the lattice spacing to the Debye length, in four links. Lengths grow to the right, not to scale; $\ell_*$ and $b$ are ours to choose, the size of a monopole and the Debye length are physical. The takeaway: the left end is short-distance Yang--Mills theory, the subject of the constructive program; the right end is a dilute Coulomb gas, the subject of Brydges and Federbush; and what has to be carried from one to the other is the weight of a magnetic charge.}
\label{fig:chain}
\end{figure}
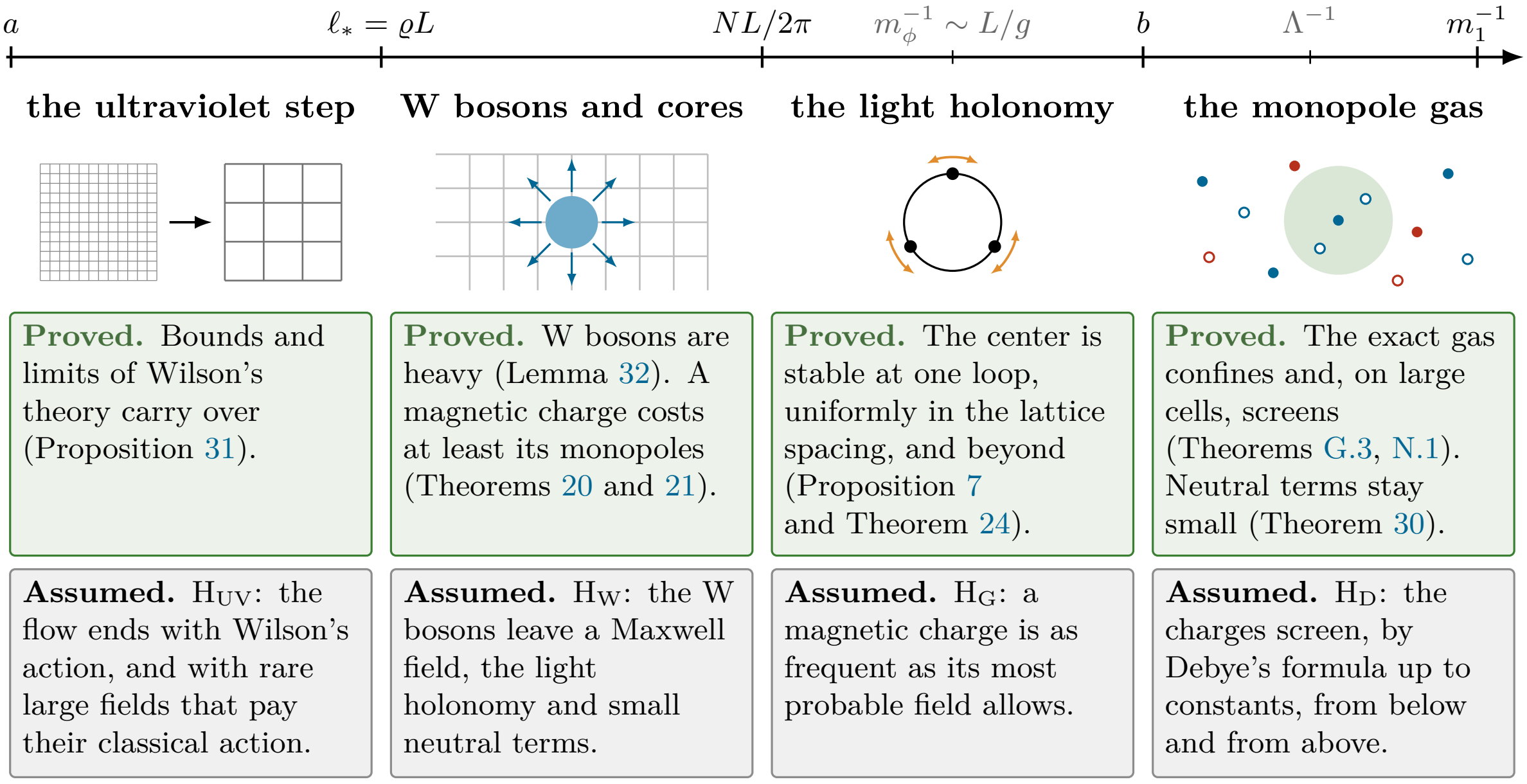

\Cref{res:matching} starts from a dilute gas of monopoles in three dimensions. The theory that we want to solve is a gauge theory on a fine four-dimensional lattice. What lies between the two? In this section we follow the lattice theory from its spacing $a$ to the Debye length. The way has four links (\cref{fig:chain}), and the theory is weakly coupled at each of them:
\begin{equation}\label{eq:lengths}
a\ \ll\ \ell_*\ \ll\ \frac{NL}{2\pi}\ \ll\ b\ \ll\ m_1^{-1}.
\end{equation}
The size of a monopole, $NL/2\pi$, and the Debye length, $m_1^{-1}\sim L\,e^{S_0/2}$, are physical. The two lengths beside the monopole are ours to choose: $\ell_*$, where the four-dimensional flow stops, and $b$, the lattice spacing with which the abelian effective theory starts. On the lattice of spacing $\ell_*$ a monopole is a smooth field, and in a cell of side $b$ it is a point. The strong scale $\Lambda^{-1}$ of $\R^4$ lies between $b$ and $m_1^{-1}$, and nothing happens there (\cref{app:neutral}).

What we prove is the part that is special to this theory: only magnetic charge opens the gap, and a magnetic charge has a least price. What we assume are four hypotheses, one for each link, which we state first in plain words and then precisely. Technical points are collected in \cref{app:chain}, with the status of every statement in \cref{tab:status}, and what is known about each open input is listed at the end of \cref{sec:su2}.

\subsection{A large box and a small circle}\label{sec:links}

\paragraph{Why not jump from $a$ to $L$?} The semiclassical analysis lives at the scale $L$ and beyond. Why not go there at once? On a fine lattice the first idea is a Peierls bound: a plaquette with $\|1-U_p\|\ge\epsilon$ is suppressed by $e^{-\epsilon^2/g^2(a)}$. But a cell of size $NL$ holds of order $(NL/a)^4$ plaquettes, and the bare coupling \eqref{eq:bare} falls only as $g^2(a)\simeq8\pi^2/(b_0\log(1/a\Lambda))$. The expected number of bad plaquettes in a cell is of order
\begin{equation}\label{eq:naive}
\Big(\frac{NL}{a}\Big)^4\,(a\Lambda)^{\epsilon^2b_0/8\pi^2}\ \xrightarrow[\ a\to0\ ]{}\ \infty
\end{equation}
for every small threshold, as long as $\epsilon^2b_0<32\pi^2$. In the account of Ba\l aban's method in~\cite{Dimock2014}, for $\varphi^4$ theory in three dimensions, the same count, the number of blocks against the price of a large field, converges when it is summed over all scales, because there the coupling falls as a power of the spacing. Here it falls only as a logarithm, and the count fails. Large fields are not rare at the scale of the cutoff.

They become rare from scale to scale. For blocks of side $\ell$ in place of plaquettes of side $a$ the count is
\begin{equation}
n(\ell)=\Big(\frac{NL}{\ell}\Big)^4e^{-\epsilon^2/g^2(\ell)}=\Big(\frac{NL}{\ell}\Big)^4(\ell\Lambda)^{\epsilon^2b_0/8\pi^2}.
\end{equation}
When $\ell$ doubles, the number of blocks falls by sixteen, while the price of a large field hardly changes, because the coupling runs only as a logarithm. At $\ell=\varrho L$ the count is $(N/\varrho)^4e^{-\epsilon^2/g^2(\varrho L)}$, which is far below one at weak coupling. The rough plaquettes of size $a$ are still there, but one of them changes the flux averaged over a block of side $\ell$ only by $\epsilon\,(a/\ell)^2$. Integrating over them leaves a constant and small local corrections to the action of the block field, and this has to be done step by step. This is the large-field half of Ba\l aban's method. The small-field half is the longer one. Where the field is small, which is almost everywhere, one shows that after each step the action has the same form as before, up to small local terms, and that only the coupling has changed. The two together are the ultraviolet problem of four-dimensional Yang--Mills theory, and it has nothing to do with the W bosons or the monopoles. For it we rest on the constructive literature, that is on Ba\l aban's block-spin analysis~\cite{Balaban1987,Balaban1989b,Balaban1988,Balaban1989a} and on the two constructions of 2026 that are built on it~\cite{OpenAIYM2026,AlpogeSussman2026}. What we know of these, and what we have not checked, is said in \cref{sec:constructive,app:weights}.

\paragraph{One flow, two different ends.} Ba\l aban's main theorem has one condition: the effective coupling must stay small at every scale of the flow~\cite[Thm.~1]{Balaban1989b}. This restricts the scale $\ell_*$ at which the flow stops, $\Lambda\ell_*\ll1$. It does not restrict the box, and up to $\ell_*$ nothing distinguishes $\R^4$ from $\R^3\times S^1_L$. The two settings are alike in the ultraviolet, and they are different universes in the infrared, because of what is left after the last step.

On $\R^4$ it is a lattice gauge theory of spacing $\ell_*$, at weak coupling, in a box as large as one likes. This is the problem that Wilson posed~\cite{Wilson1974}. Its physics lies at the distance $\Lambda^{-1}$, which at one loop is $e^{8\pi^2/(b_0g^2(1/\ell_*))}$ lattice spacings away, and no expansion in the weak coupling reaches it. What can be had without solving it is existence: reflection positivity and compactness give limits along subsequences of volumes, and with them a Hilbert space and a Hamiltonian, while the limit is not known to be unique~\cite{YMWG2026}. A gap and confinement stay open.

On $\R^3\times S^1_L$, with $\Lambda L\ll1$ and the center unbroken, no strongly coupled regime lies ahead. The flow stops at $\ell_*=\varrho L$. What is left is still a lattice, the block lattice of spacing $\ell_*$, infinite in three directions and with $1/\varrho$ sites in the fourth. It is coarse compared with $a$, and fine compared with a monopole, whose core is many blocks wide. It stays when $a\to0$, because that limit is taken at fixed $\ell_*$, and it then carries the continuum theory, seen through averages over blocks. The small parameter is the 't~Hooft coupling at the circle, $\lambda=g^2(NL)N\ll1$. At the scale $m_W=2\pi/(NL)$ the theory becomes abelian. The three-dimensional coupling $g_3^2/E$, with $g_3^2=g^2/L$, is small there, $g_3^2/m_W=\lambda/2\pi$. It still grows toward long distances, but this is harmless, because Maxwell theory is Gaussian. The only interactions left are those of a dilute gas of monopoles. This is a problem of statistical mechanics in three dimensions, and there a gap and an area law are within reach. For the gas at leading order, on cells of our choice, both are theorems, for every $N$ (\cref{res:arealaw,res:decay}). For the corrections there are expansions, as in the work of Brydges and Federbush and of G\"opfert and Mack.

It is the zero-form center symmetry $\Zzero$ that makes the difference, and not the small circle alone (\cref{fig:twocircles}). Without the deformation no weak-coupling renormalization group gets past the magnetic length $1/(g_3^2N)$~\cite{Linde1980}. Continuity to large $L$ is a separate question (\cref{res:continuity}), and nothing in this section needs it.

\paragraph{What comes at once: existence.} The deformation is a bounded function of the block field. So the bounds of Wilson's theory in a finite box, the chessboard estimates, and the limits along subsequences carry over to the deformed theory, with constants that do not depend on the lattice spacing (\cref{res:existence}). This is less than it sounds. Existence says nothing about uniqueness, about the decay of correlations, or about a gap. It does not even see the phase: the statement holds equally for $\kappa<1$, where the small circle is in the center-broken phase.

\subsection{Only magnetic charge opens the gap}\label{sec:sectors}

The gap is of order $e^{-S_0/2}$, and almost everything that a proof leaves aside is larger. Perturbative corrections are powers of $g^2$. A block in which the field is large costs a factor $e^{-c\,\epsilon_*^2/g^2}$, the price of the count $n(\ell)$ above, where the threshold $\epsilon_*$ is small. So large fields are rare, but the bound on them is far weaker than the weight of a monopole, whose exponent $S_0=8\pi^2/(g^2N)$ has no such small factor. How can the gap survive errors that are so much larger than itself? The answer is a symmetry, the one that keeps perturbation theory out of the photon mass.

\paragraph{Every region has a charge.} Take the field that the ultraviolet step delivers. In its \emph{abelian regions} the field is weak and the eigenvalues of the holonomy stay apart. There the W bosons are heavy, uniformly in the lattice spacing (\cref{res:Wgap,res:Wprop}), and what remains at long distances is a Maxwell field. The rest are \emph{cores}, where two eigenvalues meet, and regions where the field is strong. Each of them is surrounded by an abelian region. There the eigenframe of the holonomy is defined, and its degree on a closed surface is the magnetic charge $q\in\Qv$ inside (\cref{sec:monopoles-lattice}). So the charge is an exact label of every term of the expansion, not an approximate one. It does not ask what the field does inside, whether it is the smooth core of a monopole or a heap of rough plaquettes.

In the dual variables a term of charge $q$ carries the factor $e^{iq\cdot\sigma}$. A term with $q=0$ is invariant under the shift $\sigma\to\sigma+{\rm const}$, and by \cref{res:debyesteps}(b) it cannot give the dual photon a mass, whatever its size. This is the Ward identity of the magnetic symmetry. It covers at one stroke the perturbative corrections of every order, the W loops, the errors of the small-field expansion, and the neutral large-field regions. All of these join the neutral corrections of \cref{res:affineDebye}, and they act on the gap only through the stiffness, by a factor $1+o(1)$ (\cref{res:debyesteps}(d)). The mass comes from magnetically charged regions alone.

\paragraph{Two charges, and a picture.} Monopoles and instantons carry a second label, the topological charge $Q$. Each charge is seen by a variable of its own: an event with charges $(q,Q)$ enters with the factor $e^{iq\cdot\sigma+iQ\theta}$, so the dual photon sees $q$ and $\theta$ sees $Q$. Take $n_j$ monopoles and $\bar n_j$ antimonopoles of type $j=1,\dots,N$, and let $m_j=n_j-\bar n_j$. At the center-symmetric holonomy
\begin{equation}\label{eq:sectors}
q=\sum_{j=1}^Nm_j\,\alpha_j\,,\qquad Q=\frac1N\sum_{j=1}^Nm_j\,.
\end{equation}
The only relation among the $\alpha_j$ is $\sum_j\alpha_j=0$, so the two charges together are the same information as the vector $m\in\Z^N$ (\cref{app:sectors}).

\begin{figure}[!ht]
\centering
\begin{tikzpicture}[font=\footnotesize,
  one/.style={MidnightBlue}, two/.style={OliveGreen},
  flux/.style={line width=0.75pt,-{Latex[length=1.7mm]}},
  line/.style={line width=0.75pt,postaction={decorate},decoration={markings,mark=at position 0.56 with {\arrow{Latex[length=1.7mm]}}}},
  string/.style={line width=2.4pt},
  brane/.style={circle,draw=black,line width=0.7pt,fill=white,inner sep=0pt,minimum size=5.2mm,font=\scriptsize},
  heading/.style={black!75,anchor=base},
]
\newcommand{\region}{%
  \shade[inner color=white,outer color=black!14] (0,0) ellipse[x radius=2.10cm,y radius=1.35cm];
  \draw[line width=0.8pt] (0,0) ellipse[x radius=2.10cm,y radius=1.35cm];
  \draw[line width=0.5pt,black!45] (-2.10,0) arc[start angle=180,end angle=360,x radius=2.10cm,y radius=0.38cm];
  \draw[line width=0.5pt,black!45,densely dashed] (2.10,0) arc[start angle=0,end angle=180,x radius=2.10cm,y radius=0.38cm];}
\newcommand{\rr}{1.32}
\newcommand{\eigencircle}{\draw[black!45,line width=0.6pt] (0,0) circle[radius=\rr cm];}
\newcommand{\branes}[5]{%
  \foreach \ang/\num/\lab in {162/#1/1,90/#2/2,18/#3/3,-54/#4/4,-126/#5/5} {%
    \node[brane] at (\ang:\rr) {$\num$};
    \node[inner sep=0pt] at (\ang:\rr+0.50) {$\theta_\lab$};}}
\newcommand{\arrowhead}[4]{%
  \fill[#4] ($(#1:#2)+(#3:0.17)$) -- ($(#1:#2)+(#3:-0.10)+(#3+90:0.145)$) -- ($(#1:#2)+(#3:-0.10)+(#3-90:0.145)$) -- cycle;}
\newcommand{\entry}[2]{\makebox[#1][r]{$#2$}}
\newcommand{\cvec}[5]{(\entry{1.25em}{#1},\entry{1.55em}{#2},\entry{1.0em}{#3},\entry{1.0em}{#4},\entry{1.0em}{#5})}
\node[heading] at (0,2.02) {in space, $\mathbb R^3$};
\node[heading] at (5.05,2.02) {on the circle of eigenvalues};
\node[heading,anchor=base west,inner xsep=0pt] at (7.75,2.02) {magnetic charge $q$};
\begin{scope}[shift={(0,0)}]
  \region
  \coordinate (M) at (-0.80,0.22); \coordinate (B) at (0.80,-0.22);
  \draw[one,flux] (M) to[out=185,in=8] (-2.48,0.36);
  \draw[one,flux] (M) to[out=135,in=-45] (-1.86,1.36);
  \draw[one,flux] (M) to[out=95,in=-88] (-0.92,1.72);
  \draw[one,flux] (M) to[out=235,in=50] (-1.78,-1.26);
  \draw[one,flux] (M) to[out=275,in=85] (-0.68,-1.72);
  \draw[two,flux] (2.50,-0.34) to[out=172,in=0] ([xshift=1.1mm]B);
  \draw[two,flux] (1.86,1.34) to[out=228,in=48] ([xshift=0.8mm,yshift=0.8mm]B);
  \draw[two,flux] (0.84,1.72) to[out=-88,in=92] ([yshift=1.1mm]B);
  \draw[two,flux] (1.86,-1.32) to[out=135,in=-45] ([xshift=0.8mm,yshift=-0.8mm]B);
  \draw[two,flux] (0.74,-1.72) to[out=88,in=-92] ([yshift=-1.1mm]B);
  \fill[one] (M) circle[radius=0.115];
  \draw[two,fill=white,line width=0.9pt] (B) circle[radius=0.105];
  \node[one,inner sep=1pt] at (-0.38,0.22) {$M_1$};
  \node[two,inner sep=1pt] at (0.36,-0.24) {$\bar M_2$};
\end{scope}
\begin{scope}[shift={(5.05,-0.10)}]
  \eigencircle
  \draw[one,string] (90:\rr) arc[start angle=90,end angle=162,radius=\rr];
  \draw[two,string] (90:\rr) arc[start angle=90,end angle=18,radius=\rr];
  \arrowhead{126}{\rr}{216}{MidnightBlue}
  \arrowhead{54}{\rr}{-36}{OliveGreen}
  \branes{1}{-2}{1}{0}{0}
  \node[one] at (126:1.74) {$M_1$};
  \node[two] at (54:1.76) {$\bar M_2$};
\end{scope}
\node[anchor=west,align=left,inner sep=0pt] at (7.75,-0.05) {%
  \textbf{magnetic bion} $[M_1\bar M_2]$\\[6pt]
  \begin{tabular}{@{}l@{\hspace{0.6em}}l@{}l@{}}
   \textcolor{MidnightBlue}{$M_1$}    & \textcolor{MidnightBlue}{\cvec{1}{-1}{0}{0}{0}}\\[2pt]
   \textcolor{OliveGreen}{$\bar M_2$} & \textcolor{OliveGreen}{\cvec{0}{-1}{1}{0}{0}}\\[3pt]\cline{1-2}
   \rule{0pt}{11pt}$q$                & \cvec{1}{-2}{1}{0}{0} & ${}=\alpha_1-\alpha_2$
  \end{tabular}};
\begin{scope}[shift={(0,-4.05)}]
  \region
  \coordinate (M) at (-0.80,0.0); \coordinate (B) at (0.80,0.0);
  \draw[one,line] (M) -- ([xshift=-1.1mm]B);
  \draw[one,line] (M) to[out=40,in=140] ([xshift=-0.8mm,yshift=0.8mm]B);
  \draw[one,line] (M) to[out=-40,in=-140] ([xshift=-0.8mm,yshift=-0.8mm]B);
  \draw[one,line] (M) to[out=85,in=95,looseness=1.35] ([yshift=1.1mm]B);
  \draw[one,line] (M) to[out=-85,in=-95,looseness=1.35] ([yshift=-1.1mm]B);
  \fill[one] (M) circle[radius=0.115];
  \draw[one,fill=white,line width=0.9pt] (B) circle[radius=0.105];
  \node[one,inner sep=1pt] at (-1.22,0.02) {$M_1$};
  \node[one,inner sep=1pt] at (1.24,0.02) {$\bar M_1$};
\end{scope}
\begin{scope}[shift={(5.05,-4.15)}]
  \eigencircle
  \draw[one,string] (90:\rr) to[bend right=66] (162:\rr);
  \draw[one,string] (162:\rr) to[bend left=2] (90:\rr);
  \arrowhead{126}{1.484}{216}{MidnightBlue}
  \arrowhead{126}{1.080}{36}{MidnightBlue}
  \branes{0}{0}{0}{0}{0}
  \node[one] at (126:1.90) {$M_1$};
  \node[one] at (122:0.62) {$\bar M_1$};
\end{scope}
\node[anchor=west,align=left,inner sep=0pt] at (7.75,-4.10) {%
  \textbf{neutral bion} $[M_1\bar M_1]$\\[6pt]
  \begin{tabular}{@{}l@{\hspace{0.6em}}l@{}l@{}}
   \textcolor{MidnightBlue}{$M_1$}      & \textcolor{MidnightBlue}{\cvec{1}{-1}{0}{0}{0}}\\[2pt]
   \textcolor{MidnightBlue}{$\bar M_1$} & \textcolor{MidnightBlue}{\cvec{-1}{1}{0}{0}{0}}\\[3pt]\cline{1-2}
   \rule{0pt}{11pt}$q$                  & \cvec{0}{0}{0}{0}{0} & ${}=0$
  \end{tabular}};
\end{tikzpicture}
\caption{The magnetic and the neutral bion, for $SU(5)$. Left: the pair as two events in space, with its magnetic field lines. (Blue and green are different directions in the Cartan algebra, and do not cancel.) Middle: the pair as strings on the circle of the eigenvalues of the Polyakov loop, which is not a direction of space. A monopole of type $j$ runs counterclockwise along the $j$-th arc, an antimonopole clockwise. The number at an eigenvalue counts the strings that end there minus those that begin there. Right: these numbers are the magnetic charge. The takeaway: both bions have the action $2S_0$ and no topological charge, and the magnetic charge tells them apart. The neutral bion has the charges of the vacuum, but not its action.}
\label{fig:bions}
\end{figure}
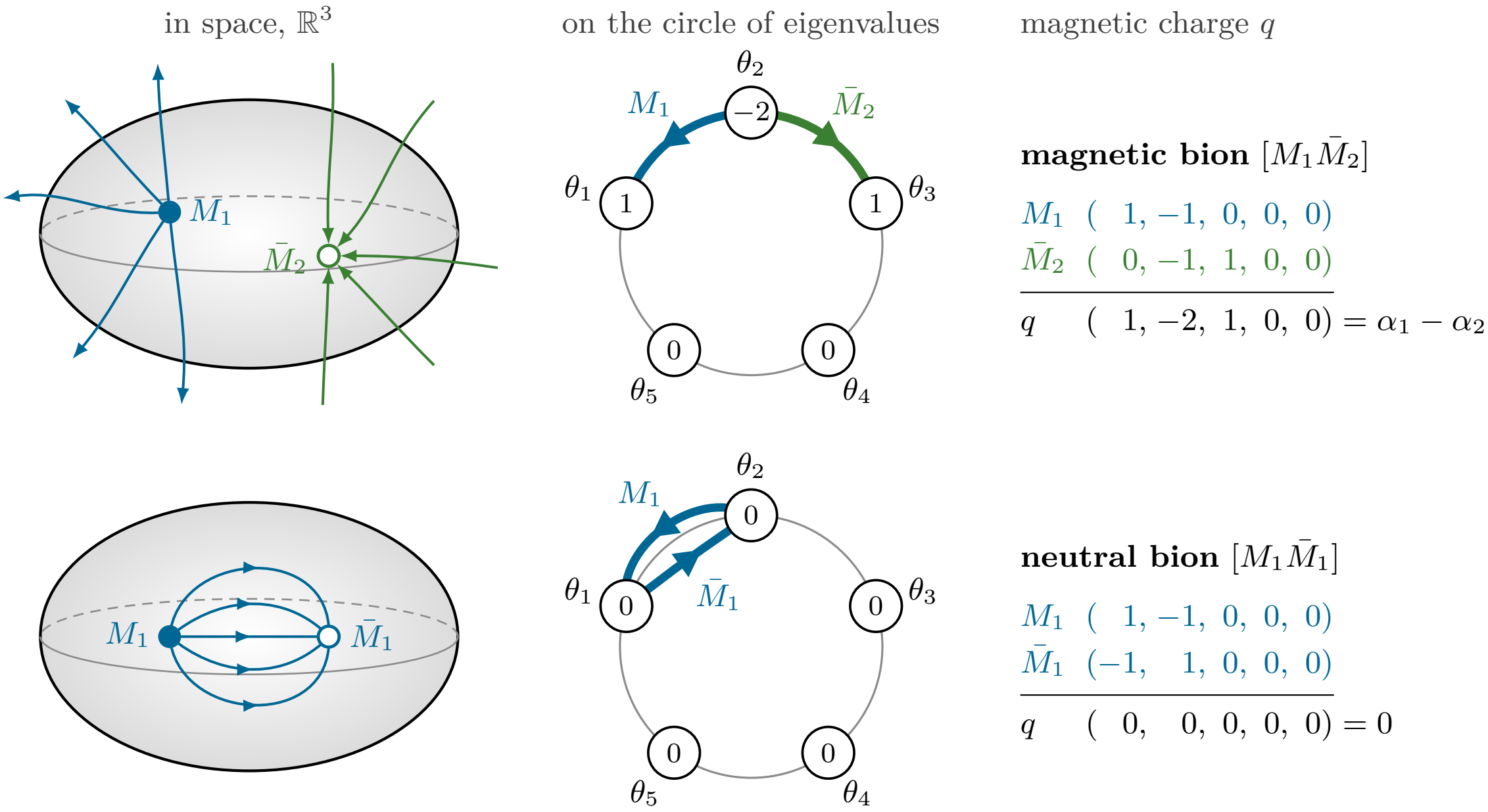

There is a picture in which one sees them both (\cref{fig:bions}). The eigenvalues of the holonomy are $N$ points on a circle. Think of a monopole of type $j$ as a string stretched along the $j$-th arc, and of an antimonopole as a string that runs the other way. An instanton is a string that winds once around. This is how monopoles and instantons are described in string theory~\cite{LeeYi1998}, where the points are D-branes, objects on which strings can end, and the strings are D-strings. The magnetic charge says where the strings end. The topological charge says how far they go around, counted with the sign of their direction. And the action is proportional to their length. Geometry has the same picture without strings. An instanton on $\R^3\times S^1$ is described by a function on this circle, which is Nahm's form of the construction of Atiyah, Drinfeld, Hitchin and Manin~\cite{ADHM1978,Nahm1984}. For one instanton the function is constant on each arc, and its value there is the position of the monopole that belongs to the arc~\cite{KvB1998b}.

\paragraph{The magnetic and the neutral bion.} A \emph{magnetic bion} is a monopole together with an antimonopole of a neighboring type, such as $[M_1\bar M_2]$. It is a string on one arc and an antistring on the next. (Bions are not considered in~\cite{LeeYi1998}: the solutions there are self-dual, and all strings run the same way.) The strings give the charges and the action of a pair, which is all that we need here, but not its amplitude. The author and Sergey Cherkis once discussed the magnetic bions in this language. The charges allow them, but on D-branes with $\mathcal N=4$ supersymmetry their leading amplitude vanishes, and at the time we did not understand why.\footnote{For $\mathcal N=4$, as for $\mathcal N=2$, the exchanges between the two events cancel in the integral over their separation. In $\mathcal N=1$ super Yang--Mills theory and in QCD with adjoint fermions they do not, and the magnetic bions give the gap~\cite{DomurcukgulMUY2026}. For the bions of two-dimensional sigma models there is a published classification by D-branes~\cite{MisumiNittaSakai2015}.} As far as the first string goes around, the second goes back, so $Q=0$, and to $\theta$ the pair looks like perturbation theory. But the strings lie on different arcs, and they have ends: two at one eigenvalue, and one at each of its neighbors. The charge is $q=(1,-2,1,0,\dots)=\alpha_1-\alpha_2$, and $\sigma$ sees it. A \emph{neutral bion} is a monopole together with its own antimonopole, such as $[M_1\bar M_1]$, two opposite strings on one arc. It has no ends and no winding, and it looks like perturbation theory to both. An instanton is the third case. It winds and has no ends, so it looks like perturbation theory to $\sigma$, and only $\theta$ tells those two apart.

Such pairs are older than their name. In three dimensions Affleck, Harvey and Witten found by supersymmetry a potential of order $e^{-2S_0}$ for the dual photon~\cite{AHW1982}. They assigned its parts to the pairs $[MM]$, $[\bar M\bar M]$ and $[M\bar M]$, and wrote of the first that they had ``not been able to show explicitly how this term arises''. The microscopic picture came later, for charged pairs with the magnetic bions~\cite{Unsal2009bion} and for neutral ones with Lefschetz thimbles~\cite{BDSSU2015,BDSSU2018}.

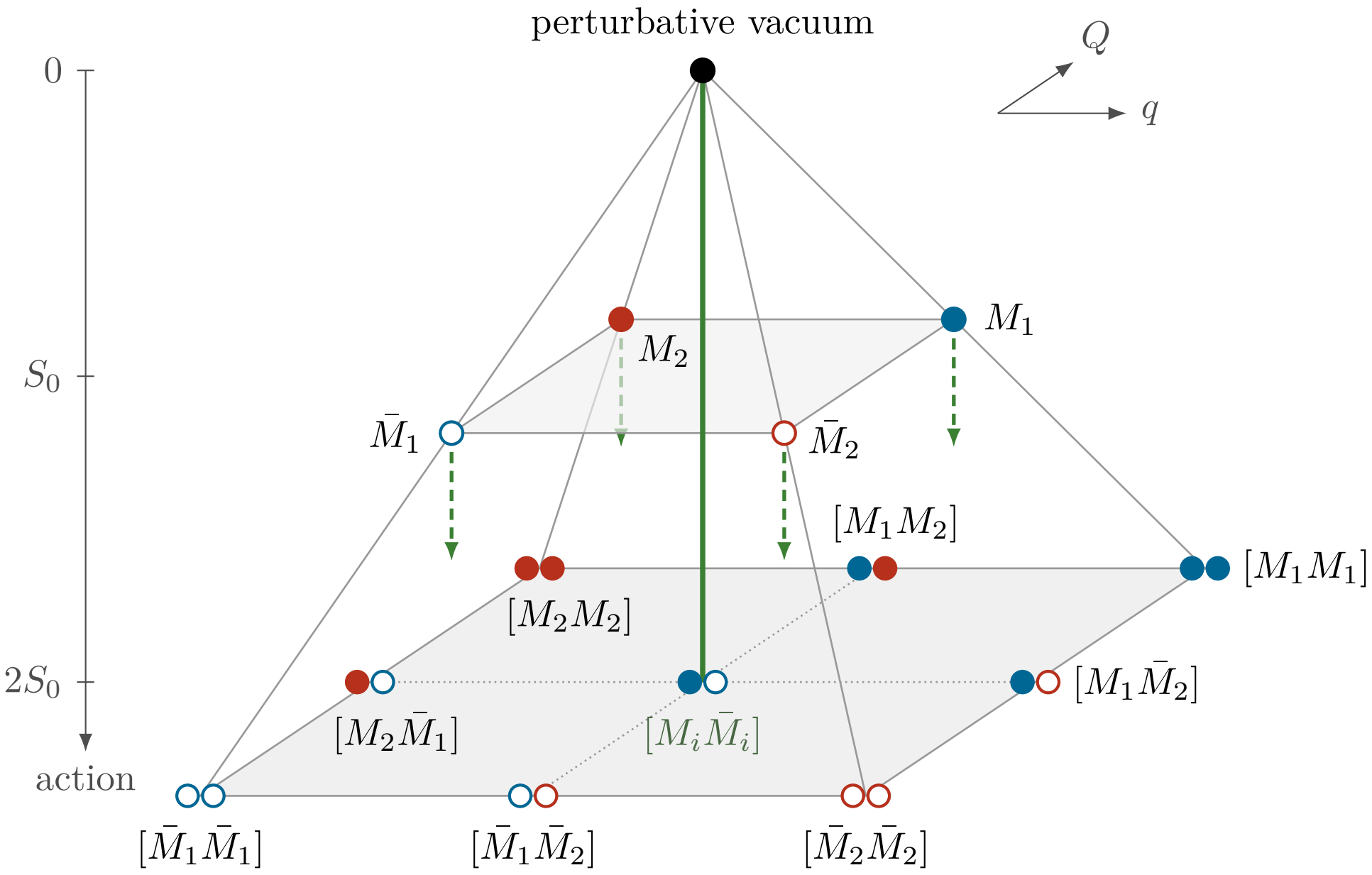
\begin{figure}[!ht]
\centering
\begin{tikzpicture}[font=\small,
  p1/.style={fill=MidnightBlue,draw=MidnightBlue,line width=0.8pt},
  a1/.style={fill=white,draw=MidnightBlue,line width=0.8pt},
  p2/.style={fill=BrickRed,draw=BrickRed,line width=0.8pt},
  a2/.style={fill=white,draw=BrickRed,line width=0.8pt},
  lev/.style={draw=black!40,fill=black!6,line width=0.5pt},
  ed/.style={black!40,line width=0.5pt},
  same/.style={OliveGreen,line width=1.4pt},
  start/.style={OliveGreen,line width=1.0pt,densely dashed,-{Latex[length=1.8mm]}},
]
\newcommand{\oneev}[2]{\draw[#2] (#1) circle[radius=0.105cm];}
\newcommand{\twoev}[3]{\draw[#2] ([xshift=-0.12cm]#1) circle[radius=0.10cm]; \draw[#3] ([xshift=0.12cm]#1) circle[radius=0.10cm];}
\begin{scope}[x={(1.55cm,0cm)},y={(0.79cm,0.53cm)},z={(0cm,-2.85cm)}]
  \draw[lev] (-2,-2,2)--(2,-2,2)--(2,2,2)--(-2,2,2)--cycle;
  \draw[ed,densely dotted] (-2,0,2)--(2,0,2) (0,-2,2)--(0,2,2);
  \draw[ed] (-1,1,1)--(-2,2,2) (1,1,1)--(2,2,2);
  \draw[start] (-1,1,1)--(-1,1,1.42);
  \draw[start] (1,1,1)--(1,1,1.42);
  \twoev{-2,2,2}{p2}{p2}  \node[below=4pt] at (-1.82,2,2) {$[M_2M_2]$};
  \twoev{0,2,2}{p1}{p2}   \node[above=3pt] at (0.14,2,2) {$[M_1M_2]$};
  \twoev{2,2,2}{p1}{p1}   \node[right=6pt] at (2,2,2) {$[M_1M_1]$};
  \twoev{-2,0,2}{p2}{a1}  \node[below=4pt] at (-1.84,0,2) {$[M_2\bar M_1]$};
  \twoev{2,0,2}{p1}{a2}   \node[right=6pt] at (2,0,2) {$[M_1\bar M_2]$};
  \draw[lev,fill opacity=0.65] (-1,-1,1)--(1,-1,1)--(1,1,1)--(-1,1,1)--cycle;
  \draw[ed] (-1,-1,1)--(-2,-2,2) (1,-1,1)--(2,-2,2);
  \draw[ed] (0,0,0)--(-1,1,1) (0,0,0)--(1,1,1) (0,0,0)--(-1,-1,1) (0,0,0)--(1,-1,1);
  \draw[start] (-1,-1,1)--(-1,-1,1.42);
  \draw[start] (1,-1,1)--(1,-1,1.42);
  \draw[same] (0,0,0)--(0,0,2);
  \oneev{-1,1,1}{p2}   \node[anchor=north west,inner sep=4pt] at (-1,1,1) {$M_2$};
  \oneev{1,1,1}{p1}    \node[right=4pt] at (1,1,1) {$M_1$};
  \oneev{-1,-1,1}{a1}  \node[left=4pt] at (-1,-1,1) {$\bar M_1$};
  \oneev{1,-1,1}{a2}   \node[anchor=west,inner sep=6pt] at (1,-1,1.02) {$\bar M_2$};
  \twoev{0,0,2}{p1}{a1}   \node[below=4pt,OliveGreen!65!black] at (0,0,2) {$[M_i\bar M_i]$};
  \twoev{-2,-2,2}{a1}{a1} \node[below=4pt] at (-2,-2,2) {$[\bar M_1\bar M_1]$};
  \twoev{0,-2,2}{a1}{a2}  \node[below=4pt] at (0,-2,2) {$[\bar M_1\bar M_2]$};
  \twoev{2,-2,2}{a2}{a2}  \node[below=4pt] at (2,-2,2) {$[\bar M_2\bar M_2]$};
  \fill (0,0,0) circle[radius=0.12cm];
  \node[above=4pt] at (0,0,0) {perturbative vacuum};
\end{scope}
\draw[-{Latex},black!70] (-5.75,0)--(-5.75,-6.35) node[below] {action};
\foreach \h/\t in {0/{$0$},1/{$S_0$},2/{$2S_0$}} {\draw[black!70] (-5.83,-2.85*\h)--(-5.67,-2.85*\h); \node[left,black!70] at (-5.83,-2.85*\h) {\t};}
\draw[-{Latex},black!70] (2.75,-0.40)--(3.95,-0.40) node[right] {$q$};
\draw[-{Latex},black!70] (2.75,-0.40)--(3.46,0.08) node[above right=-2pt] {$Q$};
\end{tikzpicture}
\caption{The resurgence prism for $SU(2)$: the sectors of the semiclassical expansion. With both charges as labels they form a pyramid: $q$ to the right, $Q$ into the page, the action downward. Filled and open circles are monopoles and antimonopoles, blue for $M_1$ and red for the Kaluza--Klein monopole $M_2$. Only sectors on one vertical line can mix: the perturbative vacuum with $[M_i\bar M_i]$ (solid line), and each monopole with the sectors of its own column (dashed), the next of which are at $3S_0$. The takeaway: a mass for the dual photon needs $q\ne0$. So it cannot come from the plane $q=0$, which holds the perturbative vacuum, the neutral bions and the instantons $[M_1M_2]$. It comes from the columns to the left and right of it, and each begins at the action of its cheapest event.}
\label{fig:prism}
\end{figure}

\paragraph{The resurgence prism.} The sectors of the semiclassical expansion can be arranged in a triangle~\cite{DunneUnsal2012}. Its rows are ordered by the action and its columns by the topological charge, and only the sectors of one column can mix. Each cell has a finer structure, as was noted there, dictated by the Lie algebra. On the small circle it is the magnetic charge: the neutral bion mixes with perturbation theory and the magnetic bion does not, because only the first has both charges zero~\cite{ArgyresUnsal2012}. So let us keep both. The triangle then becomes a solid, the \emph{resurgence prism}, with the lattice of the vectors $m$ as its base and the action, in units of $S_0$, as its height. For $SU(2)$ it is a pyramid with the perturbative vacuum at its tip (\cref{fig:prism}). Seen along the direction of $q$ it is the resurgence triangle again, the sectors as $\theta$ sees them. Seen along the direction of $Q$ it is a second triangle, the sectors as the dual photon sees them, and this one decides the gap.

Terms with different charges are different Fourier modes, in $\sigma$ and in $\theta$. They cannot mix, whatever their size and whatever the expansion. This is exact. Terms of one column can mix. For example, $M_1$ mixes with $[M_1M_2\bar M_2]$, which has the same $q$ and the same $Q$: what is ambiguous in the resummed corrections to $M_1$ should cancel against such sectors, and not against perturbation theory~\cite{DunneUnsal2012,ArgyresUnsal2012}. In quantum mechanics such relations are known from exact WKB~\cite{DelabaerePham1999,SKMU2021}. They close within each column of the triangle, and $[I]$ is tied to $[II\bar I]$ and to the higher events with its charge. In Yang--Mills theory we expect the same. It is not proved, and nothing in this paper uses it. One question is left: where does a column begin?

\paragraph{How much does a magnetic charge cost?} For a single monopole the answer is Bogomolny's bound~\cite{Bogomolny1976}, $S\ge\frac{8\pi^2}{g^2}|Q|$, with $Q=\frac1N$. For a region that may hold monopoles and antimonopoles of several types the topological charge is a poor guide. A magnetic bion has $Q=0$, and the bound is empty, although the pair should cost about $2S_0$. The magnetic charge is the better label, and with it the answer is as simple as one could wish: a region costs at least as much as the cheapest set of monopoles and antimonopoles that has its charge. In the picture this is the shortest set of strings with the given ends.

\begin{result}[Theorem]{(The least action of a magnetic charge) \PROVED}\label{res:magbound}
Let $A$ be a smooth $SU(N)$ gauge field on $Y\times S^1_L$, with $Y\subset\R^3$ a bounded region with smooth boundary. Suppose that on $\partial Y\times S^1_L$ the Polyakov loop is covariantly constant in the directions tangent to $\partial Y$ and has everywhere the same distinct eigenvalues $e^{i\theta_j}$, $\theta_1>\dots>\theta_N>\theta_1-2\pi$. Let $q\in\Qv$ be the magnetic charge inside, read off on the boundary as the degree of the eigenframe. Put $\theta_{N+1}=\theta_1-2\pi$, and let $\mu_j=\theta_j-\theta_{j+1}$, $j=1,\dots,N$, be the arcs between neighboring eigenvalues; $\frac{4\pi}{g^2}\mu_j$ is the action of the BPS monopole of type $j$~\cite{LeeYi1998,KvB1998}.
\begin{enumerate}[label=(\roman*),leftmargin=2.2em,itemsep=1pt,topsep=2pt]
\item With the minimum taken over the numbers $n_j,\bar n_j\ge0$ of monopoles and antimonopoles of each type,
\begin{equation}\label{eq:magbound}
S[Y\times S^1]\ \ge\ \frac{4\pi}{g^2}\,\min\Big\{\sum_{j=1}^N(n_j+\bar n_j)\,\mu_j\ :\ \sum_{j=1}^N(n_j-\bar n_j)\,\alpha_j=q\Big\} .
\end{equation}
\item If in addition the boundary field is static, $F_{i4}=0$ on $\partial Y\times S^1_L$ for $i$ tangent to $\partial Y$, then the topological charge is $Q=\frac1{2\pi}\sum_jm_j\mu_j$ for exactly one $m\in\Z^N$ with $\sum_jm_j\alpha_j=q$, and $S\ge\frac{4\pi}{g^2}\sum_j|m_j|\,\mu_j$. This is the least action of a set of monopoles and antimonopoles with the same $q$ and the same $Q$.
\end{enumerate}
At the center-symmetric holonomy all arcs are $2\pi/N$. There (i) says that $S\ge n_{\min}(q)\,S_0$, where $n_{\min}(q)$ is the least number of monopoles and antimonopoles whose charges add up to $q$, and (ii) says that $S\ge S_0\sum_j|m_j|$, with $Q=\frac1N\sum_jm_j$.
\end{result}

\noindent So no column of \cref{fig:prism} begins earlier than the counting says. This is what makes the monopoles special: at the center-symmetric point they have the lowest action of all fields with magnetic charge, $S_0$. A magnetic bion costs at least $2S_0$. The bounds are sharp: in a large region, BPS monopoles and antimonopoles that are far apart come as close to them as one likes.

\paragraph{The idea of the proof.} Let $Y$ be the region of $\R^3$, with any number of monopoles and antimonopoles in it. To complete a square on $Y$, as in the Bogomolny bound, one needs an adjoint Higgs field, and a gauge field on a circle brings one with it. The usual choice is $LA_4$, whose eigenvalues are the $\theta_j$. But any function of the Polyakov loop will do, $H(\vx)=f(\Omega(\vx))$, as long as $f$ is periodic with a slope of at most one in modulus. (The slope is the sign in the square $(E\mp B)^2$, and it need not be the same on all arcs of the circle.) The reason is that then
\begin{equation}
\int_0^L\!dx_4\,\|D_iH\|^2\ \le\ L^2\int_0^L\!dx_4\,\|F_{i4}\|^2
\end{equation}
at every point $\vx$ of $Y$. What the square leaves is the flux of $\tr(HB)$ through the boundary of $Y$. There the eigenvalues are constant, and the flux is a sum over them:
\begin{equation}
S\ \ge\ \frac{4\pi}{g^2}\sum_{j=1}^Nq_j\,f(\theta_j)\,,
\end{equation}
where $q=(q_1,\dots,q_N)$ is the magnetic charge, as in \cref{fig:bions}.

What does this say about the magnetic bion, $q=(1,-2,1,0,\dots)$? With the usual choice, $f(\theta_j)=\theta_j$, the sum is $\theta_1-2\theta_2+\theta_3$. This is zero at the center-symmetric point, and nothing is learned: it is once more the statement that $Q=0$. Now take for $f$ the distance from $\theta_2$ on the circle. The sum is $\frac{2\pi}N+\frac{2\pi}N$, and the bound is $2S_0$. The vector $(1,-2,1)$ is a discrete second derivative. It does not see a linear function, but it does see a kink. For every other charge there is a function that does the same service, and the best one gives exactly the length of the shortest set of strings. The proof is in \cref{app:latbound}. It uses no string theory, and it does not assume that the field is made of monopoles, or that it is static. (The last is essential: in the gauge in which the other monopoles are static, the Kaluza--Klein monopole depends on $x_4$.)

\paragraph{What about the neutral bion?} Its charge is $q=0$, and the sum is zero for every $f$. This zero is not the action of the neutral bion. It is that of the vacuum, the cheapest field with the same charges. The neutral bion $[M_j\bar M_j]$ is a completed tunneling followed by a completed anti-tunneling. So its action is $2S_0$, on the second level of \cref{fig:prism}. More precisely, it is a critical point at infinity, where the two events are infinitely far apart, together with its Lefschetz thimble. Such points already appear in Pham's theory of ordinary integrals~\cite{Pham1983}, and what they contribute was worked out in quantum mechanics~\cite{BDSSU2015,BDSSU2018}. For real separations the two attract, and the action falls as they approach each other. On the thimble, where the separation is complex, their interaction is repulsive. There they never merge, and the action never falls below $2S_0$. (A field that tunnels only a part of the way and returns is cheaper. It is a fluctuation around the vacuum and not a neutral bion.) The amplitude has an ambiguous part. In quantum mechanics it cancels against that of the Borel sum of perturbation theory~\cite{Bogomolny1980,ZinnJustin1981}, and we expect the same here~\cite{ArgyresUnsal2012}. Only the two together are well defined. All that the gap needs is that this column as a whole is small and local (\cref{res:neutral}).

\paragraph{On the lattice, for every field.} For the chain we need the bound on a lattice, for fields that are not smooth, and with a boundary that is abelian only approximately, as it is around a real monopole. It survives there with errors that are small when the lattice is fine and the boundary layer is wide, and it needs no condition on the field inside the region.

\begin{result}[Theorem]{(The same on the lattice, for every field inside) \PROVED}\label{res:latbound}
For every $N$ there are $\delta_N>0$ and $C_N<\infty$ such that the following holds for every $\Gamma$. Let $Y$ be a finite union of cubes of the three-dimensional lattice, together with the layers of cubes around it up to a total width $w$; these layers are the \emph{collar}. Let $U$ be an $SU(N)$ lattice gauge field on $Y\times\Z_\Gamma$, and suppose that in the collar
\begin{itemize}[leftmargin=1.6em,itemsep=1pt,topsep=2pt]
\item the field is small: $\|1-U_p\|\le\delta_N$ for every plaquette, and $\sum\|1-U_p\|\le\delta_N$ over the $\Gamma$ plaquettes of the strip between any two neighboring Polyakov loops;
\item the theory is abelian: the eigenvalues of the Polyakov loop are within $\epsilon_0\le\delta_N$ of the center-symmetric ones.
\end{itemize}
Then the eigenframe of the Polyakov loop has one and the same degree $q\in\Qv$ on the boundaries of all layers of the collar and on all time slices, and
\begin{equation}\label{eq:latbound}
\Big(1+\frac{16+3N}{\Gamma}+\frac{C_NL}{w}\Big)\,S_W[Y\times\Z_\Gamma]\ \ge\ \Big(1-\frac{N\epsilon_0}{\pi}\Big)\,n_{\min}(q)\,S_0 .
\end{equation}
Nothing is assumed about the field inside the collar.
\end{result}

\noindent We use the theorem for the classical field that belongs to the block field of the ultraviolet step: the field of least action on the fine lattice that has the given block averages (\cref{res:pays}). It is smooth wherever the block field is small. The bare field of a fine lattice is rough at the scale of its spacing, and the theorem is not meant for it. Here is the difference between a monopole and an instanton on a lattice, as a theorem. An instanton is an event in time as well as in space, and with Wilson's action it can lower its cost by shrinking, until it falls between the sites. The magnetic flux of a monopole leaves the region on every one of the $\Gamma$ time slices. Whatever takes the place of the core has to pay on each of them, so a rough core costs of order $\Gamma/g^2$, more than a smooth one and not less. With the discretized monopole of \cref{res:Slat}, \eqref{eq:latbound} shows that the least Wilson action in the sector of charge $\alpha_j$ tends to $S_0$ as $a\to0$.

\paragraph{The two charges on a lattice.} To sort the terms of a lattice expansion by their charges, one needs the charges of rough fields too, and here the two are on a different footing. The magnetic charge is read off at the boundary of a region, where the field is small and the theory is abelian. It is defined whatever the field does inside, and \cref{res:latbound} bounds the cost of the region in terms of this charge alone. The topological charge is a property of the whole field. L\"uscher's charge~\cite{Luscher1982} is an integer as long as every plaquette is close enough to one, which includes the monopole-instantons of a fine lattice but not a large-field region. For rough fields there is a recent answer of a different kind, the categorical construction of~\cite{Chen2025,ZhangChen2025}, which enlarges the lattice theory by new variables (\cref{app:sectors}). The gap at $\theta=0$ can do without them, because it needs only $q$. A constructive treatment of the $\theta$ dependence could not.

\paragraph{Symmetry first, size second.} The lesson for constructive work is an order of operations: sort the terms by symmetry first, and estimate them second. (For Coulomb gases in two dimensions, where the gas is given from the start, constructive proofs proceed in this order~\cite{FrohlichSpencer1981,DimockHurd2000}.) A term with $q=0$ has to be local, smooth, and small against $1/S_0$, and nothing more (\cref{res:neutral}). It may be exponentially larger than the gap, as every term of perturbation theory is. A term with $q\ne0$ is to be compared with the classical action of its own sector, $e^{-n_{\min}(q)S_0}$. An analysis that measures all errors by their size alone would need an accuracy of $e^{-S_0}$ everywhere, which no expansion in the coupling provides, and which the gap does not ask for. The double well of \cref{sec:constructive} is the same story. There the perturbative series drops out of the splitting by the reflection symmetry; here the neutral terms drop out of the mass by the shift symmetry; and in both cases the symmetry has to be exact. So a construction that aims at the gap must keep it exact at every step.

\paragraph{Column by column.} \Cref{fig:prism} also tells the renormalization group where to expand. Averaging over blocks does not change the flux through a distant surface, so the flow does not mix columns of different $q$, and each column begins with a field of its own. That of perturbation theory begins with the flat field at the center-symmetric holonomy. A charged column begins with smooth monopoles and antimonopoles, as few as its charge allows. On the blocks of the flow these are small fields as well, as we shall see in \cref{sec:hypotheses}, so the expansion around them is of the same kind. What differs is what a column is good for. The column of perturbation theory holds the larger terms, but it cannot give the gap at any order, and resummation does not help: what resurgence is expected to add to it are the neutral bions, in the same column. The gap is in the charged columns, first of all in those of the single monopoles. This is the role of topology in the problem of the mass gap. It says that there are other fields to expand around than the one with which perturbation theory begins, and that the gap is made there.

\paragraph{The columns do not mix, but they are not independent.} The same $\frac{11}3$ lives in each of them: in the running of the photon couplings in the neutral column, as $4-\frac13$ in the weight of a monopole, and $N$ times over in that of an instanton (\cref{sec:beta3}). The reason is locality. The divergences of the flow come from distances far below the size of a monopole, and there a field does not know its charge. What they leave is the same local term in every column, $\tr F_{\mu\nu}F_{\mu\nu}$, and once the bare coupling has absorbed it in the neutral column, nothing is left to tune in the others. So we expect the flow to end with one action and one running coupling for all of them, as in \cref{res:HUV}(a). Perturbation theory cannot give the gap, but it sets the price of a monopole: the coupling that runs in the neutral column is the one in $e^{-S_0}$. (We have computed the $\frac{11}3$ at one loop, in all three. Beyond one loop the agreement is what renormalizability leads one to expect.)

In quantum mechanics the tie can be closer. For the double well, and for many other potentials, perturbation theory, as a function of the coupling and of the level, determines the whole series of fluctuations around an instanton~\cite{Alvarez2004,DunneUnsal2014,BasarDunneUnsal2017,TureUnsal2026}. We know of no such relation here. What the flow gives is less: it fixes how a weight depends on the cutoff, and not the number in front of it, which for a monopole is $\mathcal K_N$. But it needs no special potential, only locality and asymptotic freedom.

\subsection{What we assume}\label{sec:hypotheses}

Four inputs are left, one for each link of \cref{fig:chain}. The third of them begins with a theorem: the light holonomy stays in its well.

\paragraph{The ultraviolet step.} \emph{In words:} the four-dimensional flow can be run from $a$ to a fraction of $L$, on a torus with one short side and around any holonomy. It ends with Wilson's action at the coupling of that scale, up to small local corrections, and with rare regions of large field, whose weight remembers their classical action.

\begin{result}[Hypothesis]{($\mathrm H_{\rm UV}$: the ultraviolet step) \HYP}\label{res:HUV}
Let $\Omega_L$ be the block-average holonomy of \cref{res:holonomy}, let the bare coupling follow \eqref{eq:bare}, let $\ell_*=\varrho L$ be the scale at which the flow stops, and let $g$ be the running coupling at that scale, with $\frac{8\pi^2}{g^2N}=\frac{11}{3}\log\frac{1}{\Lambda L}\,(1+o(1))$ as $\Lambda L\to0$. For $\Lambda L$ small there is a sequence of block-spin transformations of pure Yang--Mills theory from the scale $a$ to the scale $\ell_*$, \`a la Ba\l aban, and a small-field threshold $\epsilon_*$, for which $\epsilon_*/g$ grows as $g\to0$ faster than $\sqrt{\log(1/g)}$ and more slowly than any power of $1/g$, such that the following holds uniformly in $\Gamma$ and in $\Nbox$. The density of the block field $V$ in \eqref{eq:wilsonian}, on the torus of spacing $\ell_*$ with $1/\varrho$ sites around the circle, is a sum of non-negative terms, each labeled by a large-field set $Z$, a union of blocks.
\begin{enumerate}[label=(\alph*),leftmargin=2.2em,itemsep=1pt,topsep=2pt]
\item \emph{Small fields.} In the term labeled by $Z$ every plaquette outside $Z$ has $\|1-V_p\|<\epsilon_*$, and, up to the factor of $Z$ in part (b), the term depends on the field outside $Z$ through
\begin{equation}
\exp\Big(-S_*[V]-\sum_XE(X,V)\Big).
\end{equation}
Here $S_*$ is a local, gauge-invariant lattice action. It is comparable to Wilson's action $S_W$ of the block field at the coupling $g$, $c_-S_W\le S_*\le c_+S_W$, and equal to it on fields that vary slowly on the scale $\ell_*$, $S_*=S_W(1+o(1))$; this includes the fields whose links differ from those of such a field by less than some fixed power of $g$. Where every plaquette has $\|1-V_p\|<\frac12\epsilon_*$, the term with $Z=\emptyset$ is present and equal to this exponential, up to one normalization for all terms. The sum runs over connected sets $X$ of blocks. Each $E(X,V)$ is a gauge-invariant function of the field in $X$, and of $Z$ it knows only the part in $X$. It is bounded by $e^{-c|X|}$ with $c$ large; for the sets that do not wrap the circle it vanishes on flat fields and is of second order in the curvature, $|E(X,V)|\le e^{-c|X|}\,\epsilon_*^{-2}\sum_{p\subset X}\|1-V_p\|^2$. All this holds around the flat connections of every holonomy, the center-symmetric one included.
\item \emph{Large fields are rare, and they pay with the classical action.} Each block of $Z$ carries a factor of at most $e^{-c\,\epsilon_*^2/g^2}$. The factor of $Z$ is a product over the connected components of $Z$, and the factor of a component depends only on the field in it and within a distance $L$ of it. And the classical action stays in the exponent. Let $Y$ be a part of the torus whose boundary lies in the small-field domain. The classical action $S_{\min}[V;Y]$ of the block field in $Y$ is the least Wilson action, at the coupling $g$, of a gauge field on the original lattice, of spacing $a$, that has the block averages $V$ and that is smooth in the small-field domain (and it is infinite if there is no such field). In $Z$ this field may be as rough as it likes. (Smooth means that its plaquettes are at most of order $\epsilon_*(a/\ell_*)^2$. On such a field the averages do little: a link of $V$ differs from the transport of the fine field along this link by at most of order $\epsilon_*$.) In every term the factor $e^{-S_*}$ of the small-field part of $Y$, times the factor that $Z$ carries in $Y$, is at most $\exp(-c_{\rm s}\,S_{\min}[V;Y])$. (Each local term of $S_*$ is counted in one part only. So for disjoint parts the bounds can be multiplied.) \emph{Weak form:} $c_{\rm s}>0$ does not depend on $g$. \emph{Sharp form:} $c_{\rm s}\to1$ as $g\to0$.
\item \emph{The deformation} is the explicit function $\kappa\,\Gamma^{-3}\sum_{\vx}P[\Omega(V)(\vx)]$ of the block field, bounded and local in three dimensions.
\end{enumerate}
\end{result}

\noindent Parts (a) and (b) are statements about pure Yang--Mills theory. The deformation enters only in (c), after the last step and as an explicit function, which is what the definition of the holonomy at the scale $L$ was designed for. What each part is good for can be read off from the weight of a monopole. The gap and the area law need this weight from \emph{below}. The density that belongs to it comes from (a), because near the lattice monopole the block field is small, and with it the weight of a monopole and an antimonopole in an otherwise empty box (\cref{res:pair}). Beyond this we expect them to need only that large fields are rare, the first sentence of (b). The bounds from above need more: an upper bound on the weights of all charged regions. For the density this is the rest of (b). It says in one sentence what the fluctuations on the smaller scales may do: whatever the block field is, they give back at most a fraction of its classical action. (The step from the density to the number of charges is a later hypothesis, $\mathrm H_{\rm G}$.)

\emph{Where is the magnetic charge?} It does not occur in \cref{res:HUV}, and it does not have to. Consider the points of the three-dimensional block lattice over which a block belongs to $Z$, the points at which the holonomy is farther than $\epsilon_0$ from the center-symmetric point, and the cubes of side $L$ in which the small fields have, circle included, a Wilson action of more than $\epsilon_{\rm W}/g^2$. (In such a cube the W bosons can be unstable, and $\epsilon_{\rm W}$ is the small number of \cref{res:Wprop}.) Join parts whose distance is at most $2w$, and add a collar of width $w$ to each component. The results are the \emph{regions}; $\epsilon_0$ is a small number and $w/L$ a large one. (They may change as $g\to0$, but slowly. In the vacuum the holonomy fluctuates by an amount of order $g/\sqrt\varrho$, \cref{sec:lattice}, and $\epsilon_0$ has to stay larger than this by much more than a factor $\sqrt{\log(1/g)}$. Then, where there is no magnetic charge, all three marks are rarer than every power of $g$.) In the collar of a region the field is small and the theory is abelian, and the magnetic charge $q$ of the region is the degree of the eigenframe of the holonomy there. (Every field has its regions, and every region a charge, \cref{res:place}. A region that fills the whole torus has no collar, and we give it the charge zero.) Now \cref{res:latbound} says what such a charge costs, on every lattice and whatever the field does inside the collar, so also for the field that attains $S_{\min}$. Hence in every term a region of charge $q$ carries at most the factor $e^{-c_{\rm s}(1-o(1))\,n_{\min}(q)\,S_0}$, where $n_{\min}(q)\,S_0$ is the least classical action in the sector of charge $q$ (\cref{res:pays}). A magnetic charge pays for itself, whatever the shape of the core and however rough the field in it. (We need the second half of (b) only for regions with magnetic charge. We ask for it everywhere, because the renormalization group does not know the charge, and because this makes the statement simpler.)

\emph{Is a monopole a large field?} That depends on the scale at which one looks. On blocks of side $\ell$ the largest plaquette of a smooth monopole has $\|1-V_p\|\simeq(\ell\,m_W)^2/(3\sqrt2)$ (\cref{app:stop}). On blocks as large as its core the monopole would be a large field. For large fields there is only a bound from above, and the gap needs the weight of a monopole from below. This is why the flow stops before it reaches the core. Up to $\ell_*$ the monopole is a small field, at every step and in every block. With $x=\ell_*m_W\ll1$, its field in one block is of order $x^2$ and its action of order $x^4/g^2$, and $S_0$ is what the $x^{-4}/N$ blocks of the core add up to (\cref{fig:monopole}).

\emph{Why can the renormalization group handle it?} Ba\l aban's conditions on a field are gauge invariant and local: at every scale the plaquettes are small and the field equations nearly satisfied, in the units of that scale~\cite[Eqs.~(1.7)--(1.9)]{Balaban1985reg}. A gauge in which the vector potential is small is needed in one cube at a time only, and there it follows from these conditions~\cite[Prop.~6]{Balaban1985reg}. The propagators are bounded cube by cube as well~\cite[Thms.~3.1--3.3]{Balaban1985prop}. And each step expands around the fine field of least action among the regular ones with the given block averages, which up to gauge transformations is the only critical point of the action among them~\cite[Thm.~1]{Balaban1985var}. So for the averages of a monopole that solves the lattice field equations it is this monopole itself. One expands around it block by block, as one expands around zero field, without ever meeting a large plaquette, and (a) covers it. For the monopole of compact QED$_3$ this would not work. Its whole flux $2\pi$ leaves a single block, whatever the size of the block, so it is a large field on every lattice. G\"opfert and Mack did not need it to work: the duality of the Villain action separates the monopoles from the photon exactly~\cite{GM1982,BMK1977}. A non-abelian theory has no such duality. What it has instead is a smooth monopole.

\emph{Does the holonomy get in the way?} No, and neither does the magnetic charge, because nothing is asked of the field as a whole. The cubes of the method have sides of at most a power of $\log(1/g)$ blocks~\cite[Eq.~(2.5)]{Balaban1988b}. At the scale $\ell_*$ the circle is still $1/\varrho$ blocks long, which is more than any power of $\log(1/g)$ when the flow stops where we stop it (\cref{app:stop}). So at weak coupling no cube reaches around the circle. Inside a cube a monopole looks like any other small field, and a holonomy like none at all. What (a) assumes is that the analysis can be repeated on a torus with one short side (\cref{app:weights}).

\emph{What makes it more than a fluctuation?} Every plaquette of the monopole is close to one, but the flux through a sphere around the core is fixed, and no change of the field inside can remove it. This is topology. Locally the monopole is perturbative, and globally it is not: it is treated like a small field, and yet it stands in a column of its own in \cref{fig:prism}. So there are two ways of sorting the fields, by their size and by their charge, and they cross:
\begin{center}\small
\begin{tabular}{@{}l@{\qquad}p{4.9cm}@{\quad}p{6.3cm}@{}}
\toprule
 & no magnetic charge & magnetic charge\\
\midrule
small field & perturbation theory, W loops & the smooth monopole, $e^{-S_0}$ with its one-loop fugacity\\\addlinespace
large field & rough blocks, rare and harmless for the gap & rough cores, whose action is at least $S_0$ up to small corrections\\
\bottomrule
\end{tabular}
\end{center}
A bound that only counts blocks gives one and the same factor to both entries of the second row. The classical action tells them apart, and this is why it stands in (b).

\emph{What does this ask beyond stability?} That the classical action stays in the exponent. It is the one place where the semiclassical analysis asks more of the ultraviolet step. In a region with magnetic charge one does not expand around zero field. The least action of its sector comes first, $S_0$ for a single monopole, and the analysis is done on top of it. For fields close to the smooth monopole this is the small-field analysis that we have just described, and at one loop it gives the fugacity of \cref{sec:fugacity}. Any other field of the same charge may be large, but by \cref{res:latbound} it costs at least as much, up to a factor that tends to one, whatever it looks like. What (b) asks is that its fluctuations do not make up for this cost. So it is a question about fluctuations, and no longer one about shapes. Ba\l aban's bounds are close to an answer. In three dimensions they have the form of (b)~\cite{Balaban1985UV3}. In four dimensions the classical action of a large-field region stays in the exponent until it is traded for a small factor, and stability needs only a small part of it~\cite{Balaban1989b}. This suggests a proof of (b) in its sharp form, which we have not carried out (\cref{app:rod}).

\emph{How do the weights compare?} A smooth monopole weighs $e^{-S_0-\delta S}$, up to a power of $g$ (\cref{res:fugacity}). One half of its action is in the magnetic field and the other in the holonomy, and this balance is what makes it the cheapest core. A rough core comes in several shapes, and by \cref{res:latbound} none of them has less action. Squeezed to one block of space, the core pays in the magnetic field: the Coulomb field outside it costs about $S_0/(2\ell_*m_W)$, many times $S_0$. Drawn out to a thin rod it looks cheap to a bound that only counts blocks. But the rod pays all along its length, because on it two eigenvalues of the holonomy meet, within one block. So its action is again many times $S_0$ (\cref{app:rod}). (If the eigenvalues stay apart, the field on the rod is abelian, and the charge does not spread along it. It sits in a single cube, as in compact QED$_3$, and this is the squeezed core again.) At its normal size, with a rough interior, the core costs $S_0$ and, as we expect, about $\epsilon_*^2/g^2$ more for each rough block. No power of $1/g$ makes up for that, so rough cores should be far rarer than smooth monopoles. We need less, and (b) gives less: in its sharp form only that they are not more frequent to leading order in the exponent, and in its weak form that they pay a fixed fraction of their classical action.

\emph{Why here, and not on $\R^4$?} To put the monopole first is Polyakov's step, and for the abelian lattice theory G\"opfert and Mack made it a theorem~\cite{Polyakov1977,GM1982}. Inside a non-abelian theory it takes two things, and the small circle with a stable center supplies both: an abelian field at long distance, from which the charge of a region is read, and a saddle of a size at which the coupling is small. On $\R^4$ neither is at hand. The instantons come in every size there, and the large ones, which dominate, are at strong coupling (\cref{sec:uv}). Here the holonomy fixes the size of the monopole at $NL/2\pi$.

The scale $\ell_*$ is ours to choose, within a window. The blocks must be small enough that a monopole is a small field, and large enough that the fluctuations inside its core do not compete with $S_0$. A core is a finite region, and the number of its blocks, of order $(\ell_*m_W)^{-4}/N$, times a logarithm of the coupling, has to be far below $S_0$. In units of the size of the core, $\sqrt g\,(\log\frac1g)^{1/4}\ll\ell_*m_W\le\sqrt{2\,\epsilon_*}$, and the window is open because $\epsilon_*/g$ grows faster than $\sqrt{\log(1/g)}$ (\cref{app:stop}). To every order in perturbation theory the whole step is under control (\cref{res:allorders}), but the series is asymptotic and says nothing about the measure. In \cref{app:weights} we show how (a) gives the weights, and we compare (a)--(c) with what has been proved.

\paragraph{The W bosons.} \emph{In words:} in the abelian regions the W bosons can be integrated out. They leave a Maxwell field, the light holonomy and small neutral terms.

\begin{result}[Hypothesis]{($\mathrm H_{\rm W}$: the W bosons) \HYP}\label{res:HW}
Let $\kappa>1$. We call a part of the small-field domain of \cref{res:HUV} an abelian region if all gaps of the holonomy are at least $\delta\cdot2\pi/N$ there, and if the Wilson action in every cube of side $L$, circle included, is at most $\epsilon_{\rm W}/g^2$, with the small number $\epsilon_{\rm W}$ of \cref{res:Wprop}. There the W bosons are heavy (\cref{res:Wgap,res:Wprop}), and the off-diagonal components of the block field can be integrated out, whatever values, within these conditions, the field has at the boundary of the region. This gives a Gaussian Cartan measure with stiffness $K(1+o(1))$, which is cut off only where the conditions fail; the light holonomy with the action \eqref{eq:Ftheta}, on a lattice whose spacing is a fixed multiple of $L$, with the potential $\mathcal V_\kappa$ at leading order, and with tails and couplings to the other fields that have the properties required in \cref{res:wayback}; and neutral local terms, analytic in the field strength, of size $\le e^{-c\,\delta m_W\cdot{\rm diam}}$.
\end{result}

\noindent Why a condition on the action? A W boson has spin, and a strong magnetic field can make it unstable, even where the eigenvalues of the holonomy are well apart. But only a field with an action of order $1/g^2$ within a distance $L$ can do this. Such places are exponentially rare in $1/g^2$, as cores are. Everywhere else in an abelian region the W bosons are heavy, and in an abelian background their propagator decays, uniformly in the lattice spacing. This is proved (\cref{res:Wgap,res:Wprop}). How a block field is divided into such a background and a W field belongs to the hypothesis (\cref{app:Wregion}).

To integrate them out is the first step of the reduction. It is an expansion of a standard kind for a massive and weakly coupled field in an abelian background. Its parameter is at worst $g^2(\ell_*m_W)^{-4}$, the coupling times the number of blocks in a volume over which a W boson propagates, and this is small in the window \eqref{eq:stopscale}. The method of the ultraviolet step, continued for the $\log(N/\varrho)$ steps from $\ell_*$ to $NL$ with blocks in the three long directions, is the natural way to do the rest.

\paragraph{The light holonomy.} \emph{In words:} the fluctuations do not move the holonomy away from the center-symmetric point, where the deformation has put it.

\begin{result}[Theorem]{(Center stability beyond one loop) \PROVED}\label{res:HC}
Let $\kappa>1$. A light holonomy with the action \eqref{eq:Ftheta}, the properties \textup{(P1)}--\textup{(P4)} of \cref{app:center}, and tails as in \cref{res:wayback}\textup{(a)} has exactly one state in infinite volume if $\Lambda L$ is small enough, depending on $\kappa$, on $N$ and on the constants $C_3$ and $\mu$ in these properties. In this state $\Zzero$ is unbroken, $\langle\tr\Omega^n\rangle=0$ for every $n$ that is not a multiple of $N$, and correlations decay exponentially, over a distance of order $L/g$ at most. Weakly coupled to other fields that are held fixed, it still has exactly one state, with the same decay (\cref{res:wayback}\textup{(b)}). And whatever it does at distances larger than $g^{-4}L$, it is close to $\Omega_0$ except with a probability of at most $e^{-c/g^2}$.
\end{result}

\noindent \Cref{res:window} is the one-loop form of this statement. Beyond one loop the Cartan holonomy is a light scalar field, coupled to the photons and to the W loops, in the window of scales where both are light (\cref{sec:oneloop}). A deformation of order $1/g^2$ would pin it classically and make this step trivial. It would also change the classical theory and its solutions, and the quantum deformation changes neither (\cref{sec:lattice}). The light holonomy is the price of a deformation of order $\hbar^0$, and it is a modest price: above the threshold the potential has a unique minimum, fixed by the exact symmetry $\Zzero$, and a stiff field that is forced out of a single well finds its way back. \Cref{app:center} turns this into a proof. That the W bosons leave behind an action of this form, a short-range one with exponentially small tails, is part of $\mathrm H_{\rm W}$. The last step, in which the holonomy itself is integrated out and has to leave smooth terms for the photons, belongs to the way to $\mathrm H_{\rm D}$.

\paragraph{From fields to a gas.} \emph{In words:} seen in cells much longer than $L$, the theory is a gas of magnetic charges, and a charge is as frequent as its most probable field allows. The fluctuations, and the many shapes that a region can have, do not change the exponent.

One part of this needs no hypothesis. Every block field, with its large-field set, has definite regions, and every region has a definite magnetic charge (\cref{res:place}). All terms of the density are non-negative. So the block field and its large-field set together have a probability law, and one can ask how often a charge occurs. The hypothesis answers this question, and no other.

\begin{result}[Hypothesis]{($\mathrm H_{\rm G}$: how many charges there are) \HYP}\label{res:HG}
Let $\kappa>1$, and let $\mathrm H_{\rm UV}$ and $\mathrm H_{\rm W}$ hold, so that by \cref{res:HC} the light holonomy stays in its well, also when the other fields are held fixed. A cell is a cube in the three long directions, made of whole blocks and of side $b=S_0^{\,p}L$ up to rounding, with a fixed power $p\ge2$. It holds a single charge $\alpha_j$ if a region of charge $\alpha_j$ lies in it and no other charged region comes closer to the cell than $b$. Then, uniformly in $\Gamma$ and in all boxes that are large enough (how large may depend on $\Lambda L$), for every cell $c$, every $q\ne0$ in $\Qv$ and every $j$
\begin{equation}\label{eq:activities}
\begin{aligned}
{\rm Prob}\big[\text{a region of charge }q\text{ meets }c\,\big]\ &\le\ e^{-(1-o(1))\,A(q)},\\
{\rm Prob}\big[\,c\text{ holds a single charge }\alpha_j\,\big]\ &\ge\ e^{-(1+o(1))\,S_*[V_j]}.
\end{aligned}
\end{equation}
The $o(1)$ vanishes as $\Lambda L\to0$, uniformly in $q$. Here $e^{-A(q)}$ is the supremum of the densities that a region of charge $q$ can have, over all block fields and all $Z$. (The density of a region is the factor $e^{-S_*}$ of its small-field part, times the factor that $Z$ carries in it, as in part (b) of \cref{res:HUV}.) And $V_j$ is the smooth monopole with the charge $\alpha_j$ in infinite space, put on the block lattice by parallel transport along the links. In the first line regions of every shape count, also those with two eigenvalues of the holonomy close over a wide domain.
\end{result}

\noindent This is semiclassics for all charges at once, stated as a property of the measure. The second line says that there are enough charges that stand alone, with no other close by, and the gap asks no more of the count. The first says how rare the others are, and only the bounds from above need it. The hypothesis does not say what the most probable field costs (for this we have part (b) of $\mathrm H_{\rm UV}$ and \cref{res:latbound}), that the holonomy stays in its well (\cref{res:HC}), or that the charges screen ($\mathrm H_{\rm D}$). Two details have a reason. The boxes have to be large because a torus holds no total charge: a single charge needs a partner somewhere, and a box holds enough of them only when it has many more than $e^{S_0}$ cells. And the cells have to be long. On the scale $S_0^{\,p}L$ with $p\ge2$ the Coulomb force between two charges is weak, and the other forces do not reach from one such cell to the next. (The light holonomy, whose mass is of order $g/L$, carries there only a fraction of $e^{-S_0}$, and its cloud around a charge fits into a cell, \cref{res:fugacity}.) So we expect that a charge which is alone in its cell is free. The count alone does not show this, and it is a part of $\mathrm H_{\rm D}$ (\cref{sec:debye}).

\emph{Why should the most probable field decide?} For one region, a core with its collar, with the field outside held fixed, this is a count. The Haar measure has total mass one. So the integral of the density over the fields in the region is at most the largest density, times a factor of two for each block, for the choice of $Z$. And it is at least the density of the smooth monopole, times a power of $g$ for each link, because this is how far a link can move before the action changes by more than a number. (All terms of the density are non-negative, so none can cancel this one.) What one divides by, to get the activity of the region, is the weight of a Maxwell field with the same flux through the boundary. It obeys bounds of the same kind, because the charge of this field may be spread out, and then the field has almost no energy in the region. (For a monopole and an antimonopole in an otherwise empty box the count is a proof of the bound from below, \cref{res:pair}.) The region has of order $(w/L)^3(\ell_*m_W)^{-4}$ links. So all this changes the exponent by at most a constant times $(w/L)^3(\ell_*m_W)^{-4}\log\frac1g$. In the window \eqref{eq:stopscale} that is small compared with $S_0$, if $w/L$ grows slowly enough. The corrections $E$ of part (a) of $\mathrm H_{\rm UV}$ change it by less: by a small fraction of itself, and by an amount that is exponentially small in $1/\varrho$ for each point of the region (\cref{app:weights}).

\emph{What is more than a count?} The count gives the activity of one region, with the field outside held fixed, and not yet a probability. (For the bound from below the field outside has to leave room for a smooth monopole.) That the charges of the full theory obey the same bounds is more, and this is what $\mathrm H_{\rm G}$ assumes. (Nor does it follow from the weight of a pair, \cref{app:gas}.) The regions have to be separated from the field around them, and from each other. For this the expansion of $\mathrm H_{\rm W}$ has to be carried out with regions cut out of the abelian domain, and with bounds that do not depend on their number. And the sum over the shapes has to converge. A region grows by blocks of $Z$, by cubes with a strong field, and by places where the holonomy has left its well. Each of these is rare, by part (b) of \cref{res:HUV}, by its action, and by \cref{res:HC}. One has to show that it stays rare next to a core. And the count does not pay for everything. A rough block without charge has a collar too, and a power of $g$ for each link of the collar is far more than the factor $e^{-c\,\epsilon_*^2/g^2}$ with which the block pays. There only the expansion helps, which sees that the links of the collar fluctuate as in the vacuum.

\emph{And where the W bosons are light?} In the core of a monopole two eigenvalues of the holonomy meet, and a core is small. But they may also stay together over many lengths $L$, while every plaquette is small. Such a domain is a bubble of the wrong vacuum: for $SU(2)$ the holonomy in it is near $\pm1$, as in the theory with broken $\Zzero$. It is rare twice over. Its wall costs an action of order $r/g^2$ at least, for a bubble of radius $rL$ in a larger box, however thick one makes it. And for $\kappa>1$ every volume $L^3$ inside costs a number of order one, because the potential of the holonomy is lowest at the center-symmetric point. (On a thermal circle this second term has the opposite sign. There such bubbles grow until they fill the space, and $\Zzero$ is broken.) The cost of the wall is a theorem (\cref{app:stop}), and it is enough for all bubbles but the very wide ones. The cost of the interior is a one-loop statement, at a place where the W bosons are light and cannot be integrated out. We need less. For the gap wide bubbles only have to be rare, with a charge or without, and this is a part of what has to be shown for $\mathrm H_{\rm D}$. For the bounds from above one with a charge must not be more frequent than a monopole, and this is a part of $\mathrm H_{\rm G}$. Neither comes from a standard expansion. Reflection positivity takes the bubble out of the question: what counts is the mean of $P$ at a smaller $\kappa$ (\cref{app:stop}). For a strong deformation the answer follows from $\mathrm H_{\rm UV}$. For a fixed $\kappa$ it does not, because a bound that gives away a constant for each block is too coarse to see what keeps the center stable.

\paragraph{The monopole gas.} \emph{In words:} the charges screen, as in Debye's plasma. This is the hypothesis $\mathrm H_{\rm D}$ of \cref{sec:debye} (\cref{res:HD}). The picture behind it is Polyakov's. Integrate out everything but the photon and the charges. On cells of side $b$ we then expect, for an observable $O$ and for $O=1$,
\begin{equation}\label{eq:gasform}
Z\,\langle O\rangle\ =\ {\rm const}\cdot\sum_{\{(P_i,\rho_i)\}}\ \prod_iz(P_i,\rho_i)\int d\mu(F)\ \mathcal R(F)\,\mathcal O(F).
\end{equation}
The sum is over all families of sets $P_i$ of cells, no two of which touch, with charges $\rho_{i,c}\in\Qv$ in their cells. $F$ is a Maxwell field with these charges, and $d\mu(F)$ is its weight in \eqref{eq:maxwell}, with stiffness $K(1+o(1))$. The activity $z(P,\rho)\ge0$ is the weight of one set by itself: the integral of the density over the fields that have these charges there, divided by what the Maxwell field with the same charges already holds. For a single charge this is the fugacity, $e^{-S_0}$ with its corrections. In $\mathcal R$ are small neutral terms: what the W bosons and the light holonomy leave, the regions that carry no charge, the way in which the weight of a charge varies with the field around it, and what two sets do to each other beyond their Coulomb force. And $\mathcal O$ is the observable as the photon sees it.

We do not assume this formula, and nothing that follows rests on it. It is the picture behind $\mathrm H_{\rm D}$, and it is where a proof would begin. Two questions about it deserve an answer, because the first guess is wrong.

\emph{In which cells do the charges sit?} Where their flux comes out. For a few charges in small regions this is hardly a question. The Coulomb energy of a charge $q$ on the scale of a cell is of order $|q|^2/K_b$, which is small, and we put the charge into the cell of its region. For a crowd of charges it matters. Take a capacitor: two plates of many cells each, with opposite charges and a strong magnetic field between them. The charge of a plate cannot be put into one cell, where its Coulomb energy would be far too large. And it is not enough to leave every charge in its own cell. The gas does not know where in a cell a charge sits, so this moves the plates by a fraction of a cell, and in a strong field the energy then changes by much more than $S_0$. So the cells between the plates have to belong to the set as well. The capacitor is one set, with its field inside, and its charges add up to zero. In general a set contains every cell through which a strong flux runs. Between charges that are far apart the field is weak. There they are sets of their own, and these are the charges that screen. (Whatever the set is, there are charges in its cells that take up the flux through its boundary, \cref{res:place}(c).)

\emph{And a set whose charges add up to zero?} It need not contain a monopole. Take a rough block without charge that lies across the face between two cells. A flux runs through the two cells, typically of the size $f_0=2\pi\sqrt{K_b}$. The set takes it off the face between them, and books it as a charge in one cell and the opposite charge in the other. This is the noise of the photon field. Such sets are far more frequent than $e^{-S_0}$, and they do no harm, because they are dipoles. Only a total charge can screen. All the rest makes the dual photon a little stiffer, as the atoms do in a dielectric (\cref{res:slow}(a)).

\emph{How small do the neutral terms have to be?} For the screening the accuracy that one needs is modest, because neutral terms cannot give the photon a mass: small against $1/S_0$ is enough, and then \cref{res:neutral} carries them to the Debye length. Perturbation theory gives them a size of order $\lambda^2(m_Wb)^{-3}$ in a cell of side $b$, far below that (\cref{app:neutral}).

\emph{What is proved toward $\mathrm H_{\rm D}$?} The algebraic part of the screening is \cref{res:debyesteps}. The neutral half is \cref{res:neutral}, for terms that are smooth and small against $1/S_0$. The bounds from above are \cref{res:slow}, for every dilute gas without neutral terms, whatever the weights of its charges. And for the exact gas, on cells of our choice, everything is proved, for every $N$: the area law in \cref{res:arealaw}, and the decay of correlations in \cref{res:decay}. What is missing is the step from the exact gas to the gas in the four-dimensional theory. We come back to it at the end of \cref{sec:su2}.

\subsection{What follows}\label{sec:whatisproved}

In its precise form, the target is the following statement.

\begin{result}[Conjecture]{(Target) \CONJ}\label{res:target}
Let $\kappa>1$ and $\Lambda L$ small enough. As $\Gamma\to\infty$ at fixed $L$, $\kappa$ and $\Nbox$, and then $\Nbox\to\infty$, the lattice theory \eqref{eq:Z} has a unique infinite-volume limit, in which $\Zzero$ is unbroken, a mass gap $m(L)=m_1(1+o(1))$ with $m_1$ from \eqref{eq:debye} and $y$ from \eqref{eq:y}, and an area law for Wilson loops of nonzero $N$-ality, so that $\Zone$ is unbroken too, with string tensions $c\,K\,m_1\le T_\nu\le C\,K\,m_1$. In particular, as $\Lambda L\to0$,
\begin{equation}
m=\Lambda\,(\Lambda L)^{\frac56+o(1)},\qquad T_\nu=\Lambda^2\,(\Lambda L)^{-\frac16+o(1)}.
\end{equation}
\end{result}

\noindent The lower bound on the string tension has the strength of G\"opfert and Mack's theorem, and the two-sided asymptotics of the gap has the strength of their Theorem~4. The bounds from above need no screening, and without neutral terms they are a theorem (\cref{res:slow}). The one on the tension is what keeps it finite as $a\to0$. The halves from below of $\mathrm H_{\rm G}$ and $\mathrm H_{\rm D}$ give the area law and the gap, with $m\ge\Lambda\,(\Lambda L)^{\frac56+o(1)}$. The halves from above, with part (b) of $\mathrm H_{\rm UV}$ in its weak form, give an upper bound of the same form with a smaller power. The sharp form of (b) makes the two bounds meet. The prefactor is not among the things that the inputs give: for $m=m_1(1+o(1))$ the weight of a core must be known up to a factor that tends to one, and not only its exponent. The next section carries the argument through for $N=2$, the simplest case, given the inputs, from one end of \cref{fig:chain} to the other. The general case follows at its end.

\section{The case \texorpdfstring{$SU(2)$}{SU(2)}: how far the chain closes}\label{sec:su2}

For $SU(2)$ several of the links above become simpler, and it is worth pushing this case as far as it goes. Two simplifications do the work. The magnetic gas has a single species (\cref{res:debyesteps}(c)), so the screening theorem needed is the scalar one. And the holonomy is a single angle, $\Omega(\vx)\sim{\rm diag}(e^{i\vartheta(\vx)},e^{-i\vartheta(\vx)})$ with $\vartheta\in[0,\pi]$, so that the light holonomy is one real field.

\paragraph{The light holonomy, for $SU(2)$.} After the ultraviolet step, with the W bosons integrated out ($\mathrm H_{\rm W}$), the holonomy angle on a lattice of spacing $L$ is one real field with action
\begin{equation}\label{eq:su2holo}
S[\vartheta]=\sum_{\vx}\Big[\frac{2}{g^2}\,|\nabla\vartheta|^2+v(\vartheta)\Big]
\end{equation}
to leading order, in units where the lattice spacing is $L$. The first term is the kinetic term of \cref{sec:oneloop}, and $v=L^4\mathcal V_\kappa$ is the dimensionless potential of \cref{res:continuum}, the deformation included. For $\kappa>1$ it is minimized uniquely at $\vartheta=\pi/2$, the fixed point of $\Zzero$, which acts as $\vartheta\to\pi-\vartheta$, and $v''(\pi/2)=\frac43(\kappa-1)$ (\cref{res:window}(iii)). So this is a stiff field with a single well. By \cref{res:HC} it stays there: it fluctuates by about $g/4$ around $\pi/2$, and the probability of a large excursion is exponentially small in $1/g^2$. The theorem allows for what the rest of the theory does. The W bosons act on the holonomy through their $\vartheta$-dependent masses. At one loop this gives $v$ and a correction of order one to the stiffness $\frac2{g^2}$, and beyond one loop a correction of order $g^2$ to $v$. The monopoles act through their fugacity, $e^{-S_0(1+o(1))}$, which depends on $\vartheta$ too.

\newpage
\paragraph{The $SU(2)$ theorem.} Putting this together:

\begin{result}[Theorem]{(Main result for $SU(2)$, a conditional theorem) \tagbox{OliveGreen}{proved, given the inputs stated}}\label{res:su2main}
Let $N=2$, $\kappa>1$ and $\Lambda L$ small enough. Assume the four inputs: the ultraviolet step $\mathrm H_{\rm UV}$, with a stopping scale in the window \eqref{eq:stopscale} and with part (b) in its weak form, the W bosons $\mathrm H_{\rm W}$, the number of charges $\mathrm H_{\rm G}$, and their screening $\mathrm H_{\rm D}$. Let $\Gamma\to\infty$ at fixed $L$ and $\Nbox$, and then $\Nbox\to\infty$. (Here $1/\varrho$, $\varrho\Gamma$ and $\Nbox/\varrho$ are integers, the second of them odd and the last even.) Every limit point of the law of the block field $V$ is a probability law for a gauge field on the infinite block lattice, which has the spacing $\ell_*=\varrho L$ and $1/\varrho$ sites around the circle. It has the following properties. (i) It has a mass gap $m$. On the Hilbert space of \cref{res:existence}(iv) the translation by one block in a long direction, $\mathcal T$, leaves the vacuum alone invariant, and on the states orthogonal to the vacuum it has the norm $e^{-m\ell_*}<1$. (ii) Wilson loops in the fundamental representation, made of the links of $V$, obey an area law, so the one-form center symmetry $\Zone$ is unbroken. We call $T$ any limit of $-\log\langle W(C)\rangle$ divided by the area, for flat rectangles $C$ in the long directions, both of whose sides go to infinity. As $\Lambda L\to0$
\begin{equation}\label{eq:gapbounds}
\begin{aligned}
\Lambda\,(\Lambda L)^{\frac56+o(1)}\ &\le\ m\ \le\ \Lambda\,(\Lambda L)^{\frac{11}{6}c-1+o(1)},\\
\Lambda^2\,(\Lambda L)^{-\frac16+o(1)}\ &\le\ T\ \le\ \Lambda^2\,(\Lambda L)^{\frac{11}{6}c-2+o(1)},
\end{aligned}
\end{equation}
where $c\le1$ is the constant $c_{\rm s}$ in part (b) of $\mathrm H_{\rm UV}$. The gap, the area law and the two bounds on the left use $\mathrm H_{\rm G}$ and $\mathrm H_{\rm D}$ only from below, by the second line of \eqref{eq:activities} and by \eqref{eq:HDbelow}. The two bounds on the right use them only from above. (iii) If part (b) of $\mathrm H_{\rm UV}$ holds in its sharp form, then
\begin{equation}
m=\Lambda\,(\Lambda L)^{\frac56+o(1)},\qquad T=\Lambda^2\,(\Lambda L)^{-\frac16+o(1)}.
\end{equation}
So at fixed $L$, for $a\to0$ and then an infinite box, the gap and the string tension are both finite and nonzero: there is no G\"opfert--Mack obstruction.
\end{result}

\noindent Why the block field? Because its law is what $\mathrm H_{\rm UV}$ gives. The four-dimensional theory with all its fluctuations is behind this law, but what we observe of it are blocks. And why limit points? That they exist is \cref{res:existence}(iv). The theorem does not say that there is only one, or that the quotient in (ii) has a single limit. But the bounds are the same for all of them.

The $o(1)$ stands in the exponent: the power of $\Lambda L$ is controlled, and the prefactor is not. To leading order it stands for a number, powers of $\log\frac{1}{\Lambda L}$ and the factor $e^{-\delta S/2}$ (\cref{app:dual}), and the errors of the proof, of order $o(S_0)$, go into it as well. Both powers come from the $e^{-S_0/2}$ of the monopoles (\cref{sec:matching}). Read at $\Lambda L$ of order one, the two formulas of (iii) say $m\sim\Lambda$ and $T\sim\Lambda^2$, as one expects on $\R^4$. This is a remark, outside the range of the theorem.

\noindent\emph{Proof, given the inputs.} The first two inputs, together with \cref{res:HC}, put us on the ground on which the other two are stated. The density of the block field is a sum of non-negative terms, each with its large-field set. Outside the cores the W bosons are heavy, and the holonomy stays in its well. By $\mathrm H_{\rm G}$ a charge is then as frequent as its most probable field allows. What does this field cost?

\emph{How many charges are there at least?} For this we need one field. In the window the monopole of the block field is a small field, and part (a) of $\mathrm H_{\rm UV}$ gives its action, $S_*[V_j]=S_0(1+o(1))$ (\cref{app:weights}). So the first bound in \eqref{eq:twobounds} holds with $\zeta_-=e^{-S_0(1+o(1))}$.

\emph{And how many at most?} For this we need all fields. Take a region of charge $n\,\alpha_1$, $n\ne0$. By part (b) of $\mathrm H_{\rm UV}$ it pays with its classical action, and by \cref{res:latbound} this is at least $|n|\,S_0(1-o(1))$, when $\epsilon_0\to0$ and $w/L\to\infty$ slowly enough. Together this is \cref{res:pays}, and it says that $A(n\alpha_1)\ge c\,|n|\,S_0(1-o(1))$ with $c=c_{\rm s}$. It is so whatever the field is inside: a smooth core, a thin rod of large-field blocks, or anything else. Since $|n\alpha_1|^2=2n^2$, the sum over $n$ in \eqref{eq:twobounds} is at most $\zeta_+=e^{-c\,S_0(1-o(1))}$.

\emph{In units of $\Lambda$.} By asymptotic freedom, which is a part of $\mathrm H_{\rm UV}$, $S_0=\frac{11}{3}\log\frac{1}{\Lambda L}\,(1+o(1))$, and $K=g^2/(16\pi^2L)=1/(4LS_0)$. With $b=S_0^{\,p}L$ the two Debye masses of $\mathrm H_{\rm D}$ are $M_\mp=\frac4L\,S_0^{(1-3p)/2}\,\zeta_\mp^{1/2}$, that is,
\begin{equation}
\begin{aligned}
M_-\ &=\ \frac1L\,e^{-\frac{S_0}{2}(1+o(1))}\ =\ \Lambda\,(\Lambda L)^{\frac56+o(1)},\\
M_+\ &=\ \frac1L\,e^{-c\,\frac{S_0}{2}(1+o(1))}\ =\ \Lambda\,(\Lambda L)^{\frac{11}{6}c-1+o(1)},
\end{aligned}
\end{equation}
and $K=\Lambda\,(\Lambda L)^{-1+o(1)}$. It remains to go from the four inequalities of $\mathrm H_{\rm D}$ to the gap and to the tension. From now on we are in one limit point. By \cref{res:existence}(iv) it is reflection positive for the planes between blocks, and it has its Hilbert space, its vacuum, and the self-adjoint contraction $\mathcal T$. (We use only even powers of $\mathcal T$, because $\mathcal T$ itself need not be positive.)

\emph{The gap from below.} Let $F$ be a local function of the block links on one side of such a plane, with $\langle F\rangle=0$. It defines a state orthogonal to the vacuum, and for this state the spectral theorem gives a positive measure $\mu_F$ on $[-1,1]$ with
\begin{equation}
\int\lambda^{2j}\,d\mu_F(\lambda)\ =\ \langle F,\mathcal T^{\,2j}F\rangle\ \le\ C_F\,e^{-2j\,c_1M_-\ell_*}\qquad\text{for all }j .
\end{equation}
The equality is the definition of $\mathcal T$, and the inequality is the first one in \eqref{eq:HDbelow}, for $F$ and its mirror image. If $\mu_F$ had any weight at $|\lambda|>e^{-c_1M_-\ell_*}$, the left-hand side would exceed the right-hand side for large $j$. So it has none. The rate is the same for all $F$, and these states are dense in the space orthogonal to the vacuum. Hence $\mathcal T$ has at most the norm $e^{-c_1M_-\ell_*}$ there. This says that there is one vacuum only in this Hilbert space, and that $m\ge c_1M_-$.

\emph{The gap from above.} Here one observable is enough, as long as it sees the photon. Let $R=k\,\ell_*$ be the length in \eqref{eq:HDabove}, with $k$ even, and put the cube of $\mathfrak B$ into the $k$ layers of blocks next to the plane. The function $\mathfrak B$ is real, and the reflection moves it by $k$ layers. So its correlations at the distances $2R$ and $3R$ belong to $k$ and to $2k$ steps of $\mathcal T$, and with the measure $\mu$ of this state
\begin{equation}
\langle\mathfrak B\,\mathfrak B_{2R}\rangle=\int\lambda^k\,d\mu(\lambda)\,,\qquad\langle\mathfrak B\,\mathfrak B_{3R}\rangle=\int\lambda^{2k}\,d\mu(\lambda)\ \le\ e^{-mR}\int\lambda^k\,d\mu(\lambda)\,,
\end{equation}
because $k$ is even and $|\lambda|\le e^{-m\ell_*}$. By the first inequality in \eqref{eq:HDabove} this gives $e^{-mR}\ge c_2$. Hence $m\le\frac1R\log\frac1{c_2}$, and since $R\ge c_3/(2M_+)$ this is at most a constant times $M_+$. (We do not look at larger distances. $\mathrm H_{\rm D}$ says nothing about them from this side, and nothing more is needed.)

\emph{The tension.} The second inequalities in \eqref{eq:HDbelow} and \eqref{eq:HDabove} hold for every flat rectangle with sides of at least $R$, up to at most $C_g|C|$ in the exponent. When both sides go to infinity, the perimeter is small compared with the area. So $c_1KM_-\le T\le C_1KM_+$ for every limit $T$.

These are the bounds \eqref{eq:gapbounds}: the constants, and the powers of $S_0$, go into the $o(1)$ of the exponents. With the sharp form of (b) $c$ tends to one, the two sides meet, and this is (iii).\qedbox

\noindent Let us be plain about what kind of theorem this is. It is a conditional theorem, a reduction. The four inputs are mild in kind: each is a statement at weak coupling, and none of them would surprise a physicist. They are not mild in content. $\mathrm H_{\rm D}$ is the screening itself, and none of the four is small in labor. For most of what they ask a method is at hand that has to be carried further. One point needs a step of its own, the wide domains in which the W bosons are light, and we say below what it asks for. The analytic weight is carried by the inputs, by $\mathrm H_{\rm UV}$ in the ultraviolet and by $\mathrm H_{\rm G}$ and $\mathrm H_{\rm D}$ in the infrared, and this is why the proof is short.

\emph{What do the inputs leave to the proof?} The infrared inputs say that a magnetic charge is as frequent as its least action allows, and how the charges screen. They do not say how large this least action is, and this is what the proof supplies. However rough the field in a region is, its charge costs at least as much as the monopoles of which it is made (\cref{res:latbound}), and this carries over to the block field (\cref{res:pays}). The smooth monopole attains this bound to leading order, and on the blocks of the window it is a small field. So the number of charges is a power of $\Lambda L$, and here the $11/3$ of the four-dimensional theory enters. The holonomy stays in its well beyond one loop (\cref{res:HC}); without this the charges that we count would not be the monopoles of a center-symmetric vacuum. And the correlations of the block field determine the spectrum of its transfer operator, in every limit point. What the inputs do not leave to the proof is the screening. For the four-dimensional theory it is assumed, as the decay of correlations and the area law in \eqref{eq:HDbelow}, and so are the two bounds from above in \eqref{eq:HDabove}. That the exact gas screens, that neutral terms do not get in the way, and that few charges cannot screen fast, are theorems of this paper (\cref{res:decay,res:neutral,res:slow}), but they are steps toward $\mathrm H_{\rm D}$ and not steps of this proof. (And $\mathrm H_{\rm W}$ enters the proof only as a premise of $\mathrm H_{\rm G}$ and $\mathrm H_{\rm D}$. It is a step on the way there, and we list it because it can be proved by itself.)

\emph{What does the gap itself need?} Less than its size does. It needs enough charges, and for this one smooth field and part (a) of $\mathrm H_{\rm UV}$ are enough, and it needs their screening. (The premises of the other three hypotheses contain $\mathrm H_{\rm UV}$ as a whole. But for the halves from below we expect the first sentence of (b) to be enough, that large fields are rare.) That there are not many more charges is needed only for the bounds from above. There all fields enter, the rough ones and the wide domains too. \Cref{res:latbound} does the work that belongs to classical field theory, and the rest of (b) only has to say that the density in a region follows its classical action. In its weak form it does so up to a constant, and the exponent of the gap is known from above up to that constant; in its sharp form the exponent is the semiclassical one. For the gap itself a region that hides a charge need not cost as much as a monopole. It only must not disturb the screening, and this is a part of $\mathrm H_{\rm D}$. The last step of the proof uses even less than the inputs offer: two numbers, $\zeta_-$ and $\zeta_+$, the four inequalities of $\mathrm H_{\rm D}$ with them, the running of the coupling, and the reflection positivity of the block field. Whoever finds another way to count the charges can put it in the place of $\mathrm H_{\rm G}$.

The neutral corrections are far larger than $e^{-S_0}$, and they do not endanger the screening. \Cref{sec:debye} says why. They cannot give the dual photon a mass, the leading ones only change its stiffness, and the others are irrelevant in the sense of the renormalization group. None of this involves the size of $e^{-S_0}$, since only the stiffness is at stake, and a stiffness known up to a factor $1+O(\eta)$ is enough for the exponents in (i) and (ii). (At one loop the change is the replacement $g^2\to g_k^2(0)$ of \cref{app:running}. And for the tension from above it is not the size of the neutral terms that decides, \cref{sec:debye}.) The price is paid on the way: when one goes from the fields to the gas, the neutral terms have to come out as smooth functions of the field strength, small against $1/S_0$.

\paragraph{The general case.} For $SU(N)$ and $\kappa>1$ the same argument, word for word, gives the same statements, given the four hypotheses for this $N$, with an area law for every nonzero $N$-ality. The bound on the charged regions is \cref{res:pays}, for every $N$ and every charge. One of the hypotheses then asks for more: for $N\ge3$ the charges are vectors, and $\mathrm H_{\rm D}$ has to hold for them too. This is \cref{res:target}, but for the prefactor of the gap and for the uniqueness of the limit.

\paragraph{What stands in the way, item by item.} We close with a candid account of what keeps each remaining input from being a theorem, and what would close it. Except where $SU(2)$ is named, it holds for every $N$.
\begin{itemize}[leftmargin=*,itemsep=2pt]
\item \emph{The screening of monopoles by monopoles ($\mathrm H_{\rm D}$).} The obstruction is technical, not conceptual. There are two steps. The first brings the theory into the form of a gas, \eqref{eq:gasform}. The holonomy, which is light but massive, is integrated out around the one well in which it stays, the charged regions are separated from the field around them, and the neutral terms have to come out as smooth functions of the field strength, small against $1/S_0$, as \cref{res:neutral} asks. (Perturbation theory leaves several powers of $\lambda$ to spare.) The second step is the screening in this gas. The neutral corrections stay small on the way to the Debye length (\cref{res:neutral}), and so does the dependence of the weight of a core on the field around it, which is neutral too. For the exact gas, on cells that hold many monopoles, the expansion is written out for every $N$ (\cref{app:decay}). For the gas of the four-dimensional theory three things remain. The first is the expansion itself, for cores that are extended objects with weights known only between two bounds and, for $N\ge3$, with vector charges. We expect it to use only that these weights are non-negative, local and small, and that a single monopole, as a set of its own, can be put into any cell. The gas arrives on small cells. If one gets from there to cells that hold many monopoles, the short expansion of \cref{app:decay} takes over: it asks only that the weight of a cell is close to a sum of Gaussians, and it works with absolute values. The second is a thin tube around a Wilson loop, in which the field of the loop is too strong for \cref{res:neutral}. The third is the limit of infinite volume. (For the exact gas the area law and this limit need no expansion, \cref{res:arealaw,res:monotone}. But the inequality behind them asks for weights of a special form, and the corrections do not have it.) The bounds from above need no screening. But they are proved only without neutral terms (\cref{res:slow}). For the gap one has to show that these terms average out over a large cube, as the magnetic field does, and for the tension that they do not confine a loop by themselves (\cref{sec:debye}). What would close this item: the step from the small cells to the large ones, for weights of this kind and also in the presence of a Wilson loop, with the dependence of the constants on $N$ kept explicit.
\item \emph{The density of a charged region.} From below it is that of the small-field configurations near the monopole, which part (a) of $\mathrm H_{\rm UV}$ gives when the flow stops in the window \eqref{eq:stopscale}. From above it has two halves. The classical one is done: \cref{res:latbound} says what a region of given charge costs at least, for every $N$, every charge and every field in it. What remains is that the density in a large-field region follows that classical action, which is the second half of part (b) of $\mathrm H_{\rm UV}$. The proof uses it only for the bounds from above. They need it up to a constant, the weak form, and their exact powers of $\Lambda L$ need the sharp form, with a constant that tends to one. For four dimensions we have found neither stated in the literature, but both are close to it, because Ba\l aban's bounds keep the classical action in the exponent until they trade it for small factors (\cref{app:rod}). What has to be shown is that such bounds hold on a torus with one short side, and that a small fraction of the action pays for everything that the expansion loses in a large-field region.
\item \emph{The W bosons ($\mathrm H_{\rm W}$).} That the W bosons are heavy in an abelian region, and that in an abelian background their propagator decays at a comparable rate, is proved, uniformly in the lattice spacing (\cref{res:Wgap,res:Wprop}). What is left is to divide a block field into such a background and a W field, and then an expansion of a standard kind, for a massive and weakly coupled field in this background with the deformation present. Neither is carried out here. The expansion has to leave a short-range action for the light holonomy, and for such an action center stability is a theorem (\cref{res:HC}).
\item \emph{The number of charges ($\mathrm H_{\rm G}$).} That every field has its regions, and every region its charge, is a lemma (\cref{res:place}). For a single region the exponent is a count (\cref{sec:hypotheses}). What would close the item is an expansion around regions that are cut out of the abelian domain, with bounds that do not depend on their number and their shapes, and a convergent sum over the shapes. We expect a cluster expansion of a standard kind, but for one point. Two eigenvalues of the holonomy may stay close over a wide domain, and there the W bosons are light. The classical cost of such a domain controls it up to a width that grows at weak coupling (\cref{app:stop}). Beyond that one has to know that its fluctuations do not win. For the gap it is enough that such domains are rare, and by \eqref{eq:bubble} this is a question about one number, the mean of $P$ at a smaller $\kappa$, the slope of a free energy. One has to know how the law of the holonomy changes with $\kappa$, with an error that is small for each volume $L^3$, and $\mathrm H_{\rm UV}$ gives the density with errors that are small for each block only. This is a weak form of center stability for the full theory, light W bosons included, and it is a step of its own. For the bounds from above a domain with a charge must not be more frequent than a monopole, and for a fixed $\kappa$ this leaves a range of sizes open even if the number is known (\cref{app:stop}).
\item \emph{The ultraviolet input ($\mathrm H_{\rm UV}$).} The whole step lies at weak coupling, $\lambda(NL)\ll1$, and to every order in perturbation theory it gives the abelian theory we use (\cref{res:allorders}); what is needed is the non-perturbative bound beyond all orders. For part (a), and for the rarity of large fields in part (b), the technique exists, and the 2026 constructions report it carried through for pure Yang--Mills theory. As far as we can tell, three things have to be added. The first is the torus with one short side, of $1/\varrho$ blocks, where the torus of~\cite{YMOverview2026} has equal sides. The second is the holonomy around that side, and it is a smaller point than it may seem. The conditions that define a small field are conditions on plaquettes, which do not see the holonomy, and the gauges of the expansion are chosen in cubes that do not reach around the circle (\cref{sec:hypotheses}). What sees the holonomy are the terms of the expansion whose support wraps the circle, and these are exponentially small in $1/\varrho$. The third is the statement itself, as a theorem about the density of the block field at the last scale, which a construction carries as its induction hypothesis and need not export. Nothing has to be added for the deformation, which by \eqref{eq:wilsonian} enters only after the last step, as long as the density is that of the block field itself (\cref{app:weights} says where this needs care). That the classical action stays in (b) is the subject of the second item. We have compared \cref{res:HUV} with the statements in Ba\l aban's papers, with the account of the method in~\cite{Dimock2013b} and with the overview~\cite{YMOverview2026}, as described in \cref{app:weights}, and not with the formal proof.
\end{itemize}
\section{Conclusions and prospects}\label{sec:conclusions}

Can the constructive program be carried to the mass gap problem in a thermodynamic limit? Our answer is yes, on a small circle with a stable center. Three directions are infinite there, and nothing between the lattice spacing and the gap is at strong coupling. For $SU(2)$ the mass gap and the area law then follow from four explicit inputs, all at weak coupling (\cref{res:su2main}). This is a list that one can work on: each item is a definite problem for the methods of constructive field theory, although none of them is a small one. For $\R^4$ no such list is at hand, because the coupling becomes strong before the gap appears. The main conclusions are:
\begin{itemize}[leftmargin=*,itemsep=3pt,beginpenalty=10000]
\item \emph{One theory on $\R^4$, two extensions to $\R^3\times S^1$.} Thermal and deformed Yang--Mills theory have the same local action, the same $b_0=\frac{11}{3}N$ and the same limit $\R^4$. At finite $L$ they differ, and on a small circle their symmetry properties are opposite: the zero-form center symmetry is broken in the first and, at one loop, unbroken in the second, which is the one that can be solved there. We describe it by a \emph{quantum} deformation (static adjoint defects are another description, \cref{app:defects}): a term of order $\hbar^0$, where the action is of order $1/\hbar$, and a local potential in the three-dimensional description. The classical theory is unchanged, and the measure is positive at every lattice spacing. The deformation is the one-loop potential of the gluons with the opposite sign, times $\kappa$. So for $\kappa>1$ the center-symmetric holonomy is, at one loop, the only minimum, for every $N$ and uniformly as $a\to0$. In 't~Hooft's limit, given factorization and an unbroken zero-form center symmetry, the deformation drops out of the loop equations~\cite{UY2008}, and these are the loop equations of Yang--Mills theory on $\Z^4$.
\item \emph{The center symmetry has two parts, and they do different work.} Both are exact at every lattice spacing. The zero-form part $\Zzero$ belongs to the circle. In the theory that we study it is unbroken, and since it permutes the $N$ kinds of monopoles, the Kaluza--Klein monopole is exactly as good as the other $N-1$ (\cref{res:affine}). The one-form part $\Zone$ belongs to the three long directions. That it is unbroken is what the area law says, and this is the work of the monopoles.
\item \emph{The weight of a monopole is $\propto\Lambda^{11/3}$.} On a fine lattice the monopole-instanton is a smooth field, and a renormalization group can expand around it block by block. At one loop each of the $N$ monopole-instantons, the Kaluza--Klein one included, has fugacity $\propto\Lambda^{11/3}$. The $\frac{11}{3}$ is $4-\frac13$: four from the zero modes, $-\frac13$ from the orbital determinant, and nothing from the spin part. That the spin part drops out is 't~Hooft's relation, proved here rather than assumed. And no field does better. A magnetic charge costs at least as much as the cheapest set of monopoles and antimonopoles that has it. This holds for every smooth field, static or not (\cref{res:magbound}), and on the lattice for every field inside a smooth collar, up to corrections that vanish as $a\to0$ and as the collar becomes wide (\cref{res:latbound}).
\item \emph{The exact gas confines and screens, for every $N$.} At the matching scale $NL$ the theory is Maxwell theory with these monopoles inserted, exactly a positive Coulomb gas and exactly a lattice affine Toda theory. Wilson loops of every weight $\nu\ne0$ obey an area law, and the string tension is the classical tension of the kink, up to a factor that tends to one (\cref{res:arealaw}). The proof needs no cluster expansion. It rests on an inequality, that more monopoles can only mean more confinement. The decay of correlations does need an expansion, but on cells that hold many monopoles a short one is enough: the gap is the Debye mass, again up to a factor that tends to one (\cref{res:decay}). Neither theorem covers the neutral corrections that four dimensions add, or monopoles whose weights are known only between two bounds. And the second does not cover the small cells on which the gas arrives. There the decay of correlations is known for $N=2$, and for $N\ge3$ it is open.
\item \emph{For $SU(2)$ the four-dimensional theory is reduced to four stated inputs.} For $\kappa>1$ the mass gap and the area law follow from the ultraviolet step, the integration over the W bosons, the number of magnetic charges, and their screening (\cref{res:su2main}). Two things are not among the inputs, because they are theorems for every $N$. A magnetic charge costs at least as much as its monopoles, whatever the field does in its core (\cref{res:latbound}). The bounds from above rest on this, and so do the exact powers of $\Lambda L$. And with a short-range action, which the W bosons should leave behind, the light holonomy stays near the center-symmetric point beyond one loop (\cref{res:HC}). Two more theorems are steps toward the screening in the four-dimensional theory. Of the neutral corrections it is enough to know, on the way to the Debye length, that they are smooth, and small against $1/S_0$, whatever their size compared with $e^{-S_0}$ (\cref{res:neutral}). And few charges cannot screen fast: in a gas without neutral terms the density of the free charges alone bounds the gap and the string tension from above (\cref{res:slow}).
\item \emph{The gap and the string tension are functions of $L$.} The abelian theory starts at a fixed matching scale. The obstruction of G\"opfert and Mack, that no continuum limit of compact QED$_3$ keeps both the gap and the string tension finite and nonzero, therefore does not arise. In the semiclassical regime both are finite and nonzero, $m\propto\Lambda\,(\Lambda L)^{5/6}$ and $T\propto\Lambda^2\,(\Lambda L)^{-1/6}$, up to factors that vary more slowly than any power. The ratios of the masses to each other, and of the tensions to each other, are pure numbers fixed by the affine root system.
\end{itemize}

\paragraph{What replaces the gluons?} Asymptotic freedom tells us which fields describe short distances. It does not tell us which fields describe long ones. The constructions of 2026 control Yang--Mills theory on $\R^4$ from the lattice spacing up to a fixed scale $\ell_*\ll\Lambda^{-1}$, with a coupling that is small at every step~\cite{YMWG2026,YMOverview2026}. For mathematics this is a landmark, and for physics it confirms the picture of asymptotic freedom at $|x|\Lambda\ll1$. The mass gap, the string tension and the dependence on $\theta$ live at $|x|\Lambda\gtrsim1$, and existence does not decide between a gap and its absence. Continued to these distances, the one-loop coupling diverges at $\Lambda^{-1}$, and beyond it $1/g^2$ is negative (the dashed curve of \cref{fig:twocircles}c). Nobody reads this as a property of the theory. It says that other fields take over. In $\mathcal N=2$ supersymmetric Yang--Mills theory we know which. Seiberg and Witten found the answer~\cite{SW1994}, and it was later derived from the sum over instantons~\cite{Nekrasov2003,NakajimaYoshioka2005,NekrasovOkounkov2006}: where the one-loop formula for the photon fails, the light fields are the monopole and the dual photon, and a vacuum that looked strongly coupled is a weakly coupled theory of monopoles. The small circle gives an answer of the same kind, without supersymmetry and at weak coupling throughout. With $\Zzero$ unbroken the running stops at $m_W$, where the coupling is still small (the solid curve). Beyond this scale the light fields are the dual photons, and what they feel is the dilute gas of monopole-instantons. The construction at short distances is needed only from $a$ to the scale of the circle (\cref{res:HUV}), and the distances at which the gap lives are within the reach of rigorous control. This is the sense in which the small circle is a laboratory for the second meaning of ``non-perturbative'' (\cref{sec:constructive}). One correlator shows all of it, \eqref{eq:regimes}: gluons, then photons, then a gas of monopoles, each at the distances at which they are the right fields. Resurgence tells us how to divide the integral, and constructive field theory bounds the parts.

\begin{figure}[!t]
\centering
\includegraphics[width=0.92\textwidth]{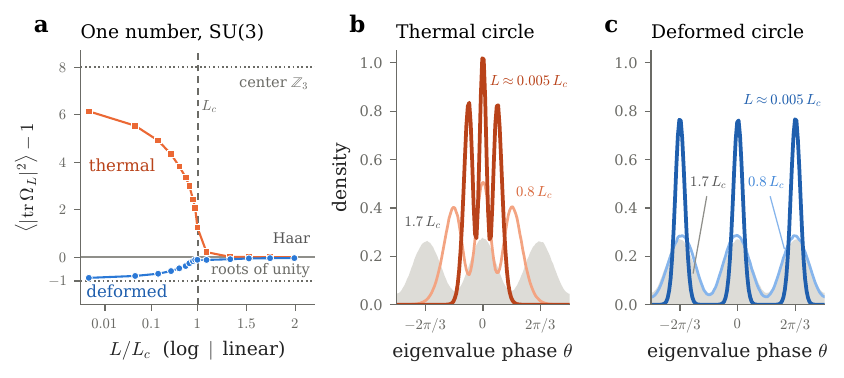}
\caption{The two extensions side by side: the eigenvalues of the holonomy for $SU(3)$, on a lattice $8^3\times4$. Orange, thermal Yang--Mills theory; blue, deformed Yang--Mills theory in the short form of \cref{sec:lattice}, $0.2\,|\tr\Omega|^2$ for every Polyakov loop ($\kappa\approx63$). $\Omega_L$ is the loop after a gradient flow~\cite{Luscher2010} in the three long directions only, up to $\sqrt{8t}=L/2$. (a)~The number $\langle|\tr\Omega_L|^2\rangle-1$ against the length $L=4a$ of the circle, in units of the length $L_c$ at which the thermal theory deconfines~\cite{CellaCurciVicereVigna1994,BlumEtAl1995,NeccoSommer2002}. (b),~(c)~The density of the phases of the eigenvalues at three lengths, darker for a shorter circle, in (b) with all configurations turned into one center sector. On the longest circle (gray) it is that of Haar measure, to within $0.02$. The takeaway: on a large circle both start from Haar measure. As it shrinks, the thermal eigenvalues clump around one element of the center, with a jump at $L_c$, while ours make a comb, with its teeth at the cube roots of unity and the center symmetry unbroken.}
\label{fig:holonomy}
\end{figure}

\paragraph{Continuity, and what changes.} At finite $N$ and $L\Lambda\sim1$ we have a conjecture and not a result: for $\kappa$ large enough no phase transition separates the small circle from $\R^4$ (\cref{res:continuity}). No order parameter distinguishes the two. On every circle the zero-form part is unbroken, $\langle\tr\Omega^k\rangle=0$ for every $k\not\equiv0$ mod $N$, and so is the one-form part, with an area law in the long directions. What changes is the spread of the eigenvalues of $\Omega$, from narrow peaks at spacing $2\pi/N$ to the broad distribution of Haar measure (\cref{fig:holonomy}). The two distributions were set apart before in lattice studies of theories with adjoint fermions~\cite{CossuDElia2009,CossuHHN2014,BPU2018}. What carries the charge of $\Zzero$ changes too: on a small circle it is a light dual photon, and on a large one a string that winds the circle, with an energy of about $TL$. The conjecture is that the passage is smooth, and with supersymmetry there is an example. In the $\mathcal N=2$ theory with a mass term that breaks it to $\mathcal N=1$, confinement by magnetic bions on a small circle and confinement by monopole condensation on a large one are continuously connected~\cite{PoppitzUnsal2011}. In $\mathcal N=1$ super Yang--Mills theory with periodic gluinos simulations point the same way: for the lightest gluinos no transition is seen between the large circle and the small one~\cite{BPU2018,BergnerPiemonte2014}. On the lattice the conjecture can be stated precisely, as the absence of a phase transition in the plane of $g^2$ and $\Gamma$ at fixed $\kappa>\kappa_*(N)$. It then connects the semiclassical corner to the regime of strong bare coupling, where both parts of the center symmetry are unbroken with or without the deformation.

\paragraph{Abelian confinement.} We name confinement after the dynamics, and not after the gauge group of the microscopic theory. On a small circle there is a wide range of distances, from $m_W^{-1}$ to $m_1^{-1}$, in which the light fields are $N-1$ photons, and the linear potential sets in only beyond it. This is abelian confinement in the sense of Shifman and the author~\cite{ShifmanUnsal2008}. As far as we know, so is every other case in the continuum, in three or four dimensions, that can be followed within the gauge theory itself.\footnote{Gauge theories with a gravity dual confine without an abelian stage~\cite{PolchinskiStrassler2000,KlebanovStrassler2000}. There the area law is read off from strings in the dual geometry, at strong 't~Hooft coupling. This uses gauge/gravity duality, itself a conjecture~\cite{Maldacena1998}.} In the Georgi--Glashow model~\cite{Polyakov1977} and in softly broken Seiberg--Witten theory~\cite{SW1994,DouglasShenker1995} the dynamics reduces the gauge group to its maximal torus too, and monopoles confine. In the second of these, confinement stands on a similar footing to ours. Both are controlled by a small parameter, the mass of the adjoint multiplet in units of $\Lambda$ there and $NL\Lambda$ here, and neither is exact. (What is exact there is the low-energy theory on the Coulomb branch, before the mass is turned on.) That theory lives on $\R^4$, but it needs supersymmetry. Ours needs no supersymmetry, but a small circle and the deformation. And in that theory the photons are massless until the mass term makes the monopoles condense, while here confinement is present from the start, because the vacuum is a plasma of monopoles.

On $\R^2\times T^2$ with 't~Hooft flux the reduction goes one step further, from $U(1)^{N-1}$ to $\Z_N$~\cite{TanizakiUnsal2022,GuvendikSchaeferUnsal2024}. The theory that remains is a topological $BF$ theory in two dimensions with vortex operators added, and the center vortices confine~\cite{NSU2024}. (For $SU(2)$, with a fixed number of lattice sites around the torus and at small bare coupling, a gap and an area law in the plane have recently been proved~\cite{Misumi2026}.) In three dimensions the same approach shows that vortices and monopoles are not rivals: the vortices proliferate first, this sets the monopoles free, and the monopoles confine~\cite{NSU2024}. The lattice theory at strong coupling confines with no such reduction~\cite{Wilson1974}, but far from the continuum. A controlled mechanism for non-abelian confinement, with $\Lambda$ as the only scale, is not known. Abelian and non-abelian confinement are regimes and not phases: no order parameter is known to tell them apart, and by \cref{res:continuity} the first goes over smoothly into the second as the circle grows.

\paragraph{One number for the passage.} There is no order parameter, but a number can follow the passage from the one regime to the other: the average of the adjoint character of the holonomy at the scale of the circle,
\begin{equation}
\langle\chi_\adj(\Omega_L)\rangle=\langle|\tr\Omega_L|^2\rangle-1 .
\end{equation}
It is $-1$ when the eigenvalues sit at the $N$-th roots of unity, $0$ when they are spread as for Haar measure, and $N^2-1$ at an element of the center. (The $1$ is the singlet in $N\otimes\bar N$. The fundamental loop vanishes in the first two cases.) On a thermal circle the number is $e^{-LF_\adj}$, with $F_\adj$ the free energy of a static charge in the adjoint representation, and it is never negative. This is a theorem, at every coupling and in both phases, and it holds for the loop at the scale $L$ too if the links are smoothed in the three long directions only.\footnote{Let the number of sites around the circle be even, and cut the circle in two opposite slices. Smoothed in the long directions only, the links between two neighboring slices depend on nothing outside them. So the loop is $\Omega_L=WW'^{\dagger}$, where $W$ and $W'$ are functions of the links on the two sides of the cut and mirror images of each other, and in every representation $R$ its character is $\sum_{j,j'}R(W)_{jj'}\,\overline{R(W')_{jj'}}$. With the links in the two slices held fixed, Wilson's weight is a product of two mirror images as well, so that the average of each term is the integral of an absolute square. For the Polyakov loop itself the positive transfer matrix gives the same for every number of sites~\cite{Luscher1977}. The deformation joins the two sides of the cut, and with it the argument fails, as it must.} So a value near $-1$ is possible only on a circle that is not thermal. On the small circle of our theory the Gaussian fluctuations of the holonomy give
\begin{equation}
\langle\chi_\adj(\Omega_L)\rangle=-1+\frac{\lambda}{4\pi^{3/2}\varrho}-\frac{\lambda}{8\pi}\,m_{\phi,1}L+O(\lambda^2) .
\end{equation}
The first correction depends on how the loop is smoothed. The second does not; it carries the deformation, through the mass \eqref{eq:mphi} of the holonomy, and is of order $\lambda^{3/2}$. On a large circle we expect Haar measure, up to a small imprint of the deformation. One eigenvalue phase $\theta$ has the density $\frac1{2\pi}\big(1+(-1)^{N+1}\frac2N\cos N\theta\big)$. The ripple comes from $\det\Omega=1$, and its $N$ maxima are the phases of $\Omega_0$, where the eigenvalues sit on a small circle. So nothing has to move.

\Cref{fig:holonomy} compares the two extensions for $SU(3)$, in a small simulation. On a large circle they look alike. (Above $L_c$ this lattice is coarse, $a>L_c/4$: there we compare two lattice theories.) As the circle shrinks, the peaks of ours get sharper, the density keeps its period $2\pi/N$, which is the unbroken $\Zzero$, and the number falls without a jump: it is about $-0.15$ at $L_c$, $-\frac12$ at $0.4\,L_c$ and $-0.87$ on our smallest circle. On the thermal circle the period is lost at $L_c$. The number jumps, and climbs to $6.1$ on its way to $N^2-1=8$: the eigenvalues come as close as their repulsion allows. So the two extensions part at $L_c$, and the abelian regime of ours ends somewhat below. On larger circles its holonomy looks like a random element of $SU(3)$: a hint for the strongly coupled side.

For larger $N$ the contrast grows like $N^2$, and two lengths come apart. At leading order our number sees only the mode of $\Z_N$ momentum one, whose coupling stops running at the scale of the circle (\cref{sec:larger}). So we expect it to change at $L\Lambda\sim1$, near $L_c$, for every $N$, if the deformation is strong enough. (For $SU(2)$, with $L_c$ from~\cite{FingbergHellerKarsch1993}, it passes $-\frac12$ at $0.6\,L_c$: with one trace the same $\kappa$ gives this mode twice the mass squared, \cref{app:oneloop}. With twice the deformation so does $SU(3)$.) The abelian regime ends on a smaller circle, at $NL\Lambda\sim1$, when a W boson sees eigenvalues as broad as their spacing $2\pi/N$.

Is the passage smooth? One small lattice cannot tell. So we have compared $8^3$, $12^3$ and $16^3$ sites in the long directions, on six circles from $1.1L_c$ to $0.55L_c$. The symmetry $\Zzero$ is unbroken on all of them: from $8^3$ to $16^3$ the mean square of the volume average of $\tr\Omega_L$ falls by a factor of $4$ to $9$, and $1/V$ by $8$. What is left to look for is a transition of first order, or the critical end point of a line of them, and at both the susceptibility $V\big(\langle X^2\rangle-\langle X\rangle^2\big)$ of the volume average $X$ of $|\tr\Omega_L|^2$ grows with $V$. Here its maximum goes down, from $29(5)$ to $18(3)$ and $14(2)$, and for $SU(2)$ from $20(1)$ to $14(1)$. So at these sizes \cref{res:continuity} passes a direct test. (One strong deformation, four sites around the circle, long directions of up to $4L$: a test and not a proof.)

None of these diagnostics is new. For $SU(3)$ with periodic adjoint fermions the eigenvalues were found spread as for Haar measure in the confined phase, and near the cube roots of unity on a small circle~\cite{CossuHHN2014}. In $\mathcal N=1$ super Yang--Mills theory the adjoint loop is negative on a small circle with periodic gluinos and positive on the thermal one~\cite{BPU2018}. In the deformed $SU(3)$ theory $\langle|\tr\Omega|^2\rangle$ was found to be about $0.5$, not $1$ as for Haar measure, and this was read as a possible sign that the confined phases with and without the deformation differ in their dynamics~\cite{BonatiCardinaliDElia2018}. We add the bound for the smoothed loop, and the way from one to the other.

\begin{figure}[!t]
\centering
\includegraphics[width=0.7\textwidth]{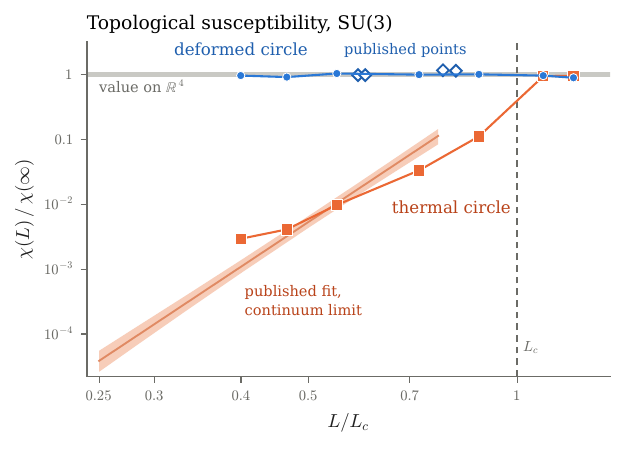}
\caption{The topological susceptibility $\chi=\langle Q^2\rangle/V$ for $SU(3)$, in units of its value on $\R^4$, that is, at zero temperature. Orange squares, the thermal circle; blue circles, the deformed one, with the deformation of \cref{fig:holonomy}; both on a lattice $24^3\times4$, with $Q$ measured after a gradient flow~\cite{Luscher2010} up to $\sqrt{8t}=L$. Every point is divided by the value on a lattice of $12^4$ or $16^4$ sites with the same spacing, measured in the same way, so that most of the effect of the spacing drops out. The errors are no larger than the symbols. Open diamonds, the deformed theory on finer lattices, read off a figure of~\cite{BonatiCardinaliDElia2018}. Band, the thermal theory: a published fit to lattice data, extrapolated to the continuum~\cite{BorsanyiEtAl2016}, in units taken from~\cite{CeEtAl2015,FrancisEtAl2015}. (Our thermal points lie below the band near $L_c$ and above it at $0.4\,L_c$. The circle has only four sites, and an instanton that fits into it is not much larger than a lattice spacing.) The takeaway: the thermal circle loses its topology at $L_c$, and the deformed one keeps it.}
\label{fig:topology}
\end{figure}

\paragraph{Where does the topological charge go?} A second number sets the two circles apart: the topological susceptibility $\chi=\langle Q^2\rangle/V$, the response of the vacuum energy to $\theta$. \Cref{fig:topology} shows it for $SU(3)$, in units of its value on $\R^4$. On the thermal circle it collapses at $L_c$: at $0.9\,L_c$ about a tenth of it is left, and below $0.5\,L_c$ less than one per cent. On the deformed circle nothing happens at $L_c$. From $1.2\,L_c$ down to $0.4\,L_c$ it stays at its value on $\R^4$, with errors of six to eleven per cent. The same was found before, for $SU(3)$ and $SU(4)$, on circles down to about $0.6\,L_c$~\cite{BonatiCardinaliDElia2018,BonatiCDM2019}. This is what \cref{res:continuity} expects: a transition on one circle only.

On a small circle we know the reason. It is the price of a unit of charge. With $\Zzero$ broken the charge comes in whole instantons, of action $8\pi^2/g^2$, and the large ones are screened away~\cite{GPY1981}. With $\Zzero$ unbroken an instanton comes apart into its $N$ monopole-instantons, each with the charge $\frac1N$ and the action $8\pi^2/(g^2N)$. For $NL\Lambda\ll1$ this gives the leading powers
\begin{equation}
\chi\propto\Lambda^4\,(\Lambda L)^{\frac{11}3N-4}\quad\text{(thermal)},\qquad\qquad\chi\propto\Lambda^4\,(\Lambda L)^{-\frac13}\quad\text{(deformed)},
\end{equation}
up to logarithms. For $SU(3)$ the first is $L^7$. The second is the same for every $N$, and so small that $\chi$ hardly depends on $L$. The figure does not test these powers: $NL\Lambda$ is of order one there, where corrections can change them. (On the thermal circle the published fit gives the power $7.1(4)(2)$, but with an amplitude about ten times that of the dilute gas~\cite{BorsanyiEtAl2016}.)

The fourth cumulant sees the unit of charge itself: in a dilute gas of charges $\pm1/N$ the ratio $\langle Q^4\rangle_c/\langle Q^2\rangle$ is $1/N^2$, whatever the density, and for whole instantons it is one. On $\R^4$ the lattice finds $2.3(1)/N^2$ for $N=3,4$ and $6$ ($b_2=-0.193(10)/N^2$ in~\cite{BonannoBonatiDElia2021}), and on the deformed circle the same within errors~\cite{BonatiCardinaliDElia2018,BonatiCDM2019}. So the monopoles give the right order of magnitude, and more cannot be expected on these circles, which are still too large for a dilute gas.

\paragraph{Two predictions for the lattice.} The first is the dual photon. We know of no lattice measurement of it. It is created by a Polyakov loop with a plaquette of the long directions stitched in (\cref{fig:glueball}a). With time along $x_3$, the operator $\tr(\Omega^kF_{12})$, summed over the plane of $x_1$ and $x_2$, creates the photon of $\Z_N$ momentum $k$ at rest, and its correlator decays as $e^{-m_kt}$. The predictions are the ratios $m_k/m_1=\sin(\pi k/N)/\sin(\pi/N)$ and the growth $m_k\propto\Lambda\,(\Lambda L)^{5/6}$ of \eqref{eq:mL}. The correlators of bare Polyakov loops, which have been measured~\cite{AthenodorouCardinaliDElia2021}, are in another channel. At $\theta=0$ the dual photon is a pseudoscalar: the reflection of a long direction exchanges monopoles and antimonopoles and takes $\sigma$ to $-\sigma$, while $\tr\Omega^k$ is even. On a large circle the lightest state with center charge is the ground state of a wound string, which is even too. So the lowest odd and even levels of a given charge cross as $L$ grows, without a transition.

The second is the power $-\frac13$ of the topological susceptibility in the deformed theory. For $SU(3)$ a test takes circles of about $L_c/10$, where $NL\Lambda$ is small: a natural project for a lattice group.

\paragraph{Prospects.} Three steps come next. The first is the screening hypothesis $\mathrm H_{\rm D}$, for $N=2$ to begin with. Its heart is a scalar Coulomb gas in the Debye--H\"uckel regime, with weights that are known only between two bounds. Its neutral half is done: small neutral terms stay small up to the Debye length (\cref{res:neutral}). For the gas without corrections more is done: the bounds from above, which need no screening (\cref{res:slow}), and, on cells that hold many monopoles, the area law and the decay of correlations (\cref{res:arealaw,res:decay}). How much of these three short proofs survives the corrections is a question worth asking. What is left is self-contained, it is where the exponent lives, and a mathematician can take it up without trusting any of the physics. The second is the way from the fields to this gas, and with it $\mathrm H_{\rm G}$, the number of its charges. For a single monopole in a given field it is a count. For all of them it is a cluster expansion around cores, with one hard point, the wide domains in which the W bosons are light. The third is the ultraviolet step, where we expect the split into abelian and core regions, rather than into small and large fields, to be the right organizing principle. Its new ingredient is a bound on large fields that keeps their classical action (\cref{sec:status}). What this gives for a magnetic charge is proved (\cref{res:latbound,res:pays}), and Ba\l aban's own bounds suggest how to prove the bound itself (\cref{app:rod}).

\paragraph{Theories that need no deformation.} In some theories the matter itself does the work of the deformation. In QCD with several light adjoint fermions, periodic around the circle, the fermions keep $\Zzero$ unbroken at one loop~\cite{KUY2007,Unsal2007}. In $\mathcal N=1$ super Yang--Mills theory the one-loop potential of the holonomy vanishes, and neutral bions do the work non-perturbatively~\cite{PoppitzUnsal2011,PSU2012}. When the fermions are massless, the monopoles have fermion zero modes, and the gap comes from magnetic bions~\cite{Unsal2007,Unsal2009bion}. (For the $\mathcal N=1$ theory on $\R^4$ itself, a conditional argument for the gap now starts from the chiral ring~\cite{Xu2026}. It assumes the continuum theory, with certain local operator identities and short-distance bounds.) Our lower bound on the classical action is a statement about the gauge field alone, so it applies to these theories as it stands. A magnetic bion costs at least $2S_0$ in the continuum (\cref{res:magbound}). On the lattice the same holds, up to corrections that vanish as $a\to0$ and as the collar becomes wide (\cref{res:latbound}). What is new is the fermions: their zero modes, their lattice formulation, and the sign of their Pfaffian. We will return to these theories in a separate paper.

\paragraph{Toward $\R^4$.} We approach $\R^4$ through a circle. The mechanism of confinement is found at weak coupling, on a small circle, and the conjecture is that no phase transition lies between it and $\R^4$ (\cref{res:continuity}). This does not tell us what confines at the other end, where no coupling is small. Large $N$ and the small circle have opposite virtues. At $N=\infty$ with $\Zzero$ unbroken the circle is invisible in the neutral sector, whatever its size, but the theory is strongly coupled (\cref{sec:larger}); at small $NL\Lambda$ the theory can be solved, but the circle is visible, in the gap and in the string tension. A complementary strategy keeps the infinite volume and truncates the theory instead, to its self-dual sector. It keeps the instantons, the running coupling and the scale $\Lambda$, and it sums over all instanton sectors. In the self-dual version of $\mathcal N=1$ super Yang--Mills theory, with a mass for the gluino, the sum gives the $N$ branches of the vacuum and a fractional dependence on $\theta$, although every instanton has integer charge~\cite{HayashiUnsal2026a}. In the two-dimensional $\mathbb{C}P^{N-1}$ model, whose self-dual version is also studied in~\cite{Nguyen2026}, a second coupling connects the self-dual theory to the physical one, and at large $N$ one can follow the way from the one to the other~\cite{HayashiUnsal2026b}. The first strategy keeps all the fields and makes one direction small. The second keeps $\R^4$ and gives up the anti-instantons. On $\R^3\times S^1$ monopoles confine, and on $\R^2\times T^2$ with 't~Hooft flux center vortices do. What confines on $\R^4$?

\begin{sidewaysfigure}
\centering
\vspace*{-1mm}
\makebox[\textheight]{\scalebox{0.88}{\input{fig_elephant.tex}}}
\par\vspace{1mm}
\caption{Many fields, one problem. Rows are the steps of the argument, from the lattice to $\R^4$, and the tags say what this paper has at each of them. Columns are the fields that hold the steps. Squares are theorems, published or posted, disks are physical arguments and computations, and triangles are numerical experiments and bounds. At the bottom are the joints, where two fields meet. No column holds the whole chain. (The works are cited in the text, and the list is not complete.)}\label{fig:elephant}
\end{sidewaysfigure}

\paragraph{Many fields, one problem.} Even this modest version of the problem, on a small circle and with a deformation, is not the work of one field. \Cref{fig:elephant} draws the argument from the lattice to $\R^4$, with each field at the step that it holds. It recalls the parable of the blind men and the elephant: each field touches one part of the animal, and each is right about its part.

Constructive field theory controls the ultraviolet, uniformly in the lattice spacing, through Ba\l aban's renormalization group~\cite{Balaban1987,Balaban1989b,Balaban1988}. The constructions announced in 2026 are built on it~\cite{OpenAIYM2026,AlpogeSussman2026}. Another one works directly in the continuum, with a fixed infrared cutoff~\cite{MRS1993}. Statistical mechanics and probability take over at distances beyond the circle, with Debye screening in Coulomb gases~\cite{Brydges1978,BrydgesFederbush1980}, multiscale analysis~\cite{FrohlichSpencer1981}, and the inequalities that decide uniqueness and decay~\cite{FSS1976,DobrushinShlosman1985}. Probability has also come back to lattice gauge theory with tools of its own: loop equations and sums over surfaces~\cite{Chatterjee2019,ShenSmithZhu2022,CaoParkSheffield2023}, a probabilistic form of 't~Hooft's criterion for confinement~\cite{Chatterjee2021}, and stochastic quantization~\cite{Chevyrev2022,CCHS2024}. Lattice gauge theory gives the definition~\cite{Wilson1974} and the rigorous result after which much of the rest is modeled, the proof of G\"opfert and Mack for compact QED$_3$~\cite{GM1982}. 

Semiclassics, with resurgence and Picard--Lefschetz theory, says which fields take over at long distances, why there is a gap, and what a series in $e^{-S_0}$ means. Monopoles confine in three dimensions, as Polyakov showed~\cite{Polyakov1977}, and on a circle with unbroken $\Zzero$~\cite{UY2008} the monopole-instantons~\cite{LeeYi1998,KvB1998} carry the mechanism to four, with weights that know the beta function~\cite{tHooft1976}. Resurgence~\cite{Ecalle1981,DunneUnsal2012,ArgyresUnsal2012,DunneUnsal2015} tells us how the terms of such a series hang together (\cref{fig:prism}), so that a gas of instantons can be a controlled object and not only a picture. 

In quantum mechanics part of this is proved: tunneling, with its exponent~\cite{Simon1984,HelfferSjostrand1984}, and the Borel summability of the WKB series for a large class of potentials~\cite{Nikolaev2023}. From the Borel sums come exact quantization conditions~\cite{DDP1997,DelabaerePham1999}, which contain the perturbative series and every non-perturbative saddle at once. In quantum field theory it can be tested. The two-point function of $\phi^3$ theory in three dimensions has been computed through 325 loops~\cite{MoultWang2026}. The large orders of the series give the action of the bounce to 0.03\%, its prefactor, and the corrections around it through four loops, in agreement with the semiclassical calculation.

This is also a link to geometry. For an integral in finitely many dimensions, with a polynomial in the exponent, non-degenerate critical points and none at infinity, the thimbles of the saddles are, away from the Stokes lines, a basis of the homology of integration cycles~\cite{Pham1983}. Pham saw the reduction of an oscillating integral to exponentially decaying ones as ``not a problem of analysis but a problem of pure topology (homology)'', and liked ``to dream that the same idea could help understanding'' this step for the path integrals of Feynman. Witten carried the idea to Chern--Simons theory~\cite{Witten2010} and to quantum mechanics in phase space, mostly with zero Hamiltonian~\cite{Witten2010qm}, where the gradient flow is elliptic. Kontsevich and Soibelman make thimbles and resurgence one structure~\cite{KontsevichSoibelman2022,KontsevichSoibelman2026}: they derive the resurgence of the perturbative series from the jumps of the thimbles across the Stokes lines. This is a theorem in finitely many dimensions, and their conjecture for path integrals of this kind. In the usual path integrals, with second-order kinetic terms, the flow is parabolic. For these a sum over thimbles was conjectured in the principal chiral model on a small circle~\cite{CDU2015} and worked out in examples of quantum mechanics~\cite{BDSSU2015,BDSSU2018}. In them the critical points at infinity, which the theorem excludes, do count: the bions are such points. And we read the exact quantization conditions as the same statement once more: the saddles, with their thimbles, are complete~\cite{SKMU2020,SKMU2021}. (Our proofs need less: no field is cheaper than the monopoles that carry its charge, \cref{res:magbound,res:latbound}.)

Large $N$, symmetry and perturbation theory say what stays as on $\R^4$: the center symmetry~\cite{tHooft1978,GKSW2015}, the loop equations~\cite{MakeenkoMigdal1979} and asymptotic freedom~\cite{GrossWilczek1973,Politzer1973}. And numerical experiments are our data. The topological susceptibility of the deformed theory~\cite{BonatiCardinaliDElia2018,BonatiCDM2019} (\cref{fig:topology}) is no part of a proof. But for our confidence it was a large step: the deformed circle keeps the topology of $\R^4$, where the thermal one loses it.

And where does the geometry of Yang--Mills fields fit? It says what the objects are. A gauge field is a connection on a principal bundle, and its 't~Hooft flux and its instanton number are classes of the bundle~\cite{tHooft1978,tHooft1981twisted}, the latter also on a lattice, if the field is smooth enough~\cite{Luscher1982}. So homology enters twice: in space, as cohomology, it labels the sectors, and in the space of fields it says, through the thimbles, which saddles contribute. The school of Atiyah, and Nahm, found what lives in each class: the self-dual fields~\cite{ADHM1978,Nahm1980,AtiyahHitchin1988} and, by index theorems, their zero modes~\cite{AtiyahSinger1968,APS1975,Callias1978,NyeSinger2000}. We use more of this than it may seem. Behind our gas stands the construction of instantons. On the circle it cuts one instanton into $N$ monopoles, and it makes the $4N$ moduli of the instanton their positions and phases~\cite{Nahm1984,LeeYi1998,KvB1998b}. The magnetic charge of a region is the class of a bundle on its boundary (\cref{sec:monopoles}), and \cref{res:magbound,res:latbound} carry Bogomolny's bound from one monopole to a region with any charge, and from the continuum to the lattice, where the field inside may be rough. The column reaches the ultraviolet too: perturbative renormalization can rest on Wilson's effective theories and cohomology~\cite{Costello2011}.

But geometry tells us what the sectors are and what is cheapest in each of them, and not how much each one weighs. The weights are the work of semiclassics, the renormalization group and statistical mechanics. This may be why the geometry of Yang--Mills fields had such a triumph in mathematics~\cite{Uhlenbeck1982a,Uhlenbeck1982b,Taubes1982,Donaldson1983}, while the mass gap stayed open.

What made this paper possible is less any one column than the joints between them, drawn at the bottom of the figure. The monopole gas is exactly a Coulomb gas (\cref{res:dual}), so the semiclassical picture becomes a problem of statistical mechanics. The deformation keeps the lattice measure positive and the center stable (\cref{res:measure,res:window}), so this picture lives on the lattice, where constructive methods apply. And correlated events like bions are clusters of a cluster expansion~\cite{PazarbasiUnsal2022}, so resurgence and constructive field theory speak one language. In this language the resurgence prism (\cref{fig:prism}) tells the renormalization group where it has to be precise, in the charged columns, and where it may be crude, in the neutral one, although the largest terms stand there.

The figure also says what kind of confidence each piece gives. The squares are what a proof can stand on. The disks say where to look, and why. The triangles, our data, say that the deformed theory stays close to Yang--Mills theory on $\R^4$. To find a proof of the mass gap we will need all three. So one has to take any two columns equally seriously. A numerical experiment that measures the topological susceptibility is not less important than the construction of all instantons. If the one is the theory, the other is the experiment.

\section{A personal note: how this work began}\label{sec:personal}

This last section is in the first person. The program on $\R^3\times S^1$ started with the acceptance of a failure. With Pavel Kovtun and Larry Yaffe I had found that QCD with adjoint fermions and periodic boundary conditions is volume independent at large $N$~\cite{KUY2007}. So I thought that I could shrink all of space, study what is left as quantum mechanics, and solve for the gap. But at large $N$ everything was tautological: the Makeenko--Migdal loop equations of the small volume are the loop equations of the large one, and so is the difficulty. At finite $N$, one stays in quantum mechanics, in the Born--Oppenheimer approximation, and one does quantum mechanics and not quantum field theory. In the end I left three directions infinite and made one small, crucially with periodic boundary conditions for the fermions. Hence I was looking at $\tilde Z(L)=\Tr\,[e^{-LH}(-1)^F]$, as in supersymmetric theories, but now in a non-supersymmetric theory. This is a non-thermal compactification. On $\R^3\times S^1$ the center symmetry stayed unbroken, the Polyakov loop played the role of a compact adjoint Higgs field (in contrast to an algebra-valued one), the coupling was weak, and I did not even need large $N$. I first solved QCD with adjoint fermions~\cite{Unsal2007,Unsal2009bion}, and found a new (for the time, exotic) confinement mechanism, through magnetic bions. Magnetic monopoles, in contrast to the Polyakov model, did not generate confinement here, due to their fermionic zero mode structure. For whatever it is worth, this was the first non-supersymmetric QCD-like theory in a locally four-dimensional set-up that could be solved semiclassically, and it needs no deformation on $\R^3\times S^1$. In a recent review of the Yang--Mills problem~\cite{Douglas2026}, Michael Douglas discusses this work next to Polyakov's model in three dimensions~\cite{Polyakov1977} and softly broken Seiberg--Witten theory in four~\cite{SW1994}, as theories in which classical solutions do lead to confinement and a mass gap.

Then, with Larry Yaffe, came the double-trace deformation of Yang--Mills theory~\cite{UY2008}. The idea had both a continuum and a lattice realization, and the lattice side was not fully explored, except for the proof of a large-$N$ equivalence. At large $N$ the deformation does its work and then, in Gabriele Veneziano's words, it ``sequesters itself'', like a good Samaritan. Those years, and an early-morning phone call from Misha Shifman on the day after the paper on bions was posted, are described in~\cite{Unsal2010}, written for Mishafest, the workshop in honor of Misha's 60th birthday. With Misha, I explored the mechanisms in general QCD-like theories with generic matter~\cite{ShifmanUnsal2008,ShifmanUnsal2009}. In the meantime, I found in the mathematics literature a nice, but at that time little known, generalization of the Callias index theorem~\cite{Callias1978} to $\R^3\times S^1$, the Nye--Singer index theorem~\cite{NyeSinger2000}. It is about the index of the Dirac operator in the presence of a nontrivial gauge holonomy, and it gives the zero mode structure of monopoles for generic fermionic matter. Erich Poppitz and I wrote a rederivation of that work for physics, with applications in mind~\cite{PU2009}, and explored many aspects~\cite{PoppitzUnsal2009,PoppitzUnsal2011}.

In January 2012 the Simons Center in Stony Brook held a workshop on the mathematical foundations of quantum field theory.\footnote{``Mathematical Foundations of Quantum Field Theory'', Simons Center for Geometry and Physics, January 16--20, 2012, organized by K.~Costello, M.~R.~Douglas and A.~Jaffe.} Michael Douglas had invited me to speak about supersymmetric gauge theories on the lattice (hence, exact $Q$-cohomology), which was the topic of my Ph.D.\ defense, thinking that it would be an interesting ground for constructive people. I did something that I have done only once in my life, and asked to speak about what excited me more, gauge theories on $\R^3\times S^1$, where ``the theory is always in a thermodynamic limit'', and where I was beginning to see the role of resurgence in the semiclassical expansion~\cite{ArgyresUnsal2012}. One of my slides recalled that mathematicians had proved screening in Coulomb gases, and it went on: ``I believe that in semi-classical domains, we may have a chance to understand gauge theory much better by using a combination of what is called resurgent expansion and rigorous results in Coulomb gases. I am optimistic of noteworthy progress''~\cite{UnsalTalk2012}. After the talk Thomas Spencer came to chat with me. As I remember it, he said that he knew a little about resurgence and was optimistic about it, and this was an encouragement, because I was starting to interpret certain correlated amplitudes in resurgence in the language of the cluster expansion. I had studied the paper of G\"opfert and Mack and reviews by Brydges, among them the long one with Martin~\cite{BrydgesMartin1999}, and after the workshop I decided to look at some of Ba\l aban's papers. At first all this went into physics: ideas from the cluster expansion helped to calculate the amplitudes of bions~\cite{BDSSU2018,PazarbasiUnsal2022}.

In 2015, because of my work with Gerald Dunne on resurgence in quantum theories~\cite{DunneUnsal2012}, I received a long-term invitation from S.-T.~Yau to visit the Research Initiative for the Interaction of Mathematics and Physics at the CMSA, the Center of Mathematical Sciences and Applications at Harvard. That period gave me an ample opportunity to think about several things more deeply, without much distraction. Early during my visit, I gave a talk on resurgence in quantum theories. I was pleased that Arthur Jaffe was in the audience. After the talk we had an extended discussion at a coffee shop, about the old constructive field theory program, what types of theories they had constructed, and which class of theories I wanted to understand via resurgence. It was also an enlightening conversation, because I already had his classic book with Glimm~\cite{GlimmJaffe1987}, and it was useful to hear his perspective in person.

Around that time, I had the strong desire to have on the lattice everything that we had in the continuum, or at least to obtain the continuum physics uniformly in the lattice spacing. I wrote notes on the lattice theory with heavy adjoint fermions~\cite{UnsalLatticeNotes}, and a part of them was used in the work with Georg Bergner and Stefano Piemonte~\cite{BPU2018}. On one of the slides at Harvard I had listed what I was thinking about: Yang--Mills theory on the lattice, at weak coupling, ``where it is interesting, physical and tied with continuum physics''. The slide went on: ``Not much work here, where it is most interesting.'' But in four dimensions the problem was too hard for me then. I turned to quantum mechanics in discrete time, where some of the same questions can be asked in the simplest setting. That work is unfinished too, and I want to return to it. My notes from that time also had the semi-Abelian theory, in which the maximal torus and the permutations of the $N$ eigenvalues are all that is left of the gauge group. Years later it became a paper with Mendel Nguyen and Yuya Tanizaki~\cite{NTU2021}, and one of the first examples, outside topological field theory, of a non-invertible symmetry in more than two dimensions. The notes on the lattice theory end with a heading, ``Cluster expansion'', and one sentence below it.

This paper goes on from there. The physical picture in it grew over almost twenty years, much of it in the company of the people named here. The step from the picture to theorems, and to explicit hypotheses where a theorem is still missing, I took together with Claude. The area law and the screening of the monopole gas for every $N$ (\cref{res:arealaw,res:decay}), and the bound on the action of a magnetic charge (\cref{res:magbound,res:latbound}), came out of this work. The exchange went both ways, and the note below says what came from where. The slide of 2012 also warned that gauge theory is ``not just a Coulomb gas of instantons'', even on a small circle. That warning is now a list of hypotheses. In my opinion, this is progress in the positive direction. We now know that we can make continuum semiclassics meet the constructive formulation, and potentially address the mass gap problem in the combined framework, while staying in a thermodynamic limit of quantum field theory.

The essay of 2010 ended with Pandora's box, ``now open, or at least ajar''. On $\R^3\times S^1$ we can now look inside, with theorems where we have them, and with hypotheses where we do not. In the story, hope is what stays in the box. Here it is $\R^4$.

\section*{Note on how this work was done}
The theory, the physical picture and the strategy of this paper are the author's. The deformed theory, its loop equations at large $N$, its abelianization and its confinement by monopole-instantons go back to~\cite{UY2008}; its reading as a quantum deformation, local in three dimensions, the one-parameter deformation with every winding kept, its phase diagram, and the three routes to the beta function are the author's proposals.

In preparing the paper the author worked extensively with Claude, an AI model made by Anthropic. Claude drafted much of the text, proposed several of the constructions, proofs and estimates (among them the holonomy at the scale $L$ and the proof that a block average is defined for almost every field, the proof of \cref{res:window}, the running of the coupling across the W thresholds and its one-loop form at the trivial holonomy, the proof that it freezes at every order in \cref{res:freeze}, the trace behind \cref{res:telescoping}, the correction $\delta S$ to the exponent of the monopole amplitude, the bound on the adjoint loop and the remark on the parity of the dual photon in \cref{sec:conclusions}, the bound on the action of a magnetic charge in \cref{res:magbound,res:latbound} and the two on wide domains in \cref{app:stop}, the area law of the monopole gas and its proof in \cref{res:monotone,res:arealaw}, the expansion on large cells that gives the decay of its correlations in \cref{res:decay}, the treatment of the neutral corrections in \cref{res:neutral}, the decay of the W propagator in \cref{res:Wprop}, the proof that the light holonomy stays in its well in \cref{res:onestate,res:wayback,res:nosaddle}, the carrying over of the constructive bounds in \cref{res:existence}, the two propositions on static defects in \cref{app:defects}, and the form of the ultraviolet hypothesis, with the window \eqref{eq:stopscale}), ran the numerics (the lattice coefficient $\gamma(n)$, the thresholds $\kappa_c(N)$, the running coupling, the correlator \eqref{eq:onecorr}, the small simulations behind \cref{fig:holonomy,fig:topology,fig:chamber,fig:onewell,fig:gas}), tested steps of the proofs with numbers, on random fields and in small boxes (scripts in the ancillary files), and checked the references against the records of arXiv or of the publishers.

The author also put questions on several drafts of this paper to ChatGPT, an AI model made by OpenAI. Its answers showed that an averaged holonomy is not defined for every field (\cref{sec:lattice}), that the step from the density of the fields to the magnetic charges has to be assumed, that the charge of a wide region has to stay spread over its cells, that a charge which is alone in its cell can still be bound, and that small neutral terms can confine a loop by themselves (for both see \cref{sec:debye}). They led to the present form of \cref{res:HD,res:HG}, which asks for little more than the proof of \cref{res:su2main} uses. The ideas of three statements go back to them as well: that every field has its place in the gas (\cref{res:place}), the weight of a monopole and an antimonopole from below (\cref{res:pair}), and the bound on the gap by the density of the free charges alone (\cref{res:slow}), also for charges that are spread out. So does the comparison of two charges in the proof of \cref{res:pays}. The proofs as they stand here were written by Claude, together with the bound on the string tension and with part (c) of \cref{res:place}. A referee report that ChatGPT wrote on the statements of sections~\ref{sec:lattice} to~\ref{sec:effective}, and on the limit of infinite volume in \cref{app:existence}, led to further corrections, among them the odd number of sites in a block (\cref{sec:lattice}), the potential in a finite box (\cref{sec:oneloop}), the role of the reflection in \cref{res:affine}, and the treatment of the tail of a monopole in its determinants (\cref{app:fugacity}).

The static adjoint defects are a joint effort. The author started from heavy adjoint fermions, which generate the deformation but change the running in the ultraviolet, and asked for a way without this change; Claude proposed fermions that do not move. The author has read and checked the arguments and takes full responsibility for the content, including any errors. The statements marked as proved have not yet been checked independently, and such checks are welcome; the statements marked as outlines are exactly that.

\section*{Acknowledgments}
The author thanks his collaborators Larry Yaffe, Misha Shifman, Erich Poppitz, Mohamed Anber, Philip \mbox{Argyres}, Thomas Sch\"afer, Gerald Dunne, Aleksey Cherman, Daniele \mbox{Dorigoni}, Tin \mbox{Sulejmanpasic}, Yuya Tanizaki, Zohar \mbox{Komargodski}, Georg Bergner and Yui Hayashi for many discussions on gauge theories. He also thanks Marco Panero, Andreas Athenodorou, Massimo D'Elia, Claudio Bonati, Antonio \mbox{Gonz\'alez}-Arroyo, Jeff Greensite, Chris \mbox{Korthals Altes}, Sergey Cherkis, Igor Klebanov, Ofer Aharony, Sergei Dubovsky, Victor Gorbenko and Ian Moult for discussions on quantum field theories. This work was supported by the U.S.\ Department of Energy, Office of Science, Office of Nuclear Physics, under Award Number \mbox{DE-FG02-03ER41260}, and by the Simons Foundation Grant \mbox{SFI-MPS-QCD-00014867-02} (Simons Collaboration on Confinement and QCD Strings).

\appendix
\crefalias{section}{appendix}\crefalias{subsection}{subappendix}%
\section{\texorpdfstring{The measure: proof of \cref{res:measure}, and the large circle}{The measure: proof, and the large circle}}\label{app:measure}

\inwords{Is the deformed theory still Yang--Mills theory on $\R^4$? Here we show that it is, on the lattice at fixed spacing (\cref{res:nothingleft}). The deformation acts only on loops that wind around the circle, and its cost per site goes to zero as the circle grows. So nothing of it is left in the free energy, or, averaged over translations, in local correlators when the infinite-volume state is unique. We begin with the proof of \cref{res:measure}: on a circle of any size the measure is positive and the center symmetry exact.}

\emph{(i).} Each plaquette term satisfies $0\le{\rm Re}\tr(1-U_p)\le2N$, so $e^{-S_W}$ is a positive, bounded, continuous function of the links. Since $|\tr\Omega_L^n|\le N$,
\begin{equation}
0\le P[\Omega_L]\le\frac{2N^2}{\pi^2}\sum_{n\ge1}\frac1{n^4}=\frac{2N^2}{\pi^2}\,\zeta(4)=\frac{\pi^2}{45}\,N^2 ,
\end{equation}
and the sum over the $(\Gamma\Nbox)^3$ spatial sites, with the factor $\Gamma^{-3}$, gives the bound on $S_{\rm def}$. The four-volume is $\Nbox^3L^4$, which gives the bound on the density. Gauge invariance of $P[\Omega_L]$ follows from (H1), since $\tr\Omega_L^n$ is a class function. The link space $SU(N)^{4(\Gamma\Nbox)^3\Gamma}$ is compact, so $0<Z<\infty$.

\emph{(ii).} Multiplying the links that cross a fixed hyperplane by $z\in\Z_N$ preserves the Haar measure and every plaquette, in which such a link appears once in each direction or not at all. For the hyperplane orthogonal to the circle, $\Omega_L\to z\,\Omega_L$ by (H2), and $|\tr\Omega_L^n|^2$ is invariant. For the hyperplanes orthogonal to a long direction, $\Omega_L$ is invariant by (H2). Charge conjugation $U\to U^*$ preserves the Haar measure and ${\rm Re}\tr U_p$, and by (H1) it maps $\tr\Omega_L^n$ to its complex conjugate.

\emph{(iii).} Let $\vartheta$ be the reflection in a hyperplane orthogonal to a long direction which cuts no block, acting on the links in the standard way. (The number of blocks is even, so the opposite hyperplane, which $\vartheta$ fixes too, cuts none either.) Put $\theta F=\overline{F\circ\vartheta}$. The Wilson measure $d\mu_W\propto e^{-S_W}\prod dU$ is reflection positive, $\int\theta F\,F\,d\mu_W\ge0$ for every function $F$ of the links on the positive side~\cite{OS1978}. By assumption each $\Omega_L(\vx)$ is a function of the links on the side of $\vx$, and by (H1) $\Omega_L[\vartheta U](\vartheta\vx)=\Omega_L[U](\vx)$. Hence $e^{-S_{\rm def}}=f_+\,\theta f_+$ with $f_+=\exp\big(-\kappa\Gamma^{-3}\sum_{\vx\in+}P[\Omega_L(\vx)]\big)$, a real, positive function of the links on the positive side, and
\begin{equation}
\int\theta F\,F\;e^{-S_{\rm def}}\,d\mu_W=\int\theta(Ff_+)\,(Ff_+)\,d\mu_W\ge0 .
\end{equation}
For the Polyakov loop itself the same argument applies to reflections in planes of sites: the sites of the plane contribute a positive function $f_0$ of the links in the plane, which belong to both sides, and $f_0=\sqrt{f_0}\,\theta\sqrt{f_0}$. In that case, with a long direction as time, $S_{\rm def}$ is a sum over time slices of a function of the links around the circle in one slice. In L\"uscher's construction~\cite{Luscher1977} it is a multiplication operator $D$ on the Hilbert space of a time slice, and the transfer matrix is $e^{-D/2}\,\mathcal T_W\,e^{-D/2}$, bounded, self-adjoint and strictly positive because $\mathcal T_W$ is and $D$ is bounded and real.\qedbox

\paragraph{Fields without an averaged holonomy.} An average of group elements cannot always be projected back to the group: the three elements $1$, $q$ and $q^2$ with $q=e^{2\pi i\sigma_3/3}$ add up to zero. How many fields are lost in this way? For an average of the usual kind they have measure zero, for every $N$, and the block field has a density, as \eqref{eq:wilsonian} needs. Here is one such average, and the reason. Let a block have an odd number $n\ge3$ of sites in each of the four directions, with the base point $y$ in the middle. For the new link from $y$ to the base point $y'$ of the next block, take the mean $M$ of the transporters along all paths of the following kind: from $y$ to a site $x$ of its block on a shortest path, from $x$ exactly $n$ steps straight ahead, and from there to $y'$ on a shortest path. The new link is $M(M^\dagger M)^{-1/2}$, the unitary part of $M$, divided by the principal $N$-th root of its determinant. This average has the symmetries of (H1) and (H2), and it fails only if $\det M$ is zero, or a negative number, where the principal root jumps. (For $N=2$ it is never negative.)

First let all links be independent, each with the Haar measure. A link lies inside a block or leads from one block to the next. Fix those inside. The $n^3$ links that lead from the block of $y$ to that of $y'$ enter $M$, one in each path, and they enter no other new link. So the new links are independent of each other, and $M=\sum_\ell L_\ell(u_\ell)$, with one linear map $L_\ell$ for each of these $n^3$ links $u_\ell$. In how many directions does $M$ move when the $u_\ell$ vary? For almost every field in all directions of the space in which it lives. For $N=2$ this is the four-dimensional space of the real multiples of group elements, and for $N\ge3$ it is the space of all $N\times N$ matrices. It is enough to find one field for which this is so, because the minors of the derivative are analytic functions of the links, and the zeros of an analytic function have measure zero, unless it is zero everywhere. Let all links inside the blocks be one. Then $M$ is a sum of the $u_\ell$ with positive coefficients. For $N=2$ two of them are enough, $u_1=1$ and any $u_2\ne\pm1$, since each of them moves $M$ in the three directions orthogonal to it. For $N\ge3$ take three, $u_1=1$, a generic diagonal matrix $u_2$, and $u_3=hu_2h^{-1}$ with a generic $h$. Let a matrix $Y$ be orthogonal to all motions, ${\rm Re}\tr(Y^\dagger u_\ell X)=0$ for all anti-Hermitian $X$ with $\tr X=0$. Then each $u_\ell^\dagger Y$ is Hermitian, up to an imaginary multiple of one. With $u_1$ and $u_2$ it follows that $Y$ is diagonal, and with $u_1$ and $u_3$ that it is diagonal in a second basis too. So $Y$ is a number. If it were not zero, the $N\ge3$ different eigenvalues of $u_2$ would lie on one line in the complex plane, while a line meets the unit circle in at most two points. So $Y=0$.

Hence, for almost all links inside the blocks, $M$ has a density, and $\det M$ is zero or negative with probability zero. The new link $V$ has a density as well. It turns into $hV$ when $M$ turns into $hM$, for every $h\in SU(N)$. So the change of variables from $M$ to the pair $(V,V^{-1}M)$ is smooth and invertible where the average does not fail, and a set of measure zero in the group comes from a set of measure zero of matrices. The new links are independent, so all of them together have a density, and they still have one when the weight $e^{-S}$, which is bounded, is put back. With a density, what has measure zero for independent links has probability zero for the new ones. So the next step of the average fails with probability zero too, its links have a density again, and so on, and all the fields that are lost have measure zero together.

\paragraph{The large circle.} What is left of the deformation when the circle is large? On the lattice, at fixed spacing, the bound in (i) gives an exact answer. By a local observable we mean here a bounded, gauge-invariant function $f$ of finitely many links, for example a product of small Wilson loops at fixed separations, and $f_x$ is its translate by the lattice vector $x$.

\begin{applemma}{(On $\Z^4$ nothing is left of the deformation) \PROVED}\label{res:nothingleft}
Fix $N$, the lattice coupling and $\kappa\ge0$, and let $f$ be a real local observable. Let $\langle\bar f\rangle_\kappa$ be its expectation value in the deformed theory on $\Z^3_{\Gamma\Nbox}\times\Z_\Gamma$, averaged over the translations of the lattice. Let $p(h)$ be the logarithm of the partition function per site of Wilson's theory on $\Z^4$ with a source for $f$, the limit of $|\Lambda|^{-1}\log\int\prod dU\,e^{-S_W+h\sum_xf_x}$ as the number $|\Lambda|$ of sites grows. Then, uniformly in $\Nbox$,
\begin{equation}
p'(0^-)\ \le\ \liminf_{\Gamma\to\infty}\,\langle\bar f\rangle_\kappa\ \le\ \limsup_{\Gamma\to\infty}\,\langle\bar f\rangle_\kappa\ \le\ p'(0^+) .
\end{equation}
Neither of the two bounds knows $\kappa$. If Wilson's theory on $\Z^4$ has only one translation-invariant state at this coupling, they are equal, and $\langle\bar f\rangle_\kappa$ converges to the value of $f$ in that state.
\end{applemma}

\noindent\emph{Proof.} On the finite lattice, with $|\Lambda|=\Nbox^3\Gamma^4$ sites, let $p_\kappa(h)$ be the same quantity for the deformed theory, with $S=S_W+S_{\rm def}$ in place of $S_W$. By \cref{res:measure}(i),
\begin{equation}
0\ \le\ p_0(h)-p_\kappa(h)\ \le\ \varepsilon_\Gamma=\kappa\,\frac{\pi^2N^2}{45}\,\Gamma^{-4}
\end{equation}
for every $h$. The function $p_\kappa$ is convex, with $p_\kappa'(0)=\langle\bar f\rangle_\kappa$, and a convex function lies above its tangents. Hence, for every $h>0$,
\begin{equation}
\frac{p_0(0)-p_0(-h)-\varepsilon_\Gamma}{h}\ \le\ \langle\bar f\rangle_\kappa\ \le\ \frac{p_0(h)-p_0(0)+\varepsilon_\Gamma}{h}\,.
\end{equation}
The interaction in $p_0$ is bounded and of finite range, so $p_0(h)\to p(h)$ as $\Gamma\to\infty$, uniformly in $\Nbox$, with an error of the size of surface over volume, at most of order $1/\Gamma$. Let first $\Gamma\to\infty$ and then $h\to0$. The one-sided derivatives of $p$ are the smallest and the largest value of $f$ in the translation-invariant states of Wilson's theory; this is the variational principle~\cite[Chs.~15 and~16]{Georgii2011}.\qedbox

\medskip\noindent The average over translations matters only if the construction of the holonomy marks some of the sites, as blocks do. Then the lemma says nothing about a single marked point. With the Polyakov loop itself, or with the loop of the gradient flow, the deformed theory has all translations of the lattice, and $\langle\bar f\rangle_\kappa=\langle f\rangle_\kappa$. At strong coupling the state on $\Z^4$ is unique~\cite{ShenZhuZhu2023}; at weak coupling this is expected and not proved. About the deformation the proof uses only that its density per unit four-volume tends to zero. So the lemma holds for every such term, and for the static defects of \cref{app:defects} in particular. For them there is also a bound that does not depend on the lattice spacing (\cref{res:defects-decouple}).

Two things are not in the lemma. The lattice spacing is fixed. That the limits $a\to0$ and $L\to\infty$ can be exchanged is to be expected, because in physical units the deformation has the relative size $\kappa/(L\Lambda)^4$ (\cref{sec:plane}), but it is not proved here. And the correlators are taken at fixed separations. The mass gap and the string tension of the limiting theory are those of Wilson's theory; that the gap and the tension on a large circle are close to them is a further statement, part of \cref{res:continuity}.

\section{The one-loop potential: proofs}\label{app:oneloop}

\inwords{Is the center symmetry unbroken on a small circle? At one loop this is a question about the minimum of an explicit potential: the gluons pull the eigenvalues of the holonomy together, and the deformation pushes them apart. We prove that the deformation wins as soon as $\kappa>1$, for every $N$ and uniformly as $a\to0$ (\cref{res:window}). In the proof the eigenvalues are charges on a circle.}

\paragraph{Proof of \cref{res:closed}.} In background Feynman gauge with ghosts, the one-loop effective action at a constant Cartan holonomy $\Omega={\rm diag}(e^{i\theta_1},\dots,e^{i\theta_N})$ is a sum over the ordered color pairs $(j,j')$ of $\log\det$ of the lattice Laplacian, with weight $1$ per pair after the ghosts are subtracted, and with twisted momentum $p_4=(\theta_j-\theta_{j'}+2\pi k)/\Gamma$, $k=0,\dots,\Gamma-1$, around the circle. One uses $\hat p^2+2-2\cos\omega=e^\mu|1-e^{-\mu+i\omega}|^2$, so that $\log(\hat p^2+2-2\cos\omega)=\mu-2\sum_{n\ge1}\frac{e^{-n\mu}}{n}\cos n\omega$. The sum over the $\Gamma$ values of $k$ keeps the terms with $n=r\Gamma$ and gives $\Gamma\mu-2\sum_{r\ge1}\frac{e^{-r\Gamma\mu}}{r}\cos r(\theta_j-\theta_{j'})$. Summing over the pairs, $\sum_{j,j'}\cos r(\theta_j-\theta_{j'})=|\tr\Omega^r|^2$, and integrating over the spatial momenta gives the first term of \eqref{eq:Vlat}. On a finite torus the integral over $p$ is the average over the lattice momenta. (For the constant mode $\mu=0$. There the series over $r$ still converges for the pairs with $\theta_j\ne\theta_{j'}$, and the pairs with $j=j'$ are a constant, which one takes out first.) The deformation is of order $g^0$ already. Its value on the background is $\Gamma^{-3}\kappa P[\Omega]$ by (H4), and since the fluctuations are of order $g$ its contribution to their quadratic form is smaller than the Wilson term by a factor $g^2$.\qedbox

\paragraph{Proof of \cref{res:positivity}.} Every $F_r$ is the negative of an average of positive numbers. In infinite volume, or with the constant mode set aside, the series $\sum_rF_r(|\tr\Omega^r|^2-N)$ converges absolutely, and since $|\tr\Omega^r|\le N$ it is bounded below by its value at $|\tr\Omega^r|=N$ for all $r$. Equality for $r=1$ already requires all eigenvalues of $\Omega$ to be equal, and with $\det\Omega=1$ this is the center. The term of the constant mode is $(\Gamma\Nbox)^{-3}\sum_{j\ne j'}\log\big(4\sin^2\frac{\theta_j-\theta_{j'}}{2}\big)$. In the weight $e^{-S}$ this is the factor $\prod_{j<j'}\big(4\sin^2\frac{\theta_j-\theta_{j'}}{2}\big)^{-2}$, the inverse square of the Haar density of the holonomy. It diverges where two eigenvalues meet, but only in the Gaussian approximation: the exact weight is bounded, by \cref{res:measure}(i).\qedbox

\paragraph{Proof of \cref{res:continuum}.} There is $c_1>0$ with $\mu(p)\ge c_1|p|$ on $[-\pi,\pi]^3$, since $\hat p\ge\frac2\pi|p|$ there and $\mathrm{arccosh}(1+u^2/2)/u$ is bounded below on $0<u\le2\sqrt3$. Let $n=r\Gamma$ and substitute $p=q/n$:
\begin{equation}
n^3\!\int_{[-\pi,\pi]^3}\!\frac{d^3p}{(2\pi)^3}\,e^{-n\mu(p)}=\int_{|q_i|\le\pi n}\frac{d^3q}{(2\pi)^3}\,e^{-n\mu(q/n)} .
\end{equation}
The integrand is bounded by $e^{-c_1|q|}$, and $n\mu(q/n)\to|q|$ pointwise because $\mu(p)=|p|+O(|p|^3)$. By dominated convergence the limit is $\int\frac{d^3q}{(2\pi)^3}e^{-|q|}=1/\pi^2$, and the left side is bounded by $C=\int\frac{d^3q}{(2\pi)^3}e^{-c_1|q|}$ for all $n$. Hence $\Gamma^3F_r\to-1/(\pi^2r^4)$ with $|\Gamma^3F_r|\le C/r^4$. Since $|\tr\Omega^r|^2=\sum_{j,j'}\cos r(\theta_j-\theta_{j'})$ and each derivative in the angles brings at most a factor $r$, the series for $\Gamma^3V_{\Gamma,\kappa}$ and for its first and second derivatives are dominated by convergent series uniformly in $\Gamma$, and the limit can be taken term by term. The effective action per site is $a^3L$ times the action per unit four-volume, which gives $\mathcal V_\kappa=\Gamma^3V_{\Gamma,\kappa}/L^4$ in the limit. For the correction, $\mu(p)=|p|-\frac{1}{24}|p|^3-\frac{1}{24}\sum_ip_i^4/|p|+O(|p|^5)$, so that $e^{-n\mu(q/n)}=e^{-|q|}\big[1+\frac{1}{24n^2}\big(|q|^3+\sum_iq_i^4/|q|\big)+O(n^{-4})\big]$. The angular average of $\sum_iq_i^4$ is $\frac35|q|^4$, and $\pi^2\!\int\!\frac{d^3q}{(2\pi)^3}\,e^{-|q|}\,\frac{|q|^3}{15}=4$, which gives $\gamma(n)=1+4/n^2+O(n^{-4})$; numerically, $n^2(\gamma(n)-1)=4.04$ at $n=24$.\qedbox

\paragraph{The potential in a box.} On a torus of side $\Nbox L$ the momenta are $p=2\pi m/(\Gamma\Nbox)$ with $m\in\Z^3$, and $r\Gamma\mu(p)\to2\pi r|m|/\Nbox$ as $\Gamma\to\infty$. The average over the momenta carries the factor $(\Gamma\Nbox)^{-3}$, so the same dominated convergence, without the term $m=0$, gives \eqref{eq:Vbox}. By Poisson resummation $\gamma_{\rm box}(s)=1-\pi^2s^3+s^4\sum_{0\ne n\in\Z^3}(s^2+|n|^2)^{-2}$. Is it less than one? For $s\le0.59$ it is, because $\sum_{n\ne0}|n|^{-4}=16.53$ is less than $\pi^2/s$. For larger $s$ every term of $s^3\sum_{m\ne0}e^{-2\pi s|m|}$ decreases, and at $s=0.59$ we have $\gamma_{\rm box}=0.48$.\qedbox

\paragraph{Proof of \cref{res:window}.} \emph{(i).} By \eqref{eq:v0P} and Parseval's identity $\pi\int\psi^2=\sum_{n\ge1}|\tr\Omega^n|^2/n^4=\hat P(\Omega)$. Order the eigenvalues around the circle, and let $\delta_j\ge0$ be the gap between the \mbox{$j$-th} and the next one. (If eigenvalues coincide, some gaps are zero.) In the $j$-th gap, with $s\in[-\frac12\delta_j,\frac12\delta_j]$ measured from its middle, $\psi=\frac{N}{4\pi}s^2+\beta s+\beta'$ with two numbers $\beta$, $\beta'$. Since $s^2-\frac1{12}\delta_j^2$ is orthogonal to $1$ and to $s$,
\begin{equation}
\int_{-\delta_j/2}^{\delta_j/2}\!\psi^2\,ds\;\ge\;\Big(\frac{N}{4\pi}\Big)^2\int_{-\delta_j/2}^{\delta_j/2}\Big(s^2-\frac{\delta_j^2}{12}\Big)^2ds=\Big(\frac{N}{4\pi}\Big)^2\frac{\delta_j^5}{180}\,,
\end{equation}
and the sum over the gaps is the first step of \eqref{eq:vdiff}. For the second, let $t_j=\frac{N}{2\pi}\delta_j$. Then $\sum_j(t_j-1)=0$, and
\begin{equation}
t^5-1-5(t-1)=(t-1)^2\,(t^3+2t^2+3t+4)\;\ge\;4\,(t-1)^2\qquad\text{for }t\ge0
\end{equation}
gives $\frac{N^2}{2880\,\pi}\sum_j\delta_j^5\ge\frac{\zeta(4)}{N^2}+\frac{\pi^2}{90N}\sum_j\big(\delta_j-\frac{2\pi}{N}\big)^2$. For $\kappa>1$ this is the bound in (i). If all gaps are equal, $\det\Omega=1$ fixes the set of the eigenvalues, and $\Omega$ is conjugate to $\Omega_0$. For $\kappa<1$ the minima of $v_\kappa$ are the maxima of $\hat P$, where $|\tr\Omega^n|=N$ for every $n$: these are the center elements.

\emph{(ii).} Let $\theta_j=\theta_j^{(0)}+\phi_j$ with $\theta^{(0)}_{j'}-\theta^{(0)}_j=2\pi(j-j')/N$. In $|\tr\Omega^n|^2=\sum_{j,j'}\cos n(\theta_j-\theta_{j'})$ there is no term of first order, because $\sum_{j'}\sin\frac{2\pi n(j-j')}{N}=0$, and the term of second order is
\begin{equation}
-\frac{n^2}{2}\sum_{j,j'}\cos\frac{2\pi n(j-j')}{N}\,(\phi_j-\phi_{j'})^2=n^2\,|\tilde\phi_n|^2-n^2\,\mathbf 1_{N|n}\sum_{k=1}^{N-1}|\tilde\phi_k|^2 ,
\end{equation}
where $\tilde\phi_n$ depends on $n$ modulo $N$, $\tilde\phi_0=0$, $|\tilde\phi_{N-k}|=|\tilde\phi_k|$, and $\mathbf 1_{N|n}$ is one if $N$ divides $n$ and zero otherwise. Divide by $n^4$ and sum over $n$. The classes of $k$ and of $N-k$ modulo $N$ have the same $|\tilde\phi_k|^2$, so from the first term each $k$ gets half of $\sum_{m\in\Z}(mN+k)^{-2}=\pi^2/(N^2\sin^2\frac{\pi k}{N})$. The second gives $-\zeta(2)/N^2=-\pi^2/(6N^2)$. This is \eqref{eq:hessian}.

\emph{(iii).} For $SU(2)$ the two gaps are $2\vartheta=\pi-u$ and $\pi+u$, and $\hat P$ is a polynomial of degree four in $u$: with
\begin{equation}
\sum_{n\ge1}\frac{\cos ny}{n^4}=-\frac{\pi^4}{3}\,B_4\Big(\frac{y}{2\pi}\Big)=\frac{\pi^4}{90}-\frac{y^2(2\pi-y)^2}{48},\qquad 0\le y\le2\pi ,
\end{equation}
and $y=\pi-u$ it is $\hat P(\Omega)=\frac{2\pi^4}{45}-\frac{(\pi^2-u^2)^2}{24}$. At $u=0$ this is $\hat P(\Omega_0)$, and the difference is (iii).

\emph{(iv).} We ask what happens to the minimum if the coefficients of the sum change a little. Let $v(\Omega)=\sum_{n\ge1}c_n|\tr\Omega^n|^2/n^4$, and let $\varepsilon=\sum_{n\ge1}|c_n-(\kappa-1)|/n^2$. With $\phi_j$ as in (ii), $|\tr\Omega^n|^2$ differs from its value at $\Omega_0$ by at most $\frac{n^2}{2}\sum_{j,j'}(\phi_j-\phi_{j'})^2$, since there is no term of first order. The differences of neighbors are $\phi_{j+1}-\phi_j=\delta_j-\frac{2\pi}{N}$ up to a sign, and on a ring of $N$ sites $\sum_{j,j'}(\phi_j-\phi_{j'})^2\le\frac{N}{2\sin^2(\pi/N)}\sum_j(\phi_{j+1}-\phi_j)^2$. With (i),
\begin{equation}
v(\Omega)-v(\Omega_0)\;\ge\;\Big[(\kappa-1)\,\frac{\pi^2}{90\,N}-\frac{\varepsilon\,N}{4\sin^2(\pi/N)}\Big]\sum_{j=1}^N\Big(\delta_j-\frac{2\pi}{N}\Big)^2 .
\end{equation}
So $\Omega_0$ stays the only minimum as long as $\varepsilon$ is small compared with $\kappa-1$. On the lattice $c_n=\kappa-\gamma(n\Gamma)$, in units of $\frac{2}{\pi^2}\Gamma^{-3}$. By the proof of \cref{res:continuum} there is a constant $C$ with $|\gamma(m)-1|\le C/m^2$ for all $m\ge1$, so $\varepsilon\le C\,\zeta(4)/\Gamma^2$, and this is (iv). In a box the continuum limit has $c_n=\kappa-\gamma_{\rm box}(n/\Nbox)$, and since $0<1-\gamma_{\rm box}(s)\le\min(1,\pi^2s^3)$, $\varepsilon$ is of order $1/\Nbox$. For small $\phi$ the same bound is the statement about the Hessian.\qedbox

\paragraph{The short form.} With $\hat P_{\rm tr}=\frac{\pi^2}{2}P_{\rm tr}$ the one-loop potential \eqref{eq:Ptr} is $\kappa\hat P_{\rm tr}-\hat P$. The first term vanishes only at $\Omega_0$: if $\tr\Omega^n=0$ for $1\le n\le\lfloor N/2\rfloor$, Newton's identities give $e_k=0$ for the elementary symmetric functions of the eigenvalues with $1\le k\le\lfloor N/2\rfloor$, and since $e_{N-k}=\overline{e_k}$ for a unitary matrix of unit determinant, the characteristic polynomial is $z^N+(-1)^N$. So the threshold is $\kappa_c(N)=\sup_\Omega\,[\hat P(\Omega)-\hat P(\Omega_0)]/\hat P_{\rm tr}(\Omega)$, over all holonomies that are not conjugate to $\Omega_0$. For $SU(2)$ we have $\hat P_{\rm tr}=4\sin^2\frac u2$, and by (iii) the ratio is
\begin{equation}
\frac{\pi^4-(\pi^2-u^2)^2}{96\,\sin^2\frac u2}\;\le\;\frac{\pi^4}{96}\,,\qquad\text{because}\qquad1-\frac{u^2}{\pi^2}\ge\cos\frac u2\quad\text{for }|u|\le\pi ,
\end{equation}
with equality at the center elements, $u=\pm\pi$. So $\kappa_c(2)=\pi^4/96$. (The difference of the two sides is even in $u$, vanishes at $0$ and at $\pi$, and is first convex and then concave in between.) For $N\ge3$ we have maximized the ratio numerically, from random starting points and from groups of eigenvalues of all sizes, and checked the result by minimizing the potential at $\kappa_c(N)\pm0.01$ (script in the ancillary files). For $N=3,\dots,12$ this gives $1.503$, $1.189$, $1.626$, $1.503$, $1.699$, $1.529$, $1.749$, $1.626$, $1.786$ and $1.641$. (The first number is $5\pi^4/324$, the ratio at ${\rm diag}(1,-1,-1)$.) The threshold is higher for odd $N$, where of two windings close to $N/2$ only one is penalized. The masses of the holonomy are \eqref{eq:mphi} with
\begin{equation}
\frac{N^2}{\pi^2}\,\frac{\epsilon_k}{\bar k^2}\,\kappa-\Big(\frac{1}{\sin^2(\pi k/N)}-\frac13\Big)\qquad\text{in the place of}\qquad(\kappa-1)\Big(\frac{1}{\sin^2(\pi k/N)}-\frac13\Big),
\end{equation}
where $\bar k=\min(k,N-k)$, and $\epsilon_k=2$ if $\bar k=N/2$ and $\epsilon_k=1$ otherwise. With these masses, and with $\kappa>\kappa_c(N)$ in the place of $\kappa>1$, the rest of the paper holds for $P_{\rm tr}$ as well, with two exceptions. The static defects of \cref{app:defects} produce every winding. And \cref{res:nosaddle}, which no other proof uses, needs every winding. (For $N=3$ and $\kappa=2$ the short form has a second stationary point at which no two eigenvalues coincide, and part (b) of the lemma fails.)

\section{\texorpdfstring{The loop equations: derivation and proof of \cref{res:loopeq}}{The loop equations: derivation and proof}}\label{app:loopeq}

\inwords{Do the loop equations see the deformation? At finite $N$ they do, and we derive its term with all coefficients, from a small rotation of a single link. At $N=\infty$ the term drops out, if expectation values factorize and the zero-form center symmetry is unbroken (\cref{res:loopeq}). These two are assumptions here, and not results.}

\paragraph{The identity at finite $N$.} For $U(N)$, and summed over the links of $C$, this identity is in~\cite{UY2008}, where the coefficients of the deformation term are not written out. Here is the derivation for $SU(N)$ and for a single link, with all coefficients. Up to a constant, $S_W=-\frac N\lambda\sum_p\tr U_p$, the sum over plaquettes of both orientations. Let $T^a$ be Hermitian generators with $\tr T^aT^b=\frac12\delta^{ab}$, so that $\sum_a(T^a)_{ij}(T^a)_{kl}=\frac12\big(\delta_{il}\delta_{jk}-\frac1N\delta_{ij}\delta_{kl}\big)$, and let $\partial^a$ be the derivative along $U_\ell\to e^{i\epsilon T^a}U_\ell$. The invariance of the Haar measure gives $\langle\partial^aF\rangle=\langle F\,\partial^aS\rangle$ for every smooth $F$; we take $F=\tr(T^aU_C)$ and sum over $a$.

On the left, $\partial^a$ acts on each passage of $C$ through $\ell$. The first one gives $i\sum_aT^aT^a=i\frac{N^2-1}{2N}$ times $\tr U_C$. A later passage in the same direction, $U_C=U_{C_1}U_{C_2}$ with $C_2$ beginning with $\ell$, gives $i\sum_a\tr(T^aU_{C_1}T^aU_{C_2})=\frac i2\big(\tr U_{C_1}\tr U_{C_2}-\frac1N\tr U_C\big)$; a passage in the opposite direction, where $C_1$ ends with $\ell^{-1}$, gives the same with the opposite sign, because $\partial^aU_\ell^{-1}=-iU_\ell^{-1}T^a$. On the right, if $p$ denotes a plaquette that begins with $\ell$ (where a direction orthogonal to $\ell$ has a single site, a plaquette contains $\ell$ twice, and each passage counts as one of the six), $\partial^a\tr U_p=i\tr(T^aU_p)$ and $\partial^a\tr U_p^{-1}=-i\tr(T^aU_p^{-1})$, and
\begin{equation}
\sum_a\tr(T^aU_C)\,\partial^aS_W=-\frac{iN}{2\lambda}\sum_{p\ni\ell}\Big[\tr(U_CU_p)-\tr(U_CU_p^{-1})-\frac1N\tr U_C\,\big(\tr U_p-\tr U_p^{-1}\big)\Big].
\end{equation}
For the deformation with $\Omega_L=\Omega$ and a link $\ell$ around the circle, only the Polyakov loop through $\ell$ contributes, with $\partial^a\tr\Omega_\ell^{\pm n}=\pm in\tr(T^a\Omega_\ell^{\pm n})$, and
\begin{equation}
\sum_a\tr(T^aU_C)\,\partial^aS_{\rm def}=\frac{i\kappa}{\pi^2\Gamma^3}\sum_{n=1}^{\infty}\frac1{n^3}\Big[\tr(U_C\Omega_\ell^{\,n})\,\tr\Omega^{-n}-\tr(U_C\Omega_\ell^{-n})\,\tr\Omega^{n}\Big];
\end{equation}
the two terms proportional to $\frac1N\tr U_C\,|\tr\Omega^n|^2$ cancel. Dividing by $iN^2/2$ gives, for every $N$,
\begin{multline}\label{eq:SDexact}
\Big(1-\frac1{N^2}\Big)\big\langle W(C)\big\rangle+\sum_{k\ne1:\,\ell_k=\ell}\Big\langle W(C_1)W(C_2)-\frac{W(C)}{N^2}\Big\rangle-\sum_{k:\,\ell_k=\ell^{-1}}\Big\langle W(C_1)W(C_2)-\frac{W(C)}{N^2}\Big\rangle\\
=\frac1\lambda\sum_{p\ni\ell}\Big\langle W(Cp^{-1})-W(Cp)+W(C)\big(W(p)-W(p^{-1})\big)\Big\rangle+\mathcal D_\ell(C),
\end{multline}
with $\mathcal D_\ell(C)$ given by \eqref{eq:Dterm}. The remainder $r_\ell(C)$ of \eqref{eq:SD} consists of three terms, and all three come from the trace part $-\frac1N\delta_{ij}\delta_{kl}$ of the completeness relation, which is absent for $U(N)$~\cite{KUY2003}. Two carry an explicit factor $1/N^2$, and since $|W|\le1$ their sum is at most the number of passages of $C$ through $\ell$, divided by $N^2$. The third is a connected correlator. Charge conjugation, a symmetry of the measure by \cref{res:measure}, replaces every $W$ by its complex conjugate, so that $\langle{\rm Im}\,W\rangle=0$, $\langle{\rm Re}\,W(C)\,{\rm Im}\,W(p)\rangle=0$, and
\begin{equation}\label{eq:ImIm}
\Big\langle W(C)\big(W(p)-W(p^{-1})\big)\Big\rangle=-2\,\big\langle{\rm Im}\,W(C)\,{\rm Im}\,W(p)\big\rangle .
\end{equation}
As a check, at strong coupling and $N=\infty$ the leading term for a single plaquette is $w(p)=1/\lambda$, from the term $W(pp^{-1})=1$ on the right.

\paragraph{Proof of \cref{res:loopeq}.} This is the argument of~\cite{UY2008}. In the place of factorization for the loops that wind we use (A2) and the Cauchy--Schwarz inequality. Let $C$ be contractible, and start from \eqref{eq:SDexact}. All Wilson loops are bounded by one, so the terms with a factor $1/N^2$ vanish in the limit. At a splitting, the winding numbers of $C_1$ and $C_2$ add up to zero. If they are nonzero, $|\langle W(C_1)W(C_2)\rangle|\le\langle|W(C_1)|^2\rangle^{1/2}\to0$ by the Cauchy--Schwarz inequality and (A2). If they are zero, the term converges to $w(C_1)\,w(C_2)$ by (A1). In the same way $\langle W(C)(W(p)-W(p^{-1}))\rangle\to w(C)\,(w(p)-w(p^{-1}))$, which vanishes because charge conjugation, a symmetry of the measure by \cref{res:measure}, exchanges $W(p)$ and $W(p^{-1})$. Each term of $\mathcal D_\ell(C)$ is bounded by $\langle|W(\Omega^n)|^2\rangle^{1/2}$, which tends to zero for every fixed $n$ by (A2) and is at most one; since $\sum_nn^{-3}<\infty$, $\mathcal D_\ell(C)\to0$ by dominated convergence. What is left is an identity among the limits $w$ on contractible paths. A contractible path lifts to a closed path of $\Z^4$, and $w$ is invariant under translations, so $\tilde w$ is well defined. The passages of $C$ through $\ell$ at which $C_1$ and $C_2$ do not wind are exactly the passages of the lift $\tilde C$ through the lift of $\ell$, and the plaquettes through $\ell$ lift to the plaquettes through $\tilde\ell$. This is \eqref{eq:MM} for $\tilde w$.\qedbox

\paragraph{The holonomy at the scale $L$.} For a general $\Omega_L$ the last term of \eqref{eq:SDexact} is $\mathcal D_\ell(C)=\frac{2}{iN^2}\sum_a\langle\tr(T^aU_C)\,\partial^aS_{\rm def}\rangle$, and $\partial^aS_{\rm def}$ is a sum over the sites $\vx$ within the smoothing range of $\ell$ of terms $\partial^a(\tr\Omega_L^{\,n})\,\tr\Omega_L^{-n}$ and their conjugates. The argument above goes through under three conditions. The first is that the traces $\tr\Omega_L^{\,n}$ are continuously differentiable functions of the links, as they are for the Polyakov loop itself and for the loop of the gradient flow. (A block average can jump at the fields where it is not defined, and then the integration by parts leaves a surface term.) The second is (A2) for the smoothed loops, $\langle|\frac1N\tr\Omega_L^{\,n}|^2\rangle_N\to0$ for fixed $n$, at every position in a block if the blocks break the translations. The third is a bound $\frac1N\big|\sum_a\tr(T^aU_C)\,\partial^a\tr\Omega_L(\vx)^n\big|\le c_\ell(\vx)\,n$ with $\sum_{\vx}c_\ell(\vx)$ bounded uniformly in $N$. For the Polyakov loop itself the third holds with $c_\ell=1$ at one site.

\section{The affine symmetry and the monopole charges}\label{app:affine}

\inwords{Why is the Kaluza--Klein monopole exactly as good as the others? Because the zero-form center symmetry, together with a rotation of the colors, permutes all $N$ kinds of monopoles and leaves the center-symmetric holonomy where it is (\cref{res:affine}). We also show that the magnetic charge of a region does not change along the circle if none flows through its boundary. So it is a charge in three dimensions.}

\paragraph{Proof of \cref{res:affine}.} Plaquettes contain $U_4$ and $U_4^{-1}$ in pairs, so the transformation of $\Zzero$ that multiplies all $U_4(\vx,x_4^*)$ at one slice by $\omega=e^{-2\pi i/N}$ leaves the Wilson action invariant. It maps $\Omega\to\omega\Omega$ and, by (H2), $\Omega_L\to\omega\Omega_L$, so that $|\tr\Omega_L^n|^2$ and with it the deformation are invariant. Conjugation by $P$ is a global gauge transformation, by the element $e^{i\pi(N-1)/N}P$ of $SU(N)$, under which the deformation is invariant by (H1). Since $P\Omega_0P^{-1}=\omega^{-1}\Omega_0$, the composition fixes $\Omega_0$. On diagonal matrices conjugation by $P$ permutes the entries cyclically, which on $\t$ is $e_j\to e_{j+1}$, so $\alpha_j\to\alpha_{j+1}$, indices mod $N$, including $\alpha_N=e_N-e_1$. A construction of the effective theory that commutes with this symmetry (a cluster expansion, a block-spin transformation, or an exact integration over the non-Cartan modes in a center-covariant frame) produces activities invariant under $\alpha_j\to\alpha_{j+1}$. What exchanges the signs is the reflection of a long direction. It leaves the action invariant, and the deformation by (H1). (A $\theta$ term would change its sign.) It keeps the holonomy and turns the orientation of every closed surface around, so a region of charge $q$ becomes a region of charge $-q$, with the same activity. (Charge conjugation would not do it. It reverses the order of the eigenvalues, and back in the old order it takes $\alpha_j$ to $\alpha_{N-j}$, a monopole to a monopole.)\qedbox

\paragraph{Monopole charges.} With fluxes $n_p\in\Qv$ on the plaquettes of the four-dimensional lattice, the current $m=dn$ on $3$-cubes satisfies $dm=d^2n=0$. For a spatial region $U$ let $Q(U,t)$ be the flux of $m$ through $U\times\{t\}$. Applying $dm=0$ to the $4$-cells $U\times[t,t+1]$ shows that $Q(U,t+1)-Q(U,t)$ equals the current through $\partial U\times[t,t+1]$. If none flows, $Q(U,t)$ is independent of $t$; it is then the winding of $m$ around the circle, a three-dimensional magnetic charge in $\Qv$. Where $\Omega$ has distinct eigenvalues on $\partial U$, the same charge is the degree of the eigenframe map $\partial U\to SU(N)/U(1)^{N-1}$, an element of $\pi_2(SU(N)/U(1)^{N-1})\cong\pi_1(U(1)^{N-1})\cong\Qv$. On the lattice this identification needs an admissibility condition on $\partial U$, as for L\"uscher's topological charge~\cite{Luscher1982}, and on $\partial U$ the integers $n_p$ have to be those that make the angles $d\theta+2\pi n$ small.

\section{The effective model: proofs and full formulas}\label{app:dual}

\inwords{How can a gas of monopoles, an abelian gauge theory and a dual photon be the same thing? On the lattice they are, with no approximation: each form appears when a different set of variables is integrated out (\cref{res:dual}). We also bound the string tension of the gas from above, by the tension of the kink, and write out the formulas of \cref{res:matching} with all their powers of the coupling.}

\paragraph{Proof of \cref{res:dual}(i).} By the generating function $e^{(z/2)(t+1/t)}=\sum_{n\in\Z}I_n(z)t^n$, $\widehat W(\sigma)=\prod_j\sum_{n_j}I_{n_j}(2\zeta)e^{in_j\alpha_j\cdot\sigma}=\sum_qW(q)e^{iq\cdot\sigma}$, with $W(q)$ as stated. The $\sigma_c$ integral over $\t^*/2\pi\Lw$ then gives $W((dn)_c)$, since $e^{i(q-(dn)_c)\cdot\sigma}$ integrates to $\delta_{q,(dn)_c}$ when $q-(dn)_c\in\Qv$ and $\Lw$ is dual to $\Qv$. The representations of $q$ form an orbit of $n\to n+c(1,\dots,1)$, since $\sum_j\alpha_j=0$, and $I_n(z)\ge0$ for $z>0$. For small $\zeta$, $I_n(2\zeta)\simeq\zeta^{|n|}/|n|!$.

\paragraph{Proof of \cref{res:dual}(ii).} Write $\sum_c\sigma_c\cdot(dn)_c=\sum_p(\delta\sigma)_p\cdot n_p$. Poisson summation over $n_p\in\Qv$ introduces $k_p\in\Lw$, and the Gaussian integral over the combination $F_p=(d\theta+2\pi n)_p$ gives $\exp[-\|k_p-(\delta\sigma)_p/2\pi\|^2g^2/(4G)]$ up to constants. The $\theta_\ell$ integral imposes $\delta k=0$ on links. So $k$ is a surface without boundary, with coefficients in $\Lw$, and in a box every such surface bounds: $k=\delta h$, with one $\Lw$-valued function $h$ on the cells, which is zero outside the box (the integer Poincar\'e lemma). It is absorbed by $\sigma_c\to\sigma_c-2\pi h_c$, which extends $\sigma$ from $\t^*/2\pi\Lw$ to $\t^*$. In terms of dual links $\langle cc'\rangle$ the result is \eqref{eq:toda}.

\paragraph{Proof of \cref{res:dual}(iii).} Let $J_\ell=\nu$ on the links of $C$ (oriented) and $0$ otherwise, and let $S$ be a $\Lw$-valued $2$-chain with boundary $J$, supported on the plaquettes of $\Sigma$. Then $\sum_\ell J_\ell\cdot\theta_\ell=\sum_pS_p\cdot(d\theta)_p=\sum_pS_p\cdot F_p-2\pi\sum_pS_p\cdot n_p$, and the last term lies in $2\pi\Z$ because $\nu\cdot\Qv\subset\Z$. So $W_\nu(C)=\exp(i\sum_pS_p\cdot F_p)$, a linear term in the Gaussian variable $F$. Repeating the duality, it shifts $k_p\to k_p+S_p$, i.e.\ $\sigma_c-\sigma_{c'}\to\sigma_c-\sigma_{c'}-2\pi\nu$ on the dual links that cross $\Sigma$. Two surfaces with the same boundary differ by a closed $\Lw$-valued $2$-chain, which is $\delta$ of a $\Lw$-valued $3$-chain in the box; it is absorbed by the shift $\sigma_c\to\sigma_c+2\pi\nu$ on the enclosed cubes, under which the potential is invariant because $\alpha_j\cdot\nu\in\Z$. This is Dirac quantization, and it is the vector form of~\cite[eqs.~(1.4)--(1.6)]{GM1982}.\qedbox

\paragraph{On a torus.} On a torus of $M^3$ cells there are also surfaces $k$ that do not bound, because they wrap around the torus. Then $k=\delta h+r_m$ with $m\in\Lw^3$, where $r_m$ wraps $m_i$ times the two-torus orthogonal to the direction $i$, and $h$ is fixed up to a constant. (Such a surface is the world-sheet of an electric flux that winds around the torus.) So \eqref{eq:toda} becomes a sum over $m$, with $\sigma_c-\sigma_{c'}$ shifted by $2\pi r_m$, and one of the $\sigma_c$ runs over one period $\t^*/2\pi\Lw$ only. How much do these sectors matter for a Wilson loop with the sheet $S$? The part of $r_m+S$ that is constant on the torus costs action. The part that is a gradient can be shifted away. It leaves phases in the Coulomb gas, and a sum of positive terms cannot grow when its terms get phases. So the integral of the sector $m$ is at most $\exp\big[-\frac{g^2M}{4G}\sum_{i=1}^3|m_i+s_i/M^2|^2\big]$ times the integral with $m=0$ and without a loop, with $s_i$ the sum of $S$ over the plaquettes orthogonal to the direction $i$. For a given loop all sectors with $m\ne0$ disappear as the torus grows.

\paragraph{The string tension from above.} The theorem of G\"opfert and Mack bounds the tension from below. In the model of \cref{res:dual} a bound from above takes a few lines, for all $N$, $\nu\in\Lw$, $\zeta>0$ and $b$. Let $\langle\,\cdot\,\rangle$ be the average in the positive measure of \eqref{eq:toda}, in a box. Substitute $\sigma\to\sigma+h$ in $Z[\nu,\Sigma]$, with a fixed configuration $h$. Then $\langle W_\nu(C)\rangle=Z[\nu,\Sigma]/Z$ is the average of an exponential. By Jensen's inequality it is at least the exponential of the average, and terms that are odd in $\sigma$ drop out, because the measure is even. What is left is
\begin{equation}
-\log\langle W_\nu(C)\rangle\le\frac{K_b}2\sum_{\langle cc'\rangle}\big\|h_c-h_{c'}-2\pi\nu\,\mathbf 1_\Sigma\big\|^2+2\zeta\sum_c\sum_{j=1}^N\langle\cos\alpha_j\cdot\sigma_c\rangle\,\big(1-\cos\alpha_j\cdot h_c\big),
\end{equation}
with the stiffness $K_b=g^2/(8\pi^2G)$, and with $\mathbf 1_\Sigma=1$ on the dual links that cross $\Sigma$ and $0$ on the others. Let $h$ follow a path from $0$ to $2\pi\nu$ along the normal to $\Sigma$, with $2\pi\nu$ subtracted behind the sheet, so that it vanishes far from the sheet on both sides, and let it go to zero around the edge as well, at a cost proportional to $|C|$. By the Cauchy--Schwarz inequality the gradient term on the lattice is at most that of the continuum, and for a suitable position of the path between two lattice planes the potential term is too. Minimizing over the paths, as in \eqref{eq:tension}, we find
\begin{equation}
T_\nu\ \le\ 2\sqrt{2K\bar y}\;\ell_\nu\,,\qquad \bar y=\frac{\zeta}{b^3}\,\langle\cos\alpha_j\cdot\sigma_c\rangle\ \le\ \frac{\zeta}{b^3}=y\,e^{S_{\rm self}} .
\end{equation}
Here $\bar y$ is the exact density of monopoles of one kind in the limit of a large box, the same for every $j$ by the affine symmetry. So the leading-order tension \eqref{eq:tension} is an upper bound, with the exact density in the place of $y$, and in the window \eqref{eq:window}, where $S_{\rm self}\ll1$, also with $y$ itself, up to a factor that tends to one. \Cref{res:arealaw} is the bound from below, with the same constant. (In compact QED$_3$, where $S_{\rm self}$ is the whole action of a monopole, the last inequality would give nothing.)

What if the gas is not the exact one? Jensen's inequality asks only for a positive weight of $\sigma$, that is, for a real exponent. Magnetic bions keep it real. They are charges of the gas, like the monopoles, and add cosines to the exponent. So the bound holds with their potential added to that of the monopoles, whatever the sign of their fugacity. Neutral bions have no magnetic charge, and what they add is a constant. (The finite size of such a pair gives a small term in the gradient of $\sigma$, which is real too.) More is true. For every dilute gas in which a charge and its opposite have the same activity the weight of $\sigma$ is positive, and the density of the free charges is all that one needs to bound the tension from above, and the gap as well (\cref{res:slow}). It is different with corrections that are functions of the field strength, for example the $F^4$ that comes from a loop of W bosons. They enter before the duality transformation, and the step from $F$ to the gradient of $\sigma$ is a Fourier transformation. The weight of $\sigma$ is then still real, because they are even in $F$, but it can be negative where the gradient of $\sigma$ is large. Such gradients are very rare. But the expectation of a loop is very small too, and terms of this size can matter for it (\cref{sec:debye}). So with neutral terms the bounds from above are part of $\mathrm H_{\rm D}$.

\paragraph{The full formulas of \cref{res:matching}.} Inserting the monopole density \eqref{eq:y} into \eqref{eq:debye} and \eqref{eq:tension} gives
\begin{align}
m_k&=8\pi\sqrt{\mathcal K}\;\frac{S_0}{g}\;e^{-\delta S/2}\;\Lambda\,(\Lambda L)^{5/6}\,\sin\frac{\pi k}{N},\tag{\ref*{eq:mL}$'$}\label{eq:mLfull}\\
T_\nu&=\frac{\ell_\nu}{\sqrt2\,\pi}\,\sqrt{\mathcal K}\;g\,S_0\;e^{-\delta S/2}\;\Lambda^2\,(\Lambda L)^{-1/6},\tag{\ref*{eq:TL}$'$}\label{eq:TLfull}\\
\frac{T_\nu}{m_1^2}&=\frac{\ell_\nu}{64\sqrt2\,\pi^3\sqrt{\mathcal K}\,\sin^2(\pi/N)}\;\frac{g^3}{S_0}\;e^{\delta S/2}\;(\Lambda L)^{-11/6}.\tag{\ref*{eq:ratio}$'$}\label{eq:ratiofull}
\end{align}
At one loop $S_0=\frac{11}{3}\log\frac{1}{\Lambda L}$, so the powers of $g$ and of $S_0$ are powers of a logarithm, and the factor of the deformation is
\begin{equation}
e^{-\delta S/2}=\exp\Big[-\frac{\Sigma_N(\kappa)}{\pi}\,\Big(\frac{11}{6}\,\log\frac{1}{\Lambda L}\Big)^{1/2}\Big].
\end{equation}
All of these vary more slowly than any power of $\Lambda L$. The deformation changes neither the powers of $\Lambda L$ nor the ratios of masses and of tensions. A larger $\kappa$ makes the monopoles rarer and the gap smaller, through $\Sigma_N(\kappa)\propto\sqrt{\kappa-1}$; this is one more reason to keep $\kappa$ of order one.

\section{Center stability beyond one loop}\label{app:center}

\inwords{Does the center symmetry stay unbroken beyond one loop? For the light holonomy, with an action of the form that the other fields leave behind, we prove that it does at weak coupling, for every $N$ (\cref{res:onestate,res:wayback}). The danger is not in the higher loops. It is in the rare excursions of the field toward the walls of its Weyl chamber. The potential has one well, and the field is stiff. Wherever it is forced out of the well it finds its way back, within a distance of order $\frac1g\log\frac1g$. That far from a boundary it has forgotten its boundary values, and so there is only one state. No expansion is needed.}

\begin{figure}[!t]
\centering
\includegraphics[width=\textwidth]{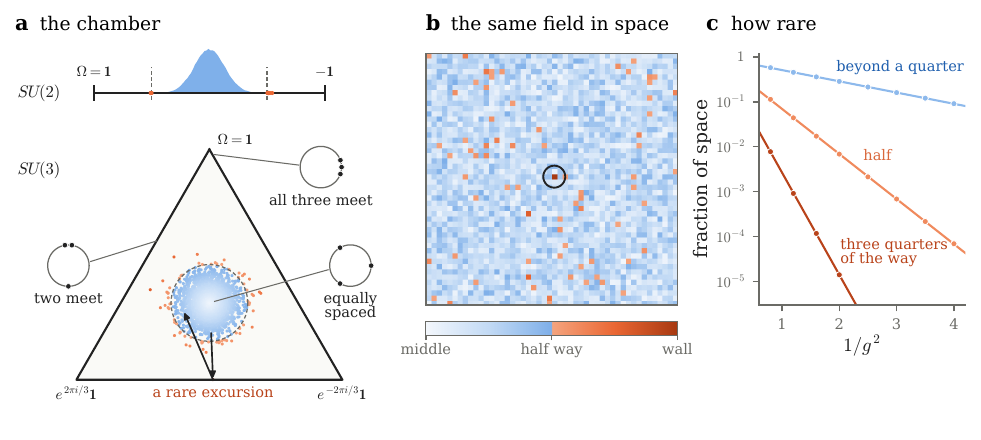}
\caption{The picture. (a)~The Weyl chamber, an interval for $SU(2)$ and a triangle for $SU(3)$. The small circles show the eigenvalues: equally spaced in the middle, two of them together on a wall, all of them at a corner. Blue and orange are the values of the holonomy in a simulation of the action \eqref{eq:Ftheta} with $r=w=0$, at $g=0.9$ and $\kappa=2$; orange means farther out than half of the way to a wall (dashed). The arrows follow one excursion to a wall and back, over three neighboring sites. (b)~The same $SU(3)$ field in space, on the plane that contains this excursion (circle). (c)~The fraction of space in which the $SU(3)$ holonomy is farther out than a quarter, half, or three quarters of the way to a wall. The takeaway: the holonomy sits near the middle of the chamber almost everywhere, and its excursions are exponentially rare in $1/g^2$. (The simulation is an illustration. Its $g$ is far larger than what the proof allows.)}
\label{fig:chamber}
\end{figure}

\paragraph{The picture.} Up to permutations, the eigenvalues of the holonomy are a point in the affine Weyl chamber of $SU(N)$, also called the fundamental alcove or, in~\cite[Appendix~A.4]{ArgyresUnsal2012}, the gauge cell. For $SU(2)$ it is an interval, for $SU(3)$ a triangle, and for every $N$ a simplex (\cref{fig:chamber}a). On a wall of the chamber two eigenvalues meet. At a corner all of them do, and there $\Omega$ is a center element. The symmetry $\Zzero$ moves each corner to the next one, and only the middle of the chamber stays where it is. There the eigenvalues are equally spaced, and there the deformation puts the minimum of the potential. At weak coupling the holonomy sits near this point almost everywhere in space, with fluctuations of order $g$.

For a physicist this settles center stability. Higher loops are small, and they cannot move the minimum, because the symmetry holds it in the middle. So what is left to prove? Not the loops. What is left are the rare places where the field makes an excursion toward a wall or a corner, small islands in space (\cref{fig:chamber}b). An expansion around the minimum does not see them, but the integral runs over the whole chamber. The fraction of space that they fill is exponentially small in $1/g^2$ (\cref{fig:chamber}c). It is not zero, and so a large volume contains many of them. One has to show that they stay rare, and that they cannot help each other, or be helped by the boundary, to take the field to another state. It is the same kind of step that G\"opfert and Mack had to add to Polyakov's semiclassical picture, here in an easier setting, because there is only one well.

\paragraph{The action.} After the ultraviolet step, and after the W bosons have been integrated out, the holonomy is a light field on the lattice $\Z^3$ of spacing $L$, with a correlation length of order $L/g$. (We set $L=1$. A spacing that is a fixed multiple of $L$ changes only constants.) As in \cref{sec:oneloop} we write $\Omega_x=\Omega_0\,e^{i\,{\rm diag}(\phi_x)}$, where the $N$ components of $\phi_x$ add up to zero. The gaps between neighboring eigenvalues cannot be negative, and so $\phi_x$ takes its values in a simplex $\mathcal A$ with center $0$. This is the chamber, seen from its middle. For $SU(2)$ it is an interval: $\phi=(u,-u)$ with $u=\vartheta-\frac\pi2$ and $|u|\le\frac\pi2$. For $SU(3)$ it is a triangle, and \cref{fig:potential}c shows the potential on it. The integration is over $\prod_xd\phi_x$, and the action is
\begin{equation}\label{eq:Ftheta}
S[\phi]=\sum_{\langle xy\rangle}\Big[\frac{1}{g^2}\,|\phi_x-\phi_y|^2+r(\phi_x,\phi_y)\Big]+\sum_x\big[v(\phi_x)+w(\phi_x)\big],\qquad|\phi|^2=\sum_{j=1}^N\phi_j^2 .
\end{equation}
The first term is the kinetic term of \cref{sec:oneloop}; for $SU(2)$ it is $\frac2{g^2}(\vartheta_x-\vartheta_y)^2$. The function $v=L^4\mathcal V_\kappa$ is the potential at order $g^0$, the one-loop potential of the gluons plus the deformation. What higher orders add to the potential is collected in $w$, and what they add to the kinetic term in $r$. We use four properties.
\begin{enumerate}[leftmargin=*,itemsep=1pt]
\item[(P1)] \emph{Exact symmetry.} The zero-form center symmetry $\Zzero$ acts on $\phi$ as a cyclic permutation of the components, a rotation of $\mathcal A$ that leaves only $\phi=0$ fixed. It is exact at every order: $v$, $w$ and $r$ do not change when it acts on all their arguments.
\item[(P2)] \emph{A unique, non-degenerate minimum.} On $\mathcal A$ the function $v$ is a polynomial of degree four, and by \cref{res:window}(i) $v(\phi)-v(0)\ge c_0\,|\phi|^2$ with $c_0=(\kappa-1)\frac{4\sin^2(\pi/N)}{45N}>0$.
\item[(P3)] \emph{Small corrections.} The function $w$ and its first two derivatives are at most $C_3g^2$. The function $r$ has the form $r(\phi,\phi')=(\phi-\phi')\cdot c(\phi,\phi')\,(\phi-\phi')$ with a matrix $c(\phi,\phi')=c(\phi',\phi)$, and $c$ and its first two derivatives are at most $C_3$.
\item[(P4)] \emph{Compactness.} The set $\mathcal A$ is compact and convex. (Besides its symmetry, the proofs of \cref{res:onestate,res:wayback} use nothing else about it. So they also hold for the smaller simplex in which all gaps are at least $\delta\cdot2\pi/N$, with constants that depend on $\delta$.)
\end{enumerate}
The form of (P3) is what one loop gives. There the stiffness depends on the field, and $\frac1{g^2}$ becomes a matrix $\frac1{g^2}+c(\phi_x,\phi_y)$ with $c$ of order one. (A smooth function that is symmetric in $\phi_x$ and $\phi_y$ and vanishes for $\phi_x=\phi_y$ always has the form of $r$. What does not vanish there belongs to $w$. Terms that reach farther than the nearest neighbor are added in \cref{res:wayback}.)

\paragraph{The result.} By a state we mean a Gibbs state in infinite volume, that is, a probability measure on the fields on $\Z^3$ whose conditional distribution in every finite region, given the field outside, has a density proportional to $e^{-S}$. We measure the distance between sites in the maximum norm.

\begin{apptheorem}{(The holonomy stays at the center-symmetric point) \PROVED}\label{res:onestate}
Let $\kappa>1$, and let the action \eqref{eq:Ftheta} have the properties (P1)--(P4). There are positive numbers $g_0$, $\rho_1$, $c$ and $C$, which depend only on $N$, $\kappa$ and $C_3$, such that the following is true for $g\le g_0$.

\smallskip\noindent(a) \emph{One state.} In infinite volume there is exactly one state. In it $\langle\phi_x\rangle=0$, and $\langle\tr\Omega_x^n\rangle=0$ for every $n$ that is not a multiple of $N$, exactly.

\smallskip\noindent(b) \emph{Large excursions are rare.} In this state ${\rm Prob}\big(|\phi_x|\ge s\big)\le C\,e^{-7s^2/2g^2}$ for $0\le s\le\rho_1$.

\smallskip\noindent(c) \emph{A short memory.} Let $f$ and $f'$ be functions of the field, with $|f|,|f'|\le1$, let $f$ depend on the field at $n$ sites, and let $f'$ depend on it only at distances of at least $d$ from these sites. Then $\big|\langle ff'\rangle-\langle f\rangle\langle f'\rangle\big|\le\frac{C\,n}g\,e^{-c\,g\,d}$.

\smallskip\noindent(d) \emph{The way back.} Whatever the field does outside the cube with center $x$ and half-side $R$, it satisfies $|\phi_x|\le\rho_1$ with a probability of at least $1-g^k$ if $R\ge C_k\,\frac1g\log\frac1g$ and $g\le g_k$, for every $k$, and of at least $1-e^{-c/g^2}$ if $R\ge g^{-4}$.
\end{apptheorem}

\noindent \emph{In words:} the fluctuations leave the holonomy where the deformation has put it. For $SU(2)$ the angle $\vartheta$ fluctuates by about $g/4$ around $\frac\pi2$, as a free massless field on the lattice does; for that field the $7$ in (b) would be $7.9$. The correlation length is at most of order $1/m_\phi$. To show that it is $1/m_\phi$ to leading order one would expand around the massive Gaussian~\cite{GJS1974}, and we do not need this. By (d), $n$ sites that are farther than $2g^{-4}$ from each other are all out of the well with a probability of at most $e^{-cn/g^2}$. And in a finite volume, such as a torus of side $\mathsf L$, the expectation values of local observables differ from those of the state only by terms that are exponentially small in $g\,\mathsf L$. The numbers $g_0$ and $c$ that come out of the proof are tiny, and we have not tried to make them realistic.

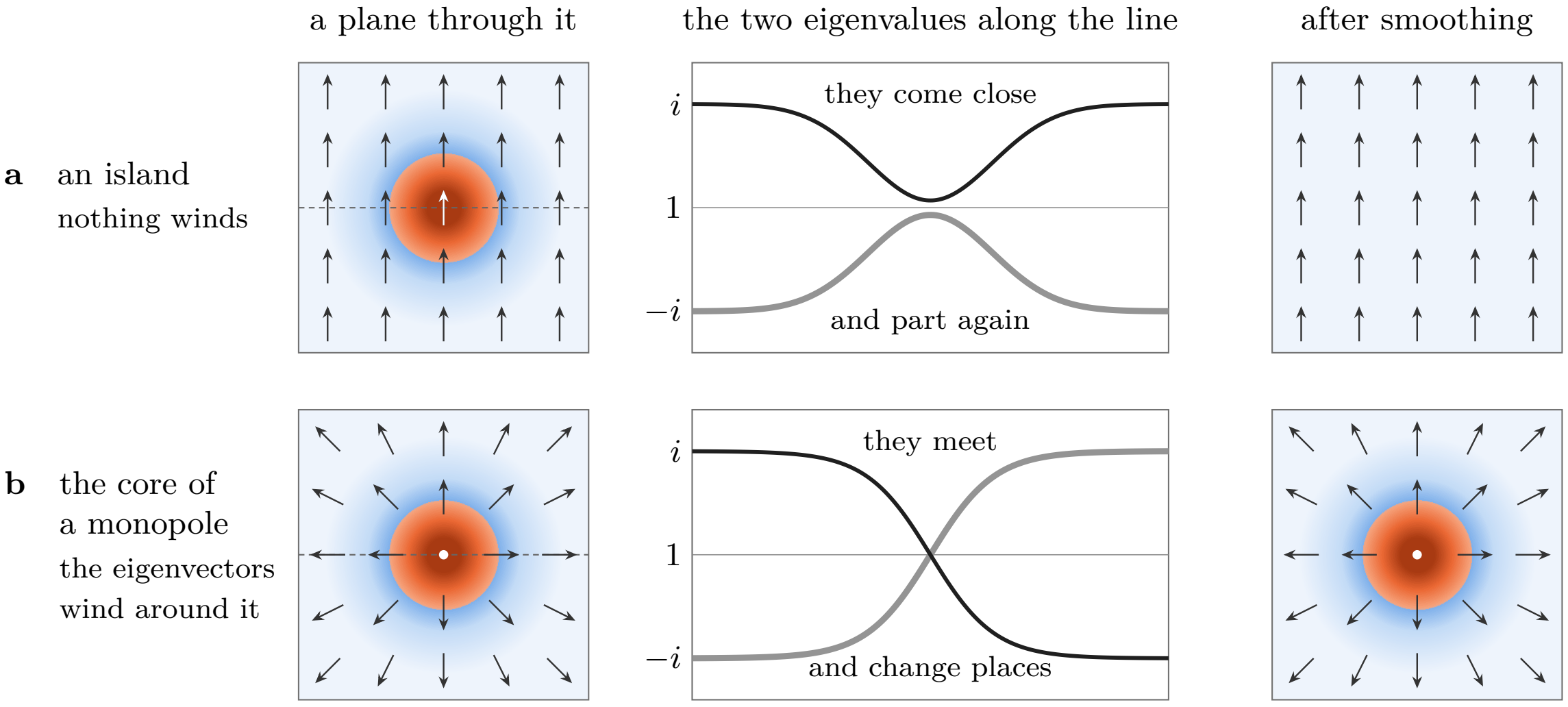
\begin{figure}[!t]
\centering
\begin{tikzpicture}[x=1cm,y=1cm,font=\footnotesize]
\definecolor{chA}{HTML}{EEF4FC}\definecolor{chB}{HTML}{C3DBF6}\definecolor{chC}{HTML}{7FB0EA}
\definecolor{chD}{HTML}{F6A57F}\definecolor{chE}{HTML}{EB6834}\definecolor{chF}{HTML}{A83A12}
\pgfdeclareradialshading{badregion}{\pgfpointorigin}{%
  color(0bp)=(chF); color(3bp)=(chF); color(6.2bp)=(chE); color(9.55bp)=(chD); color(9.65bp)=(chC);
  color(13.5bp)=(chB); color(21bp)=(chA); color(25bp)=(chA); color(50bp)=(chA)}
\tikzset{fr/.style={draw=black!55,line width=0.4pt},
  n/.style={-{Stealth[length=1.15mm,width=0.95mm]},line width=0.45pt,black!80},
  one/.style={black!88,line width=1.1pt},two/.style={black!42,line width=1.7pt},
  lab/.style={anchor=base,inner sep=0pt}}
\def\hs{1.4}%
\def\plane#1{\begin{scope}\clip (-\hs,-\hs) rectangle (\hs,\hs);\fill[chA] (-\hs,-\hs) rectangle (\hs,\hs);
  \ifnum#1=1\relax\shade[shading=badregion] (0,0) circle (1.35);\fi\end{scope}\draw[fr] (-\hs,-\hs) rectangle (\hs,\hs);}
\def\parallels{\foreach \i in {-2,...,2} \foreach \j in {-2,...,2} {\draw[n] (0.56*\i,0.56*\j-0.17) -- ++(0,0.34);}}
\def\hedgehog{\foreach \i in {-2,...,2} \foreach \j in {-2,...,2} {%
  \pgfmathtruncatemacro{\c}{\i*\i+\j*\j}\ifnum\c>0\relax\pgfmathsetmacro{\a}{atan2(\j,\i)}\draw[n] ($(0.56*\i,0.56*\j)+(\a:-0.17)$) -- ($(0.56*\i,0.56*\j)+(\a:0.17)$);\fi}}
\def\xa{4.25}\def\xb{8.95}\def\xc{13.65}\def\yb{-3.35}
\node[lab] at (\xa,1.72) {a plane through it};
\node[lab] at (\xb,1.72) {the two eigenvalues along the line};
\node[lab] at (\xc,1.72) {after smoothing};
\node[anchor=west,align=left,inner sep=0pt] at (0,0.1) {\textbf{a}\quad an island\\[1pt]\phantom{\textbf{a}\quad}{\scriptsize nothing winds}};
\begin{scope}[shift={(\xa,0)}]\plane1\draw[black!60,line width=0.4pt,dash pattern=on 1.6pt off 1.2pt] (-\hs,0) -- (\hs,0);\parallels
  \draw[-{Stealth[length=1.15mm,width=0.95mm]},line width=0.45pt,white] (0,-0.17) -- ++(0,0.34);\end{scope}
\begin{scope}[shift={(\xb,0)}]
  \draw[fr] (-2.3,-\hs) rectangle (2.3,\hs);
  \draw[black!45,line width=0.3pt] (-2.3,0) -- (2.3,0);
  \draw[two] plot[domain=-2.3:2.3,samples=121,smooth] (\x,{-1.0*(1-0.93*exp(-(\x/0.85)^2))});
  \draw[one] plot[domain=-2.3:2.3,samples=121,smooth] (\x,{1.0*(1-0.93*exp(-(\x/0.85)^2))});
  \node[anchor=east,inner sep=1pt] at (-2.36,1.0) {$i$};\node[anchor=east,inner sep=1pt] at (-2.36,0) {$1$};\node[anchor=east,inner sep=1pt] at (-2.36,-1.0) {$-i$};
  \node[align=center,font=\scriptsize] at (0,1.08) {they come close};
  \node[align=center,font=\scriptsize] at (0,-1.10) {and part again};
\end{scope}
\begin{scope}[shift={(\xc,0)}]\plane0\parallels\end{scope}
\node[anchor=west,align=left,inner sep=0pt] at (0,{\yb+0.1}) {\textbf{b}\quad the core of\\\phantom{\textbf{b}\quad}a monopole\\[1pt]\phantom{\textbf{b}\quad}{\scriptsize the eigenvectors}\\\phantom{\textbf{b}\quad}{\scriptsize wind around it}};
\begin{scope}[shift={(\xa,\yb)}]\plane1\draw[black!60,line width=0.4pt,dash pattern=on 1.6pt off 1.2pt] (-\hs,0) -- (\hs,0);\hedgehog
  \fill[white] (0,0) circle (0.045);\end{scope}
\begin{scope}[shift={(\xb,\yb)}]
  \draw[fr] (-2.3,-\hs) rectangle (2.3,\hs);
  \draw[black!45,line width=0.3pt] (-2.3,0) -- (2.3,0);
  \draw[two] plot[domain=-2.3:2.3,samples=121,smooth] (\x,{1.0*tanh(\x/0.62)});
  \draw[one] plot[domain=-2.3:2.3,samples=121,smooth] (\x,{-1.0*tanh(\x/0.62)});
  \node[anchor=east,inner sep=1pt] at (-2.36,1.0) {$i$};\node[anchor=east,inner sep=1pt] at (-2.36,0) {$1$};\node[anchor=east,inner sep=1pt] at (-2.36,-1.0) {$-i$};
  \node[align=center,font=\scriptsize] at (0,1.08) {they meet};
  \node[align=center,font=\scriptsize] at (0,-1.10) {and change places};
\end{scope}
\begin{scope}[shift={(\xc,\yb)}]\plane1\hedgehog\fill[white] (0,0) circle (0.045);\end{scope}
\end{tikzpicture}
\caption{Two kinds of bad regions, drawn for $SU(2)$ and not simulated. The colors are those of \cref{fig:chamber}, from the middle of the chamber (pale) to a wall (dark). The arrows are the unit vector $\hat n$ in $\Omega=e^{i\vartheta\,\hat n\cdot\sigma}$, which fixes the eigenvectors. (a)~An island. On a line through it the two eigenvalues come close and part again. Nothing holds them there, and smoothing the field removes the island. (b)~The core of a smooth monopole. The eigenvectors wind around it, so inside it the eigenvalues have to meet, and on a line through it they change places. Smoothing cannot remove it. The takeaway: both are exponentially rare, but only the monopole is held by a charge.}
\label{fig:islandcore}
\end{figure}

\paragraph{Rare and harmless, rare and essential.} Islands are not the only bad regions. In the core of a monopole the holonomy reaches a wall of the chamber too, and the cores are exponentially rare as well, with a density of order $e^{-S_0}$. So why are they essential, while the islands of \cref{fig:chamber}b are harmless? It is not a matter of how often they occur, because the islands are far more frequent. What matters is whether something holds the field there (\cref{fig:islandcore}).

Nothing holds an island. The neighbors and the potential both pull the field back. To leading order the action has no saddle point besides the vacuum, and smoothing removes every island (\cref{res:nosaddle}). An island is the far tail of the fluctuations around the vacuum, and its price depends on where we draw the line. A monopole is held by its magnetic charge. Around it the eigenvectors of $\Omega$ wind, so in a smooth field two eigenvalues have to meet inside it, and on a line through the core they change places. No smoothing can undo this, as long as the field around the core stays near the middle of the chamber. A monopole is a saddle point with a definite action, $S_0$, and with a steepest-descent cycle of its own. No expansion around the vacuum contains it, and the photons owe it their mass.

This appendix is about the first kind. The regions with magnetic charge are set apart before (\cref{sec:hypotheses}), and they return as the particles of the gas. What is left here is neutral, rare and local, and joins the neutral terms (\cref{app:neutral}).

\begin{figure}[!t]
\centering
\includegraphics[width=\textwidth]{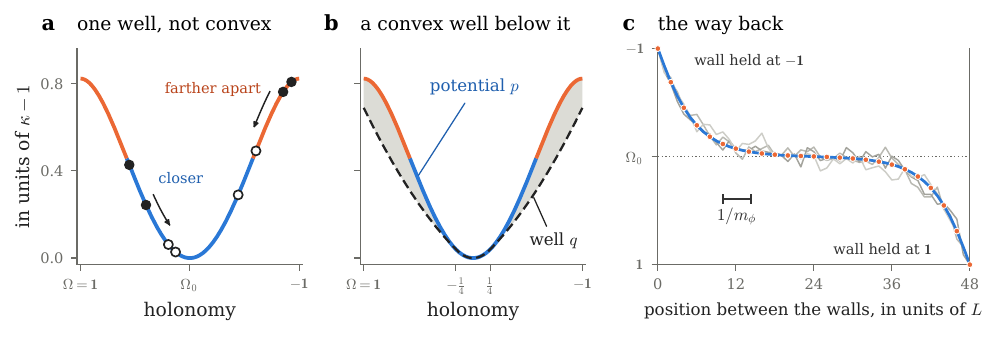}
\caption{Why convexity matters, and the way back, for $SU(2)$. (a)~The potential has its minimum at the center-symmetric $\Omega_0$ and its maxima at the two center elements. Two nearby values roll down (black dots, and a little later white ones). Where the potential bends upward (blue) they come closer to each other, and where it bends downward (orange) they move apart. (b)~The convex well agrees with the potential near the minimum, here for $|u|\le\frac14$, and lies below it elsewhere. The shaded difference is what the proof has to pay for. (c)~The holonomy between two walls that are held at the two center elements, in a simulation with $r=w=0$, at $g=0.4$ and $\kappa=2$: the average over many configurations (dots), the minimum of the action (blue), and one configuration along three lines (gray). The takeaway: a few correlation lengths $1/m_\phi$ from the walls the holonomy is back at $\Omega_0$, whatever the walls say. (Again the simulation is an illustration.)}
\label{fig:onewell}
\end{figure}

\paragraph{The idea.} The potential has one well, but it is not convex. Around the middle of the chamber it bends upward. Near the corners, where it has its maxima, it bends downward. Perturbation theory never notices this, because it sees only the bottom of the well. Why does a proof have to care? Suppose that the potential were convex everywhere. Then two fields with different boundary values would approach each other like two solutions of a massive Laplace equation, and we would be done: there would be one state, with small fluctuations. Where the potential bends downward this fails, because there two nearby values of the field move apart (\cref{fig:onewell}a). And nothing forbids the field to go there. So we have to show that it rarely does.

An argument site by site does not work, and it is worth saying why. A region in which the field sits at a distance $\rho$ from the minimum costs only about $(\kappa-1)\rho^2$ per site, a number of order one, which does not beat the $C^n$ connected regions of $n$ sites. The gradient at the edge of the region costs more, but not if the field varies slowly there. And at the boundary of a box the field may be anywhere, even at a center element, where the potential has its maximum. So we do not count regions. We compare the potential with a convex well, which lies below it and agrees with it near the minimum (\cref{fig:onewell}b). In the convex well two fields do approach each other. Of whatever the true field has in excess of the well, at most one third gets through a layer of thickness $\sim1/g$, and after $\log\frac1g$ layers nothing visible is left. This is the way back (\cref{fig:onewell}c).

\begin{figure}[!t]
\centering
\begin{tikzpicture}[x=0.0962cm,y=0.0962cm,font=\footnotesize]
\definecolor{same}{RGB}{42,120,214}
\definecolor{differ}{RGB}{235,104,52}
\tikzset{eq/.style={fill=same!22},no/.style={fill=differ!55},bx/.style={draw=black!85,line width=0.6pt},
  then/.style={-{Stealth[length=1.6mm,width=1.4mm]},line width=0.7pt,black!70}}
\begin{scope}[shift={(0,0)}]
\node[anchor=base west,inner sep=0pt] at (-8,30.2) {\textbf{a}\enspace one from each state};
\fill[no] (-8,-8) rectangle (28,28);
\node[align=center] at (10,10) {may differ\\everywhere};
\draw[then] (28.9,10) -- (33.5,10);
\end{scope}
\begin{scope}[shift={(42.4,0)}]
\node[anchor=base west,inner sep=0pt] at (-8,30.2) {\textbf{b}\enspace redrawn in squares};
\begin{scope}
\clip (-8,-8) rectangle (28,28);
\fill[no] (-8,-8) rectangle (28,28);
\foreach \i in {-20,0,20} \foreach \j in {-20,0,20} {\fill[eq] (\i+2,\j+2) rectangle (\i+18,\j+18);}
\foreach \i in {-20,0,20} \foreach \j in {-20,0,20} {\draw[bx] (\i+1,\j+1) rectangle (\i+19,\j+19);}
\end{scope}
\node at (10,13.6) {equal};
\node[font=\scriptsize] (d) at (10,6.8) {may differ};
\draw[black!70,line width=0.4pt] (10,4.6) -- (10,0.6);
\draw[then] (28.9,10) -- (33.5,10);
\end{scope}
\begin{scope}[shift={(84.8,0)}]
\node[anchor=base west,inner sep=0pt] at (-8,30.2) {\textbf{c}\enspace around the edges};
\begin{scope}
\clip (-8,-8) rectangle (28,28);
\fill[eq] (-8,-8) rectangle (28,28);
\foreach \i in {0,20} \foreach \j in {0,20} {
  \fill[no] (\i-6,\j-2) rectangle (\i+6,\j+2);
  \fill[no] (\i-2,\j-6) rectangle (\i+2,\j+6);
  \fill[no] (\i-3,\j+5) rectangle (\i+3,\j+6);
  \fill[no] (\i-3,\j-6) rectangle (\i+3,\j-5);
  \fill[no] (\i+5,\j-3) rectangle (\i+6,\j+3);
  \fill[no] (\i-6,\j-3) rectangle (\i-5,\j+3);}
\foreach \i in {0,20} \foreach \j in {-20,0,20} {
  \draw[bx] (\i-3,\j+5) rectangle (\i+3,\j+15);
  \draw[bx] (\j+5,\i-3) rectangle (\j+15,\i+3);}
\end{scope}
\node at (10,10) {equal};
\draw[then] (28.9,10) -- (33.5,10);
\end{scope}
\begin{scope}[shift={(127.2,0)}]
\node[anchor=base west,inner sep=0pt] at (-8,30.2) {\textbf{d}\enspace around the vertices};
\begin{scope}
\clip (-8,-8) rectangle (28,28);
\fill[eq] (-8,-8) rectangle (28,28);
\foreach \i in {0,20} \foreach \j in {0,20} {\draw[bx] (\i-7,\j-7) rectangle (\i+7,\j+7);}
\end{scope}
\node at (10,10) {equal everywhere};
\end{scope}
\end{tikzpicture}
\caption{Could there be two states? Take one field from each, and redraw the two together in one box after the other, here in two dimensions. Blue is where they are equal, orange is where they may differ. (a)~At the start they may differ everywhere. (b)~In the squares they become equal, except near the boundary. (c)~The strips around the edges have their long sides in the blue region, and so the two fields become equal in them, except near the two ends. (d)~The squares around the vertices have their whole boundary in the blue region, and nothing orange is left. In three dimensions the order is: cubes, plates around the faces, tubes around the edges, cubes around the vertices. The takeaway: after one round the two fields are equal, up to rare accidents, whatever they were before. So the two states were one.}
\label{fig:rounds}
\end{figure}
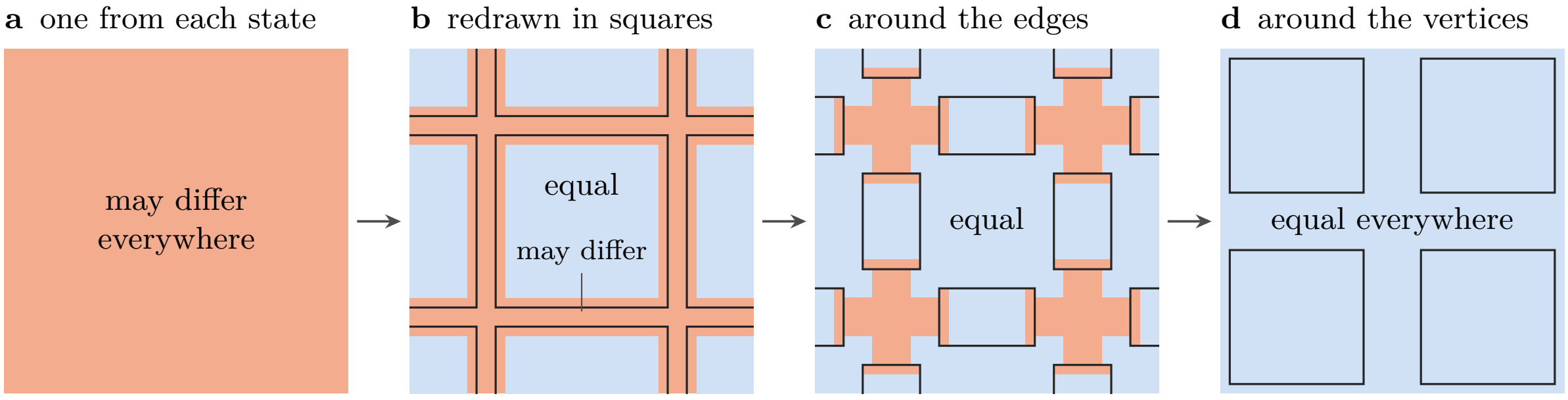

Could there still be two states? Take one field from each. Far from a boundary both are in the well and almost equal, whatever their boundary values are, and there we can make them exactly equal at next to no price. We do this in one box after the other, in an order for which the places where the two fields may still differ are always far from what we want to make equal next (\cref{fig:rounds}). One round of this makes two arbitrary fields equal everywhere, up to rare accidents, and a difference that survives many rounds needs an accident in each of them. So there is only one state.

\medskip\noindent\emph{Proof.} A box is the set of sites in a product of three intervals. For a box $V$ let $|V|$ be the number of its sites, and $\partial V$ the set of their neighbors outside $V$. We write $\mu_V^\xi$ for the probability measure on the fields in $V$ with density proportional to $e^{-S}$, where the field on $\partial V$ is fixed to values $\xi$ in $\mathcal A$, and $\mu(f)$ for the mean of $f$ in a measure $\mu$. What a field has in excess of a length $s$ we measure by $\chi_s(\phi)=(|\phi|-s)_+^2$. The numbers $\varepsilon$, $\rho_1$, $\rho_2$ and $C$, $C_1$, $C_2$ are positive and depend only on $N$, $\kappa$ and $C_3$, and $C$ may change from line to line. ``For small $g$'' means for $g$ below a number that depends only on these and, where it appears, on the power $k$.

\smallskip\noindent\emph{Step 1: a convex field under the true one.} Let $p$ be $v+w$ minus its value at $\phi=0$. We compare $S$ with the action $\hat S$ that has $q$ in place of $p$ and $\hat r$ in place of $r$:
\begin{gather}
q(\phi)=\max_{|z|\le\rho_1}\Big[p(z)+\nabla p(z)\cdot(\phi-z)+\frac\varepsilon2|\phi-z|^2\Big],\\
\hat r(\phi,\phi')=b\Big(\frac{|\phi-\phi'|}{\rho_2}\Big)\,r(\phi,\phi')-C\,\big(|\phi-\phi'|-\rho_2\big)_+^3 ,
\end{gather}
where $b$ is a smooth function that is $1$ on $[0,1]$ and $0$ on $[2,\infty)$. We choose $\varepsilon$ small, then $\rho_2$ small, then this $C$ large, and at last $\rho_1\le\frac12\rho_2$ small.

The function $q$ is the convex well. It is a maximum of functions that are $\frac\varepsilon2|\phi|^2$ plus something linear, so $q-\frac\varepsilon2|\phi|^2$ is convex. All these paraboloids lie below $p$: near the minimum because $p$ is more convex than they are, and farther out because there $p\ge\frac12c_0|\phi|^2$, while they have hardly begun to rise. The one with $z=\phi$ shows that $q=p$ for $|\phi|\le\rho_1$, and the one with $z=\rho_1\phi/|\phi|$ shows that $p-q\le C\,\chi_{\rho_1}$ everywhere.

The function $\hat r$ is there because $r$ can spoil the convexity where the field is steep. It is equal to $r$ for $|\phi-\phi'|\le\rho_2$, and $0\le r-\hat r\le C\,(|\phi-\phi'|-\rho_2)_+^2$. (Where $b<1$ the function $r$ may be negative. But $1-b(t)$ is at most a constant times $(t-1)_+^3$, and so the last term of $\hat r$ makes up for it if $C$ is large compared with $C_3\rho_2^{-3}$.) Its second derivatives are bounded. Let $\partial_1$ and $\partial_2$ be the derivatives with respect to the two arguments. Then $\partial_1(\partial_1+\partial_2)\hat r$ is even small, and we take $\rho_2$ so small that it is at most $\frac\varepsilon{100}$. Indeed, $\partial_1+\partial_2$ shifts both fields together and does not see a function of $\phi-\phi'$. It acts only on the matrix $c$, and what it leaves is zero for $|\phi-\phi'|\ge2\rho_2$ and has derivatives of order $\rho_2$.

So $\hat S\le S$. Since $|\phi_x-\phi_y|-\rho_2\le(|\phi_x|-\rho_1)_++(|\phi_y|-\rho_1)_+$, the difference $\mathcal E=S-\hat S$ obeys, for a field in $V$ with boundary values $\xi$,
\begin{equation}\label{eq:excess}
0\ \le\ \mathcal E\ \le\ C_1\Big[\sum_{x\in V}\chi_{\rho_1}(\phi_x)+\sum_{y\in\partial V}\chi_{\rho_1}(\xi_y)\Big].
\end{equation}
The true field differs from the convex one only where it has left the well. This is the only place where the shape of the potential enters.

\smallskip\noindent\emph{Step 2: a field in a convex well.} Let $\mathcal J\subseteq\mathcal A$ be closed, convex and invariant under $\Zzero$, for instance a small ball $|\phi|\le a$, and let $\hat q$ be an invariant function such that $\hat q-\frac\eta2|\phi|^2$ is convex, with $\eta\ge\frac\varepsilon2$. We write $\nu_V^\xi$ for the measure on the fields in $V$ with values in $\mathcal J$ and with a density proportional to $e^{-\hat S}$, where $\hat q$ takes the place of $q$. The boundary values $\xi$ may still be anywhere in $\mathcal A$. Let $m^2=\frac12\eta\,g^2$, and for $y\in\partial V$ let $H_V(\,\cdot\,,y)$ be the solution in $V$ of the massive Laplace equation $(-\Delta+m^2)h=0$ with boundary value $1$ at $y$ and $0$ elsewhere, where $(\Delta h)_x=\sum_{z\sim x}(h_z-h_x)$. We need two facts, for small $g$.
\begin{enumerate}[leftmargin=*,itemsep=1pt]
\item[(i)] The fields for two boundary values $\xi$ and $\xi'$ can be realized together, that is, on one probability space, in such a way that, with probability one, $|\phi_x-\phi_x'|^2\le\sum_{y\in\partial V}H_V(x,y)\,|\xi_y-\xi_y'|^2$ for all $x\in V$. For $\xi'=0$ the mean of $\phi'_x$ vanishes by symmetry, and so $|\nu_V^\xi(\phi_x)|^2\le\sum_{y}H_V(x,y)\,|\xi_y|^2$.
\item[(ii)] The probability that $\phi_x$ differs from its mean in $\nu_V^\xi$ by $t$ or more is at most $C\,e^{-3.7\,t^2/g^2}$.
\end{enumerate}
For (i) let both fields follow the Langevin equation $d\phi_x=-\nabla_{\!x}\hat S\,d\tau+\sqrt2\,dB_x$, reflected at the walls of $\mathcal J$, from the same initial field and with the same noise $B$. (Two interfaces that feel the same noise are a standard tool~\cite{FunakiSpohn1997}. The equation has a unique solution because $\mathcal J$ is convex~\cite{Tanaka1979}. Where $\hat q$ is not smooth we smooth it a little, which keeps it convex, and undo this at the end.) The noise drops out of the equation for the difference $D_x=\phi_x-\phi'_x$, where $D_y=\xi_y-\xi'_y$ on $\partial V$, and the walls only push the two fields together. The link between $x$ and its neighbor $z$ contributes to the difference of the two forces $\frac2{g^2}(D_x-D_z)$ and, from $\hat r$, the terms $\partial_1(\partial_1+\partial_2)\hat r\,D_x-\partial_1\partial_2\hat r\,(D_x-D_z)$, averaged over the straight line between the two fields. So
\begin{equation}
\frac12\frac{d}{d\tau}|D_x|^2\ \le\ -\frac2{g^2}\sum_{z\sim x}D_x\cdot(D_x-D_z)-\Big(\eta-\frac{6\,\varepsilon}{100}\Big)|D_x|^2+C\sum_{z\sim x}|D_x|\,|D_x-D_z| .
\end{equation}
Now $2D_x\cdot(D_x-D_z)=|D_x|^2-|D_z|^2+|D_x-D_z|^2$. The last square comes with the large coefficient $\frac1{g^2}$, and it takes care of the last sum, up to $O(g^2)\,|D_x|^2$. (This is why we look at squares. They make it harmless that the stiffness depends on the field.) So for small $g$
\begin{equation}
\frac{g^2}2\,\frac{d}{d\tau}|D_x|^2\ \le\ \sum_{z\sim x}\big(|D_z|^2-|D_x|^2\big)-m^2|D_x|^2 .
\end{equation}
The right side of (i) solves this equation and does not depend on $\tau$. At the start it is not smaller than $|D_x|^2=0$, and so it never is. The same inequality, for $\xi=\xi'$ and two different initial fields, shows that the initial field is forgotten. So the distributions of the two fields converge to $\nu_V^\xi$ and $\nu_V^{\xi'}$. Their joint distribution has a limit point, by compactness, and there the bound still holds.

For (ii), the second derivative of the action in the direction of a change $\psi$ of the field is at least $(1-g)\,\frac2{g^2}\sum_{\langle xy\rangle}|\psi_x-\psi_y|^2$, for the same reasons. By the Brascamp--Lieb inequality~\cite{BrascampLieb1976} the exponential moments of a component of $\phi_x-\nu_V^\xi(\phi_x)$ are at most those of a free massless field with this stiffness, whose variance in three dimensions is less than $0.127\,g^2$ for small $g$. So for the component in a given direction the bound holds with $3.9$ in the exponent. To pass to the length of the vector we use finitely many directions, at the price of a constant and of a little in the exponent.

\smallskip\noindent\emph{Step 3: the way back.} From here on $m=\frac g2\sqrt{\varepsilon}$, which is the $m$ of Step 2 for $\eta=\frac\varepsilon2$. We first show that for every box $V$, all boundary values $\xi$, and $0\le s'<s\le\rho_1$
\begin{equation}\label{eq:onecube}
\mu_V^\xi\Big(\sum_{x\in V}\chi_s(\phi_x)\Big)\ \le\ C_2\,\Big[\frac1m\sum_{y\in\partial V}\chi_{s'}(\xi_y)+g^2e^{-3.7(s-s')^2/g^2}\,|V|\Big].
\end{equation}
Let $\nu$ be the measure of Step 2 with $\hat q=q$ and $\mathcal J=\mathcal A$. With respect to it $\mu_V^\xi$ has a density proportional to $e^{-\mathcal E}$. Let $Y=\sum_{x\in V}\chi_s(\phi_x)$ and $\lambda=\frac\varepsilon4$. By Jensen's inequality the relative entropy of $\mu_V^\xi$ with respect to $\nu$ is at most $\nu(\mathcal E)$. The entropy inequality and \eqref{eq:excess} then give
\begin{equation}
\lambda\,\mu_V^\xi(Y)\ \le\ \log\nu\big(e^{\lambda Y}\big)+\nu(\mathcal E)\ \le\ \int_0^\lambda\nu_t(Y)\,dt+C_1\Big[\nu(Y)+\sum_{y\in\partial V}\chi_{s'}(\xi_y)\Big],
\end{equation}
where $\nu_t$ has a density proportional to $e^{tY}$ with respect to $\nu$. This is again a field in a convex well: the second derivative of $\chi_s$ is at most $2$, so Step 2 applies to $\hat q=q-t\chi_s$, with $\eta=\frac\varepsilon2$, for all $0\le t\le\lambda$. Compare the boundary values $\xi$ with the values $\xi'$ that we get when we shorten every $\xi_y$ that is longer than $s'$ to the length $s'$. By (i) the mean of $\phi_x$ for $\xi'$ is at most $s'$ long, because $\sum_yH_V(x,y)\le1$. The square of the difference between the means for $\xi$ and $\xi'$ is at most $\sum_yH_V(x,y)\,\chi_{s'}(\xi_y)$. Together with (ii)
\begin{equation}
\nu_t\big(\chi_s(\phi_x)\big)\ \le\ 2\sum_yH_V(x,y)\,\chi_{s'}(\xi_y)+C\,g^2e^{-3.7(s-s')^2/g^2}.
\end{equation}
Next we sum over $x$, and use that $\sum_{x\in V}H_V(x,y)\le\frac1m$. To see this, replace the box by the half-space behind the face next to $y$, which can only make $H$ larger. There the sum over the sites at distance $d$ from the boundary plane is $e^{-\hat md}$, where $2\sinh\frac{\hat m}2=m$, and $\sum_{d\ge1}e^{-\hat md}\le\frac1m$. This gives \eqref{eq:onecube}.

Now we iterate. Let $n=\lceil(k+1)\log\frac1g\rceil$ and $\ell=\lceil3C_2/m\rceil$ (we take $C_2\ge1$), and let $R_k=n\ell$. This is a length of order $\frac1g\log\frac1g$. Let $Q\subseteq V$ be boxes, and let $|\xi_y|\le a\le\frac12\rho_1$ for all $y\in\partial V$ that are no farther than $R_k$ from $Q$. (If there are none, take $a=0$.) Then for small $g$
\begin{equation}\label{eq:wayback}
\mu_V^\xi\big(\,|\phi_x|>a+\tfrac14\rho_1\ \text{for some }x\in Q\,\big)\ \le\ g^k\,|V| .
\end{equation}
To see this, let $V_j$ be the box of all sites of $V$ that are no farther than $(n-j)\ell$ from $Q$, so that $V_n=Q$, let $s_j=a+\frac jn\,\frac{\rho_1}8$, and let $e_j$ be the mean of $\sum_{x\in V_j}\chi_{s_j}(\phi_x)$ in $\mu_V^\xi$. Between $V_{j+1}$ and $V_j$ there are $\ell$ nested boxes, those of the sites of $V$ that are no farther than $t$ from $Q$, with $(n-j-1)\ell\le t<(n-j)\ell$. The boundary of each consists of sites of $V_j$, different ones for different boxes, and of sites $y$ of $\partial V$ that are no farther than $R_k$ from $Q$, where $\chi_{s_j}(\xi_y)=0$. We use \eqref{eq:onecube} for each of these boxes, given the field outside it, with $s'=s_j$ and $s=s_{j+1}$, and average over the $\ell$ boxes:
\begin{equation}
e_{j+1}\ \le\ \frac{C_2}{m\,\ell}\,e_j+C_2\,g^2e^{-\rho_1^2/18n^2g^2}\,|V|\ \le\ \frac13\,e_j+C_2\,g^2e^{-\rho_1^2/18n^2g^2}\,|V|.
\end{equation}
Of the excess that enters a layer at most one third leaves it. At the start $e_0\le C|V|$, and $3^{-n}\le g^{1.09(k+1)}$. If $|\phi_x|>a+\frac14\rho_1$, then $\chi_{s_n}(\phi_x)\ge\frac1{64}\rho_1^2$. So the probability in \eqref{eq:wayback} is at most $\frac{64}{\rho_1^2}\,e_n$, and this is less than $g^k|V|$ for small $g$.

For $Q=\{x\}$, $a=0$, and with $k+4$ in place of $k$, this is the first half of (d), since the cube $V$ with center $x$ and half-side $R_{k+4}$ has $|V|\le g^{-4}$. For the second half let $V$ be the cube with center $x$ and half-side $\lfloor g^{-4}\rfloor$, and consider the cubes $W_1\supset W_2\supset\cdots$ in it with the same center, each with a half-side smaller by $R_{13}+1$ than the one before, beginning with $W_0=V$. There are more than $g^{-2}$ of them. Whatever the field does outside $W_{i-1}$, and there lie the boundaries of all the larger cubes, by \eqref{eq:wayback}, for $W_{i-1}$ in place of $V$ and with $\partial W_i$ in $Q$, it has $|\phi|\le\frac14\rho_1$ on all of $\partial W_i$, except with a probability of at most $g^{13}|V|\le9g$. So the probability that this fails for all $i$ is at most $(9g)^{g^{-2}}$. If it is true for some $i$, then \eqref{eq:onecube} for $W_i$, with $s'=\frac14\rho_1$ and $s=\frac12\rho_1$, bounds the probability of $|\phi_x|>\rho_1$ by $\frac4{\rho_1^2}\,C_2\,g^2e^{-\rho_1^2/5g^2}\,|V|$. We sum over $i$, and (d) is proved.

\smallskip\noindent\emph{Step 4: two fields are made equal.} Let $\mathsf r=4R_{20}$, again a length of order $\frac1g\log\frac1g$. Let $V$ be a box with sides of at most $40\,\mathsf r$, so that $|V|\le g^{-4}$ for small $g$, and let $\Gamma$ be a union of faces of $\partial V$. Let $\xi$ and $\xi'$ be boundary values that are equal outside $\Gamma$, with $|\xi_y|\le a\le\frac12\rho_1$ there. We claim that for small $g$ the fields for $\xi$ and $\xi'$ can be realized together in such a way that, except with a probability of at most $g^{10}$,
\begin{equation}\label{eq:equal}
\phi_x=\phi'_x\quad\text{and}\quad|\phi_x|\le a+\tfrac14\rho_1\qquad\text{for all }x\in V\text{ that are farther than }\mathsf r\text{ from }\Gamma .
\end{equation}
Draw the two fields independently at first, and let $V^{(j)}$ be the box of all $x\in V$ that are farther than $jR_{20}$ from $\Gamma$. By \eqref{eq:wayback} with $Q=V^{(1)}$ the two fields are at most $a+\frac14\rho_1$ long on $V^{(1)}$, except with a probability of $2g^{20}|V|$. If so, we draw them anew in the box of all $x\in V$ that are farther than $R_{20}+1$ from $\Gamma$, given the field elsewhere, and given that they do not leave this ball. This is a field of Step 2: $\mathcal J$ is the ball, $\hat q=p$, and $\hat r=r$ because $2\rho_1\le\rho_2$. By (i) we can draw the two together so that they are extremely close on $V^{(2)}$: there $|\phi_x-\phi'_x|^2\le24\,\rho_1^2\,e^{-\hat m(R_{20}-1)}\le g^{40}$, by comparison with a half-space for each face in $\Gamma$. Then we draw them anew once more, on $V^{(3)}$, now given only the field elsewhere. The boundary values of the two fields on $\partial V^{(3)}$ differ by at most $g^{20}$. So their actions in $V^{(3)}$ differ by at most $g^{13}$, and their distributions by at most $2g^{13}$ in total variation. So we can draw the two fields so that they are equal on $V^{(3)}$, except with a probability of $2g^{13}$. None of this changes the distribution of $\phi$ or that of $\phi'$. (Whether the fields are drawn anew the first time depends on both of them. But at that moment they are independent, and what $\phi'$ does says nothing about $\phi$. The second time they are drawn anew in any case.) So in the end we can use \eqref{eq:wayback} again for the lengths. This proves the claim. (The couplings can be chosen as measurable functions of the boundary values, because those with the property (i) form a compact set, and this property survives when boundary values converge.)

Now we cover the lattice by such boxes. Let $d_i$ be the distance of the coordinate $x_i$ from the nearest multiple of $40\,\mathsf r$, so that $0\le d_i\le20\,\mathsf r$. In one \emph{round} we draw two fields anew in boxes of four kinds, one kind after the other:
\begin{enumerate}[leftmargin=2.2em,itemsep=1pt,topsep=2pt,label=\arabic*.]
\item the cubes in which all $d_i>\mathsf r$, with $\Gamma=\partial V$;
\item the plates around their faces, in which one $d_i<3\,\mathsf r$ and the two others are $>5\,\mathsf r$; here $\Gamma$ is the rim;
\item the tubes around their edges, in which two $d_i<7\,\mathsf r$ and the third is $>9\,\mathsf r$; here $\Gamma$ consists of the two ends;
\item the cubes around their vertices, in which all $d_i<11\,\mathsf r$; here $\Gamma$ is empty.
\end{enumerate}
Boxes of one kind are farther than $\mathsf r$ from each other. In every box we draw the two fields together, given their values outside: equal if they agree on the whole boundary (this too realizes \eqref{eq:equal}), as in \eqref{eq:equal} if they do not but its assumptions are true, and independently otherwise. For the plates, the tubes and the cubes around the vertices the assumptions are provided by what was done before, because $\partial V$ outside $\Gamma$ lies where the two fields have already been made equal.\footnote{After the first kind the two fields are equal where all $d_i>2\,\mathsf r$. After the second they are equal also where, for instance, $d_1<3\,\mathsf r$ and $d_2,d_3>6\,\mathsf r$, and after the third where $d_1,d_2<7\,\mathsf r$ and $d_3>10\,\mathsf r$. Outside a plate, but not behind its rim, for instance $d_1\ge3\,\mathsf r$ and $d_2,d_3>5\,\mathsf r$, and so all $d_i>2\,\mathsf r$. Outside a tube, but not behind its ends, for instance $d_1\ge7\,\mathsf r$ and $d_3>9\,\mathsf r$. If $d_2<3\,\mathsf r$, such a site lies in a plate and farther than $\mathsf r$ from its rim; if $d_2\ge3\,\mathsf r$, it lies in no plate, and all $d_i>2\,\mathsf r$. A site outside all cubes around vertices has for instance $d_1\ge11\,\mathsf r$. If $d_2,d_3<7\,\mathsf r$, it lies in a tube and farther than $\mathsf r$ from its ends. If not, say $d_3\ge7\,\mathsf r$, then it lies in no tube, and either $d_2<3\,\mathsf r$, in a plate and farther than $\mathsf r$ from its rim, or all $d_i>2\,\mathsf r$ in no plate. The bounds on the length are $a=0$, $\frac14\rho_1$ and $\frac12\rho_1$ for the first three kinds. The cubes around the vertices need none, because there the two fields agree on the whole boundary.} So after one round the two fields are equal everywhere, whatever they were before (\cref{fig:rounds}), unless there was an accident, that is, a box in which the assumptions of \eqref{eq:equal} are true and its conclusion is not. In a given box this has a probability of at most $g^{10}$, whatever happened before.

Let the field be given on a set $\mathsf B$ of sites, and compare two sets of given values. We do this in a large cube, count all sites outside the cube as part of $\mathsf B$, and let the cube grow at the end. We start with two independent fields that have the given values, and do one round after the other, leaving out all boxes that are not farther than $\mathsf r$ from $\mathsf B$. The distribution of each of the two fields remains what it was. Let $a_t(x)$ be the probability that the two fields differ at $x$ after $t$ rounds. If $x$ is farther than $1000\,\mathsf r$ from $\mathsf B$, a difference at $x$ takes two things: an accident not far from $x$ in the last round, and before that round a difference somewhere within the distance $1000\,\mathsf r$ of $x$, because where the two fields agree around a box they remain equal. Whatever the fields were before the round, the accident has a probability of at most $g^9$. So
\begin{equation}\label{eq:recursion}
a_t(x)\ \le\ \sum_z\gamma_{xz}\,a_{t-1}(z),\qquad\gamma_{xz}=\begin{cases}g^9&\text{for }|x-z|\le1000\,\mathsf r,\\0&\text{otherwise.}\end{cases}
\end{equation}
The sum has at most $g^{-4}$ terms. Let $\mathsf m=\frac1{1000\,\mathsf r}\log\frac1g$, which is at least $c\,g$. Then $a_t(x)\le2^{-t}+\frac1g\,e^{-\mathsf m\,{\rm dist}(x,\mathsf B)}$, by induction. For if $x$ is no farther than $1000\,\mathsf r$ from $\mathsf B$, the last term is at least $1$. And if it is farther, the bounds for the sites $z$ are larger than what we want for $x$ by a factor of at most $\frac2g$, while the $\gamma_{xz}$ add up to at most $g^5$. So for large $t$
\begin{equation}\label{eq:coupled}
{\rm Prob}\big(\phi_x\ne\phi'_x\big)\ \le\ \frac2g\,e^{-c\,g\,{\rm dist}(x,\mathsf B)} .
\end{equation}
That one finite volume can decide this is an old observation~\cite{Simon1980,DobrushinShlosman1985}, and so is the idea to follow a disagreement back to where it came from~\cite{BergMaes1994}.

Take for $\mathsf B$ the outside of a cube that grows. By \eqref{eq:coupled} any two states give the same expectation values. There is a state, by compactness. Being the only one, it is translation invariant and invariant under $\Zzero$, and this is (a). For (c) let $\mathsf B$ be the set of sites on which $f'$ depends. By \eqref{eq:coupled} the mean of $f$, given the field on $\mathsf B$, varies by at most $\frac{4n}g\,e^{-c\,g\,d}$ when the given field varies, and so the covariance of $f$ and $f'$ is at most this large.

\smallskip\noindent\emph{Step 5: large excursions.} We average \eqref{eq:onecube} in the state, with $s'=0$, divide by $|V|$, and let $V$ grow. The boundary term disappears, and $\langle\chi_s(\phi_x)\rangle\le C_2\,g^2e^{-3.7s^2/g^2}$. If $|\phi_x|\ge s>g$, then $\chi_{s-g}(\phi_x)\ge g^2$. So ${\rm Prob}(|\phi_x|\ge s)\le C_2\,e^{-3.7(s-g)^2/g^2}\le C\,e^{-3.5s^2/g^2}$, and for $s\le g$ there is nothing to prove. This is (b), and the proof is complete.\qedbox

\paragraph{Tails, and the other fields.} What the W bosons leave behind does not stop at the nearest neighbor. It has tails, which fall off exponentially and may have either sign. And the holonomy feels the photons and the monopoles. The terms that couple it to them are small and local, but for a given configuration of the other fields they need not be symmetric, and they need not be the same everywhere. The argument does not mind.

\begin{apptheorem}{(The same, with tails and with other fields present) \PROVED}\label{res:wayback}
Let $\kappa>1$, and let the action \eqref{eq:Ftheta} have the properties (P1)--(P4). Let $\mu>0$, and add to the action terms $R_A$, where $A$ runs over all finite sets of sites and $R_A$ is a function of the holonomy in $A$. Let $\|R_A\|$ be a bound on $|R_A|$ and on its first two derivatives, with respect to the holonomy at one or at two sites of $A$. There is a number $\varepsilon_3>0$, which depends only on $N$, $\kappa$ and $\mu$, such that the following is true for small $g$.

\smallskip\noindent(a) \emph{Tails.} Let the $R_A$ be invariant under $\Zzero$ and under translations, and let $\sum_{A\ni x}e^{\mu\,{\rm diam}A}\,\|R_A\|\le\varepsilon_3$. Then all of \cref{res:onestate} remains true.

\smallskip\noindent(b) \emph{Other fields.} Let there be further terms of this kind, which need not respect $\Zzero$ and which may depend on the position and on other fields that are held fixed. Let the same sum over these terms be at most $C_3\,g$ for every $x$. Then for the given other fields there is exactly one state of the holonomy, and \textup{(c)} and \textup{(d)} of \cref{res:onestate} remain true.

\smallskip\noindent The constants, and what ``small $g$'' means, now depend on $\mu$ too.
\end{apptheorem}

\noindent In (a) the tails have to be small, but not small with $g$. (The sets $A$ may consist of one or two sites. So the corrections to the potential and to the kinetic term, too, may be larger than (P3) says, as long as they are small.) One loop leaves terms of order one that couple the gradients at larger distances. But we are free to choose the lattice. On one whose spacing is a large multiple of $L$, the same for all $g$, the terms that reach farther than the nearest neighbor are as small as we like, and in \eqref{eq:Ftheta} only constants change.

\medskip\noindent\emph{Proof.} We go through the steps once more, now with the $R_A$ as a part of $\hat S$. In $\mathcal E=S-\hat S$ they cancel, and \eqref{eq:excess} remains as it is. Let $b_{xz}$ be the sum of $\|R_A\|$ over all $A$ that contain both $x$ and $z$. It falls off exponentially with $|x-z|$, and $\sum_zb_{xz}\le C\varepsilon_3+O(g)$.

\smallskip\noindent\emph{Step 2.} In the first inequality for $|D_x|^2$ the new terms add at most $\sum_zb_{xz}|D_x|\,|D_z|\le\frac12\sum_zb_{xz}\big(|D_x|^2+|D_z|^2\big)$, where $z$ runs over all sites and $D_z=\xi_z-\xi_z'$ outside $V$. We have used only a part of the mass term, and so for small $\varepsilon_3$ the second inequality becomes
\begin{equation}
\frac{g^2}2\,\frac{d}{d\tau}|D_x|^2\ \le\ \sum_{z}J_{xz}\big(|D_z|^2-|D_x|^2\big)-m^2|D_x|^2,\qquad J_{xz}={\mathbf 1}_{z\sim x}+\tfrac12\,g^2\,b_{xz} .
\end{equation}
The massive Laplace equation belongs to a random walk that steps to each neighbor at the rate $1$ and is killed at the rate $m^2$. Now the walk also makes jumps over larger distances, but only rarely. Let $H_V(x,y)$ be the probability that the walk that starts at $x$ leaves $V$ by a step to $y$, which can be any site outside $V$. With this $H_V$ (i) remains true, and for small $g$
\begin{equation}\label{eq:walk}
\sum_yH_V(x,y)\le1,\quad\ \sum_{x\in V}H_V(x,y)\le\frac Cm\,e^{-\frac\mu2\,{\rm dist}(y,V)},\quad\ \sum_{|y-x|\ge d}H_V(x,y)\le6\,e^{-\frac12md} .
\end{equation}
The first bound is clear. For the third, a function $h\ge0$ that satisfies $\sum_{z'}J_{zz'}(h_{z'}-h_z)\le m^2h_z$ for $z\in V$ also satisfies $\sum_yH_V(x,y)h_y\le h_x$. We take $h_z=\sum_{i}\cosh\frac m2(z_i-x_i)$, for which the steps to the neighbors contribute about $\frac14m^2h_z$ to the left side and the jumps $O(g^3)\,h_z$. Then $h_x=3$, and $h_y\ge\frac12e^{\frac12md}$ for $|y-x|\ge d$, because we measure distances in the maximum norm. For the second bound let $T_z$ be the mean time that the walk spends in $V$ when it starts at $z$. Because $J_{xz}=J_{zx}$, the sum is $\sum_{z\in V}T_zJ_{zy}$. In one of the coordinate directions $y$ lies beyond $V$ by ${\rm dist}(y,V)$. Let $d$ be the distance of $z$ from the first lattice plane beyond $V$ in this direction. Then $T_z\le\frac5{m^2}\big(1-e^{-\frac12md}\big)\le\frac{5d}{2m}$, since the function in the middle, continued by zero to the other side of this plane, goes down under steps, jumps and killing together at a rate of at least $\frac54-O(g)\ge1$. So the neighbor of $y$, if it has one in $V$, contributes $\frac5{2m}$ to the sum, and the jumps contribute at most $\frac{C\,g^2}m\,e^{-\frac\mu2\,{\rm dist}(y,V)}$.

In (ii) nothing changes, because $\eta$ makes up for the new terms. For $\xi=0$ the mean of $\phi_x$ vanishes under (a). Under (b) it is $O(g)$. To see this, compare the field with one whose $R_A$ have been rotated by $\Zzero$, and whose mean is rotated in the same way. The difference of the two forces has then a new term $O(g)$, and a constant of order $g^2$ is a bound for $|D_x|^2$. So the mean differs from the rotated mean by $O(g)$, and since the rotation leaves only $0$ fixed, the mean itself is $O(g)$.

\smallskip\noindent\emph{Step 3.} In \eqref{eq:onecube} the first sum now runs over all $y\notin V$, each with the weight $e^{-\frac\mu2\,{\rm dist}(y,V)}$, and under (b) the difference $s-s'$ in the exponent becomes smaller by $O(g)$. There is room for this in each of the $O(\log\frac1g)$ layers. In the iteration we use only the nested boxes with $t<(n-j-\frac12)\ell$, and we take $\ell$ larger by a constant factor, which is at least $2$. Then the weights of a site of $V_j$ add up to at most a constant, as before, and what lies outside $V_j$ has the weight $e^{-\frac\mu4\ell}$ or less, which is smaller than every power of $g$. So \eqref{eq:wayback} remains true, if $|\xi_y|\le a$ for all $y\notin V$ that are no farther than $R_k$ from $Q$. For the second half of (d) we let the half-sides of the cubes $W_i$ decrease in steps of $3\lceil g^{-2}\rceil$, and ask for $|\phi|\le\frac14\rho_1$ at all sites outside $W_i$ up to the distance $g^{-2}$. What the field does farther away enters \eqref{eq:onecube} with a weight below $e^{-c/g^2}$.

\smallskip\noindent\emph{Step 4.} In \eqref{eq:equal} we now ask that the boundary values be equal, and at most $a$ long, at all sites outside $V$ that are no farther than $\mathsf r$ from $V$ and not behind $\Gamma$. The footnote covers all these sites. However much the two fields differ farther away, or behind $\Gamma$, this changes the actions in the proof of \eqref{eq:equal} by less than every power of $g$, because $\mathcal A$ is compact and the tails can be summed. The third bound in \eqref{eq:walk} takes the place of the comparison with a half-space. Its exponent is only half as large, and the square of the diameter of $\mathcal A$ stands in front of it, because a jump can end where nothing is known about the lengths. The larger $\ell$ makes up for both, and \eqref{eq:equal} remains true. In a round we now draw the two fields so that they are equal with the largest possible probability if they agree at all sites outside $V$ that are no farther than $\mathsf r$ from $V$. They differ then with a probability of at most $C\sum_ze^{-\frac\mu2\,{\rm dist}(z,V)}$, where $z$ runs over the sites outside $V$ at which they differ. So a difference can also jump, over a distance $d>\mathsf r$ at the price of a factor $C\,e^{-\frac\mu2d}$. In one round it can do this many times, because the boxes of one kind are drawn one after the other. But every jump has its price, and a jump brings the difference no farther than $d+40\,\mathsf r\le41\,d$. Between the jumps it moves only from a box to a neighboring one of a later kind, at most four times in a round and by less than $200\,\mathsf r$ altogether. So all the ways from $z$ to $x$ together, with any number of jumps, have a probability of at most $e^{-c\,|x-z|}$ if $|x-z|>1000\,\mathsf r$, with $c$ depending only on $\mu$. For smaller $|x-z|$ the ways with a jump have a probability smaller than every power of $g$. So \eqref{eq:recursion} changes only for $|x-z|>1000\,\mathsf r$, where now $\gamma_{xz}=e^{-c\,|x-z|}$ instead of zero. These terms are smaller than every power of $g$, also when multiplied by $e^{\mathsf m|x-z|}$ and summed over $z$, and the induction goes through as before.\qedbox

\paragraph{Nothing holds an island.} This is the lemma behind our remark on the two kinds of bad regions. No other proof uses it. In the continuum it is a scaling argument~\cite{Derrick1964}: in three dimensions a smaller island has less gradient and less potential energy. A lattice field cannot be rescaled, but something better is true. The quantity to watch is the product of the gaps between neighboring eigenvalues, largest in the middle of the chamber and zero on its walls.

\begin{applemma}{(Nothing holds an island) \PROVED}\label{res:nosaddle}
Let $\kappa>1$, and let $r=w=0$ in \eqref{eq:Ftheta}.

\smallskip\noindent(a) \emph{No other saddle point.} Let the field $\phi$ on $\Z^3$ tend to $0$ at infinity, and let the forces on it be in balance at every site, where a wall of $\mathcal A$ can only push inward. Then $\phi=0$.

\smallskip\noindent(b) \emph{Smoothing removes every island.} Let a field in a periodic box follow the force, \mbox{$\dot\phi_x=-\partial S/\partial\phi_x$}, and let no two eigenvalues coincide at the start. Then they never do, and $\phi$ tends to $0$. The time after which $|\phi|$ is below a given number everywhere is bounded in terms of this number and of how close two eigenvalues come to each other at the start. The bound knows neither the size of the box nor the size or number of the islands.
\end{applemma}

\noindent The lemma holds for every $N$ and every $g$. About monopoles it says nothing: what holds a monopole are the eigenvectors of $\Omega$, and \eqref{eq:Ftheta} contains only the eigenvalues.

\medskip\noindent\emph{Proof.} Let $\delta_1(x),\dots,\delta_N(x)\ge0$ be the gaps between neighboring eigenvalues at the site $x$, in their order around the circle. They add up to $2\pi$, and $\phi_x=0$ means that all of them are equal to $h=\frac{2\pi}N$. Let $\Pi(x)$ be their product. It is at most $h^N$, and equal to $h^N$ only for $\phi_x=0$. Let $F_j(x)$ be the force that pulls the $j$-th gap open, that is, the force $-\partial S/\partial\phi_x$ on the eigenvalue at its upper end minus the force on the one at its lower end. We show that at a site where $\Pi$ is smallest, and not zero,
\begin{equation}
\sum_{j=1}^N\frac{F_j(x)}{\delta_j(x)}\ \ge\ (\kappa-1)\,\frac{N^2}{12\pi^3}\sum_{j=1}^N\big(\delta_j(x)+h\big)\big(\delta_j(x)-h\big)^2 .
\end{equation}
In words: where the product of the gaps is smallest, the neighbors and the potential both push it up.

The neighbors contribute $\frac2{g^2}\sum_{z\sim x}\big[\sum_j\frac{\delta_j(z)}{\delta_j(x)}-N\big]$ to the left side. By the inequality between the arithmetic and the geometric mean each bracket is at least $N\big[(\Pi(z)/\Pi(x))^{1/N}-1\big]\ge0$. For the potential we use the electrostatic picture \eqref{eq:v0P}. Let $\Psi$ be the periodic function with $-\Psi''=\psi$ and mean zero. When the eigenvalue at $\theta_j$ moves by $d\theta_j$, the function $\hat P=\pi\int\psi^2$ changes by $2\pi\,\Psi'(\theta_j)\,d\theta_j$, and so the force that pulls the $j$-th gap open is $\frac2{\pi^2}(\kappa-1)$ times $-2\pi\int\Psi''=2\pi\int\psi$, with the integrals over this gap. Divided by $\delta_j$ it is $\frac4\pi(\kappa-1)\langle\psi\rangle_j$, where $\langle\psi\rangle_j$ is the mean of $\psi$ over the gap. There $\psi$ is a parabola with $\psi''=\frac N{2\pi}$. So its mean is that of its two end values, minus $\frac N{24\pi}\delta_j^2$. The values of $\psi$ at the eigenvalues add up to
\begin{equation}
\sum_j\psi(\theta_j)=-\int\psi\,\psi''=\int\psi'^2\ \ge\ \frac{N^2}{48\pi^2}\sum_j\delta_j^3 ,
\end{equation}
because the mean of $\psi$ is zero and $\psi'$ is linear in each gap, with slope $\frac N{2\pi}$. Together
\begin{equation}
\sum_j\langle\psi\rangle_j\ \ge\ \frac{N^2}{48\pi^2}\sum_j\delta_j^2\,(\delta_j-h)=\frac{N^2}{48\pi^2}\sum_j(\delta_j+h)(\delta_j-h)^2 ,
\end{equation}
where the last step uses that the $\delta_j-h$ add up to zero. This is the claim.

(a) Suppose first that no two eigenvalues coincide at any site. Then no wall pushes, and all $F_j(x)$ are zero. If $\phi\ne0$, then $\Pi$, which tends to $h^N$ at infinity, is smallest at some site, and there it is less than $h^N$. This contradicts the inequality. Suppose now that at some site $x$ the eigenvalues from the $j$-th to the $j'$-th coincide, and no others join them. Let $W(z)\ge0$ be the distance from the $j$-th to the $j'$-th eigenvalue at the site $z$, so that $W(x)=0$. The potential exerts the same force on the two, because it is a differentiable function of the eigenvalues that does not change when they are exchanged. The neighbors pull them apart with the force $\frac2{g^2}\sum_{z\sim x}W(z)$, and so do the walls, if they push at all. So the forces are in balance only if $W(z)=0$ at all neighbors of $x$. At the neighbors the same argument applies, to these eigenvalues and to those that may have joined them, and so $W=0$ everywhere. But then $\phi$ does not tend to $0$.

(b) Now $\dot\delta_j(x)=F_j(x)$, and the left side of the inequality is the rate at which $\log\Pi(x)$ changes. So the smallest value of $\Pi$ in the box grows as long as it is less than $h^N$, at a rate that is bounded below in terms of this value alone. No gap closes, and the smallest value tends to $h^N$, so that $\phi$ tends to $0$ at all sites at once. The time that this takes is bounded in terms of the smallest value of $\Pi$ at the start, and this value is at least $h$ times the $(N-1)$-th power of the smallest gap, because the largest gap is at least $h$.\qedbox

\paragraph{What is used, and what is left.} The main text needs two things from this appendix: the holonomy stays in its well around the center-symmetric point, and the regions where it leaves this well are rare. Both are theorems about the action \eqref{eq:Ftheta}, with tails, and in the company of the other fields. That the W bosons leave behind an action of this form is part of $\mathrm H_{\rm W}$. The last step, in which the light holonomy itself is integrated out, belongs to the way to $\mathrm H_{\rm D}$ (\cref{sec:su2}). By \cref{res:wayback} it has one state for every given photon field that is not too large, and what it leaves behind for the photons is local on the scale $L/g$. But the neutral terms of \cref{app:neutral} are asked to be analytic in the field strength, and for this one has to follow the holonomy at complex values of the photon field, which we have not done. The photons are lighter than the holonomy, and through them its correlations get tails that decay more slowly than in (c), with small coefficients.

Two remarks on the form of the action. At order $\frac1{g^2}$ only nearest neighbors are coupled in \eqref{eq:Ftheta}. This is a convenience, and a matter of how one divides the field into the light holonomy and a massive rest, which is integrated out together with the W bosons. And near the walls of $\mathcal A$ two eigenvalues are close to each other, some of the W bosons are light, and they are not integrated out. There \eqref{eq:Ftheta} is not the right description, and we do not ask for it there. By (P4) the theorems hold for a holonomy whose gaps are at least $\delta\cdot2\pi/N$. The places where it comes closer to a wall are then holes in the lattice, and at a distance of order $L/g$ from them, up to a logarithm, it is back in the well, whatever it does there (\cref{res:onestate}(d)). How rare the holes are is not a question about \eqref{eq:Ftheta}. Their classical cost is known (\cref{app:stop}). That fluctuations do not make up for it is clear for small holes, by the count of \cref{sec:hypotheses}. For wide ones it is described there too, and for a fixed $\kappa$ it is an open point.
\section{Vector charges and the area law}\label{app:vector}

\inwords{Does the exact gas of monopoles, the one of \cref{res:dual} with nothing added, confine for every $N$? Here we prove that it does, at weak coupling, and that the string tension is that of the kink, up to a factor that tends to one (\cref{res:arealaw}). The idea is an inequality: more monopoles can only mean more confinement (\cref{res:monotone}). No expansion is needed. Four dimensions decide everything about this gas: its charges, its fugacity with the factor $e^{-S_0}$, and the stiffness of its dual photon, which is set by the coupling at the scale of the circle. What the theorem leaves out is what comes beyond leading order: small further terms in the action, such as $F^4$, and the finite size of the monopole cores, whose weights we know only between two bounds.}

For $N=2$ the charges of the monopole gas are numbers, $\pm1$, and its screening is the subject of published theorems. For $N\ge3$ they are vectors, the affine roots $\pm\alpha_j$. Does the proof notice the difference? The limit of infinite volume and the area law do not need the published expansions at all: the inequality and a Peierls argument are enough. The decay of correlations does need an expansion. It is the subject of \cref{app:decay}, for cells that hold many monopoles. What an expansion has to know about the charges we collect already here, following the ones of~\cite{Brydges1978,BrydgesFederbush1980,GM1982}. There are five places where the values of the field matter: the minima of the potential, its shape around them, the covariance, the cost of a wall, and the Dirac sheet. \cref{res:vector} settles them for every $N$.

\paragraph{The expansion in pictures.} We use the dual form \eqref{eq:toda}, with the stiffness $K_b=g^2/(8\pi^2G)$ in cell units, so that the Gaussian part has covariance $(-K_b\Delta)^{-1}$. Up to a constant, a cell contributes the factor $e^{-2\zeta V(\sigma)}$, where
\begin{equation}
V(\sigma)=\sum_{j=1}^N\big(1-\cos\alpha_j\cdot\sigma\big).
\end{equation}
Wick ordering with respect to the massless Gaussian turns $\zeta$ into $\zeta_*$: it takes out the fluctuations of the field on the scale of a cell. One cell is much too small to see the potential, because $\zeta_*\ll1$. A block whose side $\ell$ is a fixed fraction of the Debye length is another matter. Once the fluctuations on shorter scales are integrated out, the field hardly varies inside it, and the block contributes $e^{-2\zeta_BV(\sigma)}$ with $\zeta_B=\zeta_*\ell^3$, a number of order $K/m_1\propto e^{S_0/2}$. So the field in a block sits near one of the minima of $V$, which form the lattice $2\pi\Lw$, and neighboring blocks either share a minimum or are separated by a wall. Near a minimum the potential is quadratic. With $|\tau|_M^2=\tau\cdot M\tau=\sum_j(\alpha_j\cdot\tau)^2$ it is $V\simeq\frac12|\tau|_M^2$ at the displacement $\tau$ from the minimum, and it turns the massless Gaussian into a massive one, with covariance $C_M=(-K_b\Delta+2\zeta_*M)^{-1}$. In the $k$-th Fourier mode the mass is the $m_k$ of \eqref{eq:debye}, in units of a cell. The expansion is an expansion in what this picture leaves out: the difference between the potential and its quadratic part, the exponentially small correlations between distant blocks, and the walls, which are rare because they are expensive. A Wilson loop forces a wall along its Dirac sheet, and this is the area law.

\begin{applemma}{(What the expansion has to know about the charges) \PROVED}\label{res:vector}
Let $N\ge2$ and $c_N=\frac{8}{\pi^2}\sin^2\frac{\pi}{2N}$. Lengths, and $m_1$, are in units of a cell.

\smallskip\noindent(a) \emph{The minima.} $V$ is periodic under $2\pi\Lw$ and vanishes there and nowhere else, with Hessian $M$. The shortest nonzero elements of $\Lw$ have length squared $\frac{N-1}{N}$. For every $\sigma$, $V(\sigma)\ge c_N\,{\rm dist}(\sigma,2\pi\Lw)^2$.

\smallskip\noindent(b) \emph{The potential around them.} For $\zeta_B>0$ compare the weight of a block with a sum of Gaussians,
\begin{equation}
e^{-2\zeta_BV(\sigma)}=r(\sigma)\sum_{\lambda\in\Lw}e^{-\zeta_B|\sigma-2\pi\lambda|_M^2} .
\end{equation}
Then $0<r(\sigma)\le e^{(1-\frac12c_N)\,\zeta_B|\sigma-2\pi\lambda|_M^2}$ for every $\lambda\in\Lw$. There are constants $C_N$ and $c_N'>0$ such that for $\zeta_B\ge C_N$, every $\lambda\in\Lw$ and every $n$ the partial derivatives of order $n$ obey
\begin{equation}
|\partial^nr(\sigma)|\ \le\ C_N^{\,n+1}\,(n!)^2\;\zeta_B^{n/4}\;e^{(1-c_N')\,\zeta_B|\sigma-2\pi\lambda|_M^2} .
\end{equation}

\smallskip\noindent(c) \emph{The covariance.} $C_M$, and every operator built from it and from functions of the position alone, is a direct sum of $N-1$ scalar operators of the same kind. With $v(0)$ the lattice Coulomb potential at zero distance and $2\sinh(\hat m_1/2)=m_1$,
\begin{equation}
\|C_M(x,y)\|\ \le\ \frac{v(0)}{K_b}\;e^{-\hat m_1|x-y|} .
\end{equation}

\smallskip\noindent(d) \emph{The walls.} Divide the lattice into blocks of side $\ell\le2/m_1$. Let $h$ be constant on each block, with values in $2\pi\Lw$, let $\Sigma$ be a union of oriented faces of blocks, and let $\nu\in\Lw$. Let $\delta_p$ be the jump of $h$ across the face $p$, minus $2\pi\nu$ if $p$ belongs to $\Sigma$. For every $\sigma$, then,
\begin{equation}
\frac{K_b}{2}\sum_{\langle cc'\rangle}\big|\sigma_{c'}-\sigma_c-2\pi\nu\,\mathbf 1_\Sigma\big|^2+\zeta_*\sum_c|\sigma_c-h_c|_M^2\ \ge\ \frac{K_b\,m_1^2\,\ell^3}{36}\sum_p|\delta_p|^2 ,
\end{equation}
with $\mathbf 1_\Sigma=1$ on the links that cross $\Sigma$ and $0$ on the others.

\smallskip\noindent(e) \emph{The Dirac sheet.} If $\Sigma$ is a flat rectangle of $|\Sigma|$ faces, $\nu\ne0$, and $h$ vanishes outside a finite region, then $\sum_p|\delta_p|^2\ge4\pi^2\,\frac{N-1}{N}\,|\Sigma|$.
\end{applemma}

\noindent In words: (a) the minima are all equivalent, and away from them the potential is nowhere small. (b) The expansion around the Gaussians is an expansion in a small number. The field in a block fluctuates around its minimum by an amount of order $\zeta_B^{-1/2}$, so in units of its own fluctuation each derivative of $r$ brings a factor $\zeta_B^{-1/2}\,\zeta_B^{1/4}=\zeta_B^{-1/4}$, and what is large far from the minima is paid for by the Gaussian. (c) The dual photon is $N-1$ scalar fields side by side, and the slowest decay is that of the lightest one. (d) and (e) together are the area law in the classical approximation. The left-hand side of (d) is the action of a field in the presence of the Dirac sheet, and it is at least a number of order $K/m_1\propto e^{S_0/2}$ for each face of a block on the sheet. Per unit area this is $\frac{2\pi^2}{9}\,\frac{N-1}{N}\,(m_1\ell)\,Km_1$ in physical units: the size of the tension \eqref{eq:tension}, though not its sharp constant. The sharp constant is the subject of \cref{res:arealaw} below.

\medskip\noindent\emph{Proof.} (a) $V(\sigma)=0$ means that every $\alpha_j\cdot\sigma$ is in $2\pi\Z$, which defines $2\pi\Lw$, and the Hessian there is $\sum_j\alpha_j\alpha_j^T=M$. An element of $\Lw$ is the projection on $\t$ of some $n\in\Z^N$, and its length squared is $\frac{1}{2N}\sum_{i,j}(n_i-n_j)^2$. If it is not zero, then $k$ of the $n_i$ are equal to the largest one, with $1\le k\le N-1$, and the sum is at least $2k(N-k)\ge2(N-1)$, with equality for the weights of the fundamental representation. For the lower bound choose integers $n_i$, $i=1,\dots,N-1$, with $|\alpha_i\cdot\sigma-2\pi n_i|\le\pi$, and let $\lambda$ be the weight with $\alpha_i\cdot\lambda=n_i$ for these $i$. With $\tau=\sigma-2\pi\lambda$, $y_i=\alpha_i\cdot\tau$ and $A$ the Cartan matrix of $SU(N)$, whose smallest eigenvalue is $4\sin^2\frac{\pi}{2N}$, we have $|\tau|^2=y\cdot A^{-1}y\le|y|^2/(4\sin^2\frac{\pi}{2N})$. Since $1-\cos x\ge\frac{2}{\pi^2}x^2$ for $|x|\le\pi$, it follows that $V(\sigma)\ge\frac{2}{\pi^2}|y|^2\ge c_N|\tau|^2$.

(b) Let $\lambda$ be the weight that makes $|\tau|_M$ smallest, $\tau=\sigma-2\pi\lambda$. Since $M\le4$, (a) gives $2\zeta_BV(\sigma)\ge\frac12c_N\zeta_B|\tau|_M^2$, and the sum of Gaussians is at least its largest term, $e^{-\zeta_B|\tau|_M^2}$. This is the first bound, for this $\lambda$ and hence for all. For the derivatives we continue $r$ to a small ball of complex fields around $\sigma$ and use Cauchy's estimate. Near a minimum, for $|\tau|\le\rho$ with a small $\rho$ that depends only on $N$, one term dominates the sum, also for complex fields, and
\begin{equation}
\log r=2\zeta_B\sum_{j=1}^Nq(\alpha_j\cdot\tau)+O(e^{-c\,\zeta_B}),\qquad q(x)=\tfrac12x^2-1+\cos x=O(x^4) .
\end{equation}
In the ball of radius $\zeta_B^{-1/4}$ this is at most $C(\zeta_B|\tau|^4+1)\le C(\rho^2\,\zeta_B|\tau|^2+1)$ in absolute value, so the derivatives are at most $C^{n+1}\,n!\;\zeta_B^{n/4}$ times a Gaussian factor with a small coefficient. Away from the minima we take a ball of radius $s/\zeta_B$ with a small number $s$. There $\zeta_BV$ changes by at most a constant and the sum of Gaussians by at most half of its value, so the derivatives are at most $C^{n+1}\,n!\;\zeta_B^{n}\,r(\sigma)$. Here $|\tau|\ge\rho$, so that $\zeta_B^{3n/4}\le C^n\,(n!)^{3/4}\,e^{c\,\zeta_B|\tau|_M^2}$ with $c$ as small as we like and $C$ depending on it, and the Gaussian pays for this factor.

(c) $M$ acts on the components of the field, while $\Delta$ and functions of the position act on its argument. They commute, and in an orthonormal basis of eigenvectors of $M$ (\cref{res:debyesteps}(a)) every operator built from them is diagonal in the components. The $k$-th block of $C_M$ is $K_b^{-1}(-\Delta+m_k^2)^{-1}$, and its kernel is $K_b^{-1}$ times the integral of $e^{ip\cdot(x-y)}/(\hat p^2+m_k^2)$ over the Brillouin zone. Shift $p$ by $iau$, with $u$ the unit vector along $x-y$. The real part of the denominator is then at least $\hat p^2+m_k^2-2(\cosh a-1)$, because $\sum_i(\cosh au_i-1)\le\cosh a-1$ term by term in the Taylor series. This is at least $\hat p^2$ as long as $2\sinh(a/2)\le m_k$. So the integral is at most $v(0)\,e^{-a|x-y|}$ for these $a$, and the smallest of the rates is $\hat m_1$.

(d) Let $p$ be the face between the blocks $B$ and $B'=B+\ell e$, let $c\in B$ and $c'=c+\ell e\in B'$, and let $G$ be the expression between the bars in the first sum. The straight path from $c$ to $c'$ has $\ell$ links and crosses $p$ and no other face of a block. Hence $\delta_p=(h-\sigma)_{c'}-(h-\sigma)_c+\sum_{\rm path}G$, and
\begin{equation}
|\delta_p|^2\ \le\ 3\,|(h-\sigma)_{c'}|^2+3\,|(h-\sigma)_c|^2+3\,\ell\sum_{\rm path}|G|^2 .
\end{equation}
Sum over the $\ell^3$ cells $c$ of $B$ and over all faces. Every cell occurs six times and every link $\ell$ times, so $\ell^3\sum_p|\delta_p|^2\le18\sum_c|\sigma_c-h_c|^2+3\ell^2\sum_{\langle cc'\rangle}|G|^2$. By \cref{res:debyesteps}(a) and $8\zeta_*\sin^2(\pi/N)=K_bm_1^2$, the left-hand side of (d) is at least $\frac{K_b}{2}\big(\sum_{\langle cc'\rangle}|G|^2+m_1^2\sum_c|\sigma_c-h_c|^2\big)$, and for $m_1\ell\le2$ this is at least $\frac{1}{36}K_bm_1^2$ times the right-hand side of the last inequality.

(e) Follow a line of blocks that crosses $\Sigma$ at right angles. The jumps of $h$ along it add up to zero, so the $\delta_p$ add up to $-2\pi\nu\ne0$. At least one of them is not zero, and by (a) its square is at least $4\pi^2\,\frac{N-1}{N}$. There are $|\Sigma|$ such lines, and no two of them share a face.\qedbox

\paragraph{More monopoles, more confinement.} How does a Wilson loop react if we add monopoles to the gas, or if we make the dual photon stiffer? One expects that it becomes smaller in both cases. For the exact gas this is a theorem. It holds for all values of the parameters and for charges of any kind, and it is the tool that gives us the limit of infinite volume and the area law for every $N$. The Dirac sheet enters the dual model \eqref{eq:toda} through one number, which we call $\tau$:
\begin{equation}
Q(\sigma,\tau)=K_b\sum_{\langle cc'\rangle}\big|\sigma_c-\sigma_{c'}-2\pi\tau\,\nu\,\mathbf 1_\Sigma\big|^2 .
\end{equation}
This is a quadratic form in the field and in $\tau$ together. With $Z(\tau)$ the partition function in which $\frac12Q(\sigma,\tau)$ is the gradient term, $\langle W_\nu(C)\rangle=Z(1)/Z(0)$.

\begin{applemma}{(More monopoles, more confinement) \PROVED}\label{res:monotone}
Let $\sigma$ have finitely many real components, let $Q(\sigma,\tau)$ be a non-negative quadratic form, with $Q(\sigma,0)>0$ for $\sigma\ne0$, and let
\begin{equation}
Z(\tau)=\int d\sigma\;\exp\Big[-\tfrac12\,Q(\sigma,\tau)+\sum_Xz_X\cos(q_X,\sigma)\Big],\qquad z_X\ge0,
\end{equation}
with arbitrary real charges $q_X$. Then $Z(1)/Z(0)$ does not increase when one of the $z_X$ is raised, nor when a non-negative quadratic form in $(\sigma,\tau)$ is added to $Q$.
\end{applemma}

\noindent\emph{Proof.} Take two independent copies of the field, $\sigma_1$ with $\tau=0$ and $\sigma_2$ with $\tau=1$, and rotate them by $45$ degrees: $\psi=(\sigma_2+\sigma_1)/\sqrt2$ and $\chi=(\sigma_2-\sigma_1)/\sqrt2$. The variable $\tau$ is rotated with them, from $(0,1)$ to $(\frac1{\sqrt2},\frac1{\sqrt2})$, so
\begin{equation}\begin{aligned}
Q(\sigma_1,0)+Q(\sigma_2,1)&=Q\big(\psi,\tfrac1{\sqrt2}\big)+Q\big(\chi,\tfrac1{\sqrt2}\big),\\
\cos(q,\sigma_1)+\cos(q,\sigma_2)&=2\cos\tfrac{(q,\psi)}{\sqrt2}\,\cos\tfrac{(q,\chi)}{\sqrt2} .
\end{aligned}\end{equation}
After the rotation the two copies are on the same footing. Expand the exponential of the cosines. Every term is a positive number times a function of $\psi$ times the same function of $\chi$, and for any $f$ it contributes a square to the mean of $f(\psi)f(\chi)$. So this mean is not negative. Now differentiate $\log[Z(1)/Z(0)]$. If $z_X$ is raised, the derivative is the mean of $\cos(q_X,\sigma_2)-\cos(q_X,\sigma_1)=-2\sin\frac{(q_X,\psi)}{\sqrt2}\sin\frac{(q_X,\chi)}{\sqrt2}$. A non-negative form is a sum of squares of linear forms $l(\sigma,\tau)$, and if $s\,l^2$ is added to $Q$, the derivative with respect to $s$ is the mean of $-\frac12\big[l(\sigma_2,1)^2-l(\sigma_1,0)^2\big]=-\,l(\psi,\frac1{\sqrt2})\,l(\chi,\frac1{\sqrt2})$. Neither of them is positive.\qedbox

\medskip\noindent (Where no wall holds the field, its constant mode makes $Z(0)$ and $Z(1)$ infinite. There we add a small mass term $\varepsilon\sum_c|\sigma_c|^2$ to $Q$, for which the comparison holds, and let $\varepsilon\to0$ at the end. The rest of the integrand does not change when the whole field is moved by an element of $2\pi\Lw$. So in the limit the constant mode is integrated over one period only, in $Z(1)$ and in $Z(0)$ alike, and the infinite factor drops out of the ratio.) The two copies and their rotation are Ginibre's~\cite{Ginibre1970}. Fr\"ohlich and Park used them for Coulomb gases with vector charges, to obtain the limit of infinite volume~\cite{FrohlichPark1978}. For compact QED$_3$ the string tension was proved to be monotone in the coupling~\cite{Guth1980}, which carries the theorem of G\"opfert and Mack to all couplings.

\paragraph{The limit of infinite volume.} Suppose first that the monopoles live in a finite region of an infinite medium, the heat bath of~\cite{GM1982}, or in a box with insulating walls, where the links that leave the box are cut. A larger region has more monopoles, and in the second case also more links. (It has more cells too, but cells without links and monopoles drop out of the ratio.) So $\langle W_\nu(C)\rangle$ decreases when the volume grows. With grounded walls it increases: a grounded cell is a cell with an infinite mass, whose monopoles give only a constant, and a mass is a quadratic form, which is taken away when the walls move out. A monotone sequence of numbers between $0$ and $1$ has a limit. The correlations $\langle\cos(q,\sigma)\rangle$ of the charges are monotone too, by the same proof with $\tau=0$ in both copies~\cite{FrohlichPark1978}. So the limit of infinite volume exists for these walls, for every $N$ and for all values of $K_b$ and $\zeta$. A torus, in the sector without electric flux, lies between the two cases. Cut its links along three planes, and it becomes a box with insulating walls. Hold its field at zero along these planes, and it becomes a box with grounded walls. So on a torus each of these expectations lies between those of the two boxes. (The sectors with flux disappear as the torus grows, see \cref{app:dual}.) The same holds in a heat bath: cut the links that leave the region, or hold the field at zero outside. What this argument does not tell us is whether different walls lead to the same limit. One expects that they do: in~\cite{FrohlichPark1978} it is stated as a conjecture, and G\"opfert and Mack call a proof desirable. On the cells of \cref{res:decay} it is true. There the limits of the two boxes agree, and so do all limits between them.

\begin{figure}[t]
\centering
\begin{tikzpicture}[x=0.30cm,y=0.30cm,font=\footnotesize]
\definecolor{film}{RGB}{235,104,52}
\begin{scope}
\def\nx{28}\def\ny{16}
\foreach \x/\h in {6/8,7/8,8/8,9/8,10/8,11/8,12/7,13/5,14/4,15/3,16/3,17/3,18/4,19/5,20/7,21/8}{
  \fill[film!42] (\x,\h) rectangle ++(1,4);
  \ifnum\h<6 \fill[MidnightBlue!15] (\x,\h+4) rectangle (\x+1,10);\fi}
\foreach \x in {2,22}{\fill[film!78] (\x,8) rectangle ++(4,4);}
\fill[black!24] (22,2) rectangle ++(4,3);
\fill[white] (23,3) rectangle ++(2,1);
\draw[black!28,line width=0.3pt] (0,0) grid[step=0.30cm] (\nx,\ny);
\draw[dashed,line width=0.9pt] (4,10) -- (24,10);
\fill (4,10) circle (0.30) (24,10) circle (0.30);
\node[fill=film!78,inner sep=0.8pt] at (3.1,8.9) {$C$};
\node[fill=film!78,inner sep=0.8pt] at (24.9,8.9) {$C$};
\draw[line width=0.4pt] (16.5,11.9) -- (16.5,10.2);
\node[fill=white,inner sep=1.2pt] at (16.5,12.6) {$\Sigma$};
\node[fill=white,inner sep=1.5pt] at (4.5,14.1) {$\sigma\simeq0$};
\node[fill=white,inner sep=1.5pt] at (4.5,3.9) {$\sigma\simeq0$};
\node[fill=MidnightBlue!15,inner sep=0.6pt] at (16.5,8.5) {$\sigma\simeq2\pi\nu$};
\draw[line width=1.2pt] (9,0) rectangle (10,\ny);
\draw[|-|,line width=0.5pt] (0,-0.8) -- (1,-0.8);
\node[right] at (1.1,-0.85) {$n$};
\node[anchor=base west,inner sep=0pt] at (0,\ny+0.8) {{\normalsize\textbf{a}}\ \ the film, seen from the side};
\end{scope}
\begin{scope}[xshift=10.58cm,x=0.355cm]
\fill[film!22] (-3.5,8) rectangle (3.5,12);
\draw[<->,line width=0.5pt] (-4.1,8) -- (-4.1,12);
\node[rotate=90] at (-4.85,10) {a few Debye lengths};
\draw[black!45,line width=0.4pt] (0,0) -- (0,16);
\draw[dashed,line width=0.9pt] (3.1416,10) -- (-3.1416,10);
\draw[line width=1.1pt] plot[domain=0:10,samples=80] ({4*rad(atan(exp(1.15*(\x-10))))},\x);
\draw[line width=1.1pt] plot[domain=10:16,samples=60] ({4*rad(atan(exp(1.15*(\x-10))))-6.2832},\x);
\foreach \y/\c in {5.5/black!55,6.5/black!55,7.5/black!55,8.5/film,9.5/film}{
  \pgfmathsetmacro{\f}{4*rad(atan(exp(1.15*(\y-10))))} \fill[\c] (\f,\y) circle (2.3pt);}
\foreach \y/\c in {10.5/film,11.5/film,12.5/black!55,13.5/black!55,14.5/black!55}{
  \pgfmathsetmacro{\f}{4*rad(atan(exp(1.15*(\y-10))))-6.2832} \fill[\c] (\f,\y) circle (2.3pt);}
\node[inner sep=0.5pt] at (1.55,10.85) {$2\pi\nu$};
\draw[line width=0.5pt] (-3.5,0) -- (3.5,0);
\foreach \s/\l in {-3.1416/{-\pi\nu},0/0,3.1416/{\pi\nu}}{\draw[line width=0.5pt] (\s,0) -- (\s,-0.3); \node[anchor=base] at (\s,-1.35) {$\l$};}
\node[anchor=base west,inner sep=0pt] at (-3.5,16.8) {{\normalsize\textbf{b}}\ \ $\sigma$ on the column};
\end{scope}
\begin{scope}[xshift=12.70cm,x=0.355cm]
\fill[film!22] (-0.36,8) rectangle (6.64,12);
\draw[black!45,line width=0.4pt] (0,0) -- (0,16) (6.2832,0) -- (6.2832,16);
\draw[line width=1.1pt] plot[domain=0:16,samples=120] ({4*rad(atan(exp(1.15*(\x-10))))},\x);
\foreach \y/\c in {5.5/black!55,6.5/black!55,7.5/black!55,8.5/film,9.5/film,10.5/film,11.5/film,12.5/black!55,13.5/black!55,14.5/black!55}{
  \pgfmathsetmacro{\f}{4*rad(atan(exp(1.15*(\y-10))))} \fill[\c] (\f,\y) circle (2.3pt);}
\draw[line width=0.5pt] (-0.36,0) -- (6.64,0);
\foreach \s/\l in {0/0,6.2832/{2\pi\nu}}{\draw[line width=0.5pt] (\s,0) -- (\s,-0.3); \node[anchor=base] at (\s,-1.35) {$\l$};}
\draw[->,line width=0.5pt] (7.15,3.4) -- (7.15,12.6);
\node[rotate=90] at (7.95,8.0) {Euclidean time};
\node[anchor=base west,inner sep=0pt] at (-0.36,16.8) {{\normalsize\textbf{c}}\ \ without the jump};
\end{scope}
\end{tikzpicture}
\vspace{-2mm}
\caption{The film that a Wilson loop forces (drawn, not simulated). (a) The film from the side, in blocks of side $n$. The loop $C$ meets the page in the two dots, and the dashed line is its Dirac sheet $\Sigma$, where the field jumps by $2\pi\nu$ at no cost. Far away the field is zero on both sides, so somewhere it has to go from one minimum of the potential to another. It does this in the blocks of the film (orange). Only the edge of the film is held by the loop. Walls that close on themselves (gray) occur with and without the loop, and drop out of $\langle W_\nu(C)\rangle=Z(1)/Z(0)$. (b) The field in the blocks of the outlined column, for $SU(2)$. (The blocks are drawn too large: $n$ is a small fraction of the Debye length.) (c) The same with the jump taken out: a kink, or an instanton, if we read the height as Euclidean time. The takeaway: every column that passes through the loop pays the action of this instanton, and what the film gains by wandering is small compared with the price of its blocks.}
\label{fig:film}
\end{figure}
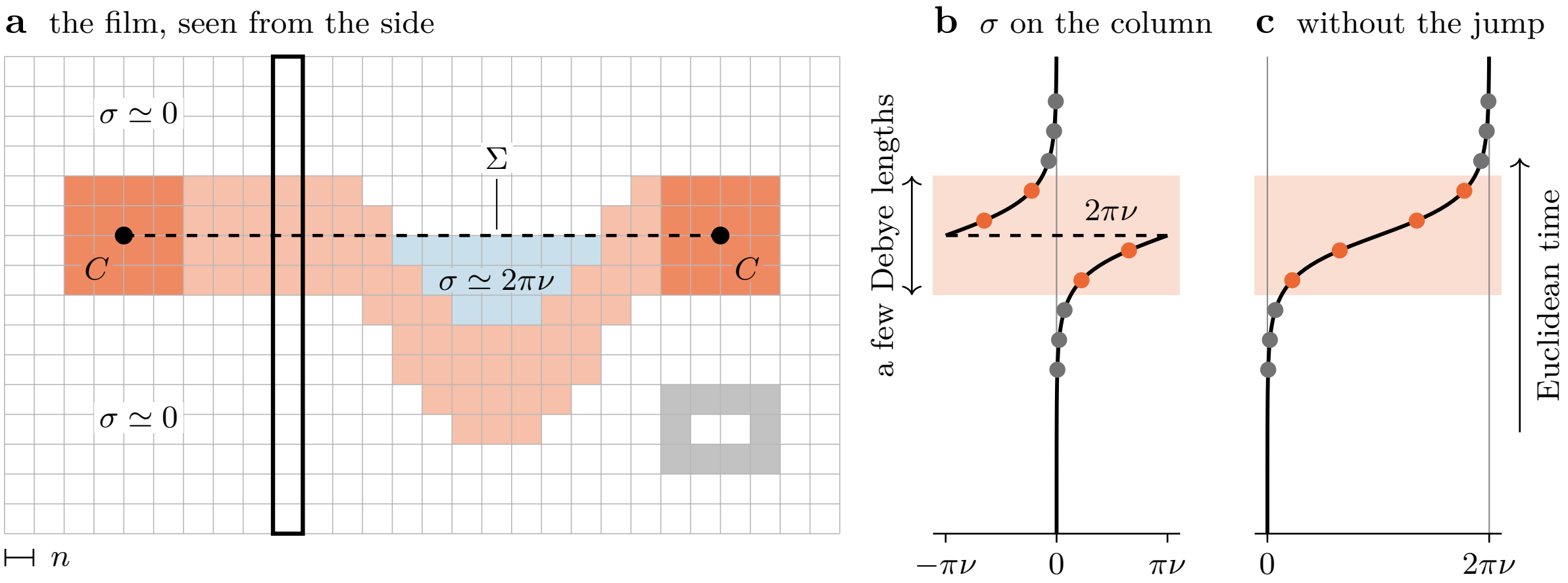

\paragraph{The area law without an expansion.} A Wilson loop forces a wall along its Dirac sheet, and the wall costs action. On a line that crosses the sheet the problem is familiar. Take out the jump at the sheet. Then the field goes from one minimum of the potential to another, and with the distance along the line as Euclidean time this is an instanton of quantum mechanics. Its action, per unit area, is the string tension (\cref{fig:film}b,c). (For $N\ge3$ it is the instanton of a particle in $N-1$ dimensions, on the cheapest path.) But an instanton of quantum mechanics has one zero mode, its position, and the wall has a position at every point of the sheet. It can wander, it can even branch, and one has to compare what it gains in this way with what it pays. In the window \eqref{eq:window} the comparison is easy, once we look at the gas in blocks whose side $n$ is a small but fixed fraction of the Debye length. The field hardly varies inside such a block, so that the mean field in it is enough to describe it. And still the block holds a huge number of monopoles, of order $e^{S_0/2}$. This number is the price, in the exponent, of a block in which the field is not at a minimum. What the wall gains by wandering is, per block, only of the order of its logarithm. So the wall is as good as classical, and at leading order the tension is the action of the instanton, as if the wall could not move at all. (What its motion does to the potential between two charges is discussed after the proof.)

\begin{apptheorem}{(The string tension of the monopole gas) \PROVED}\label{res:arealaw}
For every $N\ge2$ and $\epsilon>0$ there are $k_0<\infty$ and $h_0>0$ such that the following holds for the model \eqref{eq:toda} if $K_b\ge k_0$ and $\zeta\le h_0K_b$. Let $\nu\in\Lw$, $\nu\ne0$, and let $C$ be a rectangle with an area of $|\Sigma|$ cells. In every volume that contains a sufficiently large box around $C$, with insulating, grounded or periodic walls or in a heat bath,
\begin{equation}
\langle W_\nu(C)\rangle\ \le\ \exp\Big[-(1-\epsilon)\;2\sqrt{K_b\,\zeta}\;\ell_\nu\,|\Sigma|+c'\,|C|\Big] ,
\end{equation}
with the length $\ell_\nu$ of \eqref{eq:tension}. The number $c'$ depends neither on the size of the loop nor on the volume, and it is at most $K_b$ times a number that depends only on $N$ and $\nu$.
\end{apptheorem}

\noindent The two conditions are the two sides of the window \eqref{eq:window}, because
\begin{equation}
\frac1{K_b}=\frac{NLS_0}b\qquad\text{and}\qquad\frac\zeta{K_b}=\frac{m_k^2\,b^2}{8\sin^2(\pi k/N)}\;e^{S_{\rm self}} .
\end{equation}
This is where the four-dimensional data enter. The first condition asks for cells that are large compared with $NLS_0$, the second for cells that are small compared with the Debye length. Both can be met at once because $m_k\propto e^{-S_0/2}$, that is, because the coupling at the scale of the circle is weak. And $2\sqrt{K_b\zeta}\,\ell_\nu$ for each cell of area $b^2$ is the tension \eqref{eq:tension} of the classical kink, up to the factor $e^{S_{\rm self}/2}\to1$. The bound from above in \cref{app:dual} has the same constant. So in the window we know the string tension of the exact gas, for every $N$ and every $\nu\ne0$:
\begin{equation}
T_\nu=2\sqrt{2Ky}\;\ell_\nu\,\big(1+o(1)\big),\qquad\text{and}\qquad T=16\sqrt{Ky}\,\big(1+o(1)\big)\quad\text{for }N=2 .
\end{equation}
Here $o(1)$ goes to zero as $K_b\to\infty$ and $\zeta/K_b\to0$, that is, on cells that are far from both ends of the window. And since $c'|C|$ is at most of the order of $K$ times the perimeter, in physical units, the area term wins as soon as the sides of the loop are long compared with the Debye length.

Two consequences of \cref{res:monotone} go beyond the window. More monopoles only help. So for $K_b\ge k_0$ there is an area law for every $\zeta>0$, however large. And to bound the tension of a given loop, one kind of monopole that it feels is enough: switch off all kinds but one, $\alpha_j$ with $\alpha_j\cdot\nu\ne0$. The loop can only grow. The components of $\sigma$ at right angles to $\alpha_j$ are free then, and their factor in the ratio is at most one. What is left is the gas of the scalar field $\alpha_j\cdot\sigma$, which knows nothing of $N$. For this gas the proof below gives a tension of at least $(1-\epsilon)\,8\sqrt{K_b\zeta}$ per cell, with numbers $k_0$ and $h_0$ that do not depend on $N$.

This is a bound for one charge, and for $N\ge3$ it is not yet confinement. With $\alpha_j$ alone the potential is flat in $N-2$ directions. The photons in these directions stay massless, and a loop with $\alpha_j\cdot\nu=0$ feels only them and has no area law. So even a loop in the fundamental representation would not be confined, because only two of its $N$ weights feel $\alpha_j$. To confine every charge, and to give all $N-1$ photons a mass, one needs $N-1$ linearly independent roots. (Any $N-1$ of the $N$ affine roots will do. The Georgi--Glashow model has just as many kinds of monopoles, and the one more that we have here is what the symmetry $\Zzero$ asks for.)

\medskip\noindent\emph{Proof.} Let $d=N-1$, and let $C_N$ stand for numbers, not always the same, that depend only on $N$. Besides \cref{res:vector}(a) we use that $V(\sigma)\le2\,{\rm dist}(\sigma,2\pi\Lw)^2$, that $|\nabla\sqrt V|\le\sqrt2$, because $|\nabla V|^2\le4\sum_j\sin^2\alpha_j\cdot\sigma\le8V$, and that $V$ grows along every ray from a minimum up to the distance $\pi/\sqrt2$, which is at most half of the distance between two minima.

\smallskip\noindent\emph{Step 1: from cells to blocks.} Take a box $\mathfrak B$ of cubic blocks of side $n$ inside the volume, large compared with $C$, and with the plane of $\Sigma$ along faces of blocks. Whatever the walls are, the quadratic form of the whole volume is at least that of the links inside $\mathfrak B$. By \cref{res:monotone} the loop can only grow if we cut all other links and switch off the monopoles outside $\mathfrak B$, and we do so. (Nothing holds the constant mode now, and it is treated as explained after \cref{res:monotone}.) Let $\Phi_B$ be the mean of $\sigma$ in the block $B$. For $0<t<1$,
\begin{equation}\begin{aligned}
\sum_{\langle cc'\rangle}\big|\sigma_c-\sigma_{c'}-2\pi\tau\nu\,\mathbf 1_\Sigma\big|^2\ \ge\ {}&(1-t)\,n\sum_{\langle BB'\rangle}\big|\Phi_B-\Phi_{B'}-2\pi\tau\nu\,\mathbf 1_\Sigma\big|^2\\
&+t\,\sum_B\sum_{\langle cc'\rangle\subset B}|\sigma_c-\sigma_{c'}|^2 ,
\end{aligned}\end{equation}
where the pairs $\langle BB'\rangle$ whose common face is cut by $C$ are left out. For the first term, write the difference of two block means as a mean over the $n^3$ straight paths from the cells $c$ of $B$ to the cells $c+ne$ of $B'$, and use the Cauchy--Schwarz inequality for their $n^4$ links; altogether every link is used $n$ times. The difference of the two sides is a non-negative quadratic form in $(\sigma,\tau)$. By \cref{res:monotone} the loop can only grow if we replace the left-hand side by the right-hand side. Now the fluctuations $\eta_c=\sigma_c-\Phi_B$ inside different blocks are independent. We integrate them out. With $K_n=(1-t)K_bn$ this gives $\langle W_\nu(C)\rangle\le Z_n(\nu)/Z_n(0)$, where
\begin{equation}
Z_n(\nu)=\int\prod_Bd\Phi_B\,F(\Phi_B)\ \exp\Big[-\frac{K_n}2\sum_{\langle BB'\rangle}\big|\Phi_B-\Phi_{B'}-2\pi\nu\,\mathbf 1_\Sigma\big|^2\Big] .
\end{equation}
Here $F(\Phi)$ is the mean of $\exp\big[2\zeta\sum_{c\in B}\sum_j\cos\alpha_j\cdot(\Phi+\eta_c)\big]$ over a Gaussian field $\eta$ in one block, with the gradient term $\frac12tK_b\sum|\eta_c-\eta_{c'}|^2$ and with $\sum_c\eta_c=0$.

\smallskip\noindent\emph{Step 2: one block.} Let $u=2\zeta n^3$, which is about the number of monopoles and antimonopoles of one kind in a block. If $4\zeta n^2\le tK_b$, then
\begin{equation}
e^{-uV(\Phi)-D}\ \le\ e^{-uN}F(\Phi)\ \le\ e^{-uV(\Phi)+D},\qquad D=\frac{4N}{tK_b}\,u .
\end{equation}
The lower bound is Jensen's inequality. For the upper one use $\cos(x+h)\le\cos x-h\sin x+\frac12h^2$. The linear terms add up to zero, and the mean of $\exp[4\zeta\sum_c|\eta_c|^2]$ is a product over the modes of the block. In both cases we need that $n^{-3}\sum_{p\ne0}\lambda_p^{-1}\le1$ for the eigenvalues $\lambda_p$ of the lattice Laplacian of the block. Furthermore, $F$ has a Fourier series $\sum_{q\in\Qv}F_q\,e^{iq\cdot\Phi}$ with $F_q\ge0$, as one sees by expanding the exponential of the cosines, and its mean is $F_0\ge C_N^{-1}u^{-d/2}\,e^{uN-D}$ for $u\ge1$. We fix a small number $\delta$, set $t=2\delta^2$, and let $n$ be the integer part of $\delta\,[(1-t)K_b/2\zeta]^{1/2}$. Then the condition above holds, and $\frac14\delta^2K_n\le u\le\delta^2K_n$.

\smallskip\noindent\emph{Step 3: a map that forgets the minimum.} Fix a small number $\rho\le\frac1{10}$. If $\Phi$ has the distance $r$ from the nearest minimum $2\pi\lambda$, let $f(\Phi)$ be the vector in the direction of $\Phi-2\pi\lambda$ with the length $r$ if $r\le\rho$, $2\rho-r$ if $\rho\le r\le2\rho$, and $0$ if $r\ge2\rho$. So $f$ has the periods $2\pi\Lw$, and close to a minimum it is a translation. It does not increase distances, and $V(f(\Phi))\le V(\Phi)$. Since it is constant outside the balls of radius $2\rho$ around the minima, we even have
\begin{equation}
|\Phi-\Phi'|^2-|f(\Phi)-f(\Phi')|^2\ \ge\ e\,|\Phi-\Phi'| ,
\end{equation}
where $e$ is the length of that part of the segment from $\Phi$ to $\Phi'$ which lies outside these balls.

\smallskip\noindent\emph{Step 4: the film.} Let $2\pi\lambda_B$ be the minimum nearest to $\Phi_B$, and call the block calm if its distance from it is at most $\rho$. Between two neighbors the label jumps by $j=\lambda_B-\lambda_{B'}-\nu\,\mathbf 1_\Sigma$, where $\mathbf 1_\Sigma=1$ if the whole common face belongs to the sheet and $0$ otherwise. Let $\mathcal N_C$ be the set of the blocks within the distance $3n$ of $C$. To $\mathcal N_C$ we add all blocks that are not calm and all blocks that have a neighbor with $j\ne0$. The connected component that contains $\mathcal N_C$ is the film $Y$; here blocks that share a corner count as connected, so that in a cube of $2\times2\times2$ blocks all jumps belong to the same component. Outside $\mathcal N_C$ the jumps around a plaquette of the block lattice add up to zero, and this remains true when we delete the jumps of $Y$, that is, all those between two blocks of $Y$: of a plaquette either all jumps go, or none. (If only one of two neighbors is in $Y$, there is no jump between them, because with a jump both would be.) So the jumps that are left are the differences $\lambda'_B-\lambda'_{B'}$ of a function $\lambda'$ on the box. In a cube of $2\times2\times2$ blocks that contains a block of $Y$ no jump is left, and $\lambda'$ is constant there. Hence it is constant on $Y$ and on all blocks that touch $Y$, and we choose this constant to be zero. Now we take the loop away, and compare $\Phi$ with the configuration
\begin{equation}
\Psi_B=f(\Phi_B)\quad\text{for }B\in Y,\qquad\Psi_B=\Phi_B-2\pi(\lambda_B-\lambda'_B)\quad\text{for }B\notin Y .
\end{equation}
A neighbor of $Y$ is calm and has $\lambda'_B=0$, so that for it the two prescriptions agree. Outside $Y$ the new configuration has without the loop the same weight as the old one with it: the walls that close on themselves have stayed, with the labels $\lambda'$. In $Y$ every single term of the action has decreased, by step 3. So
\begin{equation}
\mathcal G=u\sum_{B\in Y}\big[V(\Phi_B)-V(\Psi_B)\big]+\frac{K_n}2\sum_{\langle BB'\rangle}\Big[\big|\Phi_B-\Phi_{B'}-2\pi\nu\,\mathbf 1_\Sigma\big|^2-\big|\Psi_B-\Psi_{B'}\big|^2\Big]
\end{equation}
is a sum of non-negative terms, and the weight of $\Phi$ with the loop is at most $e^{2D|Y|-\mathcal G}$ times the weight of $\Psi$ without it. We call $\mathcal G$ the price of the film.

\smallskip\noindent\emph{Step 5: every column pays the classical price.} Suppose that $Y$ does not reach the walls of $\mathfrak B$, and take a column of blocks that passes through a face of the sheet. The label $\lambda-\lambda'$ is the same at its two ends. Outside $Y$ it changes only at the sheet, by $\nu$, and this has to be made up in the film. So, with the jump at the sheet taken out (\cref{fig:film}c), the field of the column goes in one or more passages through the film from near $2\pi w$ to near $2\pi w'$, and the differences $w'-w$ add up to $\pm\nu$. (Each passage starts at the minimum at which the last one ended: between them the label changes only together with $\lambda'$, which is zero at both ends of every passage.) Consider one passage: the fields $\Phi_0,\dots,\Phi_{k+1}$ of successive blocks, the first and the last of them calm. Let $V_i=V(\Phi_i)-V(f(\Phi_i))$, let $\Delta_i$ be the distance of $\Phi_i$ and $\Phi_{i+1}$, and $e_i$ the part of it outside the balls of radius $2\rho$. On the segment from $\Phi_i$ to $\Phi_{i+1}$ we have $\sqrt V\le\frac12(\sqrt{V_i}+\sqrt{V_{i+1}})+\frac1{\sqrt2}\Delta_i+\sqrt2\,\rho$, because of the bound on the gradient of $\sqrt V$. On the other hand, from $2xy\le x^2+y^2$, $e_i\le\Delta_i$ and $u\le\delta^2K_n$,
\begin{equation}
\sqrt{2K_nu}\;e_i\Big[\tfrac12\big(\sqrt{V_i}+\sqrt{V_{i+1}}\big)+\tfrac1{\sqrt2}\Delta_i\Big]\ \le\ (1+2\delta)\Big[\frac{K_n}2\,e_i\Delta_i+\frac u2\,(V_i+V_{i+1})\Big] ,
\end{equation}
and by step 3 the sum of the last bracket over $i$ is at most the price of the passage. So the price controls the length of the polygon $\Phi_0\dots\Phi_{k+1}$ in the metric $V|d\sigma|^2$. We count only what lies outside balls of radius $\sqrt\rho$ around the minima. There $\sqrt V\ge\sqrt{c_N\rho}$, and the term $\sqrt2\,\rho$ is a small fraction of it. Inside these balls we replace the polygon by straight lines through the center, each of a length of at most $\rho/\sqrt2$. This gives a path from $2\pi w$ to $2\pi w'$. We cut out its closed parts, so that it comes to every minimum only once, and then the pieces that we have added are a small fraction of the whole. Let $\ell(\sigma,\sigma')$ be the distance in the metric $V|d\sigma|^2$. We have found that the price of a passage is at least $(1-\epsilon_1)\sqrt{2K_nu}\;\ell(2\pi w,2\pi w')$, where $\epsilon_1\to0$ as $\rho$ and $\delta$ go to zero. By the triangle inequality the passages of the column together pay at least $(1-\epsilon_1)\sqrt{2K_nu}\;\ell_\nu$. And $\sqrt{2K_nu}=\sqrt{1-t}\;2\sqrt{K_b\zeta}\;n^2$, the classical tension times the cross section of the column. Different columns pay with different terms of $\mathcal G$. Hence
\begin{equation}
\mathcal G\ \ge\ (1-\epsilon_1)\,\sqrt{1-t}\;\,2\sqrt{K_b\,\zeta}\;\ell_\nu\,\big(|\Sigma|-n\,|C|\big) .
\end{equation}

\smallskip\noindent\emph{Step 6: every block pays.} The film can be much larger than the sheet, so we also need a price per block. A block of $Y$ outside $\mathcal N_C$ is of one of three kinds. (i) Its distance from the nearest minimum is at least $\frac32\rho$. Then $\Psi_B$ is zero or, up to a translation, lies on the segment from the minimum to $\Phi_B$, at no more than a third of its length. On this segment $V$ is convex, so $V(\Psi_B)\le\frac13V(\Phi_B)$, and $u[V(\Phi_B)-V(\Psi_B)]\ge\frac23u\,c_N(\frac32\rho)^2\ge c_N\rho^2u$. (ii) It is calm and has a neighbor with $j\ne0$. The segment between the two fields, with the jump at the sheet taken out, starts within $\rho$ of one minimum and ends closer to another one. Two minima have a distance of at least $\sqrt2\,\pi$. So on its way from the distance $2\rho$ to the distance $\pi/\sqrt2$ from the first minimum the segment is outside all balls, over a length of at least $\pi/\sqrt2-2\rho\ge2$. The gradient term therefore pays at least $2K_n$, half of it for each of the two blocks. (iii) Its distance is between $\rho$ and $\frac32\rho$. Now the price can be arbitrarily small. But $|\Psi_B|\ge\frac12\rho$, the averaging in step 7 will move $\Psi_B$ by at most $K_n^{-1/2}\le\frac16\rho$, and without the loop such blocks are rare. In $Z_n(0)$ the probability that the field has at least the distance $\frac13\rho$ from the minima in every block of a given set $Y_2$ is at most
\begin{equation}
\Big[\frac1{F_0}\sup_{{\rm dist}\ge\rho/3}F\Big]^{|Y_2|}\ \le\ \Big[C_N\,u^{d/2}\,e^{2D-\frac19c_N\rho^2u}\Big]^{|Y_2|} .
\end{equation}
To see this, bound $F$ in the numerator by its supremum in the blocks of $Y_2$. In the denominator insert the Fourier series of $F$ there. All terms are non-negative, and we keep the one in which the charges $q$ in all these blocks are zero.

\smallskip\noindent\emph{Step 7: the sum over films.} Fix the film $Y$ and the set $Y_2$ of its blocks of the third kind. The fields outside $Y$ follow from $\Psi$ by translations that depend only on the fields in $Y$. (Between two neighbors outside $Y$ the difference $\lambda-\lambda'$ changes only at the sheet, by $\nu$. And if a block $B$ outside $Y$ has a neighbor $A$ in $Y$, then there is no jump between them and $\lambda'_B=0$, so that $\lambda_B$ is $\lambda_A$, up to a $\nu$ at the sheet.) So outside $Y$ we may integrate over $\Psi$. (The translations of the whole field by $2\pi\Lw$ are divided out by the condition $\lambda_B=0$ in one block of $\mathcal N_C$.) To restore the integration over $\Psi$ in $Y$, we average over balls of radius $K_n^{-1/2}$ around the $\Psi_B$, and call the new field $\Psi'$. By Jensen's inequality the weight is at most $e^{(2D+4)|Y|}$ times its average: the linear terms drop out, because a ball is symmetric, and the quadratic ones raise the action by at most $3$ per block from the gradient and by $2u/K_n\le2\delta^2$ from the potential. The volume of the balls gives another factor $C_NK_n^{d/2}$ per block. With $\mathcal Z_0$ for the integrand of $Z_n(0)$, the fields that belong to $Y$ and $Y_2$ contribute to $Z_n(\nu)$ at most
\begin{equation}
\Big[C_NK_n^{d/2}\,e^{4D}\Big]^{|Y|}\int d\Psi'\;\mathcal Z_0(\Psi')\;\mathbf 1\big[\,{\rm dist}(\Psi'_B,2\pi\Lw)\ge\tfrac13\rho\ \text{for all }B\in Y_2\,\big]\int d\Phi_Y\;e^{-\mathcal G} .
\end{equation}
The inner integral is over the fields in $Y$ for which every $\Psi_B$ is closer to $\Psi'_B$ than $K_n^{-1/2}$. We bound it by a number that does not depend on $\Psi'$, and then the outer integral is $Z_n(0)$ times the probability of step 6. The inner integral does not run over a bounded set: with $\Phi_B$ also its translates by $2\pi\Lw$ are allowed and, if $\Psi_B$ is close to zero, everything outside the balls. Here we spend a small part $\epsilon_2\,\mathcal G$ of the price. A jump $j$ between neighbors in $Y$ costs, together with what the two blocks pay, at least $\rho^2u\,|j|/C_N$. So for large $u$ the sums over the labels converge, and the integral is at most $C_N^{|Y|}$. (Two blocks of $Y$ that share only a corner are joined by links of the cube of $2\times2\times2$ blocks around them, and these links carry no jump unless they belong to $Y$. The pairs left out in step 1 are not needed, because the blocks of $\mathcal N_C$ are connected without them.) A second part $\epsilon_2\,\mathcal G$ gives, with step 6, a small factor for every block outside $\mathcal N_C$. The rest is for the columns. The number of films with $m$ blocks outside $\mathcal N_C$ is at most $C^{m+|\mathcal N_C|}$ with a number $C$. Altogether
\begin{equation}\begin{aligned}
\frac{Z_n(\nu)}{Z_n(0)}\ &\le\ \Big[C_NK_n^{d/2}e^{4D}\Big]^{|\mathcal N_C|}\ \sum_{m\ge0}\omega^m\;e^{-(1-2\epsilon_2)\min\mathcal G},\\
\omega\ &=\ C_NK_n^{d/2}\,e^{4D}\Big[e^{-\epsilon_2c_N\rho^2u}+e^{-\epsilon_2K_n}+u^{d/2}\,e^{2D-\frac19c_N\rho^2u}\Big] .
\end{aligned}\end{equation}
For $\min\mathcal G$ we have the bound of step 5 if the film does not reach the walls of $\mathfrak B$, and zero otherwise.

It remains to choose the numbers. Given $\epsilon$, take $\rho$, $\delta$ and $\epsilon_2$ so small that $(1-2\epsilon_2)(1-\epsilon_1)\sqrt{1-2\delta^2}\ge1-\epsilon$. Then take $K_b$ so large that $D/u=2N/(\delta^2K_b)$ is small compared with $\epsilon_2c_N\rho^2$. Finally, take $\zeta/K_b$ so small that $u$, which is of order $\delta^3K_b\sqrt{K_b/\zeta}$, is as large as we need. The powers of $u$ and of $K_n\le4u/\delta^2$ lose against the exponentials, and $\omega\le\frac12$. A film that reaches the walls of $\mathfrak B$ has at least as many blocks as there are between $C$ and the walls, so its contribution goes to zero when the box grows. What is left are the terms with $|C|$. If $|C|\ge n$, there are at most of the order of $|C|/n$ blocks in $\mathcal N_C$, each with a factor $C_NK_n^{d/2}e^{4D}$, and $D\le2Nn$. The term $n|C|$ of step 5 has the coefficient $2\sqrt{K_b\zeta}\;\ell_\nu$, and $2\sqrt{K_b\zeta}\;n\le\sqrt2\,\delta K_b$. So together they give $c'|C|$ with $c'$ at most of the order of $K_b$. If $|C|<n$, there is nothing to prove: $\langle W_\nu(C)\rangle\le1$, and the area term is itself at most $c'|C|$, because $|\Sigma|\le n|C|$.\qedbox

\paragraph{The zero mode becomes a field.} An instanton of quantum mechanics has a position $z$, and we integrate over one number. The wall has a position $z(x,y)$ in every column, and neighboring columns talk to each other. To move all of them together costs nothing. To let $z$ vary slowly from column to column costs $\frac12T_\nu\int|\nabla z|^2$, the tension times the area that the wall gains when it bends. So the zero mode has become a massless field on the sheet, the Goldstone mode of the translations that the wall breaks~\cite{Ogilvie1981}. If $\nu$ is a fundamental weight, it is the only massless field there: for $N=2$ and $3$, where the path is straight, one finds this by hand, and for $4\le N\le8$ we have checked it numerically (script in the ancillary files). The other fluctuations of the wall have masses of order $m_1$.

What does this field do? It changes the tension only at the relative order $m_1^2/T_\nu$, which is tiny. But a massless field feels the ends of the string, however far away they are. The loop holds it at $z=0$. So between two static charges at a distance $R$ its frequencies are $\pi n/R$, and its zero-point energy is $\frac12\sum_{n\ge1}\frac{\pi n}R$. What diverges in this sum belongs to the tension and to the charges, and what is left is a Casimir energy. At distances that are large compared with the Debye length we therefore expect the potential
\begin{equation}
V(R)=T_\nu R+{\rm const}-\frac{\pi}{24\,R}+\cdots .
\end{equation}
The last term is the L\"uscher term~\cite{LSW1980,Luscher1981}. It is universal: it knows neither the profile of the instanton nor its action, only that one massless field lives on the sheet. (In four dimensions it is twice as large, because a string can move in two directions. Ours fills the circle, and only one direction is left.) For a string that closes on itself, the corresponding term in QED$_3$ has been computed in~\cite{ABS2025}. The same field tells us how far the wall wanders. In the middle of the loop $\langle z^2\rangle\simeq\frac1{2\pi T_\nu}\log m_1R$~\cite{LMW1981}, and this is much less than the square of the thickness, $m_1^{-2}$, unless $R$ is as large as $m_1^{-1}e^{2\pi T_\nu/m_1^2}$~\cite{ABS2025}, the exponential of an exponential. So the string is thick, and it is quiet.

For the monopole gas this is what we expect, and not a theorem. \Cref{res:arealaw} cannot see the new term, which is far smaller than the errors that the theorem allows. (One also needs that the cells do not pin the wall. We expect this for cells smaller than about $T_\nu^{-1/2}$, and the window \eqref{eq:window} has room for them.) Can one prove a universal term of this kind? In two dimensions there is an encouraging example. For Ising models that cannot be solved exactly, the finite-size term at the critical temperature has been proved to be universal, by renormalization-group methods together with an inequality~\cite{GiulianiMastropietro2013}.

\paragraph{The decay of correlations.} The two results above use no expansion, and they do not give what only an expansion gives: that truncated correlations decay exponentially, and at which rate. This is done in \cref{app:decay}, on cells that hold many monopoles. The expansion there uses \cref{res:vector} twice: part (b) says that the weight of a cell is close to a sum of Gaussians, and part (d) that walls are expensive.

\paragraph{Other weights.} \cref{res:vector} does not depend on the cube weights \eqref{eq:cubegen}, and this helps with $\mathrm H_{\rm D}$. Suppose that the weight of a cell is $\sum_{q\in\Qv}W(q)\,e^{iq\cdot\sigma}$, with $W(q)=W(-q)\ge0$ falling off fast with $|q|$, and that the weight of a single monopole is known only to lie between two bounds, the lower one being $W_-$. The sum $\sum_qW(q)\,(1-\cos q\cdot\sigma)$ vanishes on $2\pi\Lw$, and it is at least $2W_-V(\sigma)$. So the minima are the same, and the lemma holds with constants that depend on the ratio of the two bounds. What the gas of the four-dimensional theory adds to this is that cores are extended objects, so that the weights of neighboring cells are not independent. \cref{res:monotone,res:arealaw} ask for more: the logarithm of the weights must be a sum of cosines with positive coefficients. The exact gas has this property, also when monopoles of higher charge or magnetic bions are added with positive fugacities. A core that keeps a second one out of its cell does not, and neutral corrections need not have it.
\section{The monopole determinants: locality and zero modes}\label{app:fugacity}

\inwords{What is the weight of a single monopole? \Cref{sec:fugacity} gives the answer, and here are the calculations behind it: why a heavy regulator enters only through local terms, how each of the four zero modes brings one power of its mass, and why the mass of the holonomy makes the monopole a little more expensive. All this is one loop. On a small circle the coupling is weak at every distance, and the leading exponents of the gap and of the string tension need no more than this. What comes after it changes the prefactor and not these exponents, given the bounds of \cref{sec:status}.}

The local coefficients come from the standard expansion of the heat kernel~\cite{Vassilevich2003}, and the norms of the zero modes are the known ones~\cite[eq.~(3.20)]{DHKM1999}. The screened tail belongs to the theories in which the holonomy is massive, and for $SU(2)$ its result is the known expansion of the monopole mass~\cite{AnberPoppitz2011,KirkmanZachos1981}.

\paragraph{Proper time and locality.} Let $\Delta$ be a non-negative Laplace-type operator on $\R^3\times S^1_L$ and $\Delta_0$ its vacuum counterpart with the same holonomy. With $\log(u/v)=-\int_0^\infty\frac{dt}t(e^{-tu}-e^{-tv})$,
\begin{equation}\label{eq:propertime}
\log\detpM\Delta=-\int_0^\infty\frac{dt}t\,\big(1-e^{-tM^2}\big)\Big[\Tr_\rho\big(e^{-t\Delta}-e^{-t\Delta_0}\big)-n_0^\rho(\Delta)\Big].
\end{equation}
Here $\Tr_\rho$ is the trace over a ball, $|\vx|\le\rho$, times the circle, and $n_0^\rho$ is the integral of the density of the zero modes over it. \emph{Why a ball?} The holonomy around a BPS monopole has a $1/r$ tail, and a path that winds around the circle feels it. So over all of space the trace does not exist. For $-D^2_\adj$ it grows linearly with $\rho$, at every fixed $t$: this is the one-loop potential of the tail, which we met at the end of \cref{sec:fugacity}. The power of $M$ does not notice it. The derivative of \eqref{eq:propertime} with respect to $\log M^2$ has $M^2e^{-tM^2}$ in the place of $\frac1t(1-e^{-tM^2})$, and for large $M$ it sees the bracket only at $t\lesssim M^{-2}$. At small $t$ the bracket tends to $a_2^\rho(\Delta)-n_0^\rho(\Delta)$, with $a_2^\rho$ the integral of \eqref{eq:logM} over the ball: the $t^{-2}$ term cancels against the vacuum, and so does the $t^{-1}$ term, because $\tr E=0$ for all operators used here. The densities of $a_2$ and of the zero modes fall off like $1/r^4$, so $a_2^\rho-n_0^\rho$ differs from $a_2-n_0$ by $O(1/m_W\rho)$. This is \eqref{eq:logM}, with $M\to\infty$ first and $\rho\to\infty$ afterwards. (At large $t$ and fixed $\rho$ the bracket is $O(t^{-1/2})$, so the integral converges. For $-D^2$ this is the diamagnetic inequality. For $\Delta_-=\Dsf^\dagger\Dsf$ it follows, since $e^{-t\Delta_-}$ without its zero modes is $\int_t^\infty\!ds\,\Dsf^\dagger e^{-s\Delta_+}\Dsf$, with $\Delta_+=-D^2\otimes1_2$.)

The heat kernel on $\R^3\times S^1$ is a sum over windings $k$ of the kernel on the covering space, with holonomy phases. At small $t$ the terms with $k\ne0$ are bounded by a constant times $t^{-2}e^{-k^2L^2/4t}$ and the volume of the ball, by the diamagnetic inequality, and at fixed $\rho$ they change the $M$-dependence only by an amount that is exponentially small in $ML$. The $k=0$ term has the local expansion of a configuration on $\R^4$, with $a_2$ as in \eqref{eq:logM}. On the screened background of \cref{res:fugacity} the holonomy reaches its limit exponentially fast, and there the trace over all of space exists at every $t$. That the integral over $t$ converges too, and gives the finite number in $\mathcal K_N$, is a part of (iv) of that computation.

\paragraph{The trace of a difference.} In the ratio $\Rs$ the growth cancels, and what is left is \eqref{eq:reltrace}. Here is the proof, for any representation $R$ with weights $w$. Let $\Delta_-=\Dsf^\dagger\Dsf$ and $\Delta_+=\Dsf\Dsf^\dagger$ on the BPS background, and let $\bar s_\mu=(i\vec\sigma,1)$, so that $\Dsf^\dagger=-\bar s_\mu D_\mu$. Put $K=\Dsf\,e^{-t\Delta_-}=e^{-t\Delta_+}\,\Dsf$. The time derivative of $e^{-t\Delta_-}$ is $-\Dsf^\dagger K=\bar s_\mu D_\mu K$, and that of $e^{-t\Delta_+}$ is $-K\Dsf^\dagger$, in which $D_\mu$ acts on the other end of the kernel. Under the trace the two ends together give a total derivative, at every point and at every time:
\begin{align}
\frac{\partial}{\partial t}\,\tr\big(e^{-t\Delta_-}-e^{-t\Delta_+}\big)(x,x)=\partial_\mu J_\mu,\qquad J_\mu=\tr\big[\bar s_\mu K(x,x)\big].
\tag{\ref*{eq:propertime}$'$}\label{eq:localindex}\end{align}
As $t\to0$ the integral over the ball tends to that of the index density $\frac{T(R)}{16\pi^2}F^a\tilde F^a$, and this is $2T(R)Q=\sum_wk_w\varphi_w$ up to $O(1/\rho)$. The rest is the flux of $J$ through a large sphere. What is there to see? In a time $t$ heat travels a distance of order $\sqrt t$, so it does not reach the core. It sees an abelian field, up to terms of order $e^{-m_W\rho}$. For the weight $w$ this is the phase $e^{2\pi i\varphi_w}$ around the circle, up to $O(1/\rho)$, and the magnetic field $B_i=\frac{k_w}2\,\hat r_i/r^2$, whose flux is $2\pi k_w$. So we need $J$ only to first order in a constant field. There $\bar s_i\Dsf=D_i+i\epsilon_{ijk}\sigma_kD_j+i\sigma_iD_4$ and $e^{-t\Delta_-}=(1+2t\,\vec\sigma\cdot\vec B)\,e^{tD^2}$, and the trace over the spin leaves two terms, the orbital motion and the magnetic moment of the spin: $J_i=2\,(D_ie^{tD^2})(x,x)+4it\,B_i\,(D_4e^{tD^2})(x,x)$. The heat kernel is a sum over paths that wind $p$ times around the circle, $p\in\Z$, each with the weight $(4\pi t)^{-2}e^{-p^2L^2/4t}$ and the phase $e^{2\pi ip\varphi_w}$. On such a path $D_4$ gives $-\frac{pL}{2t}$, from the Gaussian, and $D_i$ gives $\frac i2pL\,F_{i4}=\frac i2pL\,B_i$, from the phase. Both are odd in $p$, so the two directions add up to a sine:
\begin{align}
J_i=(4-2)\,\frac{L\,B_i}{(4\pi t)^2}\,\sum_{p\ge1}p\,\sin(2\pi p\varphi_w)\,e^{-p^2L^2/4t},
\tag{\ref*{eq:propertime}$''$}\label{eq:windingflux}\end{align}
where $4$ is the spin and $-2$ the orbital motion. The flux through the sphere times the circle is $\frac{k_wL^2}{4\pi t^2}\sum_pp\,\sin(2\pi p\varphi_w)\,e^{-p^2L^2/4t}$, and since $\int_0^t\frac{ds}{s^2}\,e^{-p^2L^2/4s}=\frac4{p^2L^2}\,e^{-p^2L^2/4t}$, its integral over the time is the second term of \eqref{eq:reltrace}. What we have left out is of second order in the field or contains a derivative of it. It is $O(\rho^{-3})$ on the sphere, and its flux vanishes like $1/\rho$, uniformly in the time up to $t$. (For a path that does not wind the term with one derivative could be large at small $t$, but it is proportional to $D_\mu F_{\mu\nu}=0$.)\qedbox

\noindent Level by level on the circle the formula reads $\sum_w\frac{k_w}2\,{\rm erf}(h_{w,n}\sqrt t)$, with $h_{w,n}=\frac{2\pi}L(\varphi_w+n)$ the three-dimensional mass of the weight $w$ on the level $n$, and Poisson resummation over $n$ gives \eqref{eq:reltrace}. Its Laplace transform is the known form of the regulated index~\cite{NyeSinger2000,PU2009}, $\sum_w\frac{k_w}2\,h_{w,n}/\sqrt{h_{w,n}^2+z}$. We have also checked it with a computer, by a sum over partial waves around the BPS monopole, for a doublet and for a triplet (script in the ancillary files).

\paragraph{The coefficients.} They follow from \eqref{eq:logM} in a line each. With $\tr_RT^aT^b=T(R)\delta^{ab}$ the orbital term contains $\tr_RF_{\mu\nu}F_{\mu\nu}=T(R)F^aF^a$ for each component of the field. So for the scalar Laplacian $a_2(-D_R^2)=-\frac{T(R)}6\cdot\frac1{32\pi^2}\int F^aF^a$. For the spinor Laplacians $\Delta_\mp=-D^2-\sigma_k\big(B_k\pm F_{k4}\big)$, with $B_k=\frac12\epsilon_{kij}F_{ij}$, the spin term is $\frac12\tr E^2=T(R)\big(B^a_k\pm F^a_{k4}\big)^2=\frac{T(R)}2\big(F^aF^a\pm F^a\tilde F^a\big)$. The orbital terms are equal, and $a_2(\Delta_-)-a_2(\Delta_+)=\frac{T(R)}{16\pi^2}\int F^a\tilde F^a$ is the local index density. For the vector Laplacian, where $E_{\mu\nu}=2i\,{\rm ad}F_{\mu\nu}$, the spin term is $\frac12\tr E_{\mu\nu}E_{\nu\mu}=2N\,F^aF^a$. In units of $\frac1{32\pi^2}\int F^aF^a$ it gives $4N$ and the orbital term $-\frac{2N}3$, so that $a_2(\Delta_{\rm vec})=\frac{10N}3$ in these units. The gauge field and ghosts give $a_2(\Delta_{\rm vec})-2a_2(-D^2_\adj)=\frac{11N}3$ per unit of $\frac1{32\pi^2}\int F^aF^a$, and the index cancels against the zero-mode measure. This is \eqref{eq:p}. The identity is pointwise, for any background.

\paragraph{The bosonic zero modes.} In background Feynman gauge the zero modes of $\Delta_{\rm vec}$ are $a^{(\nu)}_\mu=F_{\nu\mu}$, $\nu=1,\dots,4$. Self-duality makes them orthogonal, each of norm $\int B^aB^a=g^2S_0$. The first three are the translations, $d\xi_k=\sqrt{g^2S_0}\,dz_k$. The fourth is not a translation along the circle, since the solution is static. (We take $j<N$; for the Kaluza--Klein monopole the result follows by \cref{res:affine}.) Then $F_{4k}=-D_kA_4$, and this is a gauge rotation whose parameter is $A_4$ itself. Far from the core $A_4$ is the holonomy, so a shift by $\tau$ along this mode turns the phase of the W field by the angle $\vartheta=m_W\tau$. Hence $d\xi_4=\sqrt{g^2S_0}\,d\vartheta/m_W$, where $\vartheta\in[0,2\pi)$ is the angle of the rotation $e^{i\vartheta H_j}$ by the unbroken Cartan generator. With the factor $M/(\sqrt{2\pi}g)$ per mode,
\begin{equation}
\prod_{i=1}^4\frac{M\,d\xi_i}{\sqrt{2\pi}\,g}=\Big(M\sqrt{\frac{S_0}{2\pi}}\Big)^4\frac{d\vartheta}{m_W}\,d^3z\ \longrightarrow\ \frac{M^4S_0^2}{4\pi^2}\,\frac{2\pi}{m_W}\,d^3z=\frac{NL\,M^4S_0^2}{4\pi^2}\,d^3z,
\end{equation}
which is \eqref{eq:bosmeasure}. There are no other normalizable zero modes, on any of the $N$ affine monopoles~\cite[Thm.~7.1]{FoscoloRoss2023}. (On a self-dual background $\Delta_{\rm vec}$ is the square of a first-order operator, the linearized self-duality equation together with the background gauge condition, so a normalizable zero mode solves both. The theorem counts these solutions in spaces with a weight at infinity, and there they are the normalizable ones~\cite[Prop.~5.13]{FoscoloRoss2023}. The usual index theorems do not apply as they stand, because the fields along the Cartan directions are massless at infinity.) The count of four is twice the index of the adjoint Weyl operator, which is $2$~\cite{NyeSinger2000,PU2009}, as it must be since $\Delta_{\rm vec}\cong\Delta_-\otimes1_2$.

\paragraph{The screened tail.} We give the two energies used in \cref{res:fugacity}(iii). Let $R$ be a radius in the window $m_W^{-1}\ll R\ll m_\phi^{-1}$. Beyond $R$ the BPS monopole has a Coulomb magnetic field and a Coulomb tail of the holonomy, $\theta=\theta_\infty-\frac{L}{2r}\alpha_j$, and each costs $\frac{1}{g^2L}\int_{r>R}d^3x\,\frac{L^2}{2r^4}=\frac{2\pi L}{g^2R}$. With the mass term the tail is $\delta\theta=-\frac{L}{2r}e^{-\mathcal M_\phi r}\alpha_j$, a solution of $(-\nabla^2+\mathcal M_\phi^2)\,\delta\theta=0$, and an integration by parts gives
\begin{align}
\frac{1}{g^2L}\int_{r>R}\!d^3x\,\big[|\nabla\delta\theta|^2+\delta\theta^T\mathcal M_\phi^2\,\delta\theta\big]
&=-\frac{1}{g^2L}\oint_{r=R}\!\delta\theta\cdot\partial_r\delta\theta
=\frac{\pi L}{g^2R}\;\alpha_j^T\,e^{-2\mathcal M_\phi R}\big(1+\mathcal M_\phi R\big)\,\alpha_j\notag\\
&=\frac{2\pi L}{g^2R}-\frac{\pi L}{g^2}\,\alpha_j^T\mathcal M_\phi\,\alpha_j+O(R).
\end{align}
So the screened tail costs less than the Coulomb tail by $\frac{\pi L}{g^2}\alpha_j^T\mathcal M_\phi\alpha_j$. Inside $R$ the potential is negligible and the solution is the BPS monopole in the displaced holonomy of \eqref{eq:tail}, with action $S_0+\frac{4\pi}{g^2}\,\alpha_j\cdot\frac L2\mathcal M_\phi\alpha_j$ minus the two Coulomb energies beyond $R$. Adding the pieces, the dependence on $R$ cancels and
\begin{equation}
S=S_0+\frac{2\pi L}{g^2}\,\alpha_j^T\mathcal M_\phi\,\alpha_j-\frac{\pi L}{g^2}\,\alpha_j^T\mathcal M_\phi\,\alpha_j=S_0+\delta S .
\end{equation}
For $SU(2)$, $\alpha_j^T\mathcal M_\phi\alpha_j=2m_\phi$ and $S_0=4\pi^2/g^2$, $m_W=\pi/L$, so $\delta S=S_0\,m_\phi/(2m_W)$. This is the term $\frac12\beta$ of~\cite{KirkmanZachos1981}; the numerical solution of~\cite{ForgacsObadiaReuillon2005} reproduces the coefficient $\frac12$ to six digits.
\section{The coupling across the W thresholds}\label{app:running}

\inwords{How does the coupling of the photons stop running? Here we follow it from the cutoff down to the abelian regime, at one loop and with the threshold of every W boson kept (\cref{res:running}). At short distances it runs as in four dimensions, and below the mass of the lightest W boson it is frozen. What stops it is a cancellation of two logarithms, that of the loops that do not wind around the circle and that of the loops that do. Higher orders cannot set it in motion again, because nothing that is left carries a charge (\cref{res:freeze}). The ultraviolet half of that statement, \cref{res:allorders}, is an outline.}

The center-symmetric holonomy is a constant background, so at one loop every field is a free four-dimensional field with twisted boundary conditions on the circle, and nothing has to be put in by hand: the passage from four-dimensional running to the frozen abelian coupling comes out of the calculation. The deformation does not enter at this order. It is of order $g^0$, its quadratic form at $\Omega_0$ involves only the fluctuations of the holonomy, to which it gives the masses \eqref{eq:mphi}, and its effect on the W bosons and on the photons is of relative order $g^2$. The computation can be read in two ways, as a four-dimensional loop on a circle or as a sum over towers of three-dimensional fields, and it is the second reading that we follow.

\paragraph{Set-up.} Which photons have a coupling of their own? The normal modes of a spring--mass system. Write the photon with $N$ components, one for each eigenvalue, as in~\cite[Sect.~3.1]{UY2008}, and think of them as $N$ balls on a ring. To quadratic order the monopoles give the potential $\sum_j(\sigma_{j+1}-\sigma_j)^2$. So each monopole is a spring between two neighbors, and the Kaluza--Klein monopole is the one that closes the ring. The normal modes are plane waves with a $\Z_N$ momentum $\ell$, and their frequencies are the masses \eqref{eq:debye}. In the mode $\ell=0$ all balls move together and no spring is stretched. This is the $U(1)$ that $SU(N)$ does not have. The couplings of the photons are the same picture with more springs. A W boson couples to the difference of two components, so now there is a spring between every pair of balls. Its strength depends only on their distance along the ring, because the cyclic permutation of the eigenvalues is a symmetry (\cref{res:affine}). So the normal modes are the same plane waves.

As matrices of the Cartan subalgebra these $N-1$ modes are
\begin{equation}
\hat H_\ell=\frac1{\sqrt N}\,{\rm diag}\big(1,\,\omega^{\ell},\,\omega^{2\ell},\,\dots,\,\omega^{(N-1)\ell}\big),\qquad\ell=1,\dots,N-1,\quad\omega=e^{2\pi i/N},
\end{equation}
traceless and with $\tr\hat H_\ell^\dagger\hat H_{\ell'}=\delta_{\ell\ell'}$. Up to a phase they are the powers of the center-symmetric holonomy itself, $\hat H_\ell^\dagger=\Omega_0^\ell/\sqrt N$. A single $\hat H_\ell$ is in general not Hermitian (only $\hat H_{N/2}$ is, for even $N$), and then it is not a generator of $SU(N)$. But $\hat H_{N-\ell}=\hat H_\ell^\dagger$, and the two waves $\ell$ and $N-\ell$ combine into a cosine and a sine, $\frac1{\sqrt2}(\hat H_\ell+\hat H_\ell^\dagger)$ and $\frac1{\sqrt2\,i}(\hat H_\ell-\hat H_\ell^\dagger)$. These are generators, and together they are an ordinary basis of the Cartan subalgebra. The two photons of a pair have the same coupling. For $N\le3$ all photons do, and any orthonormal basis would serve. From $N=4$ on they mix in the usual basis, and here they do not.

A W boson between the eigenvalues $j$ and $j'$, with the root $\alpha=e_j-e_{j'}$, feels the difference of two entries of $\hat H_\ell$. It is a dipole on the ring, in a wave with a wavelength of $N/\ell$ steps. So it couples to the mode $\ell$ with the strength $|\alpha\cdot\hat H_\ell|^2=\frac1N|\omega^{\ell j}-\omega^{\ell j'}|^2=\frac4N\sin^2\frac{\pi\ell d}{N}$, $d=j-j'$. This is largest when the dipole is half a wavelength long, and zero when it is a whole one. The fields of the W boson have the twisted momenta of \cref{res:gaussian}: in three dimensions they are a tower of W bosons with masses $M_{d,k}=\frac{2\pi}{L}|k+\frac dN|$, $k\in\Z$. (On the lattice these masses are sines~\cite{PoppitzUnsal2010}, $\frac2a\big|\sin\frac\pi\Gamma(k+\frac dN)\big|$ with $k=0,\dots,\Gamma-1$. In this appendix we take $a\to0$ at fixed $L$, and $a$ remains only as the cutoff of a logarithm.) Summing the two roots $\pm(e_j-e_{j'})$ and all pairs with the same $d$ gives the weight $2\sin^2(\pi\ell d/N)$ for each $d=1,\dots,N-1$; these weights add up to $N$ for every $\ell$.

\paragraph{One basis for the photons and the W bosons.} The powers of $\Omega_0$ are part of a well-known basis of the whole Lie algebra~\cite{TanizakiUnsal2022,GAO1983}, made of a clock matrix, here $\Omega_0$, and a shift matrix, the $P$ of \cref{res:affine}, which moves every eigenvalue one step along the ring. For the $N^2-1$ matrices $\Omega_0^mP^d$, with $m$ and $d$ modulo $N$ and not both zero,
\begin{equation}
\Omega_0\,\big(\Omega_0^mP^d\big)\,\Omega_0^{-1}=\omega^{-d}\,\Omega_0^mP^d,\qquad\big[\Omega_0^\ell,\,\Omega_0^mP^d\big]=\big(1-\omega^{\ell d}\big)\,\Omega_0^{m+\ell}P^d .
\end{equation}
The first relation gives the masses: $d=0$ are the photons, and $d\ne0$ are the W bosons with the masses $M_{d,k}$, the same for all $N$ values of $m$. The second gives the couplings: a photon hands its momentum $\ell$ to a W boson and leaves $d$ as it is. For matrices of unit norm the amplitude is $(1-\omega^{\ell d})/\sqrt N$, and the square of its modulus is the strength $\frac4N\sin^2\frac{\pi\ell d}N$ of the dipole. So $d$ is the length of the dipole and $m$ its momentum along the ring, and in this basis the W bosons are plane waves in color, as the photons are.

\paragraph{The vacuum polarization.} We work in background Feynman gauge, in second-order form: each charged field contributes $\log\det(-D^2+\text{spin}\cdot F)$, whose orbital part is that of a complex scalar, weight $(1-2x)^2$ in the Feynman parameter $x$, and whose spin part has weight $1$. For a W boson the four components less the two ghosts leave one complex scalar and a spin term of strength $-4$. Per root,
\begin{equation}\label{eq:weights}
w_W(x)=(1-2x)^2-4,\qquad -\int_0^1\!dx\,w_W(x)=\frac{11}3,
\end{equation}
the contribution of a W boson to $b_0/N$: $-\frac13$ from the orbital part and $4$ from the spin. The coefficient of the Cartan $F^2$ in the mode $\ell$, at three-dimensional momentum $p$, is then
\begin{equation}\label{eq:pol}
\frac{8\pi^2}{g_\ell^2(p)}=\frac{8\pi^2}{g_0^2}+\sum_{d=1}^{N-1}2\sin^2\frac{\pi\ell d}{N}\int_0^1\!dx\,w_W(x)\,\frac{\pi}{L}\sum_{k\in\Z}\frac{1}{\sqrt{\Delta_W+M_{d,k}^2}},\quad\Delta_W=x(1-x)\,p^2 .
\end{equation}
Each term of the sum over $k$ is the vacuum polarization of one massive charged field in three dimensions, $\frac\pi L(\Delta+M^2)^{-1/2}=\frac{8\pi^2}{L}\int\!\frac{d^3q}{(2\pi)^3}\,(q^2+\Delta+M^2)^{-2}$. It is finite, a power of the mass, as it must be in a super-renormalizable theory. Only the sum over the tower diverges, logarithmically; it is cut off at $1/a$, where $g_0=g(a)$. The logarithm of four dimensions is made of the powers of three.

\paragraph{Winding loops.} Poisson resummation in $k$ gives
\begin{equation}\label{eq:poisson-kk}
\frac{\pi}{L}\sum_{k\in\Z}\frac{1}{\sqrt{\Delta+(2\pi/L)^2(k+q)^2}}=\frac12\log\frac{1}{a^2\Delta}+c+2\sum_{n\ge1}\cos(2\pi nq)\,K_0\big(nL\sqrt\Delta\big),
\end{equation}
with $c$ a constant. The $n=0$ term is the four-dimensional loop, and the term $n$ is a loop that winds the circle $n$ times and picks up the holonomy phase $e^{2\pi inq}$, as the worldlines of \cref{res:closed} do. The cutoff appears only in the $n=0$ term, where it combines with $g_0$ into $\Lambda$.

\paragraph{Why the coupling freezes.} Put $z=L\sqrt\Delta$, the momentum in units of $1/L$. The loop that does not wind gives $-\log z$ at every momentum. This is the logarithm of four dimensions. For $z\gg1$ the loops that wind are exponentially small. For $z\ll1$ all of them up to $n\sim1/z$ count, and together they are a logarithm as well, with the opposite sign. For $SU(2)$, where $q=\frac12$ and the holonomy phase is a sign,
\begin{equation}
2\sum_{n\ge1}(-1)^nK_0(nz)=+\log z+\gamma-\log\pi+O(z^2),
\end{equation}
with $\gamma$ Euler's constant. The two logarithms cancel, and that is the freezing! It happens for every $N$, and for each W boson separately. The levels say why it must. For $0<q<1$ none of them is at zero mass, so the left side of \eqref{eq:poisson-kk} is smooth at $\Delta=0$, and no logarithm can survive on the right. At the trivial holonomy, $q=0$, there is no phase, and
\begin{equation}
2\sum_{n\ge1}K_0(nz)=\frac\pi z+\log z+\gamma-\log4\pi+O(z^2).
\end{equation}
The logarithms cancel again, but $\pi/z$ is left over. It is the level at zero mass, a massless charged gluon in three dimensions, and it makes the coupling grow. So for $SU(2)$ the two theories of \cref{fig:twocircles} differ by the sign $(-1)^n$!

\begin{result}[Computation]{(The coupling across the W thresholds) \COMP}\label{res:running}
At one loop around the center-symmetric holonomy, the coupling of the Cartan mode $\ell$ at three-dimensional momentum $p$ is
\begin{multline}\label{eq:running}
\frac{8\pi^2}{g_\ell^2(p)}=\frac{11N}{3}\log\frac{1}{L\Lambda}+\frac{32N}9\\+\sum_{d=1}^{N-1}2\sin^2\frac{\pi\ell d}N\int_0^1\!dx\,w_W(x)\Big[-\frac12\log(L^2\Delta_W)+2\sum_{n\ge1}\cos\frac{2\pi nd}N\,K_0\big(nL\sqrt{\Delta_W}\big)\Big],
\end{multline}
with $\Lambda$ defined by $8\pi^2/g_\ell^2(p)=b_0\log(p/\Lambda)+o(1)$ as $pL\to\infty$. (i) For $pL\gg1$ it runs with the four-dimensional $b_0=\frac{11}{3}N$ of pure Yang--Mills theory,
\begin{equation}
\frac{8\pi^2}{g_\ell^2(p)}=\frac{11N}{3}\log\frac p\Lambda+N\Big[\frac3{\sin^2(\pi\ell/N)}-1\Big]\frac{m_W^2}{p^2}+O\big((pL)^{-4}\big),\qquad m_W=\frac{2\pi}{NL}.
\end{equation}
This is four-dimensional asymptotic freedom, $g_\ell^2(p)\to0$ as $p\to\infty$. The second term is what the loops that wind leave at large momentum. (ii) For $p\ll m_W$ it freezes at
\begin{equation}\label{eq:frozen}
\frac{8\pi^2}{g_\ell^2(0)}=\frac{11N}{3}\log\frac{1}{L\Lambda}+\frac{32N}9+\frac{11}3\sum_{d=1}^{N-1}2\sin^2\frac{\pi\ell d}N\,\Big[\log4\pi+\tfrac12\,\psi\big(\tfrac dN\big)+\tfrac12\,\psi\big(1-\tfrac dN\big)\Big],
\end{equation}
$\psi$ the digamma function. The sum over $d$ can be done, and the frozen coupling is the four-dimensional one-loop coupling at a scale proportional to $m_W=2\pi/(NL)$:
\begin{equation}\label{eq:mustar}
\frac{8\pi^2}{g_\ell^2(0)}=\frac{11N}{3}\log\frac{\mu_{*,\ell}}{\Lambda},\qquad \mu_{*,\ell}=\frac{e^{32/33-\gamma}}{\sin(\pi\ell/N)}\;m_W ,
\end{equation}
with $e^{32/33-\gamma}=1.4807$. (The factor $e^{32/33}$ belongs to this $\Lambda$, which is that of the background Feynman gauge. For the $\Lambda$ of Pauli--Villars regularization it is absent, and the coupling freezes at the value that it has at the scale $e^{-\gamma}m_W/\sin(\pi\ell/N)$.) The first correction is of order $p^2/m_W^2$; in $8\pi^2/g^2$ it is $1.33\,p^2/m_W^2$ for $SU(2)$. (iii) The frozen coupling depends on $\ell$ but not on the cutoff, and not on $\kappa$.
\end{result}

\noindent\emph{Derivation.} Insert \eqref{eq:poisson-kk} into \eqref{eq:pol}. At large $p$ the $n=0$ terms give $b_0\log(pL)$, since the weights add up to $N$ and $-\int w_W=\frac{11}3$, plus a constant from $\int w_W\log x(1-x)$: with $\int_0^1\log x(1-x)\,dx=-2$ and $\int_0^1(1-2x)^2\log x(1-x)\,dx=-\frac89$ it is $-\frac{32}9N$, which the constant in \eqref{eq:running} cancels once $\Lambda$ is defined as stated. The loops that wind leave a power. $K_0$ is exponentially small, but not at the two ends of the $x$ integral, where one line of the loop carries no momentum and winds at no cost, while the other gives $1/p^2$. There $w_W\to-3$, and with $\int_0^\infty\!dx\,K_0(npL\sqrt x)=2/(npL)^2$
\begin{equation}
\int_0^1\!dx\,w_W(x)\,K_0\big(nL\sqrt{\Delta_W}\big)=-\frac{12}{(npL)^2}+O\big((npL)^{-4}\big).
\end{equation}
In the sum over $d$ the windings that are multiples of $N$ come with the weight $N$, those that are $\pm\ell$ modulo $N$ with $-\frac N2$, and all others drop out. With $\sum_{m\in\Z}(mN+\ell)^{-2}=\pi^2/(N\sin\frac{\pi\ell}N)^2$ this is (i). (In a block-spin step a line of so small a momentum is not yet integrated, and what wraps the circle is exponentially small, \cref{app:weights}.) At $p\to0$, $\Delta_W\to0$ and the bracket no longer depends on $x$. Its value is most easily read off from the left side of \eqref{eq:poisson-kk} at $\Delta=0$: $\frac\pi L\sum_k\frac{L}{2\pi|k+q|}=\frac12\sum_k|k+q|^{-1}$, which, with the same cutoff, is $-\frac12[\psi(q)+\psi(1-q)]$ up to the $q$-independent constant fixed by (i). This gives \eqref{eq:frozen}. For \eqref{eq:mustar} one needs two finite sums of the digamma function: $\sum_{d=1}^{N-1}\psi(\frac dN)=-(N-1)\gamma-N\log N$ and, for $0<\ell<N$, $\sum_{d=1}^{N-1}\cos\frac{2\pi\ell d}{N}\,\psi(\frac dN)=N\log\big(2\sin\frac{\pi\ell}{N}\big)+\gamma$, the second a form of Gauss's digamma theorem. With them the sum in \eqref{eq:frozen} is $N\big[\log\frac{2\pi}{N\sin(\pi\ell/N)}-\gamma\big]$. The answer is simple because the towers of all $d$ together are a single tower, with masses $2\pi|s|/(NL)$, $s=kN+d$, and weights $1-\cos(2\pi\ell s/N)$, so that the dependence on $\ell$ is that of $\sum_{s\ge1}\cos(s\theta)/s=-\log(2\sin\frac\theta2)$ at $\theta=2\pi\ell/N$. The same tower gives the correction at small momentum, $\frac{19N}{60}\big[\zeta(3)-\sum_{s\ge1}s^{-3}\cos(2\pi\ell s/N)\big]\,p^2/m_W^2$, where $-\frac{19}{30}=\int_0^1dx\,w_W(x)\,x(1-x)$. The cutoff has left with $\Lambda$, which is (iii).\qedbox

\paragraph{What the formula says.} The term $-\frac12\psi(d/N)\simeq\frac{N}{2d}$ for small $d/N$ is the three-dimensional vacuum polarization of the lightest W bosons, a power and not a logarithm; it is a correction of relative order $g^2N/(8\pi^2d)$ to $8\pi^2/g^2$, so the 't~Hooft coupling is the expansion parameter of the abelian regime, as in the estimate of the eigenvalue spread in \cref{sec:oneloop}. Numerically, \eqref{eq:running} exceeds $b_0\log(p/\Lambda)$ at $pL=300$ by the power in (i), to $2\times10^{-4}$ of its size, for $N$ from $2$ to $20$, and \eqref{eq:frozen} agrees with \eqref{eq:running} at $pL=10^{-7}$ to $3\times10^{-7}$ for $N=2,\dots,8$ (script in the ancillary files). The effective scale of \eqref{eq:mustar} is $\mu_*/m_W=1.48$ ($N=2$), $1.71$ ($N=3$), $2.09$ and $1.48$ ($N=4$, $\ell=1,2$), $2.52$ and $1.56$ ($N=5$, $\ell=1,2$). So for small $N$ the coupling stops running at the scale of the W masses up to a factor of order one, earlier for the long-wavelength modes of the $\Z_N$ Fourier basis than for the short ones. For $SU(2)$, $\mu_*L=\pi\,e^{32/33-\gamma}$. Nothing in the crossover is large: each threshold changes the slope by its share of $b_0$, smoothly, over a factor of a few in $p$.

\paragraph{Earlier computations.} For the theories with adjoint fermions the one-loop couplings of the photons at the center-symmetric holonomy are known. The towers are the same, and the fermions add their own weights. For the supersymmetric theory and all gauge groups they are in~\cite{AnberPoppitzTeeple2014}, in terms of the digamma functions of \eqref{eq:frozen}, together with the observation that at large $N$ the sum over the tower amounts to four-dimensional running from the scale of the circle down to that of the lightest W bosons. For $SU(2)$ and $SU(3)$ with adjoint fermions the one-loop vacuum polarization is computed exactly in~\cite{AnberSulejmanpasic2015}, and its infrared logarithms cancel. For all $N$ and $n_f$ massive adjoint fermions the result, from~\cite{Lai2023}, is
\begin{equation}
\frac{8\pi^2}{g_\ell^2}=\frac{8\pi^2}{g^2(e^{-\gamma}m_W)}+N\,\frac{11-2n_f}{3}\,\log\frac{1}{\sin(\pi\ell/N)}+\dots,
\end{equation}
with dots for a function of the fermion masses, and the dependence on $\ell$ is read there as running in a lattice momentum. Without fermions this is \eqref{eq:mustar}. The scale $e^{-\gamma}m_W/\sin(\pi\ell/N)$ is the same, and the factor $e^{32/33}$ is the ratio of the two definitions of $\Lambda$: ours by the momentum dependence of the two-point function, that of~\cite{Lai2023} by subtracting the pole, with four components of the gluon. The one-loop kernel at finite momentum, and its diagonalization in the modes $\ell$, are in that paper too~\cite[Eqs.~(3.42)--(3.51)]{Lai2023}, before the momentum is set to zero. What is added here is the theory with the deformation in place of the fermions, the coupling at every momentum in the forms \eqref{eq:running-mode} and \eqref{eq:running-avg} below, and the comparison with the trivial holonomy.

\paragraph{Without center stability.} The same computation can be done at the trivial holonomy $\Omega=\mathbf 1$, the minimum of the one-loop potential at $\kappa=0$ (\cref{res:positivity}), where $\Zzero$ is broken. Every root then has $d=0$. The towers are $M_k=2\pi|k|/L$, and their members $k=0$ are massless: the gluons of the three-dimensional theory and the adjoint scalar $A_4$, which has no mass at this order. The weights add up to $N$, and after the resummation \eqref{eq:poisson-kk} every cosine is one:
\begin{equation}\label{eq:running-broken}
\frac{8\pi^2}{g^2(p)}=\frac{11N}{3}\log\frac{1}{L\Lambda}+\frac{32N}9+N\int_0^1\!dx\,w_W(x)\Big[-\tfrac12\log(L^2\Delta_W)+2\sum_{n\ge1}K_0\big(nL\sqrt{\Delta_W}\big)\Big].
\end{equation}
This is the coefficient of $\tr F^2$ for a background field of the unbroken group, in the same gauge. For $pL\gg1$ it is $\frac{11N}{3}\log(p/\Lambda)-4\pi^2N/(pL)^2+\dots$: the running does not know the holonomy, only the correction does. For $pL\ll1$ the two logarithms cancel, as they do at the center-symmetric point, and what remains is the term $\pi/z$ of the member $k=0$ of the tower. With $\int_0^1dx\,w_W(x)/\sqrt{x(1-x)}=-\frac{7\pi}{2}$,
\begin{equation}\label{eq:broken-3d}
\frac{8\pi^2}{g^2(p)}=\frac{11N}{3}\log\frac{4\pi e^{32/33-\gamma}}{L\Lambda}-\frac{7\pi^2N}{2\,pL}+O(p^2L^2),\qquad\text{that is,}\qquad\frac{1}{g_3^2(p)}=\frac{1}{g_3^2}-\frac{7N}{16\,p},
\end{equation}
where $g_3^2=g^2/L$ and $g$ is the four-dimensional coupling at the scale $4\pi e^{32/33-\gamma}/L=18.6/L$. The first term is the logarithm of four dimensions, stopped at the scale of the circle. The second is the vacuum polarization of the massless fields of the three-dimensional theory: the same power as that of a W boson in \eqref{eq:pol}, with nothing but the momentum under the square root. Of the $\frac7{16}$, the gluons contribute $\frac{15}{32}$ and the scalar $-\frac1{32}$; at the next order the scalar acquires the electric mass, of order $\sqrt\lambda/L$, and drops out below it. So below $1/L$ the coupling neither runs logarithmically nor freezes. Its expansion parameter is $\frac7{16}\,g_3^2N/p$, linear in the distance, and the one-loop expression reaches zero at
\begin{equation}\label{eq:pstar}
p_*=\frac{7}{16}\,g_3^2N=\frac{7}{16}\,\frac{\lambda}{L},\qquad\lambda=g^2N .
\end{equation}
This is the curve on the left of \cref{fig:twocircles}c. There $L\Lambda=10^{-3}$, so that $\lambda=2.19$ and $p_*=0.96/L$: the magnetic scale is not separated from the scale of the circle at all, and it is a thousand times $\Lambda$. A magnetic length ten times the circle would need $\lambda=0.23$, which at one loop is $L\Lambda\sim10^{-40}$. Two cautions are in order. The number $\frac7{16}$ belongs to the background Feynman gauge, as does the form of \eqref{eq:running-broken} between its two limits: this is the coupling of a non-abelian field off its mass shell. What does not depend on such a choice is the scale, $g_3^2N$ up to a number of order one. And near $p_*$ every order of the three-dimensional expansion is as large as the first, which is the problem identified by Linde~\cite{Linde1980}: the curve shows where the weak coupling ends, not what the coupling does beyond. Numerically, \eqref{eq:running-broken} agrees with the direct sum over the tower to $10^{-6}$ and with \eqref{eq:broken-3d} to $10^{-3}$ for $pL\le0.3$ (script in the ancillary files). The comparison with \eqref{eq:frozen} is the point. At the center-symmetric holonomy the same powers are present, one for each W boson, but each has a mass under the square root. Their sum is the logarithm, it stops at $\mu_*$, and nothing grows below. Center stability puts a mass where the momentum stands in $g_3^2N/p$.

\paragraph{Larger $N$: the dense tower.} The sum over $d$ in \eqref{eq:running} can be done at every $p$, not only at $p=0$. The weights obey $\sum_{d=1}^{N-1}2\sin^2\frac{\pi\ell d}{N}\cos\frac{2\pi nd}{N}=N\big[\delta_{n,0}-\frac12\delta_{n,\ell}-\frac12\delta_{n,-\ell}\big]$, with the Kronecker symbols read modulo $N$, and so
\begin{multline}\label{eq:running-mode}
\frac{8\pi^2}{g_\ell^2(p)}=\frac{11N}{3}\log\frac{1}{L\Lambda}+\frac{32N}9\\+N\int_0^1\!dx\,w_W(x)\Big[-\frac12\log(L^2\Delta_W)+2\sum_{m\ge1}K_0\big(mNL\sqrt{\Delta_W}\big)-\sum_{m\in\Z}K_0\big(|mN+\ell|\,L\sqrt{\Delta_W}\big)\Big].
\end{multline}
The first sum is what a circle of size $NL$ would give: loops that wind a multiple of $N$ times. The second is special to the mode: loops of winding $\pm\ell$ modulo $N$, which contribute because the photon $\ell$ is created by $\tr(\Omega^\ell F_{\mu\nu})$ and carries center charge $\ell$. For $N=20$ and $\ell=1,\dots,10$ these are the curves of \cref{fig:running}b. Now average over the $N-1$ photons, $1/\bar g^2=\frac1{N-1}\sum_\ell1/g_\ell^2$. On the Cartan subalgebra $\sum_\ell|F_\ell|^2=\tr F^2$ and $|F_\ell|^2=\frac1N|\tr(\Omega^\ell F)|^2$, with $F_\ell$ the component of the field strength along $\hat H_\ell$. So $1/\bar g^2$ is the coefficient of the single-trace term $\tr F^2$ in the effective action, the dependence on $\ell$ sits in double-trace terms $|\tr(\Omega^\ell F)|^2$, and $\bar g$ is the coupling of a Cartan field of a single color. In the average the second sum is spread over all windings and comes with a factor $1/N$:
\begin{multline}\label{eq:running-avg}
\frac{8\pi^2}{\bar g^2(p)}=\frac{11N}{3}\log\frac{1}{L\Lambda}+\frac{32N}9\\+N\int_0^1\!dx\,w_W(x)\Big[-\frac12\log(L^2\Delta_W)+\frac{2N}{N-1}\sum_{m\ge1}K_0\big(mNL\sqrt{\Delta_W}\big)-\frac{2}{N-1}\sum_{n\ge1}K_0\big(nL\sqrt{\Delta_W}\big)\Big].
\end{multline}
Three things can be read off.

\begin{figure}[t]
\centering
\includegraphics[width=0.88\textwidth]{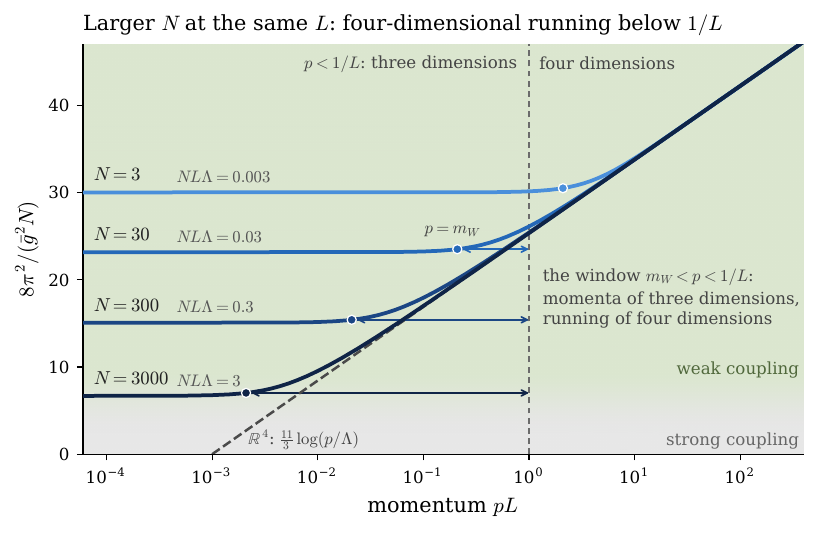}
\caption{Four-dimensional running in a theory that looks three-dimensional. The averaged coupling \eqref{eq:running-avg} against the momentum $p$, for $L\Lambda=10^{-3}$ and four values of $N$. On this axis the one-loop running on $\R^4$ is a straight line (dashed), which is also the curve of $N=\infty$. For $N=3$ the coupling is frozen below $1/L$. As $N$ grows at the same $L$, the lightest W boson moves down, $m_W=2\pi/(NL)$ (dots), and a window opens between $m_W$ and $1/L$ (arrows). Its momenta are too small to resolve the circle. Still the coupling runs as on $\R^4$, until it freezes below $m_W$, for large $N$ at the value that the line has at $2.96\,m_W$. The plateaus of $N=3$, $30$ and $300$ are at weak coupling. That of $N=3000$, with $NL\Lambda=3$, is at the edge, and for $NL\Lambda\gg1$ there is none. The takeaway: the averaged coupling sees a circle of size $NL$, and not $L$.}
\label{fig:avgrunning}
\end{figure}

First, the averaged coupling is that of a circle of size $NL$, up to $1/N$ (\cref{fig:avgrunning}). At $N=\infty$ and fixed $pL$ it is the $\R^4$ coupling, $8\pi^2/(\bar g^2N)=\frac{11}{3}\log(p/\Lambda)$. At finite $N$ and $pL\gg1$ the two differ in $8\pi^2/\bar g^2$ by $4\pi^2/(pL)^2$, whatever $N$ is. In the window $m_W\ll p\ll1/L$,
\begin{equation}\label{eq:avgwindow}
\frac{8\pi^2}{\bar g^2(p)}=\frac{11N}{3}\log\frac p\Lambda+\frac{N}{N-1}\Big[\frac{7\pi^2}{2}\,\frac1{pL}+\frac{11}{3}\log\frac{pL}{4\pi e^{32/33-\gamma}}\Big]+\dots,
\end{equation}
the four-dimensional running with a correction of relative order $1/(NpL)$; what is left out is smaller by further powers of $1/(NpL)$ and of $pL$. In this window the momenta are below the Kaluza--Klein scale, so the theory looks three-dimensional, and still its coupling runs with the four-dimensional beta function. Below $m_W$ the average freezes at $b_0\log(\bar\mu_*/\Lambda)$, where $\bar\mu_*=2e^{32/33-\gamma}N^{-1/(N-1)}m_W$ is the geometric mean of the $\mu_{*,\ell}$; it tends to $2.96\,m_W$.

Why does a theory that looks three-dimensional run as if it lived in four dimensions? In three dimensions a charged field lighter than $p$ changes the coupling by a power of $p$ and not by a logarithm. To the slope of $8\pi^2/(\bar g^2N)$ in $\log p$ each level of W bosons below $p$ contributes a term of order $1/(NpL)$, and the levels above $p$ contribute little. But the levels are evenly spaced, $2\pi s/(NL)$ with $s=1,2,\dots$ (\cref{fig:kk} and~\cite{UY2010}), and about $NpL/2\pi$ of them lie below $p$. The product does not depend on $p$, and a constant slope is a logarithm. (A row of charges does the same. Seen from farther away than their spacing it is a charged wire, and the potential of a wire is a logarithm.) In the formula, the sum over dense levels becomes the integral $\int_0^\infty dM\,\Delta_W\,(\Delta_W+M^2)^{-3/2}=1$, and the slope is $-\int_0^1dx\,w_W(x)=\frac{11}3$. So the mass $M$ of the W bosons takes the place of the fourth component of the momentum: what the fourth dimension does on $\R^4$ is done here by color.

Second, at large $N$ the plateau is at $8\pi^2/(\bar g^2N)=\frac{11}{3}\log\frac{18.6}{NL\Lambda}$, with $18.6=4\pi e^{32/33-\gamma}$. The abelian regime is at weak coupling as long as $NL\Lambda$ is small, which is the condition of \cref{sec:larger}. For $NL\Lambda\gg1$ there is no plateau: the one-loop coupling becomes strong at $p\sim\Lambda$, where the tower is still dense.

Third, a photon of fixed $\ell$ does not follow the average (\cref{fig:running}b). For $\ell\ll N$, \eqref{eq:mustar} gives $\mu_{*,\ell}\to2e^{32/33-\gamma}/(\ell L)\approx2.96/(\ell L)$, independent of $N$. The W bosons of mass $M\ll1/(\ell L)$ couple to this photon with strength $2\sin^2(\pi\ell d/N)\simeq\frac12(\ell LM)^2$, and they do not make it run. For $N=20$ and $L\Lambda=10^{-3}$ the frozen values of $g_\ell^2N/8\pi^2$ go from $0.0341$ at $\ell=1$, where $\mu_{*,1}=2.97/L$, to $0.0444$ at $\ell=10$, where $\mu_{*,10}=1.48\,m_W$. At $N=\infty$ only the loop of winding $\ell$ is left in \eqref{eq:running-mode}, and for $\ell=1$ and $L\Lambda=10^{-3}$ the curve stays within $8\times10^{-4}$, in $g^2N/8\pi^2$, of the $SU(3)$ curve of \cref{fig:twocircles}c. So the four-dimensional running down to $2\pi/(NL)$ is a property of the single-trace term, in the neutral sector, where volume independence holds.

Numerically, \eqref{eq:running-mode} and \eqref{eq:running-avg} agree with the sum over $d$ of \eqref{eq:running} to $10^{-6}$ for $N\le8$ and $pL\le3$, as does \eqref{eq:running-mode} for $N=20$, and \eqref{eq:mustar} agrees with \eqref{eq:frozen} to $10^{-11}$ for $N\le60$. For $N=30$, $300$ and $3000$ the difference of $8\pi^2/(\bar g^2N)$ between two momenta, from \eqref{eq:running-avg}, agrees with the direct sum over the masses of all W bosons to $10^{-7}$. The bracket of \eqref{eq:avgwindow} reproduces the difference between \eqref{eq:running-avg} and the $\R^4$ coupling to better than two per cent for $p\ge14\,m_W$ and $pL\le0.3$, at $N=300$, $3000$ and $3\times10^4$.

\paragraph{Seiberg--Witten theory at the $\Z_N$-symmetric points.} The photons of $\mathcal N=2$ supersymmetric Yang--Mills theory on $\R^4$~\cite{SW1994} show the same structure. On the Coulomb branch the adjoint scalar, with eigenvalues $z_1,\dots,z_N$, breaks $SU(N)$ to $U(1)^{N-1}$, and with it the group $S_N$ that permutes the photons~\cite{DouglasShenker1995}. At weak coupling the couplings of the photons follow from the one-loop prepotential, a sum over the pairs $j<j'$ of $(z_j-z_{j'})^2\log(z_j-z_{j'})^2$, so each W boson adds the logarithm of its mass to the couplings of the photons under which it is charged. (For a single mass this is the familiar picture of a coupling that runs down to the scale of the Higgs field and is frozen below it~\cite{Argyres2000,GKMMM1995}.) At the $\Z_N$-symmetric points $z_j=v\,\omega^j$ the cyclic permutations are left, each combined with an element of the discrete R-symmetry~\cite{ArgyresFaraggi1995}. (These points were studied at large $N$ in~\cite{Polchinski2001}, and with $2N$ flavors in~\cite{ArgyresPelland2000,AshokEtAl2016}.) So the couplings are again diagonal in the modes $\ell$, and
\begin{equation}\label{eq:sw}
\frac{8\pi^2}{g_\ell^2}=2\sum_{d=1}^{N-1}2\sin^2\frac{\pi\ell d}{N}\,\log\frac{M_d}{\Lambda},\qquad M_d=2|v|\sin\frac{\pi d}{N},
\end{equation}
with $\Lambda$ suitably normalized. The weights are those of \eqref{eq:pol}. In place of $\frac{11}{3}$ stands $2$, the contribution of a W multiplet to $b_0/N$ there, and in place of a tower there is one W boson for each $d$. Its mass is proportional to the chord between two eigenvalues of the scalar; on the circle the masses are the arcs between two eigenvalues of the holonomy, and their images, divided by $L$. In both theories the photon $\ell=1$ has the smallest coupling, because it hardly sees the lightest W bosons. Equation \eqref{eq:sw} is the one-loop formula, valid for $|v|\gg\Lambda$ (script in the ancillary files). Perturbation theory adds nothing to it, because of the supersymmetry, so the photons of that theory freeze at every order. The exact solution~\cite{SW1994,Nekrasov2003}, given for $SU(N)$ in~\cite{KLYT1995,ArgyresFaraggi1995} and reviewed in~\cite{Lerche1997}, adds instanton corrections. With it the photons were followed on the way to the massless monopoles~\cite{DouglasShenker1995}. There the eigenvalues lie on a segment and not on a ring, and the modes are standing waves.

How far do the photons spread? At the $\Z_N$-symmetric points of Seiberg--Witten theory every single photon stops running near $|v|$, and with it the average, although for large $N$ the lightest W bosons are far lighter than that. (Put $8\pi^2/(g_\ell^2N)=2\log(\mu_\ell/\Lambda)$ in \eqref{eq:sw}. Then $\mu_\ell$ is a geometric mean of the masses $M_d$, and $|v|<\mu_\ell\le2|v|$ for every $N$ and $\ell$. In the language of branes, the coupling runs outside a ring of $N$ branes and is constant inside it~\cite{Polchinski2001}.) On the circle the photons stop one after the other, all the way from $1/L$ down to $m_W$, and the average runs on to the end. The difference is that the W bosons on the circle have Kaluza--Klein towers, and those on $\R^4$ do not. Every level of a tower is a three-dimensional field, and below $1/L$ each one that is lighter than $p$ adds a term of order $1/(NpL)$ to the slope of $8\pi^2/(\bar g^2N)$ in $\log p$. This makes up for their smaller number. On $\R^4$ a W boson adds the same amount at every $p$ above its mass, and below $|v|$ too few of them are left.

The magnetic charges see the same split couplings: a charge $q$ feels each W boson $\alpha$ with the weight $(q\cdot\alpha)^2$, so the couplings of the photons and those of the monopoles determine each other. We will return to this elsewhere.

\paragraph{Abelian duality with the computed coupling.} Below all thresholds the Cartan action is $\sum_\ell\frac{L}{g_\ell^2(0)}\int|B_\ell|^2$, Gaussian and diagonal in $\ell$. The duality of \cref{res:dual} goes through mode by mode, with the dual stiffness $K\to K_\ell=g_\ell^2(0)/(16\pi^2L)$; since the monopole mass matrix of \cref{res:debyesteps}(a) is diagonal in the same basis, the Debye masses become \eqref{eq:debye} with $g^2\to g_k^2(0)$ in the $k$-th mode. The momentum dependence of \eqref{eq:pol} below $m_W$ is analytic for $|p|<2m_W$, so in position space the one-loop W correction is a quadratic, magnetically neutral term in the Cartan field, decaying as $e^{-2m_Wr}$. It is therefore a change of the Gaussian reference measure, which the Brydges--Federbush expansion takes as its starting point, and not a perturbation of it; by \cref{res:debyesteps}(b) it cannot give the photon a mass. What remains beyond one loop are terms of higher order in the field strength, suppressed by powers of $g^2$ and of $F/m_W^2$. At fixed small $g(L)$ the integration over these massive fields is a weak-coupling expansion of the kind that cluster expansions control; the step from $1/a$ to $1/L$ is the four-dimensional renormalization group of $\mathrm H_{\rm UV}$.

\paragraph{All orders.} The one-loop computation extends order by order, because every field that is integrated out is massive. We do this in two steps: first the heavy fields, and then the light ones.

\begin{result}[Claim]{(The abelian theory to all orders) \OUTLINE}\label{res:allorders}
Let $\kappa>1$, and let $\Omega_L$ be the Polyakov loop of the flowed links. In background Feynman gauge around the center-symmetric holonomy, integrate out every field that is massive at tree level: the W bosons at all Kaluza--Klein levels and the Kaluza--Klein modes $k\ne0$ of the Cartan field, at fixed Cartan zero modes. Then, order by order in $\lambda=g^2(NL)N$, with the bare coupling renormalized as in lattice perturbation theory, the effective action of the Cartan zero modes has a limit as $a\to0$. The limit is the Maxwell action $\sum_\ell\frac{L}{g_\ell^2}\int|B_\ell|^2$, with $g_\ell^2$ given by \cref{res:running} up to corrections of relative order $\lambda$, the action of the holonomy scalar, with the potential of \cref{res:continuum} at leading order, and gauge-invariant terms in the Cartan field strength and in the scalar whose kernels decay as $e^{-2m_Wr}$. Being functions of $B$, these terms preserve the magnetic shift symmetry $\sigma\to\sigma+{\rm const}$. The loops of the Cartan zero modes are renormalized in the same way.
\end{result}

\noindent\emph{Sketch.} Every internal line is massive, with mass at least $m_W$, so there is no infrared problem at any order. The light fields carry neither a Cartan charge nor momentum around the circle, so no diagram falls apart when a single heavy line is cut. Two disjoint heavy paths therefore join any two of its points, and this is the decay $e^{-2m_Wr}$. The ultraviolet side is Reisz's power-counting theorem for lattice Feynman integrals~\cite{Reisz1988a,Reisz1988b}: integrals of negative superficial degree converge to their continuum values as $a\to0$, and after subtraction of local counterterms so do the rest; for lattice gauge theories the counterterms can be chosen gauge invariant, and the renormalized lattice series agrees with the continuum one at each order~\cite{Reisz1989}. Two points are not in those papers, and we have checked them only at one loop. The first is the circle with its holonomy. Counterterms are local, and at distances much shorter than $L$ a field knows neither the length of the circle nor a flat holonomy. In the formulas: after the resummation \eqref{eq:poisson-kk} a loop that winds is cut off at momenta of order $1/L$, and the loops that do not wind are those of $\R^4$. The second is the deformation. It is of order $g^0$, its vertices are functions of the flowed holonomy, and correlation functions of flowed fields need no renormalization beyond that of the coupling~\cite{LuscherWeisz2011}. Neither argument is written out here with all its subdivergences. Hence the status ``outlined''.

\paragraph{Can the light fields set the coupling in motion again?} The claim holds the photons and the light holonomy fixed. Both are neutral, and at the classical level they do not even interact with each other. But both talk to the W bosons, and through W loops to each other, so they have loops of their own. These loops change the value at which the coupling freezes. They cannot make it run.

\begin{appprop}{(The coupling freezes at every order) \tagbox{OliveGreen}{proved, given \cref{res:allorders}}}\label{res:freeze}
Let $\kappa>1$. Expand in $g$ around the center-symmetric holonomy, with the mass \eqref{eq:mphi} in the propagator of the light holonomy and subtracted again in the vertices. At every order in $g$ the self-energy of the photons is diagonal in $\ell$ and transverse, and for $p\to0$ the coupling of the photon $\ell$ is
\begin{equation}
\frac1{g_\ell^2(p)}=\frac1{g_\ell^2(0)}+O(p^2)
\end{equation}
with a finite $g_\ell^2(0)$. The photons stay massless.
\end{appprop}

\noindent\emph{Proof.} The cyclic symmetry of \cref{res:affine} has the photons as eigenvectors, with a different eigenvalue for each $\ell$, so it forbids mixing. Given the claim, a diagram consists of light lines and of vertices that are smooth functions of the momenta. The last sentence of the claim covers large momenta in the light loops, and only light lines at small momenta can do harm. The holonomy has a mass, which is positive for $\kappa>1$ and small $g$, and it has no tadpole, because the same symmetry leaves $\Omega_0$ no direction in which to move. So it does no harm. The photons are massless, but they enter each vertex through their field strength only, because the vertices are gauge invariant and smooth. (The one exception would be a Chern--Simons term, and this is odd under the reflection of a long direction. So is a term $\partial_i\phi\,B_i$, by which a photon could turn into the light holonomy.) So a photon line of momentum $k$ has a factor of $k$ at each end, and with the propagator $1/k^2$ it is of degree zero in $k$. It is bounded, and every diagram has a finite limit as $p\to0$, after the two external photons have given the factor $p^2\delta_{ij}-p_ip_j$. This is the first statement at $p=0$, and there is no room for a mass. Two derivatives with respect to $p$ cost at most a factor $1/(|k_1||k_2|)$, with the momenta of two photon lines or twice that of one. In three dimensions this is integrable. So $1/g_\ell^2(p)$ is twice differentiable at $p=0$, and by reflection symmetry its first derivative vanishes there.\qedbox

So the W bosons decouple, as heavy fields do~\cite{AppelquistCarazzone1975}, and what they leave behind is neutral. A soft photon sees a neutral atom only through its polarizability, the less the softer it is, and it sees a W loop in the same way. At the trivial holonomy the proof fails at one place. There the gluons with $k=0$ are massless and charged, nothing softens their vertices, and the coupling \eqref{eq:broken-3d} never comes to rest.

\paragraph{An odd power of $g$.} The light holonomy leaves a trace in the value of the frozen coupling. A loop of a massive field in three dimensions is odd in the mass, and here the mass is of order $g/L$. So $1/g_\ell^2(0)$ is a series in $g$ and not in $g^2$, as the pressure of hot QCD is, with its Debye mass~\cite{Kapusta1979,BraatenNieto1996}. The first odd term comes from the dependence of \eqref{eq:frozen} on the holonomy, averaged over the fluctuations of the light holonomy. For $SU(2)$
\begin{equation}
\frac{8\pi^2}{g^2(0)}=\frac{22}3\log\frac{\mu_*}\Lambda+a_2\,g^2+\frac{77\,\zeta(3)}{24\pi^3}\sqrt{\frac{\kappa-1}3}\;g^3+\dots,
\end{equation}
with a two-loop number $a_2$ that we have not computed. At $\kappa=2$ the coefficient of $g^3$ is $0.07$, a small correction. The exponents $\frac56$ and $-\frac16$ of the gap and of the string tension need only $b_0$ and do not notice it.

\paragraph{What all orders give, and what they do not.} \cref{res:allorders,res:freeze} make ``all higher-order terms are suppressed by powers of the coupling'' a precise statement, uniform in $a$ at each order. To every order the dual photon is massless, protected by the magnetic shift symmetry $U(1)_J^{N-1}$. Its current is the Cartan magnetic field itself, $J_\mu=\frac1{2\pi}B_\mu$ with $B_\mu=\frac12\epsilon_{\mu\nu\rho}F_{\nu\rho}\in\t$, which is gauge invariant, and its divergence is the magnetic charge density, $\partial_\mu J_\mu=\rho_{\rm m}$, normalized so that the charge in a region is its magnetic charge $q\in\Qv$. For every smooth configuration $\rho_{\rm m}=0$ by the Bianchi identity, hence the symmetry holds to every order. On the lattice of \eqref{eq:maxwell} the same statement is exact: $(dn)_c$ is the magnetic charge in the cube $c$, and $\sigma_c$ is its conjugate variable. Monopoles are the only configurations with $\rho_{\rm m}\ne0$, so they are the only ones that can break $U(1)_J^{N-1}$ and give the dual photon a mass. Perturbatively, the theory is in a weakly coupled Coulomb phase, and the gap, $m_D^2\propto e^{-S_0}=e^{-8\pi^2/\lambda}$, lies beyond all orders. This is less of an obstacle than it sounds, because the shift symmetry is exact for every magnetically neutral term, perturbative or not (\cref{res:debyesteps}(b)). Neutral corrections therefore need only be local and small in the sense of \cref{res:neutral}; they cannot compete with $e^{-S_0}$, since they cannot give the photon a mass at all. Only magnetically charged configurations can, and these are the cores, whose weights \cref{sec:fugacity} computes and whose action \cref{res:magbound,res:latbound} bound from below. To every order the measure has the form that one expects of it, and this is \cref{res:allorders}: a Gaussian Cartan measure with neutral corrections, and charged cores. The step from the series to the measure, uniformly in $a$, is what the inputs of \cref{sec:hypotheses} have to supply.

\section{The least action of a magnetic charge}\label{app:latbound}

\inwords{How cheap can a magnetic charge be? Its action is at least that of the cheapest set of monopoles and antimonopoles with the same charge, whatever the field does inside the region that holds it. We prove this in the continuum (\cref{res:magbound}) and then on the lattice, up to small corrections (\cref{res:latbound}). The idea is that of the Bogomolny bound. The one new thing is the sign in the square, which may depend on the Polyakov loop.}

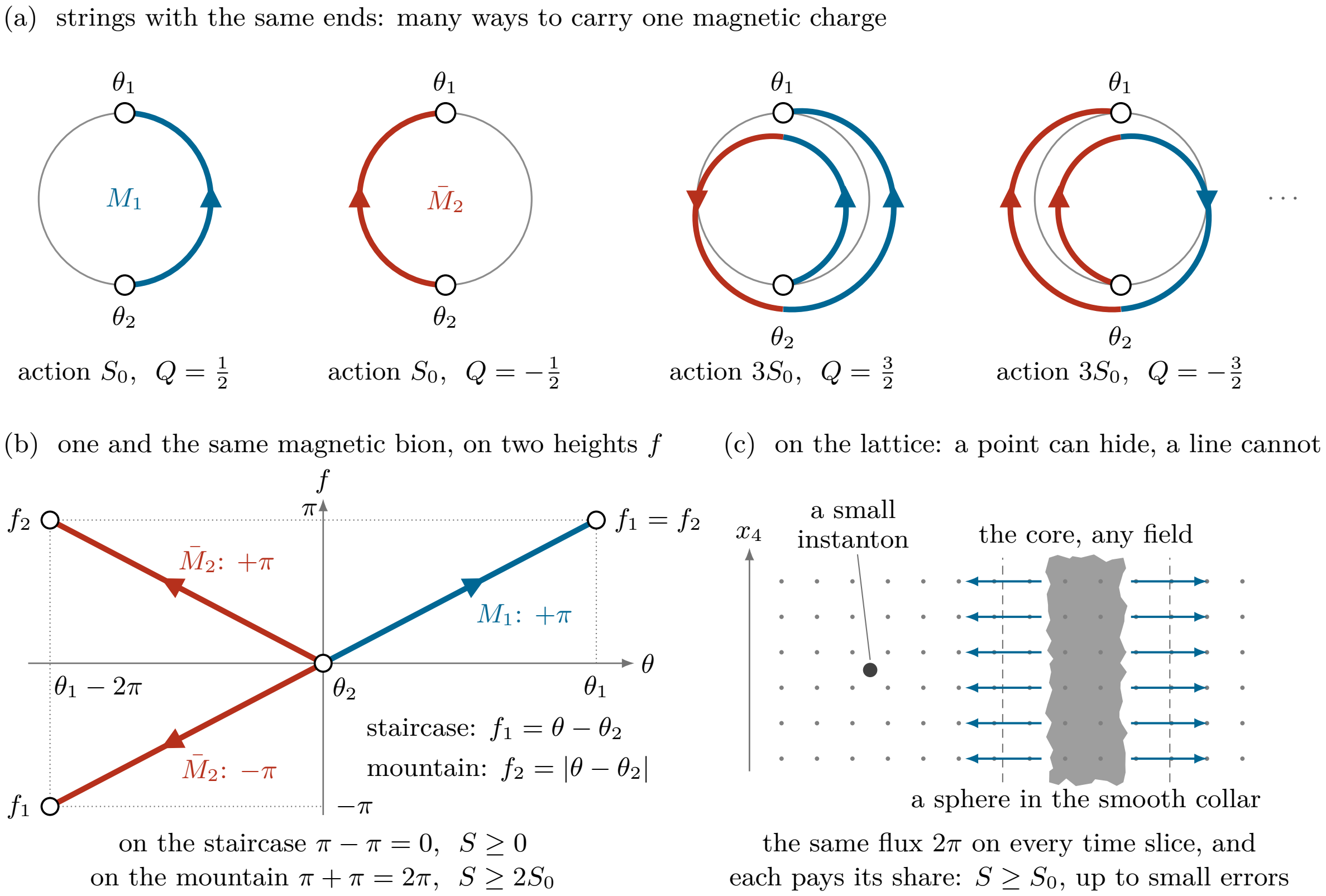
\begin{figure}[!ht]
\centering
\begin{tikzpicture}[font=\footnotesize,
  one/.style={MidnightBlue}, two/.style={BrickRed},
  string/.style={line width=1.9pt},
  axis/.style={black!55,line width=0.5pt,-{Latex[length=1.5mm]}},
  flux/.style={MidnightBlue,line width=0.75pt,-{Latex[length=1.6mm]}},
  lead/.style={black!55,line width=0.4pt},
  heading/.style={anchor=base west,inner xsep=0pt},
  eigenvalue/.style={draw=black,line width=0.7pt,fill=white},
]
\newcommand{\rr}{1.02}
\newcommand{\hh}{0.33}
\newcommand{\eigencircle}{\draw[black!45,line width=0.6pt] (0,0) circle[radius=\rr cm];}
\newcommand{\eigenvalues}[1]{%
  \foreach \ang in {90,-90} {\draw[eigenvalue] (\ang:\rr) circle[radius=0.115cm];}
  \node[inner sep=0pt] at (90:\rr+0.36) {$\theta_1$};
  \node[inner sep=0pt] at (-90:\rr+#1) {$\theta_2$};}
\newcommand{\arrowhead}[4]{%
  \fill[#4] ($(#1:#2)+(#3:0.16)$) -- ($(#1:#2)+(#3:-0.10)+(#3+90:0.13)$) -- ($(#1:#2)+(#3:-0.10)+(#3-90:0.13)$) -- cycle;}
\newcommand{\third}[4]{%
  \draw[#4,string] plot[domain=#2:#3,samples=60,variable=\t] ({-90+#1*540*\t}:{\rr-\hh*sin(360*\t)});}
\node[heading] at (0,2.05) {(a)\ \ strings with the same ends: many ways to carry one magnetic charge};
\begin{scope}[shift={(1.45,0)}]
  \eigencircle
  \draw[one,string] (-90:\rr) arc[start angle=-90,end angle=90,radius=\rr];
  \arrowhead{0}{\rr}{90}{MidnightBlue}
  \eigenvalues{0.38}
  \node[one] at (0,0) {$M_1$};
  \node[anchor=base] at (0,-2.14) {action $S_0$, \ $Q=\frac12$};
\end{scope}
\begin{scope}[shift={(5.25,0)}]
  \eigencircle
  \draw[two,string] (-90:\rr) arc[start angle=-90,end angle=-270,radius=\rr];
  \arrowhead{180}{\rr}{90}{BrickRed}
  \eigenvalues{0.38}
  \node[two] at (0,0) {$\bar M_2$};
  \node[anchor=base] at (0,-2.14) {action $S_0$, \ $Q=-\frac12$};
\end{scope}
\begin{scope}[shift={(9.25,0)}]
  \eigencircle
  \third{1}{0}{0.3333}{one}
  \third{1}{0.3333}{0.6667}{two}
  \third{1}{0.6667}{1}{one}
  \arrowhead{0}{\rr-0.866*\hh}{90}{MidnightBlue}
  \arrowhead{180}{\rr}{-90}{BrickRed}
  \arrowhead{0}{\rr+0.866*\hh}{90}{MidnightBlue}
  \eigenvalues{0.62}
  \node[anchor=base] at (0,-2.14) {action $3S_0$, \ $Q=\frac32$};
\end{scope}
\begin{scope}[shift={(13.25,0)}]
  \eigencircle
  \third{-1}{0}{0.3333}{two}
  \third{-1}{0.3333}{0.6667}{one}
  \third{-1}{0.6667}{1}{two}
  \arrowhead{180}{\rr-0.866*\hh}{90}{BrickRed}
  \arrowhead{0}{\rr}{-90}{MidnightBlue}
  \arrowhead{180}{\rr+0.866*\hh}{90}{BrickRed}
  \eigenvalues{0.62}
  \node[anchor=base] at (0,-2.14) {action $3S_0$, \ $Q=-\frac32$};
\end{scope}
\node[black!60] at (15.2,0) {$\cdots$};
\newcommand{\hp}{3.14159}
\newcommand{\xs}{1.03}   %
\newcommand{\ys}{0.54}   %
\newcommand{\at}[2]{({\xs*\hp*(#1)},{\ys*\hp*(#2)})} %
\newcommand{\graphhead}[5]{%
  \pgfmathsetmacro{\dir}{atan2(#4*\ys,#3*\xs)}
  \begin{scope}[shift={({\xs*\hp*(#1)},{\ys*\hp*(#2)})}] \arrowhead{0}{0}{\dir}{#5} \end{scope}}
\begin{scope}[shift={(0,-6.75)}]
\node[heading] at (0,3.75) {(b)\ \ one and the same magnetic bion, on two heights $f$};
\begin{scope}[shift={(3.80,1.25)}]
  \draw[axis] (-1.08*\hp*\xs,0) -- (1.14*\hp*\xs,0) node[anchor=west,black,inner sep=2pt] {$\theta$};
  \draw[axis] (0,-1.06*\hp*\ys) -- (0,1.15*\hp*\ys) node[anchor=south,black,inner sep=1.5pt] {$f$};
  \draw[lead,densely dotted] \at{-1}{1} -- \at{1}{1} \at{-1}{-1} -- \at{0}{-1} \at{-1}{-1} -- \at{-1}{1} \at{1}{0} -- \at{1}{1};
  \node[anchor=south east,inner sep=1.5pt] at \at{0}{1} {$\pi$};
  \node[anchor=west,inner sep=4pt] at \at{0}{-1} {$-\pi$};
  \node[anchor=north west,inner sep=3pt,yshift=-0.6mm] at (0,0) {$\theta_2$};
  \node[anchor=north,inner sep=4pt] at \at{1}{0} {$\theta_1$};
  \node[anchor=north west,inner sep=4pt,xshift=-1mm] at \at{-1}{0} {$\theta_1-2\pi$};
  \draw[one,string] (0,0) -- \at{1}{1};
  \graphhead{0.55}{0.55}{1}{1}{MidnightBlue}
  \draw[two,string] (0,0) -- \at{-1}{1};
  \graphhead{-0.55}{0.55}{-1}{1}{BrickRed}
  \draw[two,string] (0,0) -- \at{-1}{-1};
  \graphhead{-0.55}{-0.55}{-1}{-1}{BrickRed}
  \draw[eigenvalue] (0,0) circle[radius=0.10cm] \at{1}{1} circle[radius=0.10cm] \at{-1}{1} circle[radius=0.10cm] \at{-1}{-1} circle[radius=0.10cm];
  \node[one,anchor=north west,inner sep=2.5pt] at \at{0.53}{0.47} {$M_1$: $+\pi$};
  \node[two,anchor=south west,inner sep=2.5pt] at \at{-0.56}{0.58} {$\bar M_2$: $+\pi$};
  \node[two,anchor=north west,inner sep=2.5pt] at \at{-0.55}{-0.58} {$\bar M_2$: $-\pi$};
  \node[anchor=east,inner sep=1pt,xshift=-0.17cm] at \at{-1}{1} {$f_2$};
  \node[anchor=west,inner sep=1pt,xshift=0.17cm] at \at{1}{1} {$f_1=f_2$};
  \node[anchor=east,inner sep=1pt,xshift=-0.17cm] at \at{-1}{-1} {$f_1$};
  \node[anchor=south west,inner sep=2.5pt] at \at{0.13}{-0.60} {staircase: $f_1=\theta-\theta_2$};
  \node[anchor=south west,inner sep=2.5pt] at \at{0.13}{-0.89} {mountain: $f_2=|\theta-\theta_2|$};
\end{scope}
\node[anchor=base] at (3.80,-0.98) {on the staircase $\pi-\pi=0$, \ $S\ge0$};
\node[anchor=base] at (3.80,-1.38) {on the mountain $\pi+\pi=2\pi$, \ $S\ge2S_0$};
\end{scope}
\begin{scope}[shift={(8.88,-6.75)}]
\node[heading] at (-0.35,3.75) {(c)\ \ on the lattice: a point can hide, a line cannot};
\newcommand{\s}{0.42}
\pgfmathsetseed{5}
\begin{scope}[shift={(0.35,0.12)}]
  \fill[black!38,decorate,decoration={random steps,segment length=3pt,amplitude=1.5pt}] (3.17,-0.28) rectangle (4.05,2.38);
  \foreach \x in {0,...,13} {\foreach \y in {0,...,5} {\fill[black!50] (\x*\s,\y*\s) circle[radius=0.026cm];}}
  \draw[lead,densely dashed] (2.62,-0.28) -- (2.62,2.38) (4.60,-0.28) -- (4.60,2.38);
  \foreach \y in {0,...,5} {\draw[flux] (4.14,\y*\s) -- (5.05,\y*\s); \draw[flux] (3.08,\y*\s) -- (2.17,\y*\s);}
  \fill[black!75] (2.5*\s,2.5*\s) circle[radius=0.085cm];
  \draw[axis] (-0.38,-0.15) -- (-0.38,2.50) node[anchor=south,black,inner sep=2pt] {$x_4$};
  \node[anchor=south,inner sep=2pt] at (3.61,2.42) {the core, any field};
  \node[inner sep=1pt] at (3.61,-0.50) {a sphere in the smooth collar};
  \node[anchor=south,inner sep=2pt,align=center] at (0.85,2.42) {a small\\[-1pt]instanton};
  \draw[lead] (0.90,2.42) -- (2.5*\s,2.5*\s+0.12);
\end{scope}
\node[anchor=base] at (3.05,-0.98) {the same flux $2\pi$ on every time slice, and};
\node[anchor=base] at (3.05,-1.38) {each pays its share: $S\ge S_0$, up to small errors};
\end{scope}
\end{tikzpicture}
\caption{The least action of a magnetic charge, for $SU(2)$ at the center-symmetric point. (a)~Strings on the circle of eigenvalues. All of them run from $\theta_2$ to $\theta_1$, so they carry the same magnetic charge, and the two shortest are the monopole $M_1$ and the anti-Kaluza--Klein monopole $\bar M_2$. (b)~Two heights $f$ over the circle, as functions of the angle; the two ends of the axis are one and the same point $\theta_1$. The two strings of a magnetic bion both start at $\theta_2$. On the staircase, the usual choice, one goes up and the other goes down. On the mountain both go up. (c)~Space, horizontal, and the circle, vertical. A small instanton can hide between the sites of the lattice. A monopole is there on every time slice, and its flux comes out through the sphere around it, whatever is inside (drawn, not simulated). The takeaway: the strings give the answer, and the mountain proves it.}
\label{fig:heights}
\end{figure}

\paragraph{The argument in three pictures.} \Cref{fig:heights} shows it for $SU(2)$ at the center-symmetric point. First the answer, from strings. On the circle of eigenvalues a monopole is a string along an arc, and its length gives its action (\cref{sec:sectors}). The magnetic charge says only where the strings end. It does not tell the monopole $M_1$ from the anti-Kaluza--Klein monopole $\bar M_2$, which goes the other way around, or from the rest of the tower, which goes around further times. So the least action of a given charge should be the least length of strings with these ends.

\paragraph{The usual trick, and where it stops.} Now the proof. It begins with the square that one always completes. With $E_i=F_{i4}$ and $B_i=\frac12\epsilon_{ijk}F_{jk}$, and with one sign everywhere,
\begin{equation}\label{eq:onesign}
S=\frac1{g^2}\int\tr\big(E^2+B^2\big)=\frac1{g^2}\int\tr\big(E\mp B\big)^2\ \pm\ \frac2{g^2}\int\tr\,E\cdot B\,.
\end{equation}
The last term is the integral of a total derivative. It is the topological charge, $\frac2{g^2}\int\tr\,E\cdot B=2Q\,S_0$, and so $S\ge2|Q|\,S_0$. For the monopole $M_1$, with $Q=\frac12$, and for an instanton this is all that we need. But the magnetic bion $[M_1\bar M_2]$ has $Q=0$. The bound says $S\ge0$, and we learn nothing, although we expect two events to cost about $2S_0$.

\paragraph{A sign that depends on the holonomy.} The square can be completed with a sign of its own at every point:
\begin{equation}\label{eq:twosigns}
E^2+B^2=\big(E-s\,B\big)^2+2s\,E\cdot B\,,\qquad s=\pm1\,.
\end{equation}
This is of use only if the last term is again a total derivative. It is one if the sign depends on the position only through the eigenvalue $\theta$ of the Polyakov loop. In a static abelian field $LE_i=\partial_i\theta$ for each eigenvalue. Let $f$ be a function of the angle whose slope is the sign, $f'(\theta)=s(\theta)$. Then $L\,s\,E_iB_i=\partial_i\big(f(\theta)\,B_i\big)$, because $\partial_iB_i=0$. This is all that $f$ is. In the usual trick $f(\theta)=\theta$, and one does not see it. For a general field, neither static nor abelian, the same is true as an inequality, with the matrix $f(\Omega)$ in the place of the Higgs field $LA_4$ (\cref{app:contbound}).

The simplest example is quantum mechanics. Take the Euclidean action $S=\int dt\,\big(\frac12\dot x^2+V\big)$ with $V=\frac12W'^2$ and $W(x)=-4\cos\frac x2$, so that $V=1-\cos x$. The usual trick gives $S\ge|\Delta W|$. For one instanton, from $0$ to $2\pi$, this is $8$, its action. For two instantons in a row, from $0$ to $4\pi$, it is zero, because $W'=2\sin\frac x2$ is negative between $2\pi$ and $4\pi$. With $|W'|$ in the place of $W'$, which belongs to the same potential, the bound is $8+8$.

An instanton and an anti-instanton, $[I\bar I]$, go from $0$ to $2\pi$ and back to $0$. Their action is $8+8$ too, but every choice of the sign gives zero, because the path ends where it began. This zero is the action of the vacuum, the cheapest path with these ends. The pair is another saddle with the same ends, a critical point at infinity, where the separation is infinite. For a large real separation $\tau$ the action is $16-32\,e^{-\tau}$, so the two attract. On the Lefschetz thimble of the critical point the separation is $\tau\pm i\pi$, with real $\tau$, and the action is $16+32\,e^{-\tau}$, the same as for two instantons in a row. There the two repel each other and never merge, and the action never falls below $8+8$~\cite{BDSSU2015,BDSSU2018}. (A path that goes only a part of the way and returns is a fluctuation around the vacuum.)

\paragraph{Two heights, and one formula.} Back to monopoles. In $M_1$ the eigenvalues move only on the first arc, and in $\bar M_2$ only on the second, so each can have the sign that its own Bogomolny bound needs. Up to an overall sign there are two choices (\cref{fig:heights}(b)). With the same sign on both arcs we are back at the usual trick, $f_1(\theta)=\theta-\theta_2$, a staircase around the circle. With opposite signs the function is $f_2(\theta)=|\theta-\theta_2|$, for $|\theta-\theta_2|\le\pi$, a mountain with its valley at $\theta_2$ and its summit at $\theta_1$. The action is at least $\frac{4\pi}{g^2}$ times the height that the strings gain on the graph of $f$. On the staircase $M_1$ goes up by $\pi$, $\bar M_2$ goes down by $\pi$, and the gain is zero. On the mountain both go up by $\pi$, and the magnetic bion costs at least $\frac{4\pi}{g^2}\cdot2\pi=2S_0$.

Each of the two gives a bound for every field. The mountain comes back to itself after one turn around the circle, so it sees only the field far away, the magnetic charge $n\,\alpha_1$. The staircase does not come back. It also counts how often the strings wind, and this is the topological charge. The larger bound is the one that counts:
\begin{equation}\label{eq:twoheights}
S\ \ge\ S_0\,\max\big(\,2|Q|\,,\,|n|\,\big).
\end{equation}
\begin{center}\small
\begin{tabular}{lccccc}
\toprule
 & $Q$ & $n$ & staircase, $2|Q|\,S_0$ & mountain, $|n|\,S_0$ & action\\
\midrule
vacuum & $0$ & $0$ & $0$ & $0$ & $0$\\
monopole $M_1$ & $1/2$ & $1$ & $S_0$ & $S_0$ & $S_0$\\
instanton $[M_1M_2]$ & $1$ & $0$ & $2S_0$ & $0$ & $2S_0$\\
next in the tower of $M_1$ & $3/2$ & $1$ & $3S_0$ & $S_0$ & $3S_0$\\
magnetic bion $[M_1\bar M_2]$ & $0$ & $2$ & $0$ & $2S_0$ & $2S_0$\\
neutral bion $[M_1\bar M_1]$ & $0$ & $0$ & $0$ & $0$ & $2S_0$\\
\bottomrule
\end{tabular}
\end{center}
In every row but the last the larger of the two bounds is the action itself. The magnetic bion is like the two instantons in a row. Its charge $n=2$ is seen from far away, and nothing that happens inside can undo it. The neutral bion is like $[I\bar I]$. The string of $\bar M_1$ takes the arc of $M_1$ back, so on every height it goes down by what the other went up, and both bounds are zero. This is the action of the vacuum, which has the same charges, and not that of the neutral bion. Both bions are critical points at infinity with the action $2S_0$, and on the thimbles of both the two events repel each other (\cref{sec:sectors}). But the thimble of the magnetic bion consists of real fields, and that of the neutral bion does not. This is why a bound for real fields sees the one and not the other.

The real fields and the thimble should be kept apart. A simulation samples real fields, and there a monopole and its antimonopole can come together and disappear. Such fields belong to the sum, but they are not the neutral bion, because the real fields are not the steepest descent cycle of the pair. The neutral bion is not a pair of classical particles that can fall onto each other. It is a completed tunneling followed by a completed anti-tunneling. This is why its action is $2S_0$, and why it does not disappear.\footnote{The sum is the same in both descriptions. If the coupling has a small phase, the integral over real fields is expected to be a sum of integrals over thimbles: that of the vacuum, that of the pair, and those of higher events~\cite{BDSSU2015,BDSSU2018}. For a real coupling the steepest descent cycle of the vacuum runs into the pair, and the decomposition depends on the side from which this coupling is approached. The vacuum and the pair then have imaginary parts of opposite sign, and these cancel in the sum. For the integral over the separation alone, all of this is Cauchy's theorem.}

That the neutral bion is not trivial can also be seen from what it does: it gives the holonomy a potential. Away from the center-symmetric point one arc is longer and the other shorter. So the two monopoles of $SU(2)$ have the amplitudes $M_1\sim e^{-S_0-\phi+i\sigma}$ and $M_2\sim e^{-S_0+\phi-i\sigma}$, with $\phi=\frac{8\pi}{g^2}\big(\vartheta-\frac\pi2\big)$ for the holonomy ${\rm diag}(e^{i\vartheta},e^{-i\vartheta})$, and with $\sigma$ for $\alpha_1\cdot\sigma$. In the magnetic bion, $[M_1\bar M_2]\sim e^{-2S_0+2i\sigma}$, the holonomy drops out, and the dual photon gets a potential. In the neutral bion, $[M_1\bar M_1]\sim e^{-2S_0-2\phi}$, the dual photon drops out, and the holonomy gets one. The purest case is $\mathcal N=1$ super Yang--Mills theory, where perturbation theory gives the holonomy no potential at all. There the bions of both kinds add up to $V\propto e^{-2S_0}(\cosh2\phi-\cos2\sigma)$, and it is the neutral ones that keep the center symmetry unbroken~\cite{PoppitzUnsal2011,PSU2012}. (The sign of the first term comes from the thimble.) In our theory the one-loop potential does this work, and the neutral bions add to it only a term of order $e^{-2S_0}$.

All this is the leading order in derivatives. For two events at a separation $\vec d$ the neutral bion is $e^{-2S_0-2\phi+i\vec d\cdot\nabla\sigma}$, a small magnetic dipole, and in the magnetic bion, $e^{-2S_0+2i\sigma-\vec d\cdot\nabla\phi}$, the two fields have changed places. Averaged over the direction of $\vec d$, the dipole changes the kinetic term of the dual photon a little. It cannot give the dual photon a mass, because nothing changes when $\sigma$ is shifted by a constant (\cref{res:debyesteps,res:neutral}).

For $SU(N)$ there are $N$ arcs, with a sign for each, and for every pair of charges $(q,Q)$ one choice of the signs gives the least length of the strings.

\paragraph{A line cannot hide.} On the lattice there is one more worry. A small instanton can fall through the mesh, because it is a point in space-time. Can a monopole do the same? It cannot, because it is a line around the circle. Put a sphere around it, in the collar, where the field is smooth. The flux through the sphere is $2\pi$ times an integer, and an integer cannot change from one time slice to the next if the field on the sphere changes only a little. So the flux is there on each of the $\Gamma$ slices, whatever the field does inside, and each slice pays its share of the action. The errors are small when the lattice is fine and the collar is wide.

\subsection{In the continuum}\label{app:contbound}

We prove \cref{res:magbound}, along the lines described after it.

\noindent\emph{Proof.} Write $E_i=F_{i4}$ and $B_i=\frac12\epsilon_{ijk}F_{jk}$, so that $S=\frac1{g^2}\int\sum_i\big(\|E_i\|^2+\|B_i\|^2\big)$ in the Hilbert--Schmidt norm and $Q=\frac1{4\pi^2}\int\sum_i\tr E_iB_i$. For a static field the argument for the Bogomolny bound uses $A_4$ as an adjoint Higgs field. We put a function of the Polyakov loop in its place, and we keep the freedom to choose the function.

\emph{A function of the loop.} Let $f$ be a smooth real function on the line with $|f'|\le1$ and $f(\theta+2\pi)=f(\theta)+2\pi c$ for some number $c$. Then $f_0(\theta)=f(\theta)-c\,\theta$ is periodic, and $H=f_0(\Omega)$, with $\Omega(x)$ the Polyakov loop based at the point $x=(\vx,x_4)$, is a smooth Hermitian field in the adjoint representation with $D_4H=0$. We claim that for every $\vx$ and every $i$
\begin{equation}\label{eq:DH}
\int_0^L\!dx_4\,\|D_iH+c\,L\,E_i\|^2\ \le\ L^2\int_0^L\!dx_4\,\|E_i\|^2 .
\end{equation}
Since $D_4H=0$, we have $D_4D_iH=[D_4,D_i]H=i[E_i,H]$. On the circle over $\vx$ choose the gauge in which $A_4=\frac1L{\rm diag}(\vartheta_j)$ is constant, and expand the matrix elements in the modes $e^{2\pi inx_4/L}$. On the mode $n$ of the element $(j,j')$ the operator $D_4$ is multiplication by $\frac iL(\vartheta_{j'}+2\pi n-\vartheta_j)$, and $f_0$ is periodic, so
\begin{equation}\label{eq:quotient}
\big(D_iH+c\,L\,E_i\big)_{jj',n}\ =\ L\;\frac{f(\vartheta_{j'}+2\pi n)-f(\vartheta_j)}{(\vartheta_{j'}+2\pi n)-\vartheta_j}\;(E_i)_{jj',n}\,.
\end{equation}
Where the denominator vanishes, as it does for $j=j'$ and $n=0$, first-order perturbation theory for the eigenvalues of $\Omega$ gives the same formula with $f'(\vartheta_j)$ in place of the quotient. A difference quotient of $f$ is at most one in modulus, and \eqref{eq:DH} follows by summing squares.

\emph{The flux.} On each time slice the Bianchi identity $D_iB_i=0$ gives $\partial_i\tr(HB_i)=\tr(D_iH\,B_i)$. On $\partial Y$ the eigenprojectors $P_j$ of $\Omega$ are covariantly constant in the tangent directions, so the curvature of the $j$-th eigenline bundle is $\tr(P_jF)$, and the flux of $\tr(HB)=\sum_jf_0(\theta_j)\tr(P_jB)$ through $\partial Y$ is $2\pi\sum_jq_jf_0(\theta_j)$, on every slice. We average over $x_4$, add $c\int\sum_i\tr E_iB_i=4\pi^2c\,Q$ on both sides, and use the Schwarz inequality and \eqref{eq:DH}:
\begin{align}
2\pi\sum_{j}q_j\,f_0(\theta_j)+4\pi^2c\,Q&=\frac1L\int_{Y\times S^1}\sum_i\tr\big[(D_iH+c\,L\,E_i)\,B_i\big]\nonumber\\
&\le\int_Y\!d^3x\,\sum_i\Big(\int_0^L\!dx_4\,\|E_i\|^2\Big)^{1/2}\Big(\int_0^L\!dx_4\,\|B_i\|^2\Big)^{1/2}\ \le\ \frac{g^2}{2}\,S .\label{eq:fluxbound}
\end{align}

\emph{The best function.} Write $q=\sum_jm_j\alpha_j$ with $m\in\Z^N$. Since $\sum_j\alpha_j=0$, this fixes $m$ up to $m\to m+k\,(1,\dots,1)$. Let $s_j$ be the increase of $f$ along the $j$-th arc, from $\theta_{j+1}$ up to $\theta_j$; the only conditions on these numbers are $|s_j|\le\mu_j$ and $\sum_js_j=2\pi c$. For (i) take $c=0$, so that $f_0=f$. Then $\sum_jq_jf(\theta_j)=\sum_jm_js_j=\sum_j(m_j-k)\,s_j\le\sum_j|m_j-k|\,\mu_j$ for every integer $k$. Equality holds for the $k$ that minimizes the right side, which is a median of the $m_j$ with weights $\mu_j$. Let $f$ rise with slope one on the arcs with $m_j>k$, fall with slope one on the arcs with $m_j<k$, and have on the arcs with $m_j=k$ the constant slope that closes it up; that slope lies between $-1$ and $1$ because $k$ is a median. (This $f$ has corners, and smooth functions come as close to it as we like.) The sets of monopoles and antimonopoles with charge $q$ are those with $n_j-\bar n_j=m_j-k$ for some $k$, and the cheapest of them has $n_j+\bar n_j=|m_j-k|$, so the minimum over $k$ is the one in \eqref{eq:magbound}. For (ii) we need $Q$. Compare the field with a static one on $Y\times S^1$ that has the same boundary values, with $LA_4=\theta_j$ on the $j$-th eigenline there. The topological charge of the static field is $\frac1{4\pi^2}\oint_{\partial Y}\tr(LA_4\,B)\cdot d\Sigma=\frac1{2\pi}\sum_jq_j\theta_j$. The two fields, glued along the boundary, make a field on a closed four-manifold, whose charge is an integer. Since $\sum_jq_j\theta_j=\sum_jm_j\mu_j-2\pi m_N$, we have $Q=\frac1{2\pi}\sum_jm_j\mu_j$ for exactly one choice of $m$. With this $m$ the left side of \eqref{eq:fluxbound} is $2\pi\sum_jm_j(s_j-c\,\mu_j)+2\pi c\sum_jm_j\mu_j=2\pi\sum_jm_js_j$. Now $c$ is free, so that no condition is left but $|s_j|\le\mu_j$, and $s_j={\rm sgn}(m_j)\,\mu_j$ gives (ii).\qedbox

\medskip
\noindent So the usual argument is the case $f(\theta)=\theta$, with $c=1$ and the bound $\frac{8\pi^2}{g^2}|Q|$. The best $f$ rises on the arcs whose monopoles are to count as positive and falls on the others. It can do so because the eigenvalues of the Polyakov loop live on a circle and are defined for every field, static or not. The $N$ affine monopoles enter alike (\cref{fig:circle}), as they do not in a bound that is linear in $A_4$. At the center-symmetric point the proof gives $n_{\min}(q)=\min_{k\in\Z}\sum_j|m_j-k|$, which is one for a monopole and two for a magnetic bion. For $SU(2)$, with eigenvalues $e^{\pm it}$ and charge $n\alpha_1$, the bound reads $S\ge\frac{8\pi}{g^2}\,|n|\min(t,\pi-t)$: every unit of charge costs at least the lighter of the monopole and the anti-Kaluza--Klein monopole, which carry the same charge. (In the string picture of \cref{sec:sectors} the right side of \eqref{eq:magbound} is the least total length of strings with the given ends, and part (ii) fixes in addition how often they wind around the circle. For probabilists it is a transport cost. Place the charges $q_j$ at the points $e^{i\theta_j}$ of the circle; it is the least cost of moving the positive ones onto the negative ones, and $f$ is the dual function that certifies it. The minimum over $k$ is known there too~\cite{RabinDelonGousseau2011}.)

\paragraph{The whole tower of monopoles.} It is essential here that $D_4H=0$ holds for every field, and not only for a static one. In a gauge in which the eigenvalues of $LA_4$ tend to the $\theta_j$ far away, the monopoles of types $1,\dots,N-1$ are static, and the Kaluza--Klein monopole is not. It depends on $x_4$, and so do the higher members of the tower of solutions, whose strings wind around the circle of eigenvalues further times~\cite{PoppitzUnsal2011,DHKM1999} (\cref{fig:heights}(a)). Each of them is static in a gauge of its own. But a region that holds different ones, such as the magnetic bion $[M_1\bar M_2]$ of $SU(2)$, is static in no gauge. The function $H$ serves them all. Take $SU(2)$ and the magnetic charge $\alpha_1$. Then $m=(1+k,k)$ with an integer $k$, and (ii) reads
\begin{equation}
S\ \ge\ \frac{4\pi}{g^2}\big(|1+k|\,\mu_1+|k|\,\mu_2\big)\ =\ \frac{4\pi}{g^2}\,\big|\mu_1+2\pi k\big|\,,\qquad Q=\frac{\mu_1}{2\pi}+k\,.
\end{equation}
The right side is the action of the $k$-th member of the tower~\cite[Eq.~(3.13)]{PoppitzUnsal2011}: of the monopole for $k=0$, of the anti-Kaluza--Klein monopole for $k=-1$, and each further step, up or down, costs $\frac{8\pi^2}{g^2}$, the action of an instanton. Part (i) knows only the magnetic charge, and gives the cheapest member. Part (ii) knows $Q$ as well, and tells them apart.

And on the lattice? There we prove (i), up to small errors, and not (ii). \Cref{res:latbound} holds uniformly in the spacing and for every field inside, so it covers the whole tower, but it gives each member only the cost of the cheapest one. Telling them apart takes $Q$, and for rough fields this cannot work: the step from one member to the next is an instanton, which with Wilson's action can shrink and fall through the lattice, and $Q$ with it. For smooth lattice fields, where L\"uscher's charge exists~\cite{Luscher1982}, we expect (ii) up to small errors. The gap does not need it. The members of the tower have the same magnetic charge, so at $\theta=0$ they add up to one fugacity, which at the center-symmetric point the higher ones change only by a relative amount of order $e^{-8\pi^2/g^2}$, up to powers of $g$. At $\theta\ne0$ they interfere, and there one has to tell them apart (\cref{app:sectors}).

\subsection{On the lattice}\label{app:latproof}

We prove \cref{res:latbound}. It is the proof above, with each step done on the lattice. The estimate \eqref{eq:DH} becomes a statement about two neighboring rings of $\Gamma$ links and the strip of plaquettes between them; it holds for any two rings, with $\Gamma$ in the place of $L$ and a relative error of order $N/\Gamma$. The Bianchi identity of a lattice cube holds up to terms quadratic in its plaquettes, and after the average over the $\Gamma$ slices (\cref{fig:heights}(c)) these cost a relative error of order $1/\Gamma$. The W components of the field in the collar are small but not zero, and they give the term $C_NL/w$. (For smooth fields we expect a deficit of order $(a/L)^2$ only, as for the discretized monopole of \cref{res:Slat}, but nothing here needs it.)

We work in lattice units, with sites $(x,t)$, $x\in\Z^3$ and $t\in\Z_\Gamma$. $Y$ is a finite union of unit cubes, and $g^2S_W[Y]=\sum_p\|1-U_p\|^2$, summed over the plaquettes of $Y$ on all slices and over the plaquettes that join neighboring slices along the links of $Y$. The indices $i,j,k$ run over the three long directions; as the label of an eigenvalue $j$ runs from $1$ to $N$. $\Omega(x,t)$ is the Polyakov loop based at $(x,t)$. Let $f$ be a $2\pi$-periodic real function with Lipschitz constant one. It varies by at most $\pi$, and we normalize it to $|f|\le\frac\pi2$; it may be taken smooth, since a function with corners is a uniform limit of smooth ones. Let $H(x,t)=f(\Omega(x,t))$. For a field $X$ in the adjoint representation, $(T_iX)(x,t)=U_i(x,t)\,X(x+\hat\imath,t)\,U_i(x,t)^\dagger$ is the value at the neighboring site transported back, and $D_iX=T_iX-X$. The magnetic field is $B_i={\rm Im}\,U_{jk}$, with $(i,j,k)$ cyclic and ${\rm Im}\,U=\frac1{2i}(U-U^\dagger)$, and $\|B_i\|\le\|1-U_{jk}\|$ because $|\sin\phi|\le|1-e^{i\phi}|$.

\paragraph{Step 1: two neighboring loops.} The lattice form of \eqref{eq:DH} is the following. For every link $(x,x+\hat\imath)$ of $Y$,
\begin{equation}\label{eq:ring}
\sum_{t}\|D_iH(x,t)\|^2\ \le\ \Gamma^2\Big(1+\frac{3N}{\Gamma}\Big)^2\,\sum_t\|1-U_{i4}(x,t)\|^2 .
\end{equation}
Let $u_t=U_4(x,t)$ be the ring of links over $x$, and $v_t=U_i(x,t)\,U_4(x+\hat\imath,t)\,U_i(x,t+1)^\dagger$ the neighboring ring transported to it. Then $v_tu_t^\dagger$ is the plaquette $U_{i4}(x,t)$, and the loop of the second ring based at $t$ is $T_i\Omega$, so that $T_iH=f(T_i\Omega)$. Let $s=\sum_t\|v_t-u_t\|^2$, which is the sum on the right of \eqref{eq:ring}. The left side is at most $\Gamma\pi^2N$, so there is something to prove only if $s<\pi^2N/\Gamma$. In that case write $v_t=e^{iX_t}u_t$ with the eigenvalues of $X_t$ in $(-\pi,\pi]$. Since $\phi^2\le d^2(1+\frac38d^2)$ for $d=|1-e^{i\phi}|$, we have $\sum_t\|X_t\|^2\le s\,(1+\frac38s)$. Now interpolate: let $\Omega_t(\tau)$ be the loops of the ring $e^{i\tau X_t}u_t$, $0\le\tau\le1$. At a given $\tau$ choose the gauge in which all links of this ring are equal to $e^{i\vartheta/\Gamma}$, with $\vartheta$ diagonal, and expand $X_t$ in the modes $e^{2\pi int/\Gamma}$. First-order perturbation theory gives
\begin{equation}
\Big(\frac{d}{d\tau}f(\Omega_t)\Big)_{jj',n}=\frac{i\,\big(f(\vartheta_j)-f(\vartheta_{j'})\big)}{e^{i\delta/\Gamma}-1}\;X_{jj',n}\,,\qquad\delta=\vartheta_j-\vartheta_{j'}+2\pi n .
\end{equation}
The denominator depends on $n$ only modulo $\Gamma$, so that we may take $|\delta|\le\pi\Gamma$. If $\delta_0\in[0,\pi]$ is the distance of $\vartheta_j-\vartheta_{j'}$ from $2\pi\Z$, then $|\delta|\ge\delta_0$. So in modulus the numerator is at most $\delta_0$, and the denominator is at least $2\sin(\delta_0/2\Gamma)$. The factor is therefore at most $\Gamma z/\sin z$ with $z=\frac{\pi}{2\Gamma}$, and integrating over $\tau$ we get
\begin{equation}
\sum_t\|f(T_i\Omega)-f(\Omega)\|^2\ \le\ \Gamma^2\Big(\frac{z}{\sin z}\Big)^2\sum_t\|X_t\|^2\ \le\ \Gamma^2\Big(\frac{z}{\sin z}\Big)^2\Big(1+\frac{3\pi^2N}{8\Gamma}\Big)\,s\,.
\end{equation}
For $N\ge2$ and every $\Gamma\ge1$ the factor in front of $\Gamma^2s$ is at most $(1+3N/\Gamma)^2$, and this is \eqref{eq:ring}.

\paragraph{Step 2: the Bianchi identity.} Let $c_x$ be the cube with lowest corner $x$ on some slice, and $\|\cdot\|_1$ the trace norm. Then
\begin{equation}\label{eq:latbianchi}
\Big\|\sum_iD_iB_i(x)\Big\|_1\ \le\ \frac52\sum_{p\subset\partial c_x}\|1-U_p\|^2 .
\end{equation}
The six plaquettes of the cube, transported to $x$, can be ordered so that their product is the identity,
\begin{equation}
U_{12}\cdot T_2U_{13}\cdot U_{23}\cdot T_3U_{21}\cdot U_{31}\cdot T_1U_{32}=1\,,
\end{equation}
as one checks by writing every link as an operator, the link variable times the shift, so that $U_{ij}=T_iT_jT_i^{-1}T_j^{-1}$. Call the factors $V_1,\dots,V_6$. Then $\sum_iD_iB_i=-{\rm Im}\sum_kV_k=-{\rm Im}\sum_k(V_k-1)$. From $V_1\cdots V_6=1$ it follows that $\sum_k(V_k-1)\,V_{k+1}\cdots V_6=0$, hence $\big\|\sum_k(V_k-1)\big\|_1\le\sum_{k<l}\|1-V_k\|\,\|1-V_l\|\le\frac52\sum_k\|1-V_k\|^2$.

\paragraph{Step 3: the flux.} On every slice, and for every cube $c_x$ of $Y$,
\begin{equation}
\sum_i\Big[\tr(HB_i)(x+\hat\imath)-\tr(HB_i)(x)\Big]=\sum_i\tr\big(D_iH\;T_iB_i\big)(x)+\tr\Big(H\sum_iD_iB_i\Big)(x)\,.
\end{equation}
Summed over the cubes of $Y$, the left side is the outward flux $\Phi_t$ of $\tr(HB)$ through $\partial Y$, each boundary plaquette being based at its lowest corner. We average over the $\Gamma$ slices. In the first term on the right we use the Schwarz inequality in $t$ and \eqref{eq:ring}; every plaquette of $Y$ occurs at most once. In the second we use \eqref{eq:latbianchi} and $|f|\le\frac\pi2$; a spatial plaquette inside $Y$ occurs twice, and one on $\partial Y$ once. So
\begin{equation}\label{eq:latflux}
\frac1\Gamma\sum_t\Phi_t\ \le\ \frac12\Big(1+\frac{3N}{\Gamma}\Big)\,g^2S_W[Y]+\frac{5\pi}{2\Gamma}\sum_{p\ {\rm inside}}\|1-U_p\|^2+\frac{5\pi}{4\Gamma}\sum_{p\subset\partial Y}\|1-U_p\|^2 ,
\end{equation}
where the last two sums run over spatial plaquettes on all slices.

\paragraph{Step 4: an abelian boundary.} Suppose first that the field on the boundary is small and exactly abelian: on $\partial Y$ the Polyakov loops have the same distinct eigenvalues $e^{i\theta_j}$ everywhere, and the links of $\partial Y$ map eigenlines to eigenlines. A boundary plaquette is then ${\rm diag}(e^{i\phi_j(p)})$ in the eigenframe, with small angles $\phi_j(p)$. The degrees are $q_j=\frac1{2\pi}\sum_{p\subset\partial Y}\phi_j(p)$ (Step 5 says why they are integers), and the flux is $\Phi_t=\sum_jf(\theta_j)\sum_{p\subset\partial Y}\sin\phi_j(p)$. Since $|\phi-\sin\phi|\le\frac\pi4|1-e^{i\phi}|^2$ for $|\phi|\le\pi$, the flux differs from $2\pi\sum_jq_jf(\theta_j)$ by at most $\frac{\pi^2}8\sum_{p\subset\partial Y}\|1-U_p\|^2$, for which \eqref{eq:latflux} has room, because $\frac54+\frac\pi8<\frac52$. Hence
\begin{equation}\label{eq:latexact}
2\pi\sum_jq_j\,f(\theta_j)\ \le\ \frac12\Big(1+\frac{16+3N}{\Gamma}\Big)\,g^2S_W[Y]\,,
\end{equation}
and the best $f$ is the one in the proof of \cref{res:magbound}. This is \eqref{eq:magbound} on the lattice, for every field inside.

\paragraph{Step 5: the collar.} In general the W components of the links do not vanish on the boundary, and the holonomy is only near the center-symmetric one. Let $I_j$ be the arc of half-width $\epsilon_0$ around the $j$-th center-symmetric eigenvalue. Neighboring arcs are $\mu=\frac{2\pi}N-2\epsilon_0$ apart. We take $f$ constant on each arc, $f=f_j$ on $I_j$, so that in the collar $H=\sum_jf_jP_j$ with $P_j$ the projection on the $j$-th eigenline. In the eigenframes of its two ends a link of the collar is a unitary matrix $\tilde U_\ell$, with a diagonal part and an off-diagonal part $O_\ell$. For a link along the circle $O_\ell=0$. For a link $\ell=(x,x+\hat\imath)$ on the slice $t$ the Stokes theorem on the strip gives $\|T_i\Omega-\Omega\|\le e_\ell$ with $e_\ell=\sum_{t'}\|1-U_{i4}(x,t')\|$. In the eigenframes $T_i\Omega-\Omega$ multiplies the element $(j,j')$ of $\tilde U_\ell$ by a difference of two eigenvalues, one from $I_j$ and one from $I_{j'}$, which for $j\ne j'$ is at least $2\sin\frac\mu2\ge\frac{2\mu}\pi$ in modulus. Hence
\begin{equation}\label{eq:offdiag}
\|O_\ell\|^2\ \le\ \frac{\pi^2}{4\mu^2}\,e_\ell^2\ \le\ \frac{\pi^2\,\Gamma}{4\mu^2}\sum_{t'}\|1-U_{i4}(x,t')\|^2 .
\end{equation}
For small $\delta_N$ the diagonal elements of $\tilde U_\ell$ are close to one in modulus. Let $\phi_j(p)\in(-\pi,\pi]$ be the angle of the product of their phases around the plaquette $p$, and $o_p^2=\sum_{\ell\subset p}\|O_\ell\|^2$. In the diagonal elements of the plaquette $\tilde U_p$ the terms with a single $O_\ell$ vanish, and those with two or more are bounded by the Schwarz inequality, so that $\sum_j|(\tilde U_p)_{jj}-e^{i\phi_j(p)}|\le C\,o_p^2$ with an absolute constant $C$. It follows, as in Step 4, that
\begin{equation}\label{eq:collarflux}
\Big|\tr(HB)(p)-\sum_jf_j\,\phi_j(p)\Big|\ \le\ \frac{\pi^2}{4}\|1-U_p\|^2+C'\,o_p^2 .
\end{equation}
The angles define the degree. If $\delta_N$ is small enough, every $|\phi_j(p)|$ in the collar is less than $\frac\pi3$ and less than $\frac\pi N$. The sum of $\phi_j$ over the six faces of a cube is a multiple of $2\pi$, so it vanishes. This holds for cubes on a slice and for cubes between two slices. So $q_j=\frac1{2\pi}\sum_p\phi_j(p)$, summed over the whole surface of the region up to some layer of the collar, is an integer that does not depend on the layer or on the slice. (The surface may have several parts.) And $\sum_jq_j=0$, because the product over $j$ of the phases of $(\tilde U_\ell)_{jj}$ is $\det\tilde U_\ell$ times a phase close to one, and the first factor is a pure gauge.

Let $Y_1\subset\dots\subset Y_w=Y$ be the region with one, two, \dots, $w$ layers of the collar, where each contains all cubes that touch the one before. We use \eqref{eq:latflux} for $Y_s$, and \eqref{eq:collarflux} on $\partial Y_s$; the term $\frac{\pi^2}4\|1-U_p\|^2$ fits into the room that \eqref{eq:latflux} has on the boundary, and the sum of $o_p^2$ is estimated by \eqref{eq:offdiag}:
\begin{equation}
2\pi\sum_jf_j\,q_j\ \le\ \frac12\Big(1+\frac{16+3N}{\Gamma}\Big)g^2S_W[Y]+\frac{C''\,\Gamma}{\mu^2}\sum_{\ell\subset\partial Y_s}\sum_t\|1-U_{i4}(x,t)\|^2 .
\end{equation}
No two of the surfaces $\partial Y_s$ have a link in common, so the average over $s=1,\dots,w$ of the last sum is at most $\frac1w\,g^2S_W[Y]$. Finally we choose the values $f_j$. As in the proof of \cref{res:magbound}, with all arcs equal to $\mu$, the largest value of $\sum_jf_jq_j$ is $\mu\,n_{\min}(q)$, and $\frac{4\pi}{g^2}\,\mu=S_0\,(1-N\epsilon_0/\pi)$. In physical units $\Gamma/w$ is $L$ divided by the width of the collar, and since $\mu\ge\pi/N$ for $\epsilon_0\le\frac\pi{2N}$, this is \eqref{eq:latbound} with $C_N$ a constant times $N^2$.\qedbox

\section{Neutral corrections from the cell to the Debye length}\label{app:neutral}

\inwords{Do neutral corrections stay small on the way to the Debye length? Here we prove that they do, whatever the charges do (\cref{res:neutral}). The price is one logarithm, which corrections that are smooth, and small enough in each cell, can afford. That four dimensions leave behind such corrections is what we expect on the way to $\mathrm H_{\rm D}$; step 5 estimates them in perturbation theory.}

\begin{figure}[!ht]
\centering
\begin{tikzpicture}[font=\footnotesize,
  tick/.style={line width=0.8pt},
  photon/.style={BrickRed!85!black,line width=0.7pt,decorate,decoration={snake,amplitude=0.6mm,segment length=2.2mm}},
  blob/.style={fill=MidnightBlue!35,draw=MidnightBlue,line width=0.6pt},
  lab/.style={font=\small\bfseries,anchor=west,inner sep=0pt},
]
\node[lab] at (0,2.35) {(a)};
\draw[tick,-{Latex[length=2.2mm]}] (0,0)--(15.5,0);
\foreach \x/\l in {0.3/{$a$},3.9/{$\ell_*$},6.4/{$NL/2\pi$},8.2/{$b$},13.3/{$b/\mu$},14.6/{$m_1^{-1}$}}
  {\draw[tick] (\x,-0.11)--(\x,0.11); \node[anchor=north,inner sep=1pt] at (\x,-0.16) {\l};}
\foreach \i in {0,...,8} {\pgfmathsetmacro{\s}{0.3+0.4*\i}\pgfmathsetmacro{\e}{\s+0.4}
  \draw[MidnightBlue,line width=0.7pt,-{Latex[length=1.3mm]}] (\s,0.14) to[out=70,in=110] (\e,0.14);}
\node[MidnightBlue!85!black,align=center,anchor=south] at (2.1,0.55) {Ba\l aban: many steps,\\ because the coupling runs\\ (assumed here, $\mathrm H_{\rm UV}$)};
\fill[black!10] (3.9,0.06) rectangle (8.2,0.30);
\node[black!65,align=center,anchor=south] at (6.05,0.55) {W bosons, cores,\\ light holonomy};
\draw[tick,black!60] (10.9,-0.11)--(10.9,0.11); \node[anchor=north,inner sep=1pt] at (10.9,-0.16) {$\Lambda^{-1}$};
\node[anchor=north,inner sep=1pt,black!65] at (10.9,-0.58) {strong scale of $\R^4$};
\node[black!65] at (10.9,0.40) {nothing happens here};
\draw[BrickRed!85!black,line width=1.3pt,-{Latex[length=2.4mm]}] (8.2,0.14) to[out=40,in=140] node[midway,above,align=center,black,inner sep=2pt] {\textcolor{BrickRed!85!black}{\textbf{Appendix K: one step,}}\\ \textcolor{BrickRed!85!black}{because a free photon does not run}\\ (\cref{res:neutral})} (13.3,0.14);
\fill[OliveGreen!18] (14.6,-0.09) rectangle (15.35,0.09);
\node[OliveGreen!60!black,align=center,anchor=south] at (14.85,0.55) {gapped:\\ monopoles\\ screen\\ ($\mathrm H_{\rm D}$)};
\begin{scope}[shift={(0,-5.4)}]
\node[lab] at (0,3.6) {(b)};
\draw[black!18,line width=0.3pt,step=0.3] (0.1,0.1) grid (4.6,3.4);
\coordinate (X1) at (1.2,2.4); \coordinate (X2) at (3.3,2.85); \coordinate (X3) at (2.4,1.0);
\coordinate (X4) at (4.0,1.35); \coordinate (X5) at (0.75,0.7);
\draw[photon] (X1)--(X2); \draw[photon] (X1)--(X3); \draw[photon] (X3)--(X4); \draw[photon] (X3)--(X5);
\draw[blob] (0.95,2.25) rectangle (1.55,2.55); \draw[blob] (1.25,2.55) rectangle (1.55,2.85);
\draw[blob] (3.15,2.7) rectangle (3.45,3.0);
\draw[blob] (2.25,0.85) rectangle (2.85,1.15);
\draw[blob] (3.85,1.2) rectangle (4.15,1.5); \draw[blob] (3.85,1.5) rectangle (4.15,1.8);
\draw[blob] (0.6,0.55) rectangle (0.9,0.85);
\fill[black] (1.1,2.4) circle[radius=0.045]; \node[anchor=east] at (0.93,2.4) {$c$};
\node[anchor=north west,text width=4.7cm,align=left] at (0.05,-0.5) {%
\textcolor{MidnightBlue}{Blobs}: the corrections $\mathcal R(X)$, each of size~$\eta$. \textcolor{BrickRed!85!black}{Wavy lines}: the photon, falling as $1/r^3$. A tree of $k$ blobs costs $\eta\,(\eta\log\tfrac1{m_1b})^{k-1}$.};
\end{scope}
\begin{scope}[shift={(7.6,-3.55)}]
\node[lab] at (-2.35,1.75) {(c)};
\foreach \r/\c in {1.65/8,1.25/16,0.9/8,0.62/16,0.40/8} \fill[MidnightBlue!\c] (0,0) circle[radius=\r];
\draw[OliveGreen!70!black,line width=1.2pt] (0,0) circle[radius=1.65];
\foreach \r in {0.40,0.62,0.9,1.25} \draw[MidnightBlue!40,line width=0.3pt] (0,0) circle[radius=\r];
\fill[blob] (-0.08,-0.08) rectangle (0.08,0.08);
\node[anchor=west,inner sep=1pt] at (0.08,0.12) {$x$};
\foreach \a/\r in {20/0.51,60/0.76,100/1.07,140/1.45} \node[font=\scriptsize,MidnightBlue!85!black] at (\a:\r) {$\eta$};
\draw[OliveGreen!70!black,-{Latex[length=1.6mm]}] (-35:1.65)--(-35:2.05) node[anchor=north west,inner sep=1pt,align=left] {Debye\\ length};
\node[anchor=north west,text width=4.5cm,align=left] at (-2.3,-2.35) {%
A shell from $r$ to $2r$ holds $\sim r^3$ cells, each at $1/r^3$: every shell gives the same $\eta$. There are of order $\log\tfrac1{m_1b}\lesssim\tfrac{S_0}2$ shells.};
\end{scope}
\begin{scope}[shift={(11.2,-5.4)}]
\node[lab] at (0,3.6) {(d)};
\draw[tick,-{Latex[length=1.8mm]}] (0.3,0.4)--(4.5,0.4); \node[anchor=north east,inner sep=1pt] at (4.55,0.28) {$\log r$};
\draw[tick,-{Latex[length=1.8mm]}] (0.3,0.4)--(0.3,3.2);
\node[anchor=west,inner sep=1pt] at (0.42,3.1) {per shell};
\fill[MidnightBlue!15] (0.6,0.4)--(0.6,2.2)--(3.2,2.2) .. controls (3.55,2.2) and (3.6,0.55) .. (4.3,0.45)--(4.3,0.4)--cycle;
\draw[MidnightBlue,line width=1.0pt] (0.6,2.2)--(3.2,2.2) .. controls (3.55,2.2) and (3.6,0.55) .. (4.3,0.45);
\draw[black!45,dashed,line width=0.6pt] (3.2,2.2)--(4.3,2.2) node[anchor=south east,black!60,inner sep=1pt,yshift=3pt] {massless};
\draw[tick] (0.6,0.3)--(0.6,0.5); \node[anchor=north] at (0.6,0.28) {$b$};
\draw[tick,OliveGreen!70!black] (3.4,0.3)--(3.4,0.5); \node[anchor=north,OliveGreen!60!black] at (3.4,0.28) {$m_1^{-1}$};
\node[MidnightBlue!85!black] at (1.9,1.3) {$\eta\log\frac1{m_1b}$};
\node[anchor=north west,text width=4.24cm,align=left] at (0.05,-0.5) {%
The plateau is the logarithm. The mass of the photon ends it; without the mass it would grow without bound.};
\end{scope}
\end{tikzpicture}
\caption{Appendix K in pictures (drawn, not computed). (a)~The lengths, not to scale. Between $a$ and $\ell_*$ are Ba\l aban's block spins, which we take as the hypothesis $\mathrm H_{\rm UV}$. From the cell $b$ to a fixed fraction $b/\mu$ of the Debye length the short waves of the photon are integrated out in one step, with the monopoles held fixed. The arc passes over the strong scale $\Lambda^{-1}$ of $\R^4$, and nothing happens there: the coupling has been frozen since $NL/2\pi$. (b)~What the step does: the photon joins the corrections into trees. (c)~Where the logarithm comes from. (d)~The same against $\log r$. The takeaway: the range of lengths is exponentially long, but its logarithm is only of order $1/\lambda$. Corrections of order $\lambda^2$ can pay for it in a single step, as long as the monopoles give the photon its mass.}
\label{fig:neutral}
\end{figure}
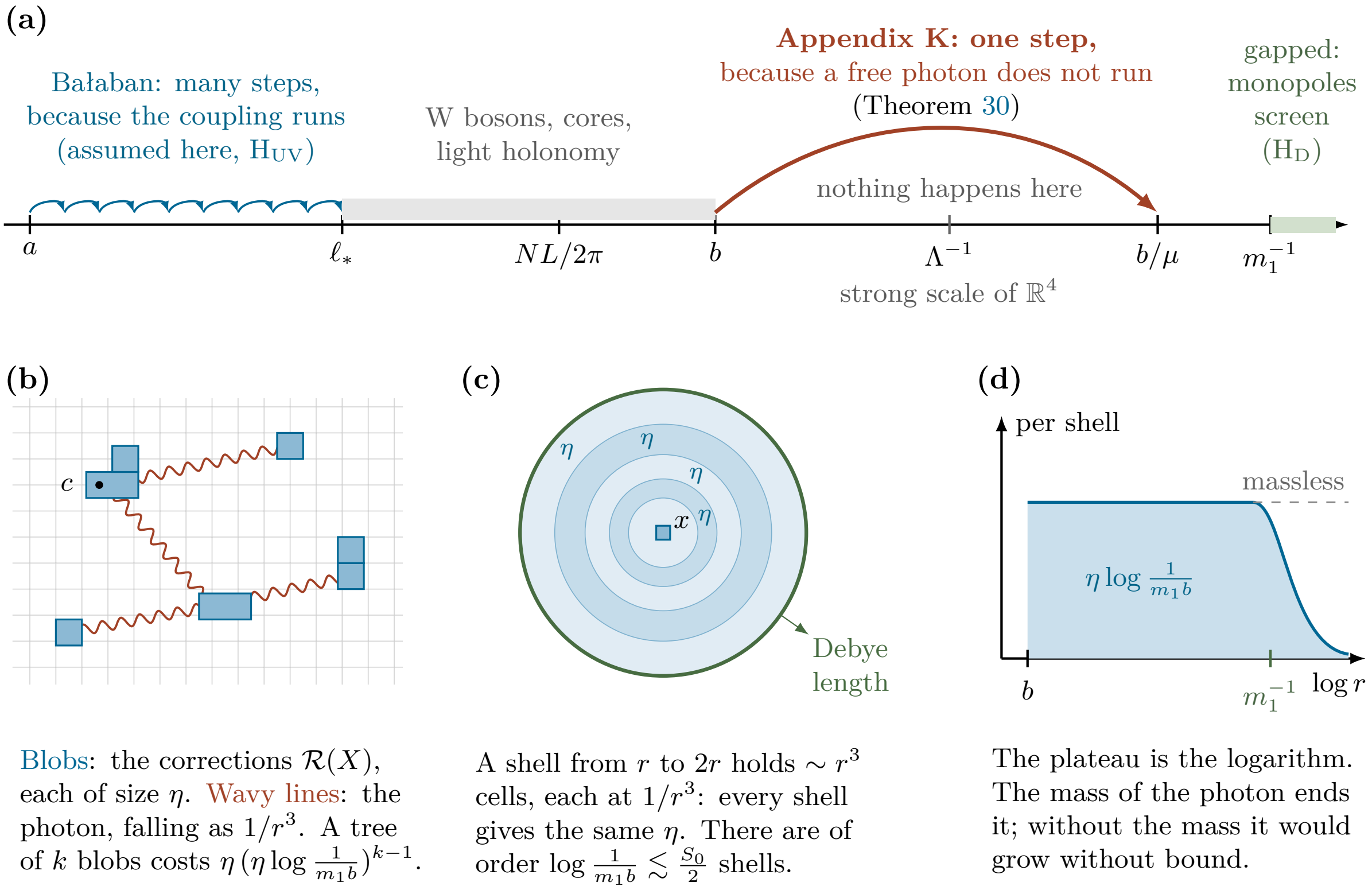

\paragraph{Ba\l aban's strategy, at long distances.} In spirit this is what Ba\l aban does at short distances~\cite{Balaban1987,Balaban1989b}, applied now to the effective theory at long distances: integrate out the short waves of a weakly coupled field, and show that what is left is local and small (\cref{fig:neutral}(a)). It is simpler here. The photon is free, so its coupling does not run, and one step takes us from the cell all the way to the Debye length. The price is one logarithm, and the tools are a Gaussian integral and a forest formula. At the Debye length the mass ends the story. That the monopoles give the photon this mass, also in the presence of the corrections, is not derived here, where we hold them fixed. It is the hypothesis $\mathrm H_{\rm D}$ (\cref{res:HD}). A photon that stays massless has to be followed scale by scale. This has been done before, for weak perturbations that depend only on the gradient of the field~\cite{GawedzkiKupiainen1984}, and for the dipole gas~\cite{BrydgesYau1990,Dimock2009}.

\paragraph{The lengths.} The way from the lattice spacing to the Debye length passes the lengths of \eqref{eq:lengths}. One more belongs among them, the strong scale of $\R^4$:
\begin{equation}\label{eq:ladder}
\begin{gathered}
a\ \ll\ \ell_*\ \ll\ \frac{NL}{2\pi}\ \ll\ b\ \ll\ \Lambda^{-1}\ \ll\ m_1^{-1},\\[2pt]
b=S_0^{\,p}\,L,\qquad \Lambda^{-1}\sim L\,e^{3S_0/11},\qquad m_1^{-1}\sim L\,e^{S_0/2}.
\end{gathered}
\end{equation}
Where does each step come from? The spacing $a$ goes to zero while the others stay fixed. The blocks $\ell_*$ are chosen small compared with a monopole, and the cells $b$ large, but longer than the circle only by a power of $S_0$. The last two are exponentially longer, written here with their leading exponents. The $3/11$ comes from the beta function, and the $1/2$ from the Debye mass, which goes as the square root of the density of the monopoles. Because $3/11<1/2$, the gap appears only beyond the strong scale of $\R^4$, and still at weak coupling. On $\R^4$ the weak-coupling flow has to stop before it gets to $\Lambda^{-1}$. Here our one step passes over it, and nothing happens. The coupling has been frozen since $NL/2\pi$, and a box of side $\Lambda^{-1}$ rarely holds even one monopole: the mean number is $(\Lambda L)^{11/3-3}$, up to slowly varying factors.

\paragraph{The argument in six steps.} We leave out numbers that depend only on $N$.
\begin{enumerate}[leftmargin=2.2em,itemsep=3pt,topsep=2pt,label=\arabic*.]
\item \emph{The worry.} Once the W bosons are integrated out, the weight of a photon field is the Maxwell weight, times a factor $1+\mathcal R$ for every cell of side $b$. The number $\eta$ is the size of the correction $\mathcal R$ in a typical field. The photon still has to be integrated, over the wavelengths from $b$ up to the Debye length $m_1^{-1}$, and a region of that size holds exponentially many cells. Can many small things add up to something of order one?
\item \emph{One correction alone is harmless.} Corrections that do not know of each other only add to the free energy, so much for each cell. They can pile up only if they talk to each other, and what connects them is the photon.
\item \emph{Two connected corrections.} On this range the photon is massless, and the correlations of its field strength fall only as $1/r^3$. Put one correction in the cell $x$, another in the cell $y$, and a photon between them. In units of the cell, the sum over $y$ is
\begin{equation}
\sum_y\ \eta\cdot\frac1{|x-y|^3}\cdot\eta\ \sim\ \eta\cdot\Big[\eta\,\log\frac1{m_1b}\Big],
\end{equation}
because in three dimensions $\int d^3r/r^3$ is a logarithm (\cref{fig:neutral}(b,c)). So each further correction costs a factor $\eta\log\frac1{m_1b}$, and $k$ corrections give $\eta\,(\eta\log\frac1{m_1b})^{k-1}$. If this factor is small, the series converges, and its sum is still of order $\eta$. Nothing piles up. This is the condition \eqref{eq:onelog} of the theorem, where $\mu$ is a fixed multiple of $m_1b$.
\item \emph{How big is the logarithm?} The Debye mass is exponentially small, $m_1\propto e^{-S_0/2}$, so
\begin{equation}
\log\frac1{m_1b}\ \le\ \frac{S_0}2\,\big(1+o(1)\big),\qquad \frac{S_0}2=\frac{4\pi^2}\lambda .
\end{equation}
The range of scales is exponentially large, but its logarithm is only one inverse power of $\lambda=g^2N$. So all that we need is that $\eta$ is small against $1/S_0$.
\item \emph{How big is $\eta$?} A loop of W bosons first changes the coefficient of the Maxwell term, by a fraction of order $\lambda$. This is not in $\eta$, because we put it into the Maxwell weight (see below). What comes next is $F^4/m_W^5$, in three dimensions. The typical field in a cell has a Maxwell action of order one, $F^2\sim g_3^2/b^3$ with $g_3^2=g^2/L$. Since $g_3^2/m_W=\lambda/2\pi$,
\begin{equation}
\eta\ \sim\ b^3\,\Big(\frac{g_3^2}{b^3}\Big)^2\,\frac1{m_W^5}\ \sim\ \frac{\lambda^2}{(m_Wb)^3}\,.
\end{equation}
Is there a larger neutral term? The candidate is the light holonomy $\phi$. The coefficient of $F^2$ depends on it, for $N\ge3$ already to first order, and then the exchange of $\phi$ gives a term $F^4$ too. This field is light, but it couples weakly, and the two compensate: the term is at most of the same order.\footnote{With the kinetic term $\frac1{g^2L}(\nabla\phi)^2$ and a mass of order $g/L$, the propagator of $\phi$ at distances beyond $L/g$ is of order $L^3$. The coupling is $L\,\phi\,F^2$, with a number from one loop. So the exchange gives $L^5F^4$, without a power of $g$, as the W loop does. For $N=2$ the coupling vanishes, because the center symmetry takes $\phi$ to $-\phi$.} Neutral terms from the topological sectors are exponentially smaller.
\item \emph{Together.} We find $\eta\log\frac1{m_1b}\sim\lambda^2\cdot\frac1\lambda=\lambda$, which is small, and the size of the cell makes it smaller still. The logarithm eats one power of the coupling, and we have two.
\end{enumerate}

\paragraph{Why $F^2$ is special.} For the term $F^2/m_W$ the same estimate gives $\lambda$: one power only, and no help from the size of the cell. Times the logarithm it is of order one, and this we could not pay. So the terms that are quadratic in the field are not treated as corrections. They go into the Gaussian measure itself, as a dielectric constant of the photon (\cref{res:debyesteps}(d)), and a Gaussian integral is done exactly, without a series. The stiffness may then depend on the Fourier mode, and weakly on the momentum, which changes only constants in what follows.

\paragraph{A remark on power counting.} In three dimensions $F^4$ is irrelevant, and by power counting (\cref{sec:debye}) it should cost even less. The logarithm is there because the proof takes absolute values. The correlator of the field strength is the field of a dipole, whose average over all directions is zero. Absolute values give up this cancellation. We can afford to be that generous.

\paragraph{Why do we stop at the Debye length?} Because there the photon becomes massive. If it stayed massless, this logarithm would grow without bound, and we could not pay. But the monopoles give the photon a mass, and the mass stops the logarithm (\cref{fig:neutral}(d)). In this sense the theory cures itself.

\paragraph{And the monopoles?} We hold them fixed. For given charges the field strength splits as ${F=F_q+f^>+f^<}$: the Coulomb field of the charges, the photon waves shorter than the Debye length, and the longer ones. Only $f^>$ is integrated out, in a single step. The neutral terms see the charges as a real background, so the argument works for every configuration of them. For a given $\eta$ it becomes a theorem.

\paragraph{What comes out?} At the Debye length we have again the Maxwell weight, of $F_q$ and $f^<$, with corrections of size $\eta$. A free photon does not run, so only the corrections can change the Maxwell coefficient: two of the four legs of $F^4$ close, and it becomes $\langle F^2\rangle F^2$. This is a change by a fraction of order $\eta$, without a logarithm, because the fluctuation $\langle F^2\rangle$ at one point comes from the shortest waves. It is mild, and can be absorbed into the Maxwell term. The logarithm enters only in our estimate of the higher orders.

\paragraph{The setting.} We take the gas \eqref{eq:maxwell} on a finite torus of cells, in its original variables and in cell units, with any non-negative local weights for the charges. Fix the charges $q_c=(dn)_c$. The sum over the other integers makes $\theta$ non-compact, and the field strength $F=d\theta+2\pi n$ splits into a fixed part and a fluctuation, $F=F_q+f$. Here $F_q$ is the Coulomb field of the charges, together with a constant flux through the torus if there is one, and $f$ is the curl of a link field. The two are orthogonal, so the Maxwell weight factorizes:
\begin{equation}
\frac{G}{g^2}\sum_p\|F_p\|^2=\frac{\|F_q\|^2+\|f\|^2}{2f_0^2}\,,\qquad f_0=2\pi\sqrt{K_b}\,.
\end{equation}
The first term is the Coulomb energy of the charges. The second makes $f$ a Gaussian field with covariance $f_0^2P$, where $P$ is the orthogonal projection on the curls. So $f_0$ is the size of a typical fluctuation of the field strength. We assign to each cell the three plaquettes that meet at its lowest corner, and we label by $\beta$ the real components of the field, $\mathsf d=3(N-1)$ per cell.

\paragraph{The corrections.} We take the density of the gauge theory, relative to that of Maxwell theory, in the form in which local corrections come out of a renormalization group step,
\begin{equation}\label{eq:polyform}
\sum_{\{X_1,\dots,X_m\}}\ \prod_{i=1}^m\mathcal R(X_i;F),
\end{equation}
a sum over all families of pairwise disjoint sets of cells; the empty family contributes $1$. The function $\mathcal R(X;F)$ depends on the field strengths in $X$ only. It may also depend on the charges in $X$, so that the weight of a core can vary with the field around it. An exponential $\exp\sum_XR(X)$ of small local terms is of this form: write each factor as $1+(e^{R(X)}-1)$, and collect the sets that overlap. So are rare regions of large field, which do not come as an exponential. We ask for two properties.
\begin{enumerate}[label=(N\arabic*),leftmargin=3em,itemsep=2pt]
\item \emph{Smooth on the scale of a fluctuation.} $\mathcal R(X;F)$ is analytic where $|{\rm Im}\,F_\beta|<h_0f_0$ for all $\beta$ in $X$, with a number $0<h_0\le2$ that does not depend on the coupling, it is real for real $F$, and there
\begin{equation}
|\mathcal R(X;F)|\ \le\ r_X\,\exp\Big[\frac{\tau}{2f_0^2}\sum_{\beta\in X}({\rm Re}\,F_\beta)^2\Big],\qquad \tau\le\tfrac16 .
\end{equation}
So for large fields it may be as large as a small fraction $\tau$ of the Maxwell action.
\item \emph{Small in the sum, and local.} $\sum_{X\ni c}8^{\mathsf d|X|}\,e^{\ell(X)}\,r_X\le\eta$ for every cell $c$. Here $|X|$ is the number of cells in $X$, and $\ell(X)$ is the length of the shortest tree that connects them, in steps from a cell to a neighbor.
\end{enumerate}

\begin{result}[Theorem]{(Neutral corrections cost one logarithm) \PROVED}\label{res:neutral}
Let $0<\mu\le1$, and split the fluctuation as $f=f^>+f^<$, two independent Gaussian fields with covariances $f_0^2P(1-e^{\Delta/\mu^2})$ and $f_0^2P\,e^{\Delta/\mu^2}$, where $\Delta$ is the lattice Laplacian: $f^>$ holds the wave numbers above $\mu$. Assume (N1), (N2) and
\begin{equation}\label{eq:onelog}
\eta\,\Big(1+\log\frac1\mu\Big)\ \le\ \frac{h_0^2}{128\pi}\,.
\end{equation}
Then, for every configuration of the charges, the integral of \eqref{eq:polyform} over $f^>$ is again of the form \eqref{eq:polyform}, as a function of $F_q+f^<$. The new functions $\mathcal R'(X;F)$ have the symmetries of $\mathcal R$. They satisfy (N1) with $\frac12h_0$ and $3\tau$ in the place of $h_0$ and $\tau$, and with constants $r'_X$ for which
\begin{equation}
\sum_{X\ni c}2^{\mathsf d|X|}\,e^{\mu\,\ell(X)/20}\,r'_X\ \le\ \eta\qquad\text{for every cell }c .
\end{equation}
The Coulomb energies of the charges do not change, and nothing in these bounds depends on the size of the torus.
\end{result}

\noindent In words: what the neutral terms leave is again smooth and small, whatever the charges do, and local on the scale $1/\mu$. Since the integral of a positive density is positive, the gas that is left still has positive weights. (The step cannot be repeated often: each time the strip of analyticity is halved, and $\tau$ is tripled. It need not be, since it crosses the whole range at once.)

\medskip
\noindent\emph{Proof.} Let $\Gamma=f_0^2P(1-e^{\Delta/\mu^2})$, $\omega=\mu/20$ and $|\Gamma|=\sup_\beta\sum_{\beta'}e^{\omega|\beta-\beta'|}\,|\Gamma_{\beta\beta'}|$, where $|\beta-\beta'|$ is the number of steps between the cells of $\beta$ and $\beta'$.

\emph{The logarithm.} On curls $-\Delta=dd^*$, and $dd^*$ vanishes on the fields orthogonal to them, so $\Gamma=f_0^2\int_0^{1/\mu^2}dd^*e^{t\Delta}\,dt$. A row of $dd^*e^{t\Delta}$ consists of four second differences $\nabla_i\nabla_jp_t$ of the heat kernel $p_t$ of $\Z^3$ (on the torus, of its sum over images). This kernel is a product of three kernels on $\Z$, each symmetric and decreasing away from the origin, so $\sum_x|\nabla_ip_t(x)|=2e^{-2t}I_0(2t)$. With $p_t=p_{t/2}*p_{t/2}$ we find
\begin{equation}
\sum_x|\nabla_i\nabla_jp_t(x)|\ \le\ \big(2e^{-t}I_0(t)\big)^2\ \le\ \min\Big\{4,\frac{\pi}{2t}\Big\},
\end{equation}
since $e^{-t}I_0(t)=\frac1\pi\int_0^\pi e^{-t(1-\cos\phi)}\,d\phi$ and $1-\cos\phi\ge2\phi^2/\pi^2$. With the weight $e^{\omega|x|}$, $|x|=|x_1|+|x_2|+|x_3|$, the bound grows by a factor of at most $\frac32$, because for $t\le1/\mu^2$ the kernels live at distances of order $\sqrt t\le1/\mu$. (Let $p_s(n)$ be the kernel on $\Z$ at the time $s=t/2$, and $A=\sum_ne^{\omega|n|}p_s(n)$. Since $e^{\omega|n|}=2\cosh\omega n-e^{-\omega|n|}$, we have $A\le2e^{2s(\cosh\omega-1)}-e^{-\omega\sqrt{2s}}\le1.052$. A summation by parts gives $\sum_ne^{\omega|n|}|p_s(n+1)-p_s(n)|=(1+e^\omega)\big[p_s(0)+\frac12(1-e^{-\omega})(A-p_s(0))\big]$, and this is at most $1.1$ times $2p_s(0)$, because $p_s(0)\ge\mu/\sqrt{2\pi}$: it decreases in $s$, and it is at least $1/\sqrt{4\pi s}$ for $s\ge\frac12$. Finally, $1.1^2\cdot1.052^4<\frac32$.) The integral over $t$ is the logarithm:
\begin{equation}\label{eq:rowsum}
|\Gamma|\ \le\ 6f_0^2\int_0^{1/\mu^2}\min\Big\{4,\frac\pi{2t}\Big\}\,dt\ \le\ 6\pi f_0^2\,\Big(1+\log\frac1\mu\Big).
\end{equation}

\emph{Decoupling.} Let $w$ be a background with $|{\rm Im}\,w_\beta|<\frac12h_0f_0$, for instance $w=F_q+f^<$, and $S$ a family of disjoint sets. The forest formula~\cite{BrydgesKennedy1987,AbdesselamRivasseau1995} compares the integral over $f^>$ with one in which different sets have independent fields. With $D_{XX'}=\sum_{\beta\in X}\sum_{\beta'\in X'}\Gamma_{\beta\beta'}\,\partial_\beta\partial_{\beta'}$ it reads
\begin{equation}
\int\!d\mu_\Gamma(u)\prod_{X\in S}\mathcal R(X;w+u)=\sum_{\mathcal F}\int_{[0,1]^{\mathcal F}}\!\!ds\int\!d\mu_{\Gamma(s)}(u)\prod_{\{X,X'\}\in\mathcal F}\!\!D_{XX'}\prod_{X\in S}\mathcal R(X;w+u).
\end{equation}
The sum is over the forests $\mathcal F$ on the elements of $S$. In $\Gamma(s)$ the block of $\Gamma$ that couples $X$ to $X'$ is multiplied by the smallest $s$ on the path from $X$ to $X'$ in $\mathcal F$, and by zero if there is no path. So $\Gamma(s)$ is an average of matrices that arise from $\Gamma$ by deleting the blocks between groups of sets, and $0\le\Gamma(s)\le f_0^2$ as an operator. Different trees of the forest are independent, and the integral factorizes over them. Let $\mathcal R'(V;w)$ be the sum over all trees that connect sets with union $V$. Then the sum over $S$ has exactly the form \eqref{eq:polyform}, with $\mathcal R'$ in place of $\mathcal R$.

\emph{The bound.} Take a tree on $X_1,\dots,X_k$ with $d_i$ lines at $X_i$. On $\mathcal R(X_i)$ act $d_i$ derivatives, with a multi-index $m_i$, and Cauchy's estimate in discs of radius $\frac12h_0f_0$ gives a factor $m_i!\,(2/h_0f_0)^{d_i}$. In the exponent of (N1) we use $(|u_\beta|+|{\rm Re}\,w_\beta|+\frac12h_0f_0)^2\le3\,(u_\beta^2+({\rm Re}\,w_\beta)^2+\frac14h_0^2f_0^2)$. The first costs at most $(1-3\tau)^{-1/2}\le\sqrt2$ per component in the Gaussian integral, because $\Gamma(s)\le f_0^2$. The third costs at most $e^{3\tau h_0^2/8}\le e^{1/4}$, and the two together less than $2$. The second is the exponent of $\mathcal R'$, with $3\tau$. Next we sum over the ways to distribute $d$ derivatives over the $\mathsf d|X|$ components of a set. With the weight $m!$ the sum is $d!\binom{d+\mathsf d|X|-1}{d}$, and $(d-1)!\binom{d-1+\mathsf d|X|}{d-1}$ if one derivative is tied to a given component. The two are at most $2^{d+\mathsf d|X|-2}$ times $d!$ and $(d-1)!$.

Now fix a cell $c$. A set $V\ni c$ has exactly one part that contains $c$. We call it $X_1$, make it the root of the tree, and sum over the other parts, from the leaves inward. The lines join the shortest trees of the parts to a tree of $V$. So the weight $2^{\mathsf d|V|}e^{\omega\ell(V)}$ is at most the product of the weights of the parts and of a factor $e^{\omega|\beta-\beta'|}$ for each line. Hence each line gives $|\Gamma|$, and each further set gives $\eta$ by (N2). There are $(k-2)!/\prod_i(d_i-1)!$ trees with given $d_i$, so the factorials add up to
\begin{equation}
\frac1{(k-1)!}\sum_{\rm trees}d_1!\prod_{i\ge2}(d_i-1)!=\frac1{k-1}\sum_{d_1+\dots+d_k=2k-2}d_1=\frac1{k-1}\binom{2k-2}{k-2}\le\frac{4^{k-1}}{2(k-1)}\,,
\end{equation}
where $1/(k-1)!$ undoes the ordering of the further sets. The terms with $k\ge2$ sets are at most
\begin{equation}
\sum_{X_1\ni c}8^{\mathsf d|X_1|}\,e^{\ell(X_1)}\,r_{X_1}\cdot\frac{\xi^{k-1}}{8(k-1)}\,,\qquad \xi=\frac{16\,\eta\,|\Gamma|}{h_0^2f_0^2}\le\frac{96\pi}{h_0^2}\,\eta\,\Big(1+\log\frac1\mu\Big)\le\frac34\,,
\end{equation}
by \eqref{eq:rowsum} and \eqref{eq:onelog}. Summed over $k\ge2$ they are at most $\frac18\log4\cdot\eta$. The terms with $k=1$ are at most $\sum_{X_1\ni c}4^{\mathsf d|X_1|}e^{\ell(X_1)}r_{X_1}\le\eta/8$, because $\mathsf d\ge3$. Together they are below $\eta$. Finally, $\Gamma$ is real and has the symmetries of the lattice, so $\mathcal R'$ inherits those of $\mathcal R$.\qedbox

\noindent (The weights of some charges may vary more strongly with the field around them than (N2) allows. Let $P$ be a set of cells with such charges, and let every $X$ either contain $P$ or not meet it. If (N2) holds after $r_X$ is divided by a number $M_P\ge1$ for each $P$ in $X$, then the theorem holds for $r'_X$ divided in the same way. The proof is the same: the sets of a tree are disjoint, so each $M_P$ occurs once. The weights of the gas have to pay for these numbers. In a dilute gas they can, because such charges are rare. Where we write the terms as an exponential below, only the sets without such a charge go into the exponent, and the others stay as they are.)

\paragraph{Does the $F^4$ term satisfy (N1)?} As a polynomial it does not. Like its counterpart in electrodynamics it lowers the action of a magnetic field, and in a very strong field it wins. But (N1) is a condition on the whole weight and not on its expansion in powers of $F$, which is good only for fields that are weak compared with $m_W^2$. Typical fields are, by a wide margin. The strong ones are rare, and belong to the large fields of the reduction.

\paragraph{What is left at the Debye length.} Take first a field $F_q+f^<$ whose components are below $\frac12h_0f_0$, which is what we have everywhere except near a crowd of charges. For such a field the standard expansion of a polymer gas~\cite{KoteckyPreiss1986} writes \eqref{eq:polyform} as an exponential $\exp\sum_XR'(X)$, with $\sum_{X\ni c}e^{\mu\,\ell(X)/20}\,|R'(X)|\le\eta$. The factor $2^{\mathsf d|X|}$ in the theorem pays for it: for such a field the growth that (N1) allows is at most $e^{\mathsf d|X|/4}$, and more than $e^{|X|}$ is left over for the expansion. Away from the charges $R'(X)$ is even in the field. Take out its value at zero field, a constant that goes into the normalization. By the Schwarz lemma the rest is of second order in the field, and the sum over $X$ changes the Maxwell action by at most a fraction $16\eta/h_0^2$ of itself. This is the dielectric of \cref{sec:debye}, and its dielectric constant is close to one. Near a charge without a number $M_P$ the terms change its weight by a factor $1+O(\eta)$. For large fields the bound of (N1) says that they are still a fraction of the Maxwell action, now $3\tau$. Local observables are carried along as sources in $\mathcal R$; the growth that (N1) allows covers the field strength itself.

\paragraph{With a Wilson loop.} The loop $W_\nu(C)$ multiplies the integrand by a phase that is linear in $f$. For a Gaussian field this amounts to an imaginary background, the magnetic field of a current that flows around $C$. At $r$ cells from the loop its size is about $f_0^2|\nu|/2\pi r$, and the proof accepts it where it is below $\frac12h_0f_0$, that is outside a tube of radius $2|\nu|\sqrt{K_b}/h_0$ cells around the loop. The tube is thin on the scale of the Debye length, by a factor of order $\sqrt{\zeta_*}$. Inside it the loop is kept as one more vertex of the expansion. We expect that this raises the expectation of the loop by a local factor of at most $e^{c|C|}$, which does not compete with the area, but we have not written it out. (It can also lower the expectation, and there smallness alone is no protection: small neutral terms can confine a loop by themselves, \cref{sec:debye}.)

\paragraph{What is given, and what is left.} The theorem takes three things as given: the corrections come in the form \eqref{eq:polyform}, local on the scale of a cell; they are analytic in the field strength, in a strip as wide as a typical fluctuation, with the bound (N1) for large fields; and they are small against $1/S_0$ once the quadratic terms are in the stiffness. All three are asked of the way from the fields to the gas (\cref{sec:su2}). (The exponential weights in (N2) cost no more than a number that depends on $N$. The neutral terms fall off over distances of order $1/m_W$, or $L/g$ where they come from the light holonomy, and a cell of the window \eqref{eq:window} is longer than $L/g^2$.) What is left is the monopole half, the heart of $\mathrm H_{\rm D}$: the screening by charges whose weights are known only between two bounds, together with the tube around a Wilson loop and the limit of infinite volume.

\section{Details of the chain}\label{app:chain}

\inwords{Here are the technical points behind \cref{sec:status}. Three of them need no hypothesis. Bounds for Wilson's theory carry over to the deformed theory (\cref{res:existence}). In an abelian region the W bosons are heavy and their propagator decays, uniformly in the lattice spacing (\cref{res:Wgap,res:Wprop}). And every field has its regions, and every region its magnetic charge (\cref{res:place}). The others are about the ultraviolet step: what we ask of it, what follows from it for one magnetic charge and for a pair (\cref{res:pays,res:pair}), and how much of it is known. The last section gives the status of every statement of the paper.}

\subsection{Existence carries over}\label{app:existence}

The deformation is a bounded function, and with the block average it is a function of the block field alone. Bounds for Wilson's theory therefore pass to the deformed theory by a one-line argument, and so does the route to infinite volume by reflection positivity. Let $\langle\,\cdot\,\rangle_\kappa$ be the expectation in the deformed theory on $\Z^3_{\Gamma\Nbox}\times\Z_\Gamma$, let $\langle\,\cdot\,\rangle_0$ be the expectation in Wilson's theory on the same lattice at the same bare coupling, and let $P_N=\frac{\pi^2N^2}{45}$ be the bound on $P$ of \cref{res:measure}(i). The smoothing fraction $\varrho$ is fixed, with $1/\varrho$ an integer and $\varrho\Gamma$ an odd one, and the number $\Nbox/\varrho$ of blocks in each long direction is even.

\begin{result}[Proposition]{(Existence carries over from Wilson's theory) \PROVED}\label{res:existence}
Let $\Omega_L$ satisfy (H1) and (H2), and let $\kappa\ge0$.
\begin{enumerate}[label=(\roman*),leftmargin=2.2em,itemsep=1pt,topsep=2pt]
\item \emph{Bounds in a finite box.} For every non-negative function $F$ of the links,
\begin{equation}\label{eq:carry}
e^{-\kappa P_N\Nbox^3}\,\langle F\rangle_0\ \le\ \langle F\rangle_\kappa\ \le\ e^{\kappa P_N\Nbox^3}\,\langle F\rangle_0 ,
\end{equation}
and $e^{-\kappa P_N\Nbox^3}Z_0\le Z_\kappa\le Z_0$ for the partition functions. The constants do not depend on $\Gamma$ or on the coupling.
\item \emph{Continuum limit in a finite box.} Let $\Omega_L$ be the block-average holonomy, so that $S_{\rm def}=D(V)$ with $D(V)=\kappa\varrho^3\sum_XP[\Omega(V)(X)]$, the sum running over the blocks $X$ of the three-dimensional block lattice. This is one continuous function of the block field, the same for every $\Gamma$, with $0\le D\le\kappa P_N\Nbox^3$. If $\mu^0_\Gamma$ is the law of the block field in Wilson's theory, its law in the deformed theory is
\begin{equation}\label{eq:blocklaw}
\mu^\kappa_\Gamma=\frac{e^{-D}\,\mu^0_\Gamma}{\mu^0_\Gamma(e^{-D})} .
\end{equation}
Hence $\mu^\kappa_\Gamma$ converges along a sequence $\Gamma\to\infty$ if and only if $\mu^0_\Gamma$ does, and the limits are related in the same way. For an observable $O_\Gamma$ that is not a function of the block field, $\langle O_\Gamma\rangle_\kappa$ converges along every sequence on which $\langle O_\Gamma\,G(V)\rangle_0$ and $\langle G(V)\rangle_0$ converge for all continuous functions $G$ of the block field; if $\langle|O_\Gamma|\rangle_0$ is bounded uniformly in $\Gamma$, every sequence has such a subsequence.
\item \emph{Chessboard bounds.} Let $\Omega_L$ be local on blocks, as in \cref{res:measure}(iii). Divide the box by planes between blocks into $n^3$ rectangular cells of the same shape, $n$ even, each of three-volume $v\,L^3$ and taken with the whole circle. Then the deformed theory obeys the chessboard estimate~\cite{FILS1978} for functions of the links inside the cells, and its chessboard norm is related to that of Wilson's theory by
\begin{equation}\label{eq:cbcarry}
\|F\|_{{\rm cb},\kappa}=\frac{\|F\,e^{-D_1}\|_{{\rm cb},0}}{\|e^{-D_1}\|_{{\rm cb},0}}\ \le\ e^{\kappa P_Nv}\,\big\|\,|F|\,\big\|_{{\rm cb},0},
\end{equation}
where $D_1$ is the part of $S_{\rm def}$ that belongs to the cell of $F$, with $0\le D_1\le\kappa P_Nv$. The constant depends on the size of a cell and not on the size of the box.
\item \emph{Infinite volume.} With the block-average holonomy, the laws of the block field on the tori $\Z^3_{\Gamma\Nbox}\times\Z_\Gamma$ have limit points as $\Gamma\to\infty$ and $\Nbox\to\infty$, in either order or together. Every limit point is a probability measure on the gauge fields of the infinite block lattice. It is invariant under the translations of that lattice in the long directions and reflection positive for the planes between blocks, and so it carries a Hilbert space, a vacuum vector, and a self-adjoint contraction $\mathcal T$ that represents the translation by one block.
\end{enumerate}
\end{result}

\noindent\emph{Proof.} (i) By definition $\langle F\rangle_\kappa=\langle F\,e^{-S_{\rm def}}\rangle_0/\langle e^{-S_{\rm def}}\rangle_0$ and $Z_\kappa=Z_0\,\langle e^{-S_{\rm def}}\rangle_0$, and $e^{-\kappa P_N\Nbox^3}\le e^{-S_{\rm def}}\le1$ by \cref{res:measure}(i). (ii) A spatial block has $(\varrho\Gamma)^3$ sites, so $\Gamma^{-3}\sum_{\vx}=\varrho^3\sum_X$, and $D$ is a continuous function on the compact space $K$ of block fields, a product of copies of $SU(N)$ that does not depend on $\Gamma$. For continuous $G$, $\langle G(V)\rangle_\kappa=\mu^0_\Gamma(G\,e^{-D})/\mu^0_\Gamma(e^{-D})$, which is \eqref{eq:blocklaw}. Since $e^{D}$ and $e^{-D}$ are continuous and bounded, weak convergence of one family is equivalent to that of the other. For a general $O_\Gamma$ the same formula holds with $\langle O_\Gamma\,e^{-D(V)}\rangle_0$ in the numerator, and the denominator is at least $e^{-\kappa P_N\Nbox^3}$. The functionals $G\mapsto\langle O_\Gamma\,G(V)\rangle_0$ on $C(K)$ have norm at most $\langle|O_\Gamma|\rangle_0$, and $C(K)$ is separable, so a bounded sequence of them has a subsequence that converges on every $G$; the laws $\mu^0_\Gamma$ are such a sequence too. (iii) Let $\theta$ be the reflection in a plane between cells, with the complex conjugation included, as in \cref{app:measure}. Wilson's measure is reflection positive for such planes~\cite{OS1978}, and the holonomy is local on blocks and commutes with such a reflection by (H1). So $e^{-S_{\rm def}}=f_+\,\theta f_+$ with $f_+$ a positive function of the links on one side, and $\langle\theta F\,F\rangle_\kappa=\langle\theta(Ff_+)\,Ff_+\rangle_0/\langle e^{-S_{\rm def}}\rangle_0\ge0$ for every $F$ on that side. The chessboard estimate follows from reflection positivity for the planes between cells by repeated use of the Schwarz inequality~\cite{FILS1978}. The argument uses nothing else, so it applies to functions of the links inside the cells; the links that join one cell to the next enter through the measure alone. The norm is defined by $\|F\|_{\rm cb}^{n^3}=\langle\prod_sF^{(s)}\rangle$, the product over all cells $s$ of the copies of $F$ obtained by repeated reflection. Since $e^{-S_{\rm def}}=\prod_s(e^{-D_1})^{(s)}$,
\begin{equation}
\Big\langle\prod_sF^{(s)}\Big\rangle_\kappa=\frac{\big\langle\prod_s(F\,e^{-D_1})^{(s)}\big\rangle_0}{\big\langle\prod_s(e^{-D_1})^{(s)}\big\rangle_0},
\end{equation}
which is the equality in \eqref{eq:cbcarry}. The numerator is at most $\langle\prod_s|F|^{(s)}\rangle_0$, and the denominator is $\langle e^{-S_{\rm def}}\rangle_0\ge e^{-\kappa P_Nv\,n^3}$, which gives the inequality. (iv) The block fields of a finite region form a compact space, so the laws of their restrictions have limit points, and a diagonal sequence makes all finite regions converge together. The limits are consistent and define a probability measure on the infinite product. Invariance under the translations by blocks and the positivity of $\langle\theta F\,F\rangle$, for functions $F$ of the block links on one side of the plane, hold on each of these tori. (Such an $F$ depends only on the links of $U$ on this side, and the averages commute with the reflection, \cref{sec:lattice}.) For continuous functions of finitely many links both pass to the limit, and so does the invariance under the reflection. The rest is approximation: such functions are dense in the $L^2$ of the limit, and by the invariance $|\langle\theta F\,F\rangle-\langle\theta G\,G\rangle|\le(\|F\|_2+\|G\|_2)\,\|F-G\|_2$, so $\langle\theta F\,F\rangle\ge0$ for all bounded $F$. The Hilbert space is the completion of the bounded functions $F$ of the block links on one side of a plane in the inner product $\langle F,G\rangle=\langle\theta F\,G\rangle$, after division by the null vectors; the vacuum is the class of $F=1$; and $\mathcal T$ is induced by the translation $\tau$ by one block away from the plane. It is symmetric because $\theta\tau=\tau^{-1}\theta$ and the measure is invariant under $\tau$. The inequality $\|\mathcal TF\|^2=\langle F,\mathcal T^2F\rangle\le\|F\|\,\|\mathcal T^2F\|$, iterated, gives $\|\mathcal TF\|\le\|F\|^{1-2^{-k}}\,\|\mathcal T^{2^k}F\|^{2^{-k}}\le\|F\|^{1-2^{-k}}(\sup|F|)^{2^{-k}}$ for every $k$, hence $\|\mathcal TF\|\le\|F\|$, as in~\cite{OS1978}.\qedbox

\medskip
\noindent Four remarks. The first is on the constants. For non-negative functions the bounds of (i) and (iii) carry over with explicit constants, uniform in the lattice spacing; for a function that changes sign, what carries over is the bound on $|F|$. The second is on (iv). It is compactness and no more. A limit point exists whatever the bare coupling does as $a\to0$, and for a wrong choice it is trivial. That the right choice, \eqref{eq:bare}, gives a limit that is not trivial is the ultraviolet problem, and here it is an assumption, $\mathrm H_{\rm UV}$. The third is on what has to be supplied. Everything is expressed through Wilson's theory on the same lattice, and that lattice is a torus with one short side. On it Wilson's theory is reflection positive in all four directions. If the circle is divided into an even number of layers, the chessboard norm built from the three long directions, for a function of the links in one layer of a cell, is bounded by the four-dimensional norm of the same function, by the four-dimensional chessboard estimate applied to the copies of $F$ in that layer. So uniform local bounds of the pure theory would serve as they are, if they were available on this torus; the torus of~\cite{YMOverview2026} has equal sides. Part (ii) asks for a little more than the convergence of expectation values, namely convergence jointly with the block field. In a renormalization-group proof the law of the block field is the object under control, but it is not what such a proof exports as its theorem. The fourth is on the direction of the circle. There the usual sufficient condition for reflection positivity fails, because the double-trace terms enter with the sign that keeps the center unbroken. Nothing here uses that direction, and we never take it as time.

\subsection{The W bosons in an abelian region}\label{app:Wregion}

\paragraph{Abelian regions and cores.} At $a\ll L$ the natural decomposition of field space is not the usual one into small and large fields. A monopole core is a smooth, small-field configuration (\cref{res:Slat}); what fails in the core is the abelian description, because two eigenvalues of $\Omega$ meet. So one splits space into \emph{abelian regions}, where all eigenvalue gaps of the holonomy stay above $\delta\cdot2\pi/N$ and the field is not too strong (\cref{res:Wprop}), and \emph{core regions}, where some gap closes, or where the field is as strong as in a core. This splitting is independent of the splitting into small and large fields that the ultraviolet step uses, and both are needed. A monopole core should be a small field that is not abelian, and \cref{app:stop} says when it is. A large-field region may be abelian or not, and what it weighs when it hides a magnetic charge is the subject of \cref{app:rod}.

\paragraph{Which field?} \Cref{res:latbound} and the statements below are about a gauge field with any number of sites around the circle, in terms of its own Polyakov loop $\Omega(\vx)$ and its own Wilson action, with constants that do not depend on that number. They are not meant for the bare field of a fine lattice. Its Polyakov loop is rough at the scale of the lattice spacing (\cref{sec:lattice}), and its action is dominated by ultraviolet fluctuations, as the estimate \eqref{eq:naive} shows. The statements below are meant for the field that the ultraviolet step delivers: the block field at the scale $\varrho L$, with $1/\varrho$ sites around the circle, with the coupling of that scale, and with a Polyakov loop that is the holonomy $\Omega_L$ at the scale $L$. Here $\Omega$, $a$ and $\Gamma$ refer to that field, and uniformity in $a$ means that the smoothing fraction $\varrho$ can be taken as small as one likes. (The theorem itself is used for the field of least action whose averages are this block field, \cref{res:pays}.)

\paragraph{How heavy are the W bosons?} In the abelian regions the W bosons are heavy, and they can be integrated out. This is the physical statement that, for the mass gap, the W bosons play no role; they matter for large Wilson loops, where W loops let the confining sheets end and reduce the string tensions to functions of the $N$-ality. The heaviness is uniform in $a$, and this can be proved directly.

\begin{result}[Lemma]{(The W bosons are heavy, uniformly in $a$) \PROVED}\label{res:Wgap}
Let $D_4$ be the lattice covariant difference along the circle, acting on adjoint fields, and write $-D_4^2$ for $D_4^\dagger D_4$. This operator is block-diagonal in the three-dimensional site $\vx$. If $e^{i\varphi_j(\vx)}$ are the eigenvalues of $\Omega(\vx)$, then on the root space of $\alpha$ (defined by the eigenvectors of $\Omega(\vx)$, carried around the circle by parallel transport) its eigenvalues are
\begin{equation}
\lambda_k(\vx)=\frac{4}{a^2}\sin^2\frac{\alpha\cdot\varphi(\vx)+2\pi k}{2\Gamma},\qquad k=0,\dots,\Gamma-1 .
\end{equation}
Consequently, if every gap $|\varphi_j(\vx)-\varphi_{j'}(\vx)|$ mod $2\pi$ is at least $2\pi\delta/N$ at every $\vx$ of a region $A$, then for every adjoint field $w$ on $A\times\Z_\Gamma$ with values in the root spaces (no Cartan component),
\begin{equation}\label{eq:Wgap}
\langle w,-D_\mu D_\mu\,w\rangle\ \ge\ \langle w,-D_4^2\,w\rangle\ \ge\ \Big(\frac{2\delta}{\pi}\Big)^2m_W^2\,\|w\|^2,\qquad m_W=\frac{2\pi}{NL}.
\end{equation}
\end{result}

\noindent\emph{Proof.} The operator $D_4$ involves only the links along the circle at fixed $\vx$, so $-D_4^2$ acts on each ring $\{\vx\}\times\Z_\Gamma$ separately. On one ring, a gauge transformation sets all circle links to $1$ except the last, which becomes $\Omega(\vx)$, and a global rotation on the ring diagonalizes it. An adjoint field then splits into root-space components, each a charged scalar on a ring of $\Gamma$ sites with twist $e^{i\alpha\cdot\varphi}$, whose lattice Laplacian has the eigenvalues shown. With $\theta={\rm dist}(\alpha\cdot\varphi,2\pi\Z)\in[2\pi\delta/N,\pi]$ and $\sin u\ge2u/\pi$ for $u\in[0,\pi/2]$, the smallest one is at least $(4/a^2)(2/\pi)^2(\theta/2\Gamma)^2=(4/\pi^2)\theta^2/L^2\ge(2\delta/\pi)^2m_W^2$. The first inequality in \eqref{eq:Wgap} is $D_i^\dagger D_i\ge0$.\qedbox

\paragraph{Can a strong field make them unstable?} A W boson has spin, and in a magnetic field this matters. Let $F$ be the component of a constant abelian field that the W boson feels. The spin lowers the square of its energy by $2|F|$, and the orbit raises it only by $|F|$. So for $|F|>m_W^2$ the W bosons are unstable, even where the eigenvalues of the holonomy are well apart~\cite{NielsenOlesen1978}. The ultraviolet step does not exclude such fields. A field that is small on its blocks can still be strong for a W boson, because the threshold $\epsilon_*$ is at least of the order of $(\ell_*m_W)^2$ (\cref{app:stop}). But a strong plaquette, or a few of them, does no harm. To gain from a strong field in a region of size $R$ the W boson has to stay there, and this raises the square of its energy by an amount of order $1/R^2$. So it takes $|F|R^2\gtrsim1$, and then the action of the field, which is of order $F^2R^4/g^2$, is at least of order $1/g^2$, whatever $R$ is. In four dimensions the size drops out, and what decides is the action.

\begin{result}[Lemma]{(The W propagator decays, uniformly in $a$) \PROVED}\label{res:Wprop}
Let $A$ be a region as in \cref{res:Wgap}, with an abelian background field $V$ in it: in the gauge in which $\Omega$ is diagonal, every link of $V$ is diagonal too. There is a number $\epsilon_{\rm W}>0$, which depends only on $\delta$ and $N$, such that the following is true if $\sum_p\|1-V_p\|^2\le\epsilon_{\rm W}$ in every cube of side $L$, circle included. Let $M$ be the operator of the W fluctuations in background Feynman gauge, that is, of the second variation of Wilson's action together with the gauge-fixing term. (In the continuum $(Mw)_\mu=-D^2w_\mu+2i\,[F_{\mu\nu},w_\nu]$.) It acts on the fields $w$ on $A\times\Z_\Gamma$ that have values in the root spaces and vanish at the boundary of $A$. Then
\begin{equation}
\langle w,M\,w\rangle\ \ge\ \frac12\Big(\frac{2\delta}{\pi}\Big)^2m_W^2\,\|w\|^2,\qquad \|M^{-1}(\vx,\vec y)\|\ \le\ \frac{\pi^2}{\delta^2m_W^2}\;e^{-\frac16\delta\,m_W|\vx-\vec y|},
\end{equation}
where $M^{-1}(\vx,\vec y)$ is the W propagator from the circle over $\vec y$ to the circle over $\vx$. Both bounds remain true, with other constants and with the real part of $\langle w,Mw\rangle$, when the angles of the links of $V$ get imaginary parts of at most $c\,\delta\,m_Wa$ and the plaquettes still obey the condition. So the propagator is analytic in the background.
\end{result}

\noindent\emph{Proof.} $M$ is $-D^2$ plus the spin term, the term with $F$. On the lattice this means that every term of $M+D^2$ joins two corners of a plaquette $p$ and contains a factor $\frac1{a^2}(1-V_p)$, so that $|\langle w,(M+D^2)\,w\rangle|\le\frac C{a^2}\sum_p\|1-V_p\|\,|w|_p^2$, where $|w|_p^2$ is the sum of $|w|^2$ over the corners of $p$. Take a cube of side $L$, circle included. This is a four-dimensional box with equal sides. By the Cauchy--Schwarz inequality its plaquettes contribute at most $C\sqrt{\epsilon_{\rm W}}$ times the left side of
\begin{equation}
\frac1{a^2}\Big(\sum|w|^4\Big)^{1/2}\ \le\ C\,\sum\Big(|Dw|^2+\frac1{L^2}\,|w|^2\Big),
\end{equation}
where the sums run over the box. This is the Sobolev inequality, for the function $|w|$, whose differences are at most as large as the covariant differences of $w$. Its constant does not depend on the number of sites, and the lattice spacing has dropped out: here it matters that we are in four dimensions. We sum over cubes that cover the region. By \eqref{eq:Wgap} $\frac1{L^2}\|w\|^2$ is at most $\big(\frac N{4\delta}\big)^2\langle w,-D^2w\rangle$. So for small $\epsilon_{\rm W}$ the spin term is at most one half of $\langle w,-D^2w\rangle$, and this is the first bound.

For the second bound let $\varphi(\vx)=|\vx-\vec y|$ and $\mu=\frac16\delta\,m_W$. Take the link from $u$ to $u'$. Let $p$ be $w(u')$, transported to $u$, let $q=w(u)$ and $s=\mu\,(\varphi(u)-\varphi(u'))$. The contribution of this link to $\langle w,e^{\mu\varphi}(-D^2)e^{-\mu\varphi}w\rangle$ has the real part
\begin{equation}
\frac1{a^2}\Big(|p|^2+|q|^2-2\cosh s\;{\rm Re}\langle p,q\rangle\Big)\ \ge\ \frac1{a^2}\Big(|p-q|^2-(\cosh s-1)\big(|p|^2+|q|^2\big)\Big).
\end{equation}
What is linear in $\mu$ is imaginary and drops out. This is why the rate is of order $m_W$, whatever the lattice spacing. (It is the argument of~\cite{CombesThomas1973}, for quadratic forms.) Now $|s|\le\mu a$, and a site has six links in the long directions. The plaquette terms change by factors of at most $e^{2\mu a}$, for which we leave room in $\epsilon_{\rm W}$. So the real part of $\langle w,e^{\mu\varphi}Me^{-\mu\varphi}w\rangle$ is at least $\frac12\big(\frac{2\delta}\pi\big)^2m_W^2\|w\|^2-\frac6{a^2}(\cosh\mu a-1)\|w\|^2$, and this is at least half of the first term. Hence the inverse of $e^{\mu\varphi}Me^{-\mu\varphi}$ has a norm of at most $\pi^2/(\delta\,m_W)^2$. Its part between the circles over $\vx$ and $\vec y$ is $e^{\mu|\vx-\vec y|}M^{-1}(\vx,\vec y)$. Imaginary parts of the angles add a real number to $s$, also on the links along the circle, and the same estimate covers them.\qedbox

\medskip
\noindent So the W bosons can be unstable only where the field has an action of order $1/g^2$ within a distance $L$, a fixed fraction of the action of a monopole. Such places are exponentially rare in $1/g^2$, as cores are, and with the cores they belong to the regions of \cref{sec:hypotheses}. Typical fluctuations are far from this. Their plaquettes are of order $g$, so that the action in a cube of side $L$ is of the order of the number of its blocks, $(\ell_*m_W)^{-4}$, and in the window \eqref{eq:stopscale} this is small compared with $1/g^2$. Here it matters that the lattice is that of the block field, as everywhere in this section. On the original lattice a typical field has an action of order $(L/a)^4$ in such a cube, and the lemma would not apply to it.

And if a block field is not abelian? Then it has to be divided into an abelian background and a W field. This is a choice of gauge, and it belongs to $\mathrm H_{\rm W}$. The condition of the lemma is one on the background, and a condition on the field does not replace it. The plaquettes of the two differ by terms of second order in the W field, and these need not be small: over distances shorter than $1/m_W$ the eigenvectors of the holonomy can turn at little cost, and then the background has more action than the field.

\medskip
\noindent Two remarks on what the two lemmas do and do not give. They are the rigorous form of ``the W bosons are heavy'', uniformly in $a$, in the abelian background inside $A$, and in the W's Kaluza--Klein level. Integrating out the W's at the Gaussian level in an abelian region therefore gives a determinant whose logarithm is a sum of local, gauge-invariant terms, analytic in the background and decaying at rate $\ge c\,\delta m_W$; since the W's carry no magnetic charge, these terms are magnetically neutral, which is exactly the form of $R(X)$ in \cref{res:affineDebye}, and by \cref{res:debyesteps}(b) they cannot give the photon a mass. Beyond the Gaussian level, integrating out the W's that are lighter than the inverse spacing of the block lattice is the first step of the reduction. It is not done here; it is the hypothesis $\mathrm H_{\rm W}$ (\cref{res:HW}).

What the lemmas do not cover is the core. There a gap closes, the bound \eqref{eq:Wgap} degenerates, and the W field is not a small correction: the monopole \emph{is} a configuration of the W field. Integrating out the W's in a core means computing the core's weight, which is the fugacity, the leading-order input of the effective model. Cores are controlled by topology and by the action. Topology says that in a smooth field a magnetic charge needs a core: if the eigenvalues of the holonomy stayed apart throughout a ball, the eigenline bundles would extend over the ball, and their degrees on its boundary would vanish. (In a rough field large plaquettes can take the place of the core.) The action says how much the core costs, and this is \cref{res:magbound}.

\subsection{What the ultraviolet step gives, and what has been proved}\label{app:weights}

\paragraph{How (a) gives the weights.} Since $S_{\rm def}\ge0$, upper bounds on weights are those of the pure theory. The coupling $g$ is that of the scale $\ell_*$. It differs from $g(L)$ by a relative correction of order $g^2\log(1/\varrho)$, which does not matter at the accuracy that we need. The corrections $E(X,V)$ come first. For a set that does not wrap the circle, a gauge-invariant function that vanishes on pure gauges has no term of first order in the curvature: such a term would be a linear function of the link variables that is invariant under constant gauge transformations, and the adjoint representation contains no invariant vector. If it is analytic and bounded by $e^{-c|X|}$ where the curvature is below $\epsilon_*$, the Schwarz lemma gives the bound stated in (a). Summing over $X$,
\begin{equation}\label{eq:Erel}
\sum_X|E(X,V)|\ \le\ \frac{C}{\epsilon_*^2}\sum_p\|1-V_p\|^2=\frac{C\,g^2}{\epsilon_*^2}\,S_W[V],
\end{equation}
where we used $\sum_p\|1-V_p\|^2=g^2S_W$ for the Hilbert--Schmidt norm. The corrections are small compared with the action itself, and the density of a small-field configuration is $\exp\!\big[-S_*[V]\,(1+O(g^2/\epsilon_*^2))\big]$, from above and from below. On a monopole, which is a small field when $\ell_*$ is small enough (\cref{app:stop}), this is $e^{-S_0(1+o(1))}$. The weight of a core is the integral of the density over the fields of the core, and with the choice of $\ell_*$ made in \cref{app:stop} its fluctuations do not change the exponent (\cref{sec:hypotheses}). The sets that wrap the circle have at least $1/\varrho$ blocks, so they contribute at most $e^{-c/\varrho}$ per block. They depend on the holonomy: they are the part of its potential that is generated above the scale $1/\ell_*$. At one loop that part is exponentially small in $1/\varrho$, since the potential of the holonomy needs a propagator that winds around the circle, and the fluctuation fields of the block-spin steps have propagators that decay on the scale of their blocks. Regions without magnetic charge are local and neutral, and those that meet $Z$ are rare by (b). Regions with magnetic charge are the subject of \cref{app:rod}.

\paragraph{How do (a)--(c) compare with what has been proved?} Between the cutoff and the circle the theory is an asymptotically free four-dimensional gauge theory at weak coupling, since $g^2(\ell)\le g^2(L)$ for all $\ell\le L$. This is the regime in which Ba\l aban proved the ultraviolet stability bounds~\cite{Balaban1987,Balaban1989b,Balaban1988,Balaban1988b,Balaban1989a}. What $\mathrm H_{\rm UV}$ asks for is that, uniformly over the $\log(L/a)$ scales, the measure splits into small-field regions with convergent local corrections and large-field regions that are suppressed, and this is what the small-field/large-field method of these papers provides. Of the two constructions built on it that appeared in 2026 (\cref{sec:constructive}), one is a formal proof in Lean announced by OpenAI~\cite{OpenAIYM2026}, with the assessment of the Yang--Mills Working Group~\cite{YMWG2026}, and the other is a construction for $SU(2)$, made with Claude~\cite{AlpogeSussman2026}. We have not checked the formal proof, and we have not studied the second construction in detail. What we say about the method of the first rests on a public overview~\cite{YMOverview2026}, written by an AI model from outlines of the proof and marked as subject to revision; we use it as a description, not as a source of theorems.

We have stated $\mathrm H_{\rm UV}$ part by part, so that a reader can hold it against those works. It departs from them in three ways: one side of our torus is short, there is a holonomy around that side, and the classical action of a large-field region has to stay in the bound, which is more than ultraviolet stability needs. Nothing is asked of the renormalization group beyond the scale $\ell_*=\varrho L$, which lies below the length of the short side. And the deformation asks nothing new of this step: with the block-average holonomy of \cref{res:holonomy} it is a function of the block field at the last scale, and by the identity \eqref{eq:wilsonian} the renormalization group from $a$ to $\varrho L$ is that of pure Yang--Mills theory. One point needs care. Near large-field regions that are old and have stayed small, Ba\l aban's operation $\mathbf R$ replaces the density by another one with the same integral, but not with the same values~\cite[p.~176]{Balaban1989a}. A function of the block field, such as the deformation or an observable, then has to be carried along. (The papers leave observables for later~\cite[p.~356]{Balaban1989b}.) The deformation is bounded, by $O(\varrho^3)$ for each point of the three-dimensional block lattice, and we expect no difficulty with it.

In Ba\l aban's papers the part of the density that belongs to a large-field region is a product over the components of the region~\cite[Eq.~(2.19)]{Balaban1988b}, as in (b). The threshold is $g$ times a power of $\log(1/g)$~\cite[Eq.~(2.4)]{Balaban1988b}, which is in the range that we allow. A plaquette above it costs a factor $e^{-\frac14(\epsilon_*/g)^2}$~\cite[Eq.~(71)]{Balaban1985UV3}, smaller than every power of $g$. This factor is earned once in each cube whose side is a power of $\log(1/g)$ blocks, and not in each block, which changes the exponent in (b) by a power of the logarithm and nothing else. In the account of the method for a scalar model in~\cite{Dimock2013b} the small-field threshold is a power of the logarithm of the inverse coupling, $p_0=(-\log\lambda_0)^p$, and a large-field region costs a factor $e^{-O(1)p_0^2}$ per block. In the overview of the construction for Yang--Mills theory~\cite{YMOverview2026} the threshold is $g\,P$, with $P$ growing faster than every power of $\log(1/g)$ and more slowly than every power of $1/g$; large-field regions are kept and paid for by a lower bound on the quadratic energy, with a factor $e^{-cP^2}$ per seed of such a region; and the leading small-field action is an explicit local action built from smeared curvatures, which is not literally Wilson's. This is why (a) asks for an action comparable to Wilson's and equal to it on slowly varying fields, and why the threshold $\epsilon_*$ in (b) goes to zero with $g$ and is not a constant. Bounds uniform in the volume are reported there.

\paragraph{The short side.} What (a) assumes beyond the published analysis is one point, a torus with one short side. In four dimensions it is formulated on a torus with equal sides, and the symmetry between the directions is used to show that one coupling constant is enough~\cite[Sects.~4 and~5]{Balaban1987}. We expect no difficulty of principle here: the terms that do not wrap the circle are the same functions as on $\Z^4$, and those that do are exponentially small in $1/\varrho$.

\subsection{Where to stop the flow}\label{app:stop}

The scale $\ell_*=\varrho L$ is ours to choose, and three requirements say how. Let $x=\ell_*m_W=2\pi\varrho/N$ be the block spacing in units of the size of a monopole core. First, the holonomy must be smooth wherever the field is small, since the abelian regions and the magnetic charges are defined through it. By the non-abelian Stokes theorem the holonomies of neighboring blocks differ by at most the sum of $\|1-V_p\|$ over the $1/\varrho$ plaquettes of the strip between them, which is less than $\epsilon_*/\varrho$ in the small-field domain. This must be small compared with the spacing $2\pi/N$ of the eigenvalues, so $x\gg\epsilon_*$. (The same strip shows that the W field itself is small in an abelian region. In the gauge in which the holonomy is diagonal, the off-diagonal elements of the links are at most of order $\epsilon_*/(\delta x)$.) Second, the monopole must be a small field. The field of the BPS monopole is largest at its center, where $B^a_i=\frac{m_W^2}{3}\delta^a_i$ in the $SU(2)$ subgroup of the monopole, so its largest block plaquette has $\|1-V_p\|\simeq x^2/(3\sqrt2)$, and the monopole lies inside the small-field domain, with room for its fluctuations, when $x^2\le2\,\epsilon_*$, say. Third, the fluctuations inside a core must not compete with its classical action. We want to bound them crudely, by a power of $g$ for each block variable (\cref{sec:hypotheses}). A core holds of order $x^{-4}$ of them, and $x^{-4}\log\frac1g$ must then be small compared with $S_0$, so $x\gg\sqrt g\,(\log\frac1g)^{1/4}$. (With a collar of width $w$ it holds $(w/L)^3$ times as many. There is room for this, as long as $w/L$ grows slowly.) The third requirement contains the first, because $\epsilon_*/g$ grows more slowly than any power of $1/g$, and together
\begin{equation}\label{eq:stopscale}
\sqrt g\,\Big(\log\frac1g\Big)^{1/4}\ \ll\ \ell_*m_W\ \le\ \sqrt{2\,\epsilon_*}\,.
\end{equation}
The window is open because $\epsilon_*/g$ grows faster than $\sqrt{\log(1/g)}$, and everywhere in it $\ell_*m_W\gg\epsilon_*$. In it (a) gives the weight of a monopole, and no large-field bound is involved. It is compatible with everything else: $\varrho\to0$ as $g\to0$, so that the monopole of the block field becomes the continuum one, and the expansion parameter of the holonomy, $g^2/\varrho$, is small. The lower end of the window has two more meanings. It keeps typical fluctuations too weak to make the W bosons unstable (\cref{app:Wregion}), and it makes $g^2x^{-4}$ small, the parameter of the expansion by which they are integrated out.

\paragraph{Can the W bosons be light over a wide domain?} The third requirement counts the blocks of a core, and a core is small. But two eigenvalues of the holonomy may also stay close to each other over many lengths $L$, while every plaquette is small. What does such a domain cost? In a region (\cref{sec:hypotheses}) let $D$ be the set of points of the three-dimensional block lattice over which two eigenvalues are closer than $\delta\cdot2\pi/N$, with $\delta\le\frac12$. What costs action is the wall between $D$ and the good phase. So let $G$ be the set of points over which the holonomy is closer than $\pi/(4N)$ to the center-symmetric point, together with all points outside the region. As a rule $G$ is by far the larger set. But the box is finite, and the wrong phase may fill most of it. Then the only wall is the one around the island of the good phase that is left, and it is short. What counts is the smaller of the two sets. Let $(rL)^3$ be its volume. Then for every field in the region
\begin{equation}\label{eq:wall}
S_W\ \ge\ \frac{c}{N^2}\,\frac{r}{g^2}\,,
\end{equation}
with a constant $c>0$ that depends neither on $N$ nor on $\varrho$ nor on the size of the box.

To see this, take the eigenvalues of the holonomy over $\vx$ as a vector of $N$ angles. Let $h(\vx)$ be its distance from the center-symmetric point, reduced by $\pi/(4N)$, and set to zero where the result is negative and outside the region. Then $h$ vanishes on $G$, and so in the collar, where the holonomy is within $\epsilon_0$ of that point. On $D$ the distance is at least $\pi/(\sqrt2N)$, and $h$ is at least a fixed fraction of $2\pi/N$. When one loop is deformed into its neighbor as in Step~1 of \cref{app:latproof}, the angles move at the rate $\sum_t(X_t)_{jj}$, and $\|X_t\|\le\frac\pi2\|1-V_{i4}\|$. There are $1/\varrho$ plaquettes in the strip between the two loops. So the squares of the jumps of $h$, summed over the links of the three-dimensional lattice, are at most $\frac{\pi^2}{4\varrho}\,g^2S_W$. Let $\bar h$ be the mean of $h$ over the box. By the Sobolev inequality they are at least a constant times $\big(\sum_{\vx}|h(\vx)-\bar h|^6\big)^{1/3}$, and this constant does not depend on the size of the box. (One gets it from the inequality on $\Z^3$ with a cutoff, and from the gap of the Laplacian, which on a periodic box is at least $16$ over the square of the side.) Whatever $\bar h$ is, on all of $D$ or on all of $G$ it differs from $h$ by at least a fixed fraction of $2\pi/N$, and each of the two sets has at least $(r/\varrho)^3$ points. This is the bound. It is a bound for a field on any lattice, and the lattice spacing has dropped out. So we can use it for the field on the original lattice that attains the classical action $S_{\min}$, which part (b) of $\mathrm H_{\rm UV}$ keeps in the exponent. Where the block field is small this field is smooth, and its holonomy differs little from that of the block field (proof of \cref{res:pays}). So $S_{\min}$ obeys the same bound, with another constant, if in both sets only the points count over which no block belongs to $Z$. (The blocks of $Z$ pay for themselves.) In the continuum one can be more precise for a ball of radius $R$ in which two eigenvalues coincide: the least cost is $\frac12m_WR\,S_0$. The best field falls off like $1/|\vx|$ outside the ball, so its wall is as thick as the ball is wide, and this is why the cost grows like $r$ and not like $r^2$ (\cref{fig:rodbubble}(c,d)).

As long as $D$ is the smaller of the two sets, it holds of order $r^3\varrho^{-4}$ blocks. The crude bound charges each of them with a power of $g$, and a small fraction of the action pays for all of them as long as $r\ll r_1=(\ell_*m_W)^2\big/\big(g\sqrt{\log(1/g)}\big)$. In the window \eqref{eq:stopscale} this number is large, though it grows more slowly than any power of $1/g$.

\begin{figure}[!ht]
\centering
\begin{tikzpicture}[font=\footnotesize,
  tick/.style={line width=0.8pt},
  lab/.style={font=\small\bfseries,anchor=west,inner sep=0pt},
  fline/.style={MidnightBlue!70,line width=0.55pt},
  big/.style={fill=black!75,draw=black,line width=0.4pt},
  eig/.style={circle,fill=BrickRed!85!black,inner sep=0pt,minimum size=4.2pt},
  ring/.style={black!55,line width=0.6pt,fill=white},
]
\newcommand{\dial}[4]{%
  \draw[ring] #1 circle[radius=0.36];
  \node[eig] at ($#1+(#2:0.36)$) {}; \node[eig] at ($#1+(#3:0.36)$) {}; \node[eig] at ($#1+(#4:0.36)$) {};}
\node[lab] at (0,4.25) {(a)};
\begin{scope}
\clip (0,0) rectangle (7.2,3.9);
\draw[black!15,line width=0.3pt,step=0.3] (0,0) grid (7.2,3.9);
\foreach \angl in {12,30,50,70,90,110,130,150,168} {
  \draw[fline,domain=0.03:2.0,samples=30,smooth] plot ({3.6+1.5*cosh(\x)*cos(\angl)},{1.95+1.5*sinh(\x)*sin(\angl)});
  \draw[fline,domain=0.03:2.0,samples=30,smooth] plot ({3.6+1.5*cosh(\x)*cos(\angl)},{1.95-1.5*sinh(\x)*sin(\angl)});
  \draw[fline,-{Latex[length=1.5mm]}] ({3.6+1.5*cosh(0.62)*cos(\angl)},{1.95+1.5*sinh(0.62)*sin(\angl)})--({3.6+1.5*cosh(0.66)*cos(\angl)},{1.95+1.5*sinh(0.66)*sin(\angl)});
  \draw[fline,-{Latex[length=1.5mm]}] ({3.6+1.5*cosh(0.62)*cos(\angl)},{1.95-1.5*sinh(0.62)*sin(\angl)})--({3.6+1.5*cosh(0.66)*cos(\angl)},{1.95-1.5*sinh(0.66)*sin(\angl)});}
\draw[fline,-{Latex[length=1.5mm]}] (5.1,1.95)--(6.3,1.95); \draw[fline] (6.3,1.95)--(7.2,1.95);
\draw[fline,-{Latex[length=1.5mm]}] (2.1,1.95)--(0.9,1.95); \draw[fline] (0.9,1.95)--(0,1.95);
\foreach \i in {0,...,9} \draw[big] ({2.1+0.3*\i},1.8) rectangle ++(0.3,0.3);
\end{scope}
\draw[black!40,line width=0.4pt] (0,0) rectangle (7.2,3.9);
\draw[decorate,decoration={brace,amplitude=4pt,mirror},line width=0.6pt] (2.1,1.72)--(5.1,1.72)
   node[midway,below=4pt,fill=white,inner sep=1pt] {$\ell$};
\dial{(0.62,3.3)}{90}{210}{330}
\node[anchor=west,fill=white,inner sep=1pt,align=left] at (1.03,3.3) {outside:\\ evenly spaced};
\dial{(6.55,3.3)}{80}{100}{270}
\node[anchor=east,fill=white,inner sep=1pt,align=right] at (6.14,3.3) {on the rod:\\ two meet};
\draw[black!60,-{Latex[length=1.4mm]}] (6.55,2.92)--(5.0,2.13);
\node[fill=white,inner sep=1pt] at (1.55,0.35) {$\odot$ static along the circle};
\begin{scope}[shift={(8.3,0)}]
\node[lab] at (0,4.25) {(b)};
\draw[tick,-{Latex[length=1.8mm]}] (0.3,0.3)--(6.9,0.3) node[anchor=north east,inner sep=1pt,yshift=-3pt] {length of the rod};
\draw[tick,-{Latex[length=1.8mm]}] (0.3,0.3)--(0.3,3.95) node[anchor=west,inner sep=1pt,xshift=2pt,yshift=-4pt] {cost};
\draw[black!45,dashed,line width=0.6pt] (0.3,2.4)--(6.6,2.4) node[anchor=south east,black!70,inner sep=1pt] {$S_0$};
\draw[BrickRed!85!black,line width=1.0pt,dashed,domain=1.6:5.7,samples=60,smooth] plot (\x,{0.3+0.7*cosh(\x-0.3-3.2)});
\draw[MidnightBlue,line width=1.1pt,domain=0.6:3.6,samples=60,smooth] plot (\x,{2.45+0.12*(cosh(1.6*(\x-0.3-1.4))-1)});
\node[MidnightBlue!85!black,anchor=south west,align=left,inner sep=1pt] at (0.45,3.05) {true action};
\node[BrickRed!85!black,anchor=north,align=center] at (3.5,0.95) {counting blocks};
\end{scope}
\begin{scope}[shift={(0,-7.3)}]
\node[lab] at (0,4.25) {(c)};
\newcommand{\blob}{plot[smooth cycle,domain=0:350,samples=36] ({0.85*(1+0.12*sin(3*\x)+0.07*cos(2*\x))*cos(\x)},{0.85*(1+0.12*sin(3*\x)+0.07*cos(2*\x))*sin(\x)})}
\begin{scope}
\clip (0,0) rectangle (7.2,3.9);
\draw[black!15,line width=0.3pt,step=0.3] (0,0) grid (7.2,3.9);
\foreach \s/\c in {1.95/4,1.7/7,1.47/11,1.24/16} \fill[BrickRed!\c,shift={(3.5,1.95)},scale=\s] \blob;
\fill[BrickRed!30,shift={(3.5,1.95)}] \blob;
\draw[BrickRed!85!black,line width=0.9pt,shift={(3.5,1.95)}] \blob;
\end{scope}
\draw[black!40,line width=0.4pt] (0,0) rectangle (7.2,3.9);
\node[BrickRed!85!black,font=\small\bfseries] at (3.3,1.55) {$D$};
\draw[black!70,{Latex[length=1.4mm]}-{Latex[length=1.4mm]}] (2.6,1.95)--(1.72,1.95) node[midway,below,inner sep=2pt] {wall};
\node[font=\small\bfseries,black!70] at (0.35,0.35) {$G$};
\dial{(0.62,3.3)}{90}{210}{330}
\node[anchor=west,inner sep=1pt,align=left] at (1.03,3.3) {$G$: evenly\\ spaced};
\dial{(6.55,3.3)}{15}{45}{220}
\node[anchor=east,inner sep=1pt,align=right] at (6.14,3.3) {$D$: two\\ close};
\draw[black!60,-{Latex[length=1.4mm]}] (6.35,2.95)--(4.2,2.3);
\end{scope}
\begin{scope}[shift={(8.3,-7.3)}]
\node[lab] at (0,4.25) {(d)};
\fill[OliveGreen!14] (0.3,0.3) rectangle (2.2,3.9);
\fill[black!6] (2.2,0.3) rectangle (6.8,3.9);
\node[OliveGreen!50!black,align=center] at (1.62,3.4) {the wall\\ pays};
\node[black!60,align=center] at (4.5,3.6) {open for fixed $\kappa$};
\draw[tick,-{Latex[length=1.8mm]}] (0.3,0.3)--(6.9,0.3) node[anchor=north east,inner sep=1pt,yshift=-3pt] {size of the bubble (log scales)};
\draw[tick,-{Latex[length=1.8mm]}] (0.3,0.3)--(0.3,3.95) node[anchor=west,inner sep=1pt,xshift=2pt,yshift=-4pt] {cost};
\draw[MidnightBlue,line width=1.1pt,domain=0.35:6.6] plot (\x,{0.3+0.6+0.32*(\x-0.6)});
\draw[black!70,line width=0.9pt,dashed,domain=1.1:3.9] plot (\x,{0.3-0.42+0.96*(\x-0.6)});
\draw[BrickRed!85!black,line width=1.0pt,domain=2.7:5.6] plot (\x,{0.3-1.96+0.96*(\x-0.6)});
\node[MidnightBlue!85!black,anchor=north west] at (5.4,2.25) {wall, $\propto r$};
\node[black!75,anchor=east,align=right] at (2.72,2.3) {our bound\\ loses, $\propto r^3$};
\node[BrickRed!85!black,anchor=west,align=left] at (5.7,3.25) {interior,\\ $\propto r^3$};
\draw[tick] (2.2,0.2)--(2.2,0.4); \node[anchor=north] at (2.2,0.18) {$r_1$};
\end{scope}
\node[anchor=north west,text width=7.2cm,align=left] at (0,-0.35) {%
A rod of large-field blocks with the charge of a monopole. The charge is spread out, so its \textcolor{MidnightBlue}{field} is weak. But here two eigenvalues meet on the rod, and one block away they are $2\pi/N$ apart.};
\node[anchor=north west,text width=6.6cm,align=left] at (8.3,-0.35) {%
\textcolor{BrickRed!85!black}{Counting blocks}, a long rod looks cheaper than a monopole. \textcolor{MidnightBlue}{With its true action} it is not: the holonomy turns within one block, and that costs as much as a monopole does.};
\node[anchor=north west,text width=7.2cm,align=left] at (0,-7.65) {%
A bubble $D$ of the wrong vacuum, where two eigenvalues are close, inside the good phase $G$. Every plaquette may be small. What costs is the wall.};
\node[anchor=north west,text width=6.6cm,align=left] at (8.3,-7.65) {%
The \textcolor{MidnightBlue}{wall} costs like $r$, the \textcolor{BrickRed!85!black}{interior} like $r^3$, which helps. But our count loses like $r^3$ too, so it stops at $r_1$. The physics does not.};
\end{tikzpicture}
\caption{Can anything cheaper than a monopole spoil the gas? Two candidates (drawn, not computed; the dials show the eigenvalues of the holonomy for $N=3$). (a,b)~A rod of large-field blocks that carries a magnetic charge. It looks cheap as long as one only counts its blocks. With the true action it costs at least $S_0$, up to small corrections, like every field of its charge (\cref{res:pays}). (c,d)~A bubble of the wrong vacuum, where two eigenvalues are close and the W bosons are light, while every plaquette stays small. Its wall costs at least of order $r$, by \eqref{eq:wall}. But a bound at the scale $\ell_*$ loses a little in every block, and from $r_1$ on this is more than the wall pays. The takeaway: a magnetic charge cannot hide in a few large-field blocks, because no field of its charge costs less than a monopole. For wide bubbles see \cref{fig:inside}.}
\label{fig:rodbubble}
\end{figure}

\paragraph{And the inside of a wide bubble?} A wider domain is a bubble of the wrong vacuum, and for $\kappa>1$ its interior costs something too. At one loop and for $SU(2)$, with the holonomy at $\pm1$, this is $(\kappa-1)\frac{\pi^2}{12}$ for every volume $L^3$, which overtakes the wall when the radius is of order $L/g$, the correlation length of the light holonomy. So at one loop wide bubbles are rarer still. And where the wrong phase fills most of the box, only the interior speaks against it.

\begin{figure}[!ht]
\centering
\begin{tikzpicture}[font=\footnotesize,
  tick/.style={line width=0.8pt},
  lab/.style={font=\small\bfseries,anchor=west,inner sep=0pt},
]
\newcommand{\blob}{plot[smooth cycle,domain=0:350,samples=36] ({0.85*(1+0.12*sin(3*\x)+0.07*cos(2*\x))*cos(\x)},{0.85*(1+0.12*sin(3*\x)+0.07*cos(2*\x))*sin(\x)})}
\node[lab] at (0,3.55) {(a)};
\foreach \i/\j in {1/5,1/6,2/4,2/5,2/6,2/7,3/3,3/4,3/5,3/6,3/7,4/2,4/3,4/4,4/5,4/6,4/7,5/3,5/4,5/5,5/6,5/7,6/4,6/5,6/6,6/7,7/5,7/6} \fill[BrickRed!30] ({0.32*\i},{0.32*\j}) rectangle ++(0.32,0.32);
\draw[black!30,line width=0.35pt,step=0.32] (0,0) grid (3.2,3.2);
\draw[black!55,line width=0.6pt] (0,0) rectangle (3.2,3.2);
\draw[BrickRed!85!black,line width=0.9pt,shift={(1.45,1.70)},scale=1.1] \blob;
\draw[black!75,line width=0.9pt,-{Latex[length=2mm]}] (3.32,1.6)--(4.18,1.6) node[midway,above,inner sep=3pt] {reflect};
\begin{scope}[shift={(4.3,0)}]
\fill[BrickRed!30] (0,0) rectangle (3.2,3.2);
\draw[black!30,line width=0.35pt,step=0.32] (0,0) grid (3.2,3.2);
\draw[black!55,line width=0.6pt] (0,0) rectangle (3.2,3.2);
\end{scope}
\node[anchor=north,align=center] at (1.6,-0.1) {a bubble,\\ and its bad cells};
\node[anchor=north,align=center] at (5.9,-0.1) {every cell is bad,\\ and there is no wall};
\begin{scope}[shift={(9.05,0)}]
\node[lab] at (-0.95,3.55) {(b)};
\fill[OliveGreen!14] (4.75,0.3) rectangle (6.45,3.1);
\fill[black!7] (1.52,2.58)--(3.05,2.58)--plot[domain=3.05:4.75,samples=30] (\x,{0.80+1.78*exp(-1.6*(\x-3.05))})--(4.75,0.76)--(1.66,0.76)--cycle;
\draw[tick,-{Latex[length=1.8mm]}] (0,0.3)--(6.6,0.3);
\draw[tick,-{Latex[length=1.8mm]}] (0,0.3)--(0,3.3) node[anchor=west,inner sep=1pt,xshift=3pt,yshift=-2pt] {the mean of $P[\Omega_L]$};
\draw[black!70,line width=0.9pt,dashed] (0,2.58)--(3.05,2.58);
\draw[black!70,line width=0.9pt,dashed,domain=3.05:6.4,samples=50] plot (\x,{0.80+1.78*exp(-1.6*(\x-3.05))});
\draw[MidnightBlue,line width=1.1pt,domain=0:6.4,samples=300] plot (\x,{0.76+1.76/(1+exp(min(8,max(-8,(\x-1.55)/0.035))))});
\draw[tick] (-0.08,2.52)--(0.08,2.52); \node[anchor=east,inner sep=3pt] at (-0.05,2.52) {$P[1]$};
\draw[tick] (-0.08,0.72)--(0.08,0.72); \node[anchor=east,inner sep=3pt] at (-0.05,0.72) {$P[\Omega_0]$};
\draw[tick] (1.55,0.22)--(1.55,0.38); \node[anchor=north] at (1.55,0.2) {$1$};
\draw[tick] (2.05,0.22)--(2.05,0.38); \node[anchor=north] at (2.05,0.2) {$2$};
\draw[tick] (3.05,0.22)--(3.05,0.38); \node[anchor=north] at (3.2,0.24) {$\varrho^{-4}\log\frac1g$};
\node[anchor=north east,inner sep=1pt] at (6.6,0.16) {$\kappa$ (log scale)};
\node[MidnightBlue!85!black,anchor=east] at (1.5,1.6) {one loop};
\node[black!75] at (2.45,1.6) {open};
\node[black!75,anchor=west,align=left] at (3.35,2.45) {crude\\ count};
\node[OliveGreen!50!black,align=center] at (5.6,1.95) {bubbles\\ are rare,\\ given $\mathrm H_{\rm UV}$};
\end{scope}
\end{tikzpicture}
\caption{The inside of a wide bubble (drawn, not computed). (a)~Reflections compare a few bad cells with a box full of them. There the wall is gone, and each cell pays the price of a homogeneous phase. (b)~The price is there if the mean of $P[\Omega_L]$ is close to its least value $P[\Omega_0]$ at a smaller $\kappa$. At one loop (blue) this is so from $\kappa=1$ on. The crude count (dashed) needs a strong deformation. The takeaway: the question is about one number, and not about bubbles.}
\label{fig:inside}
\end{figure}
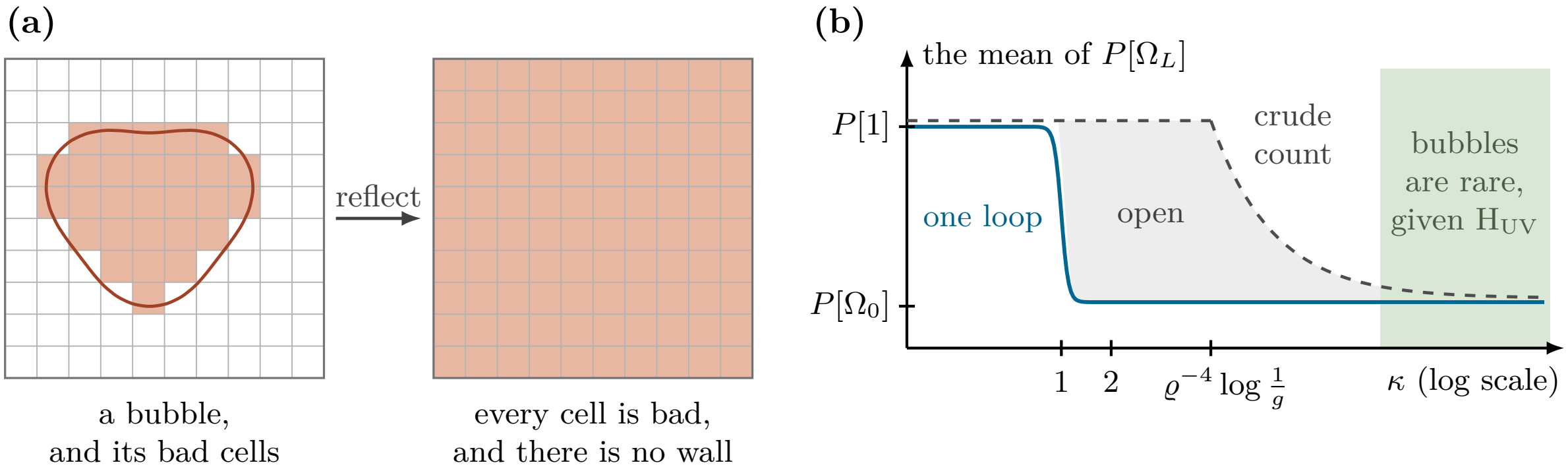

How much of this can be proved? Reflection positivity takes the bubble out of the question (\cref{fig:inside}(a)). Let $p(\kappa)$ be the mean of $P[\Omega_L]$ in the deformed theory, in a given box and with the block-average holonomy. Divide the box into $n^3$ cells of side $ML$, $n$ even, and let $\bar P_c$ be the average of $P[\Omega_L]$ over the cell $c$. Then for $0\le\kappa'<\kappa$, every number $s$ and every set $\mathcal C$ of cells,
\begin{align}
{\rm Prob}_\kappa\big[\,\bar P_c\ge s\ \text{for all}\ c\in\mathcal C\,\big]\ \le\ \exp\Big(-(\kappa-\kappa')\,\big(s-p(\kappa')\big)\,M^3\,|\mathcal C|\Big)\,,\tag{\ref*{eq:wall}$'$}\label{eq:bubble}
\end{align}
at every coupling and every lattice spacing. The proof is short. By the chessboard estimate (\cref{res:existence}(iii)) the left side is at most the probability that $\bar P_c\ge s$ in all $n^3$ cells, to the power $|\mathcal C|/n^3$. Let $\mathcal P$ be the sum of $M^3\bar P_c$ over all cells, so that $S_{\rm def}=\kappa\mathcal P$. Then this probability is $\langle\mathbf 1\,e^{-(\kappa-\kappa')\mathcal P}\rangle_{\kappa'}\big/\langle e^{-(\kappa-\kappa')\mathcal P}\rangle_{\kappa'}$, with $\mathbf 1$ for the condition $\bar P_c\ge s$ in every cell. In the numerator $\mathcal P\ge sM^3n^3$. By Jensen's inequality the denominator is at least $e^{-(\kappa-\kappa')p(\kappa')M^3n^3}$.

In words: if the holonomy is close to the center-symmetric point in the mean at some $\kappa'$, then at every larger $\kappa$ it is rarely far from this point over a whole cell. Call a cell bad if over at least half of it the holonomy is farther than $\pi/(4N)$ from the center-symmetric point. There $\bar P_c$ exceeds $P[\Omega_0]$, the least value of $P$, by at least a number that depends on $N$ only. So if $p(\kappa')$ is close enough to $P[\Omega_0]$ and $M$ is large, bad cells are rare, by a small factor for each of them. The inside of a wide bubble is made of bad cells. (Small pieces of the wrong phase pay by the count above. For thin ones one needs cells of several sizes, and we do not write it out.)

So one number decides, $p(\kappa')$, and it knows nothing of bubbles and walls (\cref{fig:inside}(b)). A simulation can measure it. At one loop it is $P[\Omega_0]$ for every $\kappa'>1$, up to fluctuations of order $g^2/\varrho$. Beyond one loop we use that $p$ does not increase with $\kappa$ (\cref{sec:plane}), and that its integral is a free energy, $\int_0^{\kappa'}\!p=F(\kappa')=-\Nbox^{-3}\log(Z_{\kappa'}/Z_0)$. So $p(\kappa')\le F(\kappa')/\kappa'$. And the crude count bounds $F$ from above: by part (a) of $\mathrm H_{\rm UV}$ and the first sentence of (b), the fields close to the flat one with the holonomy $\Omega_0$ have, without the deformation, a probability of at least a power of $g$ for each link, so $F(\kappa')\le\kappa'P[\Omega_0]+C_N\varrho^{-4}\log\frac1g$. For a strong deformation, with $\kappa\gg\varrho^{-4}\log\frac1g$, this is all we need: take $\kappa'=\frac12\kappa$. By \eqref{eq:stopscale} such a $\kappa$ can still be small against $1/g^2$, the classical scale, though not by a power of $g$. (In this paper $\kappa$ is fixed.)

For a fixed $\kappa$ the crude count is too coarse. The interior costs a number of order one for each volume $L^3$. With the circle this volume holds $\varrho^{-4}$ blocks, and a bound at the scale $\ell_*$ gives away at least a constant for each. One has to know the change of $F$ between two values of $\kappa$ above one, with an error that is small for each $L^3$. By the same reflections it is enough to study the partition functions of small tori, because the traces of a transfer matrix obey $({\rm Tr}\,\mathcal T^{2m}/{\rm Tr}\,\mathcal T^m)^{n/m}\le{\rm Tr}\,\mathcal T^n\le({\rm Tr}\,\mathcal T^m)^{n/m}$ for even $m$ and $n$ with $m\le n$. Sides of length $L\log\frac1g$ will do. There the coupling is weak on every scale, and what is left is one loop, to the same accuracy. We do not take this step here.

And if a wide bubble carries a magnetic charge? For the gap it only has to be rare, like any other bubble. For the bounds from above it must not be more frequent than a monopole. For a charge of order one, and with $p(\kappa')$ close to $P[\Omega_0]$, its interior alone sees to this from $r$ of order $g^{-2/3}$ on, and the count above works up to $r_1$. For a strong deformation the two ranges overlap. For a fixed $\kappa$ they do not, and what lies in between is a part of $\mathrm H_{\rm G}$.

\subsection{Why a large-field bound must remember the classical action}\label{app:rod}

The first sentence of part (b) of $\mathrm H_{\rm UV}$ counts blocks. Alone it is not enough for a magnetic charge that hides in a large-field region. Take a rod of large-field blocks, one block thick and of length $\ell$, static along the circle, with the Coulomb field of a monopole outside it. The charge is spread along the rod, so this field is weak. If each block pays only the constant of that sentence, which we set to $\epsilon_*^2/g^2$, the rod and its Coulomb tail cost, up to a logarithm,
\begin{equation}\label{eq:rod}
\frac{4\pi L}{g^2\,\ell}+\frac{\epsilon_*^2}{g^2}\,\frac{\ell}{\varrho^2L}\ \ge\ \frac{4\sqrt\pi\,\epsilon_*}{g^2\,\varrho}\ =\ \frac{\epsilon_*}{\sqrt\pi\,x}\,S_0\,,
\end{equation}
with equality for a rod that is $2\sqrt\pi/\epsilon_*$ blocks long. In the window \eqref{eq:stopscale} this is far less than $S_0$ (\cref{fig:rodbubble}(a,b)). What the count has forgotten is the classical action. Outside the rod the eigenvalues of the holonomy are $2\pi/N$ apart. On the rod two of them meet, unless the field is rougher still. So the holonomy changes by that much from one block to the next, the plaquettes with one side along the circle deviate from the identity by about $x$, and each costs about $x^2/g^2$, where the count records only $\epsilon_*^2/g^2$. So the action of the same rod is larger than \eqref{eq:rod} by a factor of about $(x/\epsilon_*)^2$, and far more than $S_0$. (If the eigenvalues stay apart on the rod too, the field there is abelian, and the charge of every cube is an integer. So the charge cannot spread along the rod. It sits in a single cube, as in compact QED$_3$, and its flux leaves through plaquettes that are far from the identity, at a cost of order $S_0/x$.) A shorter rod costs less. But with the true action even the cheapest one costs of order $S_0$, and it is about as long as the core of a monopole: it is nothing but a crude monopole. \Cref{res:latbound} makes this sharp, whatever the field does in the rod. Up to small corrections, no field of its charge costs less than the smooth one. This is why the classical action stands in (b). With it, nothing is left to assume about the action of a magnetic charge.

\begin{applemma}{(A magnetic charge pays for itself) \tagbox{OliveGreen}{proved, given the inputs stated}}\label{res:pays}
Assume parts (a) and (b) of $\mathrm H_{\rm UV}$, at a stopping scale in the window \eqref{eq:stopscale}, and let $Y$ be a region of magnetic charge $q$ with its collar (\cref{sec:hypotheses}). In every term of the density the factor $e^{-S_*}$ of the small-field part of $Y$, times the factor that $Z$ carries in $Y$, is at most
\begin{equation}
\exp\big(-c_{\rm s}\,(1-o(1))\,n_{\min}(q)\,S_0\big)
\end{equation}
with the constant $c_{\rm s}$ of (b). The $o(1)$ vanishes when $\Lambda L\to0$, $\epsilon_0\to0$ and $w/L\to\infty$.
\end{applemma}

\noindent\emph{Proof.} \emph{The field behind the block field.} Let $\tilde U$ be a field that attains $S_{\min}[V;Y]$, or comes as close to it as we like. It lives on a lattice with $L/a$ sites around the circle. In the collar it is smooth, and there the $L/a$ plaquettes of a strip between two neighboring Polyakov loops add up to at most order $d\,a/\ell_*$, where $d=\epsilon_*/\varrho$. On a smooth field the averages do little: by (b) a link of $V$ differs from the transport of $\tilde U$ along this link by at most order $\epsilon_*$. So over the same point the Polyakov loops of the two fields differ by at most order $d$. This is small in the window, because $\ell_*m_W\gg\epsilon_*$ there (\cref{app:stop}). In the collar the eigenvalues of both are therefore close to the center-symmetric ones. (Those of $\tilde U$ also over the points in between: from one point of the block lattice to the next its Polyakov loop, carried along the way, changes by at most order $d$.)

\emph{Both have the same charge.} The charge of $Y$ is the degree of the eigenlines of the holonomy of $V$ (\cref{res:place}). Why is it that of $\tilde U$? That the two holonomies are close at every point is not enough, because a degree compares neighboring points. Write the links of each field in the eigenframes of its own holonomy, and at the points of the block lattice turn the two frames onto each other, which takes a rotation of order $d$. On a link of the block lattice the off-diagonal elements are at most of order $d$, for $V$ and for the transport of $\tilde U$, and on a link of the original lattice, for $\tilde U$, they are at most of order $d\,a/\ell_*$. A path that leaves an eigenline has to come back to it, so along a block link the phase of the transport differs from the sum of the $\ell_*/a$ phases of its links by at most order $d^2$. All in all, the phase of $V$ on a block link $e$ and the sum of the phases of $\tilde U$ along it differ by a number $\beta_e$ of order $d$, up to a multiple of $2\pi$. Now take a plaquette of the block lattice. The angle of $V$ on it, minus the sum of the angles of $\tilde U$ on the plaquettes of the original lattice that tile it, is the sum of the $\beta_e$ around its boundary. (Not only up to a multiple of $2\pi$, because all these numbers are small. The $(\ell_*/a)^2$ angles of $\tilde U$ on the plaquette add up to at most order $\epsilon_*+d^2$.) On a closed surface every link occurs twice, with opposite signs, and the $\beta_e$ cancel. So the two fields have the same flux through it, and the same degree $q$.

\emph{The bound.} \Cref{res:latbound} holds for every number of sites around the circle, with the same constants, and it asks nothing of the field inside the collar. In the collar the holonomy of $\tilde U$ is within $\epsilon_0+O(d)$ of the center-symmetric point. Applied to $\tilde U$ it gives $S_{\min}[V;Y]\ge(1-o(1))\,n_{\min}(q)\,S_0$, and (b) does the rest.\qedbox

\medskip
\noindent So the classical problem, which field of a given charge has the least action, is solved by \cref{res:magbound,res:latbound}, sector by sector, and there is no renormalization group in it. The rest is a statement about fluctuations, for all fields alike. It matters here that $\tilde U$ is a field on the original lattice, with Wilson's action. There is no formula for the action of the block field where that field is rough, and we do not need one.

How far is (b) from what has been proved? In three dimensions Ba\l aban's bounds have this form. The density of the block field is bounded from above and from below, and in both bounds the classical action of the background stands in the exponent, with constant one~\cite[Thm.~2, Eqs.~(41) and~(47)]{Balaban1985UV3}.\footnote{The proof in~\cite{Balaban1985UV3} is given in outline. The four-dimensional papers work the scheme out.} The background is one field on the original lattice, the field of least action for the averages that are held fixed. The bound from below is for small fields, and a smooth monopole is one. The bound from above is for all fields. Each step loses a factor of at most $e^{O(\log(1/g))}$ per block of a large-field region, and the action of the region stays in the exponent all the same. Only at the very end is this action traded for a small factor per large plaquette, which is all that stability needs. In four dimensions the density is written in the same way, with the action of one background field in the exponent and a coupling that stops running where the field has become large~\cite[Eqs.~(2.18), (2.23) and~(2.24)]{Balaban1988b}, and the small factors are obtained in the same way~\cite[pp.~379--383]{Balaban1989b}. What we have not found there is a bound that keeps the action. But all this points to a proof of (b) in its sharp form: keep the classical action until the end, and let a small fraction of it pay for the losses. The fraction can go to zero with $g$ when $\epsilon_*/g$ is a high enough power of $\log(1/g)$, as it is in these papers. We have not carried this out. It needs the four-dimensional bounds on a torus with one short side, and some care with the operation $\mathbf R$ (\cref{app:weights}). Where it has been applied, the rough field is gone from the exponent, and a smooth one has taken its place. This is one of the fields with the given averages, so its action is at least $S_{\min}$ as well.

\subsection{From fields to a gas: what needs no hypothesis}\label{app:gas}

The hypothesis $\mathrm H_{\rm G}$ says how often a magnetic charge occurs. To ask this, one has to know that every field has its regions, and every region its charge. This needs no hypothesis, it is bookkeeping. (Part (c) of the lemma belongs to the picture of the gas in \cref{sec:hypotheses}. It finds a place in the cells for every charge.) And in one case a count gives the answer, from below: for the smallest gas there is, a monopole and an antimonopole in an otherwise empty box.

\begin{applemma}{(Every field has its place, and every region its charge) \PROVED}\label{res:place}
Let $V$ be a block field and $Z$ a union of blocks such that $\|1-V_p\|<\epsilon_*$ for every plaquette outside $Z$, at a stopping scale in the window \eqref{eq:stopscale}, with $g$ and $\epsilon_0$ small enough.

\smallskip\noindent(a) The pair $(V,Z)$ determines its regions (\cref{sec:hypotheses}); there may be none. Let $\mathbf 1_{\mathcal Y}(V,Z)$ be one if $\mathcal Y$ is the family of these regions, and zero if it is not. With the density of \cref{res:HUV} written as $\sum_Z\rho_Z(V)$, every function $O$ of the block field obeys
\begin{equation}\label{eq:exactgas}
\int\!dV\,\sum_Z\rho_Z(V)\,e^{-S_{\rm def}[V]}\,O(V)\ =\ \sum_{\mathcal Y}\,\sum_Z\int\!dV\;\mathbf 1_{\mathcal Y}(V,Z)\,\rho_Z(V)\,e^{-S_{\rm def}[V]}\,O(V)\,.
\end{equation}

\smallskip\noindent(b) Every region that does not fill the torus has a magnetic charge $q\in\Qv$. Its components $q_j$ are the degrees of the $N$ eigenlines of the holonomy on the boundary of the region, that is, the flux of each eigenline divided by $2\pi$. The charge is the same over each of the $1/\varrho$ sites of the circle. The charges of all regions add up to zero. A region has no charge if no block of $Z$ lies over it and all gaps of the holonomy in it are at least $\delta\cdot2\pi/N$, with $\delta$ held fixed as $g\to0$.

\smallskip\noindent(c) Divide the torus into cells of side $b$, and let $P$ be a set of cells that does not reach around the torus, and whose boundary meets no region. Let $F_f\in\t$ be the flux of the abelian field through a face $f$ of this boundary, averaged over the circle. Then there are fluxes $F_f\in\t$ also for the inner faces of $P$, with $|F_f|\le C_N$, such that the flux out of every cell $c$ of $P$ is $2\pi\rho_c$ with a charge $\rho_c\in\Qv$. These charges add up to the total charge of the regions in $P$, and $|\rho_c|\le C_N\,(b/\ell_*)^2$ in every cell. In the Maxwell theory \eqref{eq:maxwell} the inner faces carry an action of at most $C_N\,|P|/K_b$.
\end{applemma}

\noindent\emph{Proof.} (a) Three tests mark the points of the three-dimensional block lattice from which the regions are made: does a block of $Z$ lie over the point, is the holonomy over it farther than $\epsilon_0$ from the center-symmetric point, and does it lie in a cube of side $L$ with a large action? The rest, to join what is close and to add a collar, is geometry. So the regions are determined, $\sum_{\mathcal Y}\mathbf 1_{\mathcal Y}=1$, and this is \eqref{eq:exactgas}.

(b) In the collar all plaquettes are small, and the holonomy is within $\epsilon_0$ of the center-symmetric point. So its eigenvalues are well apart, and each of them has a label $j=1,\dots,N$ that is the same everywhere. Write the links in the eigenframes of the holonomies at their two ends. Their off-diagonal elements are at most of order $\epsilon_*/x$, with $x=\ell_*m_W$ (\cref{app:stop}). The phases of the diagonal elements are an abelian field. Its angle $\theta^j_p\in(-\pi,\pi]$ on a plaquette obeys
\begin{equation}
|\theta^j_p|\ \le\ C\,\Big(\epsilon_*+\frac{\epsilon_*^2}{x^2}\Big)\,,
\end{equation}
because a path around the plaquette that leaves the eigenvector $j$ has to come back to it, and this takes two off-diagonal elements. In the window the right-hand side is small, because $x\gg\epsilon_*$ there. The angles on the six faces of a cube add up to a multiple of $2\pi$, and so to zero. This holds for cubes over one site of the circle, and also for cubes with one side along the circle. Hence the flux $\sum_p\theta^j_p$ through a closed surface in the collar is a multiple of $2\pi$, say $2\pi q_j$, and it does not change when the surface is moved in the collar or along the circle. The product over $j$ of the diagonal elements of a link is close to its determinant, which is one. So the angles $\sum_j\theta^j_p$ are the curl of a small field on the links, their flux through a closed surface is zero, and $\sum_jq_j=0$. This says that $q\in\Qv$. Outside the regions no cube has a flux, and the torus has no boundary, so the charges of all regions add up to zero. Under the last condition of (b) the same holds inside the region, with off-diagonal elements of order $\epsilon_*/(\delta x)$. Then no cube in it has a flux either, and its charge is zero.

(c) On the boundary of $P$ the angles $\theta^j_p$ of (b) are defined. Let $F_f$ be their sum over the plaquettes of the face $f$, averaged over the circle, with the mean over $j$ taken out. No region crosses the boundary. So by (b) the flux out of $P$ is $2\pi q$, where $q\in\Qv$ is the total charge of the regions in $P$. We may assume that the cells of $P$ hang together through faces, for otherwise we take its parts one by one. Choose a tree that joins them through inner faces, and one cell as its root. Put no flux on the inner faces outside the tree, and go through the tree from its ends to the root. At every cell but the root one face is left, the one toward the root. Its flux can be chosen in a fixed bounded set, a fundamental cell of the lattice $2\pi\Qv$ in $\t$, such that the flux out of the cell lies in $2\pi\Qv$. At the root nothing is left to choose, and nothing has to be chosen: the fluxes out of all cells add up to the flux out of $P$, which is $2\pi q$, so that the last one lies in $2\pi\Qv$ too. A face has $(b/\ell_*)^2$ plaquettes, and this bounds the charges. And $P$ has at most $3\,|P|$ inner faces, each with the action $|F_f|^2/(8\pi^2K_b)$.\qedbox

\medskip
\noindent So the sum over charged regions is exact, before anything is integrated out. And part (c) says where in the gas the charges of a wide region sit: in the cells where its flux comes out. With these charges the Maxwell field of the gas agrees with the true field on the boundary of $P$, and it costs next to nothing inside, because $K_b$ is large. The lemma does not say how often a charge occurs, and this is the hypothesis $\mathrm H_{\rm G}$. Nor does it say what the terms of the sum look like when the field between the regions is integrated. For this we have only the picture \eqref{eq:gasform}, and we do not assume it. What a count can give is the weight of a single pair of charges, from below.

\begin{applemma}{(A monopole and an antimonopole, from below) \tagbox{OliveGreen}{proved, given the inputs stated}}\label{res:pair}
Assume parts (a) and (c) of $\mathrm H_{\rm UV}$ and the first sentence of part (b), at a stopping scale in the window \eqref{eq:stopscale}. Let $\epsilon_0$ be constant, or let it go to zero more slowly than some power of $g$. On a torus with long sides $\Nbox L$ let $\mathcal I_{+-}$ be the integral of the density, deformation included, over the block fields that have, with $Z=\emptyset$, exactly two regions, one of charge $\alpha_j$ and one of charge $-\alpha_j$. Let $\mathcal I_0$ be its integral over all fields and all $Z$ without charged regions. If $\Nbox\to\infty$ slowly enough as $\Lambda L\to0$, but fast enough that the two regions with their collars stay small against the box, $\epsilon_0^{-1}+w/L\ll\Nbox$, then
\begin{equation}\label{eq:pairbound}
\mathcal I_{+-}\ \ge\ e^{-2S_0(1+o(1))}\;\mathcal I_0\,.
\end{equation}
\end{applemma}

\noindent\emph{Proof.} \emph{A smooth field.} By the symmetry $\Zzero$ all $\alpha_j$ are alike, and we may take one that belongs to an $SU(2)$ subgroup. Choose two points at a distance of about $\frac12\Nbox L$, and on the rest of the torus a unit vector field $n(\vx)$ in the Lie algebra of this subgroup that winds once around the first point, once in the opposite sense around the second, and is constant near the faces of the box. It exists, because the two degrees add up to zero. With the holonomy along $n$ and with $A_i=\partial_in\times n$ the covariant derivative of $n$ is zero. So this is an abelian field, and a unit of magnetic flux leaves the first point and enters the second. Near the two points put a BPS monopole and its mirror image in its place. What has to be joined are Coulomb tails at a distance of the order of the box, so the action is $2S_0\,(1+O(1/\Nbox))$.

\emph{Its block field.} Put the field on the block lattice by parallel transport along the links. As $\ell_*m_W\to0$ its Wilson action tends to that of the continuum. Its largest plaquettes are those at the two centers, with $\|1-V_p\|=(\ell_*m_W)^2/(3\sqrt2)$ up to a factor that tends to one, and this is less than $\frac12\epsilon_*$. So by part (a) of $\mathrm H_{\rm UV}$ the term with $Z=\emptyset$ is present, and up to the common normalization its density is $e^{-2S_0(1+o(1))}$ (with \eqref{eq:Erel} for the corrections).

\emph{Its neighbors.} Let every link move by less than $g^h$, with a large fixed power $h$. All that was said remains true. (The holonomies move by at most of order $g^h/\varrho$, far less than $\epsilon_0$.) Each of these fields has exactly two regions, with the charges $\alpha_j$ and $-\alpha_j$. For the holonomy is farther than $\epsilon_0$ from the center-symmetric point, and the action in a cube of side $L$ is large, only near the two centers, within distances that are small against the box, and the collars are thin. And near each center there are such points, because two eigenvalues meet there. The charges are read off from the collars (\cref{res:place}), where all these fields have the same degree. The torus has $4\,\Nbox^3\varrho^{-4}$ links. The ball in which a link moves has a Haar measure of at least a constant times $g^{(N^2-1)h}$, and the deformation is at most $C\,\Nbox^3$. Hence
\begin{equation}
\mathcal I_{+-}\ \ge\ \exp\Big[-2S_0\,(1+o(1))-C\,\Nbox^3\varrho^{-4}\log\frac1g\Big]\,.
\end{equation}

\emph{The vacuum.} By part (a) and the first sentence of part (b) no term of the density is larger than $e^{\Nbox^3\varrho^{-4}}$, in the same normalization. There are at most $2^{\Nbox^3\varrho^{-4}}$ sets $Z$, the Haar measure has total mass one, and $S_{\rm def}\ge0$. So $\mathcal I_0\le e^{2\Nbox^3\varrho^{-4}}$. In the window $\varrho^{-4}\log(1/g)$ is small compared with $S_0$. This leaves room for $\Nbox\to\infty$, also when $w/L$ grows slowly, and \eqref{eq:pairbound} follows.\qedbox

\medskip
\noindent A torus holds no single charge, so a pair is the least that one can ask about. The count works because the box can be small: it only has to be large against the core. In a large box it would lose a power of $g$ for every link, and there one needs more than a count.

Does the pair tell what a single monopole weighs? One is tempted to take the square root of \eqref{eq:pairbound}. But the box of the lemma is smaller than one cell of side $b$, and what the gas \eqref{eq:gasform} sees there is a small neutral object, and not two charges. Nor does the weight of a close pair say whether its charges are free. A gas of tight dipoles has pairs too, and it does not screen. One has to ask how often a charge is alone in a cell of side $b$, with all others so far away that only the weak Coulomb force is left between them. That this happens with a probability of at least $e^{-S_0(1+o(1))}$ is the second half of $\mathrm H_{\rm G}$.

\subsection{The sectors}\label{app:sectors}

The two charges of \eqref{eq:sectors} are the same information as the vector $m\in\Z^N$. The magnetic charge alone fixes $m$ up to a common shift, and hence $Q$ modulo one; what $Q$ adds is an integer. \Cref{tab:sectors} lists the first sectors. The column over $m$ begins at the action $S_0\sum_j|m_j|$ (\cref{res:magbound}(ii)), and it goes on in steps of two, since at fixed $m$ one can only add pairs $[M_i\bar M_i]$.

\begin{table}[!ht]
\centering\small
\begin{tabular}{@{}lcccc@{}}
\toprule
Event & $q$ & $Q$ & action & \shortstack{mixes with\\perturbation theory?}\\
\midrule
perturbative vacuum & $0$ & $0$ & $0$ & \\
neutral bion $[M_i\bar M_i]$ & $0$ & $0$ & $2S_0$ & yes\\
monopole $M_i$ & $\alpha_i$ & $\frac1N$ & $S_0$ & no\\
magnetic bion $[M_i\bar M_j]$, $i\ne j$ & $\alpha_i-\alpha_j$ & $0$ & $2S_0$ & no\\
instanton $[M_1M_2\cdots M_N]$ & $0$ & $1$ & $NS_0$ & no\\
\bottomrule
\end{tabular}
\caption{The first sectors at the center-symmetric holonomy, and the action of each event. For the charged sectors it is also the least action of a real field with these charges (\cref{res:magbound}). The takeaway: it takes both charges to tell perturbation theory from the charged sectors, and the neutral bions stay with it.}
\label{tab:sectors}
\end{table}

For the gap at $\theta=0$ the magnetic charge is enough, since all events of one $q$ enter with the same sign. At $\theta\ne0$ they interfere. The charge $\alpha_1$ of $SU(2)$, for example, belongs to $M_1$ and to $\bar M_2$, with $Q=\frac12$ and $Q=-\frac12$, and at $\theta=\pi$ the two cancel~\cite{Unsal2012}.

\paragraph{The topological charge of a rough field.} The topological charge is a property of the whole field, and for Wilson's link variables there is an obstruction: the space of all link fields is connected, so an integer assigned to every field has to jump somewhere~\cite{Chen2025}. L\"uscher's charge~\cite{Luscher1982} avoids the jumps by leaving out the rough fields. The categorical construction of~\cite{Chen2025,ZhangChen2025} enlarges the lattice theory instead: besides the links there are variables on plaquettes, cubes and hypercubes, with weights of their own, which sample the ways in which a rough field can be filled in. In this theory $Q$ has a local density, its sum over a closed lattice is an integer for every configuration, and L\"uscher's charge appears as the saddle-point approximation. For us it matters what this gives: a definition of $Q$ for every field, and not a bound on what a unit of $Q$ costs. How the new variables would enter Ba\l aban's analysis is named in~\cite{ZhangChen2025} as a long-term problem.

\subsection{The status of each statement}\label{app:status}

\Cref{tab:status} collects the status. \Cref{res:Wgap,res:Wprop,res:latbound} are the parts of the reduction that do not need the renormalization group: they hold configuration by configuration, with constants that do not depend on the number of sites around the circle.

\begingroup
\setlength{\LTcapwidth}{\textwidth}
\begin{longtable}{>{\small\raggedright\arraybackslash}p{0.52\textwidth}>{\small\raggedright\arraybackslash}p{0.41\textwidth}}
\caption{The status of each statement, from the fine lattice to the gap and the string tension. The takeaway: what frames the problem is proved, and so are the area law of the exact gas and, on cells that hold many monopoles, its screening. What is open is the reduction from four dimensions, and the screening in the four-dimensional theory, where the gas comes on small cells and with weights that are known only between two bounds.}\label{tab:status}\\
\toprule
\textbf{Statement} & \textbf{Status}\\
\midrule
\endfirsthead
\toprule
\textbf{Statement} & \textbf{Status}\\
\midrule
\endhead
\bottomrule
\endfoot
\bottomrule
\endlastfoot
Positive measure for every $\kappa\ge0$; reflection positivity between blocks for a block-local holonomy (\cref{res:measure}) & proved\\
On $\Z^4$ nothing is left of the deformation, for every $N$ and every $\kappa$ (\cref{res:nothingleft}) & proved for averages over the translations, at every lattice spacing at which Wilson's theory on $\Z^4$ has a single translation-invariant state\\
Static adjoint defects: on $\Z^4$ nothing is left of them, and integrated out they are the deformation, for every gauge field (\cref{res:defects-decouple,res:defects-deform}) & proved\\
Bounds, chessboard estimates and limits along subsequences carry over from Wilson's theory (\cref{res:existence}) & proved; elementary\\
Loop equations at $N=\infty$ are those of Yang--Mills theory on $\Z^4$, after~\cite{UY2008} (\cref{res:loopeq}) & proved, given factorization and an unbroken $\Zzero$\\
The weighted mean square of the Polyakov loops, $\langle\sum_{\vx}P[\Omega_L(\vx)]\rangle$, does not increase with $\kappa$, at every $N$ (\cref{sec:plane}) & proved; elementary\\
One-loop potential in closed form, positivity in every box (\cref{res:closed,res:positivity}) & proved\\
Continuum limit of the one-loop potential at fixed $L$: uniform bounds in infinite volume (\cref{res:continuum}), and the change in a box, \eqref{eq:Vbox} & proved\\
One-loop center stability for every $\kappa>1$ and every $N$, uniformly as $a\to0$ (\cref{res:window}) & proved\\
Gaussian spectrum; abelianization at $NL$ (\cref{res:gaussian}) & proved\\
Equal fugacities of the $N$ affine monopoles (\cref{res:affine}) & proved\\
Lattice monopole action $S_0F(m_Wa)\to S_0$ (\cref{res:Slat}) & proved for the discretized solution; minimizer numerical; that no field of this charge costs less than $S_0$, up to corrections that vanish as $a\to0$, is \cref{res:latbound}\\
Adjoint asymmetry vanishes on every affine monopole; 't~Hooft relation (\cref{res:telescoping}) & proved\\
Fugacity $\propto\Lambda^{11/3}$ on every affine monopole; screening factor $e^{-\delta S}$ from the mass of the holonomy (\cref{res:fugacity}) & power proved at one loop; $\delta S$ at leading order; outlined that $\mathcal K_N$ is finite and that no mode is negative, which gives $y>0$\\
Photon coupling across the W thresholds (\cref{res:running}) & one-loop computation\\
Abelian theory at the matching scale to all orders in perturbation theory (\cref{res:allorders}) & outlined; checked at one loop\\
The photon couplings freeze below $m_W$ at every order (\cref{res:freeze}) & proved, given \cref{res:allorders}\\
Effective model is a positive Coulomb gas and affine Toda; Wilson loop as Dirac sheet (\cref{res:dual}) & proved, in a finite box\\
Debye masses, string tensions, matching to $\Lambda$ (\cref{res:matching}) & leading-order computation\\
Screening and confinement in compact QED$_3$, and screening in Coulomb gases with scalar charges (\cref{res:GM}) & published theorems~\cite{Brydges1978,BrydgesFederbush1980,GM1982}\\
Affine Debye screening: mass matrix, neutral corrections, $N=2$ is the scalar gas (\cref{res:debyesteps}) & proved\\
Neutral corrections from the cell to the Debye length, with the monopoles present (\cref{res:neutral}) & proved, for corrections that are analytic in the field strength and small against $1/S_0$, as (N1) and (N2) of \cref{app:neutral} say\\
Area law of the exact gas ($R=0$, cube weights \eqref{eq:cubegen}), every $N$, with the sharp constant; its limit of infinite volume (\cref{res:arealaw,res:monotone}) & proved\\
The universal term $-\pi/(24R)$ in the potential of two static charges in the exact gas (\cref{app:vector}) & expected; not proved\\
Decay of correlations in the exact gas, every $N$, at the rate of the Debye mass; $N-1$ free dual photons at the scale of the Debye length (\cref{res:decay}) & proved, for cells at the upper end of the window \eqref{eq:window}, which hold many monopoles. For $N=2$ the decay, without the rate, is a published theorem for all cells of the window, in boxes with grounded walls~\cite{Brydges1978}\\
Few charges screen slowly: the gap and the string tension of every dilute gas are bounded from above by the density of its free charges, for every $N$, on cells of any size and with unknown weights; what is neutral as a whole only changes the stiffness (\cref{res:slow}) & proved, for the gas without neutral terms\\
What the expansion has to know about vector charges: minima, potential, covariance, walls, Dirac sheet (\cref{res:vector}) & proved\\
Affine Debye screening with small neutral terms (\cref{res:affineDebye}) & outlined; without them proved, on cells of our choice\\
The magnetic charges of the four-dimensional theory screen: correlations decay and loops obey an area law, at the rates of Debye's formula, up to constants and from both sides (\cref{res:HD}) & hypothesis $\mathrm H_{\rm D}$, every $N$, in two halves. From below it is the screening itself. From above it says that the neutral terms do not hide the photon, and that they do not confine a loop by themselves\\
W bosons heavy in abelian regions, uniformly in $a$ (\cref{res:Wgap}) & proved\\
W bosons stable, and their propagator decays, where the action within a distance $L$ is small compared with $1/g^2$ (\cref{res:Wprop}) & proved, for abelian backgrounds\\
A magnetic charge costs at least as much as the monopoles of which it is made, every $N$ and every charge, in the continuum (\cref{res:magbound}) & proved; sharp\\
The same on the lattice, for every field inside the region (\cref{res:latbound}) & proved (\cref{app:latbound}), up to corrections that are small on a fine lattice and for a wide collar\\
A region with magnetic charge pays for itself, however rough the field in it (\cref{res:pays}) & proved, given parts (a) and (b) of $\mathrm H_{\rm UV}$\\
Main theorem for $SU(2)$, a conditional theorem, in every limit point; the gap needs $\mathrm H_{\rm G}$ and $\mathrm H_{\rm D}$ only from below (\cref{res:su2main}) & proved, given $\mathrm H_{\rm UV}$ (part (b) in its sharp form only for the exact powers of $\Lambda L$ from above), $\mathrm H_{\rm W}$, $\mathrm H_{\rm G}$ and $\mathrm H_{\rm D}$\\
The same for every $N$, with the prefactor of the gap and a unique limit (\cref{res:target}) & conjecture; without these two, the argument for $SU(2)$ gives it from the same four hypotheses, stated for this $N$ (\cref{sec:su2})\\
Center stability beyond one loop, every $N$: one state of the light holonomy, center symmetric, with a short memory (\cref{res:HC,res:onestate,res:wayback}) & proved, for the action \eqref{eq:Ftheta} with tails; that the W bosons leave an action of this form, where they are heavy, is part of $\mathrm H_{\rm W}$\\
An island of the light holonomy is not a saddle point, and smoothing removes it (\cref{res:nosaddle}) & proved, for the leading action\\
How many magnetic charges there are: a charge is at most as frequent as its most probable field allows, and a single monopole at least, to leading order in the exponent; the gap needs only the second of these (\cref{res:HG}) & hypothesis $\mathrm H_{\rm G}$. For one region in a given field the exponent is a count (\cref{sec:hypotheses}). For all of them it takes a cluster expansion around cores, not carried out here, and a bound on wide domains with light W bosons (next line)\\
Whole cells of the wrong vacuum are exponentially rare at $\kappa$ if the holonomy is close to the center-symmetric point in the mean at some smaller $\kappa$ (\cref{app:stop}) & proved. For a strong deformation the condition follows from part (a) and the first sentence of (b) of $\mathrm H_{\rm UV}$; for a fixed $\kappa$ it is open\\
Every block field has definite regions, every region a definite magnetic charge, and every charge a place in the cells of the gas (\cref{res:place}) & proved\\
A monopole and an antimonopole in an otherwise empty box, from below (\cref{res:pair}) & proved, given parts (a) and (c) of $\mathrm H_{\rm UV}$ and that no large field is favored, the first sentence of (b)\\
W bosons integrated out between $\varrho L$ and $NL$ (\cref{res:HW}) & hypothesis $\mathrm H_{\rm W}$; an expansion of a standard kind, not carried out here\\
Ultraviolet step from $a$ to $\varrho L$ (\cref{res:HUV}) & hypothesis $\mathrm H_{\rm UV}$; it is of the kind that Ba\l aban's program~\cite{Balaban1989b} and the constructions built on it~\cite{OpenAIYM2026,AlpogeSussman2026} address, for pure Yang--Mills theory, but it is needed on a torus with one short side and with the classical action kept in (b) (list at the end of \cref{sec:su2})\\
On a thermal circle the average of the adjoint character of the holonomy is never negative, for the Polyakov loop and for the loop smoothed in the long directions (\cref{sec:conclusions}) & proved; elementary\\
No phase transition in $L$ for $\kappa>\kappa_*(N)$ (\cref{res:continuity}); not needed at small $L$ & conjecture\\
\end{longtable}
\endgroup

\section{Conventions and normalizations}\label{app:conventions}

\inwords{Here are the conventions for the fields, the charges and the strong scale, in one place. Nothing is proved.}

Gauge fields are Hermitian, $D_\mu=\partial_\mu-iA_\mu$, $F_{\mu\nu}=\partial_\mu A_\nu-\partial_\nu A_\mu-i[A_\mu,A_\nu]$, and the action is the manifest sum of squares $S=\frac{1}{2g^2}\int\tr F_{\mu\nu}F_{\mu\nu}$, which the Wilson action $\frac{2}{g^2}\sum_p{\rm Re}\tr(1-U_p)$ reproduces. The Cartan subalgebra is the space of traceless diagonal matrices, identified with $\t=\{v\in\R^N:\sum_jv_j=0\}$ with the Euclidean product, so that $\tr(H_vH_w)=v\cdot w$ and the roots $e_j-e_{j'}$ have length$^2$ $2$. The affine simple roots are $\alpha_j=e_j-e_{j+1}$, $j=1,\dots,N$, indices mod $N$. For $SU(N)$ roots and coroots coincide, and $\Qv$ is the root lattice; $\Lw$ is the weight lattice. On $\R^3\times S^1_L$ the Cartan part of the action is $\frac{L}{g^2}\int|B|^2$ with $B\in\t$, magnetic charges $q\in\Qv$ have flux $\oint B\cdot dS=2\pi q$, and dualizing $B$ gives $K|\nabla\sigma|^2$ with $K=g^2/(16\pi^2L)$. A monopole of charge $q$ couples as $e^{iq\cdot\sigma}$. The lattice Coulomb potential is $v=(-\Delta)^{-1}$ on $\Z^3$, with $v(0)=0.252731\ldots$. The strong scale is defined by $8\pi^2/(g^2(\mu)N)=(b_0/N)\log(\mu/\Lambda)$ at one loop, the leading term of \eqref{eq:bare}. The numerical scripts are in the ancillary files of the arXiv version.

\section{\texorpdfstring{How fast does the gas forget? Debye screening for every $N$}{How fast does the gas forget? Debye screening for every N}}\label{app:decay}

\inwords{Put an extra charge into a plasma. A cloud of opposite charge gathers around it, and a few Debye lengths away nobody knows that it is there. Here we prove this for the exact gas of \cref{app:vector}, with the charges, the fugacity and the stiffness that four dimensions give it, for every $N$ (\cref{res:decay}). We look at it on cells that hold many monopoles. On small cells the question stays open for $N\ge3$. The other direction is easier: no dilute gas can forget much faster than this, whatever the weights of its charges are (\cref{res:slow}).}

In \cref{app:vector} we proved that the gas confines. Here we ask how fast it forgets. Do truncated correlations decay exponentially, and is the rate the Debye mass? For charges that are numbers this is the subject of the theorems of Brydges and Federbush~\cite{Brydges1978,BrydgesFederbush1980}. For every $N$ the answer is yes, and the proof is short. What makes it short is a freedom that we have: the size of the cell.

\begin{figure}[!b]
\centering
\input{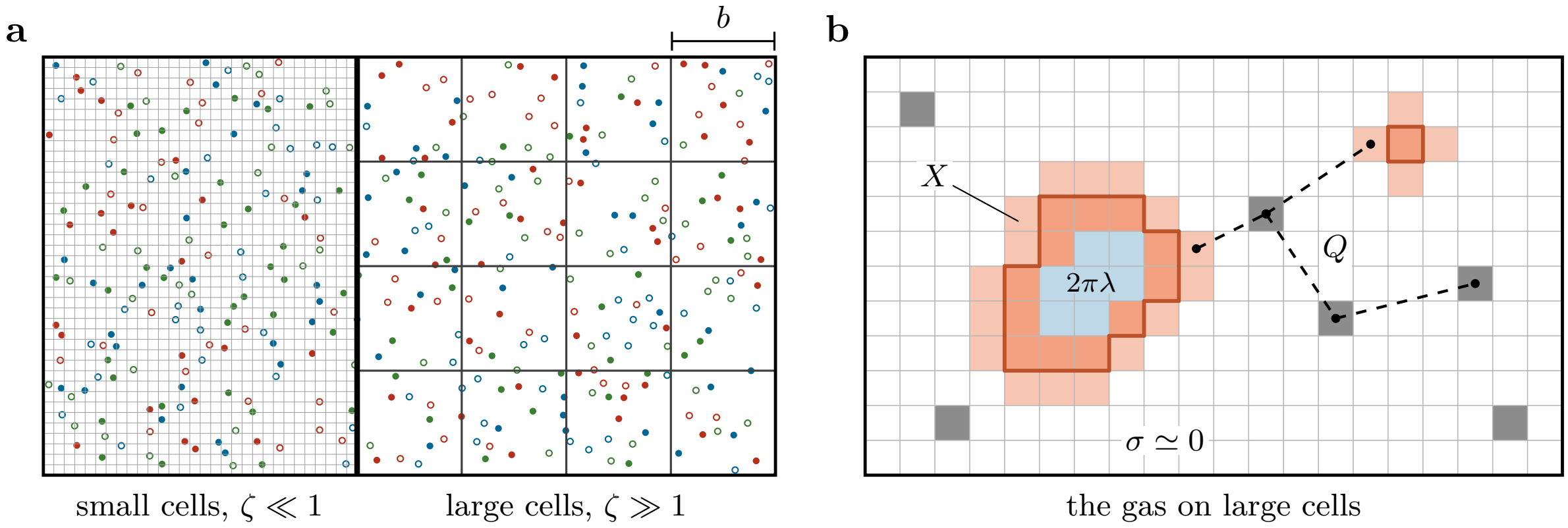}
\caption{Why a large cell helps. (a) One plasma, seen through two lattices; colors and circles are those of \cref{fig:plasma}. The small cells on the left are nearly all empty. Each of the large cells on the right is a small piece of plasma. Both are small against the Debye length, which is much longer than this picture. (b) The gas on large cells. In almost every cell the field sits at the same minimum of the potential (white). A region with another minimum (blue) is enclosed by a wall $X$ (orange). Every jump across the thick line costs an action that is at least of the order of the number of monopoles in a cell, so walls are rare. In the gray cells we count the small difference between the weight of a cell and a Gaussian. The dashed lines are propagators of the massive photon, and a polymer $Q$ is what they tie together. The takeaway: two distant places know of each other only through a chain of such lines, and every line decays at the rate of the Debye mass.}
\label{fig:cells}
\end{figure}

\paragraph{A cell that holds many monopoles.} The spacing $b$ of the auxiliary lattice is ours to choose in the window \eqref{eq:window}. A cell holds on average about $\zeta\simeq y\,b^3$ monopoles of each kind. Near the left end of the window nearly all cells are empty. This is the dilute gas of~\cite{BrydgesFederbush1980}, and one has to follow it through all distances from the size of a cell to the Debye length before the screening sets in. But our plasma is a good one: a Debye volume holds of order $e^{S_0/2}$ monopoles. So there is room for cells that are small against the Debye length and still hold a great many monopoles (\cref{fig:cells}a). Such a cell is a small piece of plasma. Its weight $e^{-2\zeta V(\sigma)}$ is sharply peaked at the minima $2\pi\Lw$ of the potential, and the links between the cells are stiff, $K_b=b/(NLS_0)\gg1$. In the dual variables the gas has become a lattice model at the low temperature $1/K_b$. (The plasma itself is hot: the Coulomb action between monopoles is of order $1/K_b$.) In such a model nearly all cells agree on one minimum. The field makes small oscillations around it, which are nearly Gaussian, and walls between regions with different minima are rare, because they are expensive (\cref{fig:cells}b).

In this appendix lengths are in units of a cell, and
\begin{equation}
m_k^2=\frac{8\,\zeta}{K_b}\,\sin^2\frac{\pi k}N,\qquad 2\sinh\frac{\hat m_1}2=m_1 .
\end{equation}
These are the Debye masses \eqref{eq:debye}, up to the factor $e^{S_{\rm self}/2}$ that comes from $\zeta/\zeta_*$ and tends to one in the window. A local observable is a finite sum of products of field strengths $\sigma_c-\sigma_{c'}$ of neighboring cells, of exponentials of them with real or imaginary coefficients, and of factors $e^{\pm i\alpha_j\cdot\sigma_c}$. In the variables of \eqref{eq:maxwell} the field strengths become those of the photon, $d\theta+2\pi n$; the exponentials with real coefficients make Wilson loops (\cref{res:dual}(iii)); and the last factors put a monopole or an antimonopole into the cell $c$. A box is insulating if the links that leave it are cut, and grounded if the field is zero outside.

\begin{apptheorem}{(Debye screening for every $N$) \PROVED}\label{res:decay}
Let $N\ge2$ and $0<\varepsilon<1$. There is a number $C$, which depends only on $N$ and $\varepsilon$, such that the following holds for the model \eqref{eq:toda} if $m_1\le1$ and $K_b\ge C\,m_1^{-54}$.

\smallskip\noindent(a) \emph{Far away.} In every box, insulating or grounded, local observables $A$ and $B$ obey
\begin{equation}
\big|\langle AB\rangle-\langle A\rangle\langle B\rangle\big|\ \le\ c_A\,c_B\;e^{-(1-\varepsilon)\,\hat m_1\,{\rm dist}(A,B)} ,
\end{equation}
where ${\rm dist}(A,B)$ is the Euclidean distance, with numbers $c_A$ and $c_B$ that depend neither on the box nor on the distance. (They may depend on $K_b$ and $m_1$.) When the box grows, the expectation values converge, and the limit is the same for both kinds of boxes.

\smallskip\noindent(b) \emph{The gap.} Let $m_{\rm gap}$ be the gap of the transfer operator of this state. Then
\begin{equation}
(1-\varepsilon)\,\hat m_1\ \le\ m_{\rm gap}\qquad\text{and}\qquad 1-e^{-m_{\rm gap}}\ \le\ \sinh\hat m_1 .
\end{equation}

\smallskip\noindent(c) \emph{At the Debye length.} Let $m_1\to0$. The field $\varphi(x)=(K_b/m_1)^{1/2}\,\sigma_{[x/m_1]}$, with $x$ in units of the Debye length, converges to $N-1$ free fields with the masses $m_k/m_1=\sin\frac{\pi k}N\big/\sin\frac\pi N$. For every smooth $f$ with values in $\t$, compact support and $\int f=0$,
\begin{equation}
\Big\langle\exp\int\!d^3x\,f\cdot\varphi\Big\rangle\ \longrightarrow\ \exp\bigg[\frac12\int\!d^3x\,f\cdot\Big(-\nabla^2+\frac{M}{4\sin^2(\pi/N)}\Big)^{-1}f\bigg] .
\end{equation}
\end{apptheorem}

\noindent So for every $N$ the gap is the Debye mass: $m_{\rm gap}=m_1\,(1+o(1))$ as $m_1\to0$ and $K_bm_1^{54}\to\infty$. In words: far away the gas forgets at the rate of the lightest photon, and there is no faster rate that would hold for all observables. At the Debye length the photons do not notice that the plasma is made of particles. All that the monopoles have left in them is a mass. The state is the same for all the walls of \cref{app:vector}. On a torus, in the sector without electric flux, and in a heat bath each $\langle\cos(q,\sigma)\rangle$ lies between its values in the two kinds of boxes, so it has the same limit, and these numbers determine the state. Field strengths and Wilson loops are not bounded, but they are included: for all these walls the exponential moments of the field strengths are at most those of a free photon (see below).

Does the condition fit into the window? In physical units $m_1$ is $mb$, with $m$ the Debye mass, and $K_b=b/(NLS_0)$. So the condition reads $(mb)^{55}\ge C\,m\,NLS_0$. The right-hand side is exponentially small, $e^{-S_0/2}$ up to powers of $S_0$. So there is room: with $mb=e^{-S_0/220}$, for instance, $mb\to0$ and $K_b\,(mb)^{54}\to\infty$ as $L\to0$. For the exact gas on such cells, then, all three statements of \cref{res:affineDebye} hold, for every $N$: there is a limit of infinite volume, correlations decay at the rate $m_1(1+o(1))$ and, by \cref{res:arealaw}, Wilson loops have an area law with the classical tension. The power $54$ is what a crude count gives. We did not look for a better one, because the window is exponentially wide.

The scheme of the proof is the expansion about mean field theory of Glimm, Jaffe and Spencer~\cite{GJS1976}, from which that of Brydges and Federbush descends; for unbounded spins on a lattice see also~\cite{BorgsWaxler1989}. What the choice of the cell saves is the integration over short distances, with which Brydges and Federbush have to begin, and what remains can be written out in full. The counterpart of (c) for compact QED$_3$ is Theorem~4 of G\"opfert and Mack~\cite{GM1982}, and for charge-symmetric gases in the continuum it is proved in~\cite{Kennedy1983} that Debye--H\"uckel theory becomes exact in the corresponding limit.

\paragraph{Between two free photons.} Two inequalities hold for all parameters and cost nothing. Let $f$ be a function on the cells of a box, with values in $\t$, that is neutral: $\sum_cf_c=0$. Then
\begin{equation}\label{eq:twofree}
\big(f,(-K_b\Delta+2\zeta M)^{-1}f\big)\ \le\ \big\langle(f,\sigma)^2\big\rangle\ \le\ \big(f,(-K_b\Delta)^{-1}f\big) .
\end{equation}
The dual photon fluctuates less than a massless field, but at least as much as a field with the Debye masses. On the right more is true, and for all walls: $\langle e^{(f,\sigma)}\rangle\le\exp\big[\frac12\big(f,(-K_b\Delta)^{-1}f\big)\big]$. Shift the field by $(-K_b\Delta)^{-1}f$. This gives the exponential on the right, and in the Coulomb gas every term gets a phase. But a sum of positive terms cannot grow when its terms get phases. Now expand to second order in $f$. On the left, let $S$ be the action in \eqref{eq:toda}. Integration by parts gives $\langle(f,\sigma)\,(g,S'(\sigma))\rangle=(f,g)$ and
\begin{equation}
\big\langle(g,S'(\sigma))^2\big\rangle=\big\langle(g,S''(\sigma)\,g)\big\rangle\ \le\ \big(g,(-K_b\Delta+2\zeta M)\,g\big) ,
\end{equation}
because no cosine is larger than one. The claim is the Schwarz inequality for $g=(-K_b\Delta+2\zeta M)^{-1}f$.

This gives the second half of (b). The links couple neighbors through $e^{-\frac{K_b}2|\sigma-\sigma'|^2}$, a function of positive type, so the state is reflection positive and has a transfer operator $\mathcal T$, with $0\le\mathcal T\le1$. Take $\phi_t=\sum_{\vx}\chi(\vx)\,e_1\cdot\sigma_{(\vx,t)}$ with $\sum_{\vx}\chi(\vx)=0$ and a unit vector $e_1$ with $Me_1=4\sin^2(\pi/N)\,e_1$. Its mean is zero, so $e^{-m_{\rm gap}}\ge\langle\phi_0\phi_1\rangle/\langle\phi_0^2\rangle$. With \eqref{eq:twofree} above and below the line this means
\begin{equation}
1-e^{-m_{\rm gap}}\ \le\ \frac{\langle(\phi_1-\phi_0)^2\rangle}{2\,\langle\phi_0^2\rangle}\ \le\ \frac{\int d^2p\;|\tilde\chi(p)|^2}{\int d^2p\;|\tilde\chi(p)|^2/\sinh E(p)}\,,
\end{equation}
where $2\sinh\frac{E(p)}2=(\hat p^2+m_1^2)^{1/2}$. When $\tilde\chi$ is concentrated near $p=0$, the right-hand side tends to $\sinh\hat m_1$. In this sense the gas never screens better than Debye and H\"uckel say. This is so even for the charges that are really there. The mean of the cosine in $S''$ is the factor by which the interaction thins the gas: on average a cell holds $\zeta\,\langle\cos\alpha_j\cdot\sigma_c\rangle$ monopoles of the kind $j$. In the limit of large boxes this is $\bar y\,b^3$ for all cells and kinds, with the exact density $\bar y$ of \cref{app:dual}, and it may stand in the place of $\zeta$ on the left of \eqref{eq:twofree} and on the right of (b).

\medskip\noindent\emph{Proof of \cref{res:decay}.} We write $C$ and $c$ for positive numbers, not always the same, that depend only on $N$ and $\varepsilon$. The condition on $K_b$ makes $\zeta=K_bm_1^2/(8\sin^2\frac\pi N)$, the number of monopoles in a cell, as large as we need.

\smallskip\noindent\emph{Step 1: a minimum for every cell.} By \cref{res:vector}(b), $e^{-2\zeta V(\sigma)}=r(\sigma)\sum_{\lambda\in\Lw}e^{-\zeta|\sigma-2\pi\lambda|_M^2}$. We insert this in every cell. To choose a term in every cell is to choose a function $h$ on the cells with values in $2\pi\Lw$. (In an insulating box $h$ counts only up to a constant, because the integral is over the fields modulo the common translations by $2\pi\Lw$.) Put $\sigma=h+\tau$. Let $\delta_{cc'}=h_c-h_{c'}$ be the jumps of $h$, where $h=0$ outside a grounded box, and let $J_c=K_b\sum_{c'}\delta_{cc'}$, the sum over the neighbors of $c$. The function $r$ is periodic and does not see $h$. So we have exactly
\begin{equation}\label{eq:lowT}
Z=\mathcal N\sum_he^{-\frac{K_b}2\sum_{\langle cc'\rangle}|\delta_{cc'}|^2}\,\Big\langle e^{-(J,\tau)}\prod_cr(\tau_c)\Big\rangle_{\!\mathsf G}\,,\qquad\mathsf G=(-K_b\Delta+2\zeta M)^{-1} ,
\end{equation}
where $\langle\ \rangle_{\mathsf G}$ is the mean over a Gaussian field $\tau$ with covariance $\mathsf G$, and $\mathcal N$ is a constant.

\smallskip\noindent\emph{Step 2: walls.} Take the cells at which $h$ jumps, that is, the ends of the links with $\delta\ne0$. A wall is a connected component $X$ of this set, with its jumps $\delta_X$. Two jumps on the same plaquette belong to the same wall, because their links share a cell or are joined by another link of the plaquette. So the jumps of each single wall add up to zero around every plaquette, and since a box has no holes, they are the jumps of a function of their own. Hence the functions $h$ correspond one to one to the families of walls of which no two touch, that is, share a cell or contain neighboring cells. (On a torus there are also walls that wind around it. This is why we take boxes. In a grounded box $h$ can also jump on the links that leave the box, and a wall may contain cells just outside, where $\sigma=0$. There the region without holes is the box together with one layer of cells around it.) All minima are alike. So a wall does not know which minima it separates, and its weight depends only on its jumps. With $\eta=r-1$ in the cells outside the walls,
\begin{equation}
\frac Z{\mathcal N}=\sum_{\{X\}}\Big\langle\prod_XF_X\prod_{c\notin\cup X}\big(1+\eta(\tau_c)\big)\Big\rangle_{\!\mathsf G}\,,\qquad F_X=e^{-\frac{K_b}2|\delta_X|^2-(J_X,\tau)}\prod_{c\in X}r(\tau_c) ,
\end{equation}
where $|\delta_X|^2$ is the sum over the links of $X$.

\smallskip\noindent\emph{Step 3: trees.} Multiply out the product over the cells. Every term has a set of vertices $v$: walls, and single cells with a factor $\eta$. The Gaussian field correlates them. The forest formula~\cite{BrydgesKennedy1987,AbdesselamRivasseau1995}, which we also used in \cref{app:neutral}, compares this with independent vertices:
\begin{equation}
\Big\langle\prod_vF_v\Big\rangle_{\!\mathsf G}=\sum_{\mathcal F}\int_{[0,1]^{\mathcal F}}\!dw\;\Big\langle\prod_{\{v,v'\}\in\mathcal F}\!D_{vv'}\,\prod_vF_v\Big\rangle_{\!\mathsf G(w)}\,,\qquad D_{vv'}=\sum_{x\in v}\sum_{y\in v'}\partial_{\tau_x}\!\cdot\mathsf G_{xy}\,\partial_{\tau_y} .
\end{equation}
The sum is over the forests on the vertices. In $\mathsf G(w)$ the block of $\mathsf G$ that couples $v$ to $v'$ is multiplied by the smallest $w$ on the path from $v$ to $v'$ in the forest, and by zero if there is no path. So $\mathsf G(w)$ is an average of direct sums: it is the mean of $\bigoplus_Y\mathsf G_Y$ over a number $u$, equally distributed in $[0,1]$, where $Y$ runs over the groups of vertices that are connected by lines with $w\ge u$, and $\mathsf G_Y$ is $\mathsf G$ restricted to the cells of $Y$. Different trees of the forest are independent, and the integral factorizes over them. We call a set $Q$ of vertices that a tree ties together a polymer, and obtain
\begin{equation}
\frac Z{\mathcal N}=\sum_{\{Q\}}\prod_Q\rho(Q)\,,\qquad\rho(Q)=\sum_T\int\!dw\,\Big\langle\prod_{\{v,v'\}\in T}\!D_{vv'}\,\prod_{v\in Q}F_v\Big\rangle_{\!\mathsf G(w)} .
\end{equation}
The sum on the left is over families of polymers of which no two share a cell or have walls that touch, and $T$ runs over the trees on $Q$. This is a gas of polymers with a hard core. We have to show that it is dilute.

\smallskip\noindent\emph{Step 4: walls keep their price.} By \cref{res:vector}(b), $r$ and its derivatives are bounded by $e^{(1-c')\,\zeta|\tau|_M^2}$ and factors that we count later, with a small number $c'>0$ that depends only on $N$. This is nearly the inverse of the weight that the potential gives to a cell in $\mathsf G$. Moreover, $\mathsf G(w)$ is not $\mathsf G$. Is anything left of the price of the walls? Yes: for a polymer $Q$ with the set of cells $P$, and for all $w$,
\begin{equation}\label{eq:wallprice}
\Big\langle\prod_{X\in Q}e^{-\frac{K_b}2|\delta_X|^2-(J_X,\tau)}\prod_{c\in P}e^{(1-c')\,\zeta|\tau_c|_M^2}\Big\rangle_{\!\mathsf G(w)}\le c'^{\,-\frac{N-1}2|P|}\,\exp\Big[-\frac{c'}{36}\,K_b\,m_1^2\sum_{X\in Q}|\delta_X|^2\Big] .
\end{equation}
To see this, let $\mathsf M=2(1-c')\,\zeta M$, $\mathsf H=\mathsf M^{1/2}\,\mathsf G(w)\,\mathsf M^{1/2}$ and $J=\sum_XJ_X$. The Gaussian integral is $\det(1-\mathsf H)^{-1/2}$ times the exponential of
\begin{equation}
-\frac{K_b}2\sum_X|\delta_X|^2+\frac12\Big(\mathsf M^{-1/2}J,\,\frac{\mathsf H}{1-\mathsf H}\,\mathsf M^{-1/2}J\Big) .
\end{equation}
Since $\mathsf G\le(2\zeta M)^{-1}$, the same holds for $\mathsf G(w)$, and $\mathsf H\le1-c'$. This gives the first factor in \eqref{eq:wallprice}. Now $\mathsf H/(1-\mathsf H)$ is a convex function of the operator $\mathsf H$. So the exponent is at most the mean of its values for the direct sums $\bigoplus_Y\mathsf G_Y$, and for a direct sum it is a sum over $Y$. The term with $Y$ is the maximum, over all fields $\tau$ in the box, of
\begin{equation}
-\frac{K_b}2\sum_{X\subset Y}|\delta_X|^2-(J_Y,\tau)-\frac12\,(\tau,\mathsf G^{-1}\tau)+(1-c')\,\zeta\sum_{c\in Y}|\tau_c|_M^2 ,
\end{equation}
because $(\tau_Y,\mathsf G_Y^{-1}\tau_Y)$ is the minimum of $(\tau,\mathsf G^{-1}\tau)$ over the fields $\tau$ that agree with $\tau_Y$ in $Y$. Let $h_Y$ be the function that has the jumps of the walls in $Y$ and no others. With $\sigma=h_Y+\tau$ the first three terms are the action we started from, $-\frac{K_b}2\sum_{\langle cc'\rangle}|\sigma_c-\sigma_{c'}|^2-\zeta\sum_c|\sigma_c-h_{Y,c}|_M^2$. The last term gives back at most the fraction $1-c'$ of the potential. By \cref{res:vector}(d), for blocks of one cell and without a sheet, what remains is at most $-\frac{c'}{36}K_bm_1^2\sum_{X\subset Y}|\delta_X|^2$. (Its proof holds in both kinds of boxes.)

\smallskip\noindent\emph{Step 5: lines.} In both kinds of boxes,
\begin{equation}
\|\mathsf G_{xy}\|\ \le\ \frac C{K_b\,m_1^2}\;e^{-(1-\frac\varepsilon3)\,\hat m_1|x-y|} .
\end{equation}
To prove this, conjugate $-\Delta+m_1^2$ with $e^{\theta\cdot x}$. The real part of its quadratic form changes by at most $\sum_i2(\cosh\theta_i-1)\le4\sinh^2\frac{|\theta|}2$ per cell. For $|\theta|=(1-\frac\varepsilon3)\,\hat m_1$ this is at most $(1-\frac\varepsilon3)^2\,m_1^2$, and the rest of the mass bounds the inverse.

\smallskip\noindent\emph{Step 6: polymers are rare.} Let $\ell(Q)$ be the length of the shortest tree on the vertices of $Q$, where a line counts with the Euclidean distance of its two vertices, plus $2|X|$ for every wall in $Q$. We claim that for every cell $c$
\begin{equation}\label{eq:rare}
\sum_{Q\ni c}|\rho(Q)|\;e^{|P|+(1-\varepsilon)\,\hat m_1\,\ell(Q)}\ \le\ \tfrac17 ,
\end{equation}
and that the left-hand side is as small as we like if the constant in the condition on $K_b$ is large.

Take a tree, and let $n_x$ be the number of its lines that end in the cell $x$. Each line brings the factor of step 5, of which a decay $e^{-\frac23\varepsilon\hat m_1|x-y|}$ is left when the weight in \eqref{eq:rare} is paid. The derivatives in $x$ bring at most $C^{\,n_x+1}\,(n_x!)^2\,\kappa_x^{n_x}$, by \cref{res:vector}(b), where $\kappa_x=\zeta^{1/4}$ for a single cell, and $\kappa_x=\zeta^{1/4}+|J_x|$ for a cell of a wall. The rest is \eqref{eq:wallprice}. Who pays for the factorials? The lines that end in $x$ go to different vertices, hence to different cells. So the sum of their lengths is at least $c\,n_x^{4/3}$. We spend half of the remaining decay on this, and share it between the two ends of the line.

\emph{A single cell} with $n\ge1$ lines contributes the square root of the prefactor of step 5 for each of them. Altogether its factor is at most
\begin{equation}
C\,(n!)^2\,\xi^n\,e^{-c\,m_1n^{4/3}}\,,\qquad\xi=\frac{C\,\zeta^{1/4}}{(K_b\,m_1^2)^{1/2}}\ \le\ \frac{C}{(K_b\,m_1^2)^{1/4}}\,.
\end{equation}
If $\xi\le m_1^{13}/C$, this is at most $C\,\xi^{n/2}$. For $n\le\xi^{-1/4}$ the reason is that $(n!)^2\,\xi^{n/2}\le(n^2\xi^{1/2})^n\le1$, and for larger $n$ it is that $c\,m_1n^{1/3}\ge2\log n$: then $n\ge(C/m_1^{13})^{1/4}$ with a large $C$, and so $n^{1/3}/\log n$ is large against $1/m_1$. This is where the power $54$ comes from.

\emph{A cell of a wall.} Let $|\delta|_x^2$ be the sum of $|\delta|^2$ over the links at $x$. It is at least $2\pi^2$, and $|J_x|\le3K_b|\delta|_x$. Now the factor is at most $\exp\big[C\,m_1^{-3}\log^4(K_b|\delta|_x)\big]$ for all $n$. This looks large. But the share of the cell in \eqref{eq:wallprice} is $\exp[-c\,K_bm_1^2\,|\delta|_x^2]$, and it is far smaller than the inverse of that factor.

\emph{The sum over the trees} starts at the leaves. Let $\beta$ be a bound for the sum over everything that can hang on a line which starts in a given cell $x$. The sum over the cell $y$ in which the line ends costs $\sum_ye^{-\frac13\varepsilon\hat m_1|x-y|}\le C\,m_1^{-3}$. The vertex there is a single cell or a wall. At most $C^s$ connected sets of $s$ cells contain $y$, and the sum over the jumps of a wall converges, because each of them pays, also for the factor $e^{3|X|}$ that the wall may bring in \eqref{eq:rare}. The $k$ lines that go on from a cell have no order, so they contribute at most $\beta^k/k!$. By induction on the depth of the tree,
\begin{equation}
\beta\ \le\ C\,m_1^{-3}\big(\xi^{1/2}+e^{-c\,K_bm_1^2}\big) ,
\end{equation}
which is small. The same estimate holds for the vertex that contains $c$, without the sum over $y$. Only the polymer that is a single cell without lines is missing, $\rho=\langle r(\tau_c)\rangle_{\mathsf G}-1$. Here $\tau_c$ is at most of order $\zeta^{-1/2}$, and near a minimum $|r-1|\le C(\zeta|\tau|^4+e^{-c\,\zeta})$, so that $|\rho|\le C/\zeta$. This proves \eqref{eq:rare}.

A polymer that is not allowed next to $Q$ contains one of the at most $7|P|$ cells in $Q$ or beside it. So \eqref{eq:rare} is the criterion of~\cite{KoteckyPreiss1986}: $\log(Z/\mathcal N)$ is an absolutely convergent sum over clusters of polymers, with bounds that do not depend on the box, and it still converges if every polymer of a cluster is given the additional weight $e^{(1-\varepsilon)\hat m_1\ell(Q)}$.

\smallskip\noindent\emph{Step 7: the conclusions.} (a) Put the factor $(1+sA)(1+tB)$ under the integral. The cells on which $A$ depends, together with the walls that contain one of them, are one more vertex, and so for $B$. (If the same wall does this for both, there is one vertex for the two.) As $A$ is a function of $\tau$ and of the jumps in these cells, its derivatives obey bounds like those of $r$, with constants that depend on $A$ and, for a Wilson loop, also on $K_b$, because its coefficients are of order $K_b$. So \eqref{eq:rare} still holds for small $s$ and $t$. The truncated correlation is $\partial_s\partial_t\log Z$ at $s=t=0$, and only clusters that contain both $A$ and $B$ contribute to it. Their polymers form a chain from $A$ to $B$, and the sum of the $\ell(Q)$ is at least the distance: the terms $2|X|$ cover the walls on the way and the steps between walls that touch. This is the decay. When the box grows, $\mathsf G_{xy}$ tends to the propagator of the infinite lattice, for both kinds of boxes. So every $\rho(Q)$ converges, and by the uniform bounds the sum over the clusters converges to the same limit.

(b) By (a), correlations of the observables on one side of a plane with those on the other side decay at least at the rate $(1-\varepsilon)\hat m_1$. The states on which $\mathcal T$ acts are generated by these observables, so $m_{\rm gap}$ is at least this rate. The other half of (b) is proved above.

(c) Let $\mathsf f_c$ be $(K_b/m_1)^{1/2}$ times the integral of $f$ over the cube that belongs to the cell $c$, of side $m_1$ in units of the Debye length. Then $\int f\cdot\varphi=(\mathsf f,\sigma)$, and $\mathsf f$ is neutral. It is at most $C_fK_b^{1/2}m_1^{5/2}$ and lives on $C_fm_1^{-3}$ cells, with numbers $C_f$ that depend also on $f$. So it is the divergence of a function $\mathsf F$ on the links of a box of side $C_f/m_1$, with $|\mathsf F|\le C_fK_b^{1/2}m_1^{3/2}$. In \eqref{eq:lowT} the factor $e^{(\mathsf f,\sigma)}$ becomes $e^{(\mathsf f,\tau)}\,e^{(\mathsf F,\delta)}$. The second factor is a product over the walls. The first is taken out by the shift $\tau\to\tau+g$ with $g=\mathsf G\,\mathsf f$:
\begin{equation}
\big\langle e^{(\mathsf f,\sigma)}\big\rangle=e^{\frac12(\mathsf f,\,\mathsf G\,\mathsf f)}\;\frac{Z_{\mathsf f}}Z ,
\end{equation}
where $Z_{\mathsf f}$ is \eqref{eq:lowT} with $r(\tau_c+g_c)$ in the place of $r(\tau_c)$ and with a factor $e^{(\mathsf F,\delta_X)-(J_X,g)}$ for every wall. The shift is tiny. The rows of $\mathsf G$ add up to at most $1/(K_bm_1^2)$, so
\begin{equation}
|g_c|\ \le\ C_f\,K_b^{-1/2}\,m_1^{1/2}\qquad\text{and}\qquad\sum_c|g_c|\ \le\ C_f\,K_b^{-1/2}\,m_1^{-5/2} .
\end{equation}
Since $\zeta|g_c|^2\le C_fm_1^3$, and since the new factors of the walls are small against their price, the bounds of step 6 hold also for $Z_{\mathsf f}$. (The mixed term in $|\tau_c+g_c|_M^2$ is absorbed when $c'$ is replaced by $c'/2$.) Now let $\mathsf f$ grow from zero to its value. By these bounds $\log Z_{\mathsf f}$ changes by no more than one additional derivative in one cell can do, which is a factor $C\zeta^{1/4}|g_c|$, summed over the cells; the walls add something exponentially small. So $|\log(Z_{\mathsf f}/Z)|\le C_f\,\zeta^{1/4}K_b^{-1/2}m_1^{-5/2}\le C_f\,K_b^{-1/4}m_1^{-2}$, and this tends to zero. Finally, $(\mathsf f,\mathsf G\,\mathsf f)$ converges to the integral in (c), because on the scale $1/m_1$ the lattice propagator converges to that of the continuum.\qedbox

\paragraph{The other side: few charges screen slowly.} That correlations decay, and at which rate, takes an expansion. That they do not decay much faster than Debye and H\"uckel say takes far less. Only charges can screen the photon, and if there are few of them, the screening is slow. A set of charges that is neutral as a whole is a dipole, and it does not screen at all. This is so for every dilute gas, on cells of any size, and one need not know the weights of its charges. We prove it for a gas of the form \eqref{eq:gasform}, in which we expect it from four dimensions, but without neutral terms. A configuration is a family of sets $P_i$ of cells, each connected through faces, no two of which touch. Each set carries charges $\rho_{i,c}\in\Qv$ in its cells $c$, not all of them zero. The weight is the Maxwell weight in \eqref{eq:maxwell} with these charges, times the product of the activities $z(P_i,\rho_i)\ge0$, with $z(P,\rho)=z(P,-\rho)$. The duality of \cref{res:dual} does not ask how the charges are weighted. So the dual field has the weight
\begin{equation}\label{eq:genW}
e^{-\frac{K_b}2\sum_{\langle cc'\rangle}|\sigma_c-\sigma_{c'}|^2}\;\mathcal W(\sigma)\,,\qquad\mathcal W(\sigma)=\sum_{\{(P_i,\rho_i)\}}\,\prod_iz(P_i,\rho_i)\,e^{i(\rho_i,\sigma)}\,,
\end{equation}
where $(\rho,\sigma)=\sum_c\rho_c\cdot\sigma_c$. We write $|P|$ for the number of cells in a set, $\Sigma\rho=\sum_c\rho_c$ for its total charge, and $|\rho|=\sum_c|\rho_c|$ for the amount of charge in it. The last one is not zero even if the set is neutral as a whole.

\begin{apptheorem}{(Few charges screen slowly) \PROVED}\label{res:slow}
Let $N\ge2$. Suppose that $\sum_{(P,\rho):\,P\ni c}2^{|P|}z(P,\rho)\le\frac1{80}$ for every cell $c$, and that the two numbers
\begin{equation}\label{eq:mbar}
\bar m^2=\frac4{K_b}\,\sup_c\sum_{P\ni c,\,\rho}2^{|P|}\,|\Sigma\rho|^2\,z(P,\rho)\,,\quad\ 
\bar\varepsilon=\frac4{K_b}\,\sup_c\sum_{P\ni c,\,\rho}2^{|P|}\,(|P|-1)\,|\rho|^2\,z(P,\rho)
\end{equation}
are finite. The first one counts total charges only.

\smallskip\noindent(a) \emph{Between two free photons.} In every box, insulating or grounded, $\mathcal W(\sigma)>0$ for all $\sigma$, and for every neutral $f$
\begin{equation}\label{eq:twofreegen}
\big(f,(-(1+\bar\varepsilon)K_b\Delta+K_b\bar m^2)^{-1}f\big)\ \le\ \big\langle(f,\sigma)^2\big\rangle\ \le\ \big(f,(-K_b\Delta)^{-1}f\big)\,.
\end{equation}
So what is neutral as a whole does not screen. It makes the dual photon at most a little stiffer, like a dielectric.

\smallskip\noindent(b) \emph{The gap from above.} Let $B$ be the component of the field strength $F_{12}=(d\theta+2\pi n)_{12}$ along a fixed unit vector of $\t$, averaged over a cube of side $R$, and let $B_t$ be the same at the distance $t$ along the third direction. There are absolute numbers $c_0>0$ and $C_0$ such that in every limit of large boxes or tori
\begin{equation}\label{eq:slowfall}
\langle B\,B_{3R}\rangle\ \ge\ \frac1{C_0}\,\langle B\,B_{2R}\rangle\ >\ 0\qquad\text{if}\quad R\ge\frac1{c_0}\,,\quad\bar mR\le c_0\quad\text{and}\quad\bar\varepsilon\le c_0\,.
\end{equation}

\smallskip\noindent(c) \emph{The tension from above.} Let $\bar m>0$. In every limit of large boxes or tori, for every $\nu\in\Lw$ and every flat rectangle $\Sigma$ with boundary $C$,
\begin{equation}\label{eq:slowtension}
\langle W_\nu(C)\rangle\ \ge\ \exp\big[-\pi^2|\nu|^2\,(1+\bar\varepsilon)\,K_b\,\bar m\,|\Sigma|-c\,|C|\big]\,,
\end{equation}
with a number $c$ that does not depend on $C$.
\end{apptheorem}

\noindent In a state that is reflection positive the spectral theorem writes the correlation in (b) as an integral of $\lambda^n$ over a positive measure on $|\lambda|\le e^{-m}$, where $m$ is the gap and $n$ grows with the distance. When $R$ is an even number of steps, the correlation falls at least by $e^{-mR}$ between the two distances, and $m\le(\log C_0)/R$. With $R=c_0/\bar m$ this bounds the gap by a constant times $\bar m$. (When $R$ is many cells long and $\bar\varepsilon\le10^{-4}$, then $\bar mR\le\frac15$ and $C_0=6$ will do, and $m\le9\,\bar m$; script in the ancillary files.) And what are the two numbers? In a dilute gas two sets rarely meet the same cell, and an activity is close to a probability. So $\frac14K_b\bar m^2$ counts the total charges in a cell much as $\zeta_+$ does in \eqref{eq:twobounds}, up to the factor $2^{|P|}$, and $\bar m$ is the Debye mass that belongs to this number, up to a constant. And $\bar\varepsilon$ is small when sets of more than one cell are rare. Nowhere do we use that the gas screens. That is the question for the bounds from below, and there the charges have to do the work.

The exact gas need not even be dilute. For it (b) and (c) hold on cells of every size, also when a cell holds many monopoles, with $\bar\varepsilon=0$ and $\bar m^2=8\,\zeta/K_b$, that is, $\bar m=m_1/\sin\frac\pi N$. In the place of (a) stands \eqref{eq:twofree}, where $2\zeta M\le8\zeta$. Steps 4 and 5 of the proof are the same.

\medskip\noindent\emph{Proof.} \emph{Step 1: no zeros.} We write $\gamma=(P,\rho)$ for a charged set, and $|\gamma|=|P|$. Give every $\gamma$ a complex weight $w_\gamma$ with $|w_\gamma|\le2z(\gamma)$, and let $\mathcal Z(U)$ be the sum over the families that lie in a set $U$ of cells, each with the product of its weights. We claim that $\mathcal Z(U)\ne0$, and that for every cell $x$ in $U$
\begin{equation}\label{eq:deletion}
\left|\frac{\mathcal Z(U\setminus x)}{\mathcal Z(U)}\right|\ \le\ \Big(1-\frac1{40}\Big)^{-1}\,.
\end{equation}
This goes by induction on the number of cells. Either $x$ is empty or one set $\gamma$ contains it, so $\mathcal Z(U)=\mathcal Z(U\setminus x)+\sum_{\gamma\ni x}w_\gamma\,\mathcal Z(U\setminus N_\gamma)$, where $N_\gamma$ consists of the cells of $\gamma$ and of all cells that touch it. These are at most $27\,|\gamma|$ cells, and $(1-\frac1{40})^{-27}<2$. So by \eqref{eq:deletion} for smaller sets $\mathcal Z(U)/\mathcal Z(U\setminus x)$ differs from one by at most $\sum_{\gamma\ni x}2^{|\gamma|}|w_\gamma|\le\frac1{40}$, and this is the claim for $U$. It follows that $\partial_\gamma\log\mathcal Z=\mathcal Z(U\setminus N_\gamma)/\mathcal Z(U)$, the derivative with respect to $w_\gamma$, is at most $2^{|\gamma|}$. Now let $|w_\gamma|\le z(\gamma)$ for all $\gamma$, and move all weights at once, $w_\lambda\to w_\lambda+s\,e^{i\phi_\lambda}z(\lambda)$, with $|s|\le1$ and arbitrary phases $\phi_\lambda$. The bound still applies. So by Cauchy's estimate the derivative of $\partial_\gamma\log\mathcal Z$ at $s=0$ is at most $2^{|\gamma|}$ as well, and with the right phases this says that
\begin{equation}\label{eq:secondder}
\sum_\lambda z(\lambda)\,\big|\partial_\lambda\partial_\gamma\log\mathcal Z\big|\ \le\ 2^{|\gamma|}\,.
\end{equation}

\smallskip\noindent\emph{Step 2: the weight is positive, and it curves little.} The function $\mathcal W(\sigma)$ is $\mathcal Z$ at the weights $z(\gamma)\,e^{i(\rho_\gamma,\sigma)}$. It is real, because opposite charges have the same activity. By step 1 it has no zeros, and at $\sigma=0$ it is at least one. So it is positive. All this remains true when every weight gets one more phase $e^{is\theta_\gamma}$, with real numbers $\theta_\gamma$ that change sign with the charges. The second derivative of the logarithm in $s$ is a sum of two terms, one with $\partial_\gamma\log\mathcal Z$ and one with $\partial_\lambda\partial_\gamma\log\mathcal Z$. By step 1, and with $2|\theta_\lambda\theta_\gamma|\le\theta_\lambda^2+\theta_\gamma^2$ in the second, each is at most $\sum_\gamma\theta_\gamma^2\,2^{|\gamma|}z(\gamma)$. When $\sigma$ moves in the direction $v$, then $\theta_\gamma=(\rho_\gamma,v)$. Choose a cell $c_0$ in $P$. Then
$(\rho_\gamma,v)=\Sigma\rho_\gamma\cdot v_{c_0}+\sum_c\rho_{\gamma,c}\cdot(v_c-v_{c_0})$. The first term knows only the total charge. In the second, $v_c-v_{c_0}$ is a sum of at most $|P|-1$ steps from cell to cell inside $P$, so by the Schwarz inequality its square is at most $|P|-1$ times the sum of $|v_c-v_{c'}|^2$ over the neighbors in $P$. Hence
\begin{equation}\label{eq:curvW}
\big|D_v^2\log\mathcal W(\sigma)\big|\ \le\ 2\sum_\gamma\theta_\gamma^2\,2^{|\gamma|}z(\gamma)\ \le\ \bar\varepsilon\,K_b\sum_{\langle cc'\rangle}|v_c-v_{c'}|^2+K_b\,\bar m^2\sum_c|v_c|^2\,.
\end{equation}

\smallskip\noindent\emph{Step 3: part (a).} For the exact gas this is \eqref{eq:twofree}, and the proof is the same. On the right one needs only that the activities are not negative. On the left the action is now $S=\frac{K_b}2\sum|\sigma_c-\sigma_{c'}|^2-\log\mathcal W$, with $S''\le-(1+\bar\varepsilon)K_b\Delta+K_b\bar m^2$ by \eqref{eq:curvW}.

\smallskip\noindent\emph{Step 4: part (b).} The weight of $F$ is $e^{-\|F\|^2/2f_0^2}$ with $f_0^2=4\pi^2K_b$. Let $g$ be a function on finitely many plaquettes, and let $(dg)_c$ be its flux out of the cell $c$. As for a Wilson loop, the duality turns the factor $e^{i(g,F)}$ into a shift of $\sigma_c-\sigma_{c'}$ by $2\pi g$. To second order in $g$ this says
\begin{equation}\label{eq:FF}
\big\langle(g,F)^2\big\rangle=f_0^2\,\Big[\|g\|^2-K_b\,\big\langle(dg,\sigma)^2\big\rangle\Big]\,.
\end{equation}
Without charges the last average is $(dg,(-K_b\Delta)^{-1}dg)$, and \eqref{eq:FF} is Maxwell theory. The charges add the fluctuations of their Coulomb fields. By \eqref{eq:twofreegen} these are not negative, and they are at most
\begin{equation}\label{eq:chargeexcess}
f_0^2\,\Big(dg,\Big[\frac1{-\Delta}-\frac1{-(1+\bar\varepsilon)\Delta+\bar m^2}\Big]dg\Big)\ \le\ f_0^2\,\Big[\bar\varepsilon\,\|g\|^2+\bar m^2\,\big\|\Delta^{-1}dg\big\|^2\Big]\,.
\end{equation}
(On a torus the dual field has sectors, and $\delta\sigma-2\pi k$ stands in the place of $\delta\sigma$, see \cref{app:dual}. Integration by parts in $\sigma$ gives the same upper bound, and in the original variables one sees that charges only add to the fluctuations of $F$. What the constant fields add vanishes as the torus grows.) For the average $B$ the right-hand side of \eqref{eq:chargeexcess} is at most $f_0^2R^{-3}\,[\,\bar\varepsilon+c_1(\bar mR)^2\,]$. When $R$ is large, $c_1$ is $\frac1{12\pi}$ times the average of $1/|x-y|$ over two points of a unit cube, about $0.05$. By the Schwarz inequality for this non-negative form $\langle B\,B_t\rangle$ differs from its value in Maxwell theory by at most as much. That value is $f_0^2$ times the average of the dipole field
\begin{equation}
\frac{3z_3^2-|z|^2}{4\pi\,|z|^5}
\end{equation}
over the vectors $z$ from a point of the first cube to a point of the second, up to a correction of relative order $1/R$ from the lattice. If $t\ge2R$, then $|z_3|\ge R$ and $z_1^2+z_2^2\le2R^2$, so that it is positive for each pair of points. In units of $f_0^2R^{-3}$ the average is about $0.0194$ at $t=2R$ and $0.0059$ at $t=3R$. For small $\bar\varepsilon$ and $\bar mR$ and for large $R$ the corrections are far smaller than both, and this is \eqref{eq:slowfall}.

\smallskip\noindent\emph{Step 5: part (c).} We follow the argument that bounds the tension of the exact gas from above (\cref{app:dual}). Substitute $\sigma\to\sigma+h$ in the presence of the loop, with a fixed $h$, and use Jensen's inequality. In $\mathcal W$ every set gets the phase $(\rho_\gamma,h)$. Only its value modulo $2\pi$ matters, and $2\pi\nu\cdot\rho_c$ is a multiple of $2\pi$. So we may write this phase with steps from cell to cell, as in step 2, and count a step across the sheet as $h_c-h_{c'}-2\pi\nu\,\mathbf 1_\Sigma$. (The steps follow paths inside $P$, chosen once for each $P$. Other paths change the phase by a multiple of $2\pi$, also when $P$ winds around $C$.) This is $\theta_\gamma$. We switch it on with the factors $e^{is\theta_\gamma}$ of step 2, $0\le s\le1$, so at no stage does a set feel the sheet. The terms of first order in $\sigma$ and in $s$ are odd and drop out. So, as in \eqref{eq:curvW},
\begin{equation}
-\log\langle W_\nu(C)\rangle\ \le\ (1+\bar\varepsilon)\,\frac{K_b}2\sum_{\langle cc'\rangle}\big|h_c-h_{c'}-2\pi\nu\,\mathbf 1_\Sigma\big|^2+\frac{K_b\,\bar m^2}2\sum_c|h_c|^2\,.
\end{equation}
On a line normal to $\Sigma$ let $h$ be $\pi\nu\,e^{-\bar ms}$ on one side of the sheet and $-\pi\nu\,e^{-\bar ms}$ on the other, where $s$ is the distance to it, and let $h=0$ on the lines that do not meet $\Sigma$. In the continuum this costs $\pi^2|\nu|^2(1+\frac12\bar\varepsilon)K_b\bar m$ per unit area. On the lattice the first sum is not larger, by the Schwarz inequality, and for a suitable position of the sheet between two lattice planes neither is the second. The lines at the edge of $\Sigma$ add a finite amount for each unit of length of $C$.\qedbox

\paragraph{What this does not cover.} \Cref{res:decay} is about the exact gas, on cells that hold many monopoles. It says nothing about small cells. There the decay of correlations is known for $N=2$~\cite{Brydges1978}, and for $N\ge3$ it is not, even for the exact gas. And the reduction from four dimensions leaves more than the exact gas: neutral corrections, and monopoles whose weights we know only between two bounds. The expansion is not afraid of either of them as such: it works with absolute values, and the signs of the weights play no role in it. But it wants to be given the gas on cells that hold many monopoles, and the reduction delivers it on small cells. The way from the small cells to the large ones, with weights of this kind, is the main open point on the way to $\mathrm H_{\rm D}$ (\cref{res:HD}). \Cref{res:slow} does hold on small cells, and for unknown weights, but it is the easy half, and the neutral corrections are missing in it. Those that depend on the field strength can make the weight of $\sigma$ negative (\cref{app:dual}), and even very small ones can change a tension (\cref{sec:debye}). Small ones that depend on the charges alone cannot, but they may have either sign, and the right-hand side of \eqref{eq:twofreegen} rests on activities that are not negative. Two smaller things stay open. We expect that each of the $N-1$ photons keeps its own rate $m_k$ also far away (\cref{sec:debye}); at the Debye length this is part (c), but part (a) knows only the lightest one. And $C$ depends on $N$, so this says nothing about large $N$.

\begin{figure}[t]
\centering
\includegraphics[width=\textwidth]{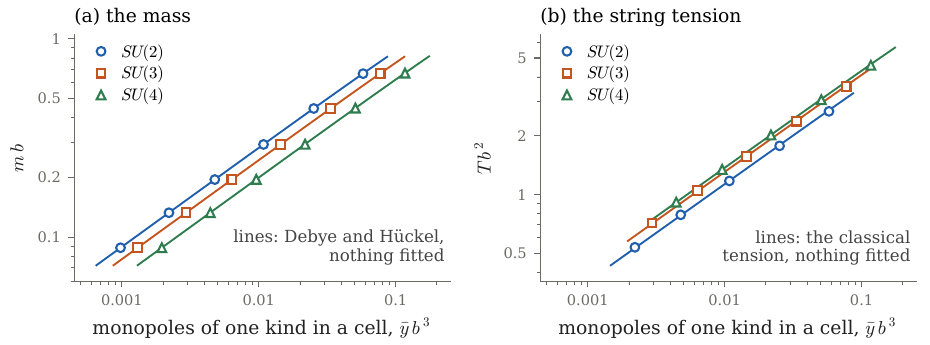}
\caption{Count the charges. The exact gas \eqref{eq:toda} on small cells, for $N=2$, $3$ and $4$ and $K_b=1$. At the left end about ninety-nine cells in a hundred are empty. Points: simulation, with errors smaller than the symbols. Lines: Debye's formula for the mass and the classical tension, both for the number of monopoles that one counts, with nothing fitted. (a)~The mass of the lightest photon: the rate at which its correlations decay. (b)~The tension of a fundamental string: the free energy of a Dirac sheet across a torus, per area. The number of charges sets both scales.}
\label{fig:gas}
\end{figure}

\paragraph{Small cells, in numbers.} Where a proof is missing one can still count. What do we expect on small cells? That the number of charges, put into the formulas of Debye and H\"uckel, gives the mass and the tension. With the exact number both formulas are bounds from above, on cells of every size (for the gap see the end of ``Between two free photons'', for the tension \cref{app:dual}). How good are the bounds? We simulated the exact gas for $N=2$, $3$ and $4$ (\cref{fig:gas}; scripts in the ancillary files), and they are nearly equalities. With $K_b=1$, and with one to a hundred monopoles of each kind in a thousand cells, the correlations of the lightest photon decay at the rate of Debye's formula to about one part in a thousand, and the tension is the classical one to about one part in a hundred. (At $K_b=\frac14$, the left end of the window \eqref{eq:window}, they differ by half a percent and by two percent, for $N=3$.) Both agree better when the gas is thinner and when $K_b$ is larger, and on the cells of \eqref{eq:twobounds} the gas is very thin and $K_b$ is large.

The four-dimensional theory leaves more than the exact gas. So let the weights of the monopoles vary at random from cell to cell, between two bounds that differ by a factor of $100$. The mean number of charges still gives the rate, to one part in a hundred. Or let there be tight pairs of a monopole and its antimonopole, fifteen to twenty of them for each free charge. They act as a dielectric, and that is all: with the dielectric constant that belongs to their number, Debye's formula gives the rate to one part in a thousand. None of this is a proof, and these are not the charges of the four-dimensional theory. But it is what $\mathrm H_{\rm D}$ says, with constants close to one.

\section{Matter that does not move: static adjoint defects}\label{app:defects}

\inwords{Is there a theory behind the deformation? Here is one: Yang--Mills theory with static adjoint defects, fermions that do not move. On a large circle nothing is left of them (\cref{res:defects-decouple}). On a small circle they are the quantum deformation, for every gauge field and not only at one loop (\cref{res:defects-deform}). The proofs are short, and no other theorem rests on them.}

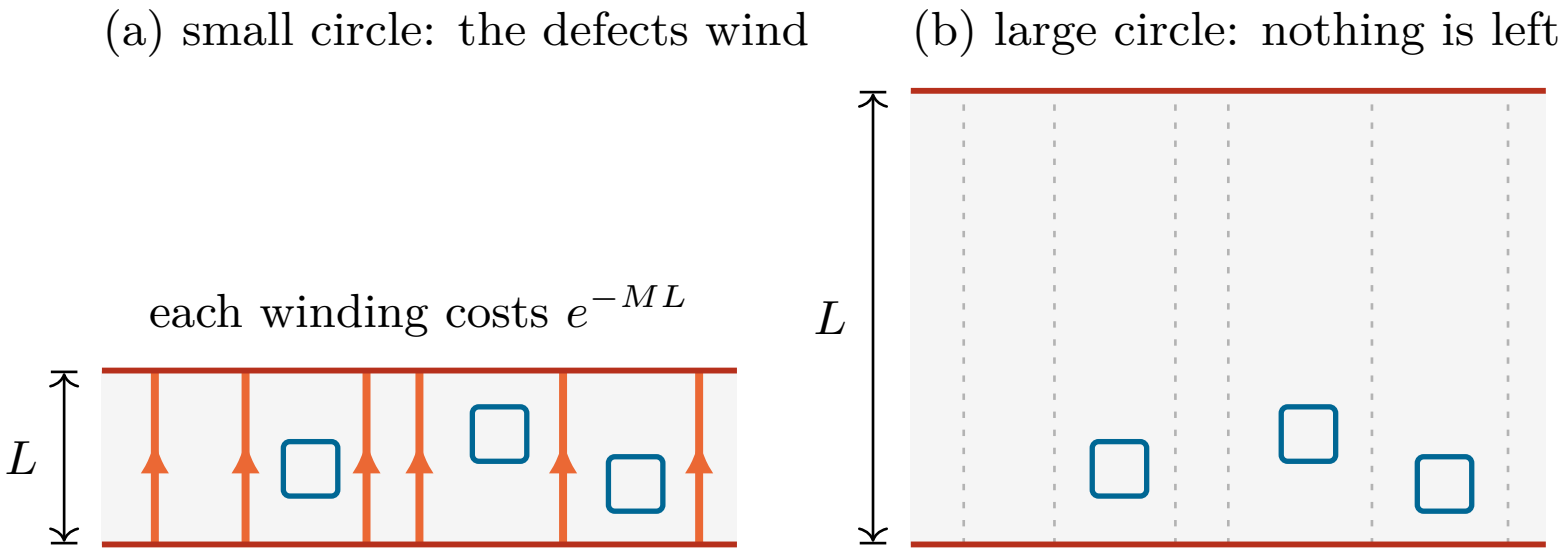
\begin{figure}[!htb]
\centering
\begin{tikzpicture}[x=1cm,y=1cm,font=\footnotesize,
  edge/.style={BrickRed,line width=1.1pt},
  defect/.style={defectline,line width=1.5pt,postaction={decorate},decoration={markings,mark=at position 0.60 with {\arrow{Latex[length=2.2mm,width=1.9mm]}}}},
  gone/.style={black!30,line width=0.5pt,dash pattern=on 1.2pt off 2.2pt},
  glue/.style={MidnightBlue,line width=1.0pt,rounded corners=1.2pt}]
\definecolor{defectline}{RGB}{235,104,52}
\definecolor{stripbg}{RGB}{245,245,245}
\def\W{4.2}\def\h{1.15}\def\H{3.0}
\begin{scope}
\fill[stripbg] (0,0) rectangle (\W,\h);
\foreach \x in {0.35,0.95,1.75,2.10,3.05,3.95} \draw[defect] (\x,0) -- (\x,\h);
\draw[glue] (1.20,0.32) rectangle ++(0.36,0.36);
\draw[glue] (2.45,0.55) rectangle ++(0.36,0.36);
\draw[glue] (3.35,0.22) rectangle ++(0.36,0.36);
\draw[edge] (0,0) -- (\W,0);
\draw[edge] (0,\h) -- (\W,\h);
\draw[|<->|,line width=0.5pt] (-0.25,0) -- node[left=1pt] {$L$} (-0.25,\h);
\node[anchor=south west,inner sep=0pt] at (0,\H+0.22) {(a) small circle: the defects wind};
\node[anchor=south,inner sep=0pt] at (0.5*\W,\h+0.22) {each winding costs $e^{-ML}$};
\end{scope}
\begin{scope}[xshift=5.35cm]
\fill[stripbg] (0,0) rectangle (\W,\H);
\foreach \x in {0.35,0.95,1.75,2.10,3.05,3.95} \draw[gone] (\x,0) -- (\x,\H);
\draw[glue] (1.20,0.32) rectangle ++(0.36,0.36);
\draw[glue] (2.45,0.55) rectangle ++(0.36,0.36);
\draw[glue] (3.35,0.22) rectangle ++(0.36,0.36);
\draw[edge] (0,0) -- (\W,0);
\draw[edge] (0,\H) -- (\W,\H);
\draw[|<->|,line width=0.5pt] (-0.25,0) -- node[left=1pt] {$L$} (-0.25,\H);
\node[anchor=south west,inner sep=0pt] at (0,\H+0.22) {(b) large circle: nothing is left};
\end{scope}
\end{tikzpicture}
\vspace{-3mm}
\caption{Fermions that do not move. (a)~The circle is vertical, and the red edges are identified. The closed paths of the defects (orange) wind it, and each winding costs a factor $e^{-ML}$, with $M$ the rest energy. Paths that do not wind (blue) are the same with and without the defects. (b)~On a large circle the paths that wind have lost their weight, and Yang--Mills theory is left. The takeaway: the defects change the theory on a small circle, and not on $\R^4$.}
\label{fig:defects}
\end{figure}

We have defined the deformed theory by one more term in the action (\cref{sec:lattice}). Here is the alternative, with matter in the place of that term (\cref{fig:defects}).

\paragraph{One defect.} Take a complex fermion in the adjoint representation, put it at a site $\vx$ of the three long directions, and let it hop only around the circle, with periodic boundary conditions. With a rest energy $M>0$ its action is
\begin{equation}\label{eq:defect-action}
S_\psi=\sum_{x_4}\bar\psi(x_4)\Big[\psi(x_4)-e^{-Ma}\,U_4^\adj(\vx,x_4)\,\psi(x_4+1)\Big],\qquad\psi(x_4+\Gamma)=\psi(x_4).
\end{equation}
This is a quantum mechanics, a color spin with $2^{N^2-1}$ states, coupled to a four-dimensional gauge theory. All its closed paths wind the circle. Integrated out, it gives for every gauge field
\begin{equation}\label{eq:defect-det}\begin{aligned}
\det\big(1-h\,\Omega_\adj\big)&=\exp\Big[-\sum_{n\ge1}\frac{h^n}{n}\Big(\big|\tr\Omega^n\big|^2-1\Big)\Big]\\
&=(1-h)^{N-1}\prod_{j<j'}\Big[(1-h)^2+h\,\big|e^{i\theta_j}-e^{i\theta_{j'}}\big|^2\Big],
\end{aligned}\end{equation}
where $h=e^{-ML}$, and $e^{i\theta_j}$ are the eigenvalues of the holonomy $\Omega(\vx)$. The $n$-th term in the exponent is the path that winds $n$ times, with the factor $\frac1n$ of every closed path. The product shows the mechanism. The weight is positive, and it grows with the distances between the eigenvalues: the gluons pull the eigenvalues together, and a defect pushes them apart. (The sign is that of the periodic boundary condition, which puts $(-1)^F$ into the trace over the states of the defect. Antiperiodic defects have $-h$ in the place of $h$ and add to the gluons: with the density \eqref{eq:defect-weight} at $\kappa=1$, the one-loop free energy on a small circle is $1+\frac78$ times that of the gluons alone.) All states have zero $N$-ality, and the center symmetry $\Zzero$ remains exact.

\paragraph{Many defects.} One defect is an impurity. A finite density changes the bulk, as the atoms of a glass together give it a refractive index, and as a lattice of localized spins changes a metal where a single Kondo impurity does not. For a gauge field that varies slowly on the scale of the distances between the defects, only their density matters. Let $\rho(M)\,dM$ be the number of defects per unit volume with rest energies between $M$ and $M+dM$. The factors \eqref{eq:defect-det} multiply to $e^{-S_\rho}$ with
\begin{equation}\label{eq:defect-weight}
S_\rho=-\,a^3\sum_{\vx}\int_{M_{\min}}^{M_{\max}}\!dM\;\rho(M)\,\log\det\big(1-e^{-ML}\,\Omega_{L,\adj}(\vx)\big),\qquad\rho(M)=\kappa\,\frac{M^2}{\pi^2}\,,
\end{equation}
and we take this as the definition, for every gauge field: Yang--Mills theory with static adjoint defects has the positive weight $e^{-S_W-S_\rho}$. Here $\Omega_L(\vx)$ is the holonomy at the scale $L$ of \cref{res:holonomy}, the same for all defects. Why this density? Defects that all have the same rest energy stabilize the center as well, down to a tiny circle (see below). But they bring a scale into the theory. The gluons are massless and bring none, so we give the defects none either. The density in \eqref{eq:defect-weight} is that of the modes of a massless field. The gluons have it too, with $\kappa=1$ for their two polarizations, so $\kappa$ is the ratio of two densities of states. In words: Yang--Mills theory with the modes of a massless adjoint fermion, frozen in place. The largest rest energy keeps the number of defects finite. The smallest, a few $\Lambda$, makes them decouple on a large circle.

And why this holonomy, and not the Polyakov loop itself? A defect is the world line of a static charge, and it has the linear divergence \eqref{eq:linear-div}. The cure is that of the deformation: the field that the defects see is smoothed over a fixed fraction $\varrho$ of $L$.

\paragraph{A large circle.} Why is nothing left of the defects on $\R^4$? Take them at points, without the smoothing, and read the circle as Euclidean time. They add their rest energies to the Hamiltonian $H$ and their color to Gauss's law, and $L$ enters only through the trace $\Tr(-1)^Fe^{-LH}$. The number of fermions on a defect is conserved. An occupied defect costs at least $M$, because a static charge never lowers the energy of the gluons, and an empty one carries no color. So as $L\to\infty$ all defects are empty, and what remains is pure Yang--Mills theory.

\begin{result}[Proposition]{(On $\Z^4$ nothing is left of the defects) \PROVED}\label{res:defects-decouple}
Let $M_{\min}>0$, and let $\langle O\rangle_\rho$ and $\langle O\rangle_0$ be the expectation values of a bounded function $O$ of the links on $\Z^3_{\Gamma\Nbox}\times\Z_\Gamma$ with the defects and without them. Then, for every coupling and every lattice spacing,
\begin{equation}\begin{aligned}
\big|\langle O\rangle_\rho-\langle O\rangle_0\big|&\le\big(e^{2\delta_L}-1\big)\,\sup|O|\,,\\
\delta_L&=\frac{\kappa\,(N^2-1)}{\pi^2}\,\Nbox^3\int_{M_{\min}L}^\infty\!dt\;t^2\,\big|\log(1-e^{-t})\big| .
\end{aligned}\end{equation}
At fixed $\Nbox$, $\delta_L$ vanishes as $L\to\infty$, like $(M_{\min}L)^2\,e^{-M_{\min}L}$. So when all four sides of the lattice grow, the two theories have the same correlators: along every sequence of lattices the limits exist for both or for neither, and they agree. This holds on $\Z^4$ at every lattice spacing, and in the continuum limit in whatever order $a\to0$ and $L\to\infty$ are taken.
\end{result}

\noindent\emph{Proof.} However the field is smoothed, $\Omega_L(\vx)$ is a unitary matrix. So the eigenvalues of $\Omega_{L,\adj}$ lie on the unit circle, and $|\log\det(1-h\,\Omega_{L,\adj})|\le(N^2-1)\,|\log(1-h)|$ for $0\le h<1$ and for every gauge field. The sum over the $(\Gamma\Nbox)^3$ sites and the substitution $t=ML$ give $|S_\rho|\le\delta_L$. Now $\langle O\rangle_\rho=\langle O\,e^{-S_\rho}\rangle_0/\langle e^{-S_\rho}\rangle_0$, and therefore
\begin{equation}
\langle O\rangle_\rho-\langle O\rangle_0=\frac{\big\langle O\,\big(e^{-S_\rho}-\langle e^{-S_\rho}\rangle_0\big)\big\rangle_0}{\langle e^{-S_\rho}\rangle_0}\,.
\end{equation}
The bracket is at most $e^{\delta_L}-e^{-\delta_L}$ in absolute value, and the denominator is at least $e^{-\delta_L}$.\qedbox

\noindent The bound knows neither the lattice spacing nor the coupling, and it holds however far apart the pieces of $O$ are. So the agreement includes the ultraviolet and the infrared. Only when the three long directions are taken to infinity first is it empty. Then \cref{res:nothingleft} takes its place, for local observables at fixed lattice spacing, since the density of $S_\rho$ per unit four-volume tends to zero as well.

\paragraph{A small circle.} On a small circle winding costs little, and the defects compete with the gluons.

\begin{result}[Proposition]{(Integrated out, they are the quantum deformation) \PROVED}\label{res:defects-deform}
\begin{enumerate}[label=(\roman*),leftmargin=2.2em,itemsep=2pt,topsep=2pt]
\item Let the rest energies run over all values, $M_{\min}=0$ and $M_{\max}=\infty$. Then for every gauge field
\begin{equation}
S_\rho=\frac{\kappa}{\Gamma^3}\sum_{\vx}P\big[\Omega_L(\vx)\big]\;-\;\kappa\,\frac{\pi^2}{45}\,\Nbox^3 .
\end{equation}
Up to a constant this is the deformation in \eqref{eq:action}, with the same $\kappa$ on every circle. The two theories are the same.
\item Let the rest energies lie between $M_{\min}$ and $M_{\max}$. For $\kappa>1$ and given $N$ the global minimum of the one-loop potential is still the center-symmetric holonomy $\Omega_0$, and only this, also at finite lattice spacing, provided that $M_{\min}L$ is small enough and that $M_{\max}L$ and $\Gamma$ are large enough.
\end{enumerate}
\end{result}

\noindent\emph{Proof.} (i) By \eqref{eq:defect-det} the coefficient of $|\tr\Omega_L^n|^2-1$ is
\begin{equation}\label{eq:defect-integral}
a^3\int_0^\infty\!dM\;\frac{\kappa M^2}{\pi^2}\;\frac{e^{-nML}}{n}\;=\;\frac{a^3}{L^3}\;\frac{2\kappa}{\pi^2n^4}\,,
\end{equation}
which is that of $P$ in \eqref{eq:P}, and the constant is $\Gamma^{-3}$ times the number $(\Gamma\Nbox)^3$ of sites times $\frac{2\kappa}{\pi^2}\zeta(4)$. (ii) In units of $\frac{2}{\pi^2n^4}$ the coefficient of $|\tr\Omega^n|^2$ is now $c_n=\kappa\,\big[f(nM_{\min}L)-f(nM_{\max}L)\big]-\gamma(n\Gamma)$ instead of $\kappa-1$, with $f(x)=e^{-x}\big(1+x+\frac{x^2}{2}\big)$ and with the lattice coefficient $\gamma$ of \cref{sec:oneloop}. The $c_n$ are bounded, and each of them tends to $\kappa-1$. So $\sum_n|c_n-(\kappa-1)|/n^2$ tends to zero, and step (iv) in the proof of \cref{res:window} applies.\qedbox

\paragraph{What happens in the Hilbert space?} Read the circle as Euclidean time once more. The path integral is the graded sum $\Tr(-1)^Fe^{-LH}$ over the states of the theory on $\R^3$, the same states for every $L$. Some of them are made of glue alone. In the others there are occupied defects. A defect that holds one fermion is an adjoint charge that stands still, and by Gauss's law glue has to stick to it. This is a gluelump~\cite{FosterMichael1999}, and here it is a fermion. On a large circle only the vacuum is left of the sum. On a small circle very many states of both kinds enter it, the bosonic ones with a plus sign and the fermionic ones with a minus sign, and they cancel. How well? Take one loop and the trivial holonomy. A mode of the gluons with energy $\omega$ gives the factor $(1-e^{-L\omega})^{-1}$ for each color, a defect with this rest energy gives $1-e^{-L\omega}$, and by \eqref{eq:defect-weight} there are $\kappa$ defects for each mode. For any other holonomy the exponentials carry its phases. So per volume $L^3$, and relative to the vacuum, the logarithm of the sum is
\begin{align}
(1-\kappa)\Big(P[\Omega]-\frac{\pi^2}{45}\Big)=\begin{cases}
(1-\kappa)\,\big(N^2-1\big)\,\dfrac{\pi^2}{45}\,,&\Omega=1,\\[9pt]
(\kappa-1)\,\big(1-\tfrac1{N^2}\big)\,\dfrac{\pi^2}{45}\,,&\Omega=\Omega_0 .
\end{cases}\tag{\ref*{eq:defect-integral}$'$}\label{eq:graded}
\end{align}
Without the defects, $\kappa=0$, the first line is the law of Stefan and Boltzmann for $N^2-1$ gluons. At $\kappa=1$ every mode has found its partner, and at one loop nothing is left, whatever the holonomy. This degeneracy of bosons and fermions is accidental, in the sense that no symmetry stands behind it: we have given the defects the density of states of the gluons. And it does not have to be exact. For every $\kappa>1$ the center-symmetric holonomy has the largest sum, and what is left there is of order one. The growth with $N^2$ is gone, and with it the known reason for a deconfinement transition. That there is no transition at any $L$ is more than this, and it stays a conjecture (\cref{res:continuity}).

What counts here is how many defects there are, and not how many of them are occupied. With $(-1)^F$ in the sum the occupation of a defect is not a probability. Its mean at $\Omega=1$ is negative, $-1/(e^{ML}-1)$ for each color. The idea itself is known from theories without defects. A graded or twisted sum in which the excited states cancel is called a distillation of the Hilbert space in~\cite{DTU2018}, and for massless adjoint fermions at large $N$ such cancellations point to an emergent fermionic symmetry~\cite{BCDU2013}. Here the fermions do not even have to move, and this is why the beta function stays that of the gluons.

\paragraph{The simplest choice: one rest energy.} There is much freedom in the choice of the defects. In the simplest case they are all alike, with one rest energy $M$ of the order of the strong scale $\Lambda$, and $\rho$ of them per unit volume. On $\Z^4$ nothing is left of them, by the same proof. On a small circle they stabilize the center, down to a tiny one. In units of $\frac{2}{\pi^2n^4}$ the coefficient of $|\tr\Omega^n|^2$ in the one-loop potential is now
\begin{equation}
c_n=\frac{\pi^2}{2}\,\rho\,(nL)^3\,e^{-nML}-1 ,
\end{equation}
so what counts is the number of defects in a box of side $L$. If $\rho L^3>\frac23$, the potential is lowest at $\Omega_0$ and nowhere else, for every $N$, once $ML$ is small enough for this $N$. (For $ML\to0$ it is the sum of $F(\theta_j-\theta_{j'})$ over the pairs of eigenvalues, with $F''(y)=\frac{\pi^2\rho L^3}{8\sin^2(y/2)}+\frac{(\pi-y)^2}{4}-\frac{\pi^2}{12}>0$ for $0<y<2\pi$, and for a convex function equal spacing is best, by Jensen's inequality for the $k$-th neighbors, for each $k$. A small $ML$ changes $F$ only near $y=0$. There $F$ is no longer convex, but it is still large, of order $\rho L^3\log\frac1{y+ML}$, while the energy of equal spacing stays bounded. So at the minimum no two eigenvalues are closer than some $y_0$, which does not depend on $ML$. All distances then lie between $y_0$ and $2\pi-y_0$, and there $F$ is convex once $ML$ is small enough.) On a much smaller circle the gluons win again, because their potential grows like $L^{-3}$ and the number of the defects does not grow. So the tiny circle is about as long as the distance between two defects, and the abelian regime $NL\Lambda\ll1$ needs a dense set of them, $\rho\gg(N\Lambda)^3$. Each smaller circle needs new defects, with $M$ of order $1/L$ and a density of order $L^{-3}$. Put in at every scale, they have the density \eqref{eq:defect-weight}.

\paragraph{Essentially deformed Yang--Mills theory.} So on a small circle the theory with defects is essentially the theory of this paper. What does this word hide? Only the range of the rest energies. For the identity (i) they have to go down to zero, and for the bound of \cref{res:defects-decouple} they have to stop at some $M_{\min}>0$. When $M_{\min}L$ is small the difference is small, and on $\Z^4$ nothing is left of the extra term in either case (\cref{res:nothingleft}). The running is the same. The defects do not move, so they leave a potential for the holonomy and no kinetic term for the gluons, and $b_0=\frac{11}{3}N$ at every $L$. (The modes of $n_f=\kappa$ massless adjoint Majorana fermions have the same density of states, but they move, and then $b_0=\frac{11-2n_f}{3}N$. The center feels only the density of states, and the running feels the motion.)

We work with the deformation because it is the simplest form: no fermions, and one explicit potential with one parameter. A renormalization group that stops at the scale of the circle can use it as it stands (\cref{sec:status}). On $\R^3\times S^1$ it lets us address existence and the mass gap in a single framework. What lies between the small circle and the large one is a matter of conjecture, for the defects as for the deformation (\cref{res:continuity}). And the defects tell us why this is a question about Yang--Mills theory: there is one theory on $\R^4$, and this is one of the ways to put it on a circle.

\end{document}